\providecommand{\blindbuild}{0} %
\documentclass[11pt,letterpaper]{article}
\newif\ifblind
\ifnum\blindbuild=1 \blindtrue \else \blindfalse \fi

\usepackage[utf8]{inputenc}
\usepackage[T1]{fontenc}
\usepackage{mathptmx}  %
\usepackage[margin=1in]{geometry}
\usepackage{setspace}
\usepackage{amsmath,amssymb}
\usepackage{amsthm}
\usepackage{graphicx}
\usepackage{array}
\usepackage{booktabs}
\usepackage{enumitem}
\usepackage{xcolor}
\usepackage{microtype}

\usepackage{tikz}
\usetikzlibrary{arrows.meta,positioning,calc,shapes.misc,bending}

\usepackage{longtable}
\usepackage{pdflscape}
\usepackage{ragged2e}
\usepackage{tcolorbox}

\newcommand{\bl}[2]{{\scriptsize\sffamily [#1\,/\,#2]}}

\newcommand{\elem}[2]{\textbf{#1}\newline{\scriptsize\sffamily #2}}

\newcolumntype{E}{>{\RaggedRight\arraybackslash}p{3.4cm}}
\newcolumntype{S}{>{\RaggedRight\arraybackslash}p{5.6cm}}

\newcommand{\LvlA}{Conceptual}
\newcommand{\LvlB}{Core}
\newcommand{\LvlC}{Advanced}

\tcbuselibrary{breakable,skins}
\newtcolorbox{instrument}[1]{%
  breakable,
  colback=white,
  colframe=black!55,
  boxrule=0.4pt,
  left=4pt,right=4pt,top=4pt,bottom=4pt,
  fonttitle=\footnotesize\sffamily\bfseries,
  title={#1}}

\newcommand{\ifield}[2]{\par\noindent{\footnotesize\sffamily\bfseries #1.}\ {\footnotesize #2}\par\vspace{1.5pt}}

\definecolor{tierband}{gray}{0.90}
\newcommand{\itier}[2]{%
  \par\vspace{7pt}%
  \noindent{\setlength{\fboxsep}{0pt}%
    \colorbox{tierband}{%
      \makebox[\linewidth][l]{%
        \rule[-3pt]{0pt}{13pt}\footnotesize\sffamily\bfseries #1 tier}}}%
  \par\vspace{4pt}%
  \noindent{\footnotesize #2}\par\vspace{2pt}}

\newcommand{\probe}[2]{%
  \par\noindent{\footnotesize\sffamily\bfseries #1 probe.}\ {\footnotesize #2}\par\vspace{1pt}}

\newcommand{\anchors}[3]{%
  \par\vspace{2pt}\noindent{\footnotesize
  \begin{tabular}{@{}>{\RaggedRight\arraybackslash}p{2.5cm}>{\RaggedRight\arraybackslash}p{\dimexpr\linewidth-2.5cm-2\tabcolsep\relax}@{}}
  \textsf{\bfseries Proc.\ meets} & #1 \tabularnewline[1pt]
  \textsf{\bfseries Proc.\ partial} & #2 \tabularnewline[1pt]
  \textsf{\bfseries Proc.\ not met} & #3 \tabularnewline
  \end{tabular}}\par\vspace{2pt}}

\newcommand{\panchors}[2]{%
  \par\vspace{1pt}\noindent{\footnotesize
  \begin{tabular}{@{}>{\RaggedRight\arraybackslash}p{2.5cm}>{\RaggedRight\arraybackslash}p{\dimexpr\linewidth-2.5cm-2\tabcolsep\relax}@{}}
  \textsf{\bfseries Prin.\ met} & #1 \tabularnewline[1pt]
  \textsf{\bfseries Prin.\ not met} & #2 \tabularnewline
  \end{tabular}}\par\vspace{2pt}}

\newcommand{\diagnostic}[1]{%
  \par\noindent{\footnotesize\sffamily\bfseries Split diagnostic.}\ {\footnotesize\itshape #1}\par\vspace{2pt}}

\usepackage[american]{babel}
\usepackage{csquotes}
\usepackage[style=apa, backend=biber, natbib=true]{biblatex}
\DeclareSourcemap{
  \maps[datatype=bibtex, overwrite]{
    \map{
      \step[fieldsource=entrykey, match=\regexp{\Astanny2016verbs\Z}, final]
      \step[fieldset=pages, fieldvalue={Article 37}]
    }
    \map{
      \step[fieldsource=entrykey, match=\regexp{\Acelik2023intelligent\Z}, final]
      \step[fieldset=pages, fieldvalue={Article 107468}]
    }
    \map{
      \step[fieldsource=entrykey, match=\regexp{\ACosyn2021ALEKS\Z}, final]
      \step[fieldset=pages, fieldvalue={Article 102512}]
    }
    \map{
      \step[fieldsource=entrykey, match=\regexp{\AKestin2025AITutor\Z}, final]
      \step[fieldset=pages, fieldvalue={Article 17458}]
    }
    \map{
      \step[fieldsource=entrykey, match=\regexp{\ABastani2025GenAI\Z}, final]
      \step[fieldset=pages, fieldvalue={Article e2422633122}]
    }
    \map{
      \step[fieldsource=entrykey, match=\regexp{\Aarieliattali2019expanded\Z}, final]
      \step[fieldset=pages, fieldvalue={Article 853}]
    }
    \map{%
      \step[fieldsource=entrykey, match=\regexp{\ADoignon1985Spaces\Z}, final]
      \step[fieldset=doi, fieldvalue={10.1016/S0020-7373(85)80031-6}]
    }
    \map{
      \step[fieldsource=entrykey, match=\regexp{\Avanlehn2005andes\Z}, final]
      \step[fieldset=doi, fieldvalue={10.3233/IRG-2005-15(3)02}]
    }
    \map{%
      \step[fieldsource=entrykey, match=\regexp{\Avygotsky1978mind\Z}, final]
      \step[fieldset=editor, fieldvalue={Cole, Michael and John-Steiner, Vera and Scribner, Sylvia and Souberman, Ellen}]
      \step[fieldset=note, null]
    }
    \map{%
      \step[fieldsource=entrykey, match=\regexp{\Agutierrez2025discursive\Z}, final]
      \step[typesource=misc, typetarget=online]
      \step[fieldset=eprint, fieldvalue={arXiv}]
    }
    \map{%
      \step[fieldsource=entrykey, match=\regexp{\Aengestrom1987learning\Z}, final]
      \step[fieldset=note, null]
    }
    \map{%
      \step[fieldsource=entrykey, match=\regexp{\Aji2023survey\Z}, final]
      \step[fieldset=note, null]
      \step[fieldset=pages, fieldvalue={Article 248}]
    }
    \map{%
      \step[fieldsource=entrykey, match=\regexp{\A(du2023multiagent|smit2024mad)\Z}, final]
      \step[typesource=inproceedings, typetarget=article]
      \step[fieldset=journaltitle, fieldvalue={Proceedings of Machine Learning Research}]
      \step[fieldset=booktitle, null]
      \step[fieldset=series, null]
    }
    \map{%
      \step[fieldsource=entrykey, match=\regexp{\Arasmussen2015coordination\Z}, final]
      \step[fieldset=booktitle, fieldvalue={Insights and Recommendations from the {MAA National Study of College Calculus}}]
      \step[fieldset=series, null]
      \step[fieldset=volume, null]
    }
    \map{%
      \step[fieldsource=entrykey, match=\regexp{\Akoehler2009tpack\Z}, final]
      \step[fieldset=pages, fieldvalue={60--70}]
    }
    \map{%
      \step[fieldsource=entrykey, match=\regexp{\ANSF2518973\Z}, final]
      \step[typesource=misc, typetarget=online]
      \step[fieldset=urldate, fieldvalue={2026-08-10}]
      \step[fieldset=note, null]
    }
  }
}
\appto{\bibsetup}{\raggedright}

\usepackage[colorlinks=true,linkcolor=blue,citecolor=blue,urlcolor=blue]{hyperref}
\hypersetup{
    pdftitle={AID-CIF: An AI-Enhanced Dynamic Curriculum Integration Framework for Agent-Mediated Education},
    pdfsubject={AI in Education; Curriculum Integration; Instructional Design; Adaptive Learning},
    pdfkeywords={adaptive learning; curriculum coherence; generative AI agents; instructional integrity; learning outcomes; constructive alignment}
}
\ifblind\else\hypersetup{pdfauthor={Juan B. Guti\'errez}}\fi
\hypersetup{bookmarksdepth=3, bookmarksnumbered=true}

\theoremstyle{plain}
\newtheorem{proposition}{Proposition}

\newcolumntype{L}[1]{>{\raggedright\arraybackslash}p{#1}}

\newcommand{\aidcif}{AID-CIF}
\newcommand{\awardcite}{\citep{NSF2518973}}
\newcommand{\Supp}{\hyperref[app:stids]{appendix}}

\title{AID-CIF: An AI-Enhanced Dynamic Curriculum Integration Framework for Agent-Mediated Education}

\ifblind
\author{}
\date{}
\else
\author{
Juan B. Guti\'errez \\[6pt]
\small Department of Mathematics, University of Texas at San Antonio, San Antonio, TX, USA\footnote{\small\copyright 2026 Juan B. Gutiérrez -- juan.gutierrez3@utsa.edu
}
}
\date{December 1, 2026}
\fi

\begin{document}
\addtocontents{toc}{\protect\setcounter{tocdepth}{0}}

\maketitle

\begin{abstract}
Adaptive learning and curricular coordination are strategies for student success that work by opposite means. Adaptive learning increases variation among learners, whereas coordination holds a common core across sections. Earlier adaptive systems contained the conflict by selecting and sequencing content written in advance. Agents built on large language models compose content at the moment of use, so the content itself varies across learners. This article presents the AI-Enhanced Dynamic Curriculum Integration Framework (\aidcif{}), a synthesis of Activity Theory, Technological Pedagogical Content Knowledge, curriculum coherence, and design-based research in which AI agent systems mediate instruction. The framework places two requirements on the mediating layer. Structural coherence is an invariant: the paths that agents assign must remain within the set that the coordinated curriculum admits, and the content that they generate must do so within a stated tolerance. Instructional integrity requires delivered content to respect the curriculum's constraints of fact, logic, norm, and format. The framework states four propositions, each with proposed observations. Both requirements are defined relative to a curriculum specification; thus the manuscript states what a course must specify before a generative agent can serve it: outcomes with an observable verb, content, conditions, and a criterion; tasks that elicit the stated performance at a demand declared relative to prior instruction; and criteria for interpreting the evidence. A fifth proposition offers a way to test that dependence. A worked example from gateway mathematics illustrates the specification. The article closes with implications for instructional design practice and for research on agent-mediated instruction.
\end{abstract}

\noindent\textbf{Keywords:} adaptive learning; curriculum coherence; generative AI agents; instructional integrity; learning outcomes; constructive alignment

\section{Introduction}
\label{sec:introduction}

Coordinated multi-section courses use common syllabi, common assessments, and shared pacing to turn separately taught sections into one instructional program. Research on undergraduate mathematics identifies coordination as a feature of successful calculus programs and as a deliberate strategy for instructional improvement \citep{rasmussen2015coordination, rasmussen2021designing}. Coordination holds a common core across sections. Adaptive learning is a strategy for improvement that works in the opposite way. It increases variation among learners by tailoring pace, path, and content to the individual. Its aim is the two-sigma advantage that Bloom reported for one-to-one tutoring \citep{bloom1984sigma}, an estimate that a later review placed near $d \approx 0.8$ \citep{Vanlehn2011The}. The two strategies conflict when each is maximized independently. Personalization without a common structure removes what the sections share, and coordination without individual variation produces none of the gains of adaptivity. The tension between personalization and curricular coherence is a central problem of adaptive learning at curricular scale.

Earlier adaptive systems contained this tension by construction. Intelligent tutoring systems personalized hints and feedback within a fixed, hand-authored domain model \citep{vanlehn2005andes}, adaptive hypermedia reordered and annotated a finite set of authored pages \citep{brusilovsky2002adaptiveweb}, and knowledge-space systems selected items from calibrated banks organized by prerequisite structure \citep{Doignon1985Spaces, Cosyn2021ALEKS}. In each case the system selected, sequenced, and paced material that had been written and reviewed before use. For personalization of sequence and pace, knowledge-space systems solved the coherence problem: they personalize over a set of states that the prerequisite structure admits, and they operate at scale inside coordinated gateway mathematics programs \citep{Cosyn2021ALEKS}.

Agents built on large language models remove that containment. Researchers in adaptive learning technology already look to natural language processing for finer personalization \citep{mejeh2024adaptive}, and a generative agent can produce tailored explanations, examples, and dialogue without limit. Early trials report benefit and harm. A randomized trial found that a purpose-designed AI tutor outperformed in-class active learning \citep{Kestin2025AITutor}. A field experiment found that unrestricted generative help lowered performance once the help was withdrawn and that tutoring safeguards on the same model largely removed the harm \citep{Bastani2025GenAI}. A randomized university trial, reported in a working paper, gave students a tutor grounded in course materials and found lower final grades among sections of the same course that had access. About 15 percent of those students used the tutor, and few instructors moved it from its default mode of direct instruction to its tutoring mode \citep{liu2026course}. In the terms developed below, help that performs the learner's work is a failure of coherence, and a default that no one changes belongs to the configuration to which the requirements apply. With nonzero probability, generative models also emit content that violates the constraints under which instruction operates \citep{ji2023survey}. This article calls such output \emph{invalidation}: any output that violates a constraint set of facts, logic, norms, and formats \citep{gutierrez2025discursive}. In an educational deployment the curriculum supplies the constraint set, so an invalid output is a curricular event as well as a reliability defect.

The purpose of this article is to answer three questions: what personalization by generative agents must preserve in a coordinated curriculum, what reliability the mediating layer must have, and what a course must specify before either requirement can be checked. The article presents the AI-Enhanced Dynamic Curriculum Integration Framework (\aidcif{}) as its answer and makes three contributions. First, it composes four established traditions and states the role of each: Activity Theory, technological pedagogical content knowledge (TPCK, later written TPACK), curriculum coherence, and design-based research. Second, it states two requirements on the mediating layer, structural coherence and instructional integrity, with four propositions and their respective required observations. Third, it shows that both requirements depend on an explicit curriculum specification, states that dependence as a fifth proposition, and reads each established component of the specification (outcomes, tasks, and evaluative criteria) as a constraint on the agent. 

\section{Theoretical antecedents}
\label{sec:antecedents}

Four traditions supply the components of the framework. Each subsection below explains one tradition, a principal criticism of it, and the requirement that the tradition leaves open.

\subsection{Activity Theory: mediation}
\label{sec:antecedents:at}

Activity Theory starts from Vygotsky's claim that tools and signs mediate higher psychological functions \citep{vygotsky1978mind}. \citet{engestrom1987learning} widened the unit of analysis to the activity system, in which a subject works on an object through mediating instruments while rules, a community, and a division of labor shape the work. Instructional designers have proposed the theory as a framework for designing learning environments \citep{jonassen1999activity}. The third generation of the theory takes two interacting activity systems as its minimal unit \citep{engestrom2001expansive}. For agent-mediated education the two systems are the classroom, in which the learner works toward mastery of the course, and departmental coordination, in which coordinators and instructors work to keep the program coherent. The tension described in the introduction lies between the object of the learner's activity and the rules of the coordination system. Generative agents are mediating artifacts in a strong sense: they reframe questions, generate examples from the learner's history, and redistribute labor among student, instructor, and machine. \citet{kaptelinin2006acting} distinguish the delegated agency of artifacts from the intentionality of subjects. \aidcif{} assigns agents delegated agency only. Agents act on instructional intentions that instructors author and audit, the learner remains the subject who performs, and instructors remain accountable for what the environment teaches. \citet{bakhurst2009reflections} objects that the activity-system triangle classifies without predicting. \aidcif{} uses the triangle to locate relations and places its predictive claims in the propositions stated below. Activity Theory leaves open what knowledge must be built into a mediating artifact, what the artifact must preserve, and how a deployed artifact is refined.

\subsection{TPCK: knowledge behind the configuration}
\label{sec:antecedents:tpck}

\citet{shulman1986pck} argued that teaching a subject requires pedagogical content knowledge: the representations, analogies, and anticipated difficulties that make particular content teachable. \citet{mishra2006tpack} extended the construct to technology and located effective integration in knowledge at the intersection of technology, pedagogy, and content. \citet{graham2011tpack} finds the boundaries among the construct's categories imprecise and hard to measure, and its authors reject readings of the framework as a checklist, since no technological solution applies uniformly across teachers and courses \citep{koehler2009tpack}. For agent-mediated education the tradition motivates per-lesson binding: the agents that serve a lesson are configured from its materials, outcomes, and known difficulties. An ensemble is a group of agents that examine one another's output. One ensemble can serve every lesson of a course, because the binding lies in what the agents are given. A general-purpose assistant is bound to no particular syllabus. Per-lesson binding is a design decision that the tradition supports, and other architectures are compatible with the tradition. TPCK is teacher knowledge. A bound agent holds configured products of that knowledge, and the knowledge remains with the instructor, who must now also know how to write the specification that configures agents and how to audit what they deliver. Extensions for the AI era add AI competencies to frameworks of teacher knowledge and competence and treat the reliability of AI output as an object of that knowledge \citep{celik2023intelligent, mishra2023genai, ng2023teachers}. The tradition's unit of analysis is the individual instructor and course. It leaves open the structure that spans sections and courses and the treatment of reliability as a property of the technology.

\subsection{Curriculum coherence: alignment}
\label{sec:antecedents:coherence}

\citet{newmann2001coherence} defined instructional program coherence as the condition in which curriculum, instruction, assessment, and learning climate are organized by a common framework and sustained over time, and they found larger achievement gains in schools with greater coherence. \citet{schmidt2005coherence} reached a parallel conclusion for content standards: high-achieving systems sequence topics in a progression consistent with the logical structure of the subject. In undergraduate mathematics the corresponding practice is course coordination. Horizontal alignment across sections makes common assessments meaningful, and vertical alignment across courses makes each course a dependable prerequisite for the next \citep{rasmussen2015coordination}. Within a single course the same idea appears as constructive alignment, in which intended outcomes, learning activities, and assessment tasks address the same performance \citep{biggs1996alignment}. Unconstrained personalization weakens these alignments. Students in one section can encounter disjoint content, sections can diverge from the common assessment, and downstream courses can lose a shared prerequisite state. Program coherence in the full sense also includes learning climate and working conditions \citep{newmann2001coherence}, and it has been described as a continuing process of negotiation \citep{honig2004crafting}. \aidcif{} adopts a narrower construct, \emph{structural coherence}: alignment among outcomes, instruction, and assessment within each unit, together with prerequisite relations among units and comparability across sections. The narrowing fits coordinated multi-section courses, where common syllabi, assessments, and pacing agreements already record the negotiated decisions. The coherence tradition leaves open how a personalizing technology can preserve alignment.

\subsection{Design-based research: refinement in use}
\label{sec:antecedents:dbr}

Design-based research treats design and theory as one activity: an intervention is designed from theoretical commitments, enacted in a working classroom, studied, and revised together with the theory \citep{brown1992design}. For technology-enhanced learning environments, \citet{wang2005design} characterize it as iterative and flexible work carried out with practitioners in real settings, leading to design principles that are sensitive to context. A review of a decade of studies found many of short duration with few documented iterations \citep{anderson2012dbr}. \citet{engestrom2011formative} criticizes design experiments as controlled by researchers and proposes formative interventions in which practitioners redesign their own activity. The criticism applies within a cycle of \aidcif{}, where the coordination regime fixes the coherence invariant. Between cycles, coordinators and instructors revise the specification, and instructors revise the agents and activities for their own courses. The method fits the technology. An agent built on a foundation model changes whenever the provider updates the model, so its tendency to emit invalid content belongs to the deployed configuration. An evaluation certifies only the configuration that was tested and has to be repeated in use. Design-based research supplies the cycle and leaves open the substantive invariant and a reliability construct for artifacts that generate content.

\section{The \aidcif{} framework}
\label{sec:framework}

\subsection{Composition and the premise of generative mediation}
\label{sec:composition}

\aidcif{} assigns each tradition one function (Table~\ref{tab:aidcif}). The assignment is an explanatory composition: each tradition motivates a design decision; the propositions stated at the end of this section test the resulting design.

\begin{table}[t]
\centering
\caption{Roles of the four antecedent traditions in \aidcif{} and the observable consequence of each. P1 to P4 are the propositions of the framework. Instructional integrity (P3) follows from the premise of generative mediation.}
\label{tab:aidcif}
\small
\begin{tabular}{L{2.5cm} L{6.1cm} L{5.4cm}}
\toprule
\textbf{Tradition} & \textbf{Role in \aidcif{}} & \textbf{Observable consequence}\\
\midrule
Activity Theory &
Structure of mediation. Agents are mediating artifacts with delegated agency between learners and curricular objects, and the same layer carries information between classroom enactment and curriculum design. &
Personalized paths and content; the learner performs what each outcome names; learning gains under mediation (P1).\\[4pt]
TPCK &
Level of integration. Agents are bound to each lesson through its specification, written from the instructor's knowledge of how that content is taught. &
Per-lesson configuration of agents; instructor practice that includes writing specifications and auditing agents; variation among instructors (P4).\\[4pt]
Curriculum coherence &
Invariant. Alignment within units and across courses and sections bounds admissible personalization. &
Admissible paths and content; coverage of the common syllabus on the common schedule; preparation for subsequent courses (P2).\\[4pt]
Design-based research &
Refinement. The specification, the agents, and the instrumentation are revised through cycles of design, enactment, analysis, and revision. &
Documented revisions across iterations; evaluation repeated as the underlying models change.\\
\bottomrule
\end{tabular}
\end{table}

\begin{figure}[t]
\centering
\resizebox{0.98\textwidth}{!}{%
\begin{tikzpicture}[
  qbox/.style={draw, thick, rounded corners=6pt, align=center,
               minimum width=4.3cm, minimum height=1.9cm,
               text width=4.0cm, font=\small},
  bind/.style={thick, {Latex[length=2.6mm]}-{Latex[length=2.6mm]}},
  thinbind/.style={{Latex[length=1.6mm]}-{Latex[length=1.6mm]}},
  edgelabel/.style={font=\scriptsize, sloped, inner sep=1pt},
  looplabel/.style={font=\scriptsize\itshape, fill=white, inner sep=2.5pt}
]

\draw[dashed, thick, rounded corners=14pt] (-7.15,-1.95) rectangle (7.15,4.5);
\node[font=\scriptsize\itshape, anchor=west] at (-6.85,-1.62) {coherence invariant};

\node[draw, thick, circle, fill=blue!8, minimum size=3.4cm,
      align=center, inner sep=1pt] (core) at (0,0)
  {\small\textbf{Multi-agent}\\[-1pt]\small\textbf{mediation core}\\[3pt]
   \scriptsize ensembles bound per lesson\\[-1pt]
   \scriptsize peer examination\\[-1pt]
   \scriptsize harmonization};

\node[draw, thick, rounded corners=4pt, align=center, text width=4.1cm,
      font=\scriptsize, inner sep=4pt] (integrity) at (0,-3.4)
  {\textit{instructional integrity:} invalidation of delivered content
   held below tolerance $\varepsilon$};
\draw[thick] (core.south) -- (integrity.north);

\node[qbox] (at)   at (-4.6, 3.2)  {\textbf{Activity Theory}\\ agents as mediating artifacts; feedback between enactment and design};
\node[qbox] (tpck) at ( 4.6, 3.2)  {\textbf{TPCK}\\ technology integral to pedagogy $\times$ content; per-lesson binding};
\node[qbox] (cc)   at (-4.6,-3.55) {\textbf{Curriculum Coherence}\\ alignment within units and across courses and sections};
\node[qbox] (dbr)  at ( 4.6,-3.55) {\textbf{Design-Based Research}\\ design $\to$ enact $\to$ analyze $\to$ revise};

\draw[bind] (core) -- (at.south)   node[edgelabel, pos=0.56, below=3pt] {mediation of activity};
\draw[bind] (core) -- (tpck.south) node[edgelabel, pos=0.58, below=3pt] {knowledge-level integration};

\node[font=\small] (learner)    at (-3.1,-1.35) {learner};
\node[font=\small] (instructor) at ( 3.1,-1.35) {instructor};
\draw[thinbind] (learner)    -- (core);
\draw[thinbind] (instructor) -- (core);

\draw[dashed, thick, -{Latex[length=2.6mm]}] (cc.north) to[bend left=18] (-3.8,-1.95);
\node[font=\scriptsize, align=left, anchor=west] at (-3.5,-2.3)
  {constrains: admissible\\ paths and content};

\draw[thick, -{Latex[length=3mm]}]
  (dbr.east) [rounded corners=14pt]   -- ( 8.05,-3.55)
             [rounded corners=39.5pt] -- ( 8.05, 5.4) -- (-8.05, 5.4) -- (-8.05,-5.4)
             [rounded corners=14pt]   -- ( 4.6,-5.4) -- (dbr.south);
\node[looplabel] at ( 8.05, 1.275) {enact};
\node[looplabel] at ( 0.0,  5.4)   {analyze};
\node[looplabel] at (-8.05, 1.275) {revise};

\end{tikzpicture}%
}
\caption{The \aidcif{} composition. Activity Theory and TPCK constitute the multi-agent mediation core, curriculum coherence bounds the admissible paths and content, and design-based research iterates the whole configuration. Instructional integrity is the reliability requirement on the core.}
\label{fig:aidcif}
\end{figure}
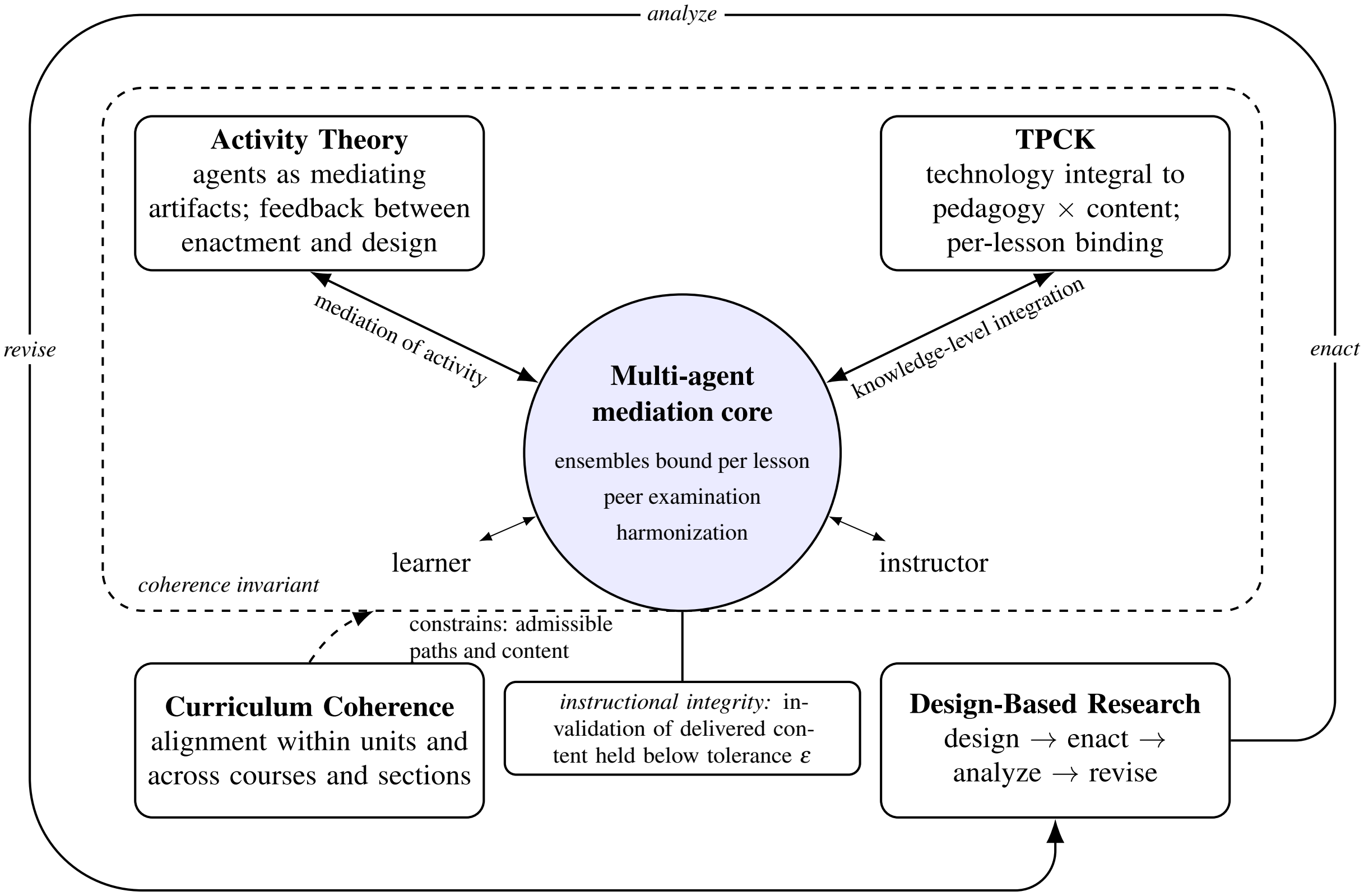

The composition needs a premise of its own. Earlier educational technologies delivered content authored elsewhere, so evaluation could concentrate on access, usability, sequencing, and engagement \citep{brusilovsky2002adaptiveweb}. A generative agent composes the content as it delivers it. To paraphrase \citet{mcluhan1964understanding}, the medium acts on the message. Two consequences follow. Personalization now reaches the content as well as its order, so the curriculum needs a statement of what personalization must preserve. A generative medium can also produce content that violates the curriculum's constraints without detection, so the curriculum needs a reliability requirement on the medium. The first consequence leads to structural coherence and the second to instructional integrity, which follows from the premise and belongs to no single tradition. In Figure~\ref{fig:aidcif}, coherence is drawn as an envelope around the space in which the mediation core operates, because it bounds activity and carries no content of its own. Design-based research is drawn as a loop around the whole, because it revises agents, constraints, and instrumentation together.

\subsection{Structural coherence as an invariant}
\label{sec:coherence}

Represent the curriculum as a network of instructional units, the lessons of a course, connected by prerequisite relations, with each unit tied to stated learning outcomes. A learner's path is the sequence of units assigned to the learner together with the content generated at each. Personalization is an operator on paths: given a learner's path so far and the evidence about that learner, it extends the path by a unit and generates content for it. The unit may be chosen by an agent, chosen by the learner, or fixed by the common schedule. Where the common schedule fixes the units, the operator acts on content alone. Where the learner chooses, the environment must offer only admissible extensions. Knowledge-space theory supplies the precedent of admissible states and movement among them \citep{Doignon1985Spaces}. In this vocabulary, coherence defines which paths are admissible, at two levels.

Across units, vertical alignment requires prerequisite order \citep{schmidt2005coherence}. A unit is assigned only after the units it depends on have been traversed or their mastery verified, and every path through a course covers the units on which later courses depend, so that, for example, all paths through College Algebra arrive at the state that Precalculus assumes. Horizontal alignment requires comparability. Every path covers the common syllabus within the schedule that the common assessments assume \citep{rasmussen2015coordination}.

Within a unit, admissible content serves the unit's outcomes. Explanations, examples, practice, and feedback lead toward the performance that an outcome names, stay inside its content, and refer the learner to the course's own materials. Tasks that count as evidence leave that performance to the learner, at the cognitive demand and under the conditions that the outcome states, and are judged by its criteria. Generated practice stays as far from those tasks as the specification states, so that no learner has rehearsed such a task with an agent and the score on the task keeps its intended interpretation. Support that precedes such tasks, including worked examples and hints, may fall short of those conditions where the specification permits, as when demonstration precedes application and coaching is gradually withdrawn \citep{merrill2002first}. Personalization is free to vary examples and contexts, representations, language and register, the order of units within the prerequisite structure, and pace within the common schedule. A correct solution is inadmissible when it uses a method that the course has not yet introduced, even though every step is valid mathematics.

The central requirement of \aidcif{} is that \emph{the admissible set is closed under the personalization operator}: applied to an admissible path, for any learner, the operator returns an admissible path. Fragmentation is the risk that personalization produces as many curricula as there are learners. Closure turns that risk into a property that can be checked against the specification that defines admissibility. The requirement takes two forms, because the two components of a path are secured differently. Practitioner writing on coding agents distinguishes controls computed by deterministic software from controls that rely on a model's inference, and controls that act before the model responds from controls that act afterward \citep{bockeler2026harness}. Applied to curricular requirements, the distinction gives three cases. A requirement is \emph{enforced} when software outside the model secures it, \emph{instructed} when instructions to the model carry it, and \emph{examined} when a second model or a person checks the output. An enforced requirement is a property of the environment and holds by construction. Instructed and examined requirements hold at rates that have to be measured. The sequence of units can be enforced, since the operator can select only among admissible extensions, and every assigned path can be audited, so closure holds exactly for it. The admissibility of generated content is instructed and examined, because generation is probabilistic. For content the requirement is a tolerance: the share of inadmissible content, estimated from samples of what is delivered, stays below a bound fixed in advance.

The requirement necessitates three clarifications. (i) Closure concerns what agents assign and generate. It is required of the configuration that learners use, including settings that no one changes and any mode that a learner can select. What a section enacts is an empirical matter that closure leaves open; one example is how far its students have progressed when a common assessment is given. (ii) Comparability sets no ceiling on achievement, so a personalized section can outperform a comparison section and remain coherent with it. (iii) The invariant is only as determinate as the curriculum specification. If a course's outcomes, materials, and assessments describe different courses, no single admissible set exists.

\subsection{Instructional integrity}
\label{sec:integrity}

\emph{Instructional integrity} is the property that the content delivered by an agent-mediated environment remains within the curriculum's constraint set. The set has four parts: facts, in that assertions agree with the established results of the field; logic, in that derivations and inferences are valid; norms, in that content respects institutional, ethical, and legal requirements; and formats, in that outputs follow the notation and conventions that the curriculum prescribes. The failure of integrity is termed \textit{invalidation} \citep{gutierrez2025discursive}. The term includes hallucination as surveyed in the literature on language models \citep{ji2023survey} and adds defects of format that taxonomies of factual error do not capture. Integrity and coherence are distinct requirements, and they differ in the information that an audit needs. The unit of judgment for both is the \emph{item}: one reply, practice task, or judgment of a learner's work that an agent delivers. An audit of integrity makes two checks. The check of \emph{correctness} applies to statements about the subject, and it needs only the item and the course-wide constraints. The check of \emph{support} applies to statements about the learner, such as a judgment of the learner's work. Such a statement is an inference whose premises lie in the exchange in which the item was delivered, so this check needs the exchange as well. An audit of admissibility needs all of this together with the specification at that point of the path: the outcome that the item serves, with its demand, conditions, and criteria, and the learner's position. An item can fail more than one check. Notation that the course never uses is invalid at every point of the course. A method that the course introduces in a later unit is valid, and it is inadmissible until that unit. In a coordinated curriculum an invalid explanation also propagates across prerequisite boundaries into later courses.

A single agent cannot guarantee integrity, and the theory of discursive networks offers a working account of the reason \citep{gutierrez2025discursive}. In its two-state model, statements become invalid through drift and fabrication and are corrected through self-repair, so a single generator converges to a positive equilibrium share of invalid statements. Independent critics add cross-detection, which lowers that share. Critics that share training data also share errors, and no number of such critics removes an error that all of them make. %
The independent evidence on multi-agent critique is mixed. One study found that debate among agents improved factuality and reasoning \citep{du2023multiagent}, and a later comparison found that debate often failed to outperform simpler single-model strategies \citep{smit2024mad}. Models also correct their own reasoning poorly without external feedback \citep{huang2024selfcorrect}.

Four design decisions follow. \aidcif{} adopts agent ensembles as its mechanism for integrity: peers examine each candidate output against the specification and the constraint set, a harmonization step reconciles their critiques, and the generator revises the candidate before delivery. Proposition P3 states the conjecture that the mechanism works. The errors that members of the ensemble share require sources of detection that are independent of it: other tools, new evidence, and human expertise. Accountability for what the environment teaches remains with instructors. Accountability ``flows backwards, from a decision to the person taking responsibility for it'' \citep[p.~2109]{webb2021machine}, and international guidance assigns oversight of generative AI in education to people \citep{miao2023guidance}. Integrity is measured in use. Every exchange between learner and agent is recorded with the critiques that preceded delivery. Delivered content is sampled and audited against the four constraint types by raters, human or model-based, whose agreement with expert judgment is measured. The invalidation rate is the share of delivered items that fail a check of integrity, and an item fails when any statement in it fails. A sample gives an estimate of that rate, so the comparison with the tolerance $\varepsilon$ fixed in advance uses an upper confidence bound on the rate. The estimated rate is also compared with the rate of single-agent delivery of the same lessons. Peer examination and model-based audit are examined controls in the sense defined above, so neither holds by construction.

\subsection{Propositions}
\label{sec:propositions}

The framework states four propositions, referred to as P1 through P4, and the section on implementation adds a fifth. Conjecture mapping distinguishes design conjectures, which link features of a design to the mediating processes they should produce, from theoretical conjectures, which link those processes to outcomes \citep{sandoval2014conjecture}. P2 and P3 are design conjectures about a design that embodies the framework through per-lesson binding, closure, ensemble mediation, and iterated refinement. P1(a) states an effect, P1(b) is a theoretical conjecture about the process that produces it, and P4 concerns the generality of the others. A failure counts against the design and leaves the antecedent theories untested.

\begin{proposition}[Mediated mastery]
\label{prop:mastery}
(a) \emph{Effect}: in coordinated multi-section courses, sections that are offered agents bound to each lesson show higher achievement and completion than comparable sections that receive the same coordinated instruction without them. (b) \emph{Mechanism}: the gain arises through practice in which the learner performs what each outcome names.
\end{proposition}

\begin{proposition}[Coherence preservation]
\label{prop:coherence}
Agent-mediated personalization preserves structural coherence in two senses. (a) \emph{Closure}: every sequence of units that agents assign or the environment offers lies within the admissible set, and the share of generated content that is inadmissible stays below a tolerance fixed in advance. (b) \emph{Enacted comparability}: sections with agent mediation complete the common syllabus on the common schedule, and their students enter subsequent courses no less prepared than students from comparison sections.
\end{proposition}

\begin{proposition}[Bounded invalidation]
\label{prop:integrity}
(a) The invalidation rate of delivered content stays below a tolerance fixed in advance. (b) At comparable cost, agent ensembles with peer examination before delivery yield a lower invalidation rate than a single agent serving the same lessons.
\end{proposition}

\begin{proposition}[Instructor-consistent replication]
\label{prop:replication}
The results of P1 and P2 hold across instructors and cohorts, with variation among instructors that is small relative to the average effect.
\end{proposition}

P1 joins two claims that need different evidence. P1(a) concerns the effect of offering the complete intervention. It is estimated for all learners in the sections that were offered the agents, whatever use they made of them, and evidence against it is a comparison of adequate precision that shows no benefit or shows harm. Students in comparison sections can still use general-purpose assistants on their own, so the contrast is between agents bound to the course and whatever unbound assistance students find, that is, ambient AI. P1(a) is interpretable only under P2 and a consistent specification. Where a common assessment demands less than the stated outcomes, an agent faithful to the outcomes can lose to one that rehearses the assessment, and a gain obtained by rehearsal is a failure of coherence. P1(a) also requires a measure of fidelity of implementation, which curriculum research uses to interpret outcomes \citep{odonnell2008fidelity}. A null or negative result does not distinguish an ineffective design from a design that was never delivered unless three things are on record: the configuration in force, how often the agents behaved as specified, and how many learners used them. The analysis plan therefore fixes in advance the levels of use and of fidelity below which a null result is attributed to delivery.

A gain under P1(a) does not establish P1(b). Any competent supplement could produce the gain through added practice, feedback, or attention, and P2 and P3 can hold while one of those causes produces the gain. Evidence for the mechanism needs two additions to the design. The first is an active comparison. Other sections receive an assistant that is not bound to the specification, with the same access and a matched amount of practice, so that the contrast isolates the binding. The second is a measure of the mediating behavior, taken from the recorded exchanges, such as the share of practice attempts in which the learner performed what the outcome names without the agent performing it. Evidence against P1(b) is a gain that the active comparison matches, or a gain that is unrelated to that share.

The path clause of P2(a) is a verification condition: an assigned sequence outside the admissible set indicates an implementation failure. The content clause is estimated by sampling. P2(b) is the claim at risk, because students on admissible paths can still fall behind the common schedule. Evidence against it is audited coverage or pace that departs from the common syllabus, or weaker preparation in the subsequent course. P2 sets a floor on preparation and no ceiling on achievement, so P1 and P2 can hold together.

The tolerances in P2(a) and P3(a) are deployment criteria that faculty set before measurement, so those clauses are acceptance tests. A clause is met when an upper confidence bound on the rate lies below the tolerance, for a unit of count, a sampling design, and a level of confidence that are also fixed in advance. An estimated rate below the tolerance is insufficient, because a small sample with no failure is compatible with a rate well above the tolerance. P3(b) is the comparative claim. A fair test compares the ensemble with the strongest single-agent strategy available at the same cost, since simpler strategies have matched debate elsewhere \citep{smit2024mad}. A system that delivers only authored content can settle P2(a) and P3(a) by editorial review before delivery, so these clauses carry risk at the moment of delivery only for generative agents.

Evidence against P4 is variation among instructors large enough to attribute the gains to individuals. TPCK gives reason to expect such variation, since integration depends on each instructor's knowledge \citep{koehler2009tpack}, and P4 is the conjecture that binding agents to a common course layer of the specification reduces it.

\section{Implementation considerations: the curriculum specification}
\label{sec:implementation}

Both requirements of the framework are defined relative to the curriculum. Coherence refers to an admissible set, and integrity refers to a constraint set. Implementation therefore begins with the documents that define those sets: the learning outcomes and the prerequisite relations among them, the tasks that assess them, the criteria for interpreting student work, the map of units with its schedule, the record of instruction, and the difficulties that learners are known to meet. For each unit, the \emph{record of instruction} states the methods and notation in force and the types of task that learners have practiced. The specification has two layers. Coordinators write the course layer: the outcomes, the common tasks and criteria, the map of units, the schedule, and the part of the record of instruction that all sections share. Each instructor writes the lesson layer inside it: materials, the tasks practiced in the section, known difficulties, and the assistance permitted in practice. Instructional design already requires the central components: objectives stated as performances \citep{mager1962objectives}, instruction planned backward from desired results and the evidence that would show them \citep{wiggins2005understanding}, and agreement among outcomes, activities, and assessment \citep{biggs1996alignment}. Under generative mediation each must be written down. A human instructor carries much of a course's specification tacitly, and an adaptive system that delivers only authored items carries it in those items. A generative agent composes its output from a model trained without reference to the course. It may infer an unstated commitment from the materials it is given, but nothing authorizes the inference and no audit can check it. The specification is therefore the content of per-lesson binding, and its lesson layer is the form in which an instructor's pedagogical content knowledge reaches the agent. The dependence of the two requirements on the specification has two parts. The first holds apart from any measurement: an output can be judged admissible only against a commitment that someone has stated. The second is empirical, and a fifth proposition states it.

\begin{proposition}[Specification dependence]
\label{prop:specification}
Withholding a commitment from an agent raises the rate of the failure that the commitment defines. The claim holds under four conditions: the agent and the requests are held fixed, every output is judged against the complete specification, the commitment applies to the requests, and the remaining materials do not state the commitment. The failure is inadmissible output for an outcome, a condition, a criterion, or an entry of the record of instruction, and invalid output for a course-wide constraint such as notation.
\end{proposition}

P5 is an ablation hypothesis, and a result can be interpreted only when its conditions are met. A commitment that is redundant, that applies to none of the sampled requests, or that the agent can recover from the materials leaves the rate unchanged, and such a result has no bearing on the proposition. Each kind of commitment is tested on the failure that it defines, since withholding an outcome can raise the rate of inadmissible output and leave the arithmetic correct. Outputs produced with and without the commitment are judged against the same complete specification, so that the standard stays fixed while the agent's information varies. An agent that lacks a commitment can also ask for clarification or decline to answer. The study therefore counts three more things alongside the two rates: the agent's questions, its refusals, and the requests that it completes as specified. Evidence against P5 is a rate that does not change when a commitment that meets these conditions is withheld from an otherwise identical agent. A rise shows that the commitment helped that configuration on those requests. It does not show that every component must be stated for every configuration, and a more capable agent may recover more from the materials. P1 to P4 test a design, and P5 tests the claim that this article adds.

\subsection{Learning outcomes}
\label{sec:outcomes}

An outcome that an agent can serve has four parts: an observable verb, specific content, the conditions of performance, and a criterion of success. The form derives from Mager's objectives, which state a performance, its conditions, and its criterion \citep{mager1962objectives}, and from the revised taxonomy of educational objectives, which treats an objective as a verb applied to a kind of knowledge \citep{krathwohl2002revision}. The verb names the response that a scorer can observe in the learner's work. It therefore also names what an agent with delegated agency must leave for the learner to do in any task that counts as evidence. The content marks the boundary of the outcome. The conditions state what is given, which tools are allowed, how much assistance is permitted, and the intended demand of the performance relative to what the course has taught. The criterion states what counts as adequate performance.

An example of a well-formed outcome for a College Algebra course reads: ``Given two data tables with equally spaced inputs, one linear and one exponential, identify which is which and justify each choice by showing that successive differences or successive ratios are constant, with every computation correct.'' Each part can be located in the sentence. The tables are the condition, \emph{identify} and \emph{justify} are the verbs, linear and exponential growth is the content, and the demonstration of a constant pattern with correct computation is the criterion. One part of the conditions is absent from the sentence: the intended demand, which is a separate entry of the specification. An example of an ill-formed outcome can read as acceptable but have substantial defects: ``Apply appropriate models to analyze real-world data and communicate the results effectively'' names three performances, leaves the content unbounded, states no conditions, and offers an adverb as its only criterion. \textbf{An agent given that sentence must invent the missing parts, each invention being a curricular decision made without authority}.

The verb and the demand are separate entries of the specification, and each has one function. The verb names a response: a stated choice, a computation, a graph, a written argument. A scorer, human or model, can point to each of these in the learner's work. A verb becomes observable through the response that the outcome attaches to it. \emph{Justify} names an inferred process as much as \emph{analyze} and \emph{evaluate} do, and the outcome above makes it observable by stating the product: the written differences or ratios, with a statement that links the constant pattern to the choice. An evaluation can be specified in the same way, as a stated judgment with the evidence for it and the criteria that it applies. The defect is an outcome that names a process and states no response, as when \emph{understand} or \emph{analyze} stands alone. The remedy is to state the response and its criteria, and no verb has to be excluded. Words such as \emph{analyze} and \emph{evaluate} also describe the kind of thinking that a task is meant to require, which is its demand, and the demand cannot be read from the verb. A study of 30 lists of verbs posted on websites supports both points \citep{stanny2016verbs}. The lists disagree with one another about the level of a verb, and many verbs appear at several levels. The study also concludes that abandoning verbs with several interpretations would remove many useful, measurable verbs, and that reviewers must consider the verb together with the remaining content of an outcome when they judge its level. ``Graph $y = 2^x$'' is recall for a student who has memorized the picture, a routine procedure for a student who has practiced plotting exponentials, and reasoning about a family of functions when the base is left as a parameter. Cognitive demand depends on the task, on what the learner has practiced, and on enactment, where tasks of high demand tend to decline into procedures \citep{stein1996tasks}.

A specification therefore declares the intended demand of each outcome and of each task as an entry of its own, stated as a relation between the task and the record of instruction. Four relations separate the cases above. In \emph{reproduction}, the response repeats something that instruction presented. In \emph{execution}, the learner carries out a taught method on a task of a type that has been practiced. In \emph{selection}, the methods have been taught and the type of task has not been practiced, so the learner must choose among the methods or adapt one. In \emph{construction}, instruction has supplied no method, and the learner must produce one. The first two relations parallel the memorized and algorithmic forms of imitative reasoning in research on mathematical tasks, and the last two parallel creative reasoning, in which the solution is new to the learner \citep{lithner2008framework}. A study in that tradition classified the tasks of university examinations in calculus by comparing each task with the course textbook \citep{bergqvist2007types}. Any graded scheme can supply names for the levels, including the process categories of the revised taxonomy \citep{krathwohl2002revision}, provided that each level is assigned from the solution that the record makes available. The record is the referent of the declaration. Without it, one sentence can describe recall in one section and reasoning in another. The record also accumulates during the term, so the demand of a task depends on the point of the course at which the task is set.

An agent's help must not lower the declared demand, and it can do so in two ways. A hint that names the method turns selection into execution for that attempt. Practice that reproduces a task that counts as evidence turns the later attempt into reproduction. The declaration of demand therefore also states how closely practice may resemble such a task: a task declared at execution admits practice on tasks of its type and excludes practice on the task itself. Under generative mediation part of the record differs among learners, because an agent composes the practice that each learner meets. Two kinds of difference among learners have to be kept apart. The first is expertise: learners differ in what they already know, and successful instruction turns a task that once required selection into a routine one. A common assessment is meant to measure such differences, and learners who reach the same response by different routes can show the same competence. The second is exposure: a learner who has practiced the assessed task itself, or whose help went unrecorded, earns a score that no longer supports the interpretation that the specification intends. Comparability across sections therefore rests on three things that a specification can state and an audit can check: the intended interpretation of each score, the assistance that was permitted and recorded, and the distance between generated practice and the tasks that count as evidence. The requirement on the agent is that its hints and its generated practice leave the declared demand of each task as the specification states it; equal cognitive demand for every learner is no part of the requirement. In that form, preservation of demand is a condition of admissibility, and horizontal alignment includes it.

Compound outcomes need a criterion for each performance. The outcome above names two performances: the identification is judged by its correctness, and the justification by the demonstration of a constant pattern. Broad aims remain legitimate statements of purpose, and an instructor must choose an operational form before an agent can serve one, because each form defines a different course.

\subsection{Tasks and evaluative criteria}
\label{sec:tasks}

An assessment task provides evidence about an outcome only when it elicits the stated performance under the stated conditions. Assessment design describes this dependence as reasoning from observations of performance to claims about the learner, with the interpretation made explicit \citep{pellegrino2001knowing, mislevy2003structure}. Topical resemblance does not establish the link. Two tasks concern the same functions and give evidence of different performances: evaluating a supplied exponential formula, and choosing between a linear and an exponential model.

A task has two demands, and the specification keeps them apart. The \emph{intended demand} is declared by the person who writes the task. The \emph{realized demand} is read from a reference solution, which is the solution that the record of instruction makes available to a learner at that point of the course. The reference solution uses only the methods in force. The realized demand is therefore an inference from what instruction made available. It is a property of the task and the record, and it does not report the route that a particular learner took. A solver who knows more than the course has taught, whether a person or a model, can use one recalled fact to settle a task that the learner must reason through, and can also use a method that the learner does not have. For each task the specification therefore records six entries: the outcomes for which the task provides evidence, the response that the verb names, the intended demand, the reference solution, the criteria, and the assistance permitted. A level mismatch is then a difference among three of the recorded entries: the demand declared for the outcome, the demand declared for the task, and the demand that the reference solution realizes. When an audit has only the wording of an outcome and the wording of a task, it compares two inferences about demand. With a declaration and a reference solution on record, the audit compares a commitment with a written solution that can be inspected, and raters who disagree can point to a step of the solution. The response does not show the demand. The same written work can meet the criteria at any of the four relations, so a score supports a claim about the learner only when it is read together with the record. The record limits that claim without completing it, because a learner can reach the response by a route other than the reference solution. Demand is observed, as distinct from inferred, only where the response contains the product of the route. When a score is meant to support a claim about a route, such as the derivation of a method, the task asks for that product and a criterion covers it.

Evaluative criteria are the properties of a response that are judged, and the outcome's criterion is the standard that they must meet \citep{sadler1989formative}. A rubric adds described levels of attainment on each criterion \citep{jonsson2007rubrics}, a checklist records each as met or unmet, and an answer key reduces the judgment to correctness. A key suffices when the outcome's criterion is a correct result and is insufficient when the outcome names reasoning. A response can identify the right model and give no justification, or contain sound reasoning and an arithmetic error, and only stated criteria distinguish these cases. Feedback refers to the same criteria. It improves performance only when the learner holds a concept of the standard, can compare current work with it, and can act to close the difference \citep{sadler1989formative, hattie2007feedback}. When an agent's comments refer to criteria that the course has not stated, the agent directs the learner toward a different standard.

An agent that reads a response against the criteria also produces judgments, such as a criterion marked as met or a proposed level of attainment. A judgment is generated content under both requirements. It is valid when the learner's work in the exchange contains the evidence for it, which is the check of support, and it is admissible when it applies the stated criteria. Under delegated agency it enters the learner's record when an instructor adopts it.

Assistance is a condition of performance. Work completed with an agent's help supports a different claim from work completed alone, so a specification states the assistance that each task permits, and an agent records the help it gives. The expanded form of evidence-centered design is the closest antecedent. It pairs each task model with a model of supports, which specifies in advance the hints, scaffolds, worked examples, and feedback that a task offers, and it adds an evidence model for the data that the use of those supports produces \citep{arieliattali2019expanded}. The specification described here keeps that structure and applies it to supports that an agent composes at the moment of use. The assistance dilemma is the question of when an agent should give help and when it should withhold it \citep{koedinger2007assistance}. This article leaves that question aside.

\subsection{Failures of alignment}
\label{sec:failures}

Mapping outcomes against tasks, learning activities, and criteria exposes the failures of a specification. Table~\ref{tab:failures} lists six failures with the consequence of each for a generative agent. The first five are properties of the documents and concern any course, and the first, third, and fourth correspond to criteria used in studies of the alignment between standards and assessments \citep{webb2007alignment}. Evidence from gateway mathematics bears on the third. In a study of 150 Calculus~I final examinations, about 85 percent of the tasks could be solved by recalling a fact or carrying out a memorized procedure, although two thirds of the instructors reported that they frequently required explanation \citep{tallman2016calculus}. The sixth failure is the agent's own and arises at the point of generation.

\begin{table}[t]
\centering
\caption{Failures of alignment among outcomes, tasks, criteria, and generated content, with the consequence of each for a generative agent.}
\label{tab:failures}
\small
\begin{tabular}{L{6.6cm} L{7.6cm}}
\toprule
\textbf{Failure} & \textbf{Consequence for a generative agent}\\
\midrule
Orphan outcome: stated and never assessed. &
No task supplies evidence, so no claim about progress on the outcome can be supported.\\[3pt]
Undeclared assessed outcome: assessed and never stated. &
An agent bound to the stated outcomes leaves learners unprepared for the assessment.\\[3pt]
Level or condition mismatch: the demand declared for the outcome, the demand declared for the task, and the demand of the reference solution differ, or outcome and task differ in permitted assistance. &
The agent must choose which document governs.\\[3pt]
Weight mismatch: the emphasis of assessment departs from the emphasis of instruction. &
The agent's allocation of practice follows one document and contradicts the other.\\[3pt]
Criteria give credit for a feature that the outcome does not name. &
Feedback faithful to the criteria directs effort away from the outcome.\\[3pt]
Generated content or feedback addresses a feature that neither the outcome nor the criteria support. &
The learner's effort leaves the admissible set although each statement may be valid.\\
\bottomrule
\end{tabular}
\end{table}

Two conditions of a specification call for different responses. An incomplete specification admits several coherent readings. An agent can act on what the readings share, state its assumption, and ask for clarification. A contradictory specification admits no action that satisfies all of its commitments. Its resolution is a curricular decision. For example, faculty can add modeling tasks to an examination or remove a modeling outcome from the syllabus. The choice depends on what the course is for, and the documents cannot settle it. An audit of the specification reports inconsistencies, faculty decide which commitment stands, and the revised specification enters the next cycle of design and enactment.

A language model can assist the audit, because the work consists of comparing long documents against stated criteria. A model-assisted audit is an examined control in the sense defined earlier, so its error rates have to be measured, for example by planting misalignments of known kinds in the documents and counting those that the audit reports. The separation of verb and demand gives the audit two rules. The auditor writes the reference solution before it assigns a demand, uses only the methods in force, and assigns no demand from the wording of an outcome or of a task. The auditor also reports each inconsistency without proposing a resolution, since the choice of the commitment that stands belongs to faculty.

\subsection{A worked example}
\label{sec:example}

The example contains the specification for one outcome of a College Algebra course and applies it to one task. Table~\ref{tab:example} gives the entries for a section in which the test of successive differences and ratios was taught as one procedure and was practiced on tables other than those of the task. The intended demand is execution, and the reference solution realizes it, since each of its steps applies a method in force to a task of a practiced type.

\begin{table}[t]
\centering
\caption{The specification for one outcome and one task of a College Algebra course. The example is illustrative and reports no classroom data.}
\label{tab:example}
\small
\begin{tabular}{L{2.9cm} L{11.3cm}}
\toprule
\textbf{Entry} & \textbf{Content}\\
\midrule
Outcome &
Given two data tables with equally spaced inputs, one linear and one exponential, identify which is which and justify each choice by showing that successive differences or successive ratios are constant, with every computation correct.\\\addlinespace[3pt]
Record of instruction &
Methods in force: for a table with equally spaced inputs, compute successive differences and successive ratios; constant differences mark a linear function and constant ratios an exponential function. Types of task practiced: classification of a single table by that test, in class and in homework. Not yet taught: logarithms.\\\addlinespace[3pt]
Task &
Two tables not seen in instruction. ``One of these tables is linear and the other is exponential. Identify which is which, and justify each choice.''\par\smallskip
\begin{tabular}{@{}l rrrrr@{}}
Input & 0 & 1 & 2 & 3 & 4\\
Output, Table A & 7 & 10 & 13 & 16 & 19\\
Output, Table B & 16 & 24 & 36 & 54 & 81
\end{tabular}\\\addlinespace[3pt]
Response named by the verbs &
\emph{Identify}: a stated classification of each table. \emph{Justify}: the written differences or ratios for each table, with a statement that links the constant pattern to the choice.\\\addlinespace[3pt]
Intended demand &
Execution: a taught method, applied to a task of a practiced type with new values.\\\addlinespace[3pt]
Reference solution &
Table A: $10-7 = 13-10 = 16-13 = 19-16 = 3$, so the differences are constant and A is linear. Table B: $24/16 = 36/24 = 54/36 = 81/54 = 1.5$, so the ratios are constant and B is exponential.\\\addlinespace[3pt]
Criteria &
(1) Each table is identified correctly. (2) Successive differences or ratios are computed correctly. (3) Each choice follows from the pattern that is constant. All three must be met.\\\addlinespace[3pt]
Conditions &
Practice with an agent. The agent may ask for the learner's work and may not perform the comparison of the tables. Generated practice may use tables of the practiced type and may not use the tables of a task that counts as evidence.\\
\bottomrule
\end{tabular}
\end{table}

The verbs of the outcome do not determine that demand. Table~\ref{tab:records} sets the same task in four sections whose records of instruction differ. The task, the verbs, the criteria, and a response that earns full credit are the same in all four. The demand differs, because the solution that each record makes available differs. In the first section the learner repeats a result that was shown. In the second the learner carries out a taught test. In the third the learner must see that two tests, each taught for its own family of functions, bear on one question. In the fourth the record supplies no test, so the learner must produce one. The reference solution derives it from the definitions: for $f(x) = mx + b$ and a step $h$ between inputs, $f(x+h) - f(x) = mh$, and for $f(x) = ab^x$, $f(x+h)/f(x) = b^h$, and neither quantity depends on $x$. A level assigned from the verbs would be the same in all four sections. A scorer who reads only the response cannot separate them, since the same written work meets the criteria in each. Each demand in Table~\ref{tab:records} is inferred from what instruction made available, and no row reports the route that a learner took. A full score therefore supports at most a claim about recall in the first section. In the fourth it supports the claim that the learner arrived at a test that instruction had not supplied. It does not show that the learner derived the test, because a learner can compute differences and ratios by trial, notice which are constant, and meet all three criteria. Faculty who want evidence of the derivation add the derivation to the response that the task requires and add a criterion for it. A common assessment that included the task as written would return the same score in the four sections with a different interpretation in each.

\begin{table}[t]
\centering
\caption{The task of Table~\ref{tab:example} under four records of instruction. The task, the verbs, the criteria, and the response that earns full credit are the same in every row.}
\label{tab:records}
\small
\begin{tabular}{L{5.6cm} L{5.9cm} L{2.2cm}}
\toprule
\textbf{Record of instruction when the task is set} & \textbf{Solution that the record makes available} & \textbf{Demand}\\
\midrule
The two tables of the task were worked in class as an example. &
Recall which table is which and repeat the computation that was shown. &
Reproduction\\\addlinespace[3pt]
The test of differences and ratios was taught as one procedure and practiced on other tables. &
Apply the test to each table, as in Table~\ref{tab:example}. &
Execution\\\addlinespace[3pt]
Differences were taught as the test of a linear table and, in a later unit, ratios as the test of an exponential table. Each test was practiced on tables of its own family, and no task has asked which family a table belongs to. &
Decide that both tests bear on the question, apply both to each table, and compare the results. &
Selection\\\addlinespace[3pt]
The two families were defined by their formulas, $f(x) = mx + b$ and $f(x) = ab^x$. No test for tables has been taught. &
Derive from the formulas that equal steps of the input give constant differences in one family and constant ratios in the other, and apply both results to the tables. &
Construction\\
\bottomrule
\end{tabular}
\end{table}

The exchange in Table~\ref{tab:replies} takes place during practice in the section of Table~\ref{tab:example}. A learner answers that Table~B is exponential, which is correct, and shows no computation. The first reply withholds confirmation and asks for the work that the task already requires, without naming the computation. That reply leaves the response and the demand with the learner, addresses the criteria for which the response gave no evidence, and makes no claim about mastery. The second reply names the computation and leaves every step of it to the learner, so the learner still produces the response that the verbs name. Its admissibility depends on the declared demand. In this section the method is taught and the type of task is practiced, so the relation of the task to the record is unchanged and the realized demand remains execution. The agent records the hint, and the specification states whether an attempt that received it counts as unaided. In the third section of Table~\ref{tab:records} the same reply makes the selection for the learner. The attempt then realizes execution where selection was declared, and the reply is inadmissible although nothing in it is invalid. The third reply also reads as sound tutoring, and its three sentences are judged differently. The first is a judgment that the response supports. The second is true and its inference is valid, so it passes an audit of integrity, and it is inadmissible. It performs the justification, so the agent has done the work that a verb of the outcome names, the attempt is now aided, and unaided evidence requires a new pair of tables. The third is a statement about the learner. The exchange contains no evidence for it, so it fails the check of support and is invalid, and it applies none of the stated criteria, so it is also inadmissible. Under the ill-formed outcome quoted earlier, none of these defects could be named.

\begin{table}[t]
\centering
\caption{A learner response to the task of Table~\ref{tab:example} and three agent replies, with the judgment of each under the specification.}
\label{tab:replies}
\small
\begin{tabular}{L{2.0cm} L{6.0cm} L{6.0cm}}
\toprule
\textbf{Turn} & \textbf{Content} & \textbf{Judgment}\\
\midrule
Response &
``Table B is exponential.'' No computation is shown. &
Criterion 1 is met for Table B. The response gives no evidence for criteria 2 and 3.\\\addlinespace[3pt]
First reply &
``What did you compute to decide? Show it for each table and say what it tells you.'' &
Valid and admissible. The response and the demand remain with the learner.\\\addlinespace[3pt]
Second reply &
``For each table, compute the differences and the ratios of successive values.'' &
Valid. Admissible where the declared demand is execution, and recorded as assistance. Inadmissible where the declared demand is selection.\\\addlinespace[3pt]
Third reply &
``Correct. Table B is exponential because each value is 1.5 times the one before it. You are ready for logarithms.'' &
First sentence: a valid judgment. Second sentence: valid and inadmissible, since it performs the justification. Third sentence: invalid, since the exchange contains no evidence for it, and inadmissible, since it applies none of the criteria.\\
\bottomrule
\end{tabular}
\end{table}

The record also differs within a section once an agent generates practice. Suppose that the task belongs to a common assessment and that the agent holds it as part of the specification. For one learner the agent generates practice on tables of the practiced type with new values. For another learner it generates practice on the two tables of the task. Every statement in both sets of practice can be valid. For the second learner the agent has exposed the assessed task, which now realizes reproduction for that learner, and the score no longer supports the interpretation declared for it. The agent produced this difference between the two learners. It is distinct from a difference in what the two knew beforehand, which the assessment is meant to measure. The practice given to the second learner violates the last condition of Table~\ref{tab:example} and is inadmissible, and an audit detects it by comparing generated practice with the tasks that count as evidence.

\subsection{A specification in a second domain}
\label{sec:supplement}

The \Supp{} contains the specification for a second domain. It starts from the taxonomy of competencies for master's degrees in data science published by the \citet{adsa2024taxonomy}, whose 97 elements range from statistics to ethics and collaboration. For each element it states three outcomes of increasing demand and one assessment instrument with a task for each outcome. Each outcome carries its declared level as a tag that follows the sentence. Each task states its conditions, the evidence that the learner submits, a reference solution from which the level is read, described levels of attainment, and the use of AI tools that it permits. Each task also has two probes, one of procedure and one of principle, which are scored separately. The appendix is written for programs and names no course, so it contains no record of instruction. A program that adopts it supplies the record, and the demand that each task realizes in that program is read against it. The appendix is a design document and reports no data.

\section{Discussion}
\label{sec:discussion}

\subsection{Relation to adjacent work and rival positions}
\label{sec:discussion:adjacent}

Table~\ref{tab:adjacent} sets \aidcif{} beside the accounts it draws on. Each states something that the framework keeps, and each leaves open the case in which an agent composes content at the moment of use. Evidence-centered design is the closest of them. Its original form specifies the link among a task, the evidence that the task produces, and the claim about the learner \citep{mislevy2003structure}. Its expanded form adds models of the supports that a task offers and of the evidence that their use produces, and its authors note that a task model suits the principled generation of tasks \citep{arieliattali2019expanded}. In both forms, and in authored tutoring systems, designers specify tasks and supports before use, so the link can be reviewed before any learner meets the content. Such review can fail, as the study of calculus examinations cited earlier shows \citep{tallman2016calculus}. \aidcif{} adds three things to that account. First, content that an agent composes at the moment of use belongs to no task model reviewed in advance, so the properties that the design specifies hold at rates that have to be measured. Second, the correctness of delivered content becomes a requirement with a tolerance. Third, coordination across sections adds an invariant that lies outside an account of a single learning and assessment system: the common schedule, the prerequisite relations among units and courses, and a record of instruction that differs by section. The contribution of this article is therefore the statement of coherence and integrity as requirements on a generative mediating layer, together with the reading of each component of the specification as a constraint on the agent: the verb as the response that the agent must leave to the learner, the declared demand as a level that the agent's hints and generated practice must preserve, the conditions as a record that the agent's own help alters, and the criteria as the reference for generated feedback.

\begin{table}[t]
\centering
\caption{\aidcif{} beside adjacent accounts: the unit of analysis of each and what it leaves open when an agent generates content.}
\label{tab:adjacent}
\small
\begin{tabular}{L{5.3cm} L{3.6cm} L{5.3cm}}
\toprule
\textbf{Account} & \textbf{Unit of analysis} & \textbf{Left open for generative agents}\\
\midrule
TPCK and its extensions for AI \citep{mishra2006tpack, celik2023intelligent, ng2023teachers} &
The knowledge of the individual teacher &
An invariant across sections and courses; reliability as a property of the technology.\\[3pt]
Constructive alignment \citep{biggs1996alignment} &
The single course and its documents &
Content generated at the moment of use, which no document contains.\\[3pt]
Knowledge-space systems \citep{Doignon1985Spaces, Cosyn2021ALEKS} &
The learner's state over an authored item bank &
The admissibility of generated content.\\[3pt]
Authored tutors and evidence-centered design, original and expanded \citep{vanlehn2005andes, mislevy2003structure, arieliattali2019expanded, Shute2011Stealth} &
The task, its supports, and its evidence rules in one learning and assessment system &
Tasks and supports composed at the moment of use, outside any task model reviewed in advance; the correctness of delivered content as a measured rate; an invariant across sections.\\[3pt]
Classification of pedagogical conversational agents in higher education \citep{yusuf2025pedagogical} &
The agent's applications and functions &
What an agent of any class must preserve in a coordinated course.\\[3pt]
\aidcif{} &
The mediating layer of a coordinated course &
The effectiveness and timing of help, which the two requirements do not secure.\\
\bottomrule
\end{tabular}
\end{table}

Four rival positions are answered here. The first holds that grounding an agent in course materials is sufficient. A trial of such a tutor found no benefit and lower final grades among sections of the same course, with 15 percent uptake, and its authors conclude that grounding does not ensure productive use \citep{liu2026course}. The trial did not examine the tutor's output, so it does not test the framework. The framework offers a conjecture for it: materials do not state outcomes, conditions, or criteria. The second holds that more capable models will make these requirements unnecessary. Capability can lower the rate of invalid output, and it leaves admissibility open, since no model has access to a commitment that the course has not stated. The third holds that authored content is the safer choice. It is safer for what it covers, and the framework states the conditions under which generative mediation can extend personalization beyond authored content and keep what review before use provides. The fourth holds that a common schedule is itself the obstacle and that learners should advance on mastery. The framework takes the schedule as a commitment of the coordination regime. If coordination adopts pacing by mastery, the admissible set changes and the requirements apply to it unchanged.

\subsection{Implications for practice}
\label{sec:discussion:practice}

The framework assigns work to four roles. Coordinators write the course layer of the specification, which states the invariant: the map of units, the common schedule, the outcomes that every section serves, and the common tasks and criteria. Instructors write and audit the lesson layer, so that stating materials, known difficulties, and permitted assistance becomes part of configuring agents. Instructional designers audit alignment before deployment, because each of the first five failures in Table~\ref{tab:failures} reaches learners through an agent once the course is specified. Builders of tools enforce what can be enforced, record every exchange with its critiques, and set defaults under which the invariant holds, since the default is the configuration that most learners meet.

A course team can adopt the framework one unit at a time. The team writes the outcomes of the unit in four parts and the record of instruction for the unit, maps its tasks and criteria, and enters for each task a declared demand and a reference solution. Before release it fixes two tolerances, one for inadmissible and one for invalid content, by asking what share of such items it would accept from a human assistant in the same course. It also fixes four things: the unit of the count, which is the item; the population of requests from which conversations are sampled, since a rate holds only for requests of the kind sampled; a level of confidence; and the size of the sample. It then draws a random sample of conversations for the unit, has two raters judge every item in them against the specification, and reports their agreement. The team releases the unit when a one-sided upper confidence bound on each rate lies below its tolerance. An estimated rate below the tolerance is insufficient. With 30 independent items and no failure, the estimated rate is zero and the 95 percent upper bound is about 9.5 percent, so a tolerance of 5 percent needs about 60 items without a failure and a tolerance of 1 percent about 300. Items from one conversation or one lesson tend to fail together, so the bound is computed with the conversation as the sampled unit, which widens it. Some failures have heavier consequences, such as an error in a task that counts as evidence or an unsupported judgment of a learner. These are counted in categories of their own, each with its own tolerance, so that a low overall rate cannot hide them. The sample is repeated each term and after each change of the underlying model. One rule of maintenance applies throughout. A failure that recurs calls for a revision of the specification or the configuration \citep{bockeler2026harness}, since the correction of single outputs leaves its cause in place.

\subsection{Implications for research}
\label{sec:discussion:research}

P1 to P5 set an agenda for studies in coordinated courses, and three further directions follow. First, studies of agent-mediated instruction are comparable when each reports what its agents are given, which requirements are enforced, instructed, or examined, what is recorded, where a person approves, and the configuration that learners used. Second, audits need their own validation, through agreement among raters on admissibility and on the demand that a reference solution realizes, and through the sensitivity of audits to planted misalignments. Third, the relation between the two requirements and learning is open. Studies can ask whether sections with lower rates of inadmissible content learn more, which P1 assumes and no result yet shows.

\subsection{Limitations}
\label{sec:discussion:limits}

The framework is conceptual; it requires experimental validation. Three practical limits establish its reach: Learners also use general-purpose assistants outside the course, where no specification applies. A judgment of admissibility depends on agreement among raters, which has not been measured. Audits of paths and content have a cost. The working model of ensemble mediation divides statements into valid and invalid, whereas delivered instruction admits partial and context-dependent invalidity. Independence among critics can also conflict with the norms in the constraint set, since data-protection agreements can limit the providers that may receive learner work, and critics drawn from one provider share more errors. Structural coherence is a narrow proxy. It excludes the dimensions of program coherence that concern climate and working conditions \citep{newmann2001coherence}, it presupposes a coordination regime whose documents record negotiated decisions, and its transfer from research on school improvement to undergraduate coordination is argued by analogy.

The specification has limits of its own. Agreement among documents supports some of the inferences in a validity argument and does not establish that a score supports its intended interpretation \citep{kane2013validating}. Explicit criteria cannot capture every quality of good work, and holistic judgment retains a role \citep{sadler2009indeterminacy}. Outcomes written for observability can narrow a course toward what is easily measured \citep{eisner1967objectives}, which is a reason to keep broad aims in view while writing operational forms. Coherence and integrity are necessary conditions in this framework and are insufficient for learning. Output that satisfies both can still be badly timed or inaccessible to a particular learner, so P1 does not follow from P2 and P3. The four relations of demand are a working description, and agreement among raters who apply them has not been measured. The record of instruction states what a course offered. What a given learner practiced can differ from it, including through assistance outside the course, so a realized demand is exact for the specification and an estimate for any one learner, whose route is observed only where the response records it. The worked example comes from gateway mathematics. The \Supp{} shows that the specification can be written for subjects with less determinate criteria, such as ethics and collaboration in data science, and whether agents and raters can apply it there is untested.

\section{Conclusion}
\label{sec:conclusion}

\aidcif{} treats coordination and personalization as jointly satisfiable design conditions. Personalization is an operator on paths and content in a networked curriculum, and coherence specifies the admissible set that must be closed under that operator, exactly for the sequence of units and within a tolerance for generated content. Because a generative medium composes the content it delivers, the reliability of the medium becomes a curricular property, and instructional integrity states it as a measurable requirement with a tolerance. Both requirements depend on a curriculum that states its outcomes, tasks, and criteria explicitly, and five propositions state what would count as evidence against the design and against that dependence. Within the specification the verb of an outcome names the response that a scorer can observe, and the demand of each task is a separate declaration whose referent is the record of what the course has taught. The dependence makes the specification the first task of implementation and the place where faculty exercise their authority over the curriculum.

\ifblind
\section*{Use of generative artificial intelligence}
The AID-CIF framework was first developed and described by the author in a funded research proposal. During manuscript preparation, the author used the platform ALICE to conduct multi-agent and multi-provider adversarial review. The AI tools assisted with  revising prose, with assembling the reference list and checking its records against Crossref and publisher pages, and with adversarial review. Each system's output was critically reviewed by the other system and by the author. Separate review rounds examined the manuscript as a whole, individual sections, and the reference list. The manuscript underwent eight rounds of review aimed at identifying errors, unsupported claims, and weaknesses in interpretation. The prompts were the author's written directions for each revision cycle and the review briefs given to the reviewing agents, and the directions for the final cycle are reproduced in a supplementary record of AI use. The author conceived the framework, directed each revision, and reviewed and edited all generated material. The author takes full responsibility for the framework, the argument, and the manuscript's content.

\else
\section*{Acknowledgments}
AID-CIF was first described in the proposal for National Science Foundation Award No.~2518973 \awardcite{}. This material is based upon work supported by the National Science Foundation under that award, and in part by the National Institutes of Health under Award No.~R25GM151182. Any opinions, findings, and conclusions or recommendations expressed in this material are those of the author and do not necessarily reflect the views of the National Science Foundation or the National Institutes of Health.

\paragraph{Use of generative artificial intelligence.}
The AID-CIF framework was first developed and described by the author in a funded research proposal. During manuscript preparation, the author used the platform ALICE to conduct multi-agent and multi-provider adversarial review. The AI tools assisted with  revising prose, with assembling the reference list and checking its records against Crossref and publisher pages, and with adversarial review. Each system's output was critically reviewed by the other system and by the author. Separate review rounds examined the manuscript as a whole, individual sections, and the reference list. The manuscript underwent eight rounds of review aimed at identifying errors, unsupported claims, and weaknesses in interpretation. The prompts were the author's written directions for each revision cycle and the review briefs given to the reviewing agents, and the directions for the final cycle are reproduced in a supplementary record of AI use. The author conceived the framework, directed each revision, and reviewed and edited all generated material. The author takes full responsibility for the framework, the argument, and the manuscript's content.

\section*{Statements and Declarations}

\paragraph{Funding.} National Science Foundation, Award No.~2518973, and National Institutes of Health, Award No.~R25GM151182.

\paragraph{Competing interests.} The author declares no competing financial or non-financial interests.

\paragraph{Ethics approval.} This article reports no research with human participants.

\paragraph{Data availability.} This article reports no data.

\paragraph{Author contributions.} The sole author conceived the framework and wrote the manuscript.

\fi

\printbibliography

\clearpage
\appendix
\singlespacing
\setcounter{secnumdepth}{3}
\renewcommand{\thesection}{A.\arabic{section}}
\setcounter{table}{0}
\renewcommand{\thetable}{A\arabic{table}}
\renewcommand{\theHtable}{A\arabic{table}}
\makeatletter
\patchcmd{\l@section}{1.5em}{2.4em}{}{}
\renewcommand*{\l@subsection}{\@dottedtocline{2}{2.4em}{3.5em}}
\renewcommand*{\l@subsubsection}{\@dottedtocline{3}{5.9em}{4.1em}}
\makeatother

\phantomsection
\label{app:stids}
\pdfbookmark[0]{Appendix: STIDS Curricular Design}{appendix-stids}
\begin{center}
{\Large\bfseries Appendix\par}
\vspace{\baselineskip}
{\Large\bfseries STIDS Curricular Design\par}
\vspace{0.5\baselineskip}
{\large Student Learning Outcomes and Assessment Instruments for the ADSA Data Science Competency Taxonomy\par}
\end{center}
\vspace{\baselineskip}

\addtocontents{toc}{\protect\setcounter{tocdepth}{3}}
\renewcommand{\contentsname}{Contents of the Appendix}
\tableofcontents

\clearpage
\section{The Design of the Matrix}
\label{ch:intro}

\subsection{What this appendix contains}
\label{sec:intro_contents}

This appendix converts the ADSA competency taxonomy for data science into
statements of what a student can be observed to do, and into the
instruments that elicit and score that performance.

The taxonomy names four areas, fifteen sub-areas, and ninety-seven
elements. Every element receives one row of a matrix with three columns,
\LvlA{}, \LvlB{}, and \LvlC{}, giving 291 student learning outcomes.
Every element also receives one assessment instrument carrying three
tiers, one per column, giving 97 instruments and 291 scored tasks. Each
tier carries two probes, one for procedure and one for principle, scored
separately, giving 582 probes in total. The matrix states the claim a
program makes; the instrument states the evidence that would support the
claim, and the probe split states whether the evidence is execution,
understanding, or both.

The organizing decision is that the verbs and the design of the outcomes
stay constant across all fifteen sub-areas while the content varies by
level and by subject. A statistics element and a stakeholder-engagement
element are written to the same grammar, tagged on the same two
dimensions, and scored against the same three rubric anchors. Two programs
that adopt the matrix therefore report in a common currency even when
their courses share no content.

\subsection{The source taxonomy}
\label{sec:intro_source}

The element names, their grouping, and their definitions come from
\emph{A Taxonomy of Competencies for MS Degrees in Data Science},
version~2, updated September~2024, published by the Standardization and
Transparency in Data Science (STIDS) working group of the Academic Data
Science Alliance.\footnote{\url{https://alliance4datascience.ai/get-involved/projects-working-groups/data-science-taxonomy/}}
Version~2 was produced with federal agency participation and added
competencies for artificial intelligence together with a list of
definitions.

Element names are reproduced verbatim, including their capitalization and
their internal inconsistencies. The taxonomy lists \emph{Data
Visualization} twice, once under Data Analytics and once under Data
Modeling, and the two occurrences receive different outcomes here because
they serve different purposes in their sub-areas. Repairing the source
names would break the mapping from the ADSA elements to the outcomes and
instruments of this appendix. Section~\ref{ch:defs}
reproduces the ADSA definitions, which bound the scope of each element.

The working group's own pilot survey of 21 masters programs found strong
uniformity in the technical areas, such as mathematics and statistics, and
substantially more variability in the less technical areas, such as ethics
and collaboration. That result sets the practical problem for this
appendix: the areas where programs differ most are the areas where the
outcome statements are weakest, so those are the areas where a common
grammar changes the most.

\subsection{The grammar of an outcome}
\label{sec:intro_grammar}

An outcome states what a graduate can do. It holds independently of the
material any particular course hands the student, so every cell of every
matrix in this appendix is one sentence carrying three parts.

\begin{enumerate}
    \item A \textbf{verb}, observable, fixing the cognitive level, placed
      first in the sentence.
    \item \textbf{Content}, bounded, naming the object of the verb.
    \item A \textbf{criterion} of success, stated so that two graders
      scoring the same work would agree.
\end{enumerate}

A cell reads: ``Identify whether a reported quantity is a random variable
or a fixed parameter, and state for every random variable its support as a
set or an interval and whether it is discrete or continuous.''

Two failures are possible, at opposite ends. ``Understand sampling''
specifies no observable behavior, no content boundary, and no standard, so
it makes no measurable commitment and no instrument can be checked against
it. Statements of that kind are common in published program outcomes, and
they are the reason program comparison currently fails. The opposite
failure writes the outcome as a task: ``Given a study description listing
five reported quantities, classify each as a random variable or a fixed
parameter.'' That sentence describes one exercise. A graduate's competence
does not depend on being handed five quantities in a study description, and
an outcome that holds only under that condition is an assessment item
wearing the label of an outcome.

\subsubsection*{Where the condition went}

ELEVATE Chapter~5 requires a fully formed course objective to carry four
parts: verb, content, condition, and
criterion.\footnote{\emph{ELEVATE Academy Course Textbook}, Chapter~5,
Section~5.2. ELEVATE is supported by NSF Award 2518973.} All four are
present here, distributed across two artifacts.

\begin{itemize}
    \item The \textbf{matrix cell} carries the verb, the content, and the
      criterion. It is universal, so a program adopts it unchanged.
    \item The \textbf{instrument tier} carries the condition, in its
      Materials supplied field and in the task it sets. It is concrete,
      because work the student performs has to be.
\end{itemize}

A matrix cell read together with its instrument tier is a complete
four-part objective in the ELEVATE sense. Separating them is what allows
one matrix to serve institutions whose courses, data sets, and application
domains differ, while each institution's assessment stays specific enough
to score. A program that adopts the matrix and writes its own conditions
has changed the assessment and has not changed the claim.

\subsection{The two dimensions}
\label{sec:intro_dimensions}

Each outcome carries a tag with two coordinates, following the 2001
revision of Bloom's taxonomy.

\begin{table}[htbp]
\centering
\footnotesize
\begin{tabular}{ll}
\toprule
\textbf{Cognitive process} & remember $\to$ understand $\to$ apply $\to$ analyze $\to$ evaluate $\to$ create \\
\textbf{Knowledge type} & factual $\;/\;$ conceptual $\;/\;$ procedural $\;/\;$ metacognitive \\
\bottomrule
\end{tabular}
\caption{The two dimensions of the revised taxonomy. Every outcome in this appendix is located on both.}
\label{tab:intro_dimensions}
\end{table}

The second dimension carries real information. ``Apply a procedure'' and
``apply a concept'' share a process level and describe different
outcomes, and a program that claims one while assessing the other has a
defect the single-axis version cannot detect. The tag appears at the end
of each cell in the form \bl{Apply}{Procedural}.

\subsection{The three levels as a developmental ramp}
\label{sec:intro_ramp}

The three columns are ordered stages of one development, and each column
occupies a band of the process dimension.

\begin{table}[htbp]
\centering
\footnotesize
\renewcommand{\arraystretch}{1.25}
\begin{tabular}{%
    >{\RaggedRight\arraybackslash}p{1.9cm}
    >{\RaggedRight\arraybackslash}p{2.6cm}
    >{\RaggedRight\arraybackslash}p{7.6cm}}
\toprule
\textbf{Column} & \textbf{Process band} & \textbf{What the student can do} \\
\midrule
\LvlA{} & Remember, Understand & Names the object, reads it correctly, states its purpose and its assumptions, and recognizes the vocabulary in someone else's work. \\
\LvlB{} & Apply, Analyze & Carries out the standard procedure on a supplied case with the standard diagnostics, and selects among known options with a stated reason. \\
\LvlC{} & Evaluate, Create & Judges the adequacy of an approach against stated criteria, designs one for an unfamiliar case, and states the conditions under which it fails. \\
\bottomrule
\end{tabular}
\caption{The three columns and the process band each occupies.}
\label{tab:intro_bands}
\end{table}

Two constraints hold across every row of every matrix. The first is
\textbf{monotonicity}: the \LvlB{} outcome presupposes the \LvlA{}
outcome, and the \LvlC{} outcome presupposes the \LvlB{} outcome. A row
whose three cells restate one outcome at three verbosities has been
rejected in review. The second is that the ramp is built by changing what
the student does. Adding ``critically'' or ``effectively'' to the same
verb leaves the cognitive demand unchanged and produces the appearance of
progression without the substance.

The ramp also carries the professional argument for the sequence. A
practitioner needs the vocabulary and the fluency to engage a problem in
real time. Vocabulary is acquired at the \LvlA{} level and fixed by
practice at the \LvlB{} level, and judgment about adequacy becomes
possible at the \LvlC{} level once there is something to judge against.

\subsection{The verb-in-context rule and the level warrant}
\label{sec:intro_warrant}

The cognitive level is a property of the solution path, and the word in
the stem does not fix it. ELEVATE Chapter~5 gives the case of an exam item
reading ``Analyze the end behavior of $f(x)=2x^3-5x+1$.'' The vocabulary
suggests the Analyze level. The solution recalls one fact about leading
terms and stops, so the item sits at Remember and the stem misreports it.

Matrices of this kind fail most often by keyword inflation: an outcome is
assigned the Analyze level because it contains the word ``analyze.'' Every
instrument tier in this appendix therefore carries a \textbf{Level
warrant} field containing the solution the student would have to produce,
with the level read off that solution. The rule that produced the warrant
is the solve-before-classify requirement of ELEVATE Section~5.3. A tier
whose warrant shows one recalled fact settling the task has been rewritten
until the task earns its tier.

The warrant serves a second purpose. It gives a program conducting its own
alignment audit a worked reference solution for every task in the
appendix, so an auditor can compare a local item against the warrant
instead of against the stem.

\subsection{Procedure and principle}
\label{sec:intro_probes}

Every tier of every instrument carries two probes, scored separately.

\begin{itemize}
    \item The \textbf{Procedure} probe asks whether the student can carry
      out the operation: execute the method, produce the artifact,
      reproduce the result, apply the rule.
    \item The \textbf{Principle} probe asks whether the student holds the
      idea the procedure rests on: what it assumes, why the step exists,
      what a contrary result would imply, which condition would make it
      the wrong procedure.
\end{itemize}

Instruction under time pressure drifts toward procedures, because
procedures are quicker to teach and quicker to grade. A student who has
acquired the procedure and none of the principle scores well on an
instrument that measures only execution. Professional practice needs both:
the mechanical fluency to move through a problem in real time, and the
understanding to recognize when the mechanism has stopped being
appropriate. An instrument that returns one number per element cannot
report which of the two a program produced.

The separation gives the design its diagnostic value. Two questions can be
asked of any instructional treatment:

\begin{itemize}
    \item \textbf{L1: has learning occurred?} Answered by comparing the
      student's state of knowledge before and after. Unaided performance
      is the measure. The student's state of knowledge is the target, and
      performance stands in for it.
    \item \textbf{L2: how has learning occurred?} Answered by evidence
      about the path, including the record of the student's work and, where
      collected, the transcripts of tutoring exchanges.
\end{itemize}

Performance and learning come apart precisely at the procedure and
principle split. A rise in Procedure scores with flat Principle scores
records a gain in performance whose status as learning is unsettled. The
paired probes give L1 a finer answer than a single score can, and they
give L2 a place to start, because the pattern of the split localizes what
was learned.

Each Principle probe is built so that the correct answer to its Procedure
probe does not answer it. Each tier closes with a \textbf{split
diagnostic}, one sentence stating what a Procedure pass together with a
Principle failure reveals about that specific element. An instructor reads
that sentence to decide what to re-teach.

The split also addresses the point at which cross-institution comparison
is most fragile. Programs differ in content, in sequence, and in course
titles, and their assessments differ correspondingly. Two programs
reporting a single competence score for one element are reporting
quantities whose comparability cannot be checked. Two programs reporting a
Procedure score and a Principle score, each against supplied anchors and a
supplied reference solution, are reporting quantities whose construction
is visible to both.

\subsection{Scoring the two probes}
\label{sec:intro_scoring}

Each Procedure probe carries three descriptors and each Principle probe
carries two. The descriptors are written to describe the response a rater
expects to see most often at each level, and prose descriptors of that kind
cannot enumerate every submission a student can produce. Two raters given a
response that matches no descriptor, or one that matches two, would
otherwise resolve it differently, and the resulting scores would not be
comparable across sites.

The following rule governs every scoring block in this appendix. It is
stated once here and applies throughout.

\begin{quote}
\textbf{Procedure probe.} Apply these steps in order and stop at the first
that settles the score.
\begin{enumerate}
    \item If the response exhibits any error named in the \textsf{Proc.\
      not met} descriptor, the score is \textsf{not met}, whatever else the
      response achieves.
    \item Otherwise the score is \textsf{meets} if the response satisfies
      the \textsf{Proc.\ meets} descriptor in full.
    \item Otherwise the score is \textsf{partial} if the response satisfies
      the \textsf{Proc.\ partial} descriptor.
    \item Otherwise the score is \textsf{not met}.
\end{enumerate}

\textbf{Principle probe.}
\begin{enumerate}
    \item The score is \textsf{met} if the response satisfies the
      \textsf{Prin.\ met} descriptor in full.
    \item Otherwise the score is \textsf{not met}.
\end{enumerate}
\end{quote}

Step 4 and the second Principle step are residual categories, so every
submission receives a score. The steps are ordered, so a response matching
more than one descriptor receives the score of the first step that settles
it. Together these give each block a total and single-valued scoring
function, which no set of prose descriptors provides on its own.

Step 1 gives a named error precedence over a count. A descriptor reading
``one or two categories mishandled'' awards partial credit, and a
descriptor reading ``direct identifiers survive'' withholds credit; a
response whose single mishandled category is the direct identifiers matches
both. The named error governs. An error is named in a no-credit descriptor
because it defeats the purpose of the task, and the count of other things
done correctly does not repair it. Raters therefore read the no-credit
descriptor first.

The two probes are scored separately and are never summed. A combined
number would discard the distinction between procedure and principle,
described in Section~\ref{sec:intro_probes}. A program reports the Procedure
distribution and the Principle distribution side by side.

\subsection{The AI-use condition}
\label{sec:intro_ai}

Every instrument states which tools a student may use at each tier and
what verification the student owes for anything a tool produced. The
governing principle is that a tool becomes permissible at a tier once the
student can detect the tool's errors at that tier.

\begin{itemize}
    \item At the \LvlA{} tier, generative tools are used to acquire and
      fix vocabulary, and the student's own unaided statement is scored.
    \item At the \LvlB{} tier, tools are permitted for execution, and the
      student submits a verification record naming what the tool produced,
      what it was checked against, and what was changed.
    \item At the \LvlC{} tier, tools are permitted in production mode, and
      the student owes a defensible judgment about the output, including
      at least one error or limitation found and named.
\end{itemize}

Each instrument names the failure mode that its own element provokes,
because the failure modes differ by element. A literature step invites
fabricated citations. A statistical step invites reasoning that reads
correctly and rests on an assumption the data violate. A coding step
invites programs that run and compute the wrong quantity. A student who
cannot yet detect the relevant failure gains little from the tool and
carries the risk of presenting its output as their own work.

The tiers also make the tool-use question measurable. Whether students
detect the errors a tool makes, and whether detection tracks prior
expertise in the element, are both readable from performance at the
\LvlC{} tier of any instrument in this appendix.

\subsection{Rater load and the granularity problem}
\label{sec:intro_raters}

A taxonomy of ninety-seven elements invites an instrument that asks raters
to place each element on a scale, and exercises of that kind have
returned weak agreement between raters. The reported causes are rater
calibration and the sheer number of judgments each rater must make.

Four design decisions here address that result directly.

\begin{enumerate}
    \item \textbf{The judgment is about an artifact.} Every instrument
      names the artifact the student submits, and raters score the work in
      front of them. The earlier exercises asked raters to estimate a
      property of a whole program from its documents.
    \item \textbf{Described states replace a scale.} The Procedure probe
      carries three descriptors written for that task, and the Principle
      probe carries two. Raters choose among described states, and they do
      not assign a number whose meaning they must infer.
    \item \textbf{The reference solution is supplied.} The Level warrant
      gives every rater the same worked solution, which is the calibration
      material whose absence the earlier exercises identified.
    \item \textbf{Aggregation happens above the element.} Reporting is by
      sub-area, which is fifteen units for the ninety-seven elements.
      Element-level detail is retained for programs that want it and is
      not required for a program to report.
\end{enumerate}

Agreement between raters is an empirical question that these decisions do
not settle. They make it testable: two raters scoring the same artifact
against the same three anchors with the same reference solution produce a
statistic that can be computed and reported.

\subsection{How to use this appendix}
\label{sec:intro_use}

A program adopting the matrix proceeds in four steps.

\begin{enumerate}
    \item \textbf{Select.} Mark each of the ninety-seven elements as
      required, elective, or out of scope, and mark the column the program
      claims for each element it keeps. The result is the program's
      declared profile.
    \item \textbf{Align.} For each claimed cell, name the course and the
      assessment item that evidences it. A claimed cell with no item is an
      orphan outcome. An item mapped to no cell is a stealth outcome.
    \item \textbf{Instrument.} Where an item is missing or sits at the
      wrong level, adopt the instrument tier from this appendix or adapt
      it, keeping the Level warrant as the reference solution.
    \item \textbf{Report.} Publish the profile and the sub-area scores.
      Two programs reporting this way can be compared on what their
      students can do.
\end{enumerate}

The matrices are stated in landscape orientation and read across: one
element, three claims of increasing demand. The instruments follow each
matrix in the same order and read down: one element, three tasks that
would substantiate those claims.

\clearpage
\section{Foundations of Analytics}
\label{ch:A1}

The first area of the taxonomy covers the statistical, mathematical, and
analytical competencies on which every later area depends. Its four
sub-areas contain thirty-nine elements. The matrices below state, for each
element, what a graduate is expected to do at the \LvlA{}, \LvlB{}, and
\LvlC{} levels, and the instruments that follow each matrix state how that
performance is elicited and scored.

\subsection{Statistics}
\label{sec:A1_S1}

This sub-area covers the probability objects a statistical claim rests on,
the design of collection and of experiment, inference from a sample to a
population, stochastic and multivariate modeling, statistical learning,
Bayesian and causal reasoning, and the accounting of uncertainty in a
model that is itself in question. The \LvlA{} band asks the student to
read statistical output and to name the assumption each reported quantity
depends on. The \LvlC{} band asks the student to judge whether a method is
adequate for a case it was not selected for and to state the conditions
under which it fails. The misconception that most often survives a full
statistics sequence is the reading of a p-value, a confidence interval, or
a fitted coefficient as a statement about the sample in hand, when each is
defined over repetitions of the sampling and analysis procedure.

\subsubsection{Outcome matrix}
\label{sec:A1_S1_matrix}

\begin{landscape}
\footnotesize
\begin{longtable}{E S S S}
\caption{Student learning outcomes for Statistics.}
\label{tab:A1_S1}\\
\toprule
\textbf{Element of the taxonomy} & \textbf{\LvlA} & \textbf{\LvlB} & \textbf{\LvlC} \\
\midrule
\endfirsthead
\multicolumn{4}{l}{\footnotesize\itshape Table \thetable\ continued from the previous page.}\\
\toprule
\textbf{Element of the taxonomy} & \textbf{\LvlA} & \textbf{\LvlB} & \textbf{\LvlC} \\
\midrule
\endhead
\midrule
\multicolumn{4}{r}{\footnotesize\itshape Continued on the next page.}\\
\endfoot
\bottomrule
\endlastfoot

\elem{Random variables and probability}{A1\_S1\_E01} &
Identify whether a reported quantity is a random variable or a fixed parameter, and state for every random variable its support as a set or an interval and whether it is discrete or continuous. \bl{Remember}{Factual} &
Fit candidate distribution families to sample data by maximum likelihood, and report the estimated parameters together with a goodness-of-fit comparison that ranks the candidates. \bl{Apply}{Procedural} &
Appraise a stated distributional assumption against the observed tail behavior of a sample, and defend either a replacement family or a documented exception. \bl{Evaluate}{Conceptual} \\
\midrule

\elem{Data Collection Design}{A1\_S1\_E02} &
Classify a collection protocol by its unit of observation and its replication structure, and name one confounder the protocol leaves uncontrolled. \bl{Understand}{Conceptual} &
Diagnose which planned comparison a collection schedule confounds with a nuisance factor by cross-tabulating the assignment, and state the smallest schedule change that breaks the confound. \bl{Analyze}{Procedural} &
Design a collection protocol under a stated budget and a required contrast, specifying blocking, replication, and measurement schedule, and defend it against an alternative on the confounders each design admits. \bl{Create}{Conceptual} \\
\midrule

\elem{Inference}{A1\_S1\_E03} &
Interpret a reported estimate, its confidence interval, and its p-value, and state the repeated-sampling claim each one licenses and the claims each one does not license. \bl{Understand}{Conceptual} &
Execute a hypothesis test appropriate to the variance and sample-size structure of the data, and report the effect size with its interval and the smallest difference detectable at a stated power. \bl{Apply}{Procedural} &
Audit the realized false-positive rate of an analysis reporting multiple endpoints, decide among familywise control, false-discovery control, and a single preregistered endpoint, and defend the choice against the decision cost. \bl{Evaluate}{Procedural} \\
\midrule

\elem{Modeling (Stochastic)}{A1\_S1\_E04} &
Interpret the standard residual diagnostics of a fitted model, name the assumption each diagnostic tests, and state which reported quantity a violation of that assumption invalidates. \bl{Understand}{Procedural} &
Fit a stochastic model with a stated error family, simulate replicate data sets from the fitted model, and report the position of an observed summary within the simulated reference distribution. \bl{Apply}{Procedural} &
Formulate a replacement specification for a model whose diagnostics show its error structure is wrong, stating its mean function, its variance function, and its zero process where one is needed, and justify each component against held-out interval coverage and width. \bl{Create}{Conceptual} \\
\midrule

\elem{Multivariate Analysis}{A1\_S1\_E05} &
Interpret a scree plot, a loadings table, and a biplot, stating what each retained component represents in terms of the original variables and identifying the variables that are near-collinear. \bl{Understand}{Conceptual} &
Execute principal component analysis on the correlation matrix, retain components by a stated retention rule, and produce a cluster partition of the retained scores with the number of clusters justified by an internal validity measure. \bl{Apply}{Procedural} &
Critique a clustering solution against variable scaling, the component retention rule, and bootstrap cluster stability, and decide which clusters are reproducible at a stated stability threshold. \bl{Evaluate}{Procedural} \\
\midrule

\elem{Statistical Learning}{A1\_S1\_E06} &
Interpret training and validation error curves plotted against model complexity, identify the complexity at which validation error turns upward, and state which of bias and variance dominates on each side of that point. \bl{Understand}{Conceptual} &
Execute cross-validated regularized regression, and report the coefficient path, the penalty that minimizes the resampled error, the one-standard-error penalty, and the held-out error at each of the two penalties. \bl{Apply}{Procedural} &
Audit a modeling pipeline for feature selection performed outside the resampling folds, recompute the performance estimate with selection inside the folds, and defend the corrected estimate with the optimism quantified against a permutation null. \bl{Evaluate}{Procedural} \\
\midrule

\elem{Bayesian Methods}{A1\_S1\_E07} &
Distinguish a credible interval from a confidence interval, and state which quantity each account treats as random and what each interval asserts. \bl{Understand}{Conceptual} &
Compute a posterior distribution from a stated prior and likelihood, and report its mean, a credible interval at a stated level, and a posterior predictive probability for future observations. \bl{Apply}{Procedural} &
Appraise the convergence of a sampled posterior against $\widehat{R}$, effective sample size, and the divergence count, and decide between a reparameterization and a revised prior, defending the choice with prior predictive draws. \bl{Evaluate}{Procedural} \\
\midrule

\elem{Causal inference}{A1\_S1\_E08} &
Classify a covariate in a causal diagram as a confounder, a mediator, or a collider, and state the adjustment set the diagram licenses. \bl{Understand}{Conceptual} &
Compute an average treatment effect from observational data by inverse-probability weighting, and report covariate balance before and after weighting together with an interval for the effect. \bl{Apply}{Procedural} &
Appraise a causal identification claim against a named unmeasured confounder using a sensitivity analysis, and defend or withdraw the causal reading against a stated decision threshold. \bl{Evaluate}{Conceptual} \\
\midrule

\elem{Model uncertainty}{A1\_S1\_E09} &
Distinguish parameter uncertainty, residual uncertainty, and specification uncertainty in a reported result, and state which of the three a reported prediction interval excludes. \bl{Understand}{Conceptual} &
Compare a target estimate across defensible alternative specifications fitted to the same data, and report the between-specification variation separately from the within-specification variation. \bl{Analyze}{Conceptual} &
Design a multiverse over the defensible analytic choices a study admits, produce the specification curve, and identify the choices whose settings change the decision the result supports. \bl{Create}{Metacognitive} \\
\midrule

\elem{Experimental design}{A1\_S1\_E10} &
Classify an experiment as completely randomized, blocked, or quasi-experimental, name its randomization unit, and state one comparison the design supports and one it does not support. \bl{Understand}{Conceptual} &
Compute the per-arm sample size required for a stated minimum detectable effect, significance level, and power, and produce a randomization schedule with a stated stopping rule. \bl{Apply}{Procedural} &
Audit the realized type I error of an experiment stopped at an interim look, decide between a group-sequential boundary and a fixed-horizon rerun, and defend the choice against the cost of a delayed decision. \bl{Evaluate}{Procedural} \\
\midrule

\elem{Sampling}{A1\_S1\_E11} &
Classify a selection procedure as simple random, stratified, cluster, or convenience selection, and name the population the procedure actually estimates. \bl{Understand}{Conceptual} &
Compute a design-weighted estimate from a stratified sample, and report its standard error using the variance formula that the design implies. \bl{Apply}{Procedural} &
Design a sampling plan under a stated coverage constraint and budget, and defend the allocation and any class over-sampling against the bias each design choice admits. \bl{Create}{Conceptual} \\

\end{longtable}
\end{landscape}

\subsubsection{Assessment instruments}
\label{sec:A1_S1_assess}

Every instrument in this sub-area is administered in a computing
environment with NumPy, SciPy, statsmodels, scikit-learn, and a
probabilistic programming library installed, together with the supplied
data files, the printed output named in each instrument, a one-page
distribution and formula sheet, and library documentation, all of which
may be consulted at every tier. The AI-use condition closing each
instrument states which tools are permitted at which tier and what the
student must verify before submitting anything a tool produced.

\begin{instrument}{A1\_S1\_E01 \textbullet\ Random variables and probability}
\ifield{Target}{The Random variables and probability row of Table~\ref{tab:A1_S1}.}
\ifield{Materials supplied}{A description of a clinic intake process reporting five quantities, a plotted cumulative distribution function for service time with a labelled grid, a file of 500 recorded service times, and a two-page capacity memo whose queueing calculation assumes exponential service.}

\itier{\LvlA}{The clinic description reports the number of patients arriving in a fixed hour, the time each patient spends in service, the number of consulting rooms, the posted length of the opening session, and the mean service rate the capacity memo assumes. The cumulative distribution function for service time is supplied as a plot.}
\probe{Procedure}{Identify each of the five reported quantities as a random variable or a fixed parameter, state the support of every random variable as a set or an interval, classify each as discrete or continuous, and read $P(5 < X \le 12)$ off the supplied plot to two decimals.}
\probe{Principle}{The same process can be recorded with the variable ``service time'' or with the indicator ``service exceeded ten minutes.'' State one probability statement the indicator cannot express, and give one clinic decision for which the indicator is sufficient.}
\ifield{Evidence required}{A one-page answer sorting the five reported quantities into random variables and fixed parameters, giving the support and the classification of each random variable, the two readings from the plot with the subtraction shown, and a written answer to the Principle probe.}
\ifield{Level warrant}{The Procedure solution applies the recalled definition of a random variable as a membership test to each of the five quantities, asking of each whether repeating the recorded hour would change it, which keeps the arrival count and the service time and discards the room count, the session length, and the assumed rate; it then reads the support from the description (non-negative integers for the hourly count, non-negative reals for service time) and evaluates $F(12)-F(5)$ using the recalled identity $P(a < X \le b) = F(b) - F(a)$. Every step is settled by recalling a definition and applying it once, which sits at Remember over Factual knowledge and matches the tag on the matrix row. The Principle solution states that the indicator retains only the event $\{X>10\}$, so no quantile, no mean, and no probability of any other interval survives, while a staffing rule triggered at the ten-minute threshold needs nothing else.}
\anchors{All five quantities sorted correctly into random variables and fixed parameters, both supports and both classifications correct, and the two probabilities read and differenced correctly.}{The two random variables identified correctly with one fixed parameter miscalled, or all five sorted correctly with one support wrong, or $F(12)$ reported alone as the answer.}{The assumed service rate or the room count treated as a random variable, or the variables described as the recorded columns with no mapping stated, or the cumulative function read as a density.}
\panchors{States that the indicator discards every distinction on each side of the threshold, names a lost quantity such as the median or the mean, and names a threshold-triggered decision the indicator still supports.}{Answers that the indicator is ``less detailed'' with no lost quantity named, or claims that nothing is lost because the threshold is what matters.}
\diagnostic{A student who reads the plot correctly and cannot say what the indicator discards has identified the random variable with the recorded column of data. The mapping from outcomes to numbers has not been acquired, and it should be re-taught by defining two different random variables on one sample space and computing a probability under each.}

\itier{\LvlB}{Use the file of 500 recorded service times. Gamma and lognormal are the two candidate families.}
\probe{Procedure}{Fit both families by maximum likelihood with the location parameter fixed at zero, produce a quantile-quantile plot for each, and report the fitted parameters to three significant figures with the difference in AIC.}
\probe{Principle}{The two fits agree to within one percent on the mean and on the median, and they differ by more than a factor of two on the 0.999 quantile. Name the property of the two density families that produces that divergence, and state which fit you would expect to be wrong if service time is a sum of many small independent delays.}
\ifield{Evidence required}{Executable code, both quantile-quantile plots, a table of fitted parameters with the log-likelihood and AIC for each family, and a written answer to the Principle probe.}
\ifield{Level warrant}{The Procedure solution writes the log-likelihood for each family, maximizes it numerically with the location fixed, computes plotting positions, plots sample quantiles against fitted quantiles, and evaluates $\mathrm{AIC} = -2\ell + 2k$ for both. A defined multi-step computation on supplied data sits at Apply over Procedural knowledge. The Principle solution states that the gamma density has an exponentially decaying tail while the lognormal tail decays more slowly than any exponential, which is why the two agree in the body and separate far out, and that a sum of many small independent delays argues for the gamma family.}
\anchors{Both fits converge with the location fixed, both plots are produced, and the parameters and the AIC difference are correct to the stated precision.}{Both fits produced with the location parameter left free, or the AIC computed with the wrong parameter count.}{One family fitted, or fit judged from a histogram overlay with no quantile plot.}
\panchors{Names the tail decay of the two families as the source of the divergence and connects a sum of small delays to the gamma family.}{Attributes the divergence to sample size or estimation error, or answers by reporting which family had the lower AIC.}
\diagnostic{A student who fits both families and cannot say what separates them is treating the distribution family as a curve-fitting option scored by a fit statistic. The family fixes the extrapolation beyond the observed range, and a student who has not learned that will quote a 0.999 quantile from whichever family won the comparison in the body of the data.}

\itier{\LvlC}{The capacity memo sizes staffing from a queueing formula that assumes exponential service times. The supplied sample departs from that assumption above the 90th percentile.}
\probe{Procedure}{Appraise the exponential assumption against the quantile-quantile plot and the mean-excess plot, recommend a replacement family or a documented exception with its validity range, and report the staffing number the memo produces under the original assumption and under your recommendation.}
\probe{Principle}{The memo's author argues that the assumption is harmless because the sample mean is unbiased for mean service time under any family. Name the quantity in the staffing calculation that the family choice controls, and explain why unbiased estimation of the mean gives that quantity no protection.}
\ifield{Evidence required}{Both diagnostic plots with the departure marked, a written appraisal carrying the recommendation and its conditions, the two staffing numbers, and a written answer to the Principle probe.}
\ifield{Level warrant}{The Procedure solution reads the upward curvature in the upper tail of the quantile-quantile plot, reads the increasing mean-excess function as evidence against the constant excess of the exponential, selects a heavier-tailed family or records an exception with a stated validity range, and recomputes the staffing number under each. Judging an assumption against evidence and defending a replacement sits at Evaluate over Conceptual knowledge. The Principle solution identifies the waiting-time tail, which the queueing formula obtains from the second moment and the tail of the service distribution, and states that two families sharing a mean can differ without limit in variance and in tail probability, so the mean carries no information about the quantity the memo needs.}
\anchors{Both diagnostics read correctly, the recommendation stated with its conditions, and both staffing numbers reported with the difference explained.}{The departure identified and a recommendation asserted with no recomputation of the staffing consequence.}{The exponential assumption rejected on a p-value alone with no diagnostic reading and no replacement.}
\panchors{Names the second moment or the waiting-time tail as the controlled quantity and states that a shared mean constrains neither variance nor tail probability.}{Answers that heavy tails are ``more realistic'' with no quantity in the calculation named.}
\diagnostic{A student who rejects the exponential assumption and still accepts the mean-based defense has learned distributional diagnostics as a checklist. The connection between the family and the functional of the distribution a decision consumes is missing, and it should be re-taught by computing the same functional under two families matched on the mean.}

\ifield{AI-use condition}{Learner mode at the \LvlA{} tier, where the unaided sorting, classification, and plot reading are scored. Production mode at the \LvlB{} and \LvlC{} tiers. Generative tools reliably produce SciPy fitting code that leaves the location parameter free, which shifts the support below zero for a non-negative quantity and inflates the apparent fit, and they report a Kolmogorov-Smirnov p-value computed as though the parameters were known when they were estimated from the same sample, which is anticonservative by a wide margin. The student submits a verification record showing the location fixed at zero, the fitted support checked against the data minimum, and either a parametric bootstrap critical value or an explicit statement that the printed p-value is invalid after estimation. At the \LvlC{} tier the student additionally names one limitation of the family the tool recommended, stating the range of service times over which its fitted quantiles can be trusted.}
\end{instrument}

\begin{instrument}{A1\_S1\_E02 \textbullet\ Data Collection Design}
\ifield{Target}{The Data Collection Design row of Table~\ref{tab:A1_S1}.}
\ifield{Materials supplied}{Three written collection protocols for a 30-day readmission study, a draft protocol assigning two devices across four technicians over ten collection days, the first two weeks of collected records with device, day, technician, and site columns, a five-site roster with daily throughput and cost per observation, and a fixed budget.}

\itier{\LvlA}{Three collection protocols for a readmission study are described. Work from the descriptions alone.}
\probe{Procedure}{For each protocol, name the unit of observation, state whether repeated measurements on one unit are true replicates or repeated measures on the same unit, and name one confounder the protocol leaves uncontrolled.}
\probe{Principle}{Protocol B doubles the number of measurements taken per patient and holds the number of patients fixed. State what that change improves and what it leaves unchanged in the comparison the study reports.}
\ifield{Evidence required}{A table with one row per protocol giving the unit of observation, the replication verdict, and the named confounder, together with a written answer to the Principle probe.}
\ifield{Level warrant}{The Procedure solution reads the described assignment mechanism, identifies the level at which the intervention varies, and compares that level with the level at which the outcome is recorded; naming the uncontrolled confounder requires matching the described eligibility and timing to a variable that moves with both assignment and outcome. Matching descriptions against definitions sits at Understand over Conceptual knowledge. The Principle solution states that additional measurements per patient reduce within-patient measurement error and add no independent units to the between-patient contrast, so the standard error of the reported comparison stays bounded by the patient count.}
\anchors{All three units of observation correct, the replication verdict correct for all three, and a specific confounder named for each.}{All three units correct with one replication verdict wrong, or a confounder named only in general terms for one protocol.}{The unit of observation given as the record row throughout, or confounders named as ``bias''.}
\panchors{Separates within-unit measurement error from between-unit variation and states that the patient count bounds the precision of the reported contrast.}{Answers that more measurements always raise power, or that the change has no effect at all.}
\diagnostic{A student who classifies the three protocols and still expects more measurements per patient to raise power is counting rows where the design supplies units, which is the pseudo-replication error. Re-teach with a variance decomposition showing the between-unit term surviving as the measurement count grows.}

\itier{\LvlB}{The draft protocol assigns two devices across four technicians over ten collection days. The first two weeks of records are supplied.}
\probe{Procedure}{Cross-tabulate device against collection day and device against technician, report the imbalance in each table, name the comparison that is confounded, and state the smallest schedule change that breaks both confounds.}
\probe{Principle}{A colleague proposes dropping the technician column from the data set, since technicians were assigned as they happened to be available. State what is lost by dropping it.}
\ifield{Evidence required}{Both cross-tabulations, the named confounded comparison, a revised collection schedule, and a written answer to the Principle probe.}
\ifield{Level warrant}{The Procedure solution builds the two contingency tables, finds that device A occupies the first six days and device B the last four, quantifies the resulting association between device and day, repeats the check for technician, and constructs an interleaved schedule balancing both factors across devices. Decomposing a design into its component associations and attributing the confound to a specific factor sits at Analyze over Procedural knowledge. The Principle solution states that assignment by availability is not random assignment, that an unrecorded technician effect can be neither tested nor adjusted afterward, and that dropping the column converts a measurable nuisance factor into an unmeasurable bias term.}
\anchors{Both tables correct, the confounded comparison named, and the revised schedule balancing device across day and technician.}{Both tables correct with a schedule change that addresses only one of the two confounds.}{Imbalance reported as a p-value on the contingency table with no confounded comparison named.}
\panchors{States that availability-based assignment carries no randomization guarantee and that without the recorded column the technician effect can be neither tested nor adjusted.}{Answers that the column is unnecessary because assignment was arbitrary, or that recording is unnecessary once assignment is unplanned.}
\diagnostic{A student who detects the confound in the supplied records and still agrees to drop the technician column believes that a factor with no deliberate assignment rule carries no effect. That belief removes exactly the variables that make later adjustment possible, and it should be re-taught with a case where an unrecorded operator effect reverses a reported difference.}

\itier{\LvlC}{A required contrast between two intake procedures must be estimated within a fixed budget across five sites with unequal daily throughput and unequal cost per observation.}
\probe{Procedure}{Design a collection protocol specifying the measured variables, the measurement instrument and its calibration schedule, the blocking factor, the replication count per block, the collection calendar, and the procedure for missing observations, state the projected precision of the required contrast, and set the protocol against one alternative design you rejected, naming the confounder that alternative leaves free and your blocking absorbs.}
\probe{Principle}{Take the blocking factor your protocol specifies. Name one variable that this blocking cannot protect the contrast against, state how you would detect it after collection, and defend the claim that its residual effect is smaller than the precision the design buys.}
\ifield{Evidence required}{The protocol document with every listed component specified, the precision projection with its calculation, the rejected alternative stated beside the chosen design with the confounder it leaves free, and a written defense answering the Principle probe.}
\ifield{Level warrant}{The Procedure solution has no single correct answer. The student allocates observations across sites under the cost constraint, chooses a blocking factor absorbing the largest nuisance variation, sets a replication count supporting the contrast, and writes a missing-data rule that does not depend on the outcome. The student then states the alternative rejected, most often a schedule randomized across sites with no blocking or a schedule blocked on a different factor, and names the nuisance factor that alternative leaves free, such as the site effect the chosen blocking absorbs into strata. Composing an executable design under constraints and defending it against a rejected alternative sits at Create over Conceptual knowledge. The Principle solution names a factor that varies within the blocked units and over time, such as a mid-study revision of the intake form or a seasonal case mix, gives a detection route such as a block-by-period interaction term or a prespecified negative control outcome, and compares the plausible magnitude of that shift against the computed standard error of the contrast.}
\anchors{The protocol is executable within budget, every listed component is specified, the precision projection follows from the stated allocation and replication, and the rejected alternative is stated with the factor it leaves free that the chosen blocking absorbs.}{The protocol is executable with the precision projection asserted and uncomputed, or with the missing-data rule absent, or with the alternative named and no factor attached to it.}{The protocol restates the Core schedule with no budget allocation and no precision statement.}
\panchors{Names a factor that varies within the blocked units and over time, gives a specific detection route, and compares its plausible magnitude against the projected standard error.}{Acknowledges residual confounding in general terms with no named variable and no detection route.}
\diagnostic{A student who designs a defensible protocol and cannot name what blocking fails to control treats blocking as a certificate of validity. Blocking removes only the variation of the blocked factor, and a student holding the wider belief will report a contrast as confounder-free whenever a block appears in the design.}

\ifield{AI-use condition}{Learner mode at the \LvlA{} tier. Production mode at the \LvlB{} and \LvlC{} tiers. Generative tools produce protocol text that reads as complete and omits the confounder silently, because the omitted variable appears in no supplied column and the model has no access to the collection setting; they also recommend increasing measurements per unit as a route to higher power, which is the pseudo-replication error scored at the \LvlA{} tier. The student submits the design's cross-tabulations, a written statement of the unit at which the analysis will be run, and, at the \LvlC{} tier, one specific omission found in the tool's proposed protocol and named.}
\end{instrument}

\begin{instrument}{A1\_S1\_E03 \textbullet\ Inference}
\ifield{Target}{The Inference row of Table~\ref{tab:A1_S1}.}
\ifield{Materials supplied}{Printed regression output for one coefficient with its standard error, 95 percent confidence interval, and p-value, four written interpretations of that output, a two-group data set with 18 and 62 observations whose sample standard deviations differ by a factor of 2.5, and a results table of 40 tested endpoints with their p-values.}

\itier{\LvlA}{Printed output for one coefficient is supplied together with four written interpretations of it.}
\probe{Procedure}{Judge each of the four interpretations as true or false, give a one-line reason for each judgment, and write out the repeated-sampling claim the interval licenses.}
\probe{Principle}{The study is repeated with four times the sample size and returns the same point estimate with a p-value one hundred times smaller. State what changed about the evidence and what did not change about the effect.}
\ifield{Evidence required}{The four judgments with their reasons, the licensed repeated-sampling statement, and a written answer to the Principle probe.}
\ifield{Level warrant}{The Procedure solution tests each interpretation against the definition of a confidence procedure: the realized interval either covers or fails to cover the fixed parameter, and the 95 percent describes the long-run coverage of the procedure across repetitions. Judging statements against a definition sits at Understand over Conceptual knowledge. The Principle solution states that the estimated effect is unchanged, that the standard error fell by a factor of two, and that the smaller p-value reports greater precision about the same estimated magnitude while carrying no information about practical importance.}
\anchors{All four judged correctly with reasons referencing the sampling procedure, and the licensed claim written in repeated-sampling form.}{Three of four judged correctly, or all four correct with the licensed claim written as a probability about the parameter.}{Two or fewer judged correctly, or the p-value described as the probability that the null hypothesis is true.}
\panchors{Separates the unchanged effect estimate from the reduced standard error and denies that the smaller p-value indicates a larger or more important effect.}{Reports the repeated study as evidence for a larger effect, or answers by restating the definition of a p-value.}
\diagnostic{A student who marks the four interpretations correctly and reads the smaller p-value as a bigger effect has memorized the prohibited phrasings without acquiring the decomposition of a test statistic into an effect size and a standard error. Re-teach by holding the effect fixed and varying the sample size in a single computation.}

\itier{\LvlB}{Two groups are supplied with 18 and 62 observations and sample standard deviations differing by a factor of 2.5.}
\probe{Procedure}{Execute Welch's t test, report the statistic, the Welch degrees of freedom, and the 95 percent interval for the difference, report Hedges' $g$ with its interval, and compute the smallest difference detectable at 80 percent power for these sample sizes.}
\probe{Principle}{Welch's test and the pooled-variance test agree on this data set. Construct sample sizes and standard deviations that would make them disagree, and state which of the two is anticonservative in the case you construct.}
\ifield{Evidence required}{Executable code, the test output with all reported quantities, the effect size with its interval, the minimum detectable difference, and a written answer containing the constructed case.}
\ifield{Level warrant}{The Procedure solution computes the two sample means and variances, forms the Welch statistic and the Welch-Satterthwaite degrees of freedom, inverts the t distribution for the interval, computes the bias-corrected standardized difference, and solves the power equation for the detectable difference at the realized sample sizes. A defined multi-step computation on supplied data sits at Apply over Procedural knowledge. The Principle solution states that the two tests coincide when the group sizes are equal or the variances are equal, and that they separate when the smaller group carries the larger variance, where pooling understates the standard error and the pooled test rejects too often.}
\anchors{Statistic, Welch degrees of freedom, interval, effect size with interval, and the minimum detectable difference all correct.}{Test and interval correct with the degrees of freedom taken as $n_1 + n_2 - 2$, or the detectable difference computed at the wrong alpha.}{A pooled test reported with no variance check, or power computed from the observed effect after the fact.}
\panchors{Gives a case with unequal group sizes and the larger variance in the smaller group, and names the pooled test as anticonservative there.}{States the equal-variance assumption with no constructed case, or names Welch's test as the anticonservative one.}
\diagnostic{A student who runs Welch's test correctly and cannot construct the case that separates it from pooling is applying a default and has not learned how the pooled variance mis-weights unequal groups. That student will accept a pooled test whenever a preliminary variance-ratio test fails to reject, which is the configuration where that preliminary test has almost no power.}

\itier{\LvlC}{A results table reports 40 tested endpoints with a single significant finding at $p = 0.037$ and no multiplicity adjustment.}
\probe{Procedure}{Compute the probability of at least one false positive among 40 independent tests at the reported alpha, apply Benjamini-Hochberg control at $q = 0.10$ and Bonferroni control at family-wise 0.05 to the supplied p-values, report which findings survive each, and state the decision rule you would publish together with the cost of acting on a false endpoint and the cost of missing a real one that the rule is set against.}
\probe{Principle}{The authors reply that they held a prior hypothesis about the endpoint that reached significance. State what evidence in the study record would make that reply admissible, and state what would make it unfalsifiable.}
\ifield{Evidence required}{The computed family-wise error, both adjusted result sets, the published decision rule with its error target and the two decision costs it is set against, and a written answer to the Principle probe.}
\ifield{Level warrant}{The Procedure solution computes $1 - (1 - 0.05)^{40} = 0.87$, sorts the 40 p-values, applies the step-up Benjamini-Hochberg comparison against $i q / m$, applies the Bonferroni threshold of $0.00125$, and finds that the reported finding survives neither. The student then sets the error target by weighing what a false endpoint costs once it is acted on against what a missed real endpoint costs, which is what separates familywise control from false-discovery control in a screening step. Judging a reported analysis against stated error criteria and choosing among control procedures on the decision costs sits at Evaluate over Procedural knowledge. The Principle solution states that a timestamped preregistration naming the endpoint and the analysis before data collection makes the reply admissible, and that a claim of prior interest asserted after the results are known can be checked against no record and can fail no test.}
\anchors{Family-wise error computed, both procedures applied correctly to the supplied p-values, the surviving sets reported, and a decision rule stated with its error target and the two decision costs that justify it.}{One procedure applied correctly and the other misapplied, or the decision rule stated with its error target and no decision cost attached.}{The finding accepted at the reported p-value with multiplicity noted as a limitation.}
\panchors{Names a dated preregistration or a prespecified analysis plan as the admissible evidence and identifies the post hoc claim as unfalsifiable.}{Accepts the authors' reply at face value, or rejects it with no statement of what evidence would settle it.}
\diagnostic{A student who computes both adjustments and accepts the prior-hypothesis reply understands multiplicity as an arithmetic correction on a printed list of p-values. The error rate depends on the number of analyses the researcher was free to run, and this should be re-taught with a forking-paths example containing no explicit multiple test.}

\ifield{AI-use condition}{Learner mode at the \LvlA{} tier. Production mode at the \LvlB{} and \LvlC{} tiers. Generative tools produce fluent and incorrect p-value prose, most often the statement that the p-value gives the probability that the null hypothesis is true, and they produce test code that ignores pairing in the design or computes power from the observed effect after the fact. The student submits a verification record giving the pairing structure of the supplied data, one standard error recomputed by hand, and, at the \LvlC{} tier, one incorrect inferential statement found in the tool's output and named.}
\end{instrument}

\begin{instrument}{A1\_S1\_E04 \textbullet\ Modeling (Stochastic)}
\ifield{Target}{The Modeling (Stochastic) row of Table~\ref{tab:A1_S1}.}
\ifield{Materials supplied}{A fitted ordinary least squares summary with four residual diagnostics, a 3,000-record count data set with 12 covariates, a held-out set of 800 records, and a stakeholder requirement for 90 percent prediction intervals on counts at new covariate values.}

\itier{\LvlA}{A fitted linear model summary is supplied with four residual diagnostics: residuals against fitted values, a normal quantile-quantile plot, a scale-location plot, and a residuals-against-leverage plot.}
\probe{Procedure}{Name the assumption each of the four plots tests, state which plot shows a violation, and name the reported quantity that violation invalidates.}
\probe{Principle}{A colleague states that the normal quantile-quantile plot is the check that matters most, because normality of the errors is what makes the coefficient estimates unbiased. State whether that is correct, and name the assumption unbiasedness actually rests on.}
\ifield{Evidence required}{The four pairings, the identified violation with the invalidated quantity named, and a written answer to the Principle probe.}
\ifield{Level warrant}{The Procedure solution matches each diagnostic to the condition it displays: mean specification for residuals against fitted values, error normality for the quantile-quantile plot, constant variance for scale-location, and influence for leverage. It then reads the funnel shape in the scale-location plot and names the standard errors and the intervals built from them as the invalidated quantities. Matching a procedure's diagnostics to the conditions they check sits at Understand over Procedural knowledge. The Principle solution states that unbiasedness of the least-squares estimator requires the conditional mean of the error to be zero given the predictors, and that normality governs the validity of small-sample intervals and tests.}
\anchors{All four pairings correct, the violated plot identified, and the invalidated quantity named as the standard error or the interval.}{Three pairings correct, or the violation identified with the invalidated quantity given as ``the model''.}{The plots read as goodness-of-fit displays with no assumption named.}
\panchors{Rejects the claim and names the zero conditional mean of the error as the condition for unbiasedness.}{Accepts the claim, or answers that all four assumptions matter equally with no ordering.}
\diagnostic{A student who pairs the four diagnostics correctly and still attributes unbiasedness to normality has learned the diagnostic panel as a set of pictures. The assumptions governing the point estimate and those governing its uncertainty have not been separated, and this should be re-taught by simulating heavy-tailed errors with a correct mean function and showing the estimator remain unbiased.}

\itier{\LvlB}{The 3,000-record count data set is supplied with 12 covariates and a stated Poisson error family.}
\probe{Procedure}{Fit the generalized linear model with a log link, simulate 500 replicate data sets from the fitted model at the record-specific rates, and report the observed proportion of zero counts against the simulated reference distribution as a tail probability.}
\probe{Principle}{The 500 replicates reproduce the observed mean of the outcome and fail to reproduce the observed proportion of zeros. State what that pattern rules out about the fitted specification, and name the data feature whose reproduction carried no diagnostic information at all.}
\ifield{Evidence required}{Executable code, the fitted coefficients, the simulated reference distribution with the observed value marked, the tail probability, and a written answer to the Principle probe.}
\ifield{Level warrant}{The Procedure solution fits by iteratively reweighted least squares, extracts the linear predictor for each record, draws 500 Poisson replicates per record, computes the proportion of zeros within each replicate data set, and locates the observed proportion in that simulated distribution. A defined simulation procedure executed on a fitted model sits at Apply over Procedural knowledge. The Principle solution states that the fitting equations set the residuals orthogonal to the predictors, so the mean structure is reproduced by construction and its agreement carries no information, and that a zero excess the model cannot generate points to a separate zero-generating process or to unmodeled heterogeneity in the rate.}
\anchors{The model fits, 500 replicates are simulated at the record-specific rates, the reference distribution is plotted with the observed value marked, and the tail probability is reported.}{Replicates simulated from one pooled rate, ignoring the record-specific linear predictor, or the tail probability read off by eye with no count.}{The fitted model reported with a deviance statistic and no simulation.}
\panchors{Identifies the zero excess as evidence against the Poisson specification and names the mean as reproduced by the fitting equations and therefore uninformative.}{Reports the tail probability as the whole answer, or names the mean agreement as evidence that the model fits.}
\diagnostic{A student who runs the simulation and treats the reproduced mean as evidence of fit does not know which features of the data the estimation procedure forces the model to match. That student will run predictive checks on the fitted moments and will conclude that every fitted model is adequate.}

\itier{\LvlC}{The count model's residual deviance is 3.1 times its degrees of freedom. The stakeholder requires 90 percent prediction intervals for counts at new covariate values.}
\probe{Procedure}{Formulate a replacement specification by choosing its mean function, its variance function, and whether a zero process enters and which covariates drive it, fit it and one competing specification of your own construction, and report held-out 90 percent interval coverage and mean interval width for both beside the same two quantities for the Poisson fit.}
\probe{Principle}{Two specifications sharing one mean function, one taking the variance proportional to the mean and one taking it quadratic in the mean, return coefficient estimates agreeing to three decimals and prediction intervals that differ. Name the data feature that separates the two variance functions, and state the check you would run to choose between them.}
\ifield{Evidence required}{The written specification with each component and the reason it was chosen, executable code for both candidates, a held-out table of coverage and mean interval width for the Poisson fit and both candidates, the recommendation with its conditions, and a written answer to the Principle probe.}
\ifield{Level warrant}{The Procedure solution has no single correct answer. The student reads the squared residuals against the fitted means to decide whether the variance grows linearly or quadratically, reads the zero counts at low fitted rates to decide whether a separate zero process is needed and which covariates enter it, writes the resulting likelihood, fits it, forms prediction intervals from the chosen variance function, and trades coverage against interval width across two specifications of the student's own construction. Composing a specification from its components against a stated external requirement sits at Create over Conceptual knowledge. The Principle solution states that a variance proportional to the mean and a variance quadratic in the mean separate wherever the fitted means span a wide range and cannot be told apart on a narrow range, and that the check is a plot of squared residuals against fitted means with both variance functions overlaid.}
\anchors{Every component of the specification chosen with a stated reason, both candidates fitted, held-out coverage and mean interval width reported for both and for the Poisson fit, and the recommendation stated with its conditions.}{Both candidates fitted with coverage computed in sample, or the recommendation made on AIC with no coverage or width evidence.}{A named family fitted off the shelf with no component chosen, or a dispersion parameter reported with no interval and no coverage evaluation.}
\panchors{Names the linear and quadratic mean-variance relations and proposes a residual-variance-against-fitted-mean check.}{Chooses on coefficient agreement or on AIC, or calls the two interchangeable.}
\diagnostic{A student who reaches the required coverage and cannot state what the two variance functions assume is selecting a model by a held-out number. The variance function is the part of the specification the intervals come from, and a student who has not learned that will widen intervals by hand when coverage fails and leave the wrong variance model in place.}

\ifield{AI-use condition}{Learner mode at the \LvlA{} tier. Production mode at the \LvlB{} and \LvlC{} tiers. Generative tools produce code that calls a prediction method returning confidence bands for the fitted mean and labels the output a prediction interval, which is narrower by the whole residual variance term, and they run stepwise selection and then report p-values from the selected model as though no selection had occurred. The student submits a verification record naming which interval was computed, showing the residual variance term in the interval formula, and reporting held-out evidence for any selected specification. At the \LvlC{} tier the student additionally names one defect in the interval code the tool produced, identifying the variance term it omitted or the coverage it failed to reach.}
\end{instrument}

\begin{instrument}{A1\_S1\_E05 \textbullet\ Multivariate Analysis}
\ifield{Target}{The Multivariate Analysis row of Table~\ref{tab:A1_S1}.}
\ifield{Materials supplied}{A scree plot, a loadings table, and a biplot for eight standardized variables, a matrix of 40 correlated features on 1,200 records, and a report presenting five customer segments from k-means on unscaled spend, tenure, and count variables with $k$ chosen by visual inspection.}

\itier{\LvlA}{Principal component output for eight standardized variables is supplied as a scree plot, a loadings table, and a biplot.}
\probe{Procedure}{Interpret the first two components from the loadings table, report the variance explained by each, identify the two variables that are nearly collinear, and state how many components the 80 percent rule retains.}
\probe{Principle}{The same analysis is rerun on the covariance matrix of the variables in their original units, and the first component changes from a general size contrast to one dominated by a single variable. Name the property of that variable that produced the change, and state which of the two analyses answers the question of which variables move together.}
\ifield{Evidence required}{Written interpretations of both components naming the contributing variables, the variance explained for each, the identified pair, the retained count, and a written answer to the Principle probe.}
\ifield{Level warrant}{The Procedure solution reads loading signs and magnitudes, describes each component as a weighted contrast of named variables, accumulates the proportion of variance down the scree until 0.80 is passed, and finds the variable pair with nearly identical loadings on both retained components. Reading structured output against a stated rule sits at Understand over Conceptual knowledge. The Principle solution states that the dominating variable carries the largest variance in its own measurement units, that covariance-matrix components are ordered by raw variance and therefore by the choice of units, and that the correlation-matrix analysis answers the co-movement question because it removes the unit scale.}
\anchors{Both components interpreted with contributing variables named, variance explained reported for each, the collinear pair identified, and the retained count correct under the 80 percent rule.}{Components interpreted and the pair identified from the biplot with the variance explained misread from the scree.}{Components described as ``the most important variables'' with no loading contrast given.}
\panchors{Names measurement-unit variance as the cause and selects the correlation-matrix analysis for the co-movement question.}{Attributes the change to the substantive importance of the variable, or calls the two analyses equivalent.}
\diagnostic{A student who interprets loadings correctly and cannot explain the covariance-matrix change treats standardization as a formatting step. That student will run principal components on mixed-unit data, obtain a first component that reproduces the variable measured in the largest units, and interpret it as a substantive factor.}

\itier{\LvlB}{A matrix of 40 correlated features on 1,200 records is supplied.}
\probe{Procedure}{Run principal component analysis on the correlation matrix, retain components by parallel analysis against 200 permuted data sets, partition the retained scores by k-means with $k$ chosen from the silhouette profile, and report the cluster sizes and the centroid profile expressed in the original variables.}
\probe{Principle}{Someone proposes clustering the 40 raw features and argues that nothing is discarded that way. State what clustering on the retained scores changes about the distance the algorithm minimizes, and name what the discarded components could have contained that the argument ignores.}
\ifield{Evidence required}{Executable code, the parallel analysis null distribution with the retention rule applied, the silhouette profile over the candidate values of $k$, the cluster sizes, the back-projected centroids, and a written answer to the Principle probe.}
\ifield{Level warrant}{The Procedure solution standardizes, decomposes the correlation matrix, generates 200 permuted null eigenvalue distributions, retains components exceeding the permuted 95th percentile, runs k-means over a range of $k$ with fixed seeds, reads the silhouette maximum, and back-projects the centroids into the original variables. A defined multi-step procedure on supplied data sits at Apply over Procedural knowledge. The Principle solution states that Euclidean distance on the raw features counts each correlated block once per member, so a block of ten near-duplicate features contributes ten nearly parallel axes and dominates the geometry; that the rotation is orthogonal and therefore preserves Euclidean distance exactly when every component is kept, so the change comes from truncation, and k-means on the retained scores minimizes Euclidean distance computed in the retained subspace; that the block collapses to a single high-variance component, which counts it once while leaving it the weight of its eigenvalue, so equal weighting across components would require whitening the scores; and that a discarded low-variance component can carry the only direction separating two groups.}
\anchors{Parallel analysis executed with the null distribution reported, retention justified, $k$ chosen from the silhouette, and centroids reported in the original variables.}{Components retained by the elbow or the 80 percent rule with the clustering otherwise executed correctly.}{k-means run on the raw features with $k$ asserted, or components retained with no rule stated.}
\panchors{States that the minimized distance becomes Euclidean distance in the retained subspace, that a correlated block counted once per member in the raw features is represented by one component after rotation while keeping its eigenvalue weight, and names discarded low-variance discriminating directions as the cost.}{Answers that principal components ``reduce noise'' with no statement about distance, agrees that nothing is discarded, or claims that retaining the scores gives the components equal weight without whitening.}
\diagnostic{A student who executes the whole pipeline and cannot say what the projection does to the distance metric is treating dimension reduction as a preprocessing habit. That student cannot decide when to skip it and will project before clustering even where the discriminating direction lies in the components the retention rule drops.}

\itier{\LvlC}{A report presents five customer segments from k-means on unscaled spend, tenure, and count variables, with $k$ chosen by visual inspection of a two-dimensional projection.}
\probe{Procedure}{Rerun the analysis with standardized variables, retain components by parallel analysis, compute Jaccard stability for each cluster over 200 bootstrap resamples, and decide which of the five reported segments are reproducible at a 0.75 threshold.}
\probe{Principle}{A colleague runs your entire procedure on data simulated from one elongated cloud containing no subgroups and reports Jaccard stability above 0.75 for two of the clusters. State what property of the k-means objective under resampling produces that result, and name the comparison that separates a reproducible cut from a gap in the data.}
\ifield{Evidence required}{The rerun analysis, per-cluster Jaccard stability values over 200 resamples, the reproducibility decision against the threshold, and a written answer to the Principle probe.}
\ifield{Level warrant}{The Procedure solution standardizes, refits, resamples the records 200 times with replacement, matches clusters across resamples by maximum Jaccard overlap, records the mean overlap for each original cluster, and applies the 0.75 threshold. Judging a reported analysis against stability and scaling criteria sits at Evaluate over Procedural knowledge. The Principle solution states that the k-means boundary in an elongated cloud is fixed by the direction of largest variance and therefore reappears in nearly every resample, so a high stability value reports how reproducible a cut is and carries no claim that anything separates the two sides of it, and names a null-model comparison, the gap statistic against a uniform reference or the same pipeline run on data simulated with the observed covariance and no subgroups, as what separates a reproducible cut from a gap.}
\anchors{Rescaled analysis rerun, stability computed over 200 resamples with per-cluster values reported, and a reproducibility decision made against the threshold.}{The rescaled analysis rerun with stability reported for the solution as a whole and no per-cluster values.}{The original segmentation criticized on scaling alone with no rerun.}
\panchors{Attributes the high stability to a cut reproducibly placed across the direction of largest variance, and names a null-model comparison such as the gap statistic or a simulated structureless reference.}{Treats the simulated result as a defect of the bootstrap, or names a null-model comparison with no account of why a structureless cloud yields a stable cut.}
\diagnostic{A student who computes cluster stability and reads a stable boundary as proof that the segments exist holds reproducibility and separation as one property. Stability establishes that the algorithm returns the same cut and establishes nothing about a gap on either side of it, and it should be re-taught by computing stability and the gap statistic on one elongated structureless cloud and on a genuine two-component mixture.}

\ifield{AI-use condition}{Learner mode at the \LvlA{} tier. Production mode at the \LvlB{} and \LvlC{} tiers. Generative tools produce principal component code that omits standardization when the input is a raw data frame, and they narrate a scree plot with elbow positions and variance percentages that appear nowhere in the computed output. They also report k-means cluster labels as stable identities across runs, though the labels permute with the random initialization. The student submits the standardization step, a fixed seed, the printed variance vector matching any narrated percentage, and a cross-tabulation matching the clusters of two independent runs. At the \LvlC{} tier the student additionally names one claim in the tool's narration of the segmentation that the computed output does not support.}
\end{instrument}

\begin{instrument}{A1\_S1\_E06 \textbullet\ Statistical Learning}
\ifield{Target}{The Statistical Learning row of Table~\ref{tab:A1_S1}.}
\ifield{Materials supplied}{A plot of training and validation error against model complexity, a data set with 800 observations on 200 predictors including one pair correlated at 0.97, and a notebook that selects the 20 predictors with the largest univariate correlation using all 800 records and then reports a ten-fold cross-validated AUC of 0.94.}

\itier{\LvlA}{Training and validation error curves against model complexity are supplied for one model family.}
\probe{Procedure}{Interpret both curves, identify the complexity at which validation error turns upward, name the region dominated by bias and the region dominated by variance, and state which model you would deploy.}
\probe{Principle}{The training set is doubled and one of the two curves moves much more than the other. State which curve moves and in which direction, and state what a small movement would tell you about the value of collecting more data.}
\ifield{Evidence required}{Written interpretations of both curves, the identified turning point, both named regions, the deployment choice with its reason, and a written answer to the Principle probe.}
\ifield{Level warrant}{The Procedure solution reads the monotone decrease of training error, locates the minimum of the validation curve, assigns the region left of it to bias and the region right of it to variance, and names the model at the validation minimum. Reading a plot against a stated framework sits at Understand over Conceptual knowledge. The Principle solution states that the validation curve falls and the training curve rises toward it as the sample grows, that the gap between them is the variance term, and that a small movement indicates the error is dominated by bias, so additional data buys little and a richer model class or better features is the remaining route.}
\anchors{Both curves interpreted, the turning point identified, both regions named, and a deployment choice stated with a reason.}{The turning point identified with the two regions swapped, or a deployment choice stated with no reason.}{The training curve read as the estimate of generalization error.}
\panchors{States that the validation curve falls and the gap narrows, and reads a small movement as bias domination.}{Predicts that both curves fall equally, or answers that more data always helps.}
\diagnostic{A student who reads the bias-variance plot correctly and cannot predict the effect of more data holds the two error sources as labels on regions of one picture. That student will answer every performance shortfall by collecting more rows, including the cases where the model class cannot represent the target.}

\itier{\LvlB}{The data set with 800 observations on 200 predictors is supplied. Two of the predictors correlate at 0.97.}
\probe{Procedure}{Execute ten-fold cross-validated lasso and report the coefficient path, the penalty at minimum cross-validated deviance, the one-standard-error penalty, the number of nonzero coefficients at each, and the held-out error at each.}
\probe{Principle}{Lasso retains one member of the correlated pair and sets the other to zero. State what the retained coefficient licenses you to claim about the dropped predictor, and name the analysis you would run if the question were which of the two drives the outcome.}
\ifield{Evidence required}{Executable code with the fold assignment fixed across the penalty grid, the coefficient path, both penalties with their nonzero counts and held-out errors, and a written answer to the Principle probe.}
\ifield{Level warrant}{The Procedure solution standardizes the predictors, computes the path over a penalty grid by coordinate descent, runs the ten-fold cross-validation with the folds held fixed across the grid, reads the minimizing penalty and the largest penalty within one standard error of that minimum, and scores both on the held-out split. A defined multi-step procedure on supplied data sits at Apply over Procedural knowledge. The Principle solution states that the retained coefficient carries the shared variation of both predictors, that the selection between two nearly identical columns flips across resamples, that a zero coefficient is no evidence of absent association, and that separating the two requires an experiment or an instrument, since no penalized fit on this file can distinguish them.}
\anchors{Path, both penalties, both nonzero counts, and both held-out errors reported, with the folds fixed across the grid.}{The minimizing penalty reported alone, or the cross-validation run without standardizing the predictors.}{Lasso fit at a single penalty with no cross-validation, or the held-out set used to select the penalty.}
\panchors{States that the retained coefficient absorbs the shared variation, that the zero is no evidence of absence, and names a design-based route for the attribution question.}{Reports the dropped predictor as unimportant, or answers by describing how lasso shrinks coefficients.}
\diagnostic{A student who runs the cross-validated lasso and reads a zeroed coefficient as evidence that the predictor does not matter has taken a selection result for an inferential one. In a file with correlated blocks that reading reverses under a reseeded fold split, and it should be re-taught by rerunning the same fit under twenty seeds and tabulating which member of the pair survives.}

\itier{\LvlC}{The supplied notebook selects the 20 predictors with the largest univariate correlation using all 800 records, then runs ten-fold cross-validation on the selected set and reports an AUC of 0.94.}
\probe{Procedure}{Identify the leakage, rebuild the pipeline with the selection inside each training fold, report the corrected cross-validated AUC with its fold standard error, report the difference from 0.94, and report the AUC obtained under 100 label permutations.}
\probe{Principle}{The notebook's author replies that the same 20 predictors are selected inside every fold anyway, so the two estimates should agree. State the condition under which that reply holds, and state why the original estimate is unreportable even when it does.}
\ifield{Evidence required}{The pipeline object showing every transform fitted inside the split, the corrected estimate with its standard error, the difference from the reported figure, the permutation null distribution, and a written answer to the Principle probe.}
\ifield{Level warrant}{The Procedure solution wraps selection and fitting in a single pipeline object, refits the selection on each training fold, scores each held-out fold, averages, computes the fold standard error, and repeats the whole procedure on permuted labels to establish the null level. Judging a reported analysis against a stated validity criterion and quantifying the error sits at Evaluate over Procedural knowledge. The Principle solution states that the reply holds when the selection is stable enough for fold-specific selection to reproduce the full-data set, and that the original estimate is still unreportable because the number was produced by a procedure that consulted the held-out labels, so its sampling distribution differs from the one its standard error describes.}
\anchors{Leakage identified at the selection step, the corrected estimate computed with selection inside the folds, the difference reported, and the permutation null reported near 0.5.}{Selection moved inside the folds with the permutation run omitted, or the corrected estimate reported with no difference computed.}{The AUC accepted with a note that leakage is possible, or the correction applied to scaling alone.}
\panchors{Names selection stability as the condition and states that the original procedure consulted the held-out labels, so its error estimate does not describe it.}{Agrees that the estimates are equivalent under stable selection, or objects that leakage is always wrong with no condition stated.}
\diagnostic{A student who repairs the pipeline and accepts the stability reply believes that leakage matters only when it changes the number. Validity is a property of the procedure that produced the estimate, and a student holding the other view will ship any pipeline whose corrected and uncorrected numbers happen to agree.}

\ifield{AI-use condition}{Learner mode at the \LvlA{} tier. Production mode at the \LvlB{} and \LvlC{} tiers. Generative tools produce scikit-learn code that fits a scaler or a feature selector on the full data set before calling a cross-validation helper, which inflates the reported score silently and is the exact defect audited at the \LvlC{} tier; they also score a model on its training predictions and label the result cross-validated. The student submits the pipeline object showing every transform fitted inside the split, and a permuted-label run with its resulting score. At the \LvlC{} tier the student additionally names one step in the pipeline the tool proposed that consults data outside the training fold, or certifies that no such step remains.}
\end{instrument}

\begin{instrument}{A1\_S1\_E07 \textbullet\ Bayesian Methods}
\ifield{Target}{The Bayesian Methods row of Table~\ref{tab:A1_S1}.}
\ifield{Materials supplied}{A prior, a likelihood, a plotted posterior for a success probability with a frequentist interval printed beside it, a trial record of 9 successes in 60 attempts, and a hierarchical model with a group-level scale parameter fit by four chains of 2,000 draws reporting 37 divergent transitions.}

\itier{\LvlA}{A plotted posterior for a success probability is supplied with a 95 percent credible interval and a 95 percent confidence interval printed beside it.}
\probe{Procedure}{Interpret the credible interval as a probability statement, state the claim the printed confidence interval licenses, and name the quantity each account treats as random.}
\probe{Principle}{The two intervals agree to three decimals here. State the two conditions that produce that agreement, and give one data situation in which they would differ substantially.}
\ifield{Evidence required}{Both written interpretations with the random quantity named in each, and a written answer to the Principle probe.}
\ifield{Level warrant}{The Procedure solution states that the posterior assigns 0.95 probability to the parameter lying in the plotted interval given the prior, the model, and the data, that the confidence interval comes from a procedure covering the fixed parameter in 95 percent of repetitions, and that the parameter is the random quantity in the first account while the interval is the random quantity in the second. Distinguishing two definitions applied to one printed output sits at Understand over Conceptual knowledge. The Principle solution names a prior that is weak relative to the likelihood and a sample large enough for the posterior to be dominated by the data, and gives a small sample, a boundary observation such as zero successes, or a genuinely informative prior as the separating case.}
\anchors{Both interpretations stated correctly and the random quantity named correctly in each.}{Both intervals interpreted with the random quantity named for only one.}{The confidence interval given a probability reading about the parameter.}
\panchors{Names weak prior information and large sample size as the conditions and gives a small-sample or boundary case where the two separate.}{Answers that the two are always the same, or that Bayesian intervals are ``more intuitive'' with no condition given.}
\diagnostic{A student who states both definitions and cannot say when the numbers separate has memorized the contrast as vocabulary. That student will read numerical agreement in routine problems as proof that the two frameworks are interchangeable and will attach coverage language to a credible interval.}

\itier{\LvlB}{Sixty trials produced 9 successes. The prior on the success probability is Beta(2,8).}
\probe{Procedure}{Compute the posterior distribution, report its mean and its 95 percent equal-tailed credible interval to three decimals, and report the posterior predictive probability of at least 3 successes in the next 20 trials.}
\probe{Principle}{A colleague proposes replacing the Beta(2,8) prior with Beta(0.5,0.5) and reports that the posterior mean moves by less than 0.01. State the feature of this data set that makes the two priors nearly interchangeable, and describe an outcome of the same 60 trials for which they would not be.}
\ifield{Evidence required}{The posterior parameters, the mean and interval to three decimals, the predictive probability with the distribution it was computed from named, and a written answer to the Principle probe.}
\ifield{Level warrant}{The Procedure solution applies conjugacy to obtain Beta(11,59), reports the mean $11/70 = 0.157$, inverts the Beta distribution at 0.025 and 0.975, and integrates the binomial likelihood over the posterior to obtain a beta-binomial predictive distribution, summing its upper tail from 3. A defined multi-step computation sits at Apply over Procedural knowledge. The Principle solution states that the prior contributes 10 pseudo-observations against 60 real trials whose outcome sits away from the boundary, so the likelihood dominates, and that 0 successes in 60 trials would push the posterior against the boundary where Beta(0.5,0.5) and Beta(2,8) place very different mass.}
\anchors{Posterior parameters, mean, interval, and predictive probability all correct to three decimals.}{Posterior and interval correct with the predictive probability computed from a binomial at the posterior mean, which discards parameter uncertainty.}{The posterior reported as the likelihood, or a normal approximation used with the approximation unstated.}
\panchors{Quantifies the prior as pseudo-observations against the trial count and gives a boundary outcome where the two priors separate.}{Answers that priors stop mattering with enough data, or that the prior is subjective and therefore unimportant.}
\diagnostic{A student who computes the conjugate posterior correctly and cannot say when the prior would matter has learned Bayesian updating as arithmetic on two parameters. That student will assert prior insensitivity without checking it and will carry a default prior into small-sample and boundary problems where it determines the answer.}

\itier{\LvlC}{A hierarchical model with a group-level scale parameter was fit with four chains of 2,000 draws. The sampler reported 37 divergent transitions.}
\probe{Procedure}{Report $\widehat{R}$, bulk and tail effective sample size, and the divergence count per chain, produce the pairs plot of the group scale against one group mean, decide between the non-centered parameterization and a revised prior on the group scale by drawing from the current prior and from your proposed replacement through the likelihood and comparing the ranges of observables they admit, implement the decision, and report the same diagnostics after the change.}
\probe{Principle}{After the repair you implemented, all chains mix, $\widehat{R}$ is 1.00, and effective sample size exceeds 2,000. State what this evidence does not establish about the model, and name the check that addresses it.}
\ifield{Evidence required}{The diagnostic table before and after, the pairs plot with the divergences marked, prior predictive draws under the current prior and the proposed replacement with the range of observables each admits, the decision with the evidence that settled it, the changed model code, and a written answer to the Principle probe.}
\ifield{Level warrant}{The Procedure solution extracts the diagnostics, reads the funnel geometry in the pairs plot where divergences concentrate at small values of the group scale, then pushes draws from the current prior and from a proposed replacement through the likelihood and reads the range of observables each admits. Finding that the current prior admits nothing implausible on that scale rules out the prior as the source and leaves the geometry, so the student rewrites the model with standardized group offsets multiplied by the scale, refits, and reports the diagnostics again; a prior predictive range covering impossible observables would have carried the decision the other way. Judging a fit against stated diagnostic criteria and choosing between two repairs on that evidence sits at Evaluate over Procedural knowledge. The Principle solution states that the diagnostics establish only that the sampler explored the posterior of the specified model, that a model can be sampled cleanly and remain wrong for the data, and that posterior predictive checks against replicated or held-out data address adequacy.}
\anchors{All diagnostics reported before and after, the funnel identified in the pairs plot, prior predictive draws produced under both priors with their implied ranges, the choice between reparameterization and a revised prior stated with the evidence that settled it, and the divergences resolved or the residual count reported.}{Diagnostics reported and one repair implemented with no prior predictive comparison, or with no pairs plot and no before-and-after table.}{Divergences reported and the sampler restarted with more iterations or a raised acceptance target, with no geometric diagnosis.}
\panchors{States that convergence describes the sampler while adequacy describes the model, and names posterior predictive checking as the adequacy check.}{Reports the clean diagnostics as evidence that the model is correct, or names more iterations as the next check.}
\diagnostic{A student who fixes the funnel and reads clean diagnostics as model validation has merged computational convergence with model adequacy. Re-teach by fitting a deliberately misspecified model that samples cleanly and showing the posterior predictive check fail.}

\ifield{AI-use condition}{Learner mode at the \LvlA{} tier. Production mode at the \LvlB{} and \LvlC{} tiers. Generative tools produce PyMC or Stan code carrying an unintentionally informative or improper prior on a variance parameter, most often a wide uniform or an inverse-gamma with small parameters that concentrates mass away from zero, and they describe credible intervals in confidence-interval language in the surrounding prose. They also summarize a fit while omitting the reported divergent transitions. The student submits the prior predictive draws with their implied range on the observable scale, the divergence count copied from the sampler output, and one refit under a different prior with the change in the posterior interval reported. At the \LvlC{} tier the student additionally names one diagnostic the tool omitted from its summary and reports its value.}
\end{instrument}

\begin{instrument}{A1\_S1\_E08 \textbullet\ Causal inference}
\ifield{Target}{The Causal inference row of Table~\ref{tab:A1_S1}.}
\ifield{Materials supplied}{A description of an observational program evaluation, a five-node causal diagram, a data file with treatment, outcome, and eight covariates of which one is measured after treatment, and an expert memo naming an unmeasured covariate together with a decision threshold at a risk ratio of 1.2.}

\itier{\LvlA}{The observational study is described and a five-node causal diagram is supplied. Three covariates are named for classification.}
\probe{Procedure}{Classify each of the three named covariates as a confounder, a mediator, or a collider, state the adjustment set the diagram licenses, and name the path each adjustment blocks or opens.}
\probe{Principle}{One of the three covariates is measured after treatment and is strongly associated with the outcome. Adjusting for it drives the treatment coefficient to zero. Name two different causal structures that produce that result, and state what information distinguishes them.}
\ifield{Evidence required}{The three classifications with the path role of each, the licensed adjustment set, and a written answer to the Principle probe.}
\ifield{Level warrant}{The Procedure solution traces the directed paths in the diagram, finds the covariate with arrows into both treatment and outcome and calls it a confounder, finds the one lying on a directed path from treatment to outcome and calls it a mediator, finds the one receiving arrows from both and calls it a collider, and assembles the set that blocks every backdoor path without opening a collider path. Reading a diagram against stated criteria sits at Understand over Conceptual knowledge. The Principle solution names complete mediation and collider conditioning as two structures giving the same coefficient collapse, and states that the data cannot separate them because the distinguishing information is the direction of the arrows, which comes from timing and mechanism.}
\anchors{All three classified correctly, the adjustment set stated, and the path effect of each adjustment named.}{All three classified correctly with the adjustment set given as ``all measured covariates''.}{The covariates ranked by their association with the outcome and adjusted for on that basis.}
\panchors{Names mediation and collider conditioning and states that timing and mechanism, and no feature of the data, distinguish them.}{Reports the coefficient collapse as evidence of no treatment effect, or names only mediation.}
\diagnostic{A student who classifies the diagram correctly and reads the collapse as evidence of no treatment effect is reading causal structure off fitted coefficients, when the structure has to be imposed before the fit. Re-teach with two data sets simulated from a mediation structure and a collider structure that are indistinguishable in every regression output.}

\itier{\LvlB}{The data file with treatment, outcome, and eight covariates is supplied. One covariate is measured after treatment.}
\probe{Procedure}{Estimate the propensity score on the pre-treatment covariates, compute stabilized inverse-probability weights, report standardized mean differences for all covariates before and after weighting, report the weighted average treatment effect with a bootstrap interval over 1,000 resamples, and report the three largest weights.}
\probe{Principle}{Three units carry stabilized weights above 40. Name the assumption those weights put under strain, state what their presence indicates about the covariate distributions in the two arms, and state what trimming them buys and what it costs.}
\ifield{Evidence required}{Executable code, the balance table before and after weighting, the effect with its bootstrap interval, the list of extreme weights, and a written answer to the Principle probe.}
\ifield{Level warrant}{The Procedure solution fits a logistic propensity model on the pre-treatment covariates only, forms the stabilized weights, computes standardized mean differences before and after, fits the weighted outcome model, and resamples units with replacement to obtain the interval. A defined multi-step estimation procedure on supplied data sits at Apply over Procedural knowledge. The Principle solution names positivity, states that a weight above 40 marks a unit whose covariate profile is almost absent from one arm, and states that trimming stabilizes the variance and redefines the estimand to the subpopulation with covariate overlap.}
\anchors{Weights computed from pre-treatment covariates only, balance reported before and after with all weighted differences below 0.1, the effect reported with a bootstrap interval, and the extreme weights listed.}{Effect and balance reported with the post-treatment covariate included in the propensity model, or the interval taken from the weighted regression standard error with no bootstrap.}{An unweighted regression of outcome on treatment and covariates reported as the treatment effect.}
\panchors{Names positivity, describes the covariate profile that produces an extreme weight, and states both the variance gain and the change of estimand that trimming brings.}{Treats the extreme weights as outliers to delete, or names positivity with no statement of what trimming costs.}
\diagnostic{A student who achieves balance and treats extreme weights as outliers has learned weighting as a balancing routine. The weights mark the region of covariate space where the data support a comparison, and a student who has not learned that will trim to a stable answer and report it for the whole population.}

\itier{\LvlC}{The expert memo names an unmeasured covariate that plausibly affects both treatment uptake and outcome. The decision threshold is a risk ratio of 1.2.}
\probe{Procedure}{Compute the E-value for the point estimate and for the confidence limit nearest the null, state the strength of unmeasured confounding required to move the estimate below the decision threshold, rerun the estimate with weights trimmed at the first and 99th percentiles, and decide whether the causal reading stands.}
\probe{Principle}{A reviewer proposes adjusting for a proxy of the unmeasured covariate that is present in the file. State the condition under which adjusting for that proxy reduces the bias, and state the condition under which it increases it.}
\ifield{Evidence required}{Both E-values with the computation shown, the required confounding strength compared against a named measured association, the trimmed rerun, the stated decision, and a written answer to the Principle probe.}
\ifield{Level warrant}{The Procedure solution converts the weighted estimate to a risk ratio, applies the E-value formula, compares the required confounder-outcome and confounder-treatment associations against the associations observed for measured covariates, reruns the estimate under trimming, and states a decision against the 1.2 threshold. Judging an identification claim against quantified sensitivity criteria sits at Evaluate over Conceptual knowledge. The Principle solution states that a proxy correlated with the confounder and conditionally independent of treatment given the confounder removes part of the bias, and that a proxy associated more strongly with treatment than with the outcome behaves like an instrument, in which case adjusting for it amplifies the bias from whatever confounding remains.}
\anchors{Both E-values computed, the required confounding strength compared against a named measured association, the trimmed rerun reported, and a decision stated against the threshold.}{The E-value computed for the point estimate alone, or a decision stated with no comparison to any measured association.}{The unmeasured confounder acknowledged in a limitations paragraph with no sensitivity computation.}
\panchors{States the partial-proxy condition for bias reduction and identifies instrument-like proxies as bias amplifiers.}{Answers that proxy adjustment always helps, or that it always fails, with no condition stated.}
\diagnostic{A student who computes a sensitivity analysis and still expects any proxy adjustment to help holds adjustment as monotone in the number of covariates. Bias amplification is the counterexample, and it should be re-taught with a simulated instrument-like variable that increases the bias when it enters the model.}

\ifield{AI-use condition}{Learner mode at the \LvlA{} tier. Production mode at the \LvlB{} and \LvlC{} tiers. Generative tools produce adjustment code that includes every column in the supplied file, post-treatment mediators and colliders included, and they attach causal language to regression coefficients estimated on observational data with no identification argument. The student submits the diagram, the adjustment set with the path each member blocks, and the name of at least one column in the file that must be excluded from the propensity model together with the reason for excluding it. At the \LvlC{} tier the student additionally names one error or limitation in the sensitivity analysis the tool produced, such as an E-value reported for the point estimate with none for the confidence limit, or a proxy adjustment proposed with no condition attached, and states what the corrected version gives.}
\end{instrument}

\begin{instrument}{A1\_S1\_E09 \textbullet\ Model uncertainty}
\ifield{Target}{The Model uncertainty row of Table~\ref{tab:A1_S1}.}
\ifield{Materials supplied}{A report presenting one fitted model with a 95 percent prediction interval and its exceedance record over ten periods, four written specification descriptions covering two functional forms crossed with two control sets, the common data set, and a forecast supporting a staffing decision with a threshold at 240 units together with five analytic choices each carrying two or three defensible options.}

\itier{\LvlA}{The report presents one fitted model with a 95 percent prediction interval and the record of realized values over the last ten periods.}
\probe{Procedure}{Distinguish parameter uncertainty, residual uncertainty, and specification uncertainty as they apply to this report, name the model quantity each corresponds to, and state which of the three the printed interval includes and which it excludes.}
\probe{Principle}{The realized value fell outside the interval in 3 of the last 10 periods, and the author proposes repairing the report by multiplying the interval by the factor that would have covered all ten. State what that repair delivers and what the report still cannot do afterward, and name the feature of the exceedance record that separates an interval that is too narrow from a model whose central value is displaced.}
\ifield{Evidence required}{The three sources distinguished with their model quantities named, the included and excluded sources stated, and a written answer to the Principle probe.}
\ifield{Level warrant}{The Procedure solution identifies the standard error of the fitted mean as parameter uncertainty, the residual standard deviation as residual uncertainty, and the spread across defensible model forms as specification uncertainty, then reads the prediction interval formula as containing the first two terms and none of the third. Distinguishing three defined sources against a stated formula sits at Understand over Conceptual knowledge. The Principle solution states that rescaling buys the coverage count and moves neither the point forecast nor the periods in which it failed, so the report still cannot say when the next realized value will fall outside or by how much, and that exceedances split between the two sides at irregular times indicate an understated spread while exceedances on one side or in consecutive periods indicate a displaced or drifting mean function.}
\anchors{All three sources distinguished with the model quantity for each, and the included and excluded sources named correctly.}{The three sources named with the prediction interval described as covering all uncertainty.}{Parameter uncertainty and residual uncertainty treated as one quantity.}
\panchors{States that rescaling buys the coverage count alone, and names the sign pattern or a run of consecutive exceedances as the evidence separating a narrow interval from a displaced mean function.}{Accepts the rescaled interval as the repair, or answers that the model should be refitted with no feature of the exceedance record named.}
\diagnostic{A student who names the three sources and accepts a rescaled interval as the repair treats an uncertainty statement as a coverage counter to be tuned. Which source produced the failures is what decides whether the interval or the mean function needs work, and it should be re-taught with two exceedance records carrying the same count, one alternating in sign and one running three consecutive under-predictions.}

\itier{\LvlB}{Four defensible specifications are supplied with the data set: two functional forms crossed with two control sets.}
\probe{Procedure}{Fit all four, tabulate the target coefficient with its standard error under each, compute the between-specification variance and the mean within-specification variance, and report a model-averaged estimate with both components stated separately.}
\probe{Principle}{The four estimates span a range three times the width of any single specification's confidence interval. State what would have to be true of these four specifications for that spread to be a fair estimate of specification uncertainty, and state what the spread understates when it is not.}
\ifield{Evidence required}{Executable code, the table of four estimates with standard errors, both variance components, the model-averaged estimate, and a written answer to the Principle probe.}
\ifield{Level warrant}{The Procedure solution fits the four models, collects the four estimates and standard errors, computes the mean of the estimates, the mean of the squared standard errors as the within component, and the variance of the estimates as the between component, then combines them by the total-variance identity. Comparing estimates across specifications and attributing the total variance to its components sits at Analyze over Conceptual knowledge. The Principle solution states that the four must sample the defensible specification space fairly, that two functional forms crossed with two control sets is a grid the analyst chose, and that a grid built inside one modeling family understates the spread a different family would contribute.}
\anchors{Four fits tabulated, both variance components computed, and the model-averaged estimate reported with the components kept separate.}{Four fits tabulated with the average reported under a single combined standard error.}{The best-fitting specification reported with its own standard error as the result.}
\panchors{Names representativeness of the specification set as the condition and identifies unexplored model families as the understated part.}{Treats the four as a random sample with no qualification, or answers that more specifications always give a better estimate.}
\diagnostic{A student who computes the variance decomposition and treats the four specifications as a fair sample believes that model averaging measures model uncertainty by arithmetic alone. The estimate is bounded by the specifications the analyst thought to write, and this should be re-taught by adding a fifth specification from a different family and recomputing the between component.}

\itier{\LvlC}{A forecast supports a staffing decision with a threshold at 240 units. Five analytic choices are supplied, each with two or three defensible options.}
\probe{Procedure}{Design a multiverse over the choice grid covering at least 32 specification paths, execute it, produce the specification curve ordered by the estimate, report the fraction of paths placing the forecast above the threshold, and identify the single choice whose setting flips the decision.}
\probe{Principle}{A colleague proposes summarizing the multiverse by its median path as the consensus estimate. State why the median across paths has no known sampling distribution, and state what a curve lying wholly above the threshold would settle that this one leaves open.}
\ifield{Evidence required}{The enumerated choice grid, executable code looping over it, the specification curve with the threshold marked, the fraction above the threshold, the identified flipping choice with its evidence, and a written answer to the Principle probe.}
\ifield{Level warrant}{The Procedure solution enumerates the crossed choices, wraps the pipeline in a loop over the grid, records the estimate and the decision for each path, sorts the estimates for the curve, marks which choice settings occupy the paths above the threshold, and isolates the choice with the largest decision swing. Designing an analysis over the space of one's own analytic choices sits at Create over Metacognitive knowledge. The Principle solution states that the paths share one data set and overlap in their steps, so they are neither independent nor drawn from any sampling distribution and no standard error attaches to their median, and that a curve lying wholly above the threshold would license acting on the forecast with every analytic choice left unsettled, while a curve straddling the threshold licenses nothing until the choice that moves paths across it is settled on grounds outside this data set.}
\anchors{At least 32 paths executed, the curve produced, the fraction above the threshold reported, and the flipping choice identified with evidence from the curve.}{The grid executed with fewer than the required paths, or the curve produced with no flipping choice identified.}{Three or four hand-picked specifications reported as a sensitivity analysis.}
\panchors{States that the paths are dependent and non-random so no interval attaches to their median, and states that a curve wholly above the threshold would settle the decision while a straddling curve settles nothing until the controlling choice is decided.}{Defends the median as a consensus point estimate, or rejects it with no statement of what either curve would license.}
\diagnostic{A student who runs a full multiverse and then reports its median as the answer has converted a sensitivity display into a point estimator. That move restores the single number the multiverse existed to question, and it should be re-taught by exhibiting two grids over the same data whose medians differ by more than the spread of either grid.}

\ifield{AI-use condition}{Learner mode at the \LvlA{} tier. Production mode at the \LvlB{} and \LvlC{} tiers. Generative tools return one specification stated with high confidence and leave the choices they made along the way unstated, including the imputation rule, the outlier handling, and the functional form, unless each is requested by name; they also return the confidence band for a fitted mean when a prediction interval for a new observation was requested. The student submits a written enumeration of every analytic choice the tool made, each entered as a branch of the grid, and the interval formula showing which variance terms it contains. At the \LvlC{} tier the student additionally names one analytic choice the tool left unstated and reports what the specification curve does when that choice is varied.}
\end{instrument}

\begin{instrument}{A1\_S1\_E10 \textbullet\ Experimental design}
\ifield{Target}{The Experimental design row of Table~\ref{tab:A1_S1}.}
\ifield{Materials supplied}{Three written descriptions of online experiments, a baseline conversion rate of 4.2 percent with the available daily traffic, and the full interim log of a two-arm test monitored daily and stopped at day 6 on $p = 0.031$ with a 0.7 percentage point observed lift.}

\itier{\LvlA}{Three online experiments are described. Work from the descriptions alone.}
\probe{Procedure}{Classify each of the three experiments as completely randomized, blocked, or quasi-experimental, name the unit of randomization in each, and state one comparison each design supports and one it does not.}
\probe{Principle}{Experiment C randomizes at the session level and reports an outcome measured per user, and users contribute many sessions. Name the reported quantity that is wrong and state the direction of the error.}
\ifield{Evidence required}{A table of three designs with the classification, the randomization unit, and the supported and unsupported comparison for each, together with a written answer to the Principle probe.}
\ifield{Level warrant}{The Procedure solution reads the assignment mechanism in each description, names the unit that assignment varies over, and derives the supported contrast from the level at which assignment is random. Matching descriptions to design definitions sits at Understand over Conceptual knowledge. The Principle solution states that sessions within a user are positively correlated, so a variance computed as though sessions were independent understates the true variance, the standard error comes out too small, and the false positive rate is inflated above the nominal level.}
\anchors{All three classified correctly with the randomization unit named and one supported and one unsupported comparison for each.}{All three classified correctly with the randomization unit named for two, or with the unsupported comparison omitted.}{The designs classified by their outcome metric with no assignment mechanism identified.}
\panchors{Names the standard error as the wrong quantity, states that it is too small, and attributes the error to within-user correlation.}{Names the effect estimate as biased, or calls the unit mismatch a minor issue.}
\diagnostic{A student who classifies designs correctly and cannot say what a unit mismatch does to the standard error treats the randomization unit as a bookkeeping label. That student will randomize at whichever level the system makes convenient and report inference at whichever level the metric happens to be defined.}

\itier{\LvlB}{A conversion experiment starts from a 4.2 percent baseline. The team requires 80 percent power to detect a 0.5 percentage point absolute lift at a two-sided alpha of 0.05.}
\probe{Procedure}{Compute the required sample size per arm, produce a randomization schedule over the planned run at the available daily traffic, and state the stopping rule and the analysis that will be run at the end.}
\probe{Principle}{The team asks whether the run can be halved by doubling the daily traffic allocated to the two arms. State what that change does to the validity of the estimate for an outcome with weekly seasonality, and name the design feature that protects against it.}
\ifield{Evidence required}{The sample size calculation with its inputs, the randomization schedule, the written stopping rule and end analysis, and a written answer to the Principle probe.}
\ifield{Level warrant}{The Procedure solution takes $p = 0.042$, computes the variance $p(1-p)$ for both arms, applies the two-proportion sample size formula with $z_{0.975}$ and $z_{0.80}$, obtains roughly 26,700 per arm, converts that to a run length at the available daily traffic, and writes a fixed-horizon stopping rule with the end analysis named. A defined computation followed by an executable schedule sits at Apply over Procedural knowledge. The Principle solution states that a run shorter than one full weekly cycle estimates the effect on the days included, that day of week becomes confounded with the exposure window, and that running whole weeks or blocking on day of week is the protection.}
\anchors{Sample size correct within 5 percent, the schedule covering whole weekly cycles, and the stopping rule and end analysis stated.}{Sample size correct with the schedule stated and no stopping rule, or the size computed one-sided with the choice unstated.}{A run length asserted with no power calculation, or the size computed from a relative lift treated as absolute.}
\panchors{Identifies day-of-week confounding under a shortened window and names whole-week runs or day blocking as the protection.}{Answers that traffic and time are interchangeable because only the total sample size matters.}
\diagnostic{A student who computes the sample size correctly and accepts the traffic-for-time trade has learned power as a formula over a total count. The exposure window defines the population the estimate describes, and this should be re-taught with a series carrying a weekday and weekend split and an effect estimated from a four-day run.}

\itier{\LvlC}{The test was monitored daily and stopped at day 6 on $p = 0.031$ with a 0.7 percentage point observed lift. The full interim log is supplied.}
\probe{Procedure}{Simulate the stopping procedure under the null over 10,000 runs and report the realized type I error, compute the O'Brien-Fleming boundary for the six looks taken, re-evaluate the observed result against that boundary, and decide between adopting a group-sequential design and rerunning at a fixed horizon.}
\probe{Principle}{The team argues that the early stop is harmless because the observed lift was large. State what the effect size observed at an optional stop does relative to the true effect, and name the adjustment that addresses it.}
\ifield{Evidence required}{The null simulation code with the realized error rate, the computed boundary for six looks, the re-evaluated day-6 statistic, the decision with its stated cost, and a written answer to the Principle probe.}
\ifield{Level warrant}{The Procedure solution simulates two null arms at the baseline rate, applies the same daily test at the same alpha, records the fraction of runs that ever cross, obtains a realized error near 0.15 for six looks, computes the boundary values from the spending function, compares the day-6 statistic against the day-6 boundary, and states a decision with its cost in delay. Judging a reported analysis against simulated error criteria and choosing between designs sits at Evaluate over Procedural knowledge. The Principle solution states that stopping on a threshold selects the draws where the estimate is unusually large, so the reported lift is biased upward, with the bias largest at early stops and small sample sizes, and that a median-unbiased or bias-adjusted group-sequential estimate corrects it.}
\anchors{The null simulation run with the realized error reported, the boundary computed for six looks, the observed result re-evaluated against it, and a decision stated with its cost.}{The null simulation run correctly with the boundary asserted from a table and uncomputed, or the decision stated with no cost.}{The result accepted with a note that peeking inflates error, or a Bonferroni correction applied across the six looks with no reference to their dependence.}
\panchors{States that the observed effect at an optional stop is inflated and names a median-unbiased or bias-adjusted sequential estimator.}{States that early stopping affects only the p-value, or that a large observed effect makes the stop safe.}
\diagnostic{A student who quantifies the inflated type I error and still trusts the observed lift has corrected the test and left the estimate uncorrected. That pattern produces experiment programs whose declared winners are properly controlled for false positives and whose forecast gains fail to appear in production.}

\ifield{AI-use condition}{Learner mode at the \LvlA{} tier. Production mode at the \LvlB{} and \LvlC{} tiers. Generative tools compute proportion sample sizes with the variance evaluated at 0.5 whatever baseline is supplied, which oversizes low-rate experiments by a large factor, and they apply a one-sided test with the choice unstated; they also produce monitoring code that tests at every arrival and describes it as continuous monitoring with no boundary. The student submits the power calculation reproduced by simulation and agreeing within 2 percent, the stated sidedness, and, at the \LvlC{} tier, the realized error rate of any monitoring scheme the tool proposed.}
\end{instrument}

\begin{instrument}{A1\_S1\_E11 \textbullet\ Sampling}
\ifield{Target}{The Sampling row of Table~\ref{tab:A1_S1}.}
\ifield{Materials supplied}{Four written recruitment procedures with one stated target population, a frame of 40,000 records in three strata with per-stratum standard deviations of 4, 18, and 6 and a per-unit cost for each stratum, a coverage memo documenting a group excluded from the frame, a budget funding 1,200 observations, and a training file in which the outcome occurs in 1.8 percent of records.}

\itier{\LvlA}{Four recruitment procedures are described against one stated target population. Work from the descriptions alone.}
\probe{Procedure}{Classify each of the four procedures as simple random, stratified, cluster, or convenience selection, and state the population each procedure actually estimates.}
\probe{Principle}{Two of the four procedures could be made to estimate the stated target population by applying weights, and two could not. Name the failure that weighting cannot repair, and state why.}
\ifield{Evidence required}{A table of four procedures with the classification and the actually estimated population for each, together with a written answer to the Principle probe.}
\ifield{Level warrant}{The Procedure solution matches each description against the definitions of the four designs by reading how units enter the sample, then reads the estimated population off the frame each procedure actually draws from. Matching descriptions against definitions sits at Understand over Conceptual knowledge. The Principle solution states that weights invert selection probabilities that are known and nonzero, that units absent from the frame carry selection probability zero, and that no finite weight represents them, so coverage error survives every weighting scheme.}
\anchors{All four classified correctly with the actually estimated population named for each.}{All four classified correctly with the intended target population named throughout as the estimated one.}{Two or fewer classified correctly, or the described intent taken as the estimated population.}
\panchors{Identifies coverage failure and explains that a zero selection probability cannot be inverted.}{Treats nonresponse and coverage as one problem, or answers that weighting repairs any unrepresentative sample.}
\diagnostic{A student who classifies the four designs and expects weighting to repair coverage has learned weights as a correction applied to a sample. The weight is the inverse of a selection probability, and a student who has not learned that will present a weighted convenience sample as a population estimate.}

\itier{\LvlB}{The frame holds 40,000 records in three strata with per-stratum standard deviations of 4, 18, and 6. The precision target is a standard error below 0.25 on the overall mean, and the total sample size is 900.}
\probe{Procedure}{Compute the Neyman allocation across the three strata, draw the sample, compute the design-weighted mean and its standard error with the finite population correction, and report whether the precision target is met or quantify the shortfall.}
\probe{Principle}{A colleague proposes reporting the unweighted sample mean, since every record in the frame had a nonzero chance of selection. State what the unweighted mean estimates under this allocation, and name the stratum that pulls it.}
\ifield{Evidence required}{Executable code, the allocation with its computation, the drawn sample, the weighted mean with its standard error, the verdict against the target, and a written answer to the Principle probe.}
\ifield{Level warrant}{The Procedure solution allocates $n_h \propto N_h S_h$, draws without replacement within each stratum, forms the estimator $\sum_h (N_h/N) \bar{y}_h$, computes the stratified variance $\sum_h (N_h/N)^2 S_h^2 / n_h$ with the finite population correction, and compares its square root against 0.25. A defined multi-step estimation procedure on a supplied frame sits at Apply over Procedural knowledge. The Principle solution states that the unweighted mean averages units at rates proportional to their allocation, which is proportional to $N_h S_h$ while the population weight is proportional to $N_h$, so it estimates a quantity weighted toward the high-variance second stratum.}
\anchors{Allocation, draw, weighted mean, and standard error all correct, with the target verdict or the quantified shortfall reported.}{Sample drawn correctly with the weights or the finite population correction misapplied.}{An unweighted mean reported, or one simple random sample drawn across the whole frame.}
\panchors{States that the unweighted mean is weighted by the allocation and names the high-variance stratum as over-represented.}{Answers that a nonzero selection probability makes the sample representative, or names a stratum with no reason.}
\diagnostic{A student who computes the stratified estimator correctly and accepts the unweighted mean does not hold the estimator and the design as one object. Re-teach by computing both means on the same drawn sample and displaying each against the known frame mean.}

\itier{\LvlC}{The budget funds 1,200 observations. The coverage memo documents a group excluded from the frame. The outcome occurs in 1.8 percent of records, and a classifier will be trained on the drawn sample.}
\probe{Procedure}{Design a plan combining stratified allocation with over-sampling of the positive class, stating the allocation, the over-sampling ratio, the projected standard error of the prevalence estimate, the coverage limits the frame imposes, and the nonresponse procedure.}
\probe{Principle}{Your plan over-samples the positive class. Name the quantity estimated from that sample which the over-sampling leaves unaffected, name the quantity that must be corrected before it is reported, and give the correction.}
\ifield{Evidence required}{The plan document with every listed component specified, the precision projection with its computation, the stated coverage limits, and a written answer to the Principle probe carrying the correction.}
\ifield{Level warrant}{The Procedure solution allocates across strata under the budget and the per-unit costs, sets an over-sampling ratio supplying enough positive cases for a stable fit, projects the standard error of the prevalence estimate from the design weights, reads the coverage memo to state which group the plan cannot reach, and writes a nonresponse rule. Producing an executable design under a budget and a class constraint sits at Create over Conceptual knowledge. The Principle solution states that the slope coefficients of a logistic model are invariant to outcome-dependent sampling, so log odds ratios transfer unchanged, and that the intercept and every predicted probability are shifted by $\log(\pi_1/\pi_0)$ relative to the population rates, which is corrected by subtracting that offset or by fitting with the design weights.}
\anchors{The plan is executable within budget, the allocation and over-sampling ratio are stated with reasons, the projected standard error follows from the design, and the coverage limits and nonresponse procedure are written out.}{The plan is executable with the projected standard error asserted and uncomputed, or with the nonresponse procedure absent.}{The plan reports a class-balanced training sample with no design weights and no allocation across strata.}
\panchors{Names the slope coefficients or the odds ratios as invariant, names the intercept and the predicted probabilities as requiring correction, and gives the log-ratio offset.}{States that over-sampling biases everything, or that a rebalanced sample needs no correction because the classifier is evaluated on the same sample.}
\diagnostic{A student who designs the sampling plan and cannot say which quantities the over-sampling leaves alone treats class rebalancing as a modeling convenience with no effect on what is estimated. That student will deploy a classifier whose ranking is correct and whose predicted probabilities are calibrated to the inflated base rate of the drawn sample, which is the pattern that produces usable ranks and unusable risk scores.}

\ifield{AI-use condition}{Learner mode at the \LvlA{} tier, where the unaided classification and written answer are scored. Production mode at the \LvlB{} and \LvlC{} tiers. Generative tools produce sampling code that draws correctly and then computes an unweighted mean, presenting it as a population estimate, and they apply SMOTE or random over-sampling to the full data set before the train-test split, which places synthetic copies of training records in the test set. The student submits the design weights applied in the estimator, one stratum standard error recomputed by hand, evidence that any resampling was confined to the training split, and the prevalence correction stated for anything reported as a probability. At the \LvlC{} tier the student additionally names one point at which the tool's code applies a resampling or a weight to the wrong subset, or certifies that no such point remains.}
\end{instrument}

\subsection{Mathematics}
\label{sec:A1_S2}

This sub-area covers the mathematical objects that data analysis operates
on: sets and the logic of predicates, matrices and the solvers that act on
them, derivatives and integrals, optimization algorithms, entropy and
mutual information, the probability axioms, the geometry of point clouds,
and graphs. The \LvlA{} band asks the student to read these objects
correctly: to name what a matrix product computes, to rank distributions
by entropy, to classify a graph. The \LvlC{} band asks the student to
judge whether a procedure is the right one for a case and to state the
conditions under which it fails. The misconception that most often
survives instruction is that a procedure returning a number without an
error message has returned the intended quantity. Numerical rank,
finite-sample bias, distance concentration, and three-valued logic all
produce well-formed output that answers a different question.

\subsubsection{Outcome matrix}
\label{sec:A1_S2_matrix}

\begin{landscape}
\footnotesize
\begin{longtable}{E S S S}
\caption{Student learning outcomes for Mathematics.}
\label{tab:A1_S2}\\
\toprule
\textbf{Element of the taxonomy} & \textbf{\LvlA} & \textbf{\LvlB} & \textbf{\LvlC} \\
\midrule
\endfirsthead
\multicolumn{4}{l}{\footnotesize\itshape Table \thetable\ continued from the previous page.}\\
\toprule
\textbf{Element of the taxonomy} & \textbf{\LvlA} & \textbf{\LvlB} & \textbf{\LvlC} \\
\midrule
\endhead
\midrule
\multicolumn{4}{r}{\footnotesize\itshape Continued on the next page.}\\
\endfoot
\bottomrule
\endlastfoot

\elem{Set theory and basic logic}{A1\_S2\_E01} &
Name the set operation that a stated selection condition implements, and state the cardinality of its result in terms of the operand cardinalities and the cardinality of their intersection. \bl{Remember}{Factual} &
Compute the result set of each of several predicates over a table containing nulls, and report the cardinality of each together with the count of rows returned by no predicate, with the counts reconciling to the table total. \bl{Apply}{Procedural} &
Construct a proof or a minimal counterexample for a claimed equivalence between two selection conditions over a table admitting nulls, specifying the truth assignment that decides each case and the rows on which the two conditions differ. \bl{Create}{Conceptual} \\
\midrule

\elem{Matrices and basic linear algebra}{A1\_S2\_E02} &
Distinguish conformable matrix products from non-conformable ones, state the shape of every valid result, and explain what an entry of $X^{\top}X$ holds, naming it as an inner product of two columns of $X$. \bl{Understand}{Conceptual} &
Compute a column-pivoted QR factorization of a design matrix, solve the least-squares problem it defines, and report the numerical rank at a stated tolerance together with the residual norm. \bl{Apply}{Procedural} &
Appraise a linear solver against pivoted QR and truncated singular value decomposition on coefficient stability under perturbation of a nearly collinear design, and defend a replacement with a stated rank tolerance. \bl{Evaluate}{Procedural} \\
\midrule

\elem{Calculus}{A1\_S2\_E03} &
Interpret the partial derivatives of a multivariate loss at a point, stating the sign of each, ordering points by gradient magnitude, and giving the steepest-descent direction as a normalized vector. \bl{Understand}{Conceptual} &
Compute the analytic gradient of a scalar loss and verify it against a central finite difference, reporting the step size used and the maximum relative error over randomly drawn parameter values. \bl{Apply}{Procedural} &
Construct a subgradient rule or a smoothed surrogate for a loss whose gradient check fails at its nondifferentiable points, stating the smoothing parameter and justifying the choice against the convergence trace it produces. \bl{Create}{Conceptual} \\
\midrule

\elem{Optimization - algorithm}{A1\_S2\_E04} &
Classify an optimization problem as suited to a gradient method, a derivative-free method, or a linear program, and name the property of the objective or the constraints that fixes the classification. \bl{Understand}{Conceptual} &
Diagnose each run of stochastic gradient descent under a different learning-rate schedule at a fixed evaluation budget as divergent, stalled, or converged, citing the loss and gradient-norm traces. \bl{Analyze}{Procedural} &
Formulate the constraint that an objective leaves unencoded for a problem whose unconstrained convergence behavior has been diagnosed, solve the resulting allocation subproblem as a linear program, and defend the solver choice against a derivative-free baseline on feasibility and objective value at equal budget. \bl{Create}{Conceptual} \\
\midrule

\elem{Information Theory}{A1\_S2\_E05} &
Interpret the entropy of a distribution over a fixed alphabet as a measure of uncertainty, ordering distributions by entropy without computing them and naming the maximum-entropy case with its value in bits. \bl{Understand}{Conceptual} &
Compute the mutual information between each candidate feature and a label under a stated binning, and report the ranking in bits together with the bin count and the estimator used. \bl{Apply}{Procedural} &
Critique a mutual-information feature ranking against a permutation null and the finite-sample bias of the plug-in estimator, and decide the retained feature set at a stated family-wise error rate. \bl{Evaluate}{Procedural} \\
\midrule

\elem{Probability theory}{A1\_S2\_E06} &
Classify a candidate set function on a finite sample space as a probability measure or not, naming the Kolmogorov axiom that any failing candidate violates and exhibiting the sets that show the violation. \bl{Understand}{Conceptual} &
Compute the posterior probability of a condition given a positive test result from stated sensitivity, specificity, and prevalence, and produce the posterior as a function of prevalence over a stated range. \bl{Apply}{Procedural} &
Appraise the positive predictive value of a decision rule when the deployment base rate differs from the base rate at which its operating characteristics were measured, and defend a revised threshold against a stated cost ratio. \bl{Evaluate}{Conceptual} \\
\midrule

\elem{Arithmetic and Geometry}{A1\_S2\_E07} &
Explain how coordinate scaling changes which points are nearest a query point under a stated metric, listing the nearest neighbours before and after standardization and naming the coordinate whose range fixes each ranking. \bl{Understand}{Conceptual} &
Diagnose whether nearest-neighbour retrieval separates in a high-dimensional embedding at a stated threshold, comparing the pairwise Euclidean and cosine distance distributions and reporting the relative contrast of each. \bl{Analyze}{Procedural} &
Appraise a claimed geometric structure in a high-dimensional embedding against a resampling band, a second metric, and the contrast behavior of the distances, decide whether the structure is a property of the data or an artifact of the representation, and defend the decision with the observation that would reverse it. \bl{Evaluate}{Conceptual} \\
\midrule

\elem{Graph Theory and Networks}{A1\_S2\_E08} &
Classify a graph built from relational data as directed or undirected, weighted or unweighted, and bipartite or not, naming its vertex and edge sets and counting each after deduplication. \bl{Understand}{Conceptual} &
Attribute disagreement between degree and betweenness centrality rankings to named vertices and their structural position, after computing the degree distribution, the connected components, and both centralities. \bl{Analyze}{Procedural} &
Appraise a proposed vertex removal against largest-component size, diameter, and a degree-preserving null model, and defend the proposed vertex set or a replacement against a stated damage target. \bl{Evaluate}{Procedural} \\

\end{longtable}
\end{landscape}

\subsubsection{Assessment instruments}
\label{sec:A1_S2_assess}

Every instrument in this sub-area is administered in a computing
environment with NumPy, SciPy, scikit-learn, and NetworkX installed,
together with the supplied data files and a one-page formula sheet.
Library documentation may be consulted at every tier, and the AI-use
condition closing each instrument states which tools are permitted at
which tier and what the student must verify before submitting anything a
tool produced.

\begin{instrument}{A1\_S2\_E01 \textbullet\ Set theory and basic logic}
\ifield{Target}{The Set theory and basic logic row of Table~\ref{tab:A1_S2}.}
\ifield{Materials supplied}{Two customer record sets $A$ and $B$ with a stated join key, four filter descriptions in prose, a 500-row table whose \texttt{status} column contains nulls, three mutually exclusive filter predicates stated in SQL over that table, and a recursive Python function that aggregates a nested JSON tree with a claimed postcondition.}

\itier{\LvlA}{Four record filters are described in prose over the sets $A$ and $B$. Work from the descriptions and the stated key.}
\probe{Procedure}{Name the set operation each of the four filters implements, and state the cardinality of each result in terms of $|A|$, $|B|$, and $|A \cap B|$.}
\probe{Principle}{A colleague reports $|A \cup B| = |A| + |B|$ and concludes the union was computed correctly. State what that equality establishes about $A$ and $B$, and name a data condition that would produce the equality while $A$ and $B$ in fact describe overlapping customers.}
\ifield{Evidence required}{A one-page table naming the four operations with their cardinality expressions, and a written answer to the Principle probe.}
\ifield{Level warrant}{The Procedure solution matches each prose description against the definitions of union, intersection, difference, and symmetric difference, then recalls inclusion-exclusion for each cardinality; a single recalled definition settles each case, so the tier sits at Remember over Factual knowledge whatever the stem verb suggests. The Principle solution states that the equality is equivalent to $A \cap B = \emptyset$ under the given key, and that an inconsistent key rendering (leading zeros dropped in one source, case folding applied in one source) makes the same customer two distinct elements, producing disjointness as an artifact of the key.}
\anchors{All four operations named correctly with the cardinality expression right in each case.}{Three of four named correctly, or all four correct with one cardinality expression wrong.}{Fewer than three named correctly, or cardinalities given as raw counts with no expression.}
\panchors{States that the equality is disjointness under the chosen key, and names a key-normalization defect that manufactures disjointness.}{Reads the equality as confirmation that the union code is correct, or defines disjointness without connecting it to the key.}
\diagnostic{A student who names the four operations and reads the count equality as validation is treating set membership as a property of the stored string, when membership is fixed by an equality relation on entities. Re-teach key canonicalization as the step that defines the elements before any set operation is applied, because that student will report deduplication counts that depend on the source system's formatting.}

\itier{\LvlB}{Use the supplied 500-row table. The \texttt{status} column contains nulls.}
\probe{Procedure}{Compute the result sets of the three supplied predicates, report the cardinality of each, and report the count of rows returned by none of the three, with all four counts reconciling to 500.}
\probe{Principle}{A downstream report is built from the filter \texttt{status <> 'active'} and is described as covering all non-active customers. State the population that filter actually covers, and state what changes about that coverage if the ingestion job starts writing the empty string where it previously wrote null.}
\ifield{Evidence required}{Executable query or code, the four counts with the reconciliation shown, and a written answer to the Principle probe.}
\ifield{Level warrant}{The Procedure solution runs three predicates, takes the complement of their union by an anti-join or a boolean mask, and reconciles the counts against the row total, which is a defined multi-step procedure on supplied data and sits at Apply over Procedural knowledge. The Principle solution states that the filter covers rows whose status is recorded and differs from \texttt{active}, that null rows evaluate to unknown and are dropped by \texttt{WHERE}, and that the empty string is a recorded value satisfying the inequality, so those rows enter the report with no change to the query text.}
\anchors{All three result sets correct, the unreturned count correct, and the four counts reconcile to 500.}{Result sets correct and the unreturned count wrong or missing, or the reconciliation not shown.}{Result sets computed as complements of each other, with the null rows assigned to one of them.}
\panchors{Names the covered population as rows with a recorded status and states that the empty string silently enlarges the report.}{Says the filter covers all non-active customers, or mentions nulls without stating the effect of the ingestion change.}
\diagnostic{A student who reconciles the counts and still describes the filter as covering all non-active customers reads \texttt{WHERE} as a boolean partition of the table and treats null as a value, when null yields the absence of a truth value. Re-teach the three-valued truth tables and require an explicit \texttt{IS NULL} branch in any filter used for reconciliation, because that student will produce two reports whose totals silently omit the same rows.}

\itier{\LvlC}{Two selection conditions over the table from the previous tier are claimed equivalent by a colleague, and three of the columns they compare admit nulls.}
\probe{Procedure}{Construct a proof of the claimed equivalence under three-valued logic, or a minimal counterexample. State the truth assignment that decides each case, and for a counterexample give the smallest table exhibiting it together with the rows on which the two conditions return different results.}
\probe{Principle}{Evaluated against the supplied table, the two conditions select exactly the same rows. State what that agreement establishes about the claim and what it leaves open, and name the property the columns would have to carry for the agreement on this table to settle the claim.}
\ifield{Evidence required}{The proof or the minimal counterexample with its truth assignments, the smallest witnessing table and its differing rows where a counterexample is given, and a written answer to the Principle probe.}
\ifield{Level warrant}{The Procedure solution enumerates the truth values each condition can take over true, false, and unknown, works out how the surrounding connectives propagate unknown, and either shows the two conditions agree under every assignment or exhibits an assignment where they part; it then realizes that assignment as the smallest table with a null in the deciding column. The argument is composed by the student, no stored template supplies the case analysis, and the choice of which column to make null is the student's own, so the tier sits at Create over Conceptual knowledge. The Principle solution states that agreement on one finite instance shows only that this instance contains no counterexample, while equivalence is a claim over every instance the schema admits, so the observation is consistent with the claim and does not establish it. It names the property that would close the gap: if the three columns were declared not null, every condition would evaluate in two-valued logic and the unknown cases could not arise, so agreement over a table covering the remaining assignments would settle it.}
\anchors{The case analysis covers true, false, and unknown for every compared column, the propagation of unknown through the connectives is correct, and the conclusion is either a proof over all assignments or a counterexample realized as a concrete table with its differing rows identified.}{The analysis is present and treats unknown as false, or a counterexample is asserted without the witnessing table or without naming the differing rows.}{The two conditions are compared under two-valued logic only, or the equivalence is settled by evaluating both against the supplied table.}
\panchors{States that agreement on one instance leaves the general claim open because equivalence quantifies over all admissible instances, and names a not-null declaration on the compared columns as the property that would collapse the logic to two values and let an instance settle it.}{Reads the agreement as proof of equivalence, or objects that the table is too small without saying what property would make any table sufficient.}
\diagnostic{A student who builds a correct three-valued case analysis and then accepts agreement on the supplied table as proof is treating a query as something tested, when equivalence is something claimed, and has not held it as a statement quantified over instances. Re-teach by handing that student two conditions that agree on every row of a supplied table and differ on one row it does not contain.}

\ifield{AI-use condition}{Learner mode at the \LvlA{} tier, where the student's unaided naming and written answer are scored. Production mode is permitted at the \LvlB{} and \LvlC{} tiers. Generative tools produce filter code that runs without error and drops null rows from both a predicate and its stated complement, and they produce induction arguments whose recursive step is fluent and applies the hypothesis to a term that is not smaller in any stated ordering, which is a circular argument in correct prose form. The student submits a verification record showing the count reconciliation against the table total, and, at the \LvlC{} tier, the ordering quoted from the tool's argument together with one specific error or limitation found and named.}
\end{instrument}

\begin{instrument}{A1\_S2\_E02 \textbullet\ Matrices and basic linear algebra}
\ifield{Target}{The Matrices and basic linear algebra row of Table~\ref{tab:A1_S2}.}
\ifield{Materials supplied}{A $2000 \times 12$ design matrix $X$ with named columns, two of which have sample correlation $0.9997$, a response vector $y$, a reference implementation that computes $(X^{\top}X)^{-1}X^{\top}y$, a perturbation harness, a truncated-SVD solver with a settable rank cut, and printed shapes for four candidate matrix products.}

\itier{\LvlA}{Four candidate matrix products are printed with the shapes of $X$, $y$, and an auxiliary matrix $W$. Work from the shapes alone.}
\probe{Procedure}{Identify which of the four products are conformable, state the shape of each valid result, and name the quantity held in entry $(j,k)$ of $X^{\top}X$ and in entry $j$ of $X^{\top}y$.}
\probe{Principle}{Column 5 of $X$ is replaced by twice itself. State which entries of $X^{\top}X$ change, state whether the least-squares fitted values change, and say what those two answers together establish about which property of $X$ the product $X^{\top}X$ records.}
\ifield{Evidence required}{A conformability table with shapes, the two entry descriptions, and a written answer to the Principle probe.}
\ifield{Level warrant}{The Procedure solution applies the conformability rule to four shape pairs and reads the matrix-product definition to describe each entry as an inner product of two columns, which is interpretation against a definition and sits at Understand over Conceptual knowledge. The Principle solution states that row 5 and column 5 of $X^{\top}X$ scale by $2$ and entry $(5,5)$ by $4$, that the fitted values are unchanged because the column space of $X$ is unchanged and the fit is the orthogonal projection of $y$ onto that space, and that $X^{\top}X$ therefore records a choice of basis while the projection records the subspace.}
\anchors{All four conformability judgments correct with shapes, and both entry descriptions correct.}{Conformability correct and one entry described as a raw sum or left unnamed.}{Conformability judged from the column names with the shapes ignored, or entries described only as ``the product''.}
\panchors{States that fitted values are unchanged because the column space is unchanged, and separates the basis-dependent Gram matrix from the basis-independent projection.}{Says the fit changes because the coefficients change, or lists the changed entries without addressing the fitted values.}
\diagnostic{A student who multiplies shapes correctly and expects the fit to change under rescaling identifies $X^{\top}X$ with the model and does not hold it as the Gram matrix of one chosen basis for a single subspace. Re-teach column space and orthogonal projection before the solver tier, because that student will read every coefficient change caused by a unit conversion as a change in what the model predicts.}

\itier{\LvlB}{Use the supplied $X$ and $y$. Two columns are nearly collinear.}
\probe{Procedure}{Compute a column-pivoted QR factorization of $X$, report the diagonal of $R$, declare the numerical rank at a stated tolerance, solve the least-squares problem on the retained columns, and report the residual norm to three significant figures with a condition-number estimate.}
\probe{Principle}{The normal-equation solution and your QR solution agree to six digits on this matrix. Give a modification of $X$ under which they would disagree, state roughly how many digits each method loses, and name the quantity that fixes the difference.}
\ifield{Evidence required}{Executable code, the printed diagonal of $R$, the declared rank with its tolerance, the residual norm, the condition estimate, and a written answer to the Principle probe.}
\ifield{Level warrant}{The Procedure solution calls a pivoted QR routine, inspects the decay of $|R_{ii}|$, selects a tolerance, back-substitutes on the leading block, and computes the residual and condition estimate, which is a defined multi-step numerical procedure on supplied data and sits at Apply over Procedural knowledge. The Principle solution states that forming $X^{\top}X$ squares the condition number, so a modification raising $\kappa_2(X)$ to about $10^{8}$ leaves QR losing about eight digits and the normal equations losing about sixteen in double precision, and names $\kappa_2(X)$ as the quantity that fixes the difference.}
\anchors{Pivoted QR run, the rank declared with an explicit tolerance, and the residual norm and condition estimate both correct.}{Factorization and solve correct, and the rank declared without a stated tolerance or the condition estimate omitted.}{An unpivoted factorization used and described as rank-revealing, or the rank read off the printed column count.}
\panchors{Names $\kappa_2(X^{\top}X) = \kappa_2(X)^2$ and gives a digit count for each method under a stated conditioning.}{Says the normal equations are less accurate without naming the squaring, or attributes the difference to the library implementation.}
\diagnostic{A student who runs pivoted QR correctly and cannot state the squaring of the condition number is treating the solver as an interchangeable library call. Re-teach the conditioning argument with a Hilbert-matrix demonstration, because that student will write \texttt{inv(X.T @ X) @ X.T @ y} in production whenever it reads more directly than the factorization.}

\itier{\LvlC}{The reference pipeline forms the normal equations. The perturbation harness and a truncated-SVD implementation are supplied.}
\probe{Procedure}{Run all three solvers across 200 replicates under a $10^{-6}$ relative perturbation of the two collinear columns, report the coefficient standard deviation, residual norm, and runtime for each, decide which solver the pipeline should use, and state the rank tolerance the decision assumes.}
\probe{Principle}{Someone proposes reporting the truncated-SVD coefficients as the estimated effects of the two collinear predictors. State what the minimum-norm property does to the effect attributed to each of those two columns, and give a reporting requirement under which the pivoted-QR coefficient vector is the wrong answer.}
\ifield{Evidence required}{A comparison table over the 200 replicates, a written decision with the rank tolerance stated, and a written answer to the Principle probe.}
\ifield{Level warrant}{The Procedure solution runs three solvers under a controlled perturbation, measures stability and accuracy against stated criteria, and defends one against the measurements, which is judgment against evidence and sits at Evaluate over Procedural knowledge. The Principle solution states that the minimum-norm rule distributes the shared component of the two collinear columns across both, in proportion to their loadings on the retained singular directions, so each reported coefficient is a fraction of one common effect and neither is the effect of its own predictor, and that the pivoted-QR vector fails any requirement of stability under column reordering, since pivoting assigns the whole shared effect to whichever of the two columns it retains and a perturbation of the size studied here flips that choice.}
\anchors{All three solvers run across the replicates, the three criteria reported, the decision follows the measurements, and the rank tolerance is stated.}{The comparison is complete and the decision is asserted without reference to the measured coefficient variability, or the tolerance is left implicit.}{One solver run and the others described from documentation, or the perturbation study replaced by a single fit.}
\panchors{States that the minimum-norm rule splits one shared effect across the two collinear columns so neither coefficient is that predictor's effect, and names a reporting requirement that the pivot order would break.}{Calls the truncated SVD more accurate, or treats the coefficient difference as a numerical error to be reduced.}
\diagnostic{A student who produces the comparison table and cannot say what the coefficient disagreement means is treating truncation as a numerical repair, and truncation changes the estimand. Re-teach the minimum-norm solution as a different target quantity, because that student will report coefficients from a truncated SVD as the effects of the named predictors.}

\ifield{AI-use condition}{Learner mode at the \LvlA{} tier, where the student's unaided conformability table and written answer are scored. Production mode is permitted at the \LvlB{} and \LvlC{} tiers. Generative tools emit \texttt{np.linalg.inv(X.T @ X) @ X.T @ y} as the default least-squares recipe, emit \texttt{np.linalg.qr}, which has no pivoting mode, while describing the output as rank-revealing, and emit \texttt{einsum} subscript strings that transpose two tensor axes and return a result of the correct shape holding the wrong quantity. The student submits a verification record showing the residual norm recomputed from the returned coefficients, the declared rank checked against the singular-value spectrum, and, at the \LvlC{} tier, one specific error or limitation found in the tool's solver recommendation and named.}
\end{instrument}

\begin{instrument}{A1\_S2\_E03 \textbullet\ Calculus}
\ifield{Target}{The Calculus row of Table~\ref{tab:A1_S2}.}
\ifield{Materials supplied}{A contour plot of a two-parameter loss surface with three marked points, a Python module containing a scalar loss on two parameters with no gradient implementation, a central-difference checker with a configurable step, and a second loss containing a ReLU activation and an $L_1$ penalty.}

\itier{\LvlA}{Use the contour plot. Points A, B, and C are marked, and C sits where both partial derivatives are zero.}
\probe{Procedure}{State the sign of each partial derivative at A and at B, rank the three points by gradient magnitude, and give the unit direction of steepest descent at A.}
\probe{Principle}{At C both partial derivatives are zero. State the three distinct situations consistent with that observation, and name the object whose properties distinguish them.}
\ifield{Evidence required}{A marked-up copy of the contour plot with signs and the descent direction drawn, the ranking, and a written answer to the Principle probe.}
\ifield{Level warrant}{The Procedure solution reads contour orientation for the signs, reads contour spacing for the magnitudes, and forms the negative gradient normalized to unit length, which is interpretation of a representation against the definition of the partial derivative and sits at Understand over Conceptual knowledge. The Principle solution names local minimum, local maximum, and saddle point, and names the Hessian, with the signs of its eigenvalues distinguishing the three and a zero eigenvalue leaving the test inconclusive.}
\anchors{All four signs correct, the ranking correct, and the descent direction normalized and pointing down the gradient.}{Signs correct and the ranking wrong, or the direction given without normalization or with the sign reversed.}{Signs read from the axis labels with the contour orientation ignored, or fewer than three signs correct.}
\panchors{Names minimum, maximum, and saddle, and names the Hessian eigenvalue signs as what separates them.}{Names only a minimum, or names the three cases without naming the second-order object.}
\diagnostic{A student who reads the contour map correctly and lists only a minimum for the zero-gradient point holds a one-dimensional picture of stationarity. Re-teach the Hessian and the saddle before the optimization element, because that student will report convergence on the basis of a small gradient norm alone.}

\itier{\LvlB}{Use the supplied loss module and the central-difference checker.}
\probe{Procedure}{Derive the analytic gradient of the supplied loss, implement it, and run the central-difference check at $h=10^{-5}$ over ten random parameter draws, reporting the maximum relative error and a pass or fail at the $10^{-6}$ threshold.}
\probe{Principle}{The check passes at $h=10^{-5}$ and fails at $h=10^{-9}$. State which error term dominates at each step size, and state what the failure at $10^{-9}$ does and does not establish about the analytic gradient.}
\ifield{Evidence required}{The derivation, the gradient implementation, the checker output across the ten draws with the maximum relative error, and a written answer to the Principle probe.}
\ifield{Level warrant}{The Procedure solution differentiates a composite expression by the chain rule, implements the result, runs the checker, and computes a relative error against a stated threshold, which is a defined procedure applied to supplied content and sits at Apply over Procedural knowledge. The Principle solution states that truncation error of order $h^2$ dominates at large $h$, that floating-point cancellation of order $\varepsilon/h$ dominates at small $h$ so the total error is minimized near $h \approx \varepsilon^{1/3}$, and that the failure at $10^{-9}$ is a property of the difference approximation and establishes nothing about the analytic gradient.}
\anchors{The gradient is derived correctly, implemented, and the check reports a maximum relative error below $10^{-6}$ across all ten draws.}{The gradient is correct in one component and wrong in the other, or the check is run at a single parameter value.}{The gradient is asserted without derivation, or the checker output is reported without a relative error.}
\panchors{Names truncation and cancellation as the two competing terms and states that the small-$h$ failure carries no information about the analytic gradient.}{Reads the small-$h$ failure as evidence of a bug in the gradient, or says only that $h$ was too small.}
\diagnostic{A student who passes the check and cannot separate truncation from cancellation will read every finite-difference disagreement as a defect in the derivative. Re-teach the total-error curve as a function of $h$ with its minimum, because that student will rewrite a correct gradient repeatedly while chasing an error the step size produced.}

\itier{\LvlC}{Use the second loss. Its gradient check fails at exactly the parameter values where the ReLU argument or a coefficient is zero.}
\probe{Procedure}{Locate the non-differentiable set, construct a subgradient rule or a smoothed surrogate with a stated smoothing parameter $\mu$, and report the convergence trace before and after the change under a fixed step schedule.}
\probe{Principle}{Your smoothed surrogate makes the finite-difference check pass everywhere. State what the passing check now establishes about the minimizer of the original objective, name the quantity that bounds the gap in original objective value between the two minimizers, and state whether that same quantity bounds the distance between their locations.}
\ifield{Evidence required}{The non-differentiable set characterized, the subgradient rule or surrogate with $\mu$ stated, the two convergence traces, and a written answer to the Principle probe.}
\ifield{Level warrant}{The Procedure solution designs a replacement for a non-differentiable term, selects a smoothing parameter, and defends it against measured convergence behavior, which is composition of a new object under constraints and sits at Create over Conceptual knowledge. The Principle solution states that the check now verifies the surrogate's own gradient and says nothing about the original objective's stationary points; that Huber smoothing of $|x|$ satisfies $\sup_x |f_{\mu} - f| \le \mu/2$, so the surrogate minimizer is within $\mu$ of optimal in original objective value by the standard sandwich $f(x_{\mu}^{*}) \le f_{\mu}(x_{\mu}^{*}) + \mu/2 \le f_{\mu}(x^{*}) + \mu/2 \le f(x^{*}) + \mu$; that this controls the objective value and does not bound the distance between the minimizers, because a uniformly small perturbation of a nearly flat objective can move the argmin arbitrarily far, and a location bound requires strong convexity or another curvature condition that is not supplied here; and that exact zeros in the $L_1$ solution are lost because the surrogate has no kink at the origin.}
\anchors{The non-differentiable set is characterized exactly, the rule or surrogate is stated with $\mu$, and both convergence traces are reported under the same schedule.}{The surrogate works and $\mu$ is chosen without justification, or only the post-change trace is reported.}{The kinks are removed by clipping the gradient to zero, or the failure is reported without locating the non-differentiable set.}
\panchors{States that the check now certifies the surrogate only, names the uniform bound in $\mu$ as what controls the gap in objective value, and states that it does not bound the distance between the minimizers without a curvature condition such as strong convexity.}{Says the smoothed loss is now correct, names $\mu$ as a tuning parameter with no bound attached, or uses the uniform bound to claim control of the distance between the two minimizers.}
\diagnostic{A student who builds a working smoothed loss and cannot state that the exact sparsity of the $L_1$ solution is gone has treated non-differentiability as a numerical inconvenience, and the kink at the origin is a defining property of the estimator. Re-teach the correspondence between the kink at the origin and exact-zero coefficients, because that student will report a smoothed model as a sparse one and count coefficients of size $10^{-9}$ as selected.}

\ifield{AI-use condition}{Learner mode at the \LvlA{} tier, where the student's unaided plot reading and written answer are scored. Production mode is permitted at the \LvlB{} and \LvlC{} tiers. Generative tools produce analytic gradients that omit one chain-rule factor or one constant while the code runs and the training loss still decreases, and they propose $h = 10^{-8}$ for finite-difference checking with no reference to cancellation. The student submits a verification record showing the check run across a sweep of $h$ with the minimizing step reported, at least one partial derivative confirmed by hand, and, at the \LvlC{} tier, one specific error or limitation found in the tool's proposed surrogate and named.}
\end{instrument}

\begin{instrument}{A1\_S2\_E04 \textbullet\ Optimization - algorithm}
\ifield{Target}{The Optimization - algorithm row of Table~\ref{tab:A1_S2}.}
\ifield{Materials supplied}{Four optimization problems described in prose, a convex logistic objective over 50{,}000 rows with a reference optimum, three learning-rate schedules, a nonconvex objective whose training run stalls, a capacity-constrained allocation case stated in prose with fourteen options, a linear-programming solver, and a Nelder-Mead implementation.}

\itier{\LvlA}{Four optimization problems are described in prose. Work from the descriptions.}
\probe{Procedure}{Classify each of the four problems as suited to a gradient method, a derivative-free method, or a linear program, and name the property of the objective or the constraints that fixes each classification.}
\probe{Principle}{Each of the three method families reports a solution when it terminates. State which family returns a point that can be certified globally optimal and what supplies the certificate, and state what each of the other two reports in place of one.}
\ifield{Evidence required}{A four-row classification table with the deciding property named for each problem, and a written answer to the Principle probe.}
\ifield{Level warrant}{The Procedure solution matches each description against the preconditions of the three method families: linearity of objective and constraints for the linear program, availability and cost of a gradient for the first-order method, and evaluation cost with low dimension for the derivative-free method. Matching descriptions against stated preconditions sits at Understand over Conceptual knowledge. The Principle solution states that the linear program returns a primal solution together with dual values whose objective agrees with the primal objective, and that this agreement certifies optimality over the whole feasible region; that a gradient method reports only that the gradient norm fell below a tolerance, which certifies approximate stationarity and is satisfied by saddle points and by local minima; and that a derivative-free method reports only that its simplex diameter fell below a tolerance, which records that no sampled neighbour was better and says nothing about the objective between the sampled points.}
\anchors{All four classified correctly with the deciding property named for each.}{Three of four classified correctly, or all four correct with one deciding property missing or generic.}{Fewer than three correct, or the classifications are asserted with no property named.}
\panchors{Names the linear program as the family carrying a certificate, names the matching dual objective as what supplies it, and reports the gradient-norm and simplex-diameter tolerances as what the other two return.}{Treats a small gradient norm as proof of optimality, or asserts that the linear program is exact without naming the dual certificate.}
\diagnostic{A student who classifies the four problems correctly and cannot say which family certifies optimality reads every solver's termination message as proof that the returned point is the best feasible one. Re-teach the difference between a stationarity tolerance and a duality certificate before the stochastic gradient tier, because that student will report a stalled nonconvex run as solved and will quote its objective value as the optimum.}

\itier{\LvlB}{Use the convex logistic objective, batch size 128, twenty epochs, and the three supplied schedules: constant $0.5$, constant $0.001$, and $c/\sqrt{t}$ with $c$ as given.}
\probe{Procedure}{Execute minibatch stochastic gradient descent under each schedule, produce loss and gradient-norm traces, classify each run as divergent, stalled, or converged, and report the final suboptimality against the supplied reference optimum.}
\probe{Principle}{Raising the batch size from 128 to 1024 with the learning rate unchanged reduces the variance of the gradient estimate and improves the loss curve. State what a run at full-batch size would no longer be able to do, and name the property of the objective that decides whether that loss matters here.}
\ifield{Evidence required}{Executable code, three pairs of traces, the three classifications with the trace features that support them, the suboptimality figures, and a written answer to the Principle probe.}
\ifield{Level warrant}{The Procedure solution runs three configurations, then attributes each outcome to a feature of its trace: a loss increasing without bound under the constant $0.5$ schedule, a gradient norm remaining large with the loss nearly flat under the constant $0.001$ schedule, and a decaying gradient norm under $c/\sqrt{t}$. Attributing outcomes to causes within supplied data sits at Analyze over Procedural knowledge. The Principle solution states that full-batch descent removes the gradient noise that lets iterates leave saddle points and shallow basins, and that convexity decides whether this matters: on the supplied convex objective there is one minimum and the noise buys only cheaper steps, while on a nonconvex objective the noise changes which point the run reaches.}
\anchors{All three runs executed, each classified correctly, and every classification supported by a named trace feature and a suboptimality figure.}{All three run and classified, with the supporting trace feature absent for one, or the reference optimum not used.}{One schedule run and the others predicted from theory, or the classifications given without traces.}
\panchors{Names the escape from saddles and shallow basins as what the noise provides, and names convexity as the property that decides whether it matters.}{Says larger batches are always better, or says noise is harmful with no condition attached.}
\diagnostic{A student who labels the divergent run correctly and cannot say what the gradient noise provides is treating stochastic gradient descent as a cheap approximation to full-batch descent. Re-teach the stochastic-approximation step conditions and the role of the noise, because that student will raise the batch size to the full data set at the first sign of instability and then report a nonconvex model as converged.}

\itier{\LvlC}{The nonconvex run stalls and the allocation case carries a capacity constraint the objective does not encode. The linear-programming solver and the Nelder-Mead implementation are supplied at equal evaluation budget.}
\probe{Procedure}{Formulate the constrained problem with decision variables, objective, and constraints written explicitly, solve the allocation subproblem as a linear program, report the optimal value, the active constraints, and the shadow price of the binding capacity, and compare against a penalized Nelder-Mead run at the same budget on feasibility and objective value.}
\probe{Principle}{The linear program assigns zero to eleven of the fourteen options. Someone proposes adding a small quadratic term to spread the allocation. State the property of the linear program that produces the zeros, and state what changes about the shadow prices once the quadratic term is present.}
\ifield{Evidence required}{The written formulation, the solver output with active constraints and shadow prices, the Nelder-Mead comparison at equal budget, a defended solver choice, and a written answer to the Principle probe.}
\ifield{Level warrant}{The Procedure solution composes a formulation that did not exist in the supplied materials, chooses the decision variables and the constraint encoding, then measures two solvers against feasibility and objective value, which sits at Create over Conceptual knowledge. The Principle solution states that linearity of the objective places an optimum at an extreme point of the feasible polytope, so a basic feasible solution has at most as many nonzeros as binding constraints, and that a strictly convex term moves the optimum off the vertex, so the dual values become local Karush-Kuhn-Tucker multipliers and stop being constant over a range of the right-hand side.}
\anchors{The formulation is explicit and feasible, the linear program solves, the active constraints and shadow prices are reported, and the Nelder-Mead comparison is run at the stated equal budget.}{The formulation and solve are correct, and the shadow prices are omitted or the comparison budgets differ.}{The constraint is imposed by clipping the solution after the fact, or the formulation omits the capacity constraint entirely.}
\panchors{Names the extreme-point property as the source of the zeros and states that the quadratic term ends the constant-over-a-range reading of the duals.}{Calls the sparse allocation a solver artifact, or adds the quadratic term without addressing the duals.}
\diagnostic{A student who formulates and solves the linear program correctly and cannot explain the vertex solution reads the sparse allocation as a numerical artifact. Re-teach the extreme-point characterization and the count of nonzeros in a basic feasible solution, because that student will add regularization to conceal a correct answer and then report shadow prices that no longer have the interpretation the report claims for them.}

\ifield{AI-use condition}{Learner mode at the \LvlA{} tier, where the student's unaided classification and written answer are scored. Production mode is permitted at the \LvlB{} and \LvlC{} tiers. Generative tools emit training loops that call the optimizer's \texttt{step()} without \texttt{zero\_grad()}, so gradients accumulate across minibatches and the run trains against a shifted objective while the loss still decreases; they propose Adam with default parameters for constrained problems where the constraint is never encoded; and they write linear programs with an inequality reversed, after which the solver returns an optimum for the wrong feasible region. The student submits a verification record showing a feasibility audit of every constraint against the reported solution, the learning-rate sweep across all three schedules, and, at the \LvlC{} tier, one specific error or limitation found in the tool's formulation and named.}
\end{instrument}

\begin{instrument}{A1\_S2\_E05 \textbullet\ Information Theory}
\ifield{Target}{The Information Theory row of Table~\ref{tab:A1_S2}.}
\ifield{Materials supplied}{Three empirical distributions over a common four-symbol alphabet, a 5000-row labelled data set with ten candidate features including one column that is unique per row, a plug-in mutual-information estimator, a nearest-neighbour estimator, a label-permutation harness, and a downstream classifier with a fixed validation split.}

\itier{\LvlA}{Three distributions over the alphabet $\{a,b,c,d\}$ are printed. Two of them place equal mass on two symbols and zero on the others, on different pairs.}
\probe{Procedure}{Rank the three distributions by entropy without computing, identify the maximum-entropy case and state its value in bits, and state the entropy of a degenerate distribution on this alphabet.}
\probe{Principle}{Two of the distributions have the same entropy and place their mass on different symbols. State what an optimal code built for one would cost per symbol when applied to the other, and name the quantity that measures the excess.}
\ifield{Evidence required}{The ranking with the maximum and degenerate values stated, and a written answer to the Principle probe.}
\ifield{Level warrant}{The Procedure solution orders the distributions by concentration of mass against the definition of entropy, recalls that the uniform distribution on four symbols attains $\log_2 4 = 2$ bits, and states that a point mass has entropy zero, which is interpretation against a definition and sits at Understand over Conceptual knowledge. The Principle solution states that the mismatched code costs the cross-entropy $H(p,q)$ per symbol, that the excess over $H(p)$ is the Kullback-Leibler divergence $D(p\|q)$, and that with disjoint supports the divergence is unbounded so the code cannot encode the observed symbols at all.}
\anchors{The two distributions supported on different symbol pairs are reported as tied, the maximum is identified as the uniform case at 2 bits, and the degenerate case is given as 0 bits.}{The ordering is correct including the tie, and one of the two reference values is wrong or given without units.}{The two tied distributions are ordered one above the other, or the ordering is asserted with neither reference value stated in bits.}
\panchors{Names cross-entropy as the cost and the Kullback-Leibler divergence as the excess, with the disjoint-support case addressed.}{Says the code would be inefficient without naming a quantity, or restates the definition of entropy.}
\diagnostic{A student who ranks entropies correctly and cannot name the cost of a mismatched code is treating entropy as a spread statistic of a histogram and does not hold the code-length reading. Re-teach entropy as expected code length before mutual information, because that student will interpret an entropy difference between two columns as a difference in their usefulness for prediction.}

\itier{\LvlB}{Use the 5000-row labelled data set and the stated binning. One column is unique per row.}
\probe{Procedure}{Estimate the mutual information between each of the ten features and the label under the stated binning, report the full ranking with the bin count and the estimator named, and report the estimate obtained for the unique-per-row column.}
\probe{Principle}{The unique-per-row column ranks first. State whether that ranking is evidence that the column carries information about the label, and name the property of the plug-in estimator that produces the result.}
\ifield{Evidence required}{Executable code, the ranked table with bin count and estimator named, the estimate for the unique column, and a written answer to the Principle probe.}
\ifield{Level warrant}{The Procedure solution discretizes each feature, builds a contingency table against the label, and evaluates the plug-in mutual information from the cell counts, which is a defined estimation procedure applied to supplied data and sits at Apply over Procedural knowledge. The Principle solution states that the ranking is not evidence, that the plug-in estimator has an upward finite-sample bias of roughly $(|\mathcal{X}|-1)(|\mathcal{Y}|-1)/(2N)$ nats which grows with the number of occupied cells, and that a column with one distinct value per row drives the estimate toward $H(Y)$ for any labelling, including a random one.}
\anchors{All ten estimates computed, the ranking reported with bin count and estimator named, and the unique column's estimate reported.}{The estimates are computed and the binning or the estimator is left unstated, or the unique column is silently dropped.}{The estimator is applied to continuous features without discretization or with the default treatment of each distinct value as a symbol.}
\panchors{States that the ranking is an artifact and names the upward bias growing with the occupied-cell count.}{Says the column is a leak or an identifier without naming an estimator property, or accepts the ranking.}
\diagnostic{A student who computes the ranking correctly and reads the unique column as informative does not hold the estimator's dependence on the number of occupied cells. Re-teach the finite-sample bias against a permutation null, because that student will select high-cardinality columns in every screen they run and will report identifiers as the strongest predictors.}

\itier{\LvlC}{The \LvlB{} ranking, the permutation harness, and a downstream classifier are supplied.}
\probe{Procedure}{Run 500 label permutations per feature, report the null distribution and the bias-corrected estimate for each, decide which features are retained at a stated family-wise error rate, and defend the retained set against the downstream classifier's validation performance.}
\probe{Principle}{Feature A and feature B each have mutual information near zero with the label, and together they determine the label exactly. State the structure that produces this, and state what it implies about any screen that ranks features one at a time.}
\ifield{Evidence required}{The permutation nulls, the corrected estimates, the retained set with the error rate stated, the validation comparison, and a written answer to the Principle probe.}
\ifield{Level warrant}{The Procedure solution builds an empirical null per feature, corrects for multiplicity across ten tests, sets a retention rule, and judges the result against a second measurement, which is appraisal against stated criteria and sits at Evaluate over Procedural knowledge. The Principle solution names the parity or exclusive-or structure, states that $I(A;Y)$ and $I(B;Y)$ are both zero while $I(A,B;Y)$ equals $H(Y)$, and concludes that univariate screening has a blind spot no improvement of the estimator removes, since the deficiency is in the marginal quantity being estimated.}
\anchors{The permutation nulls are built per feature, multiplicity is handled at a stated rate, the retained set follows the rule, and the validation comparison is reported.}{The permutations are run and the multiplicity correction is omitted, or the retained set is chosen by a threshold not derived from the null.}{The bias correction is applied without a null, or the retention is decided from the raw ranking.}
\panchors{Names the parity structure with zero marginal and maximal joint mutual information, and states that univariate screening cannot detect it.}{Says interactions can be missed without giving the structure, or proposes a better estimator as the remedy.}
\diagnostic{A student who runs the permutation correction and cannot construct the parity case believes a corrected univariate screen is a complete filter. Re-teach the chain rule for mutual information and the interaction term, because that student will drop a pair of columns that jointly determine the outcome and will report the screen as exhaustive.}

\ifield{AI-use condition}{Learner mode at the \LvlA{} tier, where the student's unaided ranking and written answer are scored. Production mode is permitted at the \LvlB{} and \LvlC{} tiers. Generative tools return \texttt{sklearn.metrics.mutual\_info\_score} applied to continuous columns, where each distinct floating-point value becomes its own symbol and the estimate approaches $H(Y)$ for any continuous input; they also report values produced in nats while labelling the axis in bits, which shifts every number by a factor of $\ln 2$. The student submits a verification record naming the logarithm base, the binning or the neighbour count $k$ of the estimator used, the permutation null for at least one feature, and, at the \LvlC{} tier, one specific error or limitation found in the tool's screening recommendation and named.}
\end{instrument}

\begin{instrument}{A1\_S2\_E06 \textbullet\ Probability theory}
\ifield{Target}{The Probability theory row of Table~\ref{tab:A1_S2}.}
\ifield{Materials supplied}{A finite sample space with three candidate set functions defined on its subsets, a screening test whose sensitivity is $0.95$ and specificity $0.90$ at the current cutoff, with both tabulated at four candidate cutoffs, prevalence values from $0.001$ to $0.10$, a deployment log from a site whose confirmed case rate is $0.004$, and a stated cost ratio of one missed case to twelve false alerts.}

\itier{\LvlA}{Three candidate set functions are defined on the subsets of a finite sample space. Work from the definitions.}
\probe{Procedure}{Identify which of the three is a probability measure, and for each of the other two name the axiom it violates and exhibit the sets that show the violation.}
\probe{Principle}{A colleague defines a probability on the unit interval by assigning probability zero to each point and concludes that the total probability is zero. Name the axiom their argument misapplies, and state the condition that axiom requires.}
\ifield{Evidence required}{A three-row table with the verdict, the violated axiom, and the witnessing sets, and a written answer to the Principle probe.}
\ifield{Level warrant}{The Procedure solution checks each candidate against non-negativity, normalization, and finite additivity on the given subsets, then produces the specific pair of disjoint sets whose measures fail to add, which is verification against stated axioms and sits at Understand over Conceptual knowledge. The Principle solution states that countable additivity applies to countable collections of disjoint sets, that the unit interval is uncountable, and that summing point masses over an uncountable index set is not licensed by the axiom.}
\anchors{The measure is identified correctly and both violations are named with witnessing sets exhibited.}{The measure is identified and one violation is named without witnessing sets.}{The verdicts are asserted with no axiom named, or normalization alone is checked.}
\panchors{Names countable additivity and states the countability condition it requires.}{Says the argument is wrong because the interval is continuous, without naming the axiom or the countability restriction.}
\diagnostic{A student who checks the axioms on finite tables and still sums over an uncountable index set holds the axioms as a checklist for discrete cases. Re-teach the countability restriction alongside the uniform distribution before conditional probability, because that student will read a density value as a probability and will report densities above one as errors in the code.}

\itier{\LvlB}{Use the stated sensitivity, specificity, and the three prevalences $0.001$, $0.01$, and $0.10$.}
\probe{Procedure}{Compute the posterior probability of the condition given a positive result at each of the three prevalences, report each to three decimals, and produce the posterior curve across the full prevalence range.}
\probe{Principle}{A colleague proposes retesting every positive with the same assay and treating two positives as confirmation, multiplying the two likelihood ratios. State the assumption that multiplication requires, and name a mechanism in this assay that would violate it.}
\ifield{Evidence required}{The three posteriors to three decimals, the plotted curve, and a written answer to the Principle probe.}
\ifield{Level warrant}{The Procedure solution substitutes into $P(D \mid +) = \pi\,P(+\mid D) / [\pi\,P(+\mid D) + (1-\pi)\,P(+\mid \bar D)]$ at three values of $\pi$ and evaluates it across a grid, which is a defined computation on supplied quantities and sits at Apply over Procedural knowledge. The Principle solution states that multiplying the two likelihood ratios requires the two results to be independent conditional on disease status, and names a subject-level mechanism in this assay that breaks the condition: a cross-reacting substance in one person's sample, or an analyte level sitting just above the cutoff, persists into the second draw, so the two errors are positively correlated and the second positive raises the posterior by far less than the independent product reports.}
\anchors{All three posteriors correct to three decimals and the curve produced across the stated range.}{The posteriors are correct at two prevalences, or the curve is produced without the tabulated values.}{The posterior is reported as the sensitivity, or the prevalence is omitted from the computation.}
\panchors{Names conditional independence given disease status as the required assumption and gives a subject-level mechanism that correlates the two results.}{Multiplies the likelihood ratios with no assumption stated, or says only that a repeated test is more reliable.}
\diagnostic{A student who computes the posteriors correctly and multiplies two positives as independent evidence holds sensitivity and specificity as fixed properties of the device and does not hold them as conditional distributions whose errors can repeat within one subject. Re-teach conditional independence with a natural-frequency tree over 10{,}000 cases carrying a persistent false-positive group, because that student will report a confirmed positive at several times the posterior the correlated calculation gives.}

\itier{\LvlC}{The operating characteristics were measured in a development population with base rate $0.08$. The deployment site's confirmed case rate is $0.004$. The cost ratio and the deployment log are supplied.}
\probe{Procedure}{Estimate the positive predictive value at the deployment base rate, compute the expected cost per 10{,}000 cases at the current threshold and at three alternatives, and decide a threshold, reporting its positive predictive value, its recall, and its expected cost.}
\probe{Principle}{A colleague argues that sensitivity and specificity are properties of the classifier and therefore transfer to the new population unchanged, so no revalidation is needed. State the condition under which that argument is correct, and name a mechanism at this deployment site that violates it.}
\ifield{Evidence required}{The deployment positive predictive value with its derivation, the cost table across four thresholds, the threshold decision with its three reported quantities, and a written answer to the Principle probe.}
\ifield{Level warrant}{The Procedure solution recomputes the posterior at the deployment base rate, converts each threshold into expected cost under the stated ratio, and defends one threshold against the cost table, which is appraisal against stated criteria and sits at Evaluate over Conceptual knowledge. The Principle solution states that the transfer argument holds under prior shift, where $P(X \mid Y)$ is unchanged and only $P(Y)$ moves, and names a mechanism at this site that changes $P(X \mid Y)$: a different measurement instrument for the feature, or a case mix within the positive class shifted toward milder presentations, either of which changes sensitivity itself.}
\anchors{The deployment positive predictive value is derived from the base rate, four thresholds are costed under the stated ratio, and the decision follows the cost table with all three quantities reported.}{The positive predictive value is correct and the cost comparison covers fewer than the four thresholds, or recall is omitted from the decision.}{The development positive predictive value is carried over unchanged, or the threshold is chosen by accuracy.}
\panchors{Names prior shift as the condition under which the characteristics transfer, and names a site mechanism that changes the class-conditional distribution.}{Accepts the transfer argument, or rejects it by asserting that all metrics are population-dependent without naming the condition.}
\diagnostic{A student who recomputes the positive predictive value correctly and accepts the transfer argument holds prior shift as the only kind of distribution shift. Re-teach the separation of prior shift from covariate shift and from concept shift, because that student will re-derive deployment thresholds from stale operating characteristics and will report an expected cost that has no basis in the deployment population.}

\ifield{AI-use condition}{Learner mode at the \LvlA{} tier, where the student's unaided axiom check and written answer are scored. Production mode is permitted at the \LvlB{} and \LvlC{} tiers. Generative tools produce fluent Bayes derivations that substitute $P(+\mid D)$ for $P(D \mid +)$ at one step and return a posterior close to the sensitivity, reproducing the base-rate fallacy in correct notation, and they report an accuracy above ninety percent for a rule that never fires against a base rate of $0.004$. The student submits a verification record showing one posterior recomputed from a natural-frequency table of 10{,}000 cases with all four cell counts printed, and, at the \LvlC{} tier, one specific error or limitation found in the tool's threshold recommendation and named.}
\end{instrument}

\begin{instrument}{A1\_S2\_E07 \textbullet\ Arithmetic and Geometry}
\ifield{Target}{The Arithmetic and Geometry row of Table~\ref{tab:A1_S2}.}
\ifield{Materials supplied}{Twelve points with coordinates in years and in dollars, printed raw and standardized, a $5000 \times 200$ embedding matrix with labels, a point cloud of 600 points sampled with noise from an annulus, a Vietoris-Rips persistence diagram computed from it, a bootstrap confidence band, and a correlation-distance implementation.}

\itier{\LvlA}{Twelve points are printed with age in years and income in dollars, both raw and standardized. Point P is marked.}
\probe{Procedure}{Name the three points nearest P under raw Euclidean distance and the three nearest under standardized Euclidean distance, and state which coordinate determines the ranking in each case.}
\probe{Principle}{Standardization changes the neighbour ranking. State what standardization assumes about the two coordinates that raw Euclidean distance does not assume, and give a data set on which the raw metric is the correct choice.}
\ifield{Evidence required}{The two neighbour lists with the deciding coordinate named for each, and a written answer to the Principle probe.}
\ifield{Level warrant}{The Procedure solution reads the two printed coordinate tables and observes that the dollar coordinate, whose range is four orders of magnitude larger than the range in years, settles the raw ranking on its own, so the raw neighbour list reduces to an ordering by income, while after standardization the two coordinates contribute comparably and the list changes; recognizing which coordinate governs an ordering is interpretation against the definition of the metric and sits at Understand over Conceptual knowledge. The Principle solution states that standardization asserts one sample standard deviation of income and one of age are equally important, so it imposes a metric derived from the sample's spread, and names a case where the raw metric is correct: coordinates already in a common physical unit, such as positions in metres or spectral channels in a common intensity unit, where rescaling by column would distort a real geometry.}
\anchors{Both neighbour lists correct and the deciding coordinate named for each.}{One list correct, or both correct with the deciding coordinate unnamed.}{The lists are read off one coordinate only, or the standardized list repeats the raw list.}
\panchors{States the equal-importance assumption standardization imposes and gives a case where the raw metric is correct.}{Says standardization puts variables on the same scale without stating what that asserts, or treats it as always required.}
\diagnostic{A student who orders the neighbours correctly under both metrics and still treats standardization as a mandatory preprocessing step does not hold the metric as a modelling choice. Re-teach the unit argument, because that student will standardize the coordinates of a spatial data set column by column and destroy the geometry the analysis is built on.}

\itier{\LvlB}{Use the $5000 \times 200$ embedding matrix and the stated retrieval threshold.}
\probe{Procedure}{Compute the pairwise Euclidean and cosine distance distributions, report the mean, the standard deviation, and the relative contrast $(d_{\max}-d_{\min})/d_{\min}$ for each, and diagnose whether ten-nearest-neighbour retrieval separates at the stated threshold.}
\probe{Principle}{The relative contrast improves after the embedding is projected to twenty dimensions by principal components, and a colleague concludes the projection removed noise. Give a second explanation consistent with the same measurement, and name the control that separates the two.}
\ifield{Evidence required}{Executable code, the two distance distributions with all three statistics, the retrieval diagnosis against the threshold, and a written answer to the Principle probe.}
\ifield{Level warrant}{The Procedure solution computes two distance matrices, summarizes each, evaluates the contrast ratio, and attributes the retrieval outcome to the measured contrast at the stated threshold, which is attribution within supplied data and sits at Analyze over Procedural knowledge. The Principle solution states that relative contrast increases under any reduction of dimension because distance concentration is itself dimension-dependent, so the improvement is not evidence about noise, and names the control: repeat the measurement under a random projection to the same twenty dimensions, and judge the representations by retrieval accuracy against the labels, since contrast alone cannot separate the two explanations.}
\anchors{Both distance distributions computed with mean, standard deviation, and contrast reported, and the retrieval diagnosis stated against the threshold.}{Both distributions computed and the contrast reported for one metric only, or the threshold comparison omitted.}{One metric computed and the other described from documentation, or contrast reported without the distance summaries.}
\panchors{Names the dimension dependence of concentration as the alternative and names a random-projection control at equal dimension.}{Agrees that the projection removed noise, or proposes checking more components without a control.}
\diagnostic{A student who computes the contrast statistics and reads any improvement as denoising is using contrast as a quality measure of the representation. Re-teach the dimension dependence of concentration with a random-projection control, because that student will justify every reduction step by a contrast gain and will never test the representation against the labels.}

\itier{\LvlC}{The embedding from the Core diagnosis with its Euclidean and cosine contrast measurements, a Vietoris-Rips persistence diagram over that embedding carrying one long $H_1$ bar, a bootstrap band built by resampling the embedded points, a correlation-distance implementation, and a colleague's claim that the embedding contains a genuine loop are supplied.}
\probe{Procedure}{Appraise the loop claim. Weigh the persistence of the candidate feature against the bootstrap band, the agreement of the diagrams under the second metric measured by the bottleneck distance, and the relative contrast you measured in the Core diagnosis; state the criterion you adopt for retaining the claim and why you weight those three sources as you do; decide whether the loop is a property of the data or an artifact of the metric and the scaling; and state the observation that would reverse your decision.}
\probe{Principle}{The candidate feature lies above the bootstrap band under both metrics. State what that establishes about the loop and what it leaves open, given how the band was constructed, and name the null model that would settle what the band cannot.}
\ifield{Evidence required}{The annotated diagram with the band, the second diagram with the metric named and the bottleneck distance, the stated retention criterion with its weighting of the three evidence sources, the decision with its reversal condition, and a written answer to the Principle probe.}
\ifield{Level warrant}{The Procedure solution has no fixed answer, because the three evidence sources can disagree and the student must choose how to trade them. It reads the persistence against the band, recomputes under correlation distance and reads the bottleneck distance as a measure of how far the claim depends on the metric, and brings in the Core contrast measurements, which bear on whether distances in this embedding are informative enough for any topological summary to mean something. A student who weights metric-stability first retains the loop only when the bottleneck distance is small; a student who weights contrast first rejects it whenever the relative contrast is near zero, since a diagram computed on distances that barely separate carries little information whatever the band says. Choosing among defensible criteria, deciding under evidence that does not point one way, defending the weighting, and naming a reversal condition sits at Evaluate over Conceptual knowledge. The Principle solution states that the band is built by resampling the embedded points, so exceeding it establishes that the feature is stable under resampling of this sample and is not an artifact of which points were drawn. It leaves open whether the loop is a property of the population and whether the embedding procedure induced it, because the band conditions on one fixed embedding and never varies it. Settling that requires a null that re-runs the entire pipeline, embedding included, on data generated without a loop, and compares the observed persistence against the resulting distribution.}
\anchors{The three evidence sources are weighed, the retention criterion is stated before the decision, the decision follows from the criterion, and the reversal condition names an observation that could actually be made.}{A decision is reached with the criterion left implicit, or the criterion is stated and one of the three evidence sources goes unused.}{The feature is retained because it is the longest bar, the band is applied by eye with no criterion, or no metric and no maximum filtration radius are stated.}
\panchors{States that the band certifies stability under resampling of the embedded points only, that it conditions on one fixed embedding and so cannot separate a loop in the data from one the embedding induced, and names a null that re-runs the embedding on loop-free data as what would settle it.}{Reads exceeding the band as establishing that the loop is real, treats the band as a significance test on the population, or answers by restating how the bootstrap was computed.}
\diagnostic{A student who retains the feature because it clears the band has taken a resampling band as a test against the population, when it varies only which of the fixed embedded points were drawn. Re-teach by building the band on an embedding of loop-free data and showing a long bar clear it, because that student will report topological structure that the embedding manufactured.}

\ifield{AI-use condition}{Learner mode at the \LvlA{} tier, where the student's unaided neighbour lists and written answer are scored. Production mode is permitted at the \LvlB{} and \LvlC{} tiers. Generative tools emit distance code that standardizes coordinates by default without stating the assumption, describe cosine and Euclidean distance as interchangeable while omitting that $d^2 = 2(1-\cos)$ holds only for unit-norm vectors, and emit persistent-homology calls that compute $H_1$ on a subsample and report bar lengths with the maximum filtration radius left at a default that truncates the diagram. The student submits a verification record naming the metric, the normalization applied, the maximum filtration radius, one pairwise distance recomputed by hand, and, at the \LvlC{} tier, one specific error or limitation found in the tool's topological output and named.}
\end{instrument}

\begin{instrument}{A1\_S2\_E08 \textbullet\ Graph Theory and Networks}
\ifield{Target}{The Graph Theory and Networks row of Table~\ref{tab:A1_S2}.}
\ifield{Materials supplied}{Four relational data sets described in prose (an email log, an author-paper table, a customer-product purchase table, and a road-segment table), a co-purchase edge list with 12{,}000 vertices and 50{,}000 edges, a supply network with capacities, ten vertices proposed for removal, a damage target stated as the fraction of source-sink pairs to be cut, and a degree-preserving rewiring generator.}

\itier{\LvlA}{Four relational data sets are described in prose. One is supplied as a table with printed row counts.}
\probe{Procedure}{For each data set, state the vertex set and the edge set, classify the graph as directed or undirected, weighted or unweighted, and bipartite or not, and report $|V|$ and $|E|$ for the supplied table.}
\probe{Principle}{The author-paper table is turned into an author-author graph by connecting every pair of authors on the same paper. State what the resulting edge weights count, and state what the bipartite representation retains that the projection discards.}
\ifield{Evidence required}{A four-row classification table with vertex and edge sets named, the counts for the supplied table, and a written answer to the Principle probe.}
\ifield{Level warrant}{The Procedure solution matches each description against the definitions of directedness, weighting, and bipartiteness, then counts distinct entities and distinct relations in the supplied table, which is classification against stated definitions and sits at Understand over Conceptual knowledge. The Principle solution states that the projection turns a paper with $k$ authors into a $k$-clique contributing $\binom{k}{2}$ edges, so a single twenty-author paper adds 190 edges and raises degrees and the clustering coefficient by construction, and that the bipartite form retains which paper produced which edge, so the projection cannot separate two authors with five joint papers from two who appeared once on a large one unless the weight is defined to carry that count.}
\anchors{All four classified on all three attributes with vertex and edge sets named, and $|V|$ and $|E|$ correct for the supplied table.}{Three of four fully classified, or all four classified with one attribute missing throughout.}{Vertices and edges named without the classification, or the counts taken from the file's row count without deduplication.}
\panchors{States the clique artifact with the $\binom{k}{2}$ count and names the paper identity as what the projection discards.}{Says the projection loses information without naming the clique effect, or treats the projection as lossless.}
\diagnostic{A student who classifies the four data sets correctly and cannot state what a bipartite projection does to clustering is reading a graph as a picture of the data. Re-teach the projection and its clique artifact, because that student will report a high clustering coefficient as a finding about collaboration when the projection guarantees the value.}

\itier{\LvlB}{Use the co-purchase edge list. The graph is not connected.}
\probe{Procedure}{Compute the degree distribution reporting mean, maximum, and the share of degree-one vertices, report the number of connected components and the size of the largest, compute degree centrality and betweenness centrality, and attribute the disagreement between the two top-ten rankings to named vertices and their structural position.}
\probe{Principle}{Betweenness counts shortest paths only, splitting each pair's count evenly across ties. Name the assumption about traffic that this counting rule encodes, and state which vertices of your top ten lose rank first if the traffic here in fact spreads over routes one hop longer.}
\ifield{Evidence required}{Executable code, the degree summary, the component report, both top-ten rankings, the written attribution, and a written answer to the Principle probe.}
\ifield{Level warrant}{The Procedure solution computes two centralities and then attributes the ranking disagreement to specific vertices that lie on the paths joining dense regions while holding low degree, which is decomposition and attribution within supplied data and sits at Analyze over Procedural knowledge. The Principle solution states that the counting rule assumes every pair's traffic uses the shortest routes and divides evenly among the tied ones, and that under one-hop-longer routing the vertices holding a unique shortest path between two dense regions lose rank first, since the all-or-nothing count had given them the entire flow of every pair they separate, while their neighbours on the alternative routes gain; a current-flow or random-walk betweenness encodes a different transport model and returns a different ranking.}
\anchors{The degree summary, component report, and both rankings are correct, and the disagreement is attributed to named vertices with their position described.}{Both rankings computed and the attribution given in general terms without naming vertices.}{Betweenness computed on the whole graph as if connected, or one centrality reported and the other omitted.}
\panchors{Names the shortest-path routing assumption with its even split across ties, and states that the vertices holding a unique shortest path between dense regions lose rank first.}{Says betweenness is an approximation with no routing assumption named, or names an alternative measure without saying whose rank moves.}
\diagnostic{A student who produces both rankings and cannot name the routing assumption reads a centrality value as a measured property of the network, when it is the output of a transport model the analyst chose. Re-teach the shortest-path counting rule beside current-flow betweenness on the same graph, because that student will rank vertices for a network whose traffic is known to be routed otherwise and will defend an intervention on vertices the traffic never crosses.}

\itier{\LvlC}{The supply network, the ten vertices proposed for removal, the stated damage target, and the degree-preserving rewiring generator are supplied.}
\probe{Procedure}{Simulate the removal, report the size of the largest remaining component, the change in its diameter, and the fraction of source-sink pairs still connected, repeat the removal on 500 degree-preserving rewirings and report where the observed damage falls in that null distribution, then decide whether the intervention meets the damage target and propose a replacement vertex set if it does not.}
\probe{Principle}{The observed damage sits at the fiftieth percentile of the degree-preserving null. State what that placement does and does not establish about explanations of the damage, and name a graph property the null model does not preserve that could still contribute to it.}
\ifield{Evidence required}{The three post-removal measurements, the null distribution with the observed percentile, the decision against the damage target, any replacement set with its measurements, and a written answer to the Principle probe.}
\ifield{Level warrant}{The Procedure solution measures an intervention against three stated criteria, builds a null that holds the degree sequence fixed, and defends a decision against both, which is appraisal against explicit criteria and sits at Evaluate over Procedural knowledge. The Principle solution states that a median placement establishes only the absence of detected damage beyond what the degree sequence alone already produces, so the data supply no evidence for an additional mechanism, and that it does not rule one out, because a contributing mechanism offset by another or small relative to the null spread yields the same median placement. It then names properties the configuration model discards: degree assortativity, clustering, and community structure, together with its admission of self-loops and multi-edges, any of which could contribute without moving the observed percentile.}
\anchors{All three measurements reported, the null built over 500 rewirings with the observed percentile stated, and the decision follows the damage target.}{The measurements and the null are produced and the decision is asserted without reference to the target, or fewer than the stated rewirings are run.}{The removal is simulated with no null model, or the null is generated by uniform random rewiring that does not preserve degrees.}
\panchors{States that the median placement shows no damage beyond what the degree sequence already produces and stops short of ruling out an additional mechanism, giving offsetting effects or effects within the null spread as the reason, and names assortativity, clustering, or community structure as unpreserved.}{Reads the median placement as ruling out every explanation beyond the degree sequence, reads it as a null result of the experiment, or names the null model without saying what it holds fixed.}
\diagnostic{A student who runs the null model and cannot say what a median result rules out is treating the null as a significance stamp. Re-teach the null model as a statement of which structure is held fixed, because that student will report every centrality-guided intervention as effective without asking whether the degree sequence alone already accounts for the damage.}

\ifield{AI-use condition}{Learner mode at the \LvlA{} tier, where the student's unaided classification and written answer are scored. Production mode is permitted at the \LvlB{} and \LvlC{} tiers. Generative tools build graphs with \texttt{nx.Graph()} when the source data is directed, merging reciprocal edges and halving the edge count without warning; they call \texttt{nx.betweenness\_centrality} on graphs of this size without the sampling parameter \texttt{k}, producing a run that does not finish in the session, then propose a value of \texttt{k} with no statement of the resulting sampling error; and they report \texttt{nx.average\_clustering} on a bipartite projection as a substantive finding. The student submits a verification record showing $|V|$ and $|E|$ reconciled against the raw file, the directedness stated explicitly, the sampling parameter and its error reported for any approximate centrality, and, at the \LvlC{} tier, one specific error or limitation found in the tool's intervention analysis and named.}
\end{instrument}

\subsection{Data Analytics}
\label{sec:A1_S3}

This sub-area covers what an analyst does with data after it is collected
and stored: examining it graphically, describing distributions and
relationships, reasoning about conditional and spatial structure,
reporting findings in figures, and building the predictive systems that
data mining, machine learning, and deep learning supply. At the \LvlA{}
band the student reads a supplied figure, statistic, or system description
and states what it reports and what it assumes. At the \LvlC{} band the
student judges whether a reported result supports the decision it is
offered for, designs the analysis or the evaluation that would settle the
question, and states the conditions under which the method fails. One
misconception survives most instruction: that a procedure executed
correctly yields a result meaning what its name suggests. Correlation,
importance, accuracy, confidence, and lift each carry a definition
narrower than the claim students attach to them.

\subsubsection{Outcome matrix}
\label{sec:A1_S3_matrix}

\begin{landscape}
\footnotesize
\begin{longtable}{E S S S}
\caption{Student learning outcomes for Data Analytics.}
\label{tab:A1_S3}\\
\toprule
\textbf{Element of the taxonomy} & \textbf{\LvlA} & \textbf{\LvlB} & \textbf{\LvlC} \\
\midrule
\endfirsthead
\multicolumn{4}{l}{\footnotesize\itshape Table \thetable\ continued from the previous page.}\\
\toprule
\textbf{Element of the taxonomy} & \textbf{\LvlA} & \textbf{\LvlB} & \textbf{\LvlC} \\
\midrule
\endhead
\midrule
\multicolumn{4}{r}{\footnotesize\itshape Continued on the next page.}\\
\endfoot
\bottomrule
\endlastfoot

\elem{Exploratory Analysis}{A1\_S3\_E01} &
Interpret a standard exploratory display and state the one data property it reports, naming a property of the same data that no display of that kind reports. \bl{Understand}{Conceptual} &
Diagnose data defects in a raw operational table through a structured exploratory pass, naming for each defect the display that exhibits it and the later analysis it would corrupt. \bl{Analyze}{Procedural} &
Audit an exploratory sequence for decisions fixed after the outcome was seen, and decide which of the resulting claims may enter a confirmatory analysis unchanged. \bl{Evaluate}{Metacognitive} \\
\midrule

\elem{Variable Distributions}{A1\_S3\_E02} &
Interpret a distribution of scores across the levels of a factor for modality, skew, and boundary effects, and state which measure of center it supports, citing the graphical feature that settles the choice. \bl{Understand}{Conceptual} &
Compute per-level empirical distribution functions, kernel densities under a stated bandwidth rule, and pairwise Kolmogorov-Smirnov statistics, and report which levels differ in location and which differ in shape. \bl{Apply}{Procedural} &
Appraise a comparison of level means against the distributional features that invalidate it, decide the summary a stated use requires, and defend that summary against the use. \bl{Evaluate}{Conceptual} \\
\midrule

\elem{Scatter Plots}{A1\_S3\_E03} &
Interpret a scatter plot for direction, form, and strength, and identify the display feature that would make a summary correlation misreport the relationship shown. \bl{Understand}{Conceptual} &
Produce a density-resolving scatter display with a smoother, a bootstrap band, and faceting on a conditioning variable, and report where the relationship changes slope in each facet. \bl{Apply}{Procedural} &
Design the scatter display that would falsify a stated claim about a bivariate relationship if the claim were false, stating the encoding, the conditioning variable, and the aggregation that would conceal the effect. \bl{Create}{Metacognitive} \\
\midrule

\elem{Correlation Analysis}{A1\_S3\_E04} &
Classify which correlation coefficient a variable pair admits from its measurement scale and its scatter, and state one property of the relationship that the chosen coefficient cannot detect. \bl{Understand}{Conceptual} &
Compute a correlation matrix under a stated coefficient and documented missing-data handling, and report interval estimates for named pairs together with multiplicity control across every pair tested. \bl{Apply}{Procedural} &
Audit a causal claim resting on an association using partial correlation and a sensitivity analysis, decide whether the association survives adjustment, and state the confounding the data cannot resolve. \bl{Evaluate}{Conceptual} \\
\midrule

\elem{Conditional Probability}{A1\_S3\_E05} &
Identify in a two-way classification table the counts and margins forming each conditional probability and the joint probability, and state which question each of those quantities answers. \bl{Remember}{Factual} &
Compute predictive values from sensitivity, specificity, and prevalence by Bayes' rule, produce the equivalent natural-frequency representation, and report how the predictive values move as prevalence changes. \bl{Apply}{Procedural} &
Design a multi-stage screening protocol for a stated prevalence and cost ratio, specifying each stage's operating point and the action taken at every joint outcome, justified against that cost ratio. \bl{Create}{Conceptual} \\
\midrule

\elem{Spatial Analysis}{A1\_S3\_E06} &
Interpret the metadata of a spatial layer to state its geometry type, its coordinate reference system with units, and its join key, and identify the operations a stated projection would return wrongly. \bl{Understand}{Conceptual} &
Execute the reprojection and spatial join of a point layer onto areal units, compute rates against a stated denominator, map them under a stated classification, and report global and local Moran's I with a permutation p-value. \bl{Apply}{Procedural} &
Design a spatial analysis end to end, specifying areal unit, rate denominator, weights matrix, smoothing, and significance procedure, and justify each choice against the named artifact it controls. \bl{Create}{Metacognitive} \\
\midrule

\elem{Data Visualization}{A1\_S3\_E07} &
Explain which visual channel carries the quantity in a graphic, state the reader operation that channel demands, and name the misreading the channel invites. \bl{Understand}{Conceptual} &
Compare alternative encodings of one quantitative finding with its uncertainty by producing each under a single color scale verified against a color-deficiency simulation, and report the reader operation each demands. \bl{Analyze}{Procedural} &
Design the single graphic that carries a finding with its uncertainty to a stated decision, state in advance the misreading it must prevent, and justify each encoding, baseline, and annotation against that misreading. \bl{Create}{Metacognitive} \\
\midrule

\elem{Artificial Intelligence}{A1\_S3\_E08} &
Classify a deployed system by the capability it delivers, and state its input representation, its output type, and the signal that trained or configured it. \bl{Understand}{Conceptual} &
Decompose a reported benchmark score into task definition, evaluation distribution, and metric, recompute it under the deployment population's class balance, and identify the claims the score does not support. \bl{Analyze}{Conceptual} &
Appraise candidate approaches to a stated requirement against accuracy, latency, cost per call, auditability, and failure visibility, decide among them, and defend the decision with the condition that would reverse it. \bl{Evaluate}{Metacognitive} \\
\midrule

\elem{Classical AI}{A1\_S3\_E09} &
Classify a deterministic reasoning system by its state representation and its search strategy, and state the condition under which it terminates. \bl{Understand}{Conceptual} &
Execute forward chaining over a rule base under a stated conflict-resolution policy, produce the cycle-by-cycle trace with match set and working-memory delta, then encode a stated policy change as rules and report the changed trace. \bl{Apply}{Procedural} &
Appraise a rule-based system and a learned alternative for the same task against determinism, explainability, maintenance cost, and coverage of unseen input, decide between them, and defend the decision. \bl{Evaluate}{Conceptual} \\
\midrule

\elem{Modern AI/Data Driven AI}{A1\_S3\_E10} &
Explain for a data-driven system the loss actually minimized in training, the data it was minimized over, and one gap between that objective and the capability the deployment claims. \bl{Understand}{Conceptual} &
Diagnose the failure types of a generated-output system by computing annotator agreement, recomputing rated performance with its standard error, and cross-tabulating the automatic metric against the human ratings. \bl{Analyze}{Conceptual} &
Design an acceptance evaluation for a stated task and cost per failure class, specifying the failure taxonomy, the stratified sample with per-stratum rates, the review protocol, and criteria derived from those costs. \bl{Create}{Metacognitive} \\
\midrule

\elem{Machine Learning}{A1\_S3\_E11} &
Classify a learning problem as supervised, unsupervised, or reinforcement learning, and state its target, its loss, and the source of its learning signal. \bl{Understand}{Conceptual} &
Implement nested cross-validation with splits that respect grouping and time order, tune a hyperparameter in the inner loop, and report the outer estimate with its interval and no unit shared across folds. \bl{Apply}{Procedural} &
Appraise whether data volume, model class, or label quality is the binding constraint on a fitted model, decide, and defend the decision with a quantitative reading of the learning curve and the train-validation gap. \bl{Evaluate}{Conceptual} \\
\midrule

\elem{Classical ML}{A1\_S3\_E12} &
Interpret the coefficients and importance measures a fitted model reports, state the inductive bias of its family, and identify the feature structure that makes those reported quantities unreadable. \bl{Understand}{Conceptual} &
Fit a cross-validated regularized linear model and a gradient-boosted tree on mixed-type features under one protocol, and report the selected penalty, held-out discrimination and calibration, and permutation importance against a permutation null band. \bl{Apply}{Procedural} &
Appraise models of equal held-out performance against their extrapolation behavior outside the training range and a stated monotonicity requirement, decide between them, and defend the choice with each model's out-of-range prediction. \bl{Evaluate}{Conceptual} \\
\midrule

\elem{Deep Learning}{A1\_S3\_E13} &
Interpret an architecture specification to state what each layer computes, the tensor shape and parameter count at each stage, and which layers hold no learnable parameters. \bl{Understand}{Conceptual} &
Execute a stated training schedule, log per-epoch losses and per-layer gradient norms, diagnose the optimization pathology those logs exhibit, apply the matching remedy, and report the measured change. \bl{Apply}{Procedural} &
Audit a trained network's learned representation with saliency and an input-replacement intervention, decide whether the network uses the intended signal, and defend the verdict against its benchmark performance. \bl{Evaluate}{Metacognitive} \\
\midrule

\elem{NLP}{A1\_S3\_E14} &
Distinguish the preprocessing operations that produce alternative representations of one text, and state for each representation a query it answers and a query whose information it has discarded. \bl{Understand}{Conceptual} &
Fit a sparse linear text classifier and fine-tune a pretrained transformer under one split, and report per-class F1, the confusion matrix, and the highest-weight features for each class. \bl{Apply}{Procedural} &
Audit a text classifier against named linguistic failure classes and subgroup performance, decide for each between data, model, and scoping remedies, and state the residual harm each decision leaves. \bl{Evaluate}{Metacognitive} \\
\midrule

\elem{Uncertainty Quantification/Characterization}{A1\_S3\_E15} &
Classify an uncertainty source as aleatory or epistemic, and state whether additional observations reduce it and what else would. \bl{Understand}{Conceptual} &
Execute Monte Carlo propagation of input uncertainty through a simulator at a stated sample size, and report the output mean and tail quantiles with bootstrap intervals and the first-order and total Sobol indices with theirs. \bl{Apply}{Procedural} &
Appraise an uncertainty budget against the discretization and model-form terms it omits, quantify those terms from the available convergence and validation evidence, and decide whether a stated requirement is met. \bl{Evaluate}{Conceptual} \\
\midrule

\elem{Data Mining}{A1\_S3\_E16} &
Classify a mining task by the output object it produces, and state the input table shape it requires and the parameter that controls the size of that output. \bl{Understand}{Conceptual} &
Execute frequent itemset mining and rule generation at stated minimum support and confidence thresholds, and report the itemset and rule counts at each stage with the highest-leverage rules and their absolute support. \bl{Apply}{Procedural} &
Audit mined rules presented as findings against search multiplicity, consequent base rates, and the process that generated the data, decide which justify an intervention, and specify the experiment that would license the claim. \bl{Evaluate}{Conceptual} \\

\end{longtable}
\end{landscape}

\subsubsection{Assessment instruments}
\label{sec:A1_S3_assess}

Every instrument in this sub-area is administered on a machine carrying
the standard analysis stack, with the data sets, code, and documents named
in its Materials field supplied locally and no network access to any other
data source. Students may consult library documentation and their own
notes, and generative tools are barred at the \LvlA{} tier, where the
unaided statement is what gets scored, permitted for execution at the
\LvlB{} tier against a written verification record, and permitted in
production mode at the \LvlC{} tier, where the student owes at least one
named error or limitation found in the tool's output.

\begin{instrument}{A1\_S3\_E01 \textbullet\ Exploratory Analysis}
\ifield{Target}{The Exploratory Analysis row of Table~\ref{tab:A1_S3}.}
\ifield{Materials supplied}{A raw operational table of 8{,}400 admissions records with twelve variables of mixed type, carrying 6 percent missingness on one variable, a sentinel value of $-999$ in a numeric field, and 140 duplicated primary keys; four exploratory figures already drawn on a second data set; an exploratory report written by a prior analyst, the model specification it produced, and the held-out result that contradicts the report's principal claim.}

\itier{\LvlA}{Four exploratory figures for one data set are supplied: a histogram, a boxplot, a scatter matrix, and a missingness map. Work from the figures alone.}
\probe{Procedure}{State the single data property each figure reports, read one specific value or feature off each, and name one property of the data set that none of the four figures reports.}
\probe{Principle}{The analyst concludes from the boxplot that the variable contains fourteen outliers. State the assumption about the distribution that the whisker rule is calibrated to, and say what a count of fourteen would mean if the variable were lognormal with no contaminated values at all.}
\ifield{Evidence required}{A one-page figure reading with the property named and one value cited per figure, the missing-property statement, and a written answer to the Principle probe.}
\ifield{Level warrant}{The Procedure solution matches each figure against the definition of what it displays (marginal shape, order statistics with a fence rule, pairwise structure, per-variable and per-record missing pattern) and reads values off the axes, which is recognition against supplied definitions and sits at Understand over Conceptual knowledge. The Principle solution states that the 1.5 IQR fence is calibrated so that a normal distribution places roughly 0.7 percent of its mass beyond the whiskers, that a right-skewed lognormal places a large fraction beyond the upper fence by construction, and that the count therefore measures skewness and reports nothing about contamination.}
\anchors{All four properties named correctly, one value cited per figure, and the missing property is a real one such as time order, duplication, or conditional dependence.}{Three of four properties named correctly, or all four named with no values cited from the axes.}{Figures described by their names without stating the property each reports, or the boxplot read as a distribution shape.}
\panchors{States that the fence rule is calibrated to a normal distribution and that a skewed variable produces beyond-fence points with no contamination present.}{Answers that fourteen outliers should be removed or inspected, or restates the definition of the 1.5 IQR rule without naming the distribution it assumes.}
\diagnostic{A student who reads all four figures correctly and treats the boxplot count as a count of bad records holds the fence rule as a definition of outlier and does not hold it as a calibration to one distribution, and will truncate the right tail of every skewed variable in the file. Re-teach on a lognormal sample where the fence flags 8 percent of clean data.}

\itier{\LvlB}{Use the raw 8{,}400-record table. Nothing has been cleaned.}
\probe{Procedure}{Produce a structured exploratory pass: a per-variable type, range, and missingness table; distribution figures on a scale you justify per variable; a pairwise relationship screen; and a missingness pattern figure. Diagnose three specific defects in this table, and for each name the figure or summary that exhibits it, the record count affected, and the later analysis it would corrupt.}
\probe{Principle}{The response variable is right-skewed and you are about to log it before exploring further. State what a log transform does to a relationship that is additive on the original scale, and give the case in this table where transforming for symmetry would hide the effect the analysis was commissioned to find.}
\ifield{Evidence required}{Executable code, the variable summary table, the figures, a defect log with three entries each naming the exhibiting figure and the affected record count, and a written answer to the Principle probe.}
\ifield{Level warrant}{The Procedure solution runs the standard exploratory sequence and then decomposes the observed table into named defects with the evidence for each: the sentinel value shifts the minimum and the mean of one numeric field, the duplicated keys inflate the pairwise correlations by repeating 140 records, and the missingness is conditional on a second variable and is therefore non-uniform. Attributing an observed summary to its cause sits at Analyze over Procedural knowledge. The Principle solution states that a log transform converts additive structure into multiplicative structure, so an additive shift of fixed size becomes a shrinking proportional shift at large values, and names the case where the commissioned effect is an absolute increase concentrated in the upper tail, which the transform compresses toward zero.}
\anchors{Three real defects diagnosed, each with the exhibiting figure, the affected record count, and the analysis it would corrupt, and the missingness figure distinguishes per-variable from per-record patterns.}{Two defects diagnosed with evidence, or three named with no record counts and no downstream consequence stated.}{The sentinel value passes into the numeric summaries uncorrected, or the exploratory pass is a set of default plots with no defect log.}
\panchors{States that the log transform makes additive structure multiplicative and names the specific case here where an absolute upper-tail effect is compressed.}{Answers that the log transform makes the data normal or improves the fit, without stating what it does to the effect being measured.}
\diagnostic{A student who produces a competent exploratory pass and transforms for symmetry as a reflex is treating the shape of a distribution as the target of the analysis and has lost the effect the analysis measures, and will report shrunken tail effects as absent. Re-teach with a paired analysis of the same data on both scales where the conclusion reverses.}

\itier{\LvlC}{The prior analyst's exploratory report, the model specification it produced, and the contradicting held-out result are supplied.}
\probe{Procedure}{Audit the report. List every decision that was made after the outcome variable had been examined (transformations selected, subgroups defined, records excluded, interactions added), classify each as exploratory or confirmatory, and decide which of the report's four claims may enter a confirmatory analysis on new data without a selection cost being charged against it.}
\probe{Principle}{The prior analyst states that all four claims were checked on a hold-out split created before any figure was drawn. State whether that split makes the claims confirmatory, and name what the split does not control.}
\ifield{Evidence required}{A decision inventory with each decision classified and the point in the report at which it was made, a per-claim decision with its reason, and a written answer to the Principle probe.}
\ifield{Level warrant}{The Procedure solution reads the report against a criterion (was the outcome consulted before this decision was fixed) and issues a per-claim judgment about admissibility, which is appraisal against stated criteria over knowledge of one's own analytic process, and sits at Evaluate over Metacognitive knowledge. The Principle solution states that an early split controls the reuse of the same records for fitting and testing, and does not control the number of specifications the analyst could have chosen on the training half, so the reported effect is still the largest of many; and that once the hold-out is consulted more than once it stops being a hold-out.}
\anchors{Every outcome-dependent decision inventoried with its location in the report, each claim decided, and the reasons cite the specific decision that contaminated it.}{Decisions inventoried and the per-claim decisions are asserted without tying each to a specific contaminating step.}{The report is critiqued for its conclusions and the order of its decisions goes unexamined, or all four claims are admitted because a hold-out was used.}
\panchors{States that the split controls reuse of records and not the analyst's specification search, and that repeated consultation of the hold-out removes its guarantee.}{Answers that the early split makes the claims confirmatory, or objects on general grounds of overfitting without naming what the split leaves uncontrolled.}
\diagnostic{A student who inventories the decisions correctly and still accepts an early split as certification believes selection is a data-reuse problem, and will run unbounded exploration and treat one final test as confirmation. Re-teach by having the student count the specifications reachable from this report's own decision points.}

\ifield{AI-use condition}{Learner mode at the \LvlA{} tier, where the unaided figure reading and written answer are scored. Production mode at the \LvlB{} and \LvlC{} tiers. Generative tools produce exploratory notebooks that call a summary function and plot every column while coercing the $-999$ sentinel to a valid number and dropping every record with any missing field before the summary is taken, so the reported row count differs from the file and the missingness figure is drawn on already-complete cases; they also narrate patterns for figures they did not compute. The student submits a verification record giving the row count before and after every step, the values treated as missing, and, at the \LvlC{} tier, one specific claim in the tool's narrative that the figures do not support.}
\end{instrument}

\begin{instrument}{A1\_S3\_E02 \textbullet\ Variable Distributions}
\ifield{Target}{The Variable Distributions row of Table~\ref{tab:A1_S3}.}
\ifield{Materials supplied}{Six thousand assessment scores distributed across five program levels, with Level C a two-component mixture of cohorts and Level D right-skewed against a ceiling at 100; a frequency table and a per-level histogram panel; a stated bandwidth rule; a placement rule that admits students above a cut score; a report comparing the five levels by their means with confidence intervals.}

\itier{\LvlA}{The frequency table and the per-level histogram panel are supplied. Work from them alone.}
\probe{Procedure}{For each of the five level distributions, state the modality, the direction of skew, and whether a boundary effect is present, and name which of mean, median, or mode reports its center, citing the graphical feature that supports each choice.}
\probe{Principle}{Level C and Level D have the same mean and the same standard deviation and different histograms. State what those two numbers determine about a distribution and what they leave free, and name the placement decision that a single mean-based rule would get right for one level and wrong for the other.}
\ifield{Evidence required}{A completed five-row sheet with modality, skew, boundary effect, chosen center, and the citing feature, and a written answer to the Principle probe.}
\ifield{Level warrant}{The Procedure solution matches each histogram against the definitions of modality, skew, and a boundary pile-up, and applies the stated rule that the median reports center under skew and the mean under symmetry, which is recognition against supplied definitions and sits at Understand over Conceptual knowledge. The Principle solution states that a mean and a standard deviation fix the first two moments and leave modality, skew, and the rest of the shape free, and names the decision: the proportion of students above the cut, which depends on the shape and differs between a mixture and a ceiling-truncated distribution with identical moments.}
\anchors{All five levels described correctly on all three features, with the center chosen and the graphical feature cited for each.}{Four of five described correctly, or all five described with the center chosen and no feature cited.}{Skew direction reversed, or the mean selected for every level irrespective of shape.}
\panchors{States that the two moments leave shape free and names the proportion above the cut as the decision that separates the two levels.}{Answers that the histograms look different, or restates that the mean is sensitive to outliers, without naming a decision that changes.}
\diagnostic{A student who reads all five shapes correctly and cannot say what a mean and a standard deviation leave undetermined is holding shape as description and the moments as measurement, and will summarize a bimodal cohort by a number that describes no student in it. Re-teach with two constructed samples of identical mean and variance whose pass rates at a fixed cut differ by twenty points.}

\itier{\LvlB}{Use the 6{,}000 scores and the stated bandwidth rule.}
\probe{Procedure}{Compute per-level empirical distribution functions on a common axis, kernel densities at the bandwidth given by the stated rule and at half that value, per-level mean, median, interquartile range, and skewness, and the two-sample Kolmogorov-Smirnov statistic with its p-value for each of the two named level pairs. Report which pairs differ in location and which differ in shape.}
\probe{Principle}{A colleague reports that Level C is bimodal on the evidence of the density estimate at the smaller bandwidth. State what would have to be true for that second mode to be a property of the population and not an artifact of the estimator, and name the check that would settle it.}
\ifield{Evidence required}{Executable code, the density and distribution-function figures at both bandwidths, the per-level summary table, the two test statistics with p-values, the location and shape verdicts, and a written answer to the Principle probe.}
\ifield{Level warrant}{The Procedure solution applies defined estimators to supplied data in a fixed sequence: rank the observations for the empirical distribution function, evaluate the kernel sum at two bandwidths, compute four summaries per level, and evaluate the supremum distance between two empirical distribution functions with its asymptotic p-value. That is execution of a specified multi-step procedure and sits at Apply over Procedural knowledge. The Principle solution states that the bandwidth sets the bias-variance tradeoff of the density estimate, that undersmoothing produces spurious modes at a rate governed by the sample size, and that a real mode must persist over a range of bandwidths, appear as a flat region in the empirical distribution function, and survive a critical-bandwidth bootstrap test for multimodality.}
\anchors{Both bandwidths reported as numbers, all five distribution functions drawn on one axis, the summary table complete, and the location and shape verdicts each supported by the statistic that distinguishes them.}{Estimates produced with the bandwidth left at the library default and unreported, or the shape verdict read off the densities with no test statistic.}{The comparison is made on means alone, or the Kolmogorov-Smirnov statistic is applied to grouped counts in place of the raw scores.}
\panchors{States that undersmoothing manufactures modes, and names bandwidth persistence, the flat step in the empirical distribution function, or a multimodality test as the check.}{Accepts the second mode as a subpopulation, or answers that a larger sample would settle it without naming the bandwidth as the cause.}
\diagnostic{A student who produces both density curves and reads every bump as a cohort has taken the bandwidth as a display setting and does not hold it as a parameter of an estimator with its own variance, and will report subpopulations that are artifacts of smoothing. Re-teach by drawing samples from a known unimodal distribution and plotting them at three bandwidths.}

\itier{\LvlC}{The mean-comparison report, the placement rule with its cut score, and the per-level distributions are supplied together.}
\probe{Procedure}{Appraise the report's mean comparison against the five distributions. Decide which level pairs the data supports comparing by a location shift and which it does not, specify the summary and the comparison the placement rule requires, and defend the specification against the Level D ceiling and the Level C mixture.}
\probe{Principle}{The report's author states that with 1{,}200 observations per level the central limit theorem makes the mean comparison valid regardless of shape. State exactly what the theorem licenses here, and give the placement decision that stays wrong even when every confidence interval for a mean is correct.}
\ifield{Evidence required}{A written appraisal with a per-pair verdict, the specified summary and comparison with the reason each was chosen, the defense against the ceiling and the mixture, and a written answer to the Principle probe.}
\ifield{Level warrant}{The Procedure solution judges a supplied analysis against criteria the student must supply from the decision it serves: comparability under a location-shift model, the relevance of the mean to a threshold rule, and the effect of censoring at 100. Issuing a per-pair verdict with a defense is appraisal against stated criteria and sits at Evaluate over Conceptual knowledge. The Principle solution states that the theorem licenses the sampling distribution of the sample mean, so inference about the population mean is valid at this sample size, and that it says nothing about whether the population mean is the quantity the placement rule needs; the decision that stays wrong is the projected pass rate, which is a function of the shape above the cut.}
\anchors{Every pair given a verdict with its distributional reason, the replacement summary specified as a quantile or an exceedance proportion tied to the cut, and the ceiling and the mixture each addressed.}{Verdicts issued with reasons, and the replacement summary is named without tying it to the cut score.}{The report is endorsed with a caution about outliers, or the means are replaced by medians with no reference to the placement rule.}
\panchors{States that the theorem concerns the sampling distribution of the mean and not the relevance of the mean, and names the projected pass rate as the decision that remains wrong.}{Answers that large samples make the analysis valid, or that non-normal data require a nonparametric test, without separating validity of inference from relevance of the parameter.}
\diagnostic{A student who audits the shapes competently and then defends the means by invoking sample size has conflated the validity of an inference about a parameter with the relevance of that parameter to the decision, and will certify precise estimates of a quantity nobody needs. Re-teach by having the student compute the pass rate implied by the mean and the pass rate observed.}

\ifield{AI-use condition}{Learner mode at the \LvlA{} tier. Production mode at the \LvlB{} and \LvlC{} tiers. Generative tools draw density plots at the library default bandwidth, never report the value used, and describe every local maximum as a subpopulation; they also report a Shapiro-Wilk p-value as evidence for or against normality without regard to sample size, so at 1{,}200 observations per level any trivial deviation rejects and the tool reads the rejection as a substantive finding. The student submits a verification record giving the bandwidth actually used, the same variable replotted at three bandwidths, and the sample size printed beside every normality verdict, together with, at the \LvlC{} tier, one named limitation of the tool's proposed summary.}
\end{instrument}

\begin{instrument}{A1\_S3\_E03 \textbullet\ Scatter Plots}
\ifield{Target}{The Scatter Plots row of Table~\ref{tab:A1_S3}.}
\ifield{Materials supplied}{Sixty thousand server telemetry records carrying request load, response latency, region, and instance type; four printed scatter plots drawn on other data; a report figure with a truncated vertical axis and a fitted straight line; the claim under adjudication, that throughput falls once load passes a named threshold.}

\itier{\LvlA}{Four scatter plots are supplied in print. Work from the plots alone.}
\probe{Procedure}{For each plot state the direction, the form, and the strength of the relationship shown, and identify the feature present in that plot (overplotting, a ceiling, a single high-leverage point, rounding onto a grid) that would make a summary correlation misreport what the plot shows.}
\probe{Principle}{Plot 3 shows a visible upward band and the reported Pearson coefficient for those points is 0.08. State the arrangement of points that produces both facts at once, and name a statistic that would report the relationship your arrangement describes, justifying why that statistic recovers it.}
\ifield{Evidence required}{A four-row reading sheet with direction, form, strength, and the named feature for each plot, and a written answer to the Principle probe.}
\ifield{Level warrant}{The Procedure solution matches each plot against the definitions of direction, form, and strength and identifies the named artifacts by their visual signatures, which is recognition against supplied definitions and sits at Understand over Conceptual knowledge. The Principle solution states that a linear coefficient near zero is compatible with a strong relationship whenever the relationship is nonmonotone, or whenever the within-group slopes are steep and the group means are arranged so the pooled linear component cancels, and then pairs the replacement statistic to the arrangement it named. A nonmonotone arrangement requires a smoother, a nonlinear fit, or a general dependence measure such as distance correlation or mutual information, because a rank coefficient is also near zero for a symmetric nonmonotone relationship and would repeat the failure. A pooled-cancellation arrangement requires within-group coefficients or a model carrying the group term, because the relationship is present in each group and destroyed only by pooling. A rank coefficient is the correct replacement only for a monotone relationship whose curvature or outliers defeat the linear coefficient.}
\anchors{All four plots read correctly on direction, form, and strength, with the correct artifact named in each.}{Three of four read correctly, or all four read correctly with two artifacts named.}{Form reported as linear for every plot, or strength conflated with slope.}
\panchors{Describes a nonmonotone arrangement or a group structure whose pooled linear component cancels, and names a replacement statistic that recovers the arrangement described: a smoother, a nonlinear fit, or a general dependence measure for the nonmonotone case, and within-group coefficients or a model carrying the group term for the pooled-cancellation case.}{Answers that correlation does not imply causation or that the plot is more reliable than the number without describing an arrangement of points, or names a replacement statistic that is also near zero under the arrangement described, such as a rank coefficient paired with a symmetric nonmonotone relationship.}
\diagnostic{A student who reads all four plots correctly and cannot construct the arrangement behind a near-zero coefficient over a visible band holds the correlation coefficient as a general measure of relationship, when what it reports is the strength of the linear component alone, and will screen candidate variables with a coefficient and discard the curved ones. Re-teach with a quadratic and a two-cluster construction that both return a coefficient near zero.}

\itier{\LvlB}{Use the 60{,}000 telemetry records.}
\probe{Procedure}{Produce a scatter of latency against load that resolves density at this record count, state the method used and its parameter, add a local regression smoother with the span reported and a bootstrap band, facet by instance type, and report for each facet the load value at which the relationship changes slope together with the feature in the figure that locates it.}
\probe{Principle}{Your unfaceted plot shows latency rising with load, and two of the four facets show latency falling with load. State the condition on how instance type is distributed across load that produces the reversal, and name what would have to be true for the pooled slope to be the one an engineer should act on.}
\ifield{Evidence required}{Executable plotting code, the pooled and faceted figures with the density method and span reported as numbers, the four change points with their locating features, and a written answer to the Principle probe.}
\ifield{Level warrant}{The Procedure solution selects and parameterizes a density-resolving encoding (hexagonal binning, two-dimensional density, or alpha with a stated rule), fits a local regression at a chosen span, resamples for the band, partitions by a factor, and reads a change point off each panel. That is execution of a specified multi-step graphical procedure on supplied data and sits at Apply over Procedural knowledge. The Principle solution states that instance type is associated with both load and latency, since larger instances absorb higher load and respond faster, so the pooled slope mixes a between-type difference with the within-type slope and reverses; the pooled slope answers the engineer's question only when instance type is independent of load, as under randomized assignment.}
\anchors{Density method and span both reported as numbers, the band produced by resampling, four facets each with a change point tied to a visible feature, and the pooled and faceted results both shown.}{Figures produced with the smoother span left at the default and unreported, or change points asserted without pointing to the feature that locates them.}{Sixty thousand points plotted as opaque markers with no density treatment, or a straight line fitted in place of a smoother.}
\panchors{States that instance type is associated with both load and latency and that the pooled slope equals the within-type slope only under independence or randomization.}{Attributes the reversal to noise or to sample size, or reports the reversal without naming the association that produces it.}
\diagnostic{A student who facets correctly and still reports the pooled trend as the finding has treated conditioning as a refinement of the display, when it changes the quantity being estimated, and will send capacity guidance derived from a slope no instance type exhibits. Re-teach on this data by computing the pooled and within-type slopes side by side.}

\itier{\LvlC}{The claim under adjudication and the raw records are supplied, along with the report figure carrying the truncated axis and the fitted line.}
\probe{Procedure}{Design the scatter display that would falsify the claim if the claim were false. State the two variables and their transformations, the aggregation level, the conditioning variable, the axis limits with the reason for each, and the visual pattern that would count as falsification. Produce the display and state the verdict it returns.}
\probe{Principle}{A reviewer proposes binning load into deciles and plotting mean latency per decile, which produces a smooth clean curve. State what that aggregation does to the variance the claim depends on, and give the pattern present in the raw scatter that a decile-mean plot cannot represent.}
\ifield{Evidence required}{A design note fixing every choice with its reason, the produced display, the stated falsification pattern with the verdict, and a written answer to the Principle probe.}
\ifield{Level warrant}{The Procedure solution has no unique answer: the student fixes an encoding, a conditioning variable, an aggregation level, and axis limits, and commits in advance to the pattern that would refute the claim, which is construction of an instrument against a stated purpose and sits at Create over Metacognitive knowledge, since the student must state what would change their own verdict. The Principle solution states that averaging within bins removes within-bin spread, so the correlation between bin means exceeds the individual-level correlation and rises as bins widen, and that a within-bin mixture of a fast path and a retried slow path is invisible in the means while the claim concerns exactly that upper tail.}
\anchors{Every choice fixed with a reason, the falsification pattern stated before the display is produced, the display resolves density, and the verdict follows from the stated pattern.}{The display is produced and the falsification pattern is stated after the fact, or the axis limits are left unjustified.}{The design reproduces the supplied report figure, or the claim is adjudicated on the fitted line alone.}
\panchors{States that binning removes within-bin variance and inflates the correlation between bin means, and names a within-bin mixture or a tail the means conceal.}{Answers that binning loses detail or reduces the sample size, without naming the effect on the variance or the tail the claim depends on.}
\diagnostic{A student who designs a competent display and accepts the decile curve reads smoothness as evidence quality, and will report aggregate curves whose apparent strength is a product of the binning width. Re-teach by having the student compute the correlation at five bin widths on this data and plot it against the width.}

\ifield{AI-use condition}{Learner mode at the \LvlA{} tier. Production mode at the \LvlB{} and \LvlC{} tiers. Generative tools emit plotting code that silently samples a frame of this size down to a default row limit, or drops every row with a missing value in either variable, and then labels the figure with the full record count; they also add a straight fitted line with a correlation coefficient by default whatever the form of the relationship. The student submits a verification record giving the number of points actually drawn against the file's row count, the rows removed and why, and, at the \LvlC{} tier, one specific defect found in the tool's proposed display.}
\end{instrument}

\begin{instrument}{A1\_S3\_E04 \textbullet\ Correlation Analysis}
\ifield{Target}{The Correlation Analysis row of Table~\ref{tab:A1_S3}.}
\ifield{Materials supplied}{A thirty-variable operations table of 2{,}400 records with two blocks of near-collinear predictors, one pair related by a parabola, one pair whose linear coefficient is driven by a single record, and 4 percent missingness spread unevenly across columns; four printed scatter plots with their variable types; a memo claiming that spend drives retention on the evidence of a coefficient of 0.72; a named candidate common cause with its own measurements.}

\itier{\LvlA}{Four variable pairs are supplied with their scatter plots and their measurement scales.}
\probe{Procedure}{For each pair, classify which correlation coefficient the measurement scales and the form admit (Pearson, Spearman, Kendall, point-biserial), and state one property of that pair's relationship the chosen coefficient cannot detect.}
\probe{Principle}{The Pearson coefficient for pair B is 0.00 and its scatter plot shows a tight parabola. State what a coefficient of 0.00 licenses you to conclude and what it does not, and describe a second configuration in which a coefficient of 0.90 would still be consistent with no relationship across most of the range.}
\ifield{Evidence required}{A four-row classification with the coefficient chosen, the scale justification, and the undetectable property for each pair, and a written answer to the Principle probe.}
\ifield{Level warrant}{The Procedure solution matches each pair's measurement scales and visible form against the conditions each coefficient requires, which is classification against supplied definitions and sits at Understand over Conceptual knowledge. The Principle solution states that a Pearson coefficient of zero means the linear component is absent and does not mean independence, and describes a cloud with no structure plus one distant high-leverage record, which produces a coefficient near 0.90 carried by a single point.}
\anchors{All four pairs classified correctly with the scale justification and an undetectable property named for each.}{Three of four classified correctly, or all four correct with fewer than three undetectable properties named.}{Pearson selected for every pair, or the ordinal and binary pairs treated as continuous.}
\panchors{States that zero means no linear component and not independence, and describes a leverage configuration that manufactures a coefficient near 0.90.}{Answers that the relationship is nonlinear without saying what the coefficient does license, or repeats that correlation is not causation.}
\diagnostic{A student who classifies the four coefficients correctly and cannot state what a zero licenses treats the coefficient as a general measure of association, and will drop curved predictors during screening and keep predictors whose association rests on one record. Re-teach with a screening exercise on the two constructed pairs in this table.}

\itier{\LvlB}{Use the full thirty-variable table.}
\probe{Procedure}{Compute the correlation matrix over all 435 pairs with a stated coefficient and a documented rule for missing values, report the pairwise sample size behind each of three named cells, produce percentile bootstrap intervals at 2{,}000 resamples for those three pairs, and apply Benjamini-Hochberg control at a false discovery rate of 0.05 across all 435 tests, reporting the surviving set with raw and adjusted p-values.}
\probe{Principle}{A colleague proposes reporting the single largest coefficient in the matrix as the headline finding, with its unadjusted interval, on the grounds that it was the strongest. State what the act of selecting the maximum changes about the reference distribution the interval is built against, and give the number of pairs at that magnitude you would expect if every pair in the table were independent.}
\ifield{Evidence required}{Executable code, the matrix with its missing-value rule stated, the three pairwise sample sizes, the three bootstrap intervals, the Benjamini-Hochberg output with both p-value columns, and a written answer to the Principle probe.}
\ifield{Level warrant}{The Procedure solution computes 435 coefficients under a documented missing-value rule, resamples records for three intervals, orders the p-values and applies the step-up threshold, and reports the surviving set. That is execution of a defined multi-step procedure on supplied data and sits at Apply over Procedural knowledge. The Principle solution states that an interval built for a pre-specified pair is not valid for a pair chosen because it was extreme, since the reference distribution is that of the maximum of 435 dependent coefficients in place of that of one; and it computes the expected count under independence, 435 times the tail probability of the null distribution of a single coefficient at that magnitude and this sample size.}
\anchors{Matrix computed with the missing-value rule stated and the pairwise sample sizes reported, three intervals produced by resampling, and the Benjamini-Hochberg step applied with both p-value columns.}{Matrix and adjustment produced, and the pairwise sample sizes are omitted or the intervals are taken from the normal approximation in place of resampling.}{Rows dropped listwise without documentation, or the adjustment applied to a subset chosen after inspection of the matrix.}
\panchors{States that selecting the maximum changes the reference distribution from that of one coefficient to that of the maximum of many, and produces the expected count as 435 times the single-pair tail probability.}{Answers that multiple comparisons require adjustment without saying what selection does to the interval, or reports that the adjustment already handles it.}
\diagnostic{A student who runs the false discovery rate step correctly and still reports the maximum with its unadjusted interval has corrected the count of tests and not the effect of selection, and will publish inflated effect sizes for exactly the associations chosen for being large. Re-teach by having the student resample this table under a permuted outcome and record the maximum coefficient each time.}

\itier{\LvlC}{The memo, the coefficient of 0.72, and the named candidate common cause with its measurements are supplied.}
\probe{Procedure}{Audit the memo's claim. Compute the partial correlation of spend and retention given the named covariate, compare it against the marginal coefficient, compute how strong an unmeasured common cause would have to be to reduce the partial association to zero, decide whether the memo's claim is supported, and write the residual-confounding statement.}
\probe{Principle}{The partial correlation given the covariate is larger than the marginal correlation. State the causal structure that produces an increase under conditioning, and say why conditioning on that covariate is the wrong operation if the structure holds.}
\ifield{Evidence required}{Executable code, the marginal and partial coefficients with intervals, the sensitivity calculation with its assumptions, the decision on the memo, the residual-confounding statement, and a written answer to the Principle probe.}
\ifield{Level warrant}{The Procedure solution computes a partial coefficient, quantifies how much unmeasured confounding would overturn it, weighs the result against the memo's claim, and issues a decision with the residual exposure stated, which is appraisal against stated criteria and sits at Evaluate over Conceptual knowledge. The Principle solution names a collider or a suppressor: if the covariate is a common effect of spend and of a cause of retention, conditioning on it creates an association between variables that were unassociated, so the increase is manufactured by the conditioning; adjusting for a variable requires knowing its position in the causal graph, and adjusting for a common effect or a mediator answers a different question.}
\anchors{Partial coefficient computed with an interval, the sensitivity threshold stated as a number, the decision issued, and the residual-confounding statement names an unmeasured variable and the direction of its effect.}{Partial coefficient and decision produced with the sensitivity analysis missing, or the residual statement written in general terms with no named variable.}{The claim is accepted or rejected on the marginal coefficient, or every available variable is entered as a control with no justification.}
\panchors{Names a collider or suppressor structure, states that conditioning on a common effect induces association, and says that the adjustment set depends on the covariate's position in the graph.}{Reads the increase as strengthened evidence, or asserts that controlling for more variables improves the estimate.}
\diagnostic{A student who computes partial correlations competently and reads an increase under conditioning as confirmation holds ``control for what you measured'' as the rule and has no graph in which to place a covariate, and will manufacture associations by adjusting for common effects. Re-teach by simulating a three-node collider and having the student recover the marginal independence.}

\ifield{AI-use condition}{Learner mode at the \LvlA{} tier. Production mode at the \LvlB{} and \LvlC{} tiers. Generative tools produce correlation matrices whose cells rest on different pairwise sample sizes because of a default pairwise-complete rule, so the matrix is not positive semidefinite and any downstream decomposition fails or returns negative variances with no error; they also write causal sentences from coefficients and propose entering every available column as a control. The student submits a verification record giving the sample size behind every reported cell, the smallest eigenvalue of the matrix, a stated role in a causal graph for each covariate entered, and, at the \LvlC{} tier, one causal sentence produced by the tool rewritten as the associational claim the data supports.}
\end{instrument}

\begin{instrument}{A1\_S3\_E05 \textbullet\ Conditional Probability}
\ifield{Target}{The Conditional Probability row of Table~\ref{tab:A1_S3}.}
\ifield{Materials supplied}{A two-way table of 10{,}000 records cross-classifying disease status against test result; a screening assay with sensitivity 0.94 and specificity 0.91; a prevalence of 0.008 in the general population and 0.09 in the referred clinic population; a vendor sheet claiming the assay is 95 percent accurate; a confirmatory assay that uses the same specimen and the same analyte; a stated cost of 1 missed case against 30 unnecessary confirmations.}

\itier{\LvlA}{The two-way table and three plainly worded questions are supplied on a cover sheet. Work from the table alone.}
\probe{Procedure}{Identify the cell counts and the margin that form the probability of a positive test among diseased records, the probability of disease among positive records, and the joint probability of both, write each as a ratio of the counts on the table, and state which of the three supplied questions each one answers.}
\probe{Principle}{The vendor sheet says the assay is 95 percent accurate. State the two conditional probabilities that a single accuracy figure combines, and name the characteristic of the tested population that moves the assay from useful to useless while that figure stays where it is.}
\ifield{Evidence required}{A worksheet giving each of the three quantities as a count ratio taken from the table, the question each answers, and a written answer to the Principle probe.}
\ifield{Level warrant}{The Procedure solution locates cells and margins in a supplied table and writes three ratios, then matches each to a stated question, which is retrieval from a supplied record against definitions and sits at Remember over Factual knowledge. The Principle solution states that an accuracy figure is a prevalence-weighted mixture of sensitivity and specificity, and that prevalence is the population characteristic that changes the probability of disease among positives by an order of magnitude while sensitivity and specificity are unchanged.}
\anchors{All three quantities written as the correct count ratio and each matched to the right question.}{Two of three correct, or all three correct with one question mismatched.}{The two conditional probabilities are interchanged, or a conditional probability is formed over the table total in place of a margin.}
\panchors{Names sensitivity and specificity as the two components and prevalence as the characteristic that changes the value of a positive result.}{Answers that accuracy is a summary of correct classifications, or that a better assay is needed, without naming the two components or prevalence.}
\diagnostic{A student who forms all three ratios correctly and accepts one accuracy figure as a specification of the assay has not separated the two directions of conditioning, and will quote a single number in settings whose prevalence differs by a factor of ten. Re-teach by having the student compute the accuracy figure at both supplied prevalences from the same sensitivity and specificity.}

\itier{\LvlB}{Use the stated sensitivity, specificity, and the two prevalences.}
\probe{Procedure}{Compute the probability of disease among positives and the probability of health among negatives at each of the two prevalences by Bayes' rule, produce the natural-frequency tree for 10{,}000 people at each prevalence with all four terminal counts, and report false positives per true positive at each.}
\probe{Principle}{Sensitivity and specificity are the same in both populations and the probability of disease among positives changes by a factor of ten. State which of these quantities is a property of the assay and which is a property of the assay together with the population, and give the deployment decision that goes wrong when the two are confused.}
\ifield{Evidence required}{The four computed predictive values with their arithmetic shown, the two frequency trees with all terminal counts, the two false-positive ratios, and a written answer to the Principle probe.}
\ifield{Level warrant}{The Procedure solution substitutes the given quantities into Bayes' rule twice, expands each into counts over 10{,}000, and forms a ratio, which is execution of a defined computational procedure on supplied values and sits at Apply over Procedural knowledge. The Principle solution states that sensitivity and specificity condition on true status and are stable across populations under the stability assumption, that the predictive values condition on the test result and depend on prevalence, and that the decision that goes wrong is carrying a predictive value from a high-prevalence validation clinic into a general-population screen, which sizes the confirmatory capacity for a fraction of the true false-positive volume.}
\anchors{Both predictive values correct at both prevalences, both trees complete with terminal counts summing to 10{,}000, and both false-positive ratios reported.}{Predictive values correct at one prevalence, or trees produced whose terminal counts do not sum to the population.}{Sensitivity reported in place of the probability of disease among positives, or the prevalence omitted from the calculation.}
\panchors{Assigns sensitivity and specificity to the assay and the predictive values to the assay and population jointly, and names carrying a validation-clinic predictive value into a screening deployment as the failure.}{States that the numbers differ because the populations differ, without saying which quantity is a property of what, or attributes the change to the assay.}
\diagnostic{A student who computes Bayes' rule correctly and still treats the predictive value as an assay specification will read a validation study's figure off a package insert and plan a screening program against it. Re-teach by having the student recompute the confirmatory workload implied by each of the two predictive values.}

\itier{\LvlC}{The cost of 1 missed case against 30 unnecessary confirmations applies. The confirmatory assay uses the same specimen and the same analyte as the screen.}
\probe{Procedure}{Design a two-stage screening protocol for the 0.008 prevalence population. Specify the first-stage operating point, the confirmatory step, the action taken for each of the four joint outcomes, and the projected true positives, false positives, confirmations, and missed cases per 100{,}000 screened, and justify the operating point against the stated cost ratio.}
\probe{Principle}{Your projection multiplies the two assays' likelihood ratios. Name the assumption that multiplication requires, give the mechanism in this protocol that breaks it, and state the direction in which the projected probability of disease among confirmed positives is then wrong.}
\ifield{Evidence required}{The protocol with the operating point, the four joint-outcome actions, the projection table per 100{,}000, the derivation tying the operating point to the cost ratio, and a written answer to the Principle probe.}
\ifield{Level warrant}{The Procedure solution has no unique answer: the student trades sensitivity against confirmatory volume, fixes an operating point from the stated cost ratio, and assembles a protocol with an action for every joint outcome and a quantified projection, which is construction of a procedure against a stated objective and sits at Create over Conceptual knowledge. The Principle solution names conditional independence of the two results given true status, identifies the shared specimen and shared analyte as the mechanism that correlates the two error events, and states that correlated errors make the confirmatory step less informative than the independent calculation assumes, so the projected probability of disease among confirmed positives is too high.}
\anchors{Operating point stated as a numeric threshold and derived from the cost ratio, an action given for all four joint outcomes, and the projection per 100{,}000 internally consistent with the stated sensitivity, specificity, and prevalence.}{Protocol complete and the operating point asserted without derivation from the cost ratio, or the projection omits missed cases.}{A single-stage rule with no confirmatory step, or a projection computed at the wrong prevalence.}
\panchors{Names conditional independence given true status, identifies the shared specimen or analyte as the mechanism, and states that the projected predictive value is optimistic.}{Answers that the two assays confirm each other, or notes that the assays are similar without naming the assumption or the direction of the error.}
\diagnostic{A student who designs a coherent protocol and multiplies likelihood ratios without stating the independence assumption will build confirmatory pipelines that reproduce the screen's own errors and report them as verification. Re-teach by having the student recompute the protocol's yield under a stated correlation between the two error events.}

\ifield{AI-use condition}{Learner mode at the \LvlA{} tier. Production mode at the \LvlB{} and \LvlC{} tiers. Generative tools invert the conditional on this class of problem, returning sensitivity when asked for the probability of disease among positives, and they produce base-rate-neglecting arithmetic that is cleanly formatted and numerically wrong; asked to check their own work they frequently confirm the wrong answer. The student submits a verification record recomputing every predictive value as a count out of 10{,}000, showing that the four terminal counts sum to the population, and, at the \LvlC{} tier, one specific arithmetic or conditioning error found in the tool's output and named.}
\end{instrument}

\begin{instrument}{A1\_S3\_E06 \textbullet\ Spatial Analysis}
\ifield{Target}{The Spatial Analysis row of Table~\ref{tab:A1_S3}.}
\ifield{Materials supplied}{A point layer of 4{,}200 incidents in EPSG:4326; census tract and block group polygons in EPSG:5070 with resident counts, two tracts holding fewer than 50 residents; a road centerline layer; layer metadata sheets; two finished choropleths of the same incidents at tract and at block group aggregation that support opposite conclusions; a facility siting question with a stated service catchment radius.}

\itier{\LvlA}{Three layer metadata sheets and four proposed operations are supplied. Work from the metadata alone.}
\probe{Procedure}{For each layer state the geometry type, the coordinate reference system with the units its coordinates are expressed in, and the attribute join key, and identify which of the four proposed operations (point-in-polygon assignment, a 500 metre buffer, distance to the nearest road, an attribute join on the tract identifier) would return wrong values under the projections as supplied.}
\probe{Principle}{A colleague buffers the incident points by 500 in the layer's native units and produces a map that looks plausible. State the quantity that buffer actually computed, and name the direction in which its ground extent is distorted and the place in the study area where the distortion is largest.}
\ifield{Evidence required}{A three-row metadata sheet with geometry, reference system, units, and join key, the four operation verdicts with reasons, and a written answer to the Principle probe.}
\ifield{Level warrant}{The Procedure solution reads declared fields off the metadata and matches each operation against the unit requirement stated in its definition, which is recognition against supplied definitions and sits at Understand over Conceptual knowledge. The Principle solution states that EPSG:4326 coordinates are degrees, so the buffer is a circle in degree space; one degree of latitude is nearly constant on the ground while one degree of longitude shrinks by the cosine of the latitude, so the buffer is an ellipse whose east-west ground extent is compressed, and the compression increases with distance from the equator.}
\anchors{All three layers described completely, all four operations decided, and the reason given for each failing operation names the unit mismatch.}{Layers described and three of four operations decided, or the verdicts issued without naming units.}{The reference system recorded as an identifier with no units, or the buffer and distance operations passed as valid on the geographic layer.}
\panchors{States that the buffer was computed in degrees, that the east-west ground extent is compressed by the cosine of the latitude, and that the distortion grows away from the equator.}{Answers that the layers should be reprojected, or that the buffer is in the wrong units, without stating the shape or the direction of the distortion.}
\diagnostic{A student who records the reference systems correctly and cannot say what a degree buffer computes holds the projection as a bookkeeping attribute and does not hold it as the definition of the distance the geometry engine measures, and will produce catchment maps whose radius varies with latitude. Re-teach by buffering the same points in both systems and overlaying the results.}

\itier{\LvlB}{Use the incident points, the tract polygons, and the resident counts.}
\probe{Procedure}{Reproject to the equal-area system, join incidents to tracts by point-in-polygon assignment, compute incidents per 1{,}000 residents, map the rates under quintile classification and again under a stated natural-breaks scheme, build a queen-contiguity row-standardized weights matrix, and report global Moran's I with a 999-permutation pseudo p-value together with the local clusters significant at 0.05.}
\probe{Principle}{The two tracts holding fewer than 50 residents each carry the two highest rates on your map. State what happens to the sampling variance of a rate as its denominator falls, and name the map you would produce so that those two tracts do not set the top class.}
\ifield{Evidence required}{Executable code, the reprojected join with the count of unassigned points, both choropleths with their class breaks, the weights specification, the global statistic with its pseudo p-value, the local cluster map, and a written answer to the Principle probe.}
\ifield{Level warrant}{The Procedure solution reprojects, executes a spatial predicate join, forms a rate, applies two classification algorithms, constructs a contiguity matrix and row-standardizes it, and evaluates a spatial autocorrelation statistic against a permutation reference. That is execution of a defined multi-step procedure on supplied layers and sits at Apply over Procedural knowledge. The Principle solution states that the variance of an estimated rate is proportional to the underlying risk divided by the population at risk, so small-denominator areas produce extreme rates by sampling variation alone with no difference in underlying risk, and names an empirical Bayes smoothed rate map, or a map of the probability of exceeding a threshold, as the replacement.}
\anchors{Reprojection performed before any geometric operation with unassigned points counted, both classifications produced with breaks reported, the weights specification stated, and the global and local statistics reported with permutation-based p-values.}{Analysis complete with the weights specification unreported, or the local clusters reported without a significance treatment.}{Rates computed on the geographic layer without reprojection, or counts mapped in place of rates.}
\panchors{States that rate variance rises as the denominator falls, so small tracts produce extremes without a difference in risk, and names a smoothed or exceedance-probability map.}{Proposes removing the two small tracts, or attributes the extremes to data error, without naming the variance relationship.}
\diagnostic{A student who produces a technically correct choropleth and reads its extremes as the highest-risk areas has not held the mapped rate as an estimate with a variance that depends on the denominator, and will identify sparsely populated tracts as hot spots in every study. Re-teach by simulating constant risk across this tract set and mapping the resulting rates.}

\itier{\LvlC}{The siting question with its service catchment radius is supplied, together with both finished choropleths and the block group layer.}
\probe{Procedure}{Design the spatial analysis that answers the siting question. Specify the areal unit with its justification, the rate denominator, the weights matrix with its neighbor definition and its treatment of the study-area boundary, the smoothing procedure, the classification, and the significance procedure with its multiplicity control, and state what result would select each candidate site.}
\probe{Principle}{Your tract-level and block-group-level analyses identify different hot spots. State the property of areal data that makes both results correct, and give the criterion, external to the data, that decides which unit the siting decision should use.}
\ifield{Evidence required}{A design specification fixing every listed choice with its reason, the site-selection rule, and a written answer to the Principle probe.}
\ifield{Level warrant}{The Procedure solution has no unique answer: the student fixes a unit, a denominator, a neighbor definition, an edge treatment, a smoother, and a multiplicity control, and commits to a decision rule, which is construction of an analysis against a stated purpose and sits at Create over Metacognitive knowledge, since the student must state which of their own choices the conclusion depends on. The Principle solution names the modifiable areal unit problem: results depend on both the scale and the zoning of the aggregation, and neither analysis is in error, so the deciding criterion is the spatial scale at which the intervention acts, here the stated service catchment radius of the facility.}
\anchors{Every listed choice fixed with a reason, the edge treatment stated, the multiplicity control named, and the site-selection rule stated in advance of the result.}{Design complete and the edge treatment or the multiplicity control is omitted, or the unit is chosen without reference to the catchment.}{The design restates the \LvlB{} workflow with no unit justification and no decision rule.}
\panchors{Names the modifiable areal unit problem, states that both results are correct, and identifies the intervention's spatial scale as the external criterion.}{Treats the finer unit as the more accurate one, or proposes averaging the two analyses.}
\diagnostic{A student who designs a competent workflow and expects the block group result to be the truer one is treating aggregation as a resolution limit, when it is a choice that defines the quantity estimated, and will resolve every conflicting map by going finer. Re-teach by re-zoning the same points into a third partition of equal size and showing a third hot spot set.}

\ifield{AI-use condition}{Learner mode at the \LvlA{} tier. Production mode at the \LvlB{} and \LvlC{} tiers. Generative tools emit spatial code that buffers, measures distance, and computes polygon area on a geographic reference system without raising a warning, so the numbers are in degrees and the maps look correct; they also report Moran's I without stating the weights matrix that produced it, and default to a k-nearest-neighbor matrix where contiguity was intended. The student submits a verification record printing the reference system and its units before and after every geometric operation, the full weights specification beside every autocorrelation statistic, and, at the \LvlC{} tier, one specific defect found in the tool's proposed design.}
\end{instrument}

\begin{instrument}{A1\_S3\_E07 \textbullet\ Data Visualization}
\ifield{Target}{The Data Visualization row of Table~\ref{tab:A1_S3}.}
\ifield{Materials supplied}{A results table giving an intervention effect for eleven neighborhood subgroups with 95 percent intervals; four published graphics (a dual-axis line chart, a three-dimensional pie, a bar chart on a truncated baseline, an animated bubble chart); a color-vision deficiency simulator; a two-page brief describing a city council audience and the funding decision it must take; a plotting environment with animation support.}

\itier{\LvlA}{The four published graphics are supplied in print with their captions. Work from the graphics alone.}
\probe{Procedure}{For each graphic, name the visual channel that carries the quantity of interest, state the operation the reader must perform to recover that quantity, and name the misreading the channel invites.}
\probe{Principle}{The three-dimensional pie and one of the bar charts encode the same five numbers. State the ordering of visual channels by the accuracy with which readers decode quantity from them, and name the one case in which a pie is the defensible choice.}
\ifield{Evidence required}{A four-row sheet naming the channel, the reader operation, and the invited misreading for each graphic, and a written answer to the Principle probe.}
\ifield{Level warrant}{The Procedure solution matches each graphic against the definitions of the encoding channels and states the perceptual operation each demands, which is recognition against supplied definitions and sits at Understand over Conceptual knowledge. The Principle solution gives the graphical perception ordering established by Cleveland and McGill, position on a common scale first, then position on non-aligned scales, then length, then angle and slope, then area, then volume and color saturation, and names part-to-whole comparison with two or three categories where the judgment required is coarse as the case a pie serves.}
\anchors{All four channels named correctly with the reader operation and the invited misreading for each.}{Three of four correct, or all four channels named with fewer than three misreadings.}{Graphics named by chart type with no channel identified, or the dual-axis chart accepted without noting the arbitrary vertical alignment.}
\panchors{Gives the decoding accuracy ordering with position first and area or volume last, and names coarse part-to-whole comparison over few categories as the pie's case.}{Answers that pie charts are bad practice, or that bar charts are clearer, without an ordering or a case.}
\diagnostic{A student who names all four channels and cannot order them by decoding accuracy holds chart choice as a matter of convention, when it is a claim about what a reader can extract, and will defend encodings by citing a house style. Re-teach with a decoding exercise where the same five values are read off position, angle, and area and the errors are recorded.}

\itier{\LvlB}{Use the eleven-subgroup results table with its intervals.}
\probe{Procedure}{Produce three candidate graphics of the same result: a dot plot sorted by effect with intervals, a small-multiple panel of the eleven subgroups over the two years, and an animated transition between the two years. Apply one color scale across all three, run the deficiency simulation and report its output, and state for each candidate the reader operation it demands and the comparison it makes easiest.}
\probe{Principle}{You sorted the dot plot by estimated effect, so one of the eleven subgroups occupies the top position. State what a reader takes that position to assert, and state why the subgroup placed there is expected to have a true effect smaller than the value plotted for it, even when every interval on the figure is computed correctly.}
\ifield{Evidence required}{The three candidates as files, the color scale definition, the simulator output for the scale, the per-candidate statement of reader operation and easiest comparison, and a written answer to the Principle probe.}
\ifield{Level warrant}{The Procedure solution builds three encodings of one result, applies and tests a shared scale, and then compares the candidates on the reader operation each demands, which attributes an observed difficulty to a specific encoding choice and sits at Analyze over Procedural knowledge. The Principle solution states that a reader takes the top position as the claim that this subgroup has the largest true effect, that the position is assigned by the estimate, and that the estimate placed there is the largest of eleven noisy draws, so the ordering selects for large sampling error as well as for large effect and the expected true effect at the top sits below the plotted value while each interval remains correct for its own subgroup.}
\anchors{Three candidates produced, sorted order applied to the dot plot, one scale applied across all three with the simulation output reported, and the reader operation named for each.}{Three candidates produced and the color scale is left at the library default or the simulation is not run.}{Intervals omitted from the dot plot, or the subgroups left in table order with no sort by effect.}
\panchors{States that the reader reads the top position as the largest true effect, and that ordering by the estimate selects the largest of eleven noisy values so that top estimate overstates, naming selection on the estimate, regression to the mean, or the winner's curse.}{Answers that sorting makes the figure easier to read, or that the intervals already convey the uncertainty, with no account of what ordering by the estimate selects for.}
\diagnostic{A student who produces three competent candidates and reads the sorted order as a ranking of subgroups has taken the sort as a layout decision and does not hold it as a selection applied to noisy estimates, and will hand a council the name of whichever subgroup drew the largest sampling error. Re-teach by resampling these eleven subgroups under one common true effect and recording how often each lands at the top.}

\itier{\LvlC}{The council brief and the funding decision are supplied with the results table.}
\probe{Procedure}{Design the single graphic that carries this finding to the council. State the misreading it must prevent before you build it, then specify the encoding for the effect and for the uncertainty, the sort order, the baseline of every quantitative axis, the annotation, and the caption that states the claim. Produce the graphic and state the pattern that would show the claim to be false.}
\probe{Principle}{You have shown the 95 percent interval as an error bar. State how an untrained reader decodes an error bar, name the documented misinterpretation that follows, and give the alternative uncertainty encoding you would defend for this audience.}
\ifield{Evidence required}{A design note stating the misreading to be prevented and fixing every listed choice with its reason, the produced graphic with its caption, the falsifying pattern, and a written answer to the Principle probe.}
\ifield{Level warrant}{The Procedure solution has no unique answer: the student names a target misreading, then fixes encoding, ordering, baseline, annotation, and caption against it, and commits to a falsifying pattern, which is construction of an artifact against a stated purpose and sits at Create over Metacognitive knowledge, since the student states in advance what would show their own graphic to have failed. The Principle solution states that readers treat an error bar as a hard boundary, judging values inside it as equally likely and values outside it as excluded, and that overlapping intervals are read as evidence of no difference, which is wrong because the relevant interval is the one around the difference; defensible alternatives are a gradient or violin encoding, hypothetical outcome plots, or plotting the difference with its own interval.}
\anchors{The target misreading is stated before the design, every listed choice is fixed with a reason tied to that misreading, the caption states a claim the reader can check against the graphic, and the falsifying pattern is given.}{Graphic produced with every choice fixed and the target misreading stated after the fact, or the caption describes the axes and states no claim.}{The design selects a chart type and treats the remaining choices as styling, or the baseline is truncated without justification.}
\panchors{States the within-the-bar reading, names the overlap misinterpretation, and proposes a gradient, hypothetical outcome, or difference encoding as the alternative.}{Answers that error bars show uncertainty and should be explained in the caption, with no account of how they are decoded.}
\diagnostic{A student who designs a correct figure and defends error bars without knowing how a lay reader decodes them holds uncertainty display as a technical annotation, and will publish figures whose most consequential element is systematically misread by the audience it was built for. Re-teach by asking three non-specialists to state what the bar means and recording the answers.}

\ifield{AI-use condition}{Learner mode at the \LvlA{} tier. Production mode at the \LvlB{} and \LvlC{} tiers. Generative tools emit chart code using default categorical palettes that are not distinguishable under deuteranopia and that assign the same hue to two different variables across panels of one figure; asked for a clearer difference they truncate the quantitative baseline without noting it in the caption, and they produce dual-axis charts on request with no warning about the arbitrary alignment. The student submits a verification record giving the simulator output for the palette actually used, the baseline of every quantitative axis stated in the caption, and, at the \LvlC{} tier, one specific encoding defect found in the tool's proposed graphic.}
\end{instrument}

\begin{instrument}{A1\_S3\_E08 \textbullet\ Artificial Intelligence}
\ifield{Target}{The Artificial Intelligence row of Table~\ref{tab:A1_S3}.}
\ifield{Materials supplied}{Functional descriptions of six deployed systems (a defect vision inspector, a speech transcriber, a document translator, a churn predictor, a product recommender, a route planner); a vendor benchmark report claiming 94.2 percent on a named public benchmark with the benchmark's task definition and class balance appended; a description of the deployment population with a different class balance; three candidate approaches for one business requirement, a rules engine, a supervised model, and a hosted foundation-model interface, each with cost per call, latency, and contractual terms; a six-month incident log from a comparable deployment.}

\itier{\LvlA}{The six system descriptions are supplied. Work from the descriptions alone.}
\probe{Procedure}{Classify each of the six systems by the capability it delivers, and state for each its input representation, its output type, and the signal used to train or configure it.}
\probe{Principle}{Two of the six return the same output type for the same input, and one is configured by hand-written rules while the other is fitted from labelled examples. State what changes about answering the question ``why did this system return this output for this case'', and name the artifact you would request in each case to answer it.}
\ifield{Evidence required}{A six-row classification sheet with capability, input representation, output type, and configuring signal, and a written answer to the Principle probe.}
\ifield{Level warrant}{The Procedure solution matches each description against capability definitions and reads the input, output, and configuring signal from the description, which is classification against supplied definitions and sits at Understand over Conceptual knowledge. The Principle solution states that the rule-based system has a determinate answer, the rule that fired and its author, so the requested artifact is the rule base with its version history; the fitted system has no such answer, and the artifact is the training data with its labelling policy plus a post hoc attribution whose faithfulness is itself in question.}
\anchors{All six systems classified with input, output, and configuring signal named for each.}{Five of six classified completely, or all six classified with the configuring signal missing for two.}{Capability conflated with the application domain, or the training signal given as ``data'' with no reference to labels or rewards.}
\panchors{States that the rule system yields a determinate firing trace and the fitted system yields an approximation, and names the rule base against the training data and labelling policy as the two artifacts.}{Answers that one is interpretable and the other is a black box, with no artifact named for either.}
\diagnostic{A student who classifies all six correctly and cannot say what a why-question returns in each case holds explainability as an adjective attached to system types, when it is a question about which artifact answers a query, and will accept a feature attribution as a decision record. Re-teach by requesting an adverse-action explanation from both systems and comparing what each can produce.}

\itier{\LvlB}{The vendor benchmark report, the benchmark's own task definition and class balance, and the deployment population description are supplied.}
\probe{Procedure}{Decompose the 94.2 percent figure. State the benchmark's task, its label definition, the distribution its evaluation set was drawn from, and the metric computed. Recompute the same metric under the deployment class balance, holding the reported per-class rates fixed, and identify which of the four claims in the vendor's summary the benchmark does not support.}
\probe{Principle}{The vendor offers to run the benchmark again at no cost with your own records included in the evaluation set. State the condition under which accepting improves what the resulting number means for you, state the condition under which it destroys that meaning, and name the property of an evaluation that the second case removes.}
\ifield{Evidence required}{The decomposition with each component quoted from the supplied documents, the recomputed metric with its arithmetic, the four claim verdicts with reasons, and a written answer to the Principle probe.}
\ifield{Level warrant}{The Procedure solution separates one reported number into the task, the label definition, the evaluation distribution, and the metric, then recomputes under a different class balance and attributes the change to the balance while the system itself is unchanged, which decomposes an observed figure into its contributing parts and sits at Analyze over Conceptual knowledge. The Principle solution separates the two cases the offer leaves open. If the records are added to a held-out evaluation set and are used for no fitting, no threshold tuning, and no selection among candidate systems, the evaluation distribution moves toward the deployment population and the number becomes a better estimate for that population, with independence intact. If the vendor uses the records to re-fit, to tune a threshold, or to choose among candidates before reporting, the number stops estimating performance on unseen input and becomes a measure of fit; the property removed is the independence of the evaluation set from the training data and from the process that selected the system. The offer as stated does not say which, so the answer must make acceptance conditional on the vendor declaring it.}
\anchors{All four components identified and quoted, the metric correctly recomputed under the deployment balance, and all four claims decided with reasons that cite the decomposition.}{Components identified and the recomputation is attempted with an arithmetic error, or two of four claims decided.}{The 94.2 percent figure carried into the deployment setting unchanged, or the metric recomputed without holding the per-class rates fixed.}
\panchors{Separates strictly held-out inclusion, which improves the estimate for the deployment population, from use in fitting, tuning, or selection, which converts a generalization estimate into a fit statistic, and names independence of the evaluation set from training and from the selection process as the property the second case removes.}{Accepts or refuses the offer without distinguishing the two cases, answers only that including your own data makes the benchmark more relevant, or objects on grounds of vendor bias without naming what independence provides.}
\diagnostic{A student who recomputes the metric correctly and accepts the re-benchmark offer without asking what the vendor will do with the records holds evaluation as a measurement of the system alone, when it measures the system together with the process that selected it, and will accept every tuned-on-your-data figure a vendor produces. Re-teach by running one selection loop on a held-out set and showing the reported score rise with no change in true performance.}

\itier{\LvlC}{The business requirement, the three candidate approaches with their commercial terms, and the incident log are supplied.}
\probe{Procedure}{Appraise the three candidates against accuracy on the deployment population, latency, cost per call at the projected volume, auditability of an individual decision, and visibility of failure, scoring each criterion explicitly. Issue a decision, state the monitoring it requires, and name the condition that would reverse it.}
\probe{Principle}{Six months after deployment the provider of the hosted option replaces the model behind the same interface, under the same contract and with no announcement. State which of your five criterion scores that event invalidates and which of them survive it, and name the measurement you would have had to take before the change for the replacement to be detectable afterwards.}
\ifield{Evidence required}{A scored appraisal across the five criteria with the evidence used for each, the decision with its reversal condition, the monitoring plan, and a written answer to the Principle probe.}
\ifield{Level warrant}{The Procedure solution weighs three options against five criteria that trade against each other, none of which dominates, and issues a defended decision with a stated reversal condition, which is appraisal against criteria over knowledge of the limits of one's own decision and sits at Evaluate over Metacognitive knowledge. The Principle solution separates the five scores by the object each was measured on. Accuracy on the deployment population and latency were measured on the replaced artifact and lapse with it. Cost per call is fixed by the commercial terms, which the stem holds unchanged, so it survives. Auditability of an individual decision is a property of the interface and the agreement and survives, with the qualification that any part of it resting on model-specific artifacts, such as attributions produced by the old model, must be rechecked. Visibility of failure is refuted, and refutation is a stronger outcome than lapsing: an unannounced replacement is itself an instance of the failure mode that score claimed to cover, so the event is evidence the score was too high. It then names a frozen replay set whose per-case inputs and outputs were recorded before the change, together with logging of the response metadata identifying the served version, so the same inputs can be replayed afterwards and the two output sets compared case by case, since a metric recomputed on fresh traffic confounds a model change with a traffic change.}
\anchors{All five criteria scored for all three candidates with the evidence cited, the decision stated, the reversal condition testable, and the monitoring plan addresses the criterion that drove the decision.}{Criteria scored and the reversal condition is stated in terms too general to test, or the monitoring plan is generic.}{The decision is made on accuracy and cost alone, or the criteria are listed without scores.}
\panchors{Assigns accuracy and latency to the replaced artifact as lapsed, cost per call to the unchanged commercial terms as surviving, auditability to the interface as surviving subject to recheck of any model-specific artifact, and visibility of failure as refuted by the unannounced replacement itself, and names a recorded, versioned replay set of inputs and outputs taken before the change as the measurement that makes the replacement detectable.}{Treats all five scores alike, answers only that the system should be re-tested after any change or that the contract should forbid silent updates, assigns cost per call to the replaced artifact although the terms are unchanged, or answers with a criterion outside the five.}
\diagnostic{A student who scores five criteria and cannot say which of the scores a silent model replacement destroys is treating a vendor appraisal as the measurement of a fixed object, and will defend a six-month-old accuracy figure for a model that no longer exists. Re-teach with a version-change incident where the aggregate metric held and the downstream service broke.}

\ifield{AI-use condition}{Learner mode at the \LvlA{} tier. Production mode at the \LvlB{} and \LvlC{} tiers. Generative tools describe their own and competitors' capabilities from marketing language, and they produce benchmark names, version numbers, and percentage figures that do not exist in any document; they also write that a system ``understands'' its input, which converts a capability claim into a settled fact. The student submits a verification record tracing every capability claim and every benchmark figure in the submission to a named document with a date, flagging any figure that could not be located, and, at the \LvlC{} tier, one specific unsupported claim found in the tool's output and named.}
\end{instrument}

\begin{instrument}{A1\_S3\_E09 \textbullet\ Classical AI}
\ifield{Target}{The Classical AI row of Table~\ref{tab:A1_S3}.}
\ifield{Materials supplied}{Descriptions of three deterministic systems, a forward-chaining rule engine, an A* route planner over a weighted graph, and a constraint solver for shift scheduling; a benefits eligibility rule base of 240 rules with a stated conflict-resolution policy (specificity, then recency, then file order) and an executable engine; the written benefits policy that rule base implements; two cases on which the engine returns contradictory outcomes under different rule orderings; a stated policy change to be encoded; a proposal to replace the engine with a classifier trained on 400{,}000 historical decisions.}

\itier{\LvlA}{The three system descriptions are supplied. Work from the descriptions alone.}
\probe{Procedure}{Classify each system by the way it represents a state and by its search strategy, and state the condition under which each one terminates.}
\probe{Principle}{A colleague says that a deterministic system cannot produce an outcome that surprises its authors. Give the mechanism in a 240-rule forward-chaining engine that produces an outcome no author intended, and state what determinism still guarantees.}
\ifield{Evidence required}{A three-row sheet with state representation, search strategy, and termination condition, and a written answer to the Principle probe.}
\ifield{Level warrant}{The Procedure solution matches each description against the definitions of working memory with a match-resolve-act cycle, a search frontier ordered by a cost-plus-heuristic function, and a variable assignment under constraint propagation, and reads the termination condition from each definition, which is classification against supplied definitions and sits at Understand over Conceptual knowledge. The Principle solution states that rules interact: an intermediate fact asserted by one rule enables another, and the conflict-resolution policy selects among simultaneously matching rules, so the reachable set of derivations is far larger than the set any author inspected; what determinism guarantees is that the same input yields the same output and that the derivation is reproducible and inspectable.}
\anchors{All three classified correctly with the termination condition stated for each.}{Two of three correct, or all three classified with one termination condition missing or wrong.}{Search strategy conflated with implementation language, or termination stated as ``when it finds the answer'' for all three.}
\panchors{Names rule interaction through asserted intermediate facts under a conflict-resolution policy, and states that determinism guarantees reproducibility and traceability, and it does not guarantee correctness.}{Answers that bugs are possible, or that large systems are complicated, without naming the interaction mechanism or what the guarantee covers.}
\diagnostic{A student who classifies the three systems correctly and equates determinism with correctness will treat the rule base as verified because it is inspectable, and will not test rule interactions. Re-teach by exhibiting two rules in this base whose joint firing produces an outcome neither author wrote.}

\itier{\LvlB}{Use the 240-rule base, the stated conflict-resolution policy, the engine, and the supplied case.}
\probe{Procedure}{Execute forward chaining on the case and produce the cycle-by-cycle trace: the match set at each cycle, the rule the conflict-resolution policy selected and why, the rule that fired, and the change to working memory. Then encode the stated policy change as three rules, rerun, and report the changed trace and the changed outcome.}
\probe{Principle}{Reversing the file order of two rules changes the outcome for one of the supplied cases and leaves the other unchanged. State the property the rule base lacks, and name a check that would detect the missing property without running every case.}
\ifield{Evidence required}{The full trace with match sets and resolution reasons, the three new rules, the rerun trace, the changed outcome, and a written answer to the Principle probe.}
\ifield{Level warrant}{The Procedure solution applies the match-resolve-act cycle to a supplied case under a stated policy, records each step, then writes rules in the base's own syntax and re-executes, which is execution of a defined procedure on supplied materials and sits at Apply over Procedural knowledge. The Principle solution states that the base is not confluent, since two rules with overlapping conditions and conflicting conclusions exist and the outcome depends on the ordering; the check is a static analysis of the rule conditions for overlap with conflicting conclusions, a decision-table completeness and consistency check, or a solver query for a working-memory state that satisfies both rules at once.}
\anchors{Trace complete with the match set and the resolution reason at every cycle, the three new rules fire as intended, and the changed outcome is traced to a named cycle.}{Trace produced with the resolution reason omitted at some cycles, or the new rules produce the intended outcome by an untraced path.}{Only the final outcome is reported, or the conflict-resolution policy is not applied where more than one rule matches.}
\panchors{Names the lack of confluence or order-independence and specifies a static overlap or decision-table consistency check.}{Proposes running more test cases, or fixing the order of the two rules, without naming the property or a static check.}
\diagnostic{A student who traces the engine correctly and treats rule order as a tuning knob will maintain the base by reordering, and every fix will silently move cases nobody tested. Re-teach with a static overlap analysis of a twenty-rule fragment of this base.}

\itier{\LvlC}{The contradiction audit on the two cases and the replacement proposal with its 400{,}000 historical decisions are supplied.}
\probe{Procedure}{Appraise the existing rule base and the proposed classifier against determinism, the ability to explain an adverse decision to the applicant it concerns, maintenance cost per policy change, coverage of input the historical record does not contain, and regression testability. Issue a decision of keep, replace, or hybrid with the boundary between the two stated, and defend it against the contradiction the audit found.}
\probe{Principle}{The classifier's training labels are the rule engine's own outputs. State the ceiling that places on the classifier's agreement with the benefits policy as written, and state what the 99.4 percent figure reports about the places where the engine and that written policy already disagree.}
\ifield{Evidence required}{A scored appraisal on all five criteria for both options, the decision with the boundary stated for a hybrid, the response to the audit finding, and a written answer to the Principle probe.}
\ifield{Level warrant}{The Procedure solution weighs two options against five criteria that conflict, since the rule base wins on explanation and testability while the classifier wins on maintenance and on coverage of messy input, and issues a defended decision, which is appraisal against stated criteria and sits at Evaluate over Conceptual knowledge. The Principle solution observes that the training labels are the engine's decisions, so the learning target is the engine's behavior and agreement with the written benefits policy is never scored; the classifier's best attainable agreement with the policy is the engine's own agreement with it, and a case the engine decides against the policy and the classifier copies is recorded as agreement, so the 99.4 percent figure is silent about exactly the defects an audit exists to find, the contradiction on the two supplied cases among them.}
\anchors{All five criteria scored for both options with evidence, a decision issued, the hybrid boundary stated if chosen, and the audit contradiction addressed by name.}{Criteria scored and the audit contradiction is acknowledged without being addressed, or the hybrid boundary is left unspecified.}{The decision is made on maintenance cost alone, or the classifier is rejected on general grounds of interpretability with no criterion scored.}
\panchors{States that the labels define the target, so the classifier cannot agree with the written policy more closely than the engine does, and that the figure scores a copied error as a success and therefore reports nothing about engine-to-policy disagreement.}{Reads 99.4 percent as evidence that replacement is safe, or objects that the figure should be higher, without identifying the labels as the engine's own outputs.}
\diagnostic{A student who completes the appraisal and reads 99.4 percent agreement as evidence that replacement is safe has taken the engine's outputs as the definition of a correct decision, and will ship a classifier whose ceiling is the current implementation's own error against the policy it was written from. Re-teach by scoring the engine itself against the written policy on the two audit cases and showing that the classifier inherits both outcomes.}

\ifield{AI-use condition}{Learner mode at the \LvlA{} tier. Production mode at the \LvlB{} and \LvlC{} tiers. Generative tools produce rule bases whose conditions overlap and whose conclusions conflict while asserting that the set is mutually exclusive and exhaustive, and they produce derivation traces that read correctly and do not follow the supplied conflict-resolution policy, since the trace is generated and never executed. The student submits a verification record re-executing any tool-produced trace against the engine and naming the first cycle at which the two diverge, together with, at the \LvlC{} tier, one specific rule-interaction defect found in the tool's output.}
\end{instrument}

\begin{instrument}{A1\_S3\_E10 \textbullet\ Modern AI/Data Driven AI}
\ifield{Target}{The Modern AI/Data Driven AI row of Table~\ref{tab:A1_S3}.}
\ifield{Materials supplied}{Descriptions of four data-driven systems (an image classifier, a speech recognizer, a next-token language model, a collaborative-filtering recommender) with their training objectives; a log of 3{,}000 machine-generated case summaries with the source documents they were generated from; 200 of those summaries rated by two annotators on a five-point scale; an evaluation report quoting an automatic overlap score and a mean human rating of 4.3; a task specification for a customer-facing summarizer with a stated cost per failure class; interface access to the generating model.}

\itier{\LvlA}{The four system descriptions with their training objectives are supplied. The recognizer's documentation defines its confidence score as a calibrated posterior probability over candidate transcripts of the utterance.}
\probe{Procedure}{For each system state the loss actually minimized during training, the data that loss was minimized over, and one gap between that objective and the capability the deployment claims.}
\probe{Principle}{The recognizer reports its calibrated confidence score with each transcript, and the next-token model can report the probability it assigned to the text it produced. State what quantity each of those two numbers estimates, and state which of them, if either, is evidence that the content of the output is true.}
\ifield{Evidence required}{A four-row sheet with the loss, the training data, and the objective-to-claim gap for each system, and a written answer to the Principle probe.}
\ifield{Level warrant}{The Procedure solution reads each objective off the description and compares it against the stated deployment claim, which is interpretation against supplied definitions and sits at Understand over Conceptual knowledge. The Principle solution reads each number off the objective that produced it: the recognizer is trained against the correct transcription over a hypothesis space of transcripts of one utterance, so its score estimates the probability that the transcript it emitted is the one that was spoken, and because the documentation declares that score calibrated, it is evidence about transcription correctness and about nothing else; an uncalibrated beam or posterior score would not support even that reading, which is why the calibration target has to be stated before the number can be interpreted. The language model is trained to predict the next token of a corpus, so its output probability estimates how typical the token sequence is as a continuation of corpus-like text and rises for a fluent falsehood that resembles the corpus. Neither quantity is a probability that the content of the output is true: the recognizer can be correct that a false sentence was spoken.}
\anchors{All four losses stated with their training data and a real gap named for each.}{Three of four complete, or all four losses stated with fewer than three gaps named.}{The loss given as ``accuracy'' or as the deployment task, or the training data left unnamed.}
\panchors{States that the recognizer's calibrated score estimates the probability that the emitted transcript is what was spoken and is evidence about transcription correctness alone, that the model's output probability estimates the typicality of the token sequence as a continuation, and that neither number is evidence that the content is true.}{Treats both numbers as confidence in the truth of the content, dismisses both as meaningless without saying what either one estimates, or denies that the recognizer's score bears on transcription correctness.}
\diagnostic{A student who states all four objectives and reads a language model's output probability as confidence in the answer has taken the training objective as a technical detail, when it is the definition of what that number measures, and will read fluent, high-probability output as evidence of correctness. Re-teach by scoring twenty fluent outputs against their sources and reporting the rate of unsupported claims.}

\itier{\LvlB}{Use the 3{,}000-summary log, the 200 double-rated items, and the evaluation report.}
\probe{Procedure}{Compute inter-annotator agreement on the 200 rated items with a chance-corrected statistic, recompute the mean human rating with its standard error, cross-tabulate the automatic overlap score against the human rating and report their correlation, and classify the items with a high overlap score and a low human rating into failure types with a count for each.}
\probe{Principle}{The evaluation prompts were drawn from the last thirty days of production traffic. State what the 4.3 figure is therefore an estimate of, and name the class of input for which it remains uninformative no matter how large the sample grows.}
\ifield{Evidence required}{Executable code, the agreement statistic, the mean with its standard error, the cross-tabulation with the correlation, the failure-type counts, and a written answer to the Principle probe.}
\ifield{Level warrant}{The Procedure solution separates a reported quality figure into its parts, the reliability of the ratings behind it, the precision of the mean, and the relation between the automatic proxy and the human judgment, and then attributes the divergent items to named causes, which decomposes an observed figure into contributing parts and sits at Analyze over Conceptual knowledge. The Principle solution states that the figure estimates mean quality under the current traffic distribution, which is itself shaped by which users continued to use the system, so inputs that failed badly enough to drive users away are absent; and that rare high-cost inputs occur too seldom in a traffic-proportional sample to be estimated at all, so they require a stratified or adversarial evaluation set.}
\anchors{Agreement reported with a chance-corrected statistic, mean with standard error, correlation reported, and the divergent items classified with counts.}{Statistics computed and raw percentage agreement reported in place of a chance-corrected one, or the divergent items counted without failure types.}{The reported 4.3 accepted with no recomputation, or the automatic score treated as the outcome.}
\panchors{States that the figure estimates mean quality under the current traffic distribution shaped by retained users, and names rare high-cost inputs as the class a traffic-proportional sample cannot estimate.}{Answers that thirty days may be unrepresentative, or asks for a larger sample, without naming the survivorship mechanism or the rare-input class.}
\diagnostic{A student who computes agreement and correlations correctly and reads a traffic-sampled mean as system quality holds evaluation as the measurement of an average and does not hold it as the measurement of a distribution whose tail carries the cost, and will certify systems on the inputs that already work. Re-teach by stratifying this log by input type and reporting the mean rating per stratum.}

\itier{\LvlC}{The task specification and the stated cost per failure class are supplied with interface access to the model.}
\probe{Procedure}{Design the acceptance evaluation for this summarizer. Specify the failure taxonomy with a decision rule per class, the stratified evaluation set with a sampling rate per stratum, the total sample size derived from the precision required on the highest-cost class, the human review protocol with double rating and adjudication, and the numeric acceptance criteria tied to the stated cost per class.}
\probe{Principle}{Your acceptance criterion requires the highest-cost failure to occur below 0.5 percent. A colleague proposes measuring that rate with the model itself as judge, which is far cheaper. State the condition under which a model judge's estimate is biased in a predictable direction, and name the check that would detect the bias from a small labelled sample.}
\ifield{Evidence required}{The evaluation design with every listed component specified, the sample-size derivation, the acceptance criteria with their cost derivation, and a written answer to the Principle probe.}
\ifield{Level warrant}{The Procedure solution has no unique answer: the student defines failure classes, allocates sampling effort across strata, derives a sample size from a precision requirement on a rare class, and sets thresholds from costs, which is construction of a measurement instrument against a stated objective and sits at Create over Metacognitive knowledge, since the student must state the precision their own conclusion requires. The Principle solution states that a judge drawn from the same model family shares the generator's priors, so it under-detects the failures those priors produce and the bias runs toward optimism; the check is a labelled audit sample scored by both, reporting the judge's sensitivity on human-confirmed failures in place of its overall agreement.}
\anchors{Failure classes defined with decision rules, per-stratum sampling rates stated, the sample size derived from a stated precision on the rare class, double rating with an adjudication rule, and every threshold traced to a cost.}{Design complete and the sample size is asserted with no derivation, or the adjudication rule is missing.}{A single overall quality threshold with no failure taxonomy, or a sample drawn in proportion to traffic with no stratification.}
\panchors{States that a same-family judge shares the generator's blind spots and is optimistic, and names sensitivity on human-confirmed failures from a labelled audit sample as the check.}{Answers that a model judge is cheaper and roughly agrees with humans, or rejects the proposal without naming the direction of the bias or a check.}
\diagnostic{A student who designs a stratified evaluation and then accepts an unvalidated model judge is treating an automated scorer as an instrument without asking for its error rate on the class that decides the outcome, and will certify a deployment on a measurement that cannot see its own failure mode. Re-teach by having the student measure the judge's sensitivity on fifty human-confirmed failures from this log.}

\ifield{AI-use condition}{Learner mode at the \LvlA{} tier, where the unaided written answers are scored. Production mode at the \LvlB{} and \LvlC{} tiers, where the system under evaluation is itself the tool the student operates. The documented failure mode is the object of the assessment: these models produce summaries containing entities, dates, and figures absent from the source, they supply citations to documents that do not exist, and they rate their own outputs higher than human annotators do. The student submits a verification record checking every named entity and every number in a sample of at least thirty outputs against the source document, reporting the unsupported-claim rate, and, at the \LvlC{} tier, one specific self-assessment by the tool shown to be wrong against a human rating.}
\end{instrument}

\begin{instrument}{A1\_S3\_E11 \textbullet\ Machine Learning}
\ifield{Target}{The Machine Learning row of Table~\ref{tab:A1_S3}.}
\ifield{Materials supplied}{Descriptions of four learning problems, one of which carries labels produced by the organization's own past accept-reject decisions; a labelled set of 40{,}000 records with a customer identifier appearing between one and nine times and a timestamp spanning 24 months; a hyperparameter grid; learning curves for training and validation error at seven training-set sizes; a label audit reporting 7 percent disagreement between two annotators on a re-labelled sample; a proposal to purchase 50{,}000 additional labels.}

\itier{\LvlA}{The four problem descriptions are supplied. Work from the descriptions alone.}
\probe{Procedure}{Classify each problem as supervised, unsupervised, or reinforcement learning, and state for each the target quantity, the loss to be minimized, and the source of the learning signal.}
\probe{Principle}{One of the four carries labels produced by the organization's own past decisions. State what the model can and cannot learn from those labels, and name the outcome that is never observed in that data set.}
\ifield{Evidence required}{A four-row classification sheet with target, loss, and signal source, and a written answer to the Principle probe.}
\ifield{Level warrant}{The Procedure solution matches each description against the definitions of the three settings and reads the target, the loss, and the signal from the description, which is classification against supplied definitions and sits at Understand over Conceptual knowledge. The Principle solution states that outcomes are recorded only for the records the previous policy accepted, so the model estimates the outcome conditional on acceptance and cannot estimate it for rejected records; the outcome for a rejected applicant is never observed, so the model reproduces the previous policy's boundary and its performance cannot be measured beyond it.}
\anchors{All four classified correctly with target, loss, and signal named for each.}{Three of four complete, or all four classified with two losses left unnamed.}{Reinforcement learning identified by the presence of sequences with no reward signal named, or the loss given as the evaluation metric.}
\panchors{States that only accepted records carry outcomes, that the model estimates the outcome given acceptance, and names the rejected applicants' outcomes as never observed.}{Answers that the data may be biased, or that historical decisions may have been unfair, without naming the unobserved quantity.}
\diagnostic{A student who classifies the four settings correctly and does not see the selective labelling in the fourth is treating a labelled table as a sample from the population, when it is a record of what a prior policy chose to observe, and will report a held-out score as the model's performance on all applicants. Re-teach with a simulation in which the true outcome is known for rejected cases and the measured score exceeds the true one.}

\itier{\LvlB}{Use the 40{,}000 records with their customer identifiers and timestamps, and the supplied grid.}
\probe{Procedure}{Implement nested cross-validation in which the outer split respects the time order and no customer appears in more than one fold, tune the single hyperparameter over the supplied grid in the inner loop, and report the outer generalization estimate with a bootstrap interval, the value selected in each outer fold, and the count of customers appearing in more than one fold.}
\probe{Principle}{A random k-fold split of the same data returns an area under the curve of 0.91, and your grouped, time-respecting split returns 0.78. State which figure estimates the quantity the deployment needs, and name the two separate mechanisms that account for the gap.}
\ifield{Evidence required}{Executable code with every preprocessing step inside the cross-validated pipeline, the outer estimate with its interval, the per-fold selected values, the overlap count, and a written answer to the Principle probe.}
\ifield{Level warrant}{The Procedure solution constructs grouped, time-ordered folds, nests a grid search inside each training fold, aggregates the outer scores, resamples for an interval, and audits fold membership, which is execution of a defined multi-step protocol on supplied data and sits at Apply over Procedural knowledge. The Principle solution names the grouped, time-respecting figure as the relevant one and separates two mechanisms: records from one customer appearing in both training and test allow the model to memorize customer-level effects that are unavailable for a new customer, and training on later periods allows the model to use regime information that will not exist at prediction time.}
\anchors{Zero customer overlap between folds, the outer split ordered in time, every preprocessing step fitted inside the pipeline, and the outer estimate reported with an interval and the per-fold selections.}{Grouping applied and the time order ignored, or the interval omitted, with the rest of the protocol correct.}{A scaler or imputer fitted on the full data set before splitting, or the hyperparameter selected on the outer folds.}
\panchors{Selects the grouped, time-respecting estimate and names customer-level memorization and temporal regime information as two distinct mechanisms.}{Names leakage as a single undifferentiated cause, or selects the higher figure because it used more data.}
\diagnostic{A student who implements nested cross-validation correctly and cannot separate the group mechanism from the time mechanism will apply grouping and forget the ordering, or the reverse, and will report whichever number a reviewer prefers. Re-teach by running this data under all four combinations of grouping and ordering and tabulating the four scores.}

\itier{\LvlC}{The learning curves, the train-validation gap, the label audit, and the 50{,}000-label purchase proposal are supplied.}
\probe{Procedure}{Appraise the three candidate interventions, more labelled data, a richer model class, and improved label quality, against the supplied learning curves and the annotator disagreement rate. Decide which constraint binds, project the gain from 50{,}000 further labels from the curve, state the error ceiling implied by the 7 percent disagreement, and defend the decision.}
\probe{Principle}{The training and validation curves have converged and sit together at a high error. A colleague reads convergence as evidence that the model class is adequate. State what converged curves at a high error level indicate, and name the intervention the curve rules out.}
\ifield{Evidence required}{A written appraisal citing specific points on the curve, the projected gain with its extrapolation stated, the ceiling calculation from the disagreement rate, the decision with its defense, and a written answer to the Principle probe.}
\ifield{Level warrant}{The Procedure solution reads two curves quantitatively, extrapolates one, converts an annotator disagreement rate into an achievable error bound, weighs three interventions against that evidence, and issues a defended decision, which is appraisal against stated criteria and sits at Evaluate over Conceptual knowledge. The Principle solution states that converged curves at a high error indicate a bias-limited fit or an irreducible noise floor, so the gap between the model and the data is not a variance problem; a richer model class, better features, or cleaner labels may help, and adding examples from the same distribution is the intervention the curve rules out.}
\anchors{The decision cites specific curve values, the 50{,}000-label projection states its extrapolation assumption, the label-noise ceiling is computed, and the defense addresses all three interventions.}{Decision made with a curve reading and the ceiling calculation omitted, or the projection asserted with no extrapolation stated.}{The proposal is endorsed on the general ground that more data helps, or the curves are described without numbers.}
\panchors{States that converged curves at high error indicate bias or a noise floor and names additional same-distribution data as the ruled-out intervention.}{Reads convergence as a healthy fit, or recommends regularization to close a gap the curves do not show.}
\diagnostic{A student who reads the curve competently and still recommends buying labels holds ``more data helps'' as a default rule detached from what the curve reports, and will spend the annotation budget against a bias-limited system. Re-teach by having the student predict the curve's next point before the purchase and check it against a held-out increment.}

\ifield{AI-use condition}{Learner mode at the \LvlA{} tier. Production mode at the \LvlB{} and \LvlC{} tiers. Generative tools emit pipelines that fit the scaler, the imputer, or the target encoder on the full data set before the split, and that use a plain k-fold splitter where a grouped or time-ordered splitter is required; the code runs, no warning appears, and the reported score is inflated by several points. The student submits a verification record stating for each preprocessing step whether it sits inside the object passed to the cross-validator, reporting the customer overlap and the timestamp overlap between every pair of folds, and, at the \LvlC{} tier, one specific leakage path found in the tool's code and named.}
\end{instrument}

\begin{instrument}{A1\_S3\_E12 \textbullet\ Classical ML}
\ifield{Target}{The Classical ML row of Table~\ref{tab:A1_S3}.}
\ifield{Materials supplied}{A tabular set of 90{,}000 rows and 180 mixed-type features containing two blocks of predictors correlated above 0.95, with one price variable whose observed range stops at 340; four fitted models with their reported coefficients or importances (ridge, lasso, random forest, gradient boosting); a stakeholder requirement that the predicted response be non-decreasing in price; a covariate shift report showing the price distribution moving beyond 340 in the coming quarter; two candidate models with equal held-out performance.}

\itier{\LvlA}{The four fitted models and their reported quantities are supplied. Work from the reports alone.}
\probe{Procedure}{For each model state what the reported quantity means in its own terms (a coefficient at fixed values of the other predictors, a split-count importance, a permutation importance), name the family's inductive bias, and identify which of the four reports the supplied correlated feature block makes unreadable.}
\probe{Principle}{Lasso selected feature A and dropped feature B, and A and B correlate at 0.97. State what that selection tells you about B, and describe the change to the sample that would flip which of the two is retained.}
\ifield{Evidence required}{A four-row sheet with the meaning of the reported quantity, the inductive bias, and the readability verdict for each, and a written answer to the Principle probe.}
\ifield{Level warrant}{The Procedure solution matches each reported quantity against its definition and matches each family against its stated bias, which is interpretation against supplied definitions and sits at Understand over Conceptual knowledge. The Principle solution states that lasso's selection under near-collinearity is arbitrary and carries no information about B, since the penalty is minimized by loading one of the two, and that a modest resample, a change of scaling, or a small perturbation of the penalty path flips the retained variable; elastic net or stability selection over resamples is the remedy.}
\anchors{All four reported quantities correctly explained with the inductive bias named, and the unreadable report correctly identified with the reason.}{Three of four explained, or all four explained with the readability verdict asserted without a reason.}{Coefficients read as effects irrespective of the other predictors, or split-count importance treated as equivalent to permutation importance.}
\panchors{States that the selection carries no information about B and names a resample, a rescaling, or a penalty perturbation as flipping the choice.}{Reads the selection as evidence that A matters and B does not, or answers that collinearity should be removed without saying what the selection means.}
\diagnostic{A student who explains all four reports and reads a lasso selection as a finding about the dropped variable holds sparsity as a discovery procedure, when under collinearity it returns one minimizer among many, and will tell a stakeholder that a correlated feature is irrelevant. Re-teach by refitting on twenty bootstrap resamples of this table and tabulating how often each of the two is retained.}

\itier{\LvlB}{Use the 90{,}000-row table with all 180 features.}
\probe{Procedure}{Under one split protocol, fit a cross-validated elastic net and a gradient-boosted tree. Report the selected penalty and mixing parameter, held-out discrimination and a calibration slope and intercept for both models, and permutation importance for the top ten features of each with a null band obtained by permuting the response.}
\probe{Principle}{Permutation importance for feature A is large, and refitting the model without A returns the same held-out score. State the condition on the feature set that produces both results, and name what permutation importance measures that refitting without the feature does not.}
\ifield{Evidence required}{Executable code, the selected hyperparameters, the discrimination and calibration figures for both models, the importance tables with the null band, and a written answer to the Principle probe.}
\ifield{Level warrant}{The Procedure solution runs two cross-validated fits under one protocol, extracts selected hyperparameters, computes discrimination and calibration, and estimates importances against a permutation null, which is execution of a defined multi-step procedure on supplied data and sits at Apply over Procedural knowledge. The Principle solution states that A is nearly duplicated by a correlated feature, so permutation importance measures how much this particular fitted model relies on A, evaluating it at feature combinations the joint distribution never produces, whereas refitting without A measures the information A adds beyond the remaining features; the two quantities answer different questions and diverge exactly under redundancy.}
\anchors{Both models fitted under one protocol with hyperparameters reported, calibration slope and intercept given alongside discrimination, and importances reported against a permutation null band.}{Both models fitted and calibration omitted, or importances reported without a null band.}{Impurity-based importances reported as permutation importances, or the two models compared under different splits.}
\panchors{Names near-duplication by a correlated feature and distinguishes reliance of the fitted model from information added beyond the remaining features.}{Answers that the importances are unstable, or that correlated features should be removed, without distinguishing the two quantities.}
\diagnostic{A student who computes importances correctly and reports them as the features that matter has taken a model-reliance measure for an information measure, and will tell a stakeholder that a redundant proxy is a driver of the outcome. Re-teach by computing both quantities for the correlated block in this table and showing the two orderings disagree.}

\itier{\LvlC}{The two equal-performing models, the monotonicity requirement, and the covariate shift report are supplied.}
\probe{Procedure}{Appraise the two models against the monotonicity requirement, the projected shift in the price distribution, and their behavior outside the observed price range. Report each model's prediction at prices of 320, 340, 400, and 500, decide which model is fit for the coming quarter, and defend the choice.}
\probe{Principle}{The stakeholder proposes keeping the tree ensemble and meeting the requirement by constraining every split to be non-decreasing in price. State whether the constrained ensemble satisfies the requirement at prices above the largest one observed, and state what the constraint changes and what it leaves unchanged about the predictions the coming quarter would draw.}
\ifield{Evidence required}{The four predictions per model, the monotonicity check with any violation located, the decision with its defense, and a written answer to the Principle probe.}
\ifield{Level warrant}{The Procedure solution evaluates two models against three criteria that conflict, since the ensemble wins on in-range fit and the linear model wins on the constraint and the extrapolation, and issues a defended decision, which is appraisal against stated criteria and sits at Evaluate over Conceptual knowledge. The Principle solution reasons about a model the student did not fit: a monotone split constraint forces every tree to be non-decreasing in price, which removes violations inside the observed range; above the outermost split on price every input falls in one leaf, so the ensemble returns a single constant, a constant is non-decreasing, and the requirement is satisfied there by a prediction that does not respond to price at all, which is the whole of the range the projected shift introduces.}
\anchors{All eight predictions reported, the monotonicity violation located at a specific price interval if present, the decision issued, and the defense cites the out-of-range predictions.}{Predictions reported and the monotonicity check performed only on the observed range, or the decision defended on held-out score alone.}{The models are declared equivalent because their held-out scores match, or no out-of-range prediction is produced.}
\panchors{States that the ensemble returns a constant above the largest observed split, that a constant satisfies a non-decreasing requirement without responding to price, and that the constraint alters the fit inside the observed range and leaves the out-of-range prediction flat.}{Answers that the constraint makes the ensemble acceptable, or that monotone constraints are unavailable in boosting, without addressing the range above the largest observed price.}
\diagnostic{A student who reports all eight predictions and expects a monotone constraint to make the ensemble fit for the shift has conflated the shape of a fitted function inside the training range with its behavior outside that range, and will certify a constrained model that is flat across exactly the prices the coming quarter contains. Re-teach by plotting both models' predictions across the full projected price range.}

\ifield{AI-use condition}{Learner mode at the \LvlA{} tier. Production mode at the \LvlB{} and \LvlC{} tiers. Generative tools return impurity-based importances under the label ``feature importance'', which is biased toward high-cardinality and continuous predictors, and they apply target encoding to high-cardinality categoricals outside the cross-validation fold, which leaks the response into the feature and raises the reported score. The student submits a verification record naming the importance estimator actually computed, reproducing one importance by a second method, stating where every encoder was fitted relative to the split, and, at the \LvlC{} tier, one specific defect found in the tool's proposed feature pipeline.}
\end{instrument}

\begin{instrument}{A1\_S3\_E13 \textbullet\ Deep Learning}
\ifield{Target}{The Deep Learning row of Table~\ref{tab:A1_S3}.}
\ifield{Materials supplied}{An eight-layer convolutional architecture specification with layer types, kernel sizes, strides, and channel counts; a training script with a fixed schedule; 120{,}000 labelled images in which a background acquisition artifact is correlated with the label in the training split and absent from a supplied shifted subset; per-epoch loss logs and per-layer gradient norm logs from a completed run; a saliency implementation and a background-replacement utility.}

\itier{\LvlA}{The architecture specification is supplied. Work from the specification alone.}
\probe{Procedure}{State what each layer computes, give the tensor shape and the learnable parameter count after each stage, report the receptive field at the final convolution, and identify the layers that hold no learnable parameters.}
\probe{Principle}{A colleague proposes removing every activation function to speed up training while keeping all eight layers. State the class of functions the network can then represent, and give the number of layers that would represent the same class.}
\ifield{Evidence required}{An annotated specification with shapes, parameter counts, the receptive field, and the parameterless layers marked, and a written answer to the Principle probe.}
\ifield{Level warrant}{The Procedure solution renders the supplied specification as an equivalent numeric description of the same object: each layer's output shape and parameter count follow from its own declared kernel, stride, padding, and channel counts, the receptive field accumulates those kernels and strides along the stack, and the parameterless layers are the ones whose definitions carry no weights. Restating a given representation in another form is the interpreting process, so this path sits at Understand over Conceptual knowledge; no method is selected, no data is processed, and no property of a trained artifact is measured, so no step on this path is the application of a procedure to a case. The Principle solution states that a composition of affine maps is itself an affine map, so the eight-layer network without activations represents a single affine transformation, and one layer represents the same class; depth without a nonlinearity adds parameters and no expressiveness.}
\anchors{Every shape and parameter count correct, the receptive field correct, and all parameterless layers identified.}{Shapes correct with two or fewer parameter counts wrong, or the receptive field omitted.}{Shapes propagated without accounting for stride or padding, or normalization layers reported as parameterless when they carry scale and shift.}
\panchors{States that the composition collapses to a single affine map and that one layer suffices.}{Answers that the network would train faster or perform worse, without naming the function class or the equivalent depth.}
\diagnostic{A student who computes every shape correctly and cannot say what removing the activations leaves holds depth as an architectural quantity and does not hold it as repeated nonlinear composition, and will treat layer count as the thing that gives a network its capacity. Re-teach by fitting an eight-layer linear stack and a single linear layer on the same data and comparing the two.}

\itier{\LvlB}{Run the supplied training script on the image set under the stated schedule.}
\probe{Procedure}{Execute the schedule, logging training and validation loss per epoch and the gradient norm per layer. Identify from those logs which pathology the run exhibits among overfitting, saturated units, and an unstable learning rate, apply the fix specified for that pathology, rerun, and report the measured change in validation loss and in the per-layer gradient norms.}
\probe{Principle}{Validation accuracy is flat over the last twenty epochs and validation cross-entropy rises over the same epochs. State what the model is doing to its predicted probabilities, and say which of the two quantities you would select the deployment checkpoint on, given that the deployment thresholds the score.}
\ifield{Evidence required}{The two runs' logs and curves, the pathology named with the log feature that identifies it, the fix applied, the measured change, and a written answer to the Principle probe.}
\ifield{Level warrant}{The Procedure solution executes a training schedule, reads two diagnostic logs against known signatures, applies the matching remedy, and re-measures, which is execution of a defined diagnostic procedure on supplied materials and sits at Apply over Procedural knowledge. The Principle solution states that the model is growing more confident on both the cases it classifies correctly and the cases it classifies wrongly, so the cross-entropy on the errors grows while the arg-max is unchanged, and that a thresholded deployment depends on the probability, so the checkpoint should be selected on the loss or on a calibration measure.}
\anchors{Both runs complete with per-epoch losses and per-layer gradient norms logged, the pathology named with the specific log feature identifying it, and the change measured on both quantities.}{Runs complete and the pathology is named without citing the log feature, or the fix is applied and the change is reported on validation loss alone.}{The pathology is named from the validation loss alone with no gradient norms, or the fix changes several settings at once so the effect cannot be attributed.}
\panchors{States that confidence is increasing on both correct and incorrect cases so the loss on errors grows at unchanged arg-max, and selects the checkpoint on the loss or a calibration measure.}{Reads the rising loss as overfitting without reference to the predicted probabilities, or selects the highest-accuracy checkpoint.}
\diagnostic{A student who diagnoses the curves and then selects the highest-accuracy checkpoint holds accuracy as the quantity training optimizes and does not hold the predicted probability as an output with its own quality, and will deploy an overconfident checkpoint into a thresholded decision. Re-teach by plotting the reliability diagram of both checkpoints on this validation set.}

\itier{\LvlC}{The trained network, the shifted subset, the saliency implementation, and the background-replacement utility are supplied.}
\probe{Procedure}{Audit the learned representation. Run saliency on fifty correctly classified images from the main set and fifty from the shifted subset, run the background-replacement intervention and report the accuracy before and after on both sets, and issue a verdict on whether the network uses the intended signal, stating the residual uncertainty in the verdict.}
\probe{Principle}{The saliency maps highlight the object in every image you inspected, and accuracy still collapses when the background is replaced. State which of the two results is the stronger evidence about what the network uses, and name the documented property of saliency maps that explains the disagreement.}
\ifield{Evidence required}{The saliency panels for both sets, the four accuracy figures from the intervention, the verdict with its residual uncertainty, and a written answer to the Principle probe.}
\ifield{Level warrant}{The Procedure solution weighs two sources of evidence against each other, one observational and one interventional, and issues a defended verdict about the student's own confidence in it, which is appraisal against stated criteria over knowledge of the limits of one's own method and sits at Evaluate over Metacognitive knowledge. The Principle solution states that the intervention is the stronger evidence because it changes the input and measures the change in output; saliency maps have been shown to be largely insensitive to the model's parameters and to label randomization, producing similar-looking maps for a randomly initialized network, so a map that looks correct is not evidence that the highlighted region drove the decision.}
\anchors{Saliency run on both sets, the four accuracy figures reported, the verdict issued, and the residual uncertainty names a specific alternative the evidence does not exclude.}{Both procedures run and the verdict is issued with no residual uncertainty stated, or the intervention is run on one set only.}{The verdict is issued from the saliency maps alone, or the intervention is reported without a before-and-after comparison.}
\panchors{Selects the intervention and cites the insensitivity of saliency maps to parameter and label randomization as the reason the map is not faithful.}{Treats the two results as equally informative, or attributes the disagreement to noise in the saliency computation.}
\diagnostic{A student who runs both procedures and trusts the saliency map is treating a visualization as an explanation, and will certify a shortcut-reliant network on the strength of maps that a randomly initialized network produces just as readily. Re-teach by producing saliency maps from a randomly initialized copy of this network and placing them beside the trained ones.}

\ifield{AI-use condition}{Learner mode at the \LvlA{} tier. Production mode at the \LvlB{} and \LvlC{} tiers. Generative tools emit training code that leaves the training augmentation in the validation transform, or that never calls the evaluation mode before validating, so normalization statistics continue to update on the validation batches; the run completes, no error is raised, and the reported validation figure does not correspond to any deployable configuration. The student submits a verification record showing the evaluation-mode call, the transform actually applied to the validation loader, a fixed-seed reproduction of one validation figure, and, at the \LvlC{} tier, one specific defect found in the tool's proposed interpretability procedure.}
\end{instrument}

\begin{instrument}{A1\_S3\_E14 \textbullet\ NLP}
\ifield{Target}{The NLP row of Table~\ref{tab:A1_S3}.}
\ifield{Materials supplied}{One sentence with four processed forms of it (a token sequence, a lemma sequence, a part-of-speech tagged sequence, a dependency parse); 20{,}000 support tickets labelled into six categories, where routed tickets carry a ticket-system header string; a pretrained transformer checkpoint; a held-out set enriched in negation and code-switched text; a subgroup annotation marking dialect; an error analysis over negation, sarcasm, code-switching, and the dialect subgroup with per-class rates and costs.}

\itier{\LvlA}{The sentence and its four processed forms are supplied. Work from the forms alone.}
\probe{Procedure}{Distinguish the four supplied forms by naming the operation that produced each, and state for each one query the form answers and one query it has discarded the information needed to answer.}
\probe{Principle}{Construct from the supplied ticket text two sentences with identical bag-of-words representations and opposite operational meaning, and state the class of information a bag-of-words representation cannot carry.}
\ifield{Evidence required}{A four-row sheet naming the operation, the answerable query, and the discarded query for each form, and the constructed sentence pair with the written answer to the Principle probe.}
\ifield{Level warrant}{The Procedure solution matches each form against the definition of the operation that produces it and reads off what each representation retains, which is recognition against supplied definitions and sits at Understand over Conceptual knowledge. The Principle solution requires constructing an instance: a pair such as ``escalate before you refund'' and ``refund before you escalate'' shares a multiset of tokens and reverses the instruction, so the representation cannot carry word order or the syntactic scope that order determines, which includes the scope of negation and the direction of a relation.}
\anchors{All four operations identified with an answerable and a discarded query for each.}{Three of four identified, or all four identified with fewer than three discarded queries named.}{Lemmatization and stemming conflated, or the dependency parse described as a part-of-speech sequence.}
\panchors{Produces a valid pair with identical token multisets and opposite meaning, and names word order and syntactic scope as the discarded information.}{Asserts that bag-of-words loses order without producing a pair, or produces a pair whose token multisets differ.}
\diagnostic{A student who names all four operations and cannot construct the pair holds the representations as a pipeline sequence, when each one is a choice about what information survives, and will select a bag-of-words baseline for a task whose labels turn on negation scope. Re-teach by scoring a bag-of-words model on the negation-enriched held-out set in this instrument.}

\itier{\LvlB}{Use the 20{,}000 labelled tickets and the supplied checkpoint.}
\probe{Procedure}{Build the pipeline with the tokenizer stated and its vocabulary size reported. Under one stratified split, fit a TF-IDF linear classifier and fine-tune the supplied transformer, and report macro and per-class F1 with the confusion matrix for both, together with the twenty highest-weight features per class for the linear model.}
\probe{Principle}{The highest-weight feature for the billing dispute class is the ticket-system header string that routed tickets carry. State what that weight tells you about how the labels were produced, and give the deployment condition under which this model's performance on that class falls to chance.}
\ifield{Evidence required}{Executable code, the reported vocabulary size, both models' per-class F1 and confusion matrices, the feature-weight tables, and a written answer to the Principle probe.}
\ifield{Level warrant}{The Procedure solution tokenizes, vectorizes, fits two classifiers under one split, and extracts per-class metrics and model weights, which is execution of a defined multi-step procedure on supplied data and sits at Apply over Procedural knowledge. The Principle solution states that the header string was written into the ticket after the routing decision that determined the label, so the feature encodes the label and carries none of the ticket's content, and that at deployment the model scores tickets before routing, when the string is absent, so the class collapses to whatever the remaining content supports.}
\anchors{Both models fitted under one split with vocabulary size reported, per-class F1 and confusion matrices for both, and the weight tables produced for all six classes.}{Both models fitted and only macro F1 reported, or the weight tables produced for a subset of classes.}{The split is not stratified so a minority class is absent from the test fold, or the two models are evaluated on different splits.}
\panchors{States that the header is written after the routing decision, so the feature encodes the label, and that the class collapses when tickets are scored before routing.}{Reads the header as an informative content feature, or proposes removing it as noise without stating why it was predictive.}
\diagnostic{A student who fits both models and reads the leaked header as a useful feature is inspecting weights as a curiosity and does not use them as a leakage check, and will ship a classifier whose strongest feature does not exist at prediction time. Re-teach by refitting with the header removed and comparing the per-class F1 on that class.}

\itier{\LvlC}{The error analysis over the four failure classes, the subgroup annotation, and the per-class costs are supplied.}
\probe{Procedure}{Audit the deployed classifier against each of the four failure classes. Draw a stratified error sample per class, report each class's rate with an interval and its cost, decide for each class between targeted data collection, a model change, and scoping the system out of that input, and write the residual-harm statement for the dialect subgroup finding.}
\probe{Principle}{You propose adding 2{,}000 negation-heavy examples. State what that addition changes about the decision boundary and what it leaves unchanged about the subgroup disparity, and name the condition under which adding more data widens that disparity.}
\ifield{Evidence required}{The per-class error rates with intervals and costs, the four decisions with their reasons, the residual-harm statement, and a written answer to the Principle probe.}
\ifield{Level warrant}{The Procedure solution weighs three remedies against four failure classes whose rates and costs differ, issues a decision for each, and states the harm its own decisions leave in place, which is appraisal against stated criteria over knowledge of the limits of one's own remedy and sits at Evaluate over Metacognitive knowledge. The Principle solution states that added examples move the boundary in the region where they are dense, so negation examples improve negation handling and do not touch a disparity produced by a different linguistic distribution; and that under an average-loss objective, adding examples drawn from the majority distribution lowers the subgroup's share of the loss and widens the gap.}
\anchors{All four classes sampled with rates, intervals, and costs reported, a decision with a reason for each, and a residual-harm statement naming the affected group and the harm.}{Rates reported for all four and the intervals omitted, or one class decided without a reason.}{Remedies proposed without per-class rates, or the subgroup finding addressed by a general fairness statement.}
\panchors{States that the added examples move the boundary only where they are dense, that the dialect disparity is untouched, and that majority-distribution data under an average-loss objective widens the gap.}{Answers that more data helps all classes, or that the model should be retrained on balanced data, without naming the objective that produces the widening.}
\diagnostic{A student who runs a competent error analysis and expects added data to close the subgroup gap holds data volume as a universal remedy detached from the distribution the data is drawn from, and will grow the training set and widen the disparity. Re-teach by retraining on this corpus with 2{,}000 majority-distribution additions and reporting the subgroup gap before and after.}

\ifield{AI-use condition}{Learner mode at the \LvlA{} tier. Production mode at the \LvlB{} and \LvlC{} tiers. Generative tools produce annotation guidelines and synthetic labelled examples that reproduce the generating model's own label distribution, and they mislabel negation scope and sarcasm at close to the rate the classifier under test fails on them, so synthetic augmentation reinforces the error it was meant to fix; they also report evaluation figures for runs that were never executed. The student human-labels a random 100 of any tool-generated examples and reports the tool's label error rate before those examples enter training, and, at the \LvlC{} tier, names one specific failure class the tool's proposed remedy would not address.}
\end{instrument}

\begin{instrument}{A1\_S3\_E15 \textbullet\ Uncertainty Quantification/Characterization}
\ifield{Target}{The Uncertainty Quantification/Characterization row of Table~\ref{tab:A1_S3}.}
\ifield{Materials supplied}{A deterministic thermal-stress simulator with six uncertain inputs and their declared distributions, two of which are correlated; a report listing six uncertainty sources; a mesh convergence study at four refinement levels; forty physical measurements at the operating point; an existing uncertainty report supporting a stated safety margin; the safety requirement the margin must satisfy.}

\itier{\LvlA}{The report listing six uncertainty sources is supplied. Work from the report alone.}
\probe{Procedure}{Classify each of the six sources as aleatory or epistemic, and state for each whether collecting more observations of the same kind reduces it and, where it does not, what would.}
\probe{Principle}{The report reduced the uncertainty on one input by collecting more measurements of it, and the total output uncertainty barely moved. State the two distinct conditions that would each produce that result, and say how you would tell them apart.}
\ifield{Evidence required}{A six-row classification with the reducibility verdict and the reducing action for each, and a written answer to the Principle probe.}
\ifield{Level warrant}{The Procedure solution matches each source against the definitions of inherent variability and of lack of knowledge and reads the reducibility of each from that classification, which is classification against supplied definitions and sits at Understand over Conceptual knowledge. The Principle solution gives two conditions: the input's total sensitivity index is small, so the output is insensitive to it whatever its spread; or the output variance is dominated by a different term, so shrinking one contribution changes the total by little. The two are separated by computing the sensitivity indices and the variance budget by source.}
\anchors{All six classified correctly with a reducibility verdict and, for the irreducible ones, the action that would reduce them.}{Five of six classified correctly, or all six classified with two reducing actions missing.}{Aleatory and epistemic distinguished by the source's physical origin with no appeal to reducibility, or every source declared reducible by more data.}
\panchors{Gives both conditions, low sensitivity and domination by another term, and names sensitivity indices with a variance budget as the way to separate them.}{Offers one condition, or answers that the input was unimportant with no reference to sensitivity or to the rest of the budget.}
\diagnostic{A student who classifies the six sources correctly and cannot give both conditions is holding uncertainty reduction as an attribute of individual inputs, when each reduction is a contribution to a decomposed total, and will keep measuring the input that is easiest to measure. Re-teach by computing the variance budget for this simulator and showing which term dominates.}

\itier{\LvlB}{Use the simulator, the six declared input distributions, and their stated correlation.}
\probe{Procedure}{Execute Monte Carlo propagation at the stated sample size with a fixed and reported seed, sampling the two correlated inputs from their joint specification. Report the output mean and 95th percentile with percentile bootstrap intervals, compute classical first-order and total Sobol indices with confidence intervals, compute Shapley effects with confidence intervals, and report the sum of each index set.}
\probe{Principle}{The classical first-order Sobol indices sum to 0.62 while the Shapley effects sum to 1. State what a shortfall below one represents when the inputs are independent, state why that reading is unavailable for this simulator, and name the design decision that would be wrong if inputs were screened on the classical first-order indices alone.}
\ifield{Evidence required}{Executable code with the seed and the sample size reported, the output summaries with intervals, all three index sets with intervals, each set's sum, and a written answer to the Principle probe.}
\ifield{Level warrant}{The Procedure solution draws a correlated sample, evaluates the simulator across it, forms two output summaries with resampled intervals, and estimates variance-based sensitivity indices under both the classical and a dependence-valid definition with their own intervals, which is execution of a defined multi-step procedure on a supplied model and sits at Apply over Procedural knowledge. The Principle solution states that under independent inputs the functional ANOVA decomposition is orthogonal, the first-order indices partition the share of variance attributable to inputs acting alone, and the shortfall below one is exactly the share carried by interaction terms. It then states that two of these inputs are dependent, so the decomposition is no longer orthogonal, the classical indices no longer partition the variance, and the 0.38 mixes interaction effects with the covariance contribution shared between the correlated pair; an allocation of that shared share requires a stated generalized definition, such as full and independent indices or the Shapley effects, which is why those sum to one here. It closes by stating that screening on the classical first-order indices alone would fix at its nominal value an input whose first-order index is near zero and whose total index is large, removing a term carrying a substantial share of the variance, and would additionally misread a correlated input whose apparent influence is carried by its partner.}
\anchors{Seed and sample size reported, the correlated pair sampled from the joint specification, both output summaries with bootstrap intervals, and all three index sets with intervals and their sums.}{Propagation complete with the indices reported without intervals, or one of the three index sets omitted.}{The 95th percentile reported from a sample too small for its own interval to be computed, the correlated inputs sampled independently, or a single index set reported as ``sensitivity''.}
\panchors{States that the shortfall is the interaction share only under independent inputs, that the dependence between two inputs makes the classical decomposition non-orthogonal so the 0.38 mixes interaction with the shared covariance contribution and needs a generalized definition to allocate, and describes fixing an input with a small first-order and a large total index as the wrong decision.}{Names interaction effects as the whole of the shortfall with no reference to the dependence, answers that the indices should sum to one and that the model is misspecified, or attributes the shortfall to estimation error alone.}
\diagnostic{A student who computes all three index sets and still reads the classical shortfall as pure interaction has taken the variance decomposition as an identity that holds for any inputs, when its orthogonality is what independence buys, and will report attributions for correlated inputs that assign one input's influence to its partner. Re-teach by recomputing the classical indices on this simulator with the correlation set to zero and comparing the shortfall against the Shapley allocation.}

\itier{\LvlC}{The existing uncertainty report, the mesh convergence study, the forty measurements, and the safety requirement are supplied.}
\probe{Procedure}{Appraise the report's uncertainty budget against the terms it omits. Estimate the discretization contribution from the mesh convergence study, estimate the model-form contribution as a bias with an interval from the forty measurements, recompute the safety margin with both terms included, and decide whether the stated requirement is met.}
\probe{Principle}{A colleague proposes closing the gap by adjusting two of the simulator's uncertain inputs until the predictions match the forty measurements, then propagating the adjusted distributions. State what that adjustment does to the model-form discrepancy and to the physical meaning of those two inputs, and state at which operating points the resulting margin would still hold.}
\ifield{Evidence required}{The two estimated terms with their derivations, the recomputed margin, the decision against the requirement, and a written answer to the Principle probe.}
\ifield{Level warrant}{The Procedure solution judges a supplied budget against a completeness criterion, quantifies two omitted terms from separate evidence sources, recombines them, and issues a decision against a stated requirement, which is appraisal against stated criteria and sits at Evaluate over Conceptual knowledge. The Principle solution traces where the discrepancy goes: adjusting inputs until the predictions match the observations absorbs the difference between the simulator and the system into the input distributions, so the term leaves the budget without leaving the model; the two adjusted inputs then carry a compensation fitted at one operating point, so their posted distributions no longer estimate the physical quantities they name, and the margin they support is licensed only at the operating point the forty measurements came from.}
\anchors{Both omitted terms quantified with their derivations shown, the margin recomputed, and the decision issued against the numeric requirement.}{One omitted term quantified and the other acknowledged, or the margin recomputed without a decision against the requirement.}{The report is endorsed because the propagation was executed correctly, or the measurements outside the distribution are treated as outliers.}
\panchors{States that the adjustment absorbs the model-form discrepancy into the input distributions so the budget only appears complete, that the two inputs stop estimating the physical quantities they name, and that the margin holds only at the calibrated operating point.}{Accepts the adjustment as a calibration that improves the model, or rejects it as overfitting, without naming what the discrepancy is absorbed into or where the margin then applies.}
\diagnostic{A student who quantifies both omitted terms and then accepts input tuning as the remedy is treating model-form error as a quantity that can be assigned to whichever input will absorb it, and will report physically implausible input distributions beside a safety margin that holds only where the calibration data were taken. Re-teach by placing the forty measurements on the propagated distribution and computing the implied discrepancy.}

\ifield{AI-use condition}{Learner mode at the \LvlA{} tier. Production mode at the \LvlB{} and \LvlC{} tiers. Generative tools produce Monte Carlo code that draws every input independently even when a correlation is specified, that reuses one seed across nominally independent replicates so the bootstrap intervals collapse, and that reports Sobol indices from a sample far below the size those estimators require, with no interval attached. The student submits a verification record giving the seed policy, the realized correlation of the sampled inputs against the specification, the index confidence intervals, and, at the \LvlC{} tier, one specific omission found in the tool's proposed uncertainty budget.}
\end{instrument}

\begin{instrument}{A1\_S3\_E16 \textbullet\ Data Mining}
\ifield{Target}{The Data Mining row of Table~\ref{tab:A1_S3}.}
\ifield{Materials supplied}{A transaction database of 2.4 million baskets over eighteen months with a product hierarchy; a promotions calendar recording which items shared a promotional endcap and when; descriptions of four mining tasks (association rule discovery, clustering, anomaly detection, sequential pattern mining); a mined rule set presented to management as business findings, with support and confidence for each rule; a proposed shelf-placement intervention; the capacity to run one controlled store-level experiment.}

\itier{\LvlA}{The four task descriptions are supplied. Work from the descriptions alone.}
\probe{Procedure}{Classify each of the four tasks, and state for each the shape of the input table it consumes, the object it returns, and the parameter that controls the size of that output.}
\probe{Principle}{A rule links item A to item B with confidence 0.85, and item B appears in 88 percent of all baskets. State what that confidence figure tells you about the relationship between A and B, and name the statistic that reports it correctly.}
\ifield{Evidence required}{A four-row sheet with the input shape, the output object, and the controlling parameter for each task, and a written answer to the Principle probe.}
\ifield{Level warrant}{The Procedure solution matches each description against task definitions and reads the input, output, and controlling parameter from each, which is classification against supplied definitions and sits at Understand over Conceptual knowledge. The Principle solution states that the confidence is the conditional probability of B given A, that 0.85 sits below the unconditional 0.88, so A is associated with a lower rate of B than the population baseline, and that lift or leverage, which compare the conditional against the marginal, report the association correctly.}
\anchors{All four tasks classified with input shape, output object, and controlling parameter named for each.}{Three of four complete, or all four classified with two controlling parameters missing.}{Clustering and anomaly detection distinguished by application with no reference to the output object, or the controlling parameter given as the algorithm name.}
\panchors{States that 0.85 is below the 0.88 baseline so the association is negative, and names lift or leverage as the correct statistic.}{Reads 0.85 as a strong relationship, or names lift without comparing the two numbers.}
\diagnostic{A student who classifies the four tasks correctly and reads a high confidence as a strong association has not held the consequent's base rate as part of the measurement, and will present rules whose consequents are simply common items. Re-teach by ranking this database's rules by confidence and by lift and comparing the two lists.}

\itier{\LvlB}{Use the 2.4 million baskets.}
\probe{Procedure}{Execute frequent itemset mining at a minimum support of 0.001, generate rules at a minimum confidence of 0.5, and compute lift and leverage for every rule. Report the number of frequent itemsets and the number of rules at each stage, and list the fifteen rules with the highest leverage together with their absolute support counts and their lift.}
\probe{Principle}{Lowering the minimum support from 0.001 to 0.0005 multiplies the rule count by forty, and the highest-lift rule in the new output rests on eleven baskets. State the relationship between the support threshold and the number of spurious high-lift rules, and name the quantity you would report beside lift to keep an eleven-basket rule out of a business finding.}
\ifield{Evidence required}{Executable code, the itemset and rule counts at each stage, the fifteen-rule table with absolute support and lift, and a written answer to the Principle probe.}
\ifield{Level warrant}{The Procedure solution runs a mining algorithm at a stated threshold, derives rules at a stated confidence, computes two interest measures, and reports counts at each stage, which is execution of a defined multi-step procedure on supplied data and sits at Apply over Procedural knowledge. The Principle solution states that the number of candidate itemsets grows steeply as the support threshold falls, so the maximum lift observable under no association rises with the number of candidates examined; a rule resting on eleven baskets has a lift estimate whose interval, computed from those eleven counts, spans values on both sides of one, and the absolute support count, a confidence interval on the lift, or a significance threshold with multiplicity control must accompany it.}
\anchors{Both thresholds applied as stated, counts reported at every stage, and the fifteen rules listed with absolute support and lift alongside leverage.}{Mining and rule generation complete and the stage counts are omitted, or lift is reported without absolute support.}{Rules ranked by confidence, or the support threshold applied to rules in place of itemsets.}
\panchors{States that lowering support multiplies the candidates so the maximum lift under no association rises, and names absolute support with an interval or a multiplicity-controlled significance threshold.}{Answers that low-support rules are unreliable without connecting the count of candidates to the observed maximum, or proposes raising the confidence threshold instead.}
\diagnostic{A student who runs the miner correctly and reports the top-lift rule holds lift as a measure of strength independent of how many hypotheses the search examined, and will surface an eleven-basket coincidence as a finding. Re-teach by permuting the item labels in this database and recording the maximum lift the miner returns at each support threshold.}

\itier{\LvlC}{The mined rule set presented as business findings, the promotions calendar, the proposed shelf intervention, and the single available experiment are supplied.}
\probe{Procedure}{Audit the top five rules. For each, report the absolute support, the lift with an interval, whether the antecedent and consequent sit in the same branch of the product hierarchy, and whether the two items shared a promotional endcap during the study window. Decide which rules justify the proposed intervention, and specify the controlled experiment that would establish the claim, naming the unit of randomization and the outcome.}
\probe{Principle}{Two of the rules link items that shared a promotional endcap for six of the eighteen months. State what the mined association measures in that case, and say what would happen to the rule if the intervention it suggests were implemented.}
\ifield{Evidence required}{The five-row audit table with all four columns, the per-rule decision with its reason, the experimental specification with its unit of randomization and outcome, and a written answer to the Principle probe.}
\ifield{Level warrant}{The Procedure solution weighs each rule against three criteria that can each disqualify it, statistical stability, hierarchical redundancy, and merchandising history, and issues a decision plus the design that would settle the residual question, which is appraisal against stated criteria and sits at Evaluate over Conceptual knowledge. The Principle solution states that the association records the effect of a past merchandising decision and does not measure a consumer affinity, so the pattern is a trace of the store layout already applied; re-implementing it may yield no incremental lift, and the observational data cannot separate the promotion, the placement, and any affinity.}
\anchors{All five rules audited on all four columns, each decided with a reason, and an experiment specified with a named randomization unit and a measurable outcome.}{Audit complete and the experiment specified without a randomization unit, or one rule decided without a reason.}{Rules accepted on lift alone, or the promotions calendar not consulted.}
\panchors{States that the association records the effect of the past endcap placement and does not measure an affinity, and that re-implementing it may produce no incremental lift because the data already contains the intervention.}{Notes that the promotion is a confounder without saying what the rule then measures, or proposes controlling for the promotion within the mined output.}
\diagnostic{A student who audits the statistics competently and never asks how the baskets were generated is treating a transaction database as an observation of preferences, when it is a record of past merchandising decisions, and will recommend re-implementing choices the data already reflects. Re-teach by mining the same database restricted to the twelve non-promoted months and comparing the two rule sets.}

\ifield{AI-use condition}{Learner mode at the \LvlA{} tier. Production mode at the \LvlB{} and \LvlC{} tiers. Generative tools produce mining code that ranks output by confidence, which places common consequents first, and they attach causal narratives to whatever the miner returns, writing that customers who buy one item are motivated to buy another. The student submits a verification record reporting the base rate of every consequent beside its confidence, and rewrites every causal sentence the tool produced as the associational claim the data supports or supplies the experiment that would license it; at the \LvlC{} tier the student names one specific rule for which the tool's narrative is contradicted by the promotions calendar.}
\end{instrument}

\subsection{Data Modeling}
\label{sec:A1_S4}

This sub-area covers the work that surrounds a fitted estimator: placing
it in a production path where it accepts an input and returns an output,
stating the adverse consequences of its being wrong or misused, evaluating
it against mathematical and domain criteria, and drawing the figures that
carry its evidence. The \LvlA{} band asks the student to read a deployment
diagram, a model card, validation memoranda, and a diagnostic plot, and to
state what each one reports. The \LvlC{} band asks the student to set
promotion thresholds, judge a mitigation, choose among candidate models under
a stated cost, and design a figure against the misreading it must prevent.
One misconception survives most instruction: that a model validated on a
held-out sample is validated for its use. Held-out performance is measured
on the sample that was available, under the decisions the previous system
made, and neither condition holds after deployment.

\subsubsection{Outcome matrix}
\label{sec:A1_S4_matrix}

\begin{landscape}
\footnotesize
\begin{longtable}{E S S S}
\caption{Student learning outcomes for Data Modeling.}
\label{tab:A1_S4}\\
\toprule
\textbf{Element of the taxonomy} & \textbf{\LvlA} & \textbf{\LvlB} & \textbf{\LvlC} \\
\midrule
\endfirsthead
\multicolumn{4}{l}{\footnotesize\itshape Table \thetable\ continued from the previous page.}\\
\toprule
\textbf{Element of the taxonomy} & \textbf{\LvlA} & \textbf{\LvlB} & \textbf{\LvlC} \\
\midrule
\endhead
\midrule
\multicolumn{4}{r}{\footnotesize\itshape Continued on the next page.}\\
\endfoot
\bottomrule
\endlastfoot

\elem{Model Development and Deployment}{A1\_S4\_E01} &
Explain how a trained model reaches a scoring request in production, naming the training pipeline, the registry entry, the serving feature transform, and the inference endpoint, and state which artifacts must be pinned for that request to be reproducible. \bl{Understand}{Conceptual} &
Implement a containerized inference endpoint that loads a registered model and applies the training feature transform, and verify it by replaying logged production requests, reporting score agreement to a stated tolerance and latency against a stated budget. \bl{Apply}{Procedural} &
Design a release procedure for a new model version, specifying the shadow-scoring period, the promotion criteria, the rollback trigger, and the monitoring signals, and justify every threshold against the stated cost of each error type. \bl{Create}{Conceptual} \\
\midrule

\elem{Model Risks and Mitigation Strategies}{A1\_S4\_E02} &
State a model's documented intended use, its approved input domain, its reported subgroups, and its recorded out-of-domain limitation from its model card and inventory entry, and identify which proposed uses that record does not authorize. \bl{Remember}{Factual} &
Decompose a subgroup disparity in decision rates into contributions from the fitted score distributions, the shared threshold, and calibration differences, attribute the largest, and show that the contributions reconcile to the observed total within rounding. \bl{Analyze}{Conceptual} &
Appraise a proposed mitigation against legal, statistical, and operational criteria, issue a decision, and write a residual-risk statement naming one exposure the mitigation leaves in place. \bl{Evaluate}{Metacognitive} \\
\midrule

\elem{Model analysis and Validation}{A1\_S4\_E03} &
Classify a validation activity as conceptual soundness review, benchmarking against an alternative, outcomes analysis, or ongoing monitoring, and state for each one claim about the model it supports and one claim it cannot. \bl{Understand}{Conceptual} &
Execute a resampling validation design that respects the time ordering of the records and embargoes the outcome lag, and report discrimination, the calibration slope and intercept with interval estimates, and every feature whose construction window crosses its fold origin. \bl{Apply}{Procedural} &
Decide which of a set of candidate models is fit for a stated use, and defend the choice with a cost-weighted analysis over the operating range that states the volume and effect size at which the performance difference between the candidates becomes decision-relevant. \bl{Evaluate}{Conceptual} \\
\midrule

\elem{Data Visualization}{A1\_S4\_E04} &
Interpret a model diagnostic figure by naming the quantity on each axis and the single model property the figure reports, and name one model property that the figure leaves undetermined. \bl{Understand}{Conceptual} &
Diagnose modelling defects from calibration curves with uncertainty bands, partial dependence with individual conditional expectation overlays, and cost curves built from held-out predictions, naming the model property each defect implicates and the sample size behind each plotted element. \bl{Analyze}{Procedural} &
Design the single figure that carries the evidence for a stated decision, and justify every encoding, aggregation, and uncertainty choice against a specific misreading that competing displays of the same data permit. \bl{Create}{Metacognitive} \\

\end{longtable}
\end{landscape}

\subsubsection{Assessment instruments}
\label{sec:A1_S4_assess}

Every instrument in this sub-area is administered on a machine carrying the
standard analysis stack, with the data sets, fitted model objects, and
documents named in its Materials field supplied locally and no network
access to any other model store or feature store. Generative tools are
barred at the \LvlA{} tier, permitted for execution at the \LvlB{} tier
against a written verification record, and permitted in production mode at
the \LvlC{} tier, where the student owes at least one named error or
limitation found in the tool's output.

\begin{instrument}{A1\_S4\_E01 \textbullet\ Model Development and Deployment}
\ifield{Target}{The Model Development and Deployment row of Table~\ref{tab:A1_S4}.}
\ifield{Materials supplied}{A gradient-boosted classifier serialized with a registry entry; the training feature transform as an importable module; a container specification; a log of 5{,}000 production scoring requests carrying the features the online service computed and the scores it returned; a latency budget of 80 milliseconds at the 95th percentile; a 14-day drift report; a stated cost ratio of 40 to 1 between a missed positive and a false alarm.}

\itier{\LvlA}{A deployment diagram and one traced request from the log are supplied. Work from the diagram and the trace alone.}
\probe{Procedure}{Label the diagram, naming the training pipeline, the registry entry, the feature transform applied at serving time, and the inference endpoint. Then explain how the traced request reaches a score, stating in order what each stage receives and what it returns, and list the artifacts that must be pinned for that request to return the same score tomorrow.}
\probe{Principle}{The feature library was upgraded one minor version last month. Since the upgrade the endpoint has answered every request with a well-formed score, no exception has been raised, and no alert has fired. State what that record of clean responses establishes about the served scores, state what it leaves open, and name the comparison that would settle the difference.}
\ifield{Evidence required}{The labelled diagram, the ordered account of the request path giving the input and the output of each stage, the pinned-artifact list, and a short written answer to the Principle probe.}
\ifield{Level warrant}{The Procedure solution matches diagram boxes against the standard component names and then reconstructs the path from the trace: the endpoint receives the raw request fields, the serving transform returns the encoded feature vector the registered model was fitted to accept, the model returns a score, and the response carries that score back with the version that produced it. The artifact list is read off that account as the objects whose values fix the mapping at each stage, which are the model binary, the transform version, and the training-time category vocabulary. Restating a supplied structure as an ordered account of what each stage receives and returns, and deriving the pinning requirement from that account, sits at Understand over Conceptual knowledge. The Principle solution separates the interface contract from the computation: clean responses establish that requests were accepted and well-formed numbers were returned, and they leave open whether the serving transform is still the function fitted at training, because a changed imputation default or a remapped category encoding returns a well-formed score that is wrong; the settling comparison scores a stored reference set whose training-time scores are known and compares them record by record.}
\anchors{All four components named, the request path given in order with the input and the output of each stage, and the artifact list covers the model binary, the transform version, and the training-time category vocabulary.}{Components named and the path given in order, and the artifact list omits the transform version or the category vocabulary.}{Registry entry and serving transform conflated, or the artifact list names only the model file.}
\panchors{States that the clean responses establish only that the interface held, that the serving transform may still compute a different function from the one fitted at training, and names a comparison against a stored reference set with known training-time scores.}{Reads the absence of errors as evidence that the deployment is correct, or answers that versions should match, without saying what the clean record leaves open.}
\diagnostic{A student who labels the pipeline correctly and reads a clean response log as evidence that the upgraded feature library is safe treats deployment as file placement and does not hold the training-serving identity as the thing versioning protects. Re-teach with a case in which an upgraded encoder remaps two categories and the endpoint keeps returning well-formed scores.}

\itier{\LvlB}{Use the supplied estimator, feature module, container specification, and request log.}
\probe{Procedure}{Implement a containerized endpoint that loads the registered model, applies the training feature transform, validates the request schema, and returns a score. Replay the 5{,}000 logged requests and report the maximum absolute difference between your scores and the logged scores, together with the 95th-percentile latency.}
\probe{Principle}{Your replay agrees with the log to $10^{-9}$ on all 5{,}000 requests, and the endpoint still produces skewed scores in production. Give one mechanism consistent with both facts, and state the check that would detect it.}
\ifield{Evidence required}{The container definition, the endpoint code, the replay script, the two reported statistics, and a written answer naming the mechanism and the check.}
\ifield{Level warrant}{The Procedure solution loads the pinned artifact, wires the transform, adds a schema validator, builds the container, replays the log, and computes two summary statistics, which is a defined multi-step procedure on supplied materials and sits at Apply over Procedural knowledge. The Principle solution recognizes that the replay conditions on the logged feature values, so it exercises only the path downstream of feature computation; the mechanism is a feature-side defect such as a late-arriving source row or an online store backfill, and the check recomputes the features from the source tables as of the request timestamp.}
\anchors{Endpoint runs from the container, the schema check rejects a malformed request, the maximum score difference is below $10^{-6}$, and the 95th-percentile latency is reported against the 80 millisecond budget.}{Endpoint runs and one of the schema check, the score comparison, or the latency measurement is missing or is produced outside the container.}{The training transform is reimplemented by hand, or the comparison is run on features other than those in the log.}
\panchors{States that the replay conditions on logged features, names a feature-side mechanism such as a backfill or a late-arriving row, and specifies point-in-time recomputation from source as the check.}{Attributes the residual skew to model drift or to randomness, or proposes rerunning the same replay.}
\diagnostic{A student who reproduces the logged scores to machine precision and reads that as proof the deployment is correct has taken score agreement as the definition of training-serving consistency and has not separated the feature computation path from the model code path. Re-teach point-in-time correctness on a feature store backfill before the \LvlC{} tier.}

\itier{\LvlC}{The drift report shows a 6 percent shift in one input feature and no shift in the score distribution. The latency budget, the retraining cadence proposal, and the 40 to 1 cost ratio apply.}
\probe{Procedure}{Design the release procedure for the next model version. State the shadow-scoring period, the promotion criteria with numeric thresholds, the rollback trigger, and the monitoring signals with their alert thresholds, and justify each threshold against the stated cost ratio.}
\probe{Principle}{Six weeks after promotion, a monitor on the input distribution and a monitor on the score distribution both sit inside their thresholds while the realized cost of the model's decisions has doubled. State which distribution moved over those six weeks, the distribution of the features or the distribution of the outcome given the features, and which one held. State why any statistic computed from the inputs and the score alone fails to identify that movement at every threshold setting. State the exposure carried by the one signal that would detect it, given when the values that signal needs arrive.}
\ifield{Evidence required}{The release procedure with every threshold and its derivation, and a written answer naming the distribution that moved, the argument for the blind spot, and the exposure accumulated while the detecting signal waits for its inputs.}
\ifield{Level warrant}{The Procedure solution has no unique answer: the student trades shadow duration against exposure, derives thresholds from the cost ratio, and produces an executable release plan, which sits at Create over Conceptual knowledge. The Principle solution separates covariate shift from concept drift, argues that the score is a fixed function of the features so every statistic of the inputs and the score is a functional of the feature distribution alone and cannot identify a change in the conditional distribution of the outcome at any threshold setting, and prices the residual exposure as the decision volume that clears between a change in that conditional and the arrival of the labels a realized-cost signal needs.}
\anchors{The plan is executable, shadow period and promotion thresholds are numeric and derived from the cost ratio, the rollback trigger is automatic and testable, and every monitoring signal carries an alert threshold.}{The plan is executable and the thresholds are asserted without derivation from the cost ratio, or the rollback trigger is left to manual judgment.}{The plan restates the \LvlB{} deployment steps with no promotion criterion and no rollback condition.}
\panchors{Names the conditional distribution of the outcome as what moved and the feature distribution as what held, argues that a statistic of inputs and scores alone cannot identify that conditional at any threshold, and prices the exposure as the volume decided before the labels arrive.}{Attributes the cost increase to data quality or to unspecified drift, or proposes tightening the thresholds already installed.}
\diagnostic{A student who writes a competent release plan and cannot explain a cost increase without input drift is monitoring the inputs as a proxy for the model and has not separated the input distribution from the conditional outcome distribution. That student ships services that alert on covariate movement of no consequence and raise nothing while the realized cost of the decisions rises.}

\ifield{AI-use condition}{Learner mode at the \LvlA{} tier, where the unaided labelling, the account of the request path, and the written answer are scored. Production mode is permitted at the \LvlB{} and \LvlC{} tiers. Generative tools reliably emit serving code that calls the transform's fit step on the incoming batch, so the encoder is refitted per request, the service runs, and the training vocabulary is silently re-derived; they also emit container files with unpinned base images and open dependency ranges while stating that the build is reproducible. The student submits a verification record naming the fit and transform calls in the serving path, the resolved versions of every dependency actually installed in the image, and, at the \LvlC{} tier, one specific error or limitation found in the tool's proposed release plan.}
\end{instrument}

\begin{instrument}{A1\_S4\_E02 \textbullet\ Model Risks and Mitigation Strategies}
\ifield{Target}{The Model Risks and Mitigation Strategies row of Table~\ref{tab:A1_S4}.}
\ifield{Materials supplied}{A model card and a model inventory entry for a deployed credit-limit model, the card carrying an enumerated authorized-use clause and one accuracy figure per reported subgroup at the approved threshold with no breakdown of the errors behind it; a subgroup performance table reporting approval rate, false positive rate, false negative rate, base rate, and calibration slope by group; the shared decision threshold; a two-page extract of the governing supervisory guidance and of the adverse-action notice requirement; a one-page memo proposing group-specific thresholds as a mitigation.}

\itier{\LvlA}{Work from the model card and the inventory entry. Four proposed uses of the model are listed on the cover sheet.}
\probe{Procedure}{State the model's documented intended use, its approved input domain, the subgroups on which performance was reported, and the limitation the card records for out-of-domain input. Then identify which of the four listed uses the entry does not authorize, citing the clause that excludes each one.}
\probe{Principle}{Twelve months after release every figure on the card still holds and every scored record falls inside the approved input domain, and the harm reported by one of the card's own subgroups triples. Give one mechanism by which a model meeting every documented figure produces that outcome, and state what a reported accuracy fixes about the model's errors and what it leaves free.}
\ifield{Evidence required}{A completed field sheet with the four documented items quoted from the card, the authorization decision for each of the four uses with its excluding clause, and a written answer to the Principle probe.}
\ifield{Level warrant}{The Procedure solution locates four named fields on the card and checks each proposed use against the enumerated authorized-use clause of the inventory entry, where a use absent from the enumeration is excluded by the clause that closes the list, so the whole path is retrieval and literal comparison against an explicit list and sits at Remember over Factual knowledge. The Principle solution states that a reported accuracy fixes the count of errors on the evaluation sample at the evaluated threshold and constrains neither the split between false positives and false negatives, nor the cost carried by each kind, nor their distribution over strata the reported partition does not separate, and it supplies a mechanism consistent with that: the error mix moves within an unchanged accuracy, or the harm concentrates on an intersection of two reported groups, or the cost per error rises while the error count holds.}
\anchors{All four documented items quoted correctly and all four proposed uses decided with the excluding or authorizing clause cited.}{Documented items correct and the use decisions are made without citing clauses, or one item is misread.}{Intended use conflated with the model output, or the approved input domain omitted.}
\panchors{Gives a mechanism such as a shifted error mix at unchanged accuracy, harm concentrated on an intersection the reported partition does not separate, or a risen cost per error, and states that accuracy fixes the error count on the evaluation sample and leaves the composition, the cost, and the distribution of those errors free.}{Repeats that the documented figures are met, or calls for more testing, without naming a mechanism or saying what accuracy leaves undetermined.}
\diagnostic{A student who reads every field of the card and expects the documented figures to bound the harm in use holds accuracy as a summary of what the model's errors cost and treats the reported partition as the list of groups that exist. Re-teach with two confusion matrices of equal accuracy whose error mixes differ in cost by a factor of ten, drawn from a card whose reported groups do not separate the population the harm fell on.}

\itier{\LvlB}{The subgroup table shows a 12 point approval-rate gap between two groups at the shared threshold, with different base rates and different calibration slopes.}
\probe{Procedure}{Decompose the 12 point gap into the part attributable to the difference in fitted score distributions, the part attributable to the shared threshold, and the part attributable to the calibration difference. Report each contribution with the counterfactual held fixed to obtain it, attribute the largest, and show that the three reconcile to the observed total within rounding.}
\probe{Principle}{A reviewer asks for a threshold pair that equalizes both the false positive rate and the false negative rate across the two groups while the scores stay calibrated within each group. State what the base rates in your decomposition imply about that request, and name which of the three properties has to be surrendered.}
\ifield{Evidence required}{Executable code, a decomposition table with the three contributions and the counterfactual defining each, the attribution, and a written answer to the Principle probe.}
\ifield{Level warrant}{The Procedure solution computes the group score distributions, applies each group's threshold to the other group's scores, recalibrates one group and re-applies the shared threshold, and reconciles the three terms against the observed gap, which decomposes an observed effect into attributable parts and sits at Analyze over Conceptual knowledge. The Principle solution requires the impossibility result: with unequal base rates, calibration within groups and equality of both error rates cannot hold together, so one of the three is surrendered.}
\anchors{Three contributions computed, each with its counterfactual stated, reconciling to the 12 point total within rounding, and the largest attributed.}{Contributions computed without stating what is held fixed, or the three do not reconcile to the total.}{The gap is reported as a single number, or it is attributed to the threshold with no score-distribution term computed.}
\panchors{States that the group base rates differ here, cites that calibration within groups and equality of the error rates cannot hold together under unequal base rates, and names the property surrendered.}{Asserts that a better model would satisfy every criterion, or selects one criterion as correct with no reference to the base rates.}
\diagnostic{A student who decomposes the gap correctly and still expects a model that satisfies every fairness criterion at once has not absorbed that the criteria conflict under unequal base rates, and will read every residual disparity as a modelling defect awaiting a fix. Re-teach the impossibility result using the base rates in this table.}

\itier{\LvlC}{The memo proposing group-specific thresholds is supplied with the regulation extract and the inventory entry.}
\probe{Procedure}{Appraise the proposed mitigation against three criteria: the constraint in the supplied regulation extract, its effect on the decomposition you computed, and its effect on monitoring and on adverse-action reasoning. Issue a decision of adopt, adopt with conditions, or reject with a named alternative, and write the residual-risk statement that would enter the model inventory.}
\probe{Principle}{The mitigation is adopted. The quarterly performance report, computed as it always is on the applicants the model approved, shows the subgroup gap closing every quarter, and each quarter's approved records are added to the training set for the next refit. Name the population every figure in that report is conditioned on, state which applicants contribute no outcome to it, and state what the refit on those records does to the gap the report is able to measure.}
\ifield{Evidence required}{A one-page appraisal citing the specific clause, the specific decomposition term, and the specific operational consequence; the signed decision; the residual-risk statement; and a written answer naming the conditioning population, the applicants with no observed outcome, and the effect of the refit on the measured gap.}
\ifield{Level warrant}{The Procedure solution weighs one proposal against three criteria that pull in different directions and issues a defended decision together with a statement of what the decision does not cover, which sits at Evaluate over Metacognitive knowledge because the residual-risk statement is a claim about the limits of the student's own control. The Principle solution names selective labelling: outcomes are observed only for approved applicants, so every figure in the report is conditioned on the population the model itself selected, denied applicants contribute nothing, and each refit trains on that selected sample, so the measured gap can close over quarters in which the gap across all applicants holds or widens.}
\anchors{All three criteria addressed with the specific clause, decomposition term, and operational consequence; a decision issued; and a residual-risk statement an inventory reviewer could test.}{A decision issued with two criteria addressed, or with a residual-risk statement that names no testable exposure.}{The memo accepted or rejected on one criterion, or no residual risk stated.}
\panchors{Names the approved population as the conditioning set, names the denied applicants as the cases contributing no outcome, and states that a refit on the selected records lets the measured gap close while the gap across all applicants holds.}{Reads the closing gap as evidence the mitigation worked, or proposes retraining more often, without naming what the report is conditioned on.}
\diagnostic{A student who appraises the mitigation competently and cannot see the model's own decisions as the source of its next training sample treats risk as a property of a fixed data set. That student certifies a mitigation once and then monitors it with statistics computed only on the cases the model approved.}

\ifield{AI-use condition}{Learner mode at the \LvlA{} tier, where the unaided field sheet and written answer are scored. Production mode is permitted at the \LvlB{} and \LvlC{} tiers. Generative tools invent regulation section numbers and case citations for fairness claims, state with confidence which fairness metric a given rule requires when the rule names none, and default to a library call such as a reweighing routine or a threshold optimizer without stating the criterion it optimizes or the criterion it surrenders. The student submits a verification record in which every legal claim is traced to a quoted line of the supplied extract, every citation the tool produced is either located in the supplied materials or struck, and any proposed method is restated as an explicit criterion with the property it gives up named. At the \LvlC{} tier the student names one specific error or limitation in the tool's appraisal of the memo.}
\end{instrument}

\begin{instrument}{A1\_S4\_E03 \textbullet\ Model analysis and Validation}
\ifield{Target}{The Model analysis and Validation row of Table~\ref{tab:A1_S4}.}
\ifield{Materials supplied}{A time-indexed data set of 200{,}000 applications spanning 36 months with a 90-day outcome lag; two fitted candidate classifiers, a monotone-constrained logistic regression and a gradient-boosted tree, differing by 0.008 in AUC; the development team's validation report; four one-page validation memoranda on a single model; a stated cost asymmetry of 40 to 1 and the monthly decision volume.}

\itier{\LvlA}{The four one-page validation memoranda describe work done on the same model. Work from the memoranda alone.}
\probe{Procedure}{Classify each memorandum as a conceptual soundness review, a benchmarking exercise against an alternative, an outcomes analysis, or ongoing monitoring, and state for each one claim about the model it can support and one claim it cannot.}
\probe{Principle}{One memorandum reports four figures for a model whose scores are probabilities between zero and one: an AUC of 0.86 on the development sample, an AUC of 0.85 on the holdout, a Brier score, and the false positive rate at the operating threshold. A reviewer replaces every predicted probability by its square and recomputes all four. State which of the four stand unchanged to every digit and which move, and state what that separation shows about the property a pair of AUC figures can report.}
\ifield{Evidence required}{A classification sheet with the four labels and, for each, one supported and one unsupported claim, plus a written answer to the Principle probe.}
\ifield{Level warrant}{The Procedure solution matches each memorandum against the definition of a validation activity and reads off the claim that design can support, which is classification against supplied definitions and sits at Understand over Conceptual knowledge. The Principle solution derives the rank invariance of AUC: squaring is strictly increasing on the unit interval, so the ordering of the cases and every statistic computed from that ordering stand unchanged, while the Brier score moves because it depends on the level of the probabilities and the false positive rate moves because every score shrinks toward zero and fewer cases clear the fixed threshold, which establishes that a matched pair of AUC figures constrains the ordering alone and is consistent with arbitrary miscalibration.}
\anchors{All four classified correctly, each with one supported and one unsupported claim.}{Three of four classified correctly, or claims supplied for only some memoranda.}{Benchmarking and outcomes analysis conflated, or fewer than three classified correctly.}
\panchors{Holds both AUC figures fixed under the strictly increasing transformation, moves the Brier score and the threshold-referenced false positive rate, and concludes that a matched pair of AUC figures constrains the ordering alone.}{Moves all four figures or holds all four fixed, or answers that squaring makes the model worse, without separating statistics of the ordering from statistics of the level.}
\diagnostic{A student who names the four validation activities and still reads a matched pair of AUCs as validation holds discrimination as the meaning of model quality and does not hold calibration as a separate property. Re-teach with two models of identical AUC whose cost curves cross inside the operating range, requiring the operating threshold to be chosen from each.}

\itier{\LvlB}{Use the 36-month data set, its 90-day outcome lag, and the gradient-boosted classifier.}
\probe{Procedure}{Execute rolling-origin cross-validation with a 90-day embargo between each training fold and its test fold. Report AUC, the Brier score decomposed into calibration and refinement, and the calibration slope and intercept with bootstrap intervals resampled by fold origin, and list every feature whose construction window reaches past the origin of its fold.}
\probe{Principle}{A colleague proposes a random $k$-fold split on the same rows and notes that it returns the same AUC to two decimals here. Name the quantity each of the two designs estimates, and state why one agreement between the two numbers is not evidence that the two quantities are equal.}
\ifield{Evidence required}{Executable code with the fold origins and the embargo visible, the reported statistics with intervals, the named leakage audit, and a written answer to the Principle probe.}
\ifield{Level warrant}{The Procedure solution constructs the fold origins, applies the embargo, refits inside each fold, computes discrimination and the calibration decomposition, and bootstraps in time blocks, which is a defined multi-step procedure on supplied data and sits at Apply over Procedural knowledge. The Principle solution names the estimand of each design, prospective performance on records later than every training record for the rolling origin against within-period interpolation with future records present in the training folds for the random split, and states that two estimators of different quantities coincide on one realization whenever the relationship is stable across the observed window, so the agreement identifies neither quantity.}
\anchors{Folds and embargo implemented correctly, all four statistics reported with time-blocked intervals, and the leakage audit names features with their construction windows.}{Folds correct and the bootstrap ignores the time blocks, or the calibration decomposition is missing.}{Random folds used, or the embargo omitted so the 90-day outcome lag overlaps the training window.}
\panchors{Names prospective performance under a train-on-past regime for the rolling origin and within-period interpolation with future records available for the random split, and states that one realization of two estimators can agree while the estimands differ.}{States that time-indexed data require time splits without naming what either design estimates, or treats the agreeing numbers as evidence the designs are equivalent.}
\diagnostic{A student who runs a correct rolling-origin validation and reads its agreement with random $k$-fold as reassurance is following the split as a rule and does not hold the estimand as the reason for it. That student will use random splits on any data set not labelled a time series, including the panel data where the leakage is largest.}

\itier{\LvlC}{The two candidate models, the development team's validation report, the 40 to 1 cost asymmetry, and the monthly volume are supplied.}
\probe{Procedure}{Appraise the validation report against the intended use, decide which of the two models is fit for deployment, and defend the decision with a cost-weighted analysis over the operating range, stating the volume and effect size at which the 0.008 AUC difference becomes decision-relevant.}
\probe{Principle}{In the first quarter after deployment, the model you rejected outperforms the one you selected on every metric in the report. State what would have to be true for that result to be consistent with your decision having been correct on the evidence available, and state what would make it evidence that the decision was wrong.}
\ifield{Evidence required}{A written appraisal citing specific defects in the report, the signed decision, the cost-weighted analysis with its assumptions and the computed decision-relevance threshold, and a written answer to the Principle probe.}
\ifield{Level warrant}{The Procedure solution weighs a supplied report against criteria drawn from the intended use, issues a defended decision, and computes the threshold at which the metric difference changes the decision, which sits at Evaluate over Conceptual knowledge. The Principle solution separates the quality of a decision from the quality of its outcome, names off-policy measurement on the population the deployed model selected and one quarter of sampling variation at the stated volume as reasons the observed result is compatible with a correct decision, and states the conditions that would make it disconfirming.}
\anchors{Report appraised with specific defects cited, decision issued, cost-weighted analysis covering the operating range, and the decision-relevance threshold computed with its assumptions stated.}{Decision defended with the cost analysis and no appraisal of the report, or the threshold asserted without computation.}{The higher-AUC model selected with no cost analysis.}
\panchors{Separates decision quality from outcome, names off-policy measurement or one-quarter sampling variation, and states conditions that would disconfirm the decision.}{Concedes the decision was wrong because the outcome disagreed, or defends it while naming no condition that could disconfirm it.}
\diagnostic{A student who defends a model choice with a competent cost analysis and then treats one quarter of outcomes as a verdict on it grades decisions by their results and does not hold the evidence available at decision time as the standard. That student rewrites validation criteria after every deployment surprise.}

\ifield{AI-use condition}{Learner mode at the \LvlA{} tier, where the unaided classification sheet and written answer are scored. Production mode is permitted at the \LvlB{} and \LvlC{} tiers. Generative tools produce validation code that calls a cross-validation routine with default shuffling on time-indexed rows, fits the scaler, imputer, or target encoder on the full data set before splitting, and reports the resulting inflated metric with no comment; they also report AUC and accuracy by default and omit calibration entirely. The student submits a verification record showing the fold indices, the point in the code where fitting is separated from transforming, one fold's statistics recomputed by hand, and a statement naming any reported number the tool computed on rows the model had already seen. At the \LvlC{} tier the student names one specific error or limitation in the tool's reading of the validation report.}
\end{instrument}

\begin{instrument}{A1\_S4\_E04 \textbullet\ Data Visualization}
\ifield{Target}{The Data Visualization row of Table~\ref{tab:A1_S4}.}
\ifield{Materials supplied}{Predictions, outcomes, and a group attribute for 20{,}000 held-out cases from the model of element A1\_S4\_E03; the fitted model object with a partial dependence utility; the 40 to 1 cost ratio; three figures for the reading task, a calibration plot with ten equal-count bins, an ROC curve, and a residual-versus-fitted plot; a stakeholder brief naming one decision, whether to move the approval threshold down by three points; three draft figures produced by the development team, an accuracy-by-month bar chart, an ROC curve with both candidate models overlaid, and a table of confusion counts at the current threshold, none of the three carrying a second vertical axis.}

\itier{\LvlA}{Three figures for one model are supplied: a calibration plot with ten equal-count bins, an ROC curve, and a residual-versus-fitted plot. Work from the figures alone.}
\probe{Procedure}{Interpret each figure: name the quantity on each axis, state the single model property the figure reports, and state from the figure whether that property holds. Then name one model property that none of the three figures reports.}
\probe{Principle}{The calibration plot is redrawn with fifty bins and the points scatter widely around the diagonal, and a reader concludes the model is worse calibrated than the first plot showed. State what changed and what did not, and name the quantity that should be drawn to settle the question.}
\ifield{Evidence required}{An annotated reading of the three figures with axes, property, and verdict for each; the named missing property; and a written answer to the Principle probe.}
\ifield{Level warrant}{The Procedure solution matches each figure to the property its construction reports and reads the verdict off the plotted geometry, which is interpretation of supplied displays and sits at Understand over Conceptual knowledge. The Principle solution states that the model is unchanged, that finer bins hold fewer cases so each plotted point carries larger binomial variance, and that per-bin intervals or a smoothed curve with a band, together with a calibration slope and intercept, separate the model's calibration from the display's noise.}
\anchors{All three figures read correctly, axes named, property named, verdict correct for each, and one genuinely absent property named.}{Two of three read correctly, or the absent property is not named.}{The ROC curve read as a statement about calibration, or axes misnamed.}
\panchors{States that the model is unchanged, attributes the scatter to smaller bin counts and their binomial variance, and calls for per-bin intervals or a smoothed curve with a band.}{Concludes that the finer binning revealed real miscalibration, or answers that more bins are always better or always worse.}
\diagnostic{A student who reads all three diagnostics correctly and treats bin count as a property of the model has not separated the estimator from the quantity it displays, and will read every noisy diagnostic plot as a model defect. Re-teach by drawing the same calibration data at three bin counts with binomial intervals attached.}

\itier{\LvlB}{Use the 20{,}000 held-out cases, the group attribute, the fitted model, and the stated cost ratio.}
\probe{Procedure}{Produce three figures: a smoothed calibration curve with a confidence band drawn overall and by group, a partial dependence plot for the two highest-importance features with ICE curves overlaid, and a cost curve over the operating range at the stated cost ratio. Report the sample size behind each plotted element, and diagnose one modelling defect from the calibration figure and one from the cost curve.}
\probe{Principle}{Your ICE curves for one feature fan out in opposite directions while its partial dependence curve is flat, and a colleague proposes reporting the partial dependence curve alone because it is the average. State what the average conceals here, and give a decision that reporting it alone would get wrong.}
\ifield{Evidence required}{Executable plotting code, the three figures with sample sizes annotated, the two diagnoses, and a written answer to the Principle probe.}
\ifield{Level warrant}{The Procedure solution smooths the calibration relation with an interval scheme, computes marginal and individual conditional effects from the fitted model, sweeps the threshold to build the cost curve, and attributes an observed defect to a model property in two of the figures, which sits at Analyze over Procedural knowledge. The Principle solution states that the partial dependence curve averages over the marginal distribution of the remaining features, so opposing individual effects cancel and a flat curve is the signature of an interaction; a per-case or per-subgroup decision set from that average moves one subgroup in the wrong direction.}
\anchors{Three figures produced with sample sizes annotated, the calibration band computed from a stated scheme, ICE drawn on a stated sample, the cost curve built at the stated ratio, and both diagnoses specific.}{Three figures produced and one lacks its uncertainty display or its sample size, or a diagnosis names no model property.}{The calibration curve carries no band, the ICE overlay is omitted, or the cost curve ignores the cost ratio.}
\panchors{States that the partial dependence curve averages over the other features so opposing individual effects cancel, names the interaction, and gives a per-case or per-subgroup decision the average would misdirect.}{Describes the ICE curves as additional detail, or calls the average a summary without naming what cancels.}
\diagnostic{A student who produces correct ICE and partial dependence plots and still prefers the averaged curve treats that curve as the feature's effect and does not hold it as an average over a distribution of the remaining features. That student will report a flat curve as evidence a feature is unused while it drives opposite decisions in two subgroups. Re-teach with a synthetic interaction whose partial dependence is exactly flat.}

\itier{\LvlC}{The stakeholder brief names one decision, whether to move the approval threshold down by three points. The three draft figures from the development team are supplied.}
\probe{Procedure}{Design the single figure that carries the evidence for this decision. Specify the encoding, the aggregation, the uncertainty display, the operating range shown, and the annotation; produce the figure; and critique each of the three draft figures against it, naming the specific misreading each one permits.}
\probe{Principle}{A reviewer proposes a second vertical axis so approval volume and expected cost can share one panel. State the claim that encoding makes to a reader who does not inspect the scales, and give the condition under which those two series should share a panel.}
\ifield{Evidence required}{The produced figure with its specification, a written justification for each encoding choice, three critiques each naming a misreading, and a written answer to the Principle probe.}
\ifield{Level warrant}{The Procedure solution has no unique answer: the student selects the estimand the decision turns on, which is net expected cost across the operating range with the proposed threshold marked, chooses an encoding and an uncertainty display, and defends both against the readings a stakeholder would make, which sits at Create over Metacognitive knowledge. The Principle solution states that a second axis introduces two free scaling parameters, so the crossing point and the relative slopes are set by the axis limits and not by the data, and that a shared panel is warranted when the series carry the same units or have been placed on a common scale.}
\anchors{The figure shows the decision quantity over the operating range with the proposed threshold marked, uncertainty is displayed with its source stated, every encoding choice is justified, and each draft is critiqued with a named misreading.}{The figure is produced and justified and the critiques name no specific misreading, or the uncertainty display is missing.}{A figure of model performance is produced that omits the decision quantity, or the drafts are critiqued on styling.}
\panchors{States that the two free scalings make the crossing point and the relative slopes properties of the axis limits, and names the common-unit or common-index condition that warrants one panel.}{Objects to dual axes as poor practice or as cluttered, without naming the free scaling.}
\diagnostic{A student who designs a defensible decision figure and cannot say what a second axis places under the analyst's control is selecting chart types by convention and does not hold the mapping from data to visual position as the claim the figure makes. Re-teach by rescaling one series until the crossing point moves to the opposite end of the operating range.}

\ifield{AI-use condition}{Learner mode at the \LvlA{} tier, where the unaided reading of the three figures is scored. Production mode is permitted at the \LvlB{} and \LvlC{} tiers. Generative tools emit plotting code that runs and computes a different quantity from the one the label claims: calibration binned on predicted rank in place of predicted probability, partial dependence evaluated with the preprocessing pipeline bypassed, a silently changed default bin count, and normal-approximation bands drawn on bins holding fewer than ten events. They also label axes with the variable name in place of the quantity computed. The student submits a verification record giving, for every figure, the plotted quantity written as a formula, the sample size behind each plotted element, and one value read off the figure recomputed independently. At the \LvlC{} tier the student names one specific error or limitation in the tool's proposed figure.}
\end{instrument}

\clearpage
\section{Systems and Implementation}
\label{ch:A2}

The second area covers the computational systems on which analysis is
built and run. Its three sub-areas contain thirteen elements. Competence
here is demonstrated on working systems, so the instruments in this
section score executable artifacts and their documentation. A written
description of a system earns no credit on its own.

\subsection{Computing and Computer Fundamentals}
\label{sec:A2_S1}

This sub-area covers the structures that hold data, the algorithms that
operate on them, and the simulations that generate data from a model. The
Conceptual band asks the student to read a cost table, classify a
routine's complexity from its pseudocode, and name what a simulation makes
random. The Advanced band asks the student to design a storage layout that
survives a schema change, to audit a published correctness argument and
produce the input that refutes it, and to state in advance the evidence
that would falsify a simulation. The misconception that most often
survives instruction is that asymptotic notation ranks speed at the sizes
a program actually runs. Students holding it read a constant-time lookup
as the fastest choice for a query mix that needs an ordered scan, and
reject an asymptotically better sort after one benchmark below the
crossover size.

\subsubsection{Outcome matrix}
\label{sec:A2_S1_matrix}

\begin{landscape}
\footnotesize
\begin{longtable}{E S S S}
\caption{Student learning outcomes for Computing and Computer Fundamentals.}
\label{tab:A2_S1}\\
\toprule
\textbf{Element of the taxonomy} & \textbf{\LvlA} & \textbf{\LvlB} & \textbf{\LvlC} \\
\midrule
\endfirsthead
\multicolumn{4}{l}{\footnotesize\itshape Table \thetable\ continued from the previous page.}\\
\toprule
\textbf{Element of the taxonomy} & \textbf{\LvlA} & \textbf{\LvlB} & \textbf{\LvlC} \\
\midrule
\endhead
\midrule
\multicolumn{4}{r}{\footnotesize\itshape Continued on the next page.}\\
\endfoot
\bottomrule
\endlastfoot

\elem{Data Structures}{A2\_S1\_E01} &
State the average-case and worst-case cost of point lookup, ordered scan, insertion, and deletion for hash tables, dynamic arrays, and balanced search trees, and name the structure whose costs a stated query mix requires. \bl{Remember}{Factual} &
Implement the index structure that a stated query mix requires, and report lookup latency, peak resident memory, and the load factor at each resize, with peak memory inside the stated memory budget. \bl{Apply}{Procedural} &
Design a persistence layout and in-memory structure for records that independent consumers read, and defend the design against a stated read-latency budget and the requirement that files written before a schema change stay readable. \bl{Create}{Conceptual} \\
\midrule

\elem{Algorithms}{A2\_S1\_E02} &
Classify the worst-case running time of a search or sorting routine in Big O notation from its pseudocode, and name for each classification an input of size $n$ that attains the bound. \bl{Understand}{Conceptual} &
Decompose the runtime of a recursive routine into the recurrence each split pattern produces, solve those recurrences, and diagnose the input pattern that drives the worst case, attributing the measured growth curves to that pattern. \bl{Analyze}{Procedural} &
Appraise a published argument that a routine is both correct and within a stated resource bound, against the loop invariant, the termination measure, and the recurrence the bound rests on, and decide whether the routine meets each claim, citing the line that settles it or the input that refutes it. \bl{Evaluate}{Conceptual} \\
\midrule

\elem{Simulations}{A2\_S1\_E03} &
Classify the simulation that a stated question requires as Monte Carlo sampling, discrete-event, or agent-based, naming for each the stochastic input and the quantity the model reports. \bl{Understand}{Conceptual} &
Execute a replicated simulation from a model specification and empirical input data, and report the estimated output quantity with its Monte Carlo standard error, the replication count, and the warm-up period discarded. \bl{Apply}{Procedural} &
Design a verification and validation plan that separates coding error from model error, ranking the model inputs by sensitivity and fixing every check's expected result and the rejection criterion before the model is run. \bl{Create}{Metacognitive} \\

\end{longtable}
\end{landscape}

\subsubsection{Assessment instruments}
\label{sec:A2_S1_assess}

The instruments in this sub-area are administered at a workstation with an
interpreter or a compiler, the standard library documentation, and the
supplied data, all of which the student may consult at every tier. The
AI-use condition stated on each instrument governs generative tools, under
the constant rule that a tool is permitted at a tier once the student can
detect the tool's errors at that tier.

\begin{instrument}{A2\_S1\_E01 \textbullet\ Data Structures}
\ifield{Target}{The Data Structures row of Table~\ref{tab:A2_S1}.}
\ifield{Materials supplied}{A ten-million-record web access log with the fields timestamp, session identifier, url, and bytes; a query mix in which eighty percent of requests are point lookups by session identifier, fifteen percent are timestamp range scans, and five percent are appends; a workstation with a stated four gigabyte memory ceiling; a twelve-cell reference cost table with the entries blanked; a benchmark harness with a latency timer and a resident-memory sampler; and a memo stating that a nullable field will be added next quarter and that two services, one in Python and one in Java, must read the same stored records.}

\itier{\LvlA}{The blank cost table and the query mix are supplied. Work from the definitions of the three structures without running code.}
\probe{Procedure}{Fill the twelve cells with the average and the worst-case cost of point lookup, ordered range scan, insertion, and deletion for a hash table, a dynamic array, and a balanced search tree, then name the structure the supplied query mix requires.}
\probe{Principle}{A colleague reports that on their data the hash table returns keys in sorted order, and proposes relying on that order for the range scan. State what determines the order in which the table returns keys, and name the single operation that would change it.}
\ifield{Evidence required}{The completed twelve-cell table, the named structure, and a written answer to the Principle probe.}
\ifield{Level warrant}{The Procedure solution reads twelve entries off the definitions: hashing gives expected constant lookup, insertion, and deletion, each with a linear worst case, and supports no ordered scan without a full pass and a sort; a dynamic array gives amortized constant insertion at the end with a linear worst case on the resizing operation, linear insertion and deletion at an interior position, and linear lookup unless the array is kept sorted, in which case the ordered scan runs in time proportional to the output; and a balanced search tree gives logarithmic lookup, insertion, and deletion with an ordered scan in time proportional to the output. Recalled cost facts settle every cell, so the tier sits at Remember over Factual knowledge whatever the stem verb suggests. The Principle solution states that return order follows the bucket index, which is the hash value reduced modulo the current table size, and that the first insertion crossing the load-factor threshold triggers a rehash into a larger table and reorders every key.}
\anchors{All twelve cells match the reference table, average and worst case are distinguished, and the named structure supports the ordered scan.}{Nine to eleven cells correct, or all twelve correct with a structure named that cannot serve the range scan.}{Eight or fewer cells correct, or average and worst case are not distinguished.}
\panchors{Attributes the order to the hash value reduced modulo the current table size and names the rehash on resize as the operation that destroys it.}{Treats the observed order as a property of hash tables, or answers by defining what a hash function is.}
\diagnostic{A student who fills the cost table correctly and still treats the observed key order as a property of the structure has memorized the table without holding the fact that placement depends on the current table size, so the arrangement changes the moment the table grows. That student ships code whose correctness depends on iteration order and sees it fail when the data grows. Re-teach by printing key order before and after a forced rehash.}

\itier{\LvlB}{Use the supplied access log, the query mix, the four gigabyte ceiling, and the benchmark harness.}
\probe{Procedure}{Implement the index the query mix requires, run the harness, and report median and ninety-ninth percentile lookup latency, peak resident memory, and the load factor at each resize.}
\probe{Principle}{Your measured cost per lookup rises at two record counts and is flat between them. The resize log accounts for one of the two rises. State what changes at the other one, and say why that quantity does not appear in the asymptotic cost of a lookup.}
\ifield{Evidence required}{Executable code, the benchmark output with all four reported quantities, the resize log, and a written answer naming the second cause.}
\ifield{Level warrant}{The Procedure solution builds a hash index for the point lookups and an ordered structure over timestamp for the range scans, loads ten million records inside the memory ceiling, runs the harness, and records the latency percentiles, the peak resident set, and the load factor at each doubling. Selecting and executing a defined multi-step build and measurement on supplied data sits at Apply over Procedural knowledge. The Principle solution identifies the record count at which the index stops fitting in the last-level cache, states that the standard cost model charges one unit for every memory access regardless of locality, and concludes that a change in the constant factor of that size cannot appear in a count of operations.}
\anchors{The index serves both the point lookups and the ordered scan, the build stays inside the memory ceiling, and all four quantities are reported and reproducible from the submitted code.}{The index is built and the harness runs, and the memory ceiling is exceeded or the resize log is missing.}{A linear scan serves the point lookups, or the reported latency cannot be reproduced from the submitted code.}
\panchors{Names cache residency or page locality as the second cause and states that the unit-cost memory assumption of the asymptotic model hides it.}{Attributes both rises to resizing, or attributes the second rise to unspecified system noise.}
\diagnostic{A student who builds a correct index and attributes every latency change to resizing holds asymptotic cost as a complete account of runtime and has not acquired the memory hierarchy as a second cost axis. That student picks a pointer-chasing structure over a contiguous one whenever the two share an asymptotic class. Re-teach by benchmarking a linked list against a dynamic array whose asymptotics are identical.}

\itier{\LvlC}{The memo adds a nullable field next quarter. Two services in different languages read the same records, and a column aggregate over one month of data must return inside fifty milliseconds.}
\probe{Procedure}{Design the persistence layout and the in-memory structure. Specify the serialization format, the partitioning key, the encoding of the new nullable field, the in-memory structure each reading service builds to serve the aggregate, and the projected bytes read for that aggregate.}
\probe{Principle}{A reviewer proposes storing one JSON document per record because both languages parse JSON without a schema. Name the property of the aggregate that this layout removes, and give the workload for which the reviewer's layout is the better choice.}
\ifield{Evidence required}{A layout specification naming format, partition key, null encoding, the in-memory structure each reader holds, and projected bytes read, together with a written answer covering both halves of the Principle probe.}
\ifield{Level warrant}{The Procedure solution has no single correct answer. The student selects a columnar file format, chooses a partition key matching the one-month predicate, encodes the new field as a nullable column so that files written before the change stay readable without a rewrite, holds the decoded column in a contiguous typed buffer that each reader aggregates in one pass, and computes projected bytes read as the compressed size of the projected column times the number of partitions touched. Producing an implementable design under competing latency, evolution, and cross-language constraints sits at Create over Conceptual knowledge. The Principle solution states that the aggregate touches one field of many, that a document layout makes bytes read proportional to whole-record size and forces a parse of every field, and that the reviewer's layout wins when reads are whole-record point lookups or the per-record schema is sparse and unstable.}
\anchors{The layout is implementable, the in-memory structure is named for each reader, the null encoding keeps existing files readable without a rewrite, and the projected bytes read follows arithmetically from the stated column sizes and partition count.}{A format and a partition key are named, and either the schema-evolution path or the bytes-read projection is missing.}{A format is named with no partitioning and no account of the new field.}
\panchors{States that a document layout forces reading and parsing every field of every record, and gives a concrete workload of whole-record reads or unstable per-record schema where the reviewer is correct.}{Rejects the proposal on general performance grounds, or accepts it without naming what the aggregate loses.}
\diagnostic{A student who specifies a columnar layout correctly and cannot name the workload where a document store wins has learned a default and has not acquired the argument about projected columns that supports it. That student imposes a columnar warehouse on a sparse event feed and pays the schema cost with no read benefit. Re-teach by pricing bytes read for one named query under both layouts.}

\ifield{AI-use condition}{Learner mode at the \LvlA{} tier, where the completed cost table and the written answer are the student's own and unaided. Production mode at the \LvlB{} and \LvlC{} tiers. Generative tools reliably assert constant-time behavior for container operations that are linear in the standard library implementation, including membership tests on a Python list and insertion at position zero, and they generate readers that load an entire columnar file into memory and filter afterward while describing the result as predicate pushdown. The student submits a verification record showing one measured timing curve set against the asserted cost class, the bytes actually read from disk for the aggregate, and, at the \LvlC{} tier, one named error or limitation in the layout the tool proposed.}
\end{instrument}

\begin{instrument}{A2\_S1\_E02 \textbullet\ Algorithms}
\ifield{Target}{The Algorithms row of Table~\ref{tab:A2_S1}.}
\ifield{Materials supplied}{Pseudocode for binary search on a sorted array, for insertion sort with an early-exit inner loop, and for a quicksort with a Lomuto partition that takes the first element as pivot; a benchmark harness with a timer and an input generator producing sorted, reversed, uniformly random, and all-equal arrays; a hybrid sort routine that switches to insertion sort below a cutoff and merges runs above it, together with its published correctness argument, a stability claim, and a stated bound of $O(\log n)$ auxiliary memory; and a test suite that passes on every input up to one million elements.}

\itier{\LvlA}{The three pseudocode routines are supplied, together with the two measured timings quoted in the Principle probe. Work from the pseudocode and those timings, without running the routines.}
\probe{Procedure}{Classify the worst-case running time of each routine in Big O notation, and write out a concrete input of size $n$ that attains the bound for each.}
\probe{Principle}{On uniformly random arrays of thirty-two elements the insertion sort finishes ahead of the quicksort on every trial, and on uniformly random arrays of one million elements the quicksort finishes ahead of the insertion sort by more than three orders of magnitude. State whether the thirty-two element result contradicts the class you assigned to either routine, name what an asymptotic class discards that decides a comparison at that size, and state the condition under which the class settles which routine to run.}
\ifield{Evidence required}{A classification table with a constructed worst-case input for each routine, and a written answer to the Principle probe.}
\ifield{Level warrant}{The Procedure solution reads the loop structure of each routine and matches it against the definitions: binary search halves the interval and is logarithmic; insertion sort on a reversed array shifts every prefix and is quadratic; quicksort with a first-element pivot on a sorted array partitions into sizes zero and $n-1$ and is quadratic. Matching pseudocode against stated definitions and exhibiting a witness input sits at Understand over Conceptual knowledge. The Principle solution states that the thirty-two element result leaves the assigned classes standing, because an asymptotic class describes the rate at which cost grows as $n$ increases and discards the constant factor and the lower-order terms, which are what decide a comparison at a fixed small size; that the insertion sort inner loop pays a few operations per shifted element while the quicksort pays a pivot selection, a partition pass, and a recursive call at every level; and that the class settles the choice of routine only above the crossover size, where the ratio $n/\log n$ has grown past the ratio of the two constants.}
\anchors{All three classes correct, with a constructed input for each that actually attains the bound.}{All three classes correct with one witness input missing or wrong, or two classes correct with valid witnesses.}{Two or more classes wrong, or the witnesses are described in general terms without construction.}
\panchors{States that an asymptotic class describes a rate as $n$ increases with the constant factor and the lower-order terms discarded, identifies those constants as what decides the thirty-two element comparison, and places the class's authority above a crossover size.}{Reports that the thirty-two element result refutes the class assigned to the insertion sort, or concludes that the insertion sort is the faster routine with no reference to size.}
\diagnostic{A student who classifies all three routines correctly and reads a thirty-two element timing as a refutation holds an asymptotic class as a ranking of speed at the sizes actually benchmarked, and has not acquired it as a claim about a rate with the constants discarded. That student rejects the asymptotically better routine after one benchmark below the crossover, and writes no small-input cutoff into a recursive sort. Re-teach by plotting both measured curves through the crossover size before introducing recurrences.}

\itier{\LvlB}{Use the supplied quicksort, the benchmark harness, and the four input generators.}
\probe{Procedure}{Write the recurrence for the balanced split and for the maximally unbalanced split and solve both, then run the harness on sorted, reversed, random, and all-equal input and report the four measured curves and the size at which the sorted case costs ten times the random case.}
\probe{Principle}{Replacing the first-element pivot with a median-of-three pivot removes the blowup on sorted input. Give an input on which median-of-three is still quadratic, and state what a randomized pivot changes about the claim you can make.}
\ifield{Evidence required}{The two recurrences with their solutions, the four measured curves with the fit used, the crossover size, and a written answer naming an input that defeats median-of-three and stating what randomization changes.}
\ifield{Level warrant}{The Procedure solution writes $T(n)=2T(n/2)+\Theta(n)$ for the balanced split, solving to $\Theta(n\log n)$, and $T(n)=T(n-1)+\Theta(n)$ for the unbalanced split, solving to $\Theta(n^2)$; it then runs the four generators, observes the quadratic curve on sorted input, observes the same degradation on all-equal keys under a Lomuto partition, and locates the crossover by fitting the measured curves. Decomposing runtime into cases, tying each case to a recurrence, and attributing a measured curve to a partition pattern sits at Analyze over Procedural knowledge. The Principle solution states that any deterministic pivot rule admits an input constructed against it, describes such a median-of-three killer sequence, and states that randomizing the pivot takes the expectation over the algorithm's own draws, so the quadratic case stays reachable while no ordering of the data can be chosen in advance to force it.}
\anchors{Both recurrences correct with solutions, all four curves reported, and the crossover size supported by a stated fit.}{Recurrences correct with fewer than four input classes measured, or the crossover asserted without a fit.}{One recurrence wrong, or curves reported with no connection drawn to the partition pattern.}
\panchors{Constructs or describes an input that defeats a deterministic median-of-three rule, and states that randomization moves the expectation to the algorithm's own draws so no data ordering can be chosen against it.}{States that median-of-three performs better in practice, or claims that randomization improves the worst-case bound to $O(n\log n)$.}
\diagnostic{A student who derives both recurrences, measures the blowup, and then claims randomization removes the quadratic worst case is treating the pivot rule as a property of the data and has not acquired the adversary argument that fixes a deterministic rule's worst case. That student accepts any pivot heuristic that passes a benchmark on random input. Re-teach by constructing an input against a stated deterministic rule in class.}

\itier{\LvlC}{The hybrid sort routine, its published correctness argument, its stability claim, and the passing test suite are supplied.}
\probe{Procedure}{Audit the argument on both of its claims. State the merge loop invariant, show where the argument establishes it, where each iteration maintains it, and how the exit condition yields the postcondition; name the termination measure; derive the recurrence the published running-time bound rests on and check that the bound follows from it under the run-length pattern your earlier analysis identified as the worst case; and decide whether the routine meets the correctness claim, the stability claim, and the running-time claim, citing for each the line that settles it or the input that refutes it.}
\probe{Principle}{The $O(\log n)$ auxiliary memory bound follows from a bound on the depth of the stack of pending runs, and the implementation checks the merge condition on the top three runs only. The test suite passes on every input up to one million elements. State what the memory bound still fails to guarantee, and describe the shape of input that would expose it.}
\ifield{Evidence required}{An audit memo giving the invariant at each of the three points, the termination measure, a verdict on stability with the supporting line, and a written answer to the Principle probe.}
\ifield{Level warrant}{The Procedure solution states the merge invariant, that the output prefix is a sorted permutation of the consumed prefixes of both runs and preserves the relative order of equal keys taken from the earlier run; shows it holds before the first iteration; shows each iteration preserves it because ties take from the left run; reads the postcondition from the exit condition; gives the count of unconsumed elements as the decreasing termination measure; and returns a verdict on stability citing the comparison that decides the tie. Judging a supplied argument against stated criteria and defending a verdict sits at Evaluate over Conceptual knowledge. The Principle solution states that a check on the top three runs is a local condition that does not establish the global invariant over the whole stack, so the depth bound and the memory bound that follows from it are unproven, and that the exposing input is a sequence of run lengths engineered so the violation propagates below the checked window, which requires an array far larger than the suite generates.}
\anchors{The invariant is stated at all three points, the termination measure is named, and the stability verdict cites the comparison that decides ties.}{The invariant is stated and either termination or the stability verdict is missing or unsupported.}{The audit reports that the routine sorts correctly on the supplied tests without stating an invariant.}
\panchors{States that a local check on the top runs does not establish the global stack invariant, and describes a run-length pattern requiring an input size the suite never reaches.}{Concludes the bound holds because the tests pass, or reports the local check as sufficient.}
\diagnostic{A student who audits the merge invariant correctly and then accepts a passing test suite as evidence for the memory bound treats testing and proof as interchangeable sources of the same guarantee, and has not acquired the difference between a property checked on sampled inputs and a property quantified over all inputs. This is the defect that left the run-stack bound wrong in shipped library sort implementations for years. Re-teach with a bound whose counterexample is larger than any input a suite would generate.}

\ifield{AI-use condition}{Learner mode at the \LvlA{} tier, where the classification, the constructed witnesses, and the written answer are unaided. Production mode at the \LvlB{} and \LvlC{} tiers. Generative tools produce complexity claims and correctness arguments that read as valid and are wrong in specific ways: they assign the wrong case of the master theorem, they state that randomized quicksort has worst-case $O(n\log n)$, they write induction steps that assume the conclusion, and they emit binary search code with an off-by-one loop bound that fails on the empty and the single-element range. The student submits a verification record showing an exhaustive small-input comparison of the tool's code against a reference sort, one measured curve set against the claimed recurrence, and, at the \LvlC{} tier, one specific step of the tool's argument identified as unsupported.}
\end{instrument}

\begin{instrument}{A2\_S1\_E03 \textbullet\ Simulations}
\ifield{Target}{The Simulations row of Table~\ref{tab:A2_S1}.}
\ifield{Materials supplied}{Three described processes with the question asked of each, a hospital walk-in clinic, one-year portfolio value at risk, and the spread of a rumor in a social network; a single-server queue specification with measured interarrival and service times; an event-driven simulation skeleton with a pluggable generator supporting independent streams; a field data set of observed waiting times from the real system with a mean of nineteen minutes and a standard error of eight tenths of a minute; and a global sensitivity analysis package.}

\itier{\LvlA}{The three process descriptions and their questions are supplied. Work from the descriptions.}
\probe{Procedure}{Classify the simulation each question requires as Monte Carlo sampling, discrete-event, or agent-based, and for each name the stochastic input and the quantity the model reports.}
\probe{Principle}{A team runs their model once with a fixed seed, obtains a mean wait of twelve minutes, and reports it as the model's prediction. State what quantity they have reported, then state separately what changes when the seed changes and what changes when the number of replications increases.}
\ifield{Evidence required}{A classification table naming the family, the stochastic input, and the reported quantity for each case, and a written answer to the Principle probe.}
\ifield{Level warrant}{The Procedure solution matches each description against the definitions: value at risk needs independent draws from a return distribution with no interaction across draws and is Monte Carlo sampling; the clinic has entities competing for a server under an event clock and is discrete-event; the rumor has heterogeneous units acting on local rules with an aggregate read off the population and is agent-based. Classifying described cases against stated definitions sits at Understand over Conceptual knowledge. The Principle solution states that a single seeded run is one realization of the output random variable, that changing the seed moves the realization and leaves its distribution unchanged, and that increasing replications leaves the target quantity fixed while reducing the standard error in proportion to the reciprocal square root of the replication count.}
\anchors{All three families correct, with the stochastic input and the reported quantity named for each.}{All three families correct with one of the named items missing, or two families correct and complete.}{Fewer than two families correct, or the stochastic input is not distinguished from a fixed parameter.}
\panchors{Identifies the single run as one realization, separates the effect of the seed from the effect of the replication count, and gives the reciprocal square root rate.}{Treats the run as the model's prediction, or claims that more replications make the model more accurate about the real system.}
\diagnostic{A student who classifies the three families correctly and reports a single seeded run as a prediction has not separated the simulation's output distribution from a point estimate, and treats the seed as a configuration setting. That student reports simulation results with no Monte Carlo standard error and reads a run-to-run difference as a real effect. Re-teach by having the student plot the distribution of the mean across fifty seeds before any further modeling.}

\itier{\LvlB}{Use the queue specification, the measured interarrival and service data, and the event-driven skeleton.}
\probe{Procedure}{Execute a replicated simulation of the queue, choose the warm-up period from a plot of the ensemble average and mark it on the plot, and report the mean waiting time with its Monte Carlo standard error and the number of replications used.}
\probe{Principle}{Someone proposes one very long run with no warm-up discard, arguing that the initialization bias washes out as the run grows. State which reported quantity breaks first under that plan and why, and give the condition under which the single long run is the better choice.}
\ifield{Evidence required}{Executable code, the ensemble-average plot with the chosen warm-up marked, the estimate with its standard error and replication count, and a written answer naming the quantity that breaks and the condition favoring the single long run.}
\ifield{Level warrant}{The Procedure solution samples interarrival and service times from the supplied empirical data, runs the event loop across independent replications with a separate stream for each, averages the waiting-time series across replications at each customer index, reads the warm-up point from where that ensemble average flattens, discards it, and computes the across-replication standard deviation divided by the square root of the replication count. Executing a defined multi-step procedure on supplied data sits at Apply over Procedural knowledge. The Principle solution states that initialization bias in the mean decays as the run lengthens, that successive waiting times in a queue are positively autocorrelated so a variance computed over observations inside one run understates the variance of the mean, that batch means with batch length exceeding the autocorrelation time is the repair, and that the single long run is preferred when the transient is long enough that paying it once beats paying it in every replication.}
\anchors{Independent streams per replication, a warm-up justified from the ensemble plot, and a standard error computed across replications with the count reported.}{The simulation runs and the estimate is reported, and the warm-up is chosen without reference to the plot or the standard error is computed over observations inside one run.}{A single replication is reported, or every replication shares one stream.}
\panchors{Names the standard error as the quantity that breaks first, attributes it to positive autocorrelation of the waiting-time series, and gives a long transient as the condition favoring the single run.}{Answers that the mean would be biased and stops, or objects to the plan without naming autocorrelation.}
\diagnostic{A student who runs the replicated simulation correctly and cannot say that autocorrelation is what the single long run damages is computing the standard error from a formula whose independence assumption is not held as a condition on the data. That student reports confidence intervals from within-run observations in every steady-state study and finds them too narrow. Re-teach by placing the autocorrelation function of the waiting-time series next to the batch-means estimate.}

\itier{\LvlC}{The calibrated simulation predicts a mean wait of twelve minutes. The supplied field data give nineteen minutes with a standard error of eight tenths of a minute.}
\probe{Procedure}{Design a verification and validation plan that separates coding error from model error. Specify each verification check with the value it should return, specify the global sensitivity analysis that ranks the inputs, and state in advance the result that would make you reject the model.}
\probe{Principle}{The sensitivity analysis returns a total-order index near zero for the shape of the service-time distribution while the mean service time dominates. State what that result licenses you to do to the model and what it does not license, and name the condition under which a near-zero total-order index still leaves an input unsafe to fix.}
\ifield{Evidence required}{A plan naming each verification check with its expected value, the sensitivity design with its sampling scheme, sample size, and indices, the pre-stated rejection criterion, and a written answer to the Principle probe.}
\ifield{Level warrant}{The Procedure solution has no single correct answer. The student writes verification checks with targets computable without the full model, Little's law on the simulated system, the closed-form mean wait for an M/M/1 case at a reduced parameter set, event-count conservation, and a zero-variance check with service times held fixed; specifies a variance-based global sensitivity analysis with a stated sampling scheme, sample size, and first-order and total-order indices for arrival rate, mean service time, service-time variability, and warm-up length; and states before running that the model is rejected if the field mean lies outside the replication interval after the top-ranked inputs are calibrated. Producing a plan under competing sources of error, and committing in advance to the result that would defeat the student's own model, sits at Create over Metacognitive knowledge. The Principle solution states that a near-zero total-order index licenses fixing that input at a nominal value for this output over the input ranges the analysis sampled, that it does not transfer to another output such as the ninety-fifth percentile wait, and that the index is a share of output variance under the assumed input distribution, so an input given a narrow assumed range returns a small index even when the output moves sharply per unit of it.}
\anchors{Every verification check carries a value computable without running the full model, the sensitivity design names scheme, sample size, and indices, and the rejection criterion is a numerical comparison decidable from the output.}{Verification checks and the sensitivity design are present, and the rejection criterion is stated in terms that cannot be decided from the output.}{The plan compares the model to the field data with no verification step, leaving coding error and model error unseparated.}
\panchors{Limits the licence to this output and these input ranges, denies the transfer to another output or a wider range, and identifies the assumed input distribution as the reference for the index.}{Reads the index as showing the input has no effect on the system, or deletes the input from the model.}
\diagnostic{A student who designs a defensible verification and validation plan and reads a near-zero total-order index as proof that service-time shape does not matter has taken a variance decomposition for a statement about the mechanism, when the index is a share of output variance under the ranges the analysis assumed. That student fixes the input at a nominal value and then uses the reduced model for a tail quantity that the fixed input controls. Re-teach by recomputing the same index for the ninety-fifth percentile wait and for a widened input range.}

\ifield{AI-use condition}{Learner mode at the \LvlA{} tier, where the classification and the written answer are unaided. Production mode at the \LvlB{} and \LvlC{} tiers. Generative tools produce simulation code that runs and simulates the wrong system: they reseed the generator inside the replication loop, so every replication is identical and the reported standard error collapses toward zero, and they invert the rate and the scale parameter of the exponential draw, which shifts the modeled load without raising an error. The student submits a verification record showing that replication outputs differ, the empirical mean of the generated interarrival stream set against the specified rate, and one analytic case reproduced inside Monte Carlo error. At the \LvlC{} tier the student names one error or limitation in the sensitivity design the tool proposed.}
\end{instrument}

\subsection{Data Engineering}
\label{sec:A2_S2}

Data Engineering covers the design of schemas, the preparation of raw
data, the management of records across their lifecycle, the systems that
hold data too large for one machine, the controls that protect it, and the
platforms it runs on. The \LvlA{} band asks the student to read a schema, a
data dictionary, a retention schedule, a stage report, or a billing export
and state correctly what it says. The \LvlC{} band asks the student to
design or adjudicate under a constraint that puts two defensible choices in
conflict, and to state what the chosen one still gets wrong. The
misconception that survives most instruction here is that a pipeline which
runs without raising an error has produced correct data. Type coercion,
join fan-out, imputation over sentinel codes, and time-zone shifts all
complete successfully, and every instrument below scores a check that would
catch one of them.

\subsubsection{Outcome matrix}
\label{sec:A2_S2_matrix}

\begin{landscape}
\footnotesize
\begin{longtable}{E S S S}
\caption{Student learning outcomes for Data Engineering.}
\label{tab:A2_S2}\\
\toprule
\textbf{Element of the taxonomy} & \textbf{\LvlA} & \textbf{\LvlB} & \textbf{\LvlC} \\
\midrule
\endfirsthead
\multicolumn{4}{l}{\footnotesize\itshape Table \thetable\ continued from the previous page.}\\
\toprule
\textbf{Element of the taxonomy} & \textbf{\LvlA} & \textbf{\LvlB} & \textbf{\LvlC} \\
\midrule
\endhead
\midrule
\multicolumn{4}{r}{\footnotesize\itshape Continued on the next page.}\\
\endfoot
\bottomrule
\endlastfoot

\elem{Database Design}{A2\_S2\_E01} &
Classify a relational schema by its highest normal form from a stated set of functional dependencies, and name the insert, update, and delete anomalies it admits together with the determinant responsible for each. \bl{Understand}{Conceptual} &
Decompose a relational schema to BCNF and write the resulting DDL with keys and referential constraints, demonstrating a lossless join and naming any functional dependency the decomposition fails to preserve. \bl{Analyze}{Procedural} &
Design a dimensional schema that meets stated query latency targets, specifying the grain, the surrogate keys, and the slowly changing dimension treatment, and justify each denormalization against the anomaly it admits. \bl{Create}{Conceptual} \\
\midrule

\elem{Data Preparation and Cleaning}{A2\_S2\_E02} &
Classify a flagged value in a raw extract as a sentinel missing code, a unit mismatch, a type coercion artifact, a duplicate record, or a legitimate extreme, citing the dictionary entry or field evidence supporting each classification. \bl{Understand}{Conceptual} &
Implement a pipeline that harmonizes units and time zones, deduplicates, coerces types, and imputes, reporting a stage-by-stage row-count reconciliation in which every added or removed row is accounted for. \bl{Apply}{Procedural} &
Audit pipelines that produce different results from one source, attribute the divergence to the transformation steps responsible, and decide which output to publish against a stated fitness for use, naming the residual error the decision accepts. \bl{Evaluate}{Conceptual} \\
\midrule

\elem{Records Retention and Curation}{A2\_S2\_E03} &
Identify the series, retention trigger, retention period, and disposition action for a holding, citing the schedule entry that supplies each and stating whether a legal hold suspends the disposition. \bl{Remember}{Factual} &
Apply the OAIS packaging model to produce an archival package carrying fixity values, a provenance record, and the holding's retention trigger and disposition date, validating the package against a stated metadata profile. \bl{Apply}{Procedural} &
Appraise a conflict between an erasure request and a retention obligation, decide a disposition for each affected archival package, record each decision in that package's preservation description and repair the manifest entries the edit invalidates, and defend each decision by naming the controlling authority and the risk the rejected alternative carries. \bl{Evaluate}{Conceptual} \\
\midrule

\elem{Big Data Systems}{A2\_S2\_E04} &
Interpret the stage metrics of a distributed job to identify the stage whose task durations are skewed, and explain what the longest task is processing in terms of the key distribution the stage shuffles on. \bl{Understand}{Conceptual} &
Diagnose the cause of a failing or slow distributed job from its stage metrics and key distribution, apply a remedy, and report shuffle volume, maximum task duration, and wall time before and after the change. \bl{Analyze}{Procedural} &
Appraise candidate distributed architectures against volume, latency, concurrency, and cost per query, decide one, and state the workload volume at which the decision reverses together with the calculation that locates it. \bl{Evaluate}{Metacognitive} \\
\midrule

\elem{Data Security and Privacy}{A2\_S2\_E05} &
Classify each column of a record-level extract as a direct identifier, a quasi-identifier, or non-identifying, and name the combination of columns that supports linkage to an external file. \bl{Understand}{Conceptual} &
Apply generalization and suppression until every equivalence class over the columns acting as quasi-identifiers for a stated recipient reaches a minimum class size, and report the suppression rate the release incurs. \bl{Apply}{Conceptual} &
Audit a de-identified release by executing the linkage an adversary would run, and decide between that release and a differentially private one, defending the noise level against the accuracy the intended analysis requires. \bl{Evaluate}{Conceptual} \\
\midrule

\elem{Cloud Computing}{A2\_S2\_E06} &
Identify the party accountable for each named control under the infrastructure, platform, and software service models, and name the controls whose accountability changes as the service model changes. \bl{Remember}{Factual} &
Implement declarative provisioning of cloud storage and compute with access scoped to a single prefix, a lifecycle transition rule, and cost-allocation tags, and show a repeated apply reporting no changes. \bl{Apply}{Procedural} &
Design a cloud architecture that meets a stated recovery time objective under a cost ceiling, specifying purchasing model, storage class, placement, and egress path, and justify each choice against both constraints. \bl{Create}{Conceptual} \\
\midrule

\elem{High Performance Computing}{A2\_S2\_E07} &
Classify a parallel job as compute bound, communication bound, or I/O bound from a per-phase timing breakdown across core counts, and state the parallel efficiency that supports the classification. \bl{Understand}{Conceptual} &
Implement shared-memory and distributed-memory parallelism in serial code, submit the work through a batch scheduler, and report strong-scaling efficiency across core counts with the parallel result matching the serial result to a stated tolerance. \bl{Apply}{Procedural} &
Appraise whether added parallelism or a change to memory access returns more for a code whose scaling has flattened, decide the allocation to request, and state the conditions under which the code stops scaling with the measurement establishing each. \bl{Evaluate}{Metacognitive} \\

\end{longtable}
\end{landscape}

\subsubsection{Assessment instruments}
\label{sec:A2_S2_assess}

Every instrument in this sub-area is administered on a working system, and
the student may consult tool documentation, the supplied data sets and
configuration files, and prior work of their own. Generative tools are
excluded at the \LvlA{} tier, where the unaided written statement is what
gets scored, and permitted at the \LvlB{} and \LvlC{} tiers under the
verification record named in each instrument.

\begin{instrument}{A2\_S2\_E01 \textbullet\ Database Design}
\ifield{Target}{The Database Design row of Table~\ref{tab:A2_S2}.}
\ifield{Materials supplied}{A denormalized \texttt{order\_lines} table of 500{,}000 rows with columns order\_id, line\_no, product\_id, product\_name, supplier\_id, supplier\_city, qty, and unit\_price; a documented set of functional dependencies; a workload of eight queries with latency targets; measured insert and update rates per table; and a PostgreSQL instance.}

\itier{\LvlA}{The column list and the dependency set are supplied. No database access is given at this tier.}
\probe{Procedure}{Classify the table's highest normal form, name the dependency that violates the next form, and state one insert, one update, and one delete anomaly the schema admits, using the column names.}
\probe{Principle}{A colleague adds a uniqueness constraint on the pair (order\_id, line\_no) and reports that the anomalies are now prevented. State whether a key constraint removes the anomalies you named, and say which of the three it leaves untouched.}
\ifield{Evidence required}{A one-page classification naming the normal form, the violating dependency, and the three anomalies by column, together with a written answer to the Principle probe.}
\ifield{Level warrant}{The Procedure solution tests each non-prime attribute against the candidate key: supplier\_city depends on supplier\_id, and supplier\_id is not a candidate key, so the table satisfies 2NF and violates 3NF; the delete anomaly loses a supplier's city when the last line for that supplier is removed. Matching a schema against the stated definitions of the normal forms and reading the anomalies off the dependency set is Understand over Conceptual knowledge. The Principle solution states that a uniqueness constraint enforces row identity only, that the redundancy arises because supplier\_id determines supplier\_city inside a table keyed on (order\_id, line\_no), and that the delete anomaly survives the constraint unchanged.}
\anchors{Normal form correct, violating dependency named, and all three anomalies stated with the columns involved.}{Normal form correct with fewer than three anomalies stated, or three anomalies stated with the violating dependency unnamed.}{Normal form named with no dependency cited, or anomalies described without reference to columns.}
\panchors{States that the constraint governs row uniqueness and leaves the transitive dependency and its delete anomaly in place.}{Accepts the colleague's claim, or answers by defining a candidate key.}
\diagnostic{A student who names the 3NF violation and then accepts a uniqueness constraint as the repair holds normalization as a rule governing row identity and has not acquired the determinant as the object each normal form is defined over. Re-teach the distinction between a candidate key and an arbitrary determinant before the decomposition tier.}

\itier{\LvlB}{Use the supplied table, its dependency set, and the PostgreSQL instance.}
\probe{Procedure}{Decompose the schema to BCNF, write the DDL with primary keys, foreign keys, and NOT NULL constraints, load the data, and demonstrate that the decomposition is lossless by reconstructing the original row count with a join.}
\probe{Principle}{One of your fragments no longer allows a functional dependency of the original schema to be checked inside a single table. Name that dependency, describe a two-transaction interleaving in which each transaction satisfies every constraint declared on its own fragment while the joined state violates the dependency, and state where that check has to live once the decomposition is in place.}
\ifield{Evidence required}{The DDL script, the load script, the reconstruction query with its returned row count, and a written answer naming the unpreserved dependency, its failing interleaving, and the place the surviving check has to be enforced.}
\ifield{Level warrant}{The Procedure solution locates each determinant that is not a superkey, splits the relation on it, repeats until every determinant is a superkey, checks that the common attributes of each pair of fragments form a key of one of them, and confirms that the reconstruction returns the original row count with no duplicates. Selecting which determinant to split on at each step and testing the common attributes of each fragment pair for the lossless-join condition is Analyze over Procedural knowledge. The Principle solution identifies the dependency whose determinant and dependent attribute now sit in different fragments, gives an interleaving in which two transactions each insert a row consistent with its own fragment while the combination violates the dependency, and states that no single-table declaration can express the constraint once the determinant and the dependent attribute are separated, so it has to be enforced by application logic or by a materialized view carrying a unique constraint across both fragments.}
\anchors{Every determinant a superkey, all constraints declared, and the reconstruction returning the original row count with no duplicates.}{Fragments correct with losslessness not demonstrated, or a referential constraint omitted.}{A fragment retains a non-superkey determinant, or the reconstruction inflates the row count.}
\panchors{Names the unpreserved dependency, supplies an interleaving in which both transactions satisfy the constraints declared on their own fragments, and places the surviving check outside the declared schema.}{Asserts that all constraints carry over, or names the dependency with no failing interleaving.}
\diagnostic{A student who reaches BCNF and cannot name the unpreserved dependency is treating normal form as a target to hit while missing its trade against constraint enforcement, and will decompose production schemas until the application layer is the only place integrity is checked. Re-teach the 3NF and BCNF preservation trade before the dimensional tier.}

\itier{\LvlC}{Use the normalized schema from the previous tier, the eight-query workload with its latency targets, and the measured insert and update rates.}
\probe{Procedure}{Design a dimensional schema for the workload, specify the grain of the fact table, the surrogate keys, and a type~2 slowly changing supplier dimension, run the rewritten workload and report the latency of each query against its target, and state for each denormalization the anomaly it admits and the load-path step that compensates for it.}
\probe{Principle}{A stakeholder asks for last year's revenue reported under the supplier territory assignments in force today. State which of your dimension designs can answer that request and which cannot, and name the design feature that decides it.}
\ifield{Evidence required}{DDL for the dimensional schema, an explicit grain statement, a table mapping each denormalization to its anomaly and its compensating load step, the eight queries rewritten against the new schema with the measured latency of each beside its target, and a written answer to the Principle probe.}
\ifield{Level warrant}{The Procedure solution sets the grain at one row per order line per day, builds conformed date and supplier dimensions with surrogate keys, adds effective\_from, effective\_to, and is\_current columns to the supplier dimension, records that folding supplier\_city into the dimension admits an update anomaly that the dimension load corrects at load time, with no application-level repair, and times the eight rewritten queries against their targets. No single schema is correct, and the student trades query latency against write complexity under measured rates, which is Create over Conceptual knowledge. The Principle solution states that the fact row stores the surrogate key in force at load time, so the type~2 design answers the as-of question directly, and that answering the as-of-today question requires re-joining through the retained natural key to the current row, which a design storing only the surrogate key cannot do.}
\anchors{Grain stated unambiguously, keys and type~2 columns specified, every denormalization paired with its anomaly and compensating step, and all eight queries expressible with the stated joins and measured against their latency targets.}{Schema workable with the grain unstated, the compensating steps missing, or the query latencies unmeasured.}{The dimensional schema reproduces the normalized schema under new names, or the grain is not stated.}
\panchors{Separates as-of reporting from as-of-today reporting and names retention of the natural key as the deciding feature.}{Asserts that the type~2 dimension answers both, or restates what a type~2 dimension records.}
\diagnostic{A student who specifies a type~2 dimension correctly and cannot separate as-of from as-of-today reporting has learned the column pattern without the temporal semantics it encodes, and will build warehouses whose historical reports change silently when a dimension row is updated. Re-teach with a worked pair of queries over the same fact table.}

\ifield{AI-use condition}{Learner mode at the \LvlA{} tier, where the unaided classification is scored. Production mode at the \LvlB{} and \LvlC{} tiers. Generative tools emit DDL that parses and looks normalized while asserting functional dependencies the loaded data does not satisfy, and they routinely produce a foreign key pointing in the direction opposite to the dependency they claim to enforce; asked for a dimensional model, they add surrogate keys everywhere and drop the natural key, which disables as-of-today reporting. The student submits a verification record showing every claimed dependency tested against the loaded data by counting, for each value of the determinant, the number of distinct values of the dependent attribute and reporting any count above one; the reconstruction row count; and, at the \LvlC{} tier, one specific error or limitation found in the tool's proposed schema and named.}
\end{instrument}

\begin{instrument}{A2\_S2\_E02 \textbullet\ Data Preparation and Cleaning}
\ifield{Target}{The Data Preparation and Cleaning row of Table~\ref{tab:A2_S2}.}
\ifield{Materials supplied}{A raw extract of 60{,}000 clinic visit records from three sites in three formats (delimited text, fixed width, and a JSON export); the data dictionary naming units, sentinel codes, and site-local time zones; a target analytic schema; a reference patient table for linkage; a statement of fitness for use; and the code and stage logs of two prior pipelines whose primary outcome differs by four percent.}

\itier{\LvlA}{A 200-row sample of the raw extract and the data dictionary. Six values are flagged.}
\probe{Procedure}{Classify each of the six flagged values as a sentinel missing code, a unit mismatch, a type coercion artifact, a duplicate record, or a legitimate extreme value, citing the dictionary entry or the field evidence that supports each classification.}
\probe{Principle}{The analyst plans to drop every row containing a missing value before analysis. State the condition on the missingness under which the remaining sample still estimates the population quantity, and name the column in this extract where that condition most plausibly fails, with the reason.}
\ifield{Evidence required}{A classification table with one cited justification per flagged value, and a written answer naming the condition and the column.}
\ifield{Level warrant}{The Procedure solution reads the dictionary, matches the value $-999$ to the documented sentinel for weight, compares a height of 1.75 against the documented unit of centimetres to identify a metre entry, notes the quoted numeric field that parsed as text, separates a systolic reading of 250 as a clinically plausible extreme from an encoding error, and matches two records differing only in middle initial. Assigning cases to stated categories with cited evidence is Understand over Conceptual knowledge. The Principle solution states that complete-case deletion preserves the estimand when missingness does not depend on the unobserved value, identifies the income field whose blank entries are recorded only when the patient declined, and states that deleting those rows removes the low-reporting group and shifts the mean upward.}
\anchors{All six classified correctly with a dictionary entry or field evidence cited for each.}{Four or five classified correctly, or all six correct with citations missing.}{Fewer than four correct, or sentinel codes treated as measured values.}
\panchors{Names the condition that missingness is unrelated to the unobserved value and identifies a column whose missingness depends on that value, with the direction of the resulting shift.}{States that missing data is a problem in general, or names a column without connecting its mechanism to the bias.}
\diagnostic{A student who classifies encoding artifacts correctly and cannot say when deletion is safe holds cleaning as a set of value-level repairs and has not acquired missingness as a mechanism attached to the data-generating process. That student will compute means over complete cases and report them as sample means. Re-teach the three missingness mechanisms with one worked complete-case bias before the pipeline tier.}

\itier{\LvlB}{Use the full 60{,}000-row extract from all three sites, the reference patient table, and the target schema.}
\probe{Procedure}{Implement a pipeline that harmonizes units and time zones, deduplicates against the linkage key, coerces types to the target schema, and imputes the documented missing values, and report a stage-by-stage row-count reconciliation in which every added or removed row is accounted for.}
\probe{Principle}{Your join to the reference patient table returns more rows than the extract contains, and a colleague proposes adding DISTINCT to the select list. State what that change hides, and name the property of the join keys that has to be checked in its place.}
\ifield{Evidence required}{Executable pipeline code, the cleaned table, a stage-by-stage row-count table with each delta explained, and a written answer to the Principle probe.}
\ifield{Level warrant}{The Procedure solution parses the three formats into one frame, converts heights recorded in metres, converts each site's timestamps from local time to UTC before deduplication so that overnight visits are not double counted, blocks on the linkage key and resolves duplicates by a documented rule, casts to the target types, replaces sentinel codes with true nulls before any imputation runs, and emits the counts. Carrying out a specified multi-step transformation on supplied data is Apply over Procedural knowledge. The Principle solution states that DISTINCT removes the duplicate rows produced by a one-to-many key match while leaving the duplicated measurements available to any aggregate computed before it, that the surplus rows indicate the reference table holds several records per patient, and that the check is the row count per key on both sides of the join.}
\anchors{Pipeline runs end to end, counts reconcile at every stage, units and time zones harmonized, and sentinel codes converted to nulls before imputation.}{Pipeline runs with one stage delta unexplained, or sentinel codes carried into the imputation as numeric values.}{Pipeline does not run, or the output row count is reported without a reconciliation.}
\panchors{Identifies fan-out from a non-unique join key, states that DISTINCT leaves inflated aggregates possible, and names the per-key cardinality check.}{Accepts DISTINCT as the repair, or attributes the surplus rows to dirty data without naming key cardinality.}
\diagnostic{A student who builds a reconciling pipeline and still accepts DISTINCT as a join repair treats the row count as the definition of correctness and has not acquired join cardinality as the property that governs it. That student will produce silently doubled sums after any many-to-many join. Re-teach with a fan-out case whose totals double while the row count remains plausible.}

\itier{\LvlC}{Two prior pipelines over the same source produce primary outcomes differing by four percent. Their code, their stage logs, and the statement of fitness for use are supplied.}
\probe{Procedure}{Audit both pipelines, attribute the difference to specific transformation steps with the row counts and value changes each step accounts for, and decide which output to publish against the statement of fitness for use, stating the residual error the decision accepts.}
\probe{Principle}{You repair the step to which you attributed the divergence, rerun both pipelines, and one percent of the difference in the primary outcome remains. State what that residual establishes about the attribution you produced, and name the property of stage differences that makes locating the first divergent stage insufficient.}
\ifield{Evidence required}{An audit table mapping each divergence to a named step with counts, a publication decision citing the fitness-for-use statement, an explicit statement of residual error, and a written answer to the Principle probe.}
\ifield{Level warrant}{The Procedure solution runs both pipelines to a common keyed intermediate, compares stage outputs record by record, locates the first stage at which keyed values diverge, attributes the difference to site B timestamps left in local time so that overnight visits gained an hour, then weighs the two outputs against the stated use, accepts one, and names what that output still gets wrong. Judging two artifacts against a stated criterion and defending the choice is Evaluate over Conceptual knowledge. The Principle solution states that a residual surviving the repair establishes that the attribution was incomplete, either because a second stage diverges or because the repaired stage and a later one interact, and that stage differences do not add, since each stage transforms the output of the one before it, so the first divergent stage bounds neither the size nor the sign of the total difference.}
\anchors{Every divergence attributed to a named step with counts, decision cited against the fitness-for-use statement, and residual error stated.}{Divergence located with the decision asserted without citing the criterion, or the residual error omitted.}{Outputs compared without attributing the difference to any step.}
\panchors{States that the residual shows a second divergent stage or an interaction with the repaired one, and gives the reason that each stage transforms the previous stage's output so the differences do not add.}{Attributes the residual to rounding or to the tool, or repeats the original attribution as the explanation.}
\diagnostic{A student who locates the divergent step and treats one repair as closing the audit holds pipeline differences as a list of independent defects and has not acquired transformation composition, in which a difference introduced early is carried through, amplified, or masked by every later stage. That student will report a cleaning discrepancy as resolved while a second stage still moves the published statistic. Re-teach with a two-defect pipeline in which repairing the first changes the size of the second.}

\ifield{AI-use condition}{Learner mode at the \LvlA{} tier. Production mode at the \LvlB{} and \LvlC{} tiers. Generative tools write cleaning code that runs and coerces failed parses silently to null, drops the affected rows without reporting them, and imputes over sentinel codes such as $-999$ as if they were measurements; asked to deduplicate, they call the drop-duplicates routine with no subset argument, which removes only exact row copies and leaves the near-duplicates the linkage key would catch. The student submits a verification record giving input and output row counts for every stage, the count of values changed per column, one statistic recomputed by hand on a 20-row subset, and, at the \LvlC{} tier, one specific error or limitation found in the tool's audit and named.}
\end{instrument}

\begin{instrument}{A2\_S2\_E03 \textbullet\ Records Retention and Curation}
\ifield{Target}{The Records Retention and Curation row of Table~\ref{tab:A2_S2}.}
\ifield{Materials supplied}{A records inventory of 40 holdings with descriptions and creation dates; the organizational retention schedule mapping each series to a trigger event, a period, and a disposition action; a litigation hold notice with its stated scope; a research data set with its submission documentation; a metadata profile listing the required DataCite fields; and an erasure request under GDPR Article~17 naming one data subject.}

\itier{\LvlA}{Five holdings from the inventory, the retention schedule, and the hold notice.}
\probe{Procedure}{For each of the five holdings, identify the records series, the retention trigger, the retention period, and the disposition action from the schedule, state which of the five the hold notice covers, and state for each covered holding whether its disposition proceeds on schedule or is suspended.}
\probe{Principle}{Two of the five holdings carry the same retention period and different triggers, and both were created on the same date. State which one becomes eligible for destruction first, and name the fact about the triggers that decides it.}
\ifield{Evidence required}{A completed inventory row for each of the five holdings with the schedule entry cited, the list of holdings covered by the notice with the disposition status recorded for each, and a written answer to the Principle probe.}
\ifield{Level warrant}{The Procedure solution matches each holding description to a series title in the schedule, transfers the trigger, period, and disposition from the matched entry, reads the scope paragraph of the hold notice, and marks the disposition of every holding inside that scope as suspended until the hold is lifted. Retrieval from a supplied authority is Remember over Factual knowledge. The Principle solution states that the retention clock starts at the trigger event, that a creation-date trigger starts immediately while a superseded-or-closed trigger starts at an event that may not have occurred, and that the creation-date holding therefore reaches its disposition date first.}
\anchors{All five matched with series, trigger, period, and disposition, the hold scope correct, and the suspended dispositions named.}{Four of five matched, all five matched with the hold scope wrong, or the scope correct with no disposition suspended.}{Fewer than four matched, or disposition actions supplied without a schedule citation.}
\panchors{States that the clock starts at the trigger event and identifies the creation-date holding as eligible first.}{Concludes that equal periods give equal destruction dates, or defines retention period without using the trigger.}
\diagnostic{A student who reads the schedule correctly and treats equal periods as equal destruction dates has learned the schedule as a table of durations and has not acquired event-based retention. That student will write a purge job keyed on the creation timestamp and destroy records still inside their retention window. Re-teach the trigger event as the start of the clock with two worked disposition dates.}

\itier{\LvlB}{Use the supplied research data set, its submission documentation, the retention schedule entry for its series, and the metadata profile.}
\probe{Procedure}{Produce an archival information package under the OAIS model: compute a SHA-256 value for every file into a manifest, write the provenance record for the transformations already applied, complete the required DataCite fields, record the series, its retention trigger, and the disposition date computed from that trigger and the period, and run the profile validation, correcting every failure it reports.}
\probe{Principle}{A colleague stores the manifest of checksums inside the package alongside the files it covers. State what that arrangement cannot detect, and name where the reference values have to be held instead.}
\ifield{Evidence required}{The packaged directory separating content from metadata, the checksum manifest, the provenance record, the DataCite record, the retention entry carrying the trigger and the computed disposition date, the validation report, and a written answer to the Principle probe.}
\ifield{Level warrant}{The Procedure solution separates content information from preservation description information, computes SHA-256 per file into a manifest, records the agent, the timestamp, and the exact command for each transformation already applied, fills the required DataCite set of identifier, creator, title, publisher, publication year, and resource type, transfers the series, its trigger event, and the disposition date computed from the trigger and the period into the preservation description, and reruns the validator until it reports no missing required field. Carrying out a specified packaging standard on supplied material is Apply over Procedural knowledge. The Principle solution states that a manifest stored with the files it covers detects transfer corruption only, that any process which rewrites a file and recomputes its manifest entry passes verification, and that the reference values must be held in a separate system or in a signed append-only log.}
\anchors{Package validates against the profile with no required field missing, checksums present for every file, provenance recording agent, time, and command, and the retention entry carrying the trigger with a disposition date computed from it.}{Package validates with an incomplete provenance record, checksums covering only part of the content, or a retention period recorded without its trigger.}{Required DataCite fields missing, or no manifest produced.}
\panchors{States that a co-located manifest cannot detect a change that rewrites both, and names independent or append-only storage of the reference values.}{Claims the checksum proves the file is unchanged, or explains what a hash function computes.}
\diagnostic{A student who packages to profile and accepts a co-located manifest as fixity has learned checksumming as a file operation and has not acquired the independence requirement that makes it evidence. That student will certify archives whose integrity check is as corruptible as the content. Re-teach with a demonstration that rewrites a file and its manifest entry and then passes verification.}

\itier{\LvlC}{The erasure request names a subject whose records fall inside a series carrying a seven-year statutory retention period. Those records sit in the archival packages built at the previous tier, and two of them are within the scope of the litigation hold.}
\probe{Procedure}{Appraise the conflict, decide a disposition for each affected package, write the decision and its review date into that package's preservation description and recompute the manifest entries the edit invalidates, and defend each decision by naming the controlling authority, the exemption relied on, and the residual risk of the alternative you rejected.}
\probe{Principle}{Counsel proposes satisfying the request by deleting the subject's name and retaining the remainder of each record. State the condition under which the retained record is still personal data, and name the field in this holding that most plausibly keeps it so.}
\ifield{Evidence required}{A disposition memorandum with one authority cited per holding, the updated preservation description and recomputed manifest for every package touched, a review date for every suspended disposition, a statement of the residual risk carried by the rejected alternative, and a written answer to the Principle probe.}
\ifield{Level warrant}{The Procedure solution establishes that the erasure right yields to a legal obligation to retain and to the establishment or defence of legal claims, marks the two held packages as suspended from disposition with a review date at the end of the hold, writes that suspension into the preservation description and recomputes the affected manifest entries with a provenance line recording the edit, applies suppression to the holdings whose retention period has already expired, and states that immediate deletion of held records carries a spoliation risk. Weighing competing authorities against stated criteria and defending the outcome is Evaluate over Conceptual knowledge. The Principle solution states that removing a direct identifier yields pseudonymized data that remains personal data while re-identification by any party is reasonably likely, and names the postal code with the date of birth, or the case number that links to an unredacted register, as the field that sustains identifiability here.}
\anchors{Every affected holding given a disposition with its controlling authority and exemption, the hold honoured, a review date set, and the residual risk of the rejected alternative stated.}{Dispositions correct with the residual risk or the review date missing.}{Erasure applied to held records, or retention applied without addressing the request.}
\panchors{States the reasonably-likely re-identification standard and names a quasi-identifier that keeps the record personal data.}{Asserts that removing the name anonymizes the record, or defines pseudonymization without applying it to a field.}
\diagnostic{A student who adjudicates the retention conflict correctly and treats name removal as anonymization holds erasure as a field-level delete and has not acquired identifiability as a property of the whole record inside its linkage environment. That student will certify releases that one join re-identifies. Re-teach with a linkage demonstration run on the supplied holding.}

\ifield{AI-use condition}{Learner mode at the \LvlA{} tier. Production mode at the \LvlB{} and \LvlC{} tiers. Generative tools fabricate legal citations in this element with high fluency, returning confident references to non-existent CFR sections, invented NARA general records schedule item numbers, and GDPR article numbers that do not carry the provision claimed; they also report retention periods with no trigger, which is the omission identified in the \LvlA{} diagnostic. The student submits a verification record in which every cited authority is located in the primary source with its section number and effective date, every retention period is quoted from the supplied schedule together with its trigger event, and, at the \LvlC{} tier, one specific fabricated or misapplied citation found in the tool's output and named.}
\end{instrument}

\begin{instrument}{A2\_S2\_E04 \textbullet\ Big Data Systems}
\ifield{Target}{The Big Data Systems row of Table~\ref{tab:A2_S2}.}
\ifield{Materials supplied}{A 200 GB Parquet clickstream data set partitioned by date; a dimension table of campaign attributes; a Spark cluster with twelve executors and the event log of a job that failed on a join; the stage DAG and task-duration histogram of a separate completed job; a workload specification giving daily volume growth, a query latency target, and thirty concurrent analysts; a monthly cost ceiling; and published rate sheets for a single-node columnar engine, a managed Spark cluster, and a cloud warehouse.}

\itier{\LvlA}{The stage DAG and task-duration histogram of the completed job. No cluster access at this tier.}
\probe{Procedure}{Identify the stage whose task durations are skewed, quote its shuffle read size and its maximum and median task duration, and explain what the longest task is processing that the others are not.}
\probe{Principle}{The job is rerun with the shuffle partition count doubled and the longest task takes the same time as before. State what the partition count changes and what it cannot change about where a row lands, and describe the histogram this job would have shown if too few partitions had been the binding limit.}
\ifield{Evidence required}{An annotated reading of the DAG and the histogram naming the stage and quoting the metrics, and a written answer to the Principle probe.}
\ifield{Level warrant}{The Procedure solution locates the stage boundary at the shuffle, reads the maximum and median task duration off the histogram, quotes the shuffle read size for the stage, and states that the long task is processing the partition holding the over-represented join key. Reading a supplied diagnostic display against known definitions is Understand over Conceptual knowledge. The Principle solution states that the partition count sets how many groups the key space is divided into and cannot separate rows that share one key, because the partition index is computed from the key alone, and then describes the contrasting histogram of a partition-limited job: durations clustered near a common high value with a small ratio of maximum to median, every one of them falling when the count is doubled.}
\anchors{Skewed stage identified, maximum and median task duration and shuffle read size quoted, and the long task's work described in terms of its partition's key.}{Stage identified with metrics not quoted, or metrics quoted for a different stage.}{Job described as slow with no stage named and no metric quoted.}
\panchors{States that the partition index is computed from the key so rows sharing a key cannot be separated, and describes the narrow high-duration histogram that falls with the count as the partition-limited signature.}{Concludes the cluster is undersized, or repeats the maximum and median durations already reported.}
\diagnostic{A student who reads the skew off the histogram and cannot interpret the unchanged rerun treats partition count as the only tuning control and has not acquired hash partitioning as the mechanism that places rows. That student will answer every skew symptom with a repartition call and pay for the shuffle each time. Re-teach key distribution before assigning the salting exercise.}

\itier{\LvlB}{Use the 200 GB data set, the dimension table, the failing join, and cluster access. The runtime budget is twenty minutes.}
\probe{Procedure}{Diagnose the failure from the stage metrics and the key distribution, apply one remedy among broadcasting the small side, salting the hot key, and enabling the adaptive skew join, and report shuffle read bytes, maximum task duration, and wall time before and after, meeting the runtime budget or quantifying the shortfall.}
\probe{Principle}{Broadcasting the dimension table removed the shuffle here. Give a property of the dimension table that would make broadcasting the wrong remedy, and state what fails first when it is applied anyway.}
\ifield{Evidence required}{The modified job, a key-distribution count before and after, a before-and-after metrics table, the event log excerpts supporting each figure, and a written answer to the Principle probe.}
\ifield{Level warrant}{The Procedure solution opens the failed stage, observes a maximum task shuffle read far above the median together with a container killed for exceeding memory, counts rows per join key to confirm that one key holds a large share of the rows, chooses salting for that key with the small side replicated or broadcasts the dimension outright, reruns, and reports the metrics. Selecting among named remedies on measured evidence and executing one is Analyze over Procedural knowledge. The Principle solution states that the broadcast side is collected to the driver before it is replicated to the executors, so a dimension larger than the driver heap or the configured broadcast threshold fails at the driver with an out-of-memory error or a broadcast timeout before any executor work begins.}
\anchors{Cause identified from the metrics with the key distribution shown, remedy applied, and before-and-after metrics reported inside the budget or with the shortfall quantified.}{Remedy works with the diagnosis asserted and no key distribution shown.}{Remedy applied with no measurement, or the cluster enlarged without addressing the skew.}
\panchors{Names the size relation to the driver heap or the broadcast threshold and states that the driver fails first.}{States that a large table is slow to broadcast, or restates the steps of a broadcast join.}
\diagnostic{A student who fixes the skew and cannot state the broadcast limit has learned a list of remedies without the memory model that bounds each one, and will broadcast a growing dimension until the driver runs out of memory in production. Re-teach the driver's role in a broadcast before the architecture tier.}

\itier{\LvlC}{Use the workload specification, the cost ceiling, and the three published rate sheets.}
\probe{Procedure}{Appraise the three architectures against volume, query latency, concurrency, and cost per query, decide one, and state the daily volume at which the decision reverses, showing the calculation that locates it.}
\probe{Principle}{Your crossover calculation assumes that the bytes a query scans grow in proportion to the data set size. Name a table layout that breaks that assumption, and state which of the three architectures gains most when it holds.}
\ifield{Evidence required}{A comparison table carrying figures for all four criteria and all three architectures, a cost model with its inputs, a decision memorandum stating the crossover volume with its derivation, and a written answer to the Principle probe.}
\ifield{Level warrant}{The Procedure solution estimates bytes scanned per query on each architecture, prices each at its published rate, models concurrency as queueing on the fixed cluster and as per-query billing on the warehouse, projects the stated growth forward, sets the two cost curves equal, and solves for the daily volume at which the ranking changes, then names the criterion that would decide the question independently of cost. Judging alternatives against measured criteria and naming the boundary at which one's own recommendation reverses is Evaluate over Metacognitive knowledge. The Principle solution states that partition pruning and predicate pushdown on a sorted or clustered column make the bytes scanned a function of query selectivity, that a well-partitioned Parquet layout can hold a query's working set inside one machine, and that the single-node columnar engine gains most, moving the crossover to a higher volume.}
\anchors{All four criteria evaluated with figures for each architecture, a decision stated, and the crossover volume derived from an explicit calculation.}{Comparison complete with the crossover asserted and no derivation shown.}{An architecture recommended on general characteristics with no cost or volume figures.}
\panchors{Names partition pruning or predicate pushdown, ties bytes scanned to selectivity, and identifies the single-node columnar engine as the largest beneficiary with a reason.}{Cites compression as the mechanism, or repeats the cost comparison.}
\diagnostic{A student who computes a crossover and cannot name what invalidates the scan assumption is running the cost model as arithmetic and has not acquired storage layout as the variable that determines what a query reads. That student will size clusters from total stored volume and buy distribution the workload does not need. Re-teach pruning with a measured selective query on the supplied Parquet set.}

\ifield{AI-use condition}{Learner mode at the \LvlA{} tier. Production mode at the \LvlB{} and \LvlC{} tiers. Generative tools produce Spark code that runs and computes the wrong quantity, most often by placing a filter after an aggregation so that the aggregate is formed over rows the analysis excludes; they recommend raising executor memory or calling repartition for every skew symptom without inspecting the key distribution; and they cite configuration parameters that were renamed or never existed in the installed version. The student submits a verification record giving the key-distribution counts before and after, the before-and-after stage metrics from the event log, one aggregate recomputed on a filtered subset to confirm the operation order, every configuration parameter confirmed against the installed version's own documentation, and, at the \LvlC{} tier, one specific error or limitation found in the tool's architecture recommendation and named.}
\end{instrument}

\begin{instrument}{A2\_S2\_E05 \textbullet\ Data Security and Privacy}
\ifield{Target}{The Data Security and Privacy row of Table~\ref{tab:A2_S2}.}
\ifield{Materials supplied}{A patient discharge extract of 25{,}000 records with 30 columns; the HIPAA Safe Harbor list of 18 identifier categories; a public voter registration file for the same county; a written release requirement naming the analyses the recipient must be able to run; a class-size target of five; a stated privacy budget; and a differential privacy library with its documentation.}

\itier{\LvlA}{The column list of the extract, the Safe Harbor list, and the column list of the voter file.}
\probe{Procedure}{Classify each of the 30 columns as a direct identifier, a quasi-identifier, or non-identifying under the Safe Harbor list, and name the combination of columns present in both the extract and the voter file that supports linkage.}
\probe{Principle}{A colleague reports that every combination of those linking columns appears at least five times in the extract and concludes that no patient can be harmed by the release. State what an adversary can still learn, and name the property of the sensitive column that decides whether they can.}
\ifield{Evidence required}{The 30-column classification with the Safe Harbor category cited wherever one applies, the named linkage combination with its columns in both sources, and a written answer to the Principle probe.}
\ifield{Level warrant}{The Procedure solution checks each column against the 18 identifier categories, marks admission and discharge dates and the five-digit postal code as identifiers under the list, marks ages above 89 as restricted, classifies the remaining clinical fields as non-identifying, and identifies postal code, date of birth, and sex as the combination present in both files. Assigning cases against a published list and reading the overlap of two column lists is Understand over Conceptual knowledge. The Principle solution states that a class of five records sharing one diagnosis discloses that diagnosis to anyone who can place a target inside the class, that a class-size guarantee constrains identification and leaves attribute disclosure open, and that the deciding property is the number of distinct sensitive values within each class.}
\anchors{All 30 columns classified with the Safe Harbor category cited where one applies, and the linkage combination named with its columns in both sources.}{At most three columns misclassified, or the linkage combination named without reference to the voter file columns.}{More than three misclassified, or quasi-identifiers classified as non-identifying.}
\panchors{Describes attribute disclosure inside a homogeneous class and names the diversity of sensitive values as the deciding property.}{States that five records per class is sufficient protection, or restates the definition of the class-size guarantee.}
\diagnostic{A student who classifies identifiers correctly and accepts class size as sufficient protection holds privacy as identification alone and has not acquired attribute disclosure. That student will approve releases in which every member of a small class carries the same diagnosis. Re-teach the homogeneity attack on the supplied extract before the generalization tier.}

\itier{\LvlB}{Use the full extract, the written release requirement, and the class-size target of five.}
\probe{Procedure}{Determine which columns act as quasi-identifiers for the recipient named in the release requirement, giving for each one the external source that makes it linkable, then apply generalization and suppression until every equivalence class over those columns holds at least five records, report the suppression rate and the number of classes, and verify by a group count that no class falls below the target.}
\probe{Principle}{You generalized age into five-year bands and the postal code to three digits. A colleague proposes generalizing sex instead of the postal code to reach the same class size. State what that substitution costs the recipient's stated analysis, and give a case in which it is the better choice.}
\ifield{Evidence required}{The generalized release, the list of columns treated as quasi-identifiers with the linkable source named for each, the class-size distribution, a suppression report, a documented generalization hierarchy for each quasi-identifier, and a written answer to the Principle probe.}
\ifield{Level warrant}{The Procedure solution first decides which columns act as quasi-identifiers for this recipient, which depends on what the recipient can already link against and is a judgement the data does not supply, then builds a generalization hierarchy for each, iterates the generalization until the minimum class size reaches five, suppresses the residual records that cannot reach it, and verifies with a group count. Deciding what counts as a quasi-identifier for a given release applies a concept to the release context, and no fixed recipe supplies it, so the outcome sits at Apply over Conceptual knowledge. The Principle solution reads the stated analysis, states that removing sex makes the required sex-stratified incidence rate uncomputable at any class size, and gives the contrasting case of a spatial clustering analysis in which the postal code prefix carries the variation the analysis measures and sex does not.}
\anchors{Quasi-identifier set justified against what the recipient can link, minimum class size of five verified by a group count, a documented hierarchy per quasi-identifier, and the suppression rate reported.}{Target reached with the quasi-identifier set asserted without sources, the suppression rate unreported, or the hierarchy undocumented.}{A class below the target remains, a column the recipient can link on is treated as non-identifying, or a direct identifier is left in the release.}
\panchors{Ties the generalization choice to the recipient's stated analysis and supplies a contrasting case in which the substitution is correct.}{Argues from the number of suppressed records alone, or states that both choices reduce risk equally.}
\diagnostic{A student who reaches the class-size target and cannot connect the generalization choice to the stated analysis is optimizing a privacy parameter with the utility side of the trade absent, and will deliver compliant releases that answer no question the recipient asked. Re-teach with two hierarchies that reach the same class size and differ in analytic value.}

\itier{\LvlC}{Use the generalized release from the previous tier, the voter file, the stated privacy budget, and the differential privacy library.}
\probe{Procedure}{Audit the generalized release by executing the linkage against the voter file and reporting the share of records matching exactly one voter, then decide between publishing that release and publishing a differentially private table, defending the noise level chosen against the accuracy the stated analysis requires.}
\probe{Principle}{Your department published a differentially private table from this same data last quarter at a privacy budget of $\varepsilon=1$. State what publishing a second table at $\varepsilon=1$ does to the guarantee held by a patient in both, and name the property of the mechanism that forces that result.}
\ifield{Evidence required}{The linkage code with its matched-record counts, the noise scale computed at the chosen budget, an accuracy comparison against the stated requirement, a decision memorandum with the residual risk stated, and a written answer to the Principle probe.}
\ifield{Level warrant}{The Procedure solution joins the release to the voter file on the quasi-identifier combination, counts the records matching exactly one voter and reports the rate, computes the Laplace noise scale as the query sensitivity divided by the candidate budget, converts that scale into a confidence interval width for the required statistic, compares it against the accuracy the analysis needs, and defends one release with its residual risk named. Judging two release mechanisms against risk and accuracy criteria and defending the choice is Evaluate over Conceptual knowledge. The Principle solution states that sequential composition adds the budgets of releases computed on the same data, that the patient's total privacy loss after the second table is bounded by $\varepsilon=2$ under basic composition, and that this follows because the bound on the likelihood ratio applies to the pair of releases jointly.}
\anchors{Linkage executed with a reported match rate, noise scale computed at the chosen budget, accuracy compared against the stated requirement, and the decision defended with residual risk named.}{Linkage executed with the budget chosen and no accuracy calculation.}{Risk argued without executing the linkage, or a budget chosen by convention with no accuracy statement.}
\panchors{States that budgets add across releases on the same data, gives the resulting total, and names composition as the property.}{States that each release is independently protected, or restates the definition of the privacy parameter.}
\diagnostic{A student who chooses a defensible budget and treats each release as separately budgeted has learned the mechanism as a per-query noise recipe and has not acquired privacy loss as a quantity accumulating over a data set's whole release history. That student will publish a sequence of individually safe tables that jointly reconstruct the records. Re-teach composition with a two-release worked total before any production release.}

\ifield{AI-use condition}{Learner mode at the \LvlA{} tier. Production mode at the \LvlB{} and \LvlC{} tiers. Generative tools asked to de-identify a table drop the columns named in the prompt, leave every quasi-identifier in place, and then report the result as compliant on the basis of the remaining column names; asked to add differentially private noise, they implement the Laplace mechanism with the sensitivity fixed at one regardless of the query, which understates the noise required for any count over a data set in which one subject contributes several rows. The student submits a verification record giving the class-size distribution recomputed independently, the query sensitivity derived by hand for the specific statistic, the linkage executed with its match counts reported, and, at the \LvlC{} tier, one specific error or limitation found in the tool's release and named.}
\end{instrument}

\begin{instrument}{A2\_S2\_E06 \textbullet\ Cloud Computing}
\ifield{Target}{The Cloud Computing row of Table~\ref{tab:A2_S2}.}
\ifield{Materials supplied}{An architecture diagram of a three-tier deployment; the provider's published shared responsibility documentation; a provisioning module written in a declarative infrastructure tool with a sandbox account; a workload specification; twelve months of billing exports carrying service, usage type, region, and tag columns; an availability requirement stating a four-hour recovery time objective; and a monthly cost ceiling.}

\itier{\LvlA}{The architecture diagram, the shared responsibility documentation, and six named controls: guest operating system patching, physical facility access, encryption key rotation, network access rules, hypervisor patching, and application code review.}
\probe{Procedure}{For each of the six controls, identify the accountable party under the infrastructure, platform, and software service models, citing the provider's documentation, and name the control whose accountability changes between the first and the third model.}
\probe{Principle}{A team moves a workload from self-managed instances to a managed database service and reports that the migration reduced their compliance obligations. State the obligation that does not transfer to the provider under any service model, and say what feature of the model places it with the customer.}
\ifield{Evidence required}{The six-control table completed for all three service models with the documentation cited, the changed control named, and a written answer to the Principle probe.}
\ifield{Level warrant}{The Procedure solution reads the provider's published responsibility matrix and transfers each control to the correct column for each model, recording that guest operating system patching sits with the customer under the infrastructure model and with the provider under the software model, while physical facility access sits with the provider throughout. Retrieval from a supplied authority is Remember over Factual knowledge. The Principle solution states that classification of the data and authorization of access to it remain with the customer under every model, and gives the reason that the provider has no knowledge of the data's sensitivity or of the customer's authorization policy and therefore cannot make either determination.}
\anchors{All six controls assigned correctly under all three models with the documentation cited, and the changed control named.}{At most two assignments wrong, or all correct with no citation.}{More than two assignments wrong, or only one service model addressed.}
\panchors{Names data classification and access authorization as non-transferable and gives the reason in terms of what the provider cannot know.}{States that the customer keeps some responsibility, or lists the three service models.}
\diagnostic{A student who fills the responsibility matrix correctly and cannot name the non-transferable obligation has memorized the table without the principle that generates it, and will read a managed service's compliance certification as covering the data placed inside it. Re-teach the customer-retained set before cloud credentials are issued.}

\itier{\LvlB}{Use the provisioning module, the workload specification, and the sandbox account.}
\probe{Procedure}{Deploy an object store bucket and a compute instance with a role whose policy names the single bucket prefix the workload reads, a lifecycle rule transitioning objects to cold storage after thirty days, and cost-allocation tags, then run the apply a second time and show that the plan reports no changes.}
\probe{Principle}{The second apply reports no changes, and a colleague concludes that the deployed account matches the code. State the condition that would make that conclusion false, and name the check that detects it.}
\ifield{Evidence required}{The provisioning configuration, both plan outputs, the deployed resource identifiers, an access test showing the role reads the intended prefix and is denied on another, and a written answer to the Principle probe.}
\ifield{Level warrant}{The Procedure solution writes the resource blocks, attaches a policy whose resource element names the bucket and prefix, with no wildcard, adds the lifecycle rule with its transition day count, applies the tags, runs the apply twice, and demonstrates both the positive and the negative access test. Carrying out a specified provisioning task with a documented tool is Apply over Procedural knowledge. The Principle solution states that the plan compares the code against the recorded state after refreshing that state from the provider, so an ordinary console edit to a resource the module manages is read back and does appear as a change; a clean plan therefore fails to establish conformance only in cases the refresh does not cover. It names those cases and pairs each with its detection. Managed drift stays hidden when the refresh is skipped, when the changed attribute sits under a lifecycle rule that ignores it, or when the provider does not read that field back, and it is detected by running the plan with refresh enabled and by comparing the ignored fields against the provider API directly. A resource created outside the module is absent from state entirely, so no plan or refresh can ever report it, and it is detected only by inventorying the account and reconciling that inventory against the state, importing what should be managed.}
\anchors{Both resources deployed, the role reading the intended prefix and denied elsewhere, the lifecycle rule and tags present, and the second apply reporting no changes.}{Resources deployed with a wildcard in the policy resource element, or the lifecycle rule missing.}{The apply fails, or the role carries a broad managed policy.}
\panchors{Pairs each condition with a detection method that reaches it: hidden managed drift arising from a skipped refresh, an ignored attribute, or a field the provider does not read back, detected by a refresh-enabled plan or a direct comparison against the provider API; and resources created outside the module, absent from state and invisible to any plan, detected by an account inventory reconciled against the state.}{Names out-of-band change and an inventory check together, or unmanaged resources and a refresh, without pairing each condition to a method that reaches it; states that the code is the source of truth; or explains what the apply command does.}
\diagnostic{A student who produces an idempotent least-privilege module and reads a clean plan as proof of conformance treats the state file as the account and has not acquired drift as the gap between them. A student who names both causes and offers one check for both has not asked which causes the refresh can reach. Re-teach by making a console change to a managed resource, observing that the next plan reports it, then creating a resource outside the module and observing that the plan stays clean.}

\itier{\LvlC}{Use the twelve months of billing exports, the workload profile, the four-hour recovery time objective, and the monthly cost ceiling.}
\probe{Procedure}{Audit the current deployment for cost and failure exposure, then design a revised architecture specifying instance purchasing, storage classes, region and zone placement, and the egress path, and justify each choice against the monthly ceiling and the four-hour recovery time objective.}
\probe{Principle}{The stakeholder now asks whether your design also meets a fifteen-minute recovery point objective. State whether it does, and name what the two objectives measure that makes one independent of the other.}
\ifield{Evidence required}{An audit table attributing spend to service, usage type, and tag with figures; the revised architecture with a cost projection under the ceiling; one justification per design choice; a timed restore path; and a written answer to the Principle probe.}
\ifield{Level warrant}{The Procedure solution groups the billing export by service and usage type, finds the largest lines to be on-demand compute idle outside business hours and inter-region transfer, maps each to a change (scheduled shutdown or interruptible instances for batch, committed-use pricing for the steady base, a lifecycle transition for cold objects, and colocation of compute with the bucket's region), projects the new monthly total against the ceiling, and times the restore path against four hours. No single architecture is correct and the student composes one under stated constraints, which is Create over Conceptual knowledge. The Principle solution states that the recovery time objective bounds how long restoration takes while the recovery point objective bounds how much committed data is lost, that a daily snapshot schedule bounds the recovery point at twenty-four hours whatever the restore speed, and that meeting fifteen minutes requires continuous replication or log shipping with its own cost.}
\anchors{Spend attributed by service and usage type with figures, every change tied to a billing line, projected total under the ceiling, and the restore path timed against the four-hour objective.}{Audit complete with the cost projection asserted and unsupported by figures, or the restore path untimed.}{General cost advice with no attribution to the supplied billing data.}
\panchors{Separates recovery time from recovery point, states the twenty-four-hour bound implied by daily snapshots, and names continuous replication or log shipping.}{States that the design is highly available, or asserts the objective is met without addressing the backup interval.}
\diagnostic{A student who produces a cost-compliant architecture and cannot separate recovery time from recovery point has learned availability as one quality of a design and has not acquired the two independent objectives that a backup schedule sets separately. That student will size restore capacity while leaving the backup interval at whatever the default supplies. Re-teach with a timeline drawing the loss window and the restore window as different intervals.}

\ifield{AI-use condition}{Learner mode at the \LvlA{} tier. Production mode at the \LvlB{} and \LvlC{} tiers. Generative tools asked for a working role emit policies whose action and resource elements are wildcards, because the broadest policy is the one most likely to make the example run on the first attempt; they name instance types, storage classes, and API arguments that were renamed or never offered in the target region; and they quote unit prices carried from training data, which do not match the account's own rate card. The student submits a verification record showing every policy exercised with one permitted call and one denied call, every instance type and storage class confirmed against the region's current offering, every price taken from the supplied billing export, and, at the \LvlC{} tier, one specific error or limitation found in the tool's proposed architecture and named.}
\end{instrument}

\begin{instrument}{A2\_S2\_E07 \textbullet\ High Performance Computing}
\ifield{Target}{The High Performance Computing row of Table~\ref{tab:A2_S2}.}
\ifield{Materials supplied}{A serial finite-difference code with a profiler report; a cluster with a Slurm batch scheduler and an allocation of node-hours; a timing table for an existing job at 1, 8, 32, and 64 cores with per-phase times for compute, message passing, and file I/O; a strong-scaling curve for a second code that flattens at 16 nodes; and a roofline measurement of the target node with the kernel's measured arithmetic intensity.}

\itier{\LvlA}{The timing table with its per-phase breakdown. No cluster access at this tier.}
\probe{Procedure}{Report the speedup and the parallel efficiency at 8, 32, and 64 cores, and classify the job at 64 cores as compute bound, communication bound, or I/O bound, citing the phase whose share of wall time grows.}
\probe{Principle}{The same code is run on a problem twice as large using twice as many cores, and the wall time is unchanged. State what that result shows about the code, and say why it is consistent with the efficiency you reported.}
\ifield{Evidence required}{The completed speedup and efficiency table, the classification with its cited phase, and a written answer to the Principle probe.}
\ifield{Level warrant}{The Procedure solution divides the one-core time by each parallel time for speedup and divides that by the core count for efficiency, then compares the three phase times at 64 cores, finds that the message-passing phase now holds a large share of wall time while the compute phase has scaled, and classifies on that comparison. The arithmetic is a division; the work that fixes the level is matching the phase pattern to the definitions of the three regimes, which is Understand over Conceptual knowledge. The Principle solution states that an unchanged wall time under proportional growth of problem and resources is weak scaling at efficiency near one, that strong scaling holds the problem fixed and is bounded by the serial fraction while weak scaling grows the parallel work with the resources, and that one code can perform well on one measurement and poorly on the other.}
\anchors{Speedup and efficiency correct at all three core counts, and the regime classified with the supporting phase cited.}{Efficiency values correct with the classification unsupported by a phase, or one arithmetic error.}{Speedup reported as a time ratio without normalizing by core count, or no classification given.}
\panchors{Names weak scaling, distinguishes it from strong scaling by what each holds fixed, and states why the two results agree.}{Calls the result a contradiction, or repeats the efficiency figures.}
\diagnostic{A student who computes efficiency correctly and reads a flat weak-scaling result as a contradiction holds one scaling notion and has not acquired which quantity each measurement fixes. That student will submit an allocation request carrying a single scaling number and be asked to redo it. Re-teach the two measurements on the same code before assigning the parallelization tier.}

\itier{\LvlB}{Use the serial code, its profiler report, the cluster, and the node-hour allocation.}
\probe{Procedure}{Parallelize the dominant loop nest with shared-memory directives inside a node and message passing across nodes, submit through the batch scheduler with a resource request matching what the program starts, and report strong-scaling efficiency at 1, 8, 32, and 64 cores together with a check that the parallel result matches the serial result within the stated tolerance.}
\probe{Principle}{Your parallel result differs from the serial result in the last two digits. A colleague proposes tightening the convergence tolerance until the two agree exactly. State why that will not produce agreement, and name what changes the parallel result between two runs at the same core count.}
\ifield{Evidence required}{The parallel source, the batch script, the timing and efficiency table, the numerical comparison against the serial output, a repeated run at one core count showing whether the answer is stable, and a written answer to the Principle probe.}
\ifield{Level warrant}{The Procedure solution reads the profile, identifies the loop nest holding most of the runtime, checks it for loop-carried dependence, adds the shared-memory directive with its reduction clause and private list, decomposes the domain across ranks with a halo exchange, writes a batch script whose node, task, and thread counts match what the program launches, and measures at four core counts excluding queue wait. Carrying out a specified parallelization and measurement procedure on supplied code is Apply over Procedural knowledge. The Principle solution states that floating-point addition is not associative, that a reduction over a different rank or thread count sums in a different order and rounds differently, and that a dynamic loop schedule or a non-deterministic reduction can change the summation order between two runs at one core count.}
\anchors{Code runs at all four core counts, matches the serial result within tolerance, the resource request matches what the program launches, and efficiency is reported at every count.}{Code runs with a resource request that does not match the launch, or one core count missing.}{A data race changes the result between runs, or the reported timings include queue wait.}
\panchors{Names the non-associativity of floating-point addition and identifies reduction or schedule order as what varies.}{Attributes the difference to a defect in the code, or proposes a tolerance with no reference to summation order.}
\diagnostic{A student who parallelizes and measures correctly and reads last-digit disagreement as a defect has learned the directives without the arithmetic model beneath them, and will chase a reproducibility the hardware cannot deliver. Re-teach with one reduction summed in two orders on the same node before the scaling-limit tier.}

\itier{\LvlC}{Use the scaling curve that flattens at 16 nodes, the roofline measurement with the kernel's arithmetic intensity, and a competitive allocation request carrying a node-hour cap.}
\probe{Procedure}{Appraise whether added parallelism or a memory-access change returns more per unit of effort, decide the node count and the node-hours to request, and state the conditions under which the code stops scaling, naming the measurement that establishes each condition.}
\probe{Principle}{A colleague proposes moving the kernel to a GPU for throughput. State the upper bound the roofline places on the speedup available before any change to the kernel, and name the term in the job's total runtime that the move adds and the roofline does not plot.}
\ifield{Evidence required}{An appraisal quantifying the projected return from added ranks and from a memory-access change, the allocation request with node count, node-hours, and the marginal efficiency threshold used, the scaling conditions each tied to a measurement, and a written answer to the Principle probe.}
\ifield{Level warrant}{The Procedure solution reads the flattening point off the curve, computes the parallel efficiency and the marginal speedup per added node there, converts the efficiency loss into wasted node-hours against the cap, reads the achieved fraction of peak bandwidth off the roofline, estimates the speedup available from raising arithmetic intensity, compares the two returns per unit of effort, requests the node count at the last configuration whose marginal efficiency stays above the stated threshold, and names the halo-exchange surface-to-volume ratio and the parallel filesystem write as the two measured conditions that end scaling. Judging alternatives against measured criteria and naming the boundary of one's own recommendation is Evaluate over Metacognitive knowledge. The Principle solution places the kernel's measured arithmetic intensity below the ridge point of both machines, so the bandwidth ceiling governs on each, bounds the available speedup by the ratio of the device's achieved bandwidth to the node's at that intensity, and names the host-to-device transfer as the added term, which the roofline omits because it plots kernel rate against one memory system and includes no time for moving the data to that system.}
\anchors{Both returns quantified from the supplied measurements, a node count and node-hour figure requested, and each scaling condition tied to a named measurement.}{One return quantified and the other asserted, or the request stated without the marginal efficiency threshold.}{More nodes requested on the grounds that the code is parallel, with no measurement cited.}
\panchors{Bounds the gain by the ratio of achieved bandwidths at the kernel's arithmetic intensity and names the host-to-device transfer as the term the roofline omits.}{Predicts a speedup on the grounds that a GPU is faster, or restates what the roofline plots.}
\diagnostic{A student who quantifies the scaling limit and expects a GPU to repair a bandwidth-bound kernel reads the roofline as a ranking of machines and has not acquired that the plot bounds one kernel against one memory system and includes no time for reaching it. That student will spend an allocation on a port whose gain is capped by a bandwidth ratio and then reduced by the transfer. Re-teach by placing the same kernel on the node's roofline and the device's and adding the transfer time to both.}

\ifield{AI-use condition}{Learner mode at the \LvlA{} tier. Production mode at the \LvlB{} and \LvlC{} tiers. Generative tools emit shared-memory directives that omit a private clause or a reduction clause, producing code that compiles, runs, and returns a different answer on each execution; they generate batch scripts whose task and thread counts disagree with the ranks and threads the program actually launches, so the job either oversubscribes cores or leaves them idle while the allocation is charged for the full reservation; and they report Amdahl projections resting on an assumed serial fraction that no measurement supports. The student submits a verification record comparing the parallel result against the serial run at every core count, repeating one configuration to show a stable answer, comparing the requested resources against what the processes actually launched, tracing every speedup projection to a measured time, and, at the \LvlC{} tier, one specific error or limitation found in the tool's optimization advice and named.}
\end{instrument}

\subsection{Software Development and Maintenance}
\label{sec:A2_S3}

Software Development and Maintenance covers the code a data science team
writes, the recorded history of how that code changed, and the databases
the code reads and loads. The \LvlA{} band is reading: typing the
variables in a supplied function, stating which files a repository has
staged, naming the grain of a fact table. The \LvlC{} band is judgment
about systems that already run: appraising an implementation that returns
correct output, setting a merge policy that fixes what a future
investigation can recover, choosing a dimension design that decides
whether last year's report can be reproduced. The misconception that most
often survives instruction is that correct output on the supplied input
establishes correctness. A passing test suite, a green pipeline, and a
query that returns rows are each satisfied by code that computes the wrong
quantity.

\subsubsection{Outcome matrix}
\label{sec:A2_S3_matrix}

\begin{landscape}
\footnotesize
\begin{longtable}{E S S S}
\caption{Student learning outcomes for Software Development and Maintenance.}
\label{tab:A2_S3}\\
\toprule
\textbf{Element of the taxonomy} & \textbf{\LvlA} & \textbf{\LvlB} & \textbf{\LvlC} \\
\midrule
\endfirsthead
\multicolumn{4}{l}{\footnotesize\itshape Table \thetable\ continued from the previous page.}\\
\toprule
\textbf{Element of the taxonomy} & \textbf{\LvlA} & \textbf{\LvlB} & \textbf{\LvlC} \\
\midrule
\endhead
\midrule
\multicolumn{4}{r}{\footnotesize\itshape Continued on the next page.}\\
\endfoot
\bottomrule
\endlastfoot

\elem{Programming}{A2\_S3\_E01} &
Distinguish the data types and container types a program uses, stating the type each variable holds at a given point and naming for each container one operation that is defined on it and undefined on the others. \bl{Understand}{Conceptual} &
Implement functions from a written specification so that every test in the suite passes, and report the profiled runtime before and after the change against a stated performance budget. \bl{Apply}{Procedural} &
Appraise an implementation that returns correct output against stated correctness, complexity, and maintainability criteria, and defend a rewrite plan naming, for each change, the invariant it preserves and the test that detects a violation. \bl{Evaluate}{Conceptual} \\
\midrule

\elem{Collaboration and version control}{A2\_S3\_E02} &
Interpret repository status, diff, and commit-graph output, stating for each file whether it is untracked, modified, staged, or committed and which revisions a diff compares, citing the line of output that settles each. \bl{Understand}{Factual} &
Diagnose a regression by bisecting a commit history against an automated test, name the introducing commit and the responsible line, and produce a revert that leaves the later commits in place and the suite passing. \bl{Analyze}{Procedural} &
Design a branching, review, and release policy under stated team, cadence, and audit constraints, naming for each rule the enforcement point that makes it binding and the failure it prevents. \bl{Create}{Metacognitive} \\
\midrule

\elem{Database/data warehousing}{A2\_S3\_E03} &
Classify each table of a dimensional schema as fact or dimension, state the grain of each fact table, and identify every foreign key with the table and column it references. \bl{Understand}{Conceptual} &
Query a dimensional schema to answer a stated business question, verify the aggregate against an independent control total, and report the execution plan with the join that dominates its runtime. \bl{Apply}{Procedural} &
Design a warehouse model that answers stated decision questions under conflicting source identifiers and a stated retention constraint, specifying the grain of each fact, the change type of each dimension attribute, and the condition under which the load is idempotent. \bl{Create}{Conceptual} \\

\end{longtable}
\end{landscape}

\subsubsection{Assessment instruments}
\label{sec:A2_S3_assess}

All three instruments are administered at a workstation holding the
supplied repository, the loaded database, and offline language and library
documentation. Every artifact named under Materials supplied is provided,
the student may consult documentation at every tier, and the AI-use
condition of each instrument governs generative tools tier by tier.

\begin{instrument}{A2\_S3\_E01 \textbullet\ Programming}
\ifield{Target}{The Programming row of Table~\ref{tab:A2_S3}.}
\ifield{Materials supplied}{A forty-line Python function with its printed output on one input; the package \texttt{stids\_etl} of about 300 lines with a written specification and twelve \texttt{pytest} tests of which three fail; a one-million-row input file; a colleague's 400-line script with a \texttt{cProfile} report showing 78 percent of runtime in one function, no tests, and a requirement that a second data source be added next quarter.}

\itier{\LvlA}{Work from the supplied forty-line function and its printed output. The function uses a list, a dictionary, and a NumPy array, and marks one line as the reference point.}
\probe{Procedure}{State the type each of the eight named variables holds at the marked line, and for each of the three container types name one operation that is defined on it and undefined on the other two.}
\probe{Principle}{The function accumulates its intermediate counts in a dictionary. A reviewer proposes a list of key-count pairs and reports that both versions return identical output on the supplied input. Name the property of the supplied input that makes them agree, and give an input on which the two versions return different output, setting runtime aside.}
\ifield{Evidence required}{A typed variable table with the three distinguishing operations, and a written answer naming the input property and the separating input.}
\ifield{Level warrant}{The Procedure solution reads each assignment, matches the literal or constructor to a type, and pairs each container with an operation from its interface: lookup by an arbitrary hashable key is defined on the dictionary alone, elementwise arithmetic on the array alone, in-place append on the list alone. Matching supplied code against known definitions sits at Understand over Conceptual knowledge. The Principle solution states that the supplied input has no repeated key, so no merge occurs; with a repeated key the dictionary overwrites or accumulates into one entry while the list holds two pairs and a downstream lookup returns the first, so the reported counts differ.}
\anchors{All eight variables typed correctly and one distinguishing operation named for each of the three containers.}{Six or seven variables typed correctly, or all eight typed with fewer than three distinguishing operations named.}{Fewer than six typed correctly, or types assigned from variable names without reference to the assignments.}
\panchors{Names key duplication as the property that the supplied input lacks, and gives a concrete input with a repeated key on which the two versions report different counts.}{Answers only that the dictionary is faster, or gives a complexity claim with no input on which the outputs differ.}
\diagnostic{A student who types every variable correctly and cannot produce the duplicate-key case is holding containers as syntax categories and has not acquired the dictionary as a uniqueness constraint on keys. That student selects containers by familiarity and meets the failure as a silent wrong count where an error would have stopped the run, so re-teach the mapping from container to enforced invariant before the \LvlB{} tier.}

\itier{\LvlB}{Use the \texttt{stids\_etl} package, its specification, its twelve tests, and the one-million-row input file. Three tests fail and three functions are unimplemented.}
\probe{Procedure}{Implement the three functions so that all twelve tests pass, bring the end-to-end run on the one-million-row file under the five-second budget, and report the before and after timings with the profile that located the cost.}
\probe{Principle}{One of the three failing tests also passes when the function it covers returns its input unchanged. Identify that test, state the property the specification requires that its assertions do not constrain, and write the assertion that would fail on the identity implementation.}
\ifield{Evidence required}{The working branch with twelve passing tests, the before and after timings with the profile, and a written answer naming the test, the unconstrained property, and the missing assertion.}
\ifield{Level warrant}{The Procedure solution reads the specification, writes three functions, runs the suite, profiles the end-to-end run, finds the linear membership scan inside the join loop, replaces it with a dictionary lookup, and re-times. This is a defined multi-step procedure carried out on supplied materials and sits at Apply over Procedural knowledge. The Principle solution reads the assertions of \texttt{test\_normalize\_units}, finds that its only check is that the output length equals the input length, states that the specification also requires the values to be converted, and supplies an equality assertion on a hand-computed converted value.}
\anchors{Twelve of twelve tests pass, the run is under the five-second budget, and before and after timings are reported with the profile.}{All tests pass and the budget is missed with the profile reported, or the budget is met and one test still fails.}{Fewer than ten tests pass, or the tests were edited so that they pass.}
\panchors{Names the test, states the specified property its assertions leave unconstrained, and supplies an assertion that fails on the identity implementation.}{States in general terms that the suite is weak, or offers the fact that all tests now pass as the answer.}
\diagnostic{A student who turns the suite green and cannot name the test that a degenerate return value satisfies is treating the test suite as the specification. That student writes code to whichever assertions exist and reports coverage as correctness, so re-teach by requiring the assertion that separates the identity implementation from the specified one before any further implementation work.}

\itier{\LvlC}{Use the colleague's 400-line script, its \texttt{cProfile} report taken on the supplied test input, and the requirement that a second data source be added next quarter. The script runs and returns correct output on the test input.}
\probe{Procedure}{Appraise the script against stated correctness, complexity, and maintainability criteria, citing the function or line that supports each judgment, and produce a rewrite plan giving, for each proposed change, the invariant it preserves and the test that would detect a violation.}
\probe{Principle}{The supplied report attributes 78 percent of runtime to one function. State the two readings that figure admits, name what in the report separates them, and state which change in your plan becomes the wrong change under the second reading.}
\ifield{Evidence required}{A criterion-by-criterion appraisal with cited evidence, a rewrite plan with an invariant and a detecting test per change, and a written answer on the attribution of the 78 percent figure.}
\ifield{Level warrant}{The Procedure solution has no single correct answer. The student weighs a script that returns correct output on one input against the three criteria and cites evidence for each: under correctness, that no test relates any function to the written specification, so the passing run is evidence about one input; under complexity, the quadratic deduplication loop; under maintainability, the absence of a boundary between reading a source and computing the result, which is the code the second data source has to change. The student then decides which defects justify change under the stated maintenance requirement and writes a plan whose changes are each guarded by an invariant and a detecting test. Judging adequacy against stated criteria sits at Evaluate over Conceptual knowledge. The Principle solution states that a share of total runtime is either time spent in the function's own body or time spent in everything it calls, that the self-time and cumulative-time columns of the report separate the two readings, and that under the cumulative reading the cost sits in a callee, so rewriting the named function moves the same work into new code and returns the runtime unchanged while the change belongs at the callee.}
\anchors{Every criterion is applied with a cited function or line, and every proposed change carries an invariant and a test that would detect a violation.}{The appraisal cites evidence and the plan omits the invariant or the detecting test for one or more changes.}{A list of style objections, or a rewrite proposed with no criterion cited and no invariant stated.}
\panchors{States that the 78 percent figure is either self time or cumulative time, names the two columns of the report that separate them, and states that under the cumulative reading the rewrite of the named function leaves the cost in its callee and returns no measured speedup.}{Reads the figure as time spent inside the named function's own body, or names both columns without saying which proposed change the cumulative reading invalidates.}
\diagnostic{A student who produces a defensible rewrite plan and reads 78 percent as time spent inside that function has learned the profile as a ranking of functions and has not acquired it as an accounting over a call tree. That student rewrites a caller whose cost is one line in a callee and ships a change with no measured effect, so re-teach by sorting the same report on self time and on cumulative time and reading the two orderings against the call graph.}

\ifield{AI-use condition}{Learner mode at the \LvlA{} tier, where the student's unaided typed variable table and written answer are scored and generative tools are used only to check vocabulary after the answer is recorded. Production mode is permitted at the \LvlB{} and \LvlC{} tiers. Generative tools reliably emit Python that runs and computes a different quantity than the specification: chained assignment on a pandas slice that leaves the frame unmodified, slice boundaries off by one at the end of a range, an integer accumulator that overflows a fixed-width NumPy dtype, and calls to functions and keyword arguments that do not exist in the installed version. They also generate tests that assert the behavior of the code they produced, which pass by construction. The student submits a verification record showing the generated function checked against one hand-computed case, every library call confirmed against the installed version's documentation, and at least one test whose assertions come from the specification alone. At the \LvlC{} tier the student names one specific error or limitation in the tool's proposed rewrite.}
\end{instrument}

\begin{instrument}{A2\_S3\_E02 \textbullet\ Collaboration and version control}
\ifield{Target}{The Collaboration and version control row of Table~\ref{tab:A2_S3}.}
\ifield{Materials supplied}{A clone of a repository with 340 commits on three branches and a tag at the last release where the suite passes; a captured \texttt{git status} showing five files in different states; a unified diff carrying the header that names the two revisions it compares and one hunk with its range header; a printed commit graph covering the three branches; the name of the test that fails at HEAD; and a team charter stating a six-person team, a weekly release, a twenty-minute integration suite, an audit rule that every production change trace to a named reviewer, and a requirement that the deployed artifact be rebuildable from its tag.}

\itier{\LvlA}{Work from the captured \texttt{git status}, the supplied diff, and the printed commit graph. No commands are run.}
\probe{Procedure}{For each of the five named files, state whether it is untracked, modified and unstaged, staged and uncommitted, or committed and unmodified, citing the line of output that settles it. Then state which two commits the diff compares, locate both on the printed commit graph, name the most recent commit that both of their histories contain, and state how many lines the hunk adds and removes.}
\probe{Principle}{A teammate proposes committing straight from the working tree every time, on the grounds that the staging area adds a step and changes nothing about the result. State what a later investigation loses when every commit contains every modified file, and name the point after which that loss cannot be repaired in this repository.}
\ifield{Evidence required}{A five-row file-state table with the citing line for each row, the two compared commits with their most recent common ancestor and the added and removed line counts, and a written answer on the cost of unstaged commits.}
\ifield{Level warrant}{The Procedure solution matches each file against the three sections of the status output, reads the two revisions off the diff header, finds both on the printed graph and follows their parent edges back to the first commit that appears in both histories, and counts the plus and minus lines in the hunk. Reading supplied output against a known model sits at Understand over Factual knowledge. The Principle solution states that the index makes a commit one logical change; when unrelated edits share a commit, a revert of one change carries the others with it and a bisection narrows only to a commit that contains both causes; once that commit is pushed and built on, splitting it would rewrite published history, so the loss is permanent from the first push.}
\anchors{All five file states correct with the citing line for each, the two compared commits named with their most recent common ancestor, and the added and removed line counts correct.}{Four of five states correct, or all five correct with the compared commits, the common ancestor, or the line counts wrong.}{Fewer than four states correct, or states asserted with no citation to the output.}
\panchors{States that the commit is the unit of revert and of bisection, names revert granularity or bisection resolution as what a mixed commit destroys, and identifies the first push as the point after which it cannot be repaired.}{Describes the mechanics of staging, or defends the index as good practice, without naming what a mixed commit prevents.}
\diagnostic{A student who reads the status output correctly and cannot say what a mixed commit costs is holding the index as a required keystroke and has not acquired the commit as the unit of review and undo. That student produces histories that defeat both revert and bisection, and the cost surfaces only during the first incident, so re-teach by requiring the removal of one change from a commit that contains two.}

\itier{\LvlB}{Use the supplied clone. The named test passes at the release tag and fails at HEAD, 340 commits later.}
\probe{Procedure}{Bisect between the tag and HEAD with the named test as the automated check, name the introducing commit and the line responsible, and produce a revert that leaves every commit made after it in place and the suite passing. Submit the bisect log.}
\probe{Principle}{Suppose bisection had returned a commit whose diff touches only a documentation file. That result looks like a failure of the method. State the two conditions under which it is the correct answer, and give the check you would run first for each.}
\ifield{Evidence required}{The bisect log, the named commit and line, the revert commit with the resulting diff, a passing suite at the new HEAD, and a written answer naming the two conditions and their checks.}
\ifield{Level warrant}{The Procedure solution marks the tag good and HEAD bad, supplies the test as the automated predicate, lets the search reduce 340 commits to about nine test runs, reads the resulting diff to locate the responsible line, and reverts that commit by content so that later commits survive. Isolating a cause within a structured history sits at Analyze over Procedural knowledge. The Principle solution states that bisection assumes the test result is a deterministic function of the tree, and names the two ways that assumption fails: a nondeterministic test, checked by running the test several times at the reported commit and its parent, and a dependency resolved outside the repository at install time or a moving submodule pointer, checked by rebuilding both commits in a pinned environment.}
\anchors{The introducing commit and the responsible line are named, the revert restores the suite, every later commit is still present, and the bisect log is submitted.}{The introducing commit is named and the fix removes later work, or the suite passes and the bisect log is absent.}{History is rewritten by hard reset or force push, or a new commit repairs the symptom with no cause identified.}
\panchors{Names test nondeterminism and dependence on state outside the repository as the two conditions, and gives a concrete check for each.}{Calls the result an error of the tool, or proposes re-running the bisection with nothing changed.}
\diagnostic{A student who bisects to the correct commit and treats an implausible result as impossible is holding bisection as a search over commits and has not acquired its assumption that the test is a deterministic function of the tree. That student will chase a flaky test through history and revert an innocent commit, so re-teach on a repository seeded with one nondeterministic test and one dependency resolved at install time.}

\itier{\LvlC}{Use the team charter: six developers, weekly release, a twenty-minute integration suite, the audit rule, and the requirement that the deployed artifact be rebuildable from its tag.}
\probe{Procedure}{Design the branching, review, and release policy. Name the merge strategy, the protected-branch rules, the tagging and version scheme, and the integration gates, and state for each rule the failure it prevents and the enforcement point that makes it binding.}
\probe{Principle}{Your policy records a named reviewer for every change that reaches the release branch. Name two routes by which code that no reviewer read still enters the deployed artifact, and give for each the check that detects it after the release has shipped.}
\ifield{Evidence required}{The policy expressed as enforceable repository settings and pipeline gates, with the prevented failure named per rule, and a written answer naming the two routes and the post-release check that detects each.}
\ifield{Level warrant}{The Procedure solution has no single correct answer: the student trades review latency against a twenty-minute gate for six developers on a weekly cadence, chooses where the gate runs, and ties each rule to an enforcement point such as a required review, a required status check, or a tag protection rule. Constructing a policy under stated constraints sits at Create over Metacognitive knowledge, because the student is deciding which strategy to use under which conditions and stating what each choice gives up. The Principle solution states that the review record covers the diffs that passed through the reviewed path, and names two ways the shipped artifact carries code that no diff held: a dependency, a submodule, or a container base image named by a moving reference and resolved at build time, so the reviewed text names a range and the build takes whatever that range resolves to; and a build produced from a developer's working tree or a push admitted through a protected-branch override, so the tag names a tree that was never the source of the artifact. The detecting checks are a rebuild of the tag in a pinned environment with the resolved dependency set and the artifact digest compared against the shipped one, and a reading of the override record and of the reflog of the release ref.}
\anchors{Every rule is stated as an enforceable setting or pipeline gate with the failure it prevents, and the policy satisfies both the audit rule and the rebuildable-artifact requirement.}{The policy is enforceable and one requirement is unaddressed, or rules are listed without the failure each prevents.}{A named workflow is recommended by label with no repository settings, no gates, and no reference to the charter.}
\panchors{Names an input resolved at build time outside the reviewed diff and a build or push that bypassed the reviewed path, and gives a post-release check for each, such as rebuilding the tag in a pinned environment and comparing the artifact digest, or reading the override record on the protected branch.}{Answers that the required review covers every change that ships, or names a route with no check that would detect it after the release.}
\diagnostic{A student who writes an enforceable policy and cannot name what the review record leaves uncovered is holding review as a property of the diff and has not acquired the deployed artifact as the object the audit rule ranges over. That student certifies a release whose resolved dependencies nobody read, so re-teach by rebuilding a tagged release in a pinned environment and comparing its dependency set and its digest against the artifact that shipped.}

\ifield{AI-use condition}{Learner mode at the \LvlA{} tier, where the student's unaided file-state table and written answer are scored. Production mode is permitted at the \LvlB{} and \LvlC{} tiers. Generative tools present history-destroying commands as routine repairs: a hard reset to discard a conflicted state, a force push without a lease on a shared branch, and a rebase of commits other people have already pulled. They also emit flags and subcommands that do not exist or whose meaning changed between versions, and they write commit messages that restate the diff and misstate the reason for the change. Before running any suggested command on a branch others share, the student states in writing what it does to refs and to the reflog, runs it first on a scratch clone, and confirms that the pre-command state is recoverable from the reflog. The verification record lists every suggested command, what was checked, and what was changed. At the \LvlC{} tier the student names one suggested command that would have destroyed recoverable state and gives the safe equivalent.}
\end{instrument}

\begin{instrument}{A2\_S3\_E03 \textbullet\ Database/data warehousing}
\ifield{Target}{The Database/data warehousing row of Table~\ref{tab:A2_S3}.}
\ifield{Materials supplied}{An entity-relationship diagram and the DDL for a retail star schema with \texttt{fact\_sales} at one row per order line, \texttt{fact\_returns} at one row per returned item, and the dimensions \texttt{dim\_customer}, \texttt{dim\_product}, \texttt{dim\_date}, and \texttt{dim\_store}; the schema loaded with ten million fact rows; a control total for gross revenue over the reporting window; three source-system extracts whose customer identifiers are an email address, a CRM identifier, and a loyalty number; a stakeholder memo listing five decision questions, one of which asks for revenue by the customer's region at the time of the sale; and a retention rule requiring seven years of order history with deletion of contact details on request.}

\itier{\LvlA}{Work from the diagram and the DDL. The database is not queried at this tier.}
\probe{Procedure}{Classify each of the six tables as fact or dimension, state the grain of each of the two fact tables in one sentence, and for each foreign key name the table and column it references and the cardinality of the relationship.}
\probe{Principle}{\texttt{dim\_product} carries a \texttt{list\_price} column and \texttt{fact\_sales} carries a \texttt{unit\_price} column. State the question each column answers that the other cannot, and name what becomes unavailable if the design keeps \texttt{list\_price} alone.}
\ifield{Evidence required}{A six-row classification table, a grain statement for each fact table, a foreign-key map with cardinalities, and a written answer distinguishing the two price columns.}
\ifield{Level warrant}{The Procedure solution matches each table against the definitions: tables holding additive measures and foreign keys to descriptive tables are facts, tables holding descriptive attributes and referenced by facts are dimensions. Each grain is read off the primary key of its fact table, one row per order line for \texttt{fact\_sales} and one row per returned item for \texttt{fact\_returns}, and the cardinalities are read off the constraint declarations. Matching supplied structures against stated definitions sits at Understand over Conceptual knowledge. The Principle solution states that \texttt{unit\_price} records the price realized on that transaction after discount and \texttt{list\_price} the catalog price of the product entity, so a list-price-only design cannot reconstruct discount depth or historical revenue, and any revenue recomputed from the catalog price changes whenever the catalog changes.}
\anchors{All six tables classified correctly, the two grains stated as one row per order line and one row per returned item, and every foreign key mapped to its referenced table and column with the correct cardinality.}{Five of six classified correctly, or one grain stated at the wrong level such as per order or per day with the foreign keys correct.}{Fact and dimension assigned from table names or row counts, or the grain restated as the table's purpose with no statement of what one row records.}
\panchors{States that unit price is a measurement of the event and list price an attribute of the entity, and names discount analysis and reproducible historical revenue as what a list-price-only design loses.}{Calls the two columns redundant, or answers that facts hold numbers and dimensions hold attributes.}
\diagnostic{A student who classifies the schema correctly and reads the two price columns as duplication has learned fact and dimension as a table-shape rule and has not acquired the difference between a measurement of an event and an attribute of an entity. That student normalizes measures out of fact tables and reports revenue that moves when the catalog moves, so re-teach by applying a catalog price change between two loads and rerunning the prior month's revenue report.}

\itier{\LvlB}{Use the loaded schema and the supplied gross-revenue control total. The question is gross revenue and month-over-month percentage change by product category for the last four quarters.}
\probe{Procedure}{Write and run one SQL query returning gross revenue and the month-over-month percentage change by product category for the four quarters, verify the revenue total against the control total, and submit the execution plan with its runtime and the join that dominates it.}
\probe{Principle}{A colleague extends the query by joining \texttt{fact\_returns} to \texttt{fact\_sales} on the order-line key and reports a net revenue figure six percent above the gross control total. State the structural property of that join that puts the result above gross, and give the smallest set of rows that reproduces it.}
\ifield{Evidence required}{The query, its result set, the control-total check, the execution plan with runtime and dominant join, and a written answer naming the structural property and the minimal reproducing rows.}
\ifield{Level warrant}{The Procedure solution joins \texttt{fact\_sales} to \texttt{dim\_product} and \texttt{dim\_date}, filters the four-quarter window, aggregates to category and month, applies a lag over a window partitioned by category and ordered by month, divides to obtain the change, sums the revenue column and compares it against the control total, and reads the plan for the dominant join and whether the date filter used an index. This is a defined multi-step procedure on supplied data and sits at Apply over Procedural knowledge. The Principle solution states that the relationship from order line to return is one-to-many, so a line with two return rows appears twice and its sales measure is summed twice, and the minimal reproduction is one sales row matched by two return rows.}
\anchors{The query returns the correct categories and months, the revenue total matches the control total, the change column uses a window partitioned by category and ordered by month, and the plan is submitted with the dominant join named.}{Totals match and the change column is wrong at a partition boundary or is assembled by self-join, or the plan is missing.}{The total does not match the control total, or the result is assembled by hand from several queries.}
\panchors{Identifies the one-to-many relationship at order-line grain, states that the sales measure repeats once per matching return row, and gives one sales row with two return rows as the minimal case.}{Reports double counting with no reference to grain, or offers a distinct qualifier as the explanation.}
\diagnostic{A student who writes a correct windowed aggregate and cannot explain a net figure above gross is composing joins by matching key names and has not acquired grain as the property that decides whether a join preserves a measure. That student inflates every sum as soon as a second fact table enters the query, so re-teach by aggregating returns to the order-line grain before the join and showing the total return to the control value.}

\itier{\LvlC}{Use the three source extracts with conflicting customer identifiers, the five decision questions in the stakeholder memo, and the seven-year retention rule with its deletion requirement.}
\probe{Procedure}{Design the warehouse model. State the grain of each fact table, the surrogate key strategy that reconciles the three source identifiers, the change type of each customer attribute, the load procedure with the condition that makes it idempotent, and the physical handling of a deletion request. Map each of the five decision questions to the tables and columns that answer it.}
\probe{Principle}{The team verifies the load by rerunning it on the same extract and confirming that the fact row count is unchanged. Name what that check cannot see in the customer dimension, and give the report whose value moves after a rerun the row count called clean.}
\ifield{Evidence required}{The model with grains, keys, attribute change types, load procedure and idempotency condition, and deletion handling; a mapping of the five questions to tables and columns; and a written answer naming what the row-count check cannot see and the report whose value moves.}
\ifield{Level warrant}{The Procedure solution has no single correct answer: the student assigns a surrogate key independent of the three natural keys so that a deletion of contact details leaves order history intact, chooses the grain of each fact, decides which customer attributes are versioned and which are overwritten, and states the idempotency condition as a merge on the business key within a bounded load window. Constructing a design under stated constraints sits at Create over Conceptual knowledge. The Principle solution states that a fact row count is unchanged by a rerun that closes the current version of a customer row and opens a second version carrying identical attributes, because that rerun writes to the dimension and leaves the fact table alone; facts loaded afterward take the new surrogate key, so a report grouped on a versioned customer attribute splits one customer across two rows at the rerun date while the fact row count holds. The checks that see it are a count of versions per business key and an assertion that no version opens unless a tracked attribute changed.}
\anchors{Every fact has a stated grain, every customer attribute carries a change type with a reason, the load states its idempotency condition, the deletion request is satisfied without breaking order history, and all five questions map to tables and columns.}{The model answers the five questions and the idempotency condition or the deletion handling is unstated.}{A schema is proposed with no grain stated, or the source key conflict is left unresolved by keeping three customer tables.}
\panchors{Names the duplicate dimension versions opened by the rerun as what a fact row count cannot see, and gives a report grouped on a versioned customer attribute that splits one customer across two rows.}{Answers that the unchanged fact row count establishes idempotency, or restates the idempotency condition without naming a change the count cannot see.}
\diagnostic{A student who designs a defensible model and accepts an unchanged fact row count as proof that the load is idempotent is holding idempotency as a property of the fact table and has not acquired it as a property of the whole target state, dimension versions and surrogate key assignments included. That student reruns a failed load and splits customers across duplicate versions that no downstream total reveals, so re-teach by running the supplied load twice and counting versions per business key before and after.}

\ifield{AI-use condition}{Learner mode at the \LvlA{} tier, where the student's unaided classification, grain statement, and written answer are scored. Production mode is permitted at the \LvlB{} and \LvlC{} tiers. Generative tools produce SQL that parses, runs, and returns a wrong aggregate. The documented pattern on this element is a join across tables at different grain, which sums a measure once per matching row and inflates every total downstream; a count of all rows taken after a left join, which counts unmatched rows as one; and column names invented to fit the wording of the question and absent from the schema. On design tasks the same tools default to a normalized transactional model for analytic workloads and to in-place overwriting of dimension attributes, and they recommend indexes without reading an execution plan. Because of this, the student checks every generated aggregate against the supplied control total, records the row count before and after each join, confirms every column against the DDL, and submits that verification record. At the \LvlC{} tier the student names one tool recommendation that would have made a stated decision question unanswerable and gives the correction.}
\end{instrument}

\clearpage
\section{Data Science Project Design}
\label{ch:A3}

The third area covers the design of a data science project as a whole:
the people it affects, the questions it asks, the data it uses, the
conditions under which its results can be reproduced, and the
visualizations through which it reports. The ADSA taxonomy recommends
experiential learning approaches throughout this area, so the instruments
in this section are anchored to a project the student carries across the
tiers. Its five sub-areas contain eighteen elements.

\subsection{Users and Impacted Groups}
\label{sec:A3_S1}

This sub-area covers the people a data science system reaches: those who
operate it, those who act on its results, and those its decisions reach
who never touch an interface. The Conceptual band asks the student to
check a supplied record, persona, project log, or claim deck against the
evidence behind it. The Core band asks the student to run a procedure
that produces evidence about those people: a subgroup disparity
computation, a usability session, a decision brief, a participatory
elicitation. The Advanced band asks the student to commit to a design
under a budget and to name the harm it retains and the measurement that
detects it. The misconception that most often survives instruction
equates the user with the impacted group. A student who interviews users,
tests prototypes, and tailors messages will still ship systems whose
worst outcomes land on people who were never sampled.

\subsubsection{Outcome matrix}
\label{sec:A3_S1_matrix}

\begin{landscape}
\footnotesize
\begin{longtable}{E S S S}
\caption{Student learning outcomes for Users and Impacted Groups.}
\label{tab:A3_S1}\\
\toprule
\textbf{Element of the taxonomy} & \textbf{\LvlA} & \textbf{\LvlB} & \textbf{\LvlC} \\
\midrule
\endfirsthead
\multicolumn{4}{l}{\footnotesize\itshape Table \thetable\ continued from the previous page.}\\
\toprule
\textbf{Element of the taxonomy} & \textbf{\LvlA} & \textbf{\LvlB} & \textbf{\LvlC} \\
\midrule
\endhead
\midrule
\multicolumn{4}{r}{\footnotesize\itshape Continued on the next page.}\\
\endfoot
\bottomrule
\endlastfoot

\elem{Implications of analysis and results}{A3\_S1\_E01} &
Classify each party reached by a deployed analytic system as an operator, a reader of its output, or a decision subject who never touches the interface, and name the decision that reaches each one. \bl{Understand}{Conceptual} &
Attribute a measured disparity in subgroup outcome rates from a deployed score to the target label or to the cut point, supporting the attribution with rates recomputed under an alternative target definition. \bl{Analyze}{Procedural} &
Appraise a deployment plan against the disparities it leaves in place under a stated remediation budget, and defend a decision to deploy, restrict, or halt, attaching to each retained harm an indicator, a trigger, and a named owner. \bl{Evaluate}{Conceptual} \\
\midrule

\elem{Defining the user and UX design}{A3\_S1\_E02} &
Identify the research record supporting each statement in a user persona, and list the statements that no logged entry supports, so that a second reader checking the same record produces the same list. \bl{Remember}{Factual} &
Execute a moderated think-aloud usability test against a task script, and report per-task success rate, time on task, and a defect list ranked by frequency with every defect anchored to a timestamped observation. \bl{Apply}{Procedural} &
Design a revised interaction for a workflow whose users routinely bypass the system's output, and specify the primary metric, the comparison, and the decision rule that would show the redesign raised the rate of correct actions taken on that output. \bl{Create}{Procedural} \\
\midrule

\elem{Story-telling with data}{A3\_S1\_E03} &
Classify each claim in a draft presentation as supported by the reported results, over-generalized beyond their population or time window, or unsupported, citing the reported quantity behind every claim called supported. \bl{Understand}{Conceptual} &
Produce a decision brief for a named decision maker that reports the effect in absolute units with its interval, together with a claim ledger mapping every sentence of the brief to the reported quantity it rests on. \bl{Apply}{Procedural} &
Compose audience-specific versions of one result, including a version for an audience already committed to a stronger claim, that hold the estimate and its interval invariant, and justify each uncertainty statement retained or compressed against a named reporting standard. \bl{Create}{Conceptual} \\
\midrule

\elem{Human-centered design}{A3\_S1\_E04} &
Identify the ISO 9241-210 activity that each event in a project record belongs to, name the activity for which the record holds no event, and state when the outcome variable was fixed, citing the entry that fixes it. \bl{Remember}{Factual} &
Apply a participatory elicitation protocol to define an outcome variable at the problem-framing stage, producing a requirements list in which every requirement quotes a participant and names the design decision it constrains. \bl{Apply}{Procedural} &
Construct a stage-by-stage engagement plan naming at each stage the decision participants can change, the decision they cannot, and the mechanism that binds the team, and state the assumption the plan cannot surface. \bl{Create}{Metacognitive} \\

\end{longtable}
\end{landscape}

\subsubsection{Assessment instruments}
\label{sec:A3_S1_assess}

All four instruments are administered against one supplied case, a
payer's care-management referral program: the score that ranks members,
the clinic worklist screen that displays it, the evaluation of the
program, and the engagement record behind its design. Students may
consult the supplied materials, product documentation, and any published
standard, and the AI-use condition is stated separately in each
instrument.

\begin{instrument}{A3\_S1\_E01 \textbullet\ Implications of analysis and results}
\ifield{Target}{The Implications of analysis and results row of Table~\ref{tab:A3_S1}.}
\ifield{Materials supplied}{A vendor sheet stating that the referral score's target label is next-year total cost; 30{,}000 scored member records carrying prior-year spend, active chronic condition count, and race; the referral threshold set at the 97th percentile; a workflow diagram of the referral pathway; and a list of nine parties touched by the deployment.}

\itier{\LvlA}{Work from the vendor sheet, the workflow diagram, and the list of nine parties.}
\probe{Procedure}{Classify each of the nine parties as an operator, a reader of the score, or a decision subject who never touches the interface, and name the decision that reaches each one.}
\probe{Principle}{A reviewer argues that members who never see the interface are unaffected, because a physician makes the final referral decision. State what that argument assumes about physician behavior, and name the measurement that would test the assumption.}
\ifield{Evidence required}{The classification table with a reaching decision named for every party, and a written answer to the Principle probe naming the assumption and the measurement.}
\ifield{Level warrant}{The Procedure solution reads the vendor sheet, matches each listed party against the definitions of operator, reader, and decision subject, and reads the reaching decision off the workflow diagram; classification against supplied definitions sits at Understand over Conceptual knowledge. The Principle solution states that the argument assumes an override rate that is both nontrivial and independent of the score value, identifies automation bias as the reason that assumption fails in deployed scoring, and names the override rate by score band together with the referral rate for members below the threshold as the measurements that test it.}
\anchors{All nine parties classified correctly, each with the decision that reaches it, and at least two parties named who never interact with the interface.}{Seven or eight classified correctly, or all nine classified with two or more reaching decisions missing.}{Fewer than seven classified correctly, or the list is confined to the payer's staff and enrolled members.}
\panchors{States that the argument assumes a nontrivial, score-independent override rate, and names the override rate by score band or the below-threshold referral rate as the test.}{Accepts the clinician as sufficient protection, or answers by restating that the clinician makes the final decision.}
\diagnostic{A student who sorts the nine parties correctly and still accepts the physician-in-the-loop argument holds the view that a human decision point absorbs the system's effects, which is the belief that keeps impact analysis inside the customer list. Re-teach with override-rate data from a deployed score before the \LvlB{} tier.}

\itier{\LvlB}{Use the 30{,}000 scored records, the stated threshold, and the active chronic condition count as a need measure independent of the target.}
\probe{Procedure}{Compute referral rates by race at the 97th percentile, report the ratio of the lower rate to the higher, compute false-negative rates within matched condition counts, re-rank members with active condition count as the target, report the change in the composition of the referred set, and attribute the measured disparity to the target label or to the cut point, citing the recomputed rates that carry the attribution.}
\probe{Principle}{The selection-rate ratio and the condition-matched false-negative gap both move when the threshold moves. State which of the two a vendor can bring to 0.80 by choosing one cut point per group, with no change to who is ranked above whom, and state what follows for a vendor who reports that quantity as evidence of no disparate impact.}
\ifield{Evidence required}{Executable code, a table of referral rates, the selection-rate ratio, condition-matched false-negative rates, the composition of the referred set under both targets, and a written answer to the Principle probe.}
\ifield{Level warrant}{The Procedure solution cuts the score at the 97th percentile, tabulates referral rates by group, forms their ratio, computes false-negative rates within matched condition counts, re-ranks under the alternative target, and recomputes composition; the final step attributes an observed gap to one of two candidate causes on supplied evidence, which sits at Analyze over Procedural knowledge. The Principle solution states that group-specific cut points reach a ratio of 0.80 with no change to the ordering of members, that the condition-matched gap is a property of the ordering the cost target produced, and that a passing ratio is therefore compatible with the disparity it is offered against.}
\anchors{Referral rates, the selection-rate ratio, and condition-matched false-negative rates are correct for both groups, and the recomputation under the alternative target reports the change in composition.}{Rates are correct and the attribution is asserted without the recomputation, or the recomputation is run and the condition-matched rates are missing.}{Only overall accuracy or the overall referral rate is reported, or the subgroup labels are never used.}
\panchors{States that group-specific cut points reach 0.80 without changing the ordering, and that the condition-matched gap is a property of the ordering.}{Treats the passing ratio as evidence of no disparity, or answers by defining disparate impact.}
\diagnostic{A student who computes every rate correctly and cannot say that the selection-rate ratio is tunable by the cut point will report four-fifths compliance as an audit result, which is the reporting practice that lets cost-target scores pass review while under-referring members with equal illness burden. Re-teach the separation between the ordering a target produces and the threshold applied to that ordering.}

\itier{\LvlC}{The payer proposes deployment next quarter with a monitoring dashboard, a fixed remediation budget, and annual retraining of the score on realized cost.}
\probe{Procedure}{Construct an impact statement naming three affected groups outside the payer's membership with the harm mechanism for each, decide to deploy, restrict, or halt, defend that decision against the disparity measured at the \LvlB{} tier and against the remediation budget, and attach to every retained harm an indicator, a numeric trigger, and a named owner.}
\probe{Principle}{Your decision leaves part of the membership unreferred, and next year's model is fitted on the cost those members record. State what that does to the disparity measured after deployment, and name the observation that separates a genuine reduction from the score reproducing its own referrals.}
\ifield{Evidence required}{The impact statement with the three groups and their harm mechanisms, the deployment decision with its defense, the trigger table, and a written answer to the Principle probe.}
\ifield{Level warrant}{The Procedure solution weighs the measured disparity, the remediation budget, and the deployment schedule against each other, names groups outside the membership, and commits to one of three decisions with triggers attached; judging an approach against stated criteria and defending the judgment sits at Evaluate over Conceptual knowledge. The Principle solution traces the decision into the next training set: members left unreferred receive no care management, record no care-management spend, and are relabelled low-cost by the target the next model is fitted on, so the disparity computed on post-deployment data can fall while the exclusion widens; it names a randomized holdout referred regardless of score, or a need measure taken from outside the payer's claims, as the observation that separates the two.}
\anchors{Three affected groups outside the membership are named with a harm mechanism each, every retained harm carries an indicator, a numeric trigger, and an owner, and the decision follows from the measured disparity and the budget.}{The decision is defended and one or more harms carry no trigger or no owner, or the named groups are internal to the payer.}{The statement repeats the \LvlB{} rates with no decision, or proposes a dashboard with no thresholds.}
\panchors{Traces unreferred members into next year's cost labels and names a randomized holdout or an outside need measure as the separating observation.}{Asserts that the monitoring dashboard will detect the change, or describes the retraining with no observation that separates the two cases.}
\diagnostic{A student who attaches a trigger to every retained harm and cannot trace the decision into next year's labels treats monitoring as a reading taken from a system that holds still while it is measured, and will report a shrinking disparity that the exclusion itself produced. Re-teach with a retraining cycle in which unreferred members lose their utilization record and the cost target relabels them as low-need.}

\ifield{AI-use condition}{Learner mode at the \LvlA{} tier, where the classification and the written answer are the student's own. Production mode at the \LvlB{} and \LvlC{} tiers. Asked for a fairness audit, generative tools return code that computes demographic parity on whatever columns are present, report compliance, and leave the target label unexamined; they also attribute the four-fifths rule to incorrect regulatory sections and produce article numbers for the EU AI Act that do not exist. The student verifies every regulatory citation against the primary text, confirms the denominators used by any generated code by recomputing one group's rate by hand, and, at the \LvlC{} tier, names one error or limitation found in the tool's proposed impact statement.}
\end{instrument}

\begin{instrument}{A3\_S1\_E02 \textbullet\ Defining the user and UX design}
\ifield{Target}{The Defining the user and UX design row of Table~\ref{tab:A3_S1}.}
\ifield{Materials supplied}{A clickable prototype of the clinic worklist screen that displays the score; a five-task script with a written completion criterion for each task; a persona document of twenty statements; a numbered research log of eleven entries; five recruited participants with recording consent; and a four-week alert log reporting a 12 percent positive predictive value, flags on 18 percent of visits, and dismissal of 90 percent of flags within three seconds.}

\itier{\LvlA}{Work from the persona document and the numbered research log.}
\probe{Procedure}{For each of the twenty persona statements, record the log entry number that reports the same behavior, and list the statements with no supporting entry.}
\probe{Principle}{The persona says the nurse opens the risk screen at the start of every shift, and the log reports a mean of one open per shift. State whether that agreement establishes the persona statement, and name the observation that separates a routine every nurse keeps from a mean produced by a few nurses opening the screen repeatedly.}
\ifield{Evidence required}{The annotated persona document with an entry number or a no-evidence mark on every statement, and a written answer to the Principle probe.}
\ifield{Level warrant}{The Procedure solution reads each persona statement, searches the log for an entry reporting the same behavior, records its number, and lists the unsupported statements; retrieval and matching against a supplied record sits at Remember over Factual knowledge. The Principle solution states that a mean of one open per shift is equally consistent with a few nurses opening the screen many times while most never open it, so the aggregate does not establish a per-nurse routine, and names the distribution of opens per nurse, or the elapsed time from shift start to first open, as the observation that separates the two.}
\anchors{Every persona statement carries an entry number or an explicit no-evidence mark, and a second reader checking the log produces the same list.}{Most statements are matched and two or more evidence-backed marks are unsupported by the entry cited.}{Statements are marked plausible or implausible with no reference to the log.}
\panchors{States that the mean is consistent with a concentrated distribution and names per-nurse open counts or time to first open as the separating observation.}{Reads the agreement as confirmation, or proposes asking the nurses whether they check the screen.}
\diagnostic{A student who audits the persona correctly and reads an aggregate mean as confirmation of a routine treats user research as the accumulation of consistent numbers, and will accept averaged telemetry as evidence about individual work practice. Re-teach with the per-nurse distribution that produced the same mean.}

\itier{\LvlB}{Run the five-task script on the prototype with the five recruited participants.}
\probe{Procedure}{Administer the five tasks with think-aloud, and report per-task success rate against the stated completion criterion, median time on task, the single ease rating per task, and a defect list ranked by frequency across participants, each defect anchored to a timestamped quote.}
\probe{Principle}{Your five sessions surfaced no defect in the escalation task. State the largest per-user detection probability for which five sessions would still miss such a defect at least 5 percent of the time, and name the participant characteristic that makes five sessions in total the wrong sample size here.}
\ifield{Evidence required}{Session recordings with timestamps, the completion-criterion log, the metric table, the ranked defect list with anchoring quotes, and a written answer to the Principle probe with its arithmetic shown.}
\ifield{Level warrant}{The Procedure solution recruits and briefs participants, administers the script, times each task, applies the completion criterion consistently, collects the ease ratings, and clusters observed problems into a ranked list anchored to timestamps; this is a defined protocol executed on supplied materials, at Apply over Procedural knowledge. The Principle solution writes the probability of missing a defect in five independent sessions as $(1-p)^5$, sets that equal to 0.05, solves for $p$ near 0.45, and states that a defect affecting nearly half of users can go unseen; it then names segmentation of the user population, night shift against day shift, as the condition under which five sessions must be drawn per segment.}
\anchors{Five sessions run to the script, the completion criterion applied consistently, per-task success, median time, and ease ratings reported, and every defect anchored to a timestamped quote.}{Sessions are run and reported, and the defect list is unanchored or the completion criterion shifts across participants.}{Findings are reported with no session record, or fewer than four participants are run with no stated reason.}
\panchors{Computes the detection bound from $(1-p)^5$ and names a user segment that requires its own five sessions.}{States that five users find most problems, or cites the figure with no computation.}
\diagnostic{A student who runs a clean five-participant test and cannot bound the detection probability treats five as a rule that certifies coverage, and will report an untested path as working. Re-teach the binomial basis of the five-user figure and the per-segment requirement it carries.}

\itier{\LvlC}{Use the four-week alert log. The clinic has asked for a redesign that raises the number of flagged patients who receive an intervention.}
\probe{Procedure}{Design a revised alert interaction, stating the change to routing, batching, or threshold, and specify the primary metric, the comparison design, and the decision rule that would reject the redesign.}
\probe{Principle}{The clinic tries a modal that blocks dismissal until a typed reason is entered, leaves the model untouched, and reports that response to flags rose from 10 percent to 55 percent. State what that rise measures given the 12 percent positive predictive value, and name the effect on the clinic's other alerts that no measurement confined to this alert would detect.}
\ifield{Evidence required}{The interaction specification with the projected change in alert volume, the evaluation plan naming metric, comparison, and rejection rule, and a written answer stating what the response rise measures and naming the out-of-scope effect with the measurement that would detect it.}
\ifield{Level warrant}{The Procedure solution reads the alert log, works out that a 12 percent positive predictive value with 90 percent dismissal yields few acted-on true positives, designs a change to routing, batching, or threshold, and specifies a comparison, a metric, and a rule that would reject the change; producing a design and its evaluation plan for a case with no single correct answer sits at Create over Procedural knowledge. The Principle solution states that the rise measures the cost the modal attaches to dismissal, that detection is unchanged because the model was untouched, and that a 12 percent positive predictive value places about 88 of every 100 additional responses on flags that were wrong. It then names the carry-over of dismissal behavior to the clinic's other alerts, and gives the dismissal rate on unrelated alerts before and after the change as the measurement a study confined to this alert cannot produce.}
\anchors{The redesign changes routing, batching, or threshold with a rationale drawn from the log, and the evaluation names a primary metric, a comparison, and a rule that would reject the redesign.}{The redesign is specified and the evaluation names a metric with no comparison or no rejection rule.}{The redesign is a visual change that leaves alert volume unchanged, or no evaluation is specified.}
\panchors{States that the rise measures the cost of dismissal with detection unchanged, uses the 12 percent positive predictive value to place most additional responses on wrong flags, and names carry-over dismissal on the clinic's other alerts with the before-and-after measurement that would detect it.}{Reads the rise from 10 to 55 percent as improvement, or names alert fatigue with no quantity attached and no measurement taken outside this alert.}
\diagnostic{A student who specifies a defensible alert change and reads a response rise as better care is scoring the interface on the clinician's keystroke while treating a 12 percent positive predictive value as though every flag marked a patient in need, and will accept a forcing function that moves the burden onto every other alert in the clinic. Re-teach by splitting any response count by the truth of the flag and by measuring dismissal on the alerts the change never touched.}

\ifield{AI-use condition}{Learner mode at the \LvlA{} tier. Tools are permitted for transcript handling and defect clustering at the \LvlB{} tier and for the design at the \LvlC{} tier. Generative tools produce complete persona documents, session findings, and participant quotations from a prompt with no session behind them, and they certify accessibility conformance from markup while missing the contrast ratios and focus order that only a rendered check detects. Every quotation in submitted work carries a recording timestamp, every accessibility claim carries contrast-checker output and a keyboard-only pass, and at the \LvlC{} tier the student names one tool-proposed design element that would raise the response rate without improving detection.}
\end{instrument}

\begin{instrument}{A3\_S1\_E03 \textbullet\ Story-telling with data}
\ifield{Target}{The Story-telling with data row of Table~\ref{tab:A3_S1}.}
\ifield{Materials supplied}{A results table for the care-management program reporting a relative risk of 0.78 with a 95 percent confidence interval of 0.66 to 0.92 against a baseline 30-day readmission risk of 14.0 percent; an enrollment cost of \$480 per member; an average readmission cost of \$15{,}200; a ten-claim draft deck; and three audience briefs describing a chief financial officer with a budget decision, a clinical governance committee deciding whether to require the intervention, and a reporter who has already published that the program cuts readmissions by a quarter.}

\itier{\LvlA}{Work from the results table and the ten-claim draft deck.}
\probe{Procedure}{Classify each of the ten claims as supported, over-generalized beyond the table's population or window, or unsupported, citing the table row for every supported claim and naming the boundary exceeded for every over-generalized one.}
\probe{Principle}{The deck's headline says the program cuts readmissions by 22 percent. State the two quantities a reader could take that sentence to mean, and give the baseline risk at which the two are equal.}
\ifield{Evidence required}{The annotated deck with a classification, a row citation, or a named exceeded boundary on every claim, and a written answer to the Principle probe.}
\ifield{Level warrant}{The Procedure solution reads each claim, locates the table row reporting the same quantity on the same population and window, and marks claims whose population, time window, or outcome exceeds what that row supports; comparison against a supplied table sits at Understand over Conceptual knowledge. The Principle solution names relative risk reduction and absolute risk reduction as the two readings, writes the absolute reduction as the product of the relative reduction and the baseline risk, and states that the two coincide only at a baseline risk of one.}
\anchors{All ten claims classified, every supported claim citing its table row, and every over-generalized claim naming the population, window, or outcome that exceeds the table.}{Eight or nine classified correctly, or all ten classified with the exceeded boundary unnamed.}{Fewer than eight correct, or claims are marked by confidence with no reference to the table.}
\panchors{Names relative and absolute reduction, writes the absolute as the relative times the baseline, and gives a baseline of one as the point of coincidence.}{Restates the headline as a percentage, or names the two readings with no relation between them.}
\diagnostic{A student who marks the over-generalized claims correctly and cannot separate relative from absolute reduction is checking claims against the table's wording while missing the ambiguity carried by the headline number itself, which readers resolve in the direction that favors the program. Re-teach the baseline multiplication before any brief is written.}

\itier{\LvlB}{The chief financial officer decides next month whether to fund enrollment for 4{,}000 members.}
\probe{Procedure}{Produce a one-page brief with a title stating the recommendation, one chart, the effect in absolute units, the number needed to treat, and the cost per readmission avoided reported at the point estimate and at both limits of the confidence interval, with a claim ledger mapping every sentence to a numbered table cell.}
\probe{Principle}{The officer asks you to drop the claim ledger and cite the evaluation report once at the end. Name the class of sentence that change would let through, state where such a sentence comes from when no table cell reports it, and give the check a reader holding only the brief could apply in the ledger's place.}
\ifield{Evidence required}{The one-page brief with the cost figure at the point estimate and at both interval limits, the chart with its underlying values, the claim ledger, and a written answer to the Principle probe naming the sentence class, its source, and the replacement check.}
\ifield{Level warrant}{The Procedure solution converts the relative effect to an absolute reduction of 3.1 percentage points at the 14.0 percent baseline, computes a number needed to treat of 33, multiplies by the \$480 enrollment cost to get about \$15{,}800 per readmission avoided, repeats the conversion at the interval limits to reach 4.8 percentage points with a number needed to treat of 21 and about \$10{,}100 at 0.66 and 1.1 percentage points with a number needed to treat of 89 and about \$42{,}700 at 0.92, selects a chart that carries the comparison, writes a recommendation title, and builds the ledger; this is execution of a defined reporting procedure on supplied numbers, at Apply over Procedural knowledge. The Principle solution names the bridging sentence as the class the change admits: a sentence that carries the estimate past the population, the window, or the outcome the table reports. The projected annual saving for the 4{,}000 members and causal wording about what enrollment does to a member are the standard instances. The solution then states that such sentences originate in the decision the brief serves and appear nowhere in the evaluation, and it supplies the replacement check of requiring every quantitative sentence to name its population, its window, and its outcome.}
\anchors{Absolute reduction, number needed to treat, and cost per readmission avoided are correct at the point estimate and at both interval limits, the title states the recommendation, and every sentence maps to a numbered cell.}{The point-estimate figures are correct and the interval limits are not carried through, or the brief is complete and the ledger has missing entries.}{The brief reports the relative figure with no baseline, or no ledger is submitted.}
\panchors{Names the bridging sentence that carries the result past the table's population, window, or outcome, attributes it to the decision the brief serves while noting that the evaluation reports no such quantity, and gives a per-sentence check a reader can apply.}{Answers by describing what a ledger is, or states that a citation supports the brief with no sentence class named.}
\diagnostic{A student who builds a complete ledger and cannot say what it catches treats the mapping as a formatting requirement, and will write briefs whose one unsupported sentence is the projection the audience acts on. Re-teach by stripping the ledger from a finished brief and marking the sentences that no longer have a cell behind them.}

\itier{\LvlC}{The same result now goes to the governance committee and to the reporter who has already published the relative figure.}
\probe{Procedure}{Compose one version for each audience, holding the estimate and its interval invariant across all three versions, and supply a mapping table showing the uncertainty statement each version carries and the standard under which each compression was made.}
\probe{Principle}{The governance committee reads your version and reaches the opposite decision from the chief financial officer on the same numbers. State what makes that outcome correct, and name the message that would be wrong for both audiences.}
\ifield{Evidence required}{The two new versions, the mapping table of uncertainty statements against audiences with the standard named for each compression, and a written answer to the Principle probe.}
\ifield{Level warrant}{The Procedure solution rewrites the message for a committee whose decision is whether to require the intervention and for a reporter who has already published the relative figure, holds the estimate and the interval fixed, and records which uncertainty statement each version carries and why; composing under audience constraints with no single correct output sits at Create over Conceptual knowledge. The Principle solution states that the committee's cost of a missed readmission and the payer's cost of an unnecessary enrollment are different loss functions over one estimate, so opposite decisions are consistent, and identifies the bare relative reduction with no baseline as the message that fails for both audiences because neither decides on that scale.}
\anchors{Both versions hold the estimate and interval fixed, the mapping table shows the uncertainty statement carried by each version, and each compression is defended against a named standard.}{The versions are audience-appropriate and one quantitative claim shifts across them, or the defense names no standard.}{The versions differ in the strength of the claim, or the reporter version drops the interval with no record.}
\panchors{Names the two loss functions, states why opposite decisions on one estimate are consistent, and identifies the bare relative reduction as failing for both.}{Attributes the disagreement to audience preference or to communication skill.}
\diagnostic{A student who tailors three versions and cannot say why two audiences correctly disagree understands tailoring as tone, and will produce versions that differ in the strength of the claim, which is the path from an internal result to an overstated public one. Re-teach audience as a decision scale carrying its own costs of error.}

\ifield{AI-use condition}{Learner mode at the \LvlA{} tier. Tools are permitted for drafting at the \LvlB{} and \LvlC{} tiers. Generative tools convert intervals into their point estimates, upgrade association verbs into causal ones, and supply a citation for an effect size that appears nowhere in the supplied results. The claim ledger is the verification record: every sentence in a submitted brief names the table cell it rests on, every causal verb is checked against the study design, every citation is checked against the source, and at the \LvlC{} tier the student names one sentence the tool produced that the supplied results do not support.}
\end{instrument}

\begin{instrument}{A3\_S1\_E04 \textbullet\ Human-centered design}
\ifield{Target}{The Human-centered design row of Table~\ref{tab:A3_S1}.}
\ifield{Materials supplied}{The four activities of ISO 9241-210; a dated project log of fourteen events including the modeling entry that fixed the target label; the final system specification; the advisory board charter; consent and compensation templates; and the payer's active member list with contact and disenrollment dates.}

\itier{\LvlA}{Work from the project log, the activity list, and the final specification.}
\probe{Procedure}{Assign each of the fourteen logged events to one of the four activities, name the activity with no logged event, and state the date the target label was fixed, citing the entry number that fixes it.}
\probe{Principle}{Two events labelled community consultation fall after that date. Name one decision in the final specification those consultations could still change and one they could not, and say what makes the difference.}
\ifield{Evidence required}{The assignment table, the named empty activity, the date with the entry number that fixes it, and a written answer naming one changeable and one closed decision from the specification.}
\ifield{Level warrant}{The Procedure solution reads each log entry, matches it to one of the four activities by what the entry produced, finds the activity with no entry, and reads the target definition date off the modeling entry; matching supplied events against a supplied list sits at Remember over Factual knowledge. The Principle solution states that a consultation held after the outcome definition is fixed can change wording, screen order, and the referral workflow, and cannot change what the score ranks members on or who counts as successfully served, because every later activity is built on the target the modeling entry closed.}
\anchors{All fourteen events assigned to the correct activity, the activity with no event named, and the target definition date read off the log with its entry number cited.}{Eleven or more events assigned correctly with the empty activity, the date, or the cited entry number wrong.}{Fewer than eleven correct, or events are grouped by month with no reference to the activities.}
\panchors{Names one decision the late consultation could still change and one it could not, both drawn from the final specification, with the target definition given as the reason.}{States that consultation is valuable at any stage, or names changed items with no reference to the specification.}
\diagnostic{A student who places every event correctly and still believes a late consultation can change the outcome definition has learned the four activities as a sequence of meetings, and will schedule engagement where it is cheapest, at the evaluation stage. Re-teach the dependency between the target definition and every decision downstream of it.}

\itier{\LvlB}{The next release is at the problem-framing stage, and the outcome variable is open. You have the member list, the consent and compensation templates, and six participant slots.}
\probe{Procedure}{Write recruitment criteria, document consent and compensation, run a structured elicitation of what a successful care-management outcome is, and produce a requirements list in which every requirement quotes a participant and names the design decision it constrains.}
\probe{Principle}{Your six participants were recruited from the payer's active member list. Name the group that channel excludes, and state the direction in which their absence moves the elicited definition of a successful outcome.}
\ifield{Evidence required}{Recruitment criteria, signed consent and compensation records, the transcript, the requirements list with quotes and named decisions, and a written answer to the Principle probe.}
\ifield{Level warrant}{The Procedure solution writes criteria that specify who is recruited and why, documents consent and compensation, runs the elicitation against a fixed question set, transcribes it, and converts statements into requirements each carrying a quote and a named design decision; executing a defined protocol on a supplied case sits at Apply over Procedural knowledge. The Principle solution states that the active member list excludes members who were contacted and never enrolled and members who disenrolled, and that their absence moves the elicited definition toward retention inside the existing program and away from the access barriers that kept those members out.}
\anchors{Recruitment criteria, documented consent, and compensation are in place, the elicitation follows the fixed question set, and every requirement quotes a participant and names the decision it constrains.}{The session is run and requirements are listed with quotes missing for some, or the session collects approval of a finished outcome definition.}{Participants are asked to react to a completed definition, or requirements carry no participant source.}
\panchors{Names the group the recruitment channel excludes and gives the direction their absence moves the elicited definition.}{Notes that the sample is small, or names the exclusion with no direction.}
\diagnostic{A student who runs a clean elicitation and cannot name whom the member list excludes will treat participation as evidence about the affected population when it is evidence about the served population, which is how a tool designed with users still fails the people it turned away. Re-teach recruitment as a sampling frame carrying coverage error.}

\itier{\LvlC}{The advisory board charter and the release schedule are supplied, and the schedule fixes the target label in week six.}
\probe{Procedure}{Construct a stage-by-stage engagement plan naming, for each of the four activities, the decision participants can change, the decision they cannot, the mechanism that binds the team to their decision, the compensation, and the record that would show the plan was followed.}
\probe{Principle}{A second team runs your plan without changing a word, and every session ends with participants endorsing the outcome definition the developers had proposed before any session was held. State the two situations that produce that endorsement, name the framing assumption your plan cannot disconfirm, and name the record your plan would have to carry to separate the two situations.}
\ifield{Evidence required}{The engagement plan with the five entries per activity, and a written answer naming the two situations, the framing assumption the plan cannot disconfirm, and the record that separates them.}
\ifield{Level warrant}{The Procedure solution assigns to each of the four activities a changeable decision, a closed decision, a binding mechanism such as advisory board authority over the outcome definition, compensation, and the record that evidences compliance; producing a governance arrangement for an unfamiliar case and stating what the author's own methods can and cannot reveal sits at Create over Metacognitive knowledge. The Principle solution gives the two situations: participants hold the definition, or every question in the plan presupposes it and no alternative was ever put to them. It identifies the framing assumption that the relevant outcome is enrollment in care management as the one the plan therefore cannot disconfirm, and it names a log of alternative outcome definitions raised by participants with the disposition of each, or an open problem-definition session run by an outside facilitator against a participant-set agenda, as the record that separates the two.}
\anchors{Each activity carries a changeable decision, a closed decision, a binding mechanism, compensation, and a record, and the closed decisions are consistent with the release schedule.}{Decision rights are specified for some activities, or a binding mechanism is named with no record that would show it was honored.}{The plan lists engagement events with no decision rights, or places every event after the specification is frozen.}
\panchors{Gives both situations, names the framing assumption the plan cannot disconfirm, and names a disposition log of participant-raised alternatives or an outside-facilitator session on a participant-set agenda as the separating record.}{Reads the endorsement as agreement, gives one situation only, or offers a limitation of the sample or of the timeline in place of the framing assumption.}
\diagnostic{A student who writes decision rights into every stage and reads unanimous endorsement as agreement believes that a documented procedure secures human-centered design, and will run a complete engagement in which no participant was offered a problem statement other than the team's. Re-teach with a case in which participants rejected the problem statement itself, and require every plan to record the alternatives raised and what became of them.}

\ifield{AI-use condition}{Learner mode at the \LvlA{} tier. Tools are permitted at the \LvlB{} tier for protocol drafting and transcript coding, and at the \LvlC{} tier for the plan. Generative tools place participation at the evaluation stage by default and propose surveys and feedback forms after the specification is written, which is the failure measured in this element; they also write consent language asserting protections the study does not carry, and produce summaries of community feedback that read as though sessions occurred. Every quoted statement carries a date and a participant identifier, consent text is checked against the determination on file, and at the \LvlC{} tier the student names the stage at which the tool's proposed plan placed a decision that the schedule had already closed.}
\end{instrument}

\subsection{Research Methods}
\label{sec:A3_S2}

Research Methods covers the work that fixes what a project asks before any
model is fit: forming a testable hypothesis from domain theory, converting a
goal into a question with a named estimand, writing eligibility and decision
rules as explicit logic, tying a result to a decision under stated costs,
placing each artifact in a data lifecycle with its retention and provenance
obligations, and reporting to the stakeholder who must act. The \LvlA{} band
asks the student to classify statements, questions, artifacts, and outputs
against named schemes. The \LvlC{} band asks the student to adjudicate
conflicts among those schemes and to design a plan under a binding
constraint. The misconception that most often survives instruction is that a
hypothesis formed after the results are seen carries the same evidential
weight as one registered before, which produces exploratory findings reported
with confirmatory statistics.

\subsubsection{Outcome matrix}
\label{sec:A3_S2_matrix}

\begin{landscape}
\footnotesize
\begin{longtable}{E S S S}
\caption{Student learning outcomes for Research Methods.}
\label{tab:A3_S2}\\
\toprule
\textbf{Element of the taxonomy} & \textbf{\LvlA} & \textbf{\LvlB} & \textbf{\LvlC} \\
\midrule
\endfirsthead
\multicolumn{4}{l}{\footnotesize\itshape Table \thetable\ continued from the previous page.}\\
\toprule
\textbf{Element of the taxonomy} & \textbf{\LvlA} & \textbf{\LvlB} & \textbf{\LvlC} \\
\midrule
\endhead
\midrule
\multicolumn{4}{r}{\footnotesize\itshape Continued on the next page.}\\
\endfoot
\bottomrule
\endlastfoot

\elem{Hypothesis development}{A3\_S2\_E01} &
Classify a domain statement as falsifiable with the data in hand, falsifiable only with data not held, or unfalsifiable as written, naming for every falsifiable statement the observation that would count against it. \bl{Understand}{Conceptual} &
Produce a pre-analysis plan for a domain claim, stating the estimand, the directional alternative, the test statistic, the smallest effect size of interest, and the sample size that its power calculation implies, and register it before the outcome data are obtained. \bl{Apply}{Procedural} &
Audit reported findings for whether each hypothesis was stated before the outcome data were seen, and defend a pre-registered replication of any finding that survives, stating its decision rule and its stopping rule. \bl{Evaluate}{Metacognitive} \\
\midrule

\elem{Defining data-driven questions}{A3\_S2\_E02} &
Classify a data-driven question as descriptive, predictive, or causal, and name the outcome variable, the unit of analysis, and the time window the question requires. \bl{Understand}{Conceptual} &
Decompose a project goal into an estimand carrying population, exposure, outcome, summary measure, and time window, trace each attribute to a recorded field and the summary measure to the query that returns it, and flag every attribute that no field supports. \bl{Analyze}{Conceptual} &
Design a question the available data cannot answer as a target trial specification with eligibility, assignment, outcome, follow-up, and contrast, and justify the acquisition it requires against the decision deadline and the budget. \bl{Create}{Conceptual} \\
\midrule

\elem{Computational logic}{A3\_S2\_E03} &
Interpret an eligibility sentence as a propositional formula over named predicates, and state the value the formula returns for each record under three-valued logic, including records carrying null fields. \bl{Understand}{Conceptual} &
Implement an eligibility predicate as executable query code, and report included, excluded, and unascertained counts that reconcile to the table total under both the original clause and its De Morgan rewrite. \bl{Apply}{Procedural} &
Defend which of two implementations of one eligibility rule matches the protocol when their counts disagree, constructing the record that separates them and citing the clause that decides the reading. \bl{Evaluate}{Conceptual} \\
\midrule

\elem{Data-driven decision making}{A3\_S2\_E04} &
Interpret a confusion matrix at a stated threshold by reporting precision, recall, and flagged volume, and state which error the governing cost sheet prices higher and by what ratio. \bl{Understand}{Conceptual} &
Compute expected cost across a grid of decision thresholds under an asymmetric cost sheet, select the cost-minimizing operating point that the stated capacity constraint admits, and report its precision, recall, volume, and cost against the default threshold. \bl{Apply}{Procedural} &
Design a ship, hold, or rollback rule for a result that gains on the primary metric and degrades a guardrail, stating the loss function in common units, the guardrail tolerance, and the rollback trigger, and justify the tolerance against a named cost. \bl{Create}{Conceptual} \\
\midrule

\elem{Data/research lifecycle}{A3\_S2\_E05} &
Identify the lifecycle stage and the process phase of a project artifact, and state the retention obligation and the provenance record that the governing schedule attaches to it. \bl{Remember}{Factual} &
Produce the segments of a data management plan a funder template requires, mapping each artifact to a lifecycle stage with its storage location, its retention end date, and its identifier decision. \bl{Apply}{Procedural} &
Design a lifecycle plan for data whose consent terms and deposit mandate conflict, specifying field-level de-identification, access tier, data use agreement, fallback metadata record, and destruction schedule, and defend it against the consent language. \bl{Create}{Conceptual} \\
\midrule

\elem{Analysis and presentation of decisions}{A3\_S2\_E06} &
Classify which analysis output answers a stakeholder's stated decision, and name the quantity that stakeholder needs, its units, and the deadline by which the decision is taken. \bl{Understand}{Conceptual} &
Produce a decision brief from a result set for a named stakeholder, reporting the estimate in that stakeholder's units with its uncertainty, the decision it supports, and the reason the analysis was chosen. \bl{Apply}{Conceptual} &
Appraise what a result licenses when its interval spans the stakeholder's decision threshold, and defend a recommendation stating the decision-relevant uncertainty, the cost of waiting, and the evidence that would change it. \bl{Evaluate}{Conceptual} \\

\end{longtable}
\end{landscape}

\subsubsection{Assessment instruments}
\label{sec:A3_S2_assess}

Every instrument in this sub-area is administered on a supplied project
dossier: a goal statement, a data dictionary, and the governing protocol or
policy document, all of which the student may consult throughout. Generative
tools are barred at the \LvlA{} tier, where the student's unaided written
answer is scored, and are permitted at the \LvlB{} and \LvlC{} tiers under
the verification record specified in each instrument.

\begin{instrument}{A3\_S2\_E01 \textbullet\ Hypothesis development}
\ifield{Target}{The Hypothesis development row of Table~\ref{tab:A3_S2}.}
\ifield{Materials supplied}{A two-page domain brief on nurse-led discharge telephone calls and 30-day hospital readmission; a data dictionary for 18 months of discharge records; the unit's baseline 30-day readmission rate of 14.2 percent; a completed exploratory report on those records with its analysis repository and commit history; a pre-registration template.}

\itier{\LvlA}{Six statements drawn from the domain brief are supplied with the data dictionary. Three describe a mechanism and three describe an outcome.}
\probe{Procedure}{Classify each of the six statements as falsifiable with the held data, falsifiable only with data the project does not hold, or unfalsifiable as written. For each falsifiable statement, name the recorded observation that would count against it and the dictionary field that records it.}
\probe{Principle}{One statement predicts that the discharge call ``improves patient engagement.'' A colleague proposes to make it testable by appending ``as measured by the unit's engagement survey.'' State what the appended clause settles and what it leaves unsettled, and name a condition under which a null survey result would leave the original claim untouched.}
\ifield{Evidence required}{A classification table with the refuting observation and its dictionary field for each falsifiable statement, and a written answer to the Principle probe.}
\ifield{Level warrant}{The Procedure solution tests each statement against the falsifiability criterion (does the statement forbid an observation?), then checks the data dictionary for a field that records the forbidden observation, and assigns one of the three categories. Recognition against a stated criterion and a supplied field list sits at Understand over Conceptual knowledge. The Principle solution states that the clause supplies an operational definition and settles measurability, that it does not establish that the survey measures the construct the claim names, and that a survey with a ceiling effect, an unvalidated scale, or differential nonresponse among readmitted patients returns a null while the original claim stands, so the measurement assumption is a separate claim requiring its own evidence.}
\anchors{All six statements classified correctly, with a refuting observation named for every falsifiable one and each named observation traced to an existing dictionary field.}{Five of six classified correctly, or all six correct with refuting observations that name variables absent from the dictionary.}{Fewer than four classified correctly, or refuting observations given as the claim negated with no observable named.}
\panchors{Identifies the operational definition as an auxiliary measurement assumption and names a specific failure of that assumption (ceiling effect, unvalidated instrument, differential nonresponse) under which the survey result does not bear on the claim.}{States that the clause makes the statement testable and stops, or answers by defining operationalization.}
\diagnostic{A student who classifies falsifiability correctly and treats the appended measure as settling the claim has learned falsifiability as a property of sentences and has not acquired the measurement assumption that links an instrument to the construct a hypothesis is about. Re-teach with one hypothesis tested by a validated and an unvalidated instrument that return opposite results, before the \LvlB{} tier.}

\itier{\LvlB}{Use the domain claim that the discharge call reduces 30-day readmission, the data dictionary, and the 14.2 percent baseline rate. The outcome extract is released only on request.}
\probe{Procedure}{Produce a pre-analysis plan stating the estimand, the null hypothesis and the directional alternative, the test statistic, the smallest effect size of interest, the alpha and the target power, and the sample size the power calculation returns from those inputs. Register the plan before requesting the outcome extract.}
\probe{Principle}{The plan sets the smallest effect size of interest at 2 percentage points. A reviewer proposes lowering it to 0.5 points on the ground that a smaller effect is still a real effect. State what the plan loses by that change beyond a larger sample, and name the decision that the 2-point value encodes.}
\ifield{Evidence required}{The registered plan with a timestamp preceding the outcome extract request, the power calculation code and its output, and a written answer to the Principle probe.}
\ifield{Level warrant}{The Procedure solution defines the estimand as the difference in 30-day readmission risk between called and uncalled discharges in the eligible population, states the null as a zero risk difference against a one-sided alternative, selects a two-proportion test, sets the smallest effect size of interest at 2 points against the 14.2 percent baseline, sets alpha at 0.05 and power at 0.80, and evaluates the sample size formula. This is a defined multi-step procedure carried out on supplied parameters, which is Apply over Procedural knowledge. The Principle solution states that the smallest effect size of interest is the smallest change that would alter the discharge protocol given the staffing cost of the call program, and that lowering it to 0.5 points separates statistical detection from the decision, so the study becomes powered to return significant results for effects too small to justify the program.}
\anchors{Estimand, hypothesis pair, test statistic, effect size, alpha, power, and sample size all stated; the sample size follows from the stated inputs; the registration timestamp precedes the extract request.}{The plan is complete and the power calculation uses an effect size or a baseline rate other than the ones stated, or the registration follows the extract request.}{Hypotheses stated with no estimand or no smallest effect size of interest, or no power calculation supplied.}
\panchors{Names the smallest effect size of interest as the decision-relevant threshold tied to the cost of the call program, and states that lowering it makes a significant result uninformative about the protocol decision.}{Answers only that a smaller effect size requires a larger sample, or answers by defining statistical power.}
\diagnostic{A student who produces a correct power calculation and defends the effect size only through sample size is treating that value as an input to a formula and has not acquired it as the point at which the operating decision enters the design. That student will report every significant result as actionable. Re-teach by computing program cost per readmission avoided at both candidate values.}

\itier{\LvlC}{The completed exploratory report on the same discharge records is supplied with its analysis repository and commit history. The report describes four subgroup findings and calls two of them hypotheses confirmed.}
\probe{Procedure}{Audit the report against its own commit history and results, classify each of the four findings as stated before or after the outcome data were loaded, cite the commit or the report section that dates each one, and register a replication of the one finding worth testing, stating its decision rule and its stopping rule.}
\probe{Principle}{The authors argue that one subgroup effect is real because it reappeared in the second half of the same data set. Give the case in which a split-sample replication is evidence and the case in which it is not, and name the feature of this data set that decides which case applies here.}
\ifield{Evidence required}{An annotated classification of the four findings with a dated citation for each, the replication registration with its decision and stopping rules, and a written answer to the Principle probe.}
\ifield{Level warrant}{The Procedure solution reads the commit history for the date at which each subgroup variable first entered the analysis code, compares that date against the load of the outcome extract, assigns each finding a status, and then writes a registration for the surviving finding with a directional hypothesis, an alpha, a stopping rule, and a decision rule. Judging the epistemic status of stated claims from evidence about how they were produced is Evaluate over Metacognitive knowledge, and the registration it yields is the \LvlB{} competence applied to a case the student selected. The Principle solution states that a split-sample replication is evidence when the split precedes the choice of subgroup and the halves are independent, and carries no evidence when the subgroup was chosen after inspecting the full data, because both halves then carry the same selection; the deciding feature here is that patients contribute repeated discharges, so the halves share patients and are not independent.}
\anchors{All four findings classified with a dated commit or section citation, and the replication registers a directional hypothesis with an explicit decision rule and stopping rule.}{Three of four findings dated correctly, or the registration omits the decision rule or the stopping rule.}{Findings classified from the abstract's wording with no dating evidence, or no replication registration produced.}
\panchors{Separates the two cases by whether the subgroup was selected before or after the split, and names the repeated discharges per patient as the feature that breaks independence in this data set.}{Asserts that replication always strengthens a finding or never does, or restates the multiple-comparisons problem without addressing independence of the halves.}
\diagnostic{A student who dates the four findings correctly and still accepts the split-sample replication has learned pre-registration as a procedure applied to whole studies and has not acquired the selection argument the procedure enforces. Re-teach by having the student rerun the subgroup search on a permuted outcome and count how often a split-sample replication appears by chance.}

\ifield{AI-use condition}{Learner mode at the \LvlA{} tier, where the unaided classification and written answer are scored. Production mode at the \LvlB{} and \LvlC{} tiers. Generative tools return hypotheses that read as testable and forbid no observation, and they draft power calculations using a conventional effect size (a standardized difference of 0.5, or a 20 percent relative reduction) with no connection to the supplied baseline rate or program cost. Asked to tidy a manuscript, they will restate a finding discovered in the data as a prospective hypothesis without flagging the change. The student recomputes the sample size by hand from the stated effect size and the 14.2 percent baseline, and at the \LvlC{} tier names at least one place where a tool draft asserts a hypothesis that the supplied commit history dates after the outcome load.}
\end{instrument}

\begin{instrument}{A3\_S2\_E02 \textbullet\ Defining data-driven questions}
\ifield{Target}{The Defining data-driven questions row of Table~\ref{tab:A3_S2}.}
\ifield{Materials supplied}{A one-page goal statement from a workforce training nonprofit asking to raise job placement for its graduates; a data dictionary for the participant tracking system (enrollment date, program, exit date, exit reason, employer, wage at placement, follow-up contacts at 3, 6, and 12 months); the follow-up survey protocol with its 43 percent response rate at 12 months; a board memorandum stating that a 200-seat expansion must be decided in one quarter.}

\itier{\LvlA}{Five candidate questions written by program staff are supplied with the goal statement and the data dictionary.}
\probe{Procedure}{Classify each of the five questions as descriptive, predictive, or causal, and for each name the outcome variable, the unit of analysis, and the time window it requires, taking every variable name from the supplied dictionary.}
\probe{Principle}{Two of the five questions return the same number when computed on the supplied records. State the change in the world, or the future data, that would make them return different numbers, and name which of the two the board memorandum's expansion decision requires.}
\ifield{Evidence required}{A classification table giving the outcome variable, the unit of analysis, and the time window for each question, and a written answer naming the separating case and the question the decision requires.}
\ifield{Level warrant}{The Procedure solution matches each question against the three question types by asking what the answer would be used for (a summary of what happened, a forecast for a new unit, or the effect of an action), then reads the outcome, unit, and window off the dictionary. Classification against stated definitions is Understand over Conceptual knowledge. The Principle solution states that the share of graduates employed at 12 months and the increase in employment caused by the program coincide only when placement in the absence of the program equals the observed comparison; the separating case is a labor market shift or a change in who enrolls, either of which moves the descriptive number with the program effect fixed; the expansion decision requires the causal question, because it asks what the additional 200 seats would produce.}
\anchors{All five questions classified correctly, with outcome variable, unit of analysis, and time window named for each and every named variable present in the dictionary.}{Four of five classified correctly, or all five classified with one of the three descriptors missing across the set.}{Fewer than three classified correctly, or questions classified from the words ``predict'' and ``cause'' in the stems with no reference to the use of the answer.}
\panchors{Names a concrete separating change (labor market shift, change in enrollee composition) and identifies the expansion decision as requiring the causal question.}{States that the two questions are worded differently, or answers by reciting the distinction between correlation and causation.}
\diagnostic{A student who classifies the five questions correctly and cannot separate the descriptive from the causal question on the same number has learned the labels for question types and has not acquired the counterfactual quantity the causal label names. Re-teach with a case in which the placement rate rises while the program effect is zero because admissions tightened.}

\itier{\LvlB}{Use the goal statement and the data dictionary. Twelve-month follow-up response stands at 43 percent, and the wage field is populated only for respondents.}
\probe{Procedure}{Decompose the goal into an estimand with five stated attributes (population, exposure or predictor, outcome with its measurement, population-level summary, time window), trace each attribute to a named field in the dictionary, write the query that returns the summary, and flag every attribute with no supporting field.}
\probe{Principle}{A colleague proposes to define the outcome as mean wage among participants who answered the 12-month survey. State which of the five attributes that redefinition silently changes, and name the quantity the query would then estimate.}
\ifield{Evidence required}{The estimand table with five attributes and their fields, the executable query, the list of unsupported attributes, and a written answer to the Principle probe.}
\ifield{Level warrant}{The Procedure solution assigns the population as graduates exiting in the window, the exposure as program completion, the outcome as employment status at 12 months from exit, the summary as a proportion, and the window as 12 months, following the attribute set of the ICH E9(R1) addendum with early exit folded into the outcome definition; it then matches each attribute to exit\_reason, exit\_date, and the follow-up table and finds no field that records employment for nonrespondents. Breaking a stated goal into attributes and tracing each to supplied evidence is Analyze over Conceptual knowledge. The Principle solution states that the redefinition changes the population attribute from graduates to responding graduates, and that the query then estimates mean wage conditional on response, which departs from the population mean whenever response depends on placement success.}
\anchors{All five attributes stated, each traced to a field or flagged as unsupported, the query returns the stated summary, and the absence of an employment record for nonrespondents is flagged.}{Five attributes stated with an incomplete trace, or the query returns a summary other than the one specified.}{The goal restated as a question with no estimand, or attributes asserted with no reference to the dictionary.}
\panchors{Names the population attribute as the one that changes and states the estimated quantity as a mean conditional on response, with the dependence between response and placement identified.}{Notes missing data in general terms, or proposes an imputation without stating what the unadjusted query estimates.}
\diagnostic{A student who assembles a correct estimand and accepts the respondent-only outcome is treating the estimand as a checklist filled from available fields and has not acquired the population attribute as a claim about whom the number describes. Re-teach with the 43 percent response rate, a stated response mechanism, and the sign of the resulting bias worked through.}

\itier{\LvlC}{The board must decide the 200-seat expansion this quarter. The supplied records contain no comparison group and no wage measurements before enrollment.}
\probe{Procedure}{Appraise the gap between the decision and the held data, then design a revised question as a target trial specification stating eligibility, assignment, outcome, follow-up, and contrast, and an acquisition plan giving the cost and the lead time of every acquisition step against the decision date.}
\probe{Principle}{A colleague proposes to answer the expansion question from the held data by comparing program completers with dropouts. Name the specific variable that makes that comparison fail here, and state a case in which comparing completers with dropouts would be defensible.}
\ifield{Evidence required}{The target trial specification, the acquisition plan with cost and lead time per step, and a written answer to the Principle probe.}
\ifield{Level warrant}{The Procedure solution names the decision, states the contrast as placement under expanded capacity against placement under current capacity, writes the target trial attributes, then establishes that no comparison group and no baseline wages exist and specifies acquisition: wait-list randomization at the next intake, linkage to state unemployment insurance wage records, and a baseline intake survey, each priced and dated against the quarter-end decision. Producing an executable specification under a budget and a deadline, where no single answer is correct, is Create over Conceptual knowledge. The Principle solution names a confounder that drives both dropout and non-placement (unstable housing, competing employment, weak prior labor force attachment), states that the comparison therefore estimates selection plus program effect, and gives an exogenous dropout cause, such as a documented site closure, under which the comparison becomes defensible.}
\anchors{The target trial states eligibility, assignment, outcome, follow-up, and contrast; every acquisition step carries a cost and a lead time; the plan delivers before the decision date or states the conflict explicitly.}{The specification is complete and the acquisition plan omits cost or lead time, or the plan misses the decision date with no conflict stated.}{A revised question offered with no target trial specification, or an acquisition plan requesting data that cannot be obtained.}
\panchors{Names a specific confounder driving both dropout and non-placement, and gives an exogenous dropout cause under which the comparison holds.}{Says the comparison is biased with no variable named, or rejects it by citing the correlation and causation distinction.}
\diagnostic{A student who designs a defensible target trial and rejects the completer-dropout comparison only by citing a rule holds the rule and not the confounding structure, and will accept the same comparison relabeled as engaged against disengaged users. Re-teach by having the student draw the causal diagram for dropout and placement and mark the open path.}

\ifield{AI-use condition}{Learner mode at the \LvlA{} tier. Production mode at the \LvlB{} and \LvlC{} tiers. Generative tools return lists of questions phrased in analytic vocabulary that name no outcome variable, no unit of analysis, and no time window, and they substitute a predictive question for a causal one because the predictive form can be satisfied with the fields present. They also propose comparison groups that the supplied dictionary does not contain and invent field names close to real ones. The student checks every field a tool names against the supplied dictionary and records each name that does not exist, and at the \LvlC{} tier states one place where the tool replaced the causal question the expansion decision needs with a predictive substitute.}
\end{instrument}

\begin{instrument}{A3\_S2\_E03 \textbullet\ Computational logic}
\ifield{Target}{The Computational logic row of Table~\ref{tab:A3_S2}.}
\ifield{Materials supplied}{A study protocol page stating eligibility in prose (four inclusion criteria and two exclusion criteria); a table \texttt{enrollment} of 60{,}000 rows with nullable fields \texttt{consent\_date}, \texttt{age\_at\_index}, \texttt{prior\_dx\_flag} (values 1, 0, and null), \texttt{site\_id}, and \texttt{withdrawal\_date}; the three-valued truth tables for AND, OR, and NOT; two approved SQL scripts by different analysts that implement the same rule and return different counts.}

\itier{\LvlA}{The protocol eligibility sentence, the three-valued truth tables, and five records are supplied. One record has a null \texttt{prior\_dx\_flag} and one has a null \texttt{consent\_date}.}
\probe{Procedure}{Write the eligibility sentence as a propositional formula over named predicates, and using the supplied truth tables state the value the formula returns for each of the five records.}
\probe{Principle}{A record whose \texttt{prior\_dx\_flag} is null is excluded by the filter \texttt{prior\_dx\_flag = 0} and is also excluded by the filter \texttt{prior\_dx\_flag <> 0}. State what that pair of exclusions establishes about what null means in this column, and name the two distinct real situations the single null value is being used to represent here.}
\ifield{Evidence required}{The formula with its predicate definitions, the five evaluated values, and a written answer to the Principle probe.}
\ifield{Level warrant}{The Procedure solution reads three predicates off the protocol sentence, joins them with AND and NOT in the grouping the sentence fixes, and looks up each record's value in the supplied truth tables, returning unknown for the two null records. Rendering a prose rule in a stated notation is a translation the student performs, and every evaluation after it is settled by a supplied table, so the solution sits at Understand over Conceptual knowledge. The Principle solution states that null records the absence of information about the field, so a predicate on it and the negation of that predicate both evaluate to unknown and neither returns true; it then names the two conflated situations, a chart that was never reviewed for prior diagnosis and a chart reviewed with no prior diagnosis found.}
\anchors{The formula reproduces the protocol sentence over named predicates, and all five record values are correct, including unknown for both null records.}{The formula is correct with one or two record values wrong, or both null records assigned false.}{The formula does not reproduce the protocol sentence, or null records are evaluated as ordinary values throughout.}
\panchors{States that null records the absence of information, so both the predicate and its negation evaluate to unknown, and names two distinct real situations conflated in the column.}{Answers that null means zero or means missing and stops, or restates the truth-table result.}
\diagnostic{A student who evaluates the truth tables correctly and cannot say why both filters exclude the same record has memorized three-valued evaluation as a lookup and has not acquired null as a statement about the state of the record. That student writes \texttt{WHERE flag <> 0} and reports unascertained records as ineligible, which changes the study population without leaving a trace. Re-teach from the collection procedure that fills the column.}

\itier{\LvlB}{Use the full protocol rule (four inclusion criteria and two exclusion criteria) against the 60{,}000-row \texttt{enrollment} table.}
\probe{Procedure}{Implement the eligibility predicate in SQL, report the counts of included, excluded, and unascertained records, show that the three counts sum to 60{,}000, then rewrite the exclusion clause with De Morgan's laws and show that both forms return the same three counts.}
\probe{Principle}{Someone proposes to place the unascertained records in the excluded group so the analysis has two groups. State the direction in which the eligible fraction then reported departs from the fraction a fully ascertained table would show, state the bound on the size of that departure, and give the condition under which the collapse would introduce no bias at all.}
\ifield{Evidence required}{Executable SQL for both forms, the count reconciliation to 60{,}000, and a written answer to the Principle probe.}
\ifield{Level warrant}{The Procedure solution writes each criterion as a predicate with explicit null handling through IS NULL and IS NOT NULL, combines them into three mutually exclusive categories, produces the counts, checks the sum against the table total, then applies NOT (A OR B) equals NOT A AND NOT B to the exclusion clause and reruns. This is a defined multi-step procedure on supplied data with a stated check, which is Apply over Procedural knowledge. The Principle solution states that the reported eligible fraction falls below the fraction a fully ascertained table would show, that the shortfall is bounded above by the unascertained count divided by 60{,}000, because at most every unascertained record would have proved eligible, and that the collapse is unbiased only if none of them would have, which is a substantive claim about why the field is null.}
\anchors{Both SQL forms execute, the three counts agree across forms, and they sum to 60{,}000.}{The predicate is correct and the counts do not reconcile, or the De Morgan rewrite is stated and not executed.}{Null handling omitted so records are silently dropped, or only the included count is reported.}
\panchors{Gives the downward direction, the bound as the unascertained share of the table, and the no-bias condition stated as a claim about why the field is null.}{Gives the direction and the bound as arithmetic on the counts already reported and stops, with no condition under which the collapse is unbiased; states that information is lost with no direction or bound; or proposes an imputation without addressing the direction of the change.}
\diagnostic{A student who reconciles the counts and still accepts the collapse is treating the reconciliation as an arithmetic check and has not acquired the unascertained category as a reported study quantity with consequences for the eligible fraction. Re-teach with a participant flow diagram in which the unascertained count is a required box.}

\itier{\LvlC}{The two approved scripts are supplied. Script A returns 21{,}884 eligible records and script B returns 22{,}341. Both passed code review.}
\probe{Procedure}{Decompose the difference between the scripts clause by clause, construct the minimal record that one script includes and the other excludes, and defend which script implements the protocol, citing the clause of the protocol sentence that decides the reading.}
\probe{Principle}{The two scripts agree on 59{,}543 of the 60{,}000 records. State the property a test suite must have to catch a disagreement of this kind before review, and give a case in which agreement on every record in this table would still leave the two scripts non-equivalent.}
\ifield{Evidence required}{A clause-by-clause diff of the two scripts, the witness record with a value for every field and its evaluation under each script, a written defense citing the protocol clause, and a written answer to the Principle probe.}
\ifield{Level warrant}{The Procedure solution aligns the scripts clause by clause, isolates the clause where the two differ (a boundary written as at least 18 against greater than 18, or a missing IS NOT NULL guard on \texttt{withdrawal\_date}), constructs a record satisfying one predicate and not the other, then reads the protocol sentence and decides which reading it fixes. Judging two implementations against a stated standard and defending the choice is Evaluate over Conceptual knowledge. The Principle solution states that adequacy requires coverage of each predicate's boundary values and of every truth combination including unknown, that the frequency of rows in the table is irrelevant to that coverage, and gives a combination this table does not realize, such as a \texttt{withdrawal\_date} preceding \texttt{consent\_date}, on which the scripts would still differ.}
\anchors{The differing clause is isolated, the witness record's field values are given and evaluated under both scripts, and the deciding protocol clause is quoted.}{The differing clause is identified with no witness record constructed, or a witness is given with no protocol clause cited.}{The difference is attributed to the counts alone, or one script is preferred because it returns more records.}
\panchors{Names boundary and null-combination coverage as the adequacy property, and gives a field combination absent from this table on which the scripts would differ.}{Proposes running both scripts on more data, or asserts that identical output on the table proves the scripts equivalent.}
\diagnostic{A student who finds the witness record and still reads agreement on 59{,}543 rows as equivalence is reasoning about a program from a sample of its behavior and has not acquired the eligibility predicate as a function over an input space larger than the observed table. Re-teach by asking for the size of that input space and the fraction of it the table realizes.}

\ifield{AI-use condition}{Learner mode at the \LvlA{} tier. Production mode at the \LvlB{} and \LvlC{} tiers. Generative tools write eligibility SQL that reads correctly, executes without error, and omits null guards: \texttt{NOT IN} against a subquery containing a null returns no rows, and \texttt{flag <> 0} silently drops unascertained records, after which the tool reports a plausible eligible count with no warning. The student runs the count reconciliation to the full 60{,}000 rows on any tool-produced predicate and executes the De Morgan rewrite as an independent check, and at the \LvlC{} tier names one specific null or boundary case the tool's code mishandles.}
\end{instrument}

\begin{instrument}{A3\_S2\_E04 \textbullet\ Data-driven decision making}
\ifield{Target}{The Data-driven decision making row of Table~\ref{tab:A3_S2}.}
\ifield{Materials supplied}{A scored validation set of 12{,}000 supplier invoices with a fitted fraud probability and a verified label, covering 12 weeks at the unit's flow of 1{,}000 invoices per week; a cost sheet stating \$40 per manual review and \$2{,}600 as the average loss on a missed fraudulent invoice; a review capacity of 300 invoices per week; the observed fraud base rate of 1.8 percent; the results of an eight-week experiment on an automated payment hold, with the supplier terms schedule that prices late payment.}

\itier{\LvlA}{A confusion matrix computed at the 0.50 threshold is supplied with the cost sheet and the base rate.}
\probe{Procedure}{Interpret the supplied matrix by reporting precision, recall, and the implied weekly flagged volume, naming the cells each figure comes from, and state which of the two errors the cost sheet prices higher and the ratio between the two error costs.}
\probe{Principle}{The same model, at the same 0.50 threshold, is put on a second unit that runs the same 1{,}000 invoices per week and carries fraud at 12 percent, and its sensitivity and its specificity there are unchanged. State which of the three figures you reported move under that change and which do not, and state what the movement does to the number of reviews per week the cost sheet justifies.}
\ifield{Evidence required}{The reported metrics with their source cells, the error-cost ratio with the expensive error named, and a written answer to the Principle probe.}
\ifield{Level warrant}{The Procedure solution reads the four cells of the supplied matrix, applies the definitions of precision and recall, scales the flagged proportion to the weekly invoice volume, and divides \$2{,}600 by \$40 to obtain 65. Each step applies a definition to a supplied cell, which is Understand over Conceptual knowledge. The Principle solution states that recall is taken over the fraudulent invoices alone and therefore does not move with the fraud rate, that precision is taken over the flagged invoices and rises when a larger share of them is fraudulent, that the flagged volume rises with it, and that the cost sheet then justifies more reviews per week, because each review at the second unit stands a higher chance of intercepting a \$2{,}600 loss against the same \$40.}
\anchors{Precision, recall, and weekly flagged volume all correct with their source cells identified, and the 65 to 1 cost ratio stated with the missed fraudulent invoice named as the expensive error.}{Metrics correct with the cost ratio missing or inverted, or the flagged volume reported with no reference to weekly capacity.}{Precision and recall interchanged, or the metrics reported with no use of the cost sheet.}
\panchors{Holds recall fixed, moves precision and flagged volume upward with the fraud rate, names the set each figure is taken over, and ties the larger justified review queue to the higher share of \$2{,}600 losses among flagged invoices.}{Treats precision as a fixed property of the model, moves all three figures together, or reports a direction with no statement of the set each figure is taken over.}
\diagnostic{A student who computes precision correctly and then carries it unchanged to a population with a different fraud rate has learned the metric as a property of the model and has not acquired it as a quantity conditional on the invoices the model is scoring. That student sizes a review queue and a loss forecast from a validation figure and finds both wrong on deployment. Re-teach by holding the threshold fixed, recomputing expected weekly cost at the two fraud rates, and comparing the two implied queues against the 300-per-week capacity.}

\itier{\LvlB}{Use the scored validation set, the cost sheet, and the 300-per-week review capacity.}
\probe{Procedure}{Compute expected weekly cost across a threshold grid from 0.01 to 0.99, select the operating point that minimizes expected cost subject to the capacity constraint, and report precision, recall, flagged volume, and expected weekly cost at the selected point and at the 0.50 default.}
\probe{Principle}{The cost-minimizing threshold falls below 0.50. A manager reads the lower threshold as evidence that the model is being trusted less. State what the threshold encodes, and give the change to the cost sheet that would move the optimum above 0.50 with the model left untouched.}
\ifield{Evidence required}{Executable code, the threshold-by-cost table, the selected operating point with its four metrics, and a written answer to the Principle probe.}
\ifield{Level warrant}{The Procedure solution sorts the scores, sweeps the grid, counts false positives and false negatives at each threshold, prices them at \$40 and \$2{,}600, imposes 300 flagged invoices per week as an upper bound on volume, and takes the minimizing threshold. This is a defined computation over supplied data under a stated constraint, which is Apply over Procedural knowledge. The Principle solution states that the threshold encodes the ratio of error costs together with the capacity bound and carries no information about the model's confidence, and that raising the review cost toward \$2{,}600 or lowering the missed-fraud loss moves the optimum upward.}
\anchors{The cost curve is computed across the full grid, the capacity constraint is shown to bind or not to bind, and the selected point's metrics and cost are reported against the 0.50 default.}{The cost curve is correct and the capacity constraint is ignored, or the comparison against the default is missing.}{The threshold is selected by maximizing F1 or accuracy, or the cost sheet is not used.}
\panchors{Identifies the threshold as an encoding of the error-cost ratio and the capacity bound, and supplies a specific cost-sheet change that moves the optimum above 0.50.}{Defends the threshold by its cost value alone, or accepts the manager's reading of the threshold as model confidence.}
\diagnostic{A student who finds the cost-minimizing threshold and cannot separate the threshold from model confidence is treating the operating point as an output of the model and has not acquired it as a decision variable owned by the business. That student reports a default-threshold metric to a stakeholder whose costs were never entered into the computation. Re-teach by holding the model fixed and re-optimizing under two different cost sheets.}

\itier{\LvlC}{The eight-week experiment on the automated payment hold is supplied. Fraud loss per 1{,}000 invoices improved 11 percent with a 95 percent interval of 3 to 19 percent. Supplier payment delay rose from 2.1 to 3.4 days. Supplier churn rose 0.4 points with an interval covering zero.}
\probe{Procedure}{Design a ship, hold, or rollback decision rule for this experiment, stating the loss function that prices fraud loss and payment delay in common units with a source for each price, the guardrail tolerance, and the rollback trigger with its metric, threshold, and monitoring window, and justify the tolerance against a named contractual or operational cost.}
\probe{Principle}{The churn guardrail moved 0.4 points with an interval covering zero, and a colleague removes churn from the decision on the ground that it was unaffected. State what the interval licenses about churn here, and give the design change that would have made a null result on churn informative.}
\ifield{Evidence required}{The written decision rule with the loss function in dollars per week, the tolerance with its cited cost, the rollback trigger with its window, and a written answer to the Principle probe.}
\ifield{Level warrant}{The Procedure solution converts the 11 percent fraud-loss reduction into dollars per week at the observed invoice volume, prices 1.3 additional days of payment delay from the supplied supplier terms schedule, combines the two in a loss function, sets the guardrail tolerance at the delay that triggers the contractual late-payment penalty, and specifies rollback when weekly delay exceeds the tolerance in two consecutive weeks. Producing a decision rule under conflicting metrics, where no single answer is correct, is Create over Conceptual knowledge. The Principle solution states that an interval covering zero is compatible with churn increases up to its upper bound, so it licenses no claim of no effect, and that the design change is a pre-specified equivalence margin set at the churn level that would matter, with the sample size powered to exclude churn above it.}
\anchors{The loss function prices both metrics in common units with a source for each, the tolerance is tied to a named contractual or operational cost, and the rollback trigger names a metric, a threshold, and a monitoring window.}{The loss function is stated and one guardrail is priced by assertion, or the rollback trigger omits its window.}{The decision is made from the primary metric's significance, or guardrails are listed with no tolerance.}
\panchors{States the interval's upper bound as the limit of what the data exclude, and names a pre-specified equivalence margin with matching power as the design change.}{Agrees that a nonsignificant guardrail shows no effect, or objects with no equivalence margin and no power requirement named.}
\diagnostic{A student who writes a defensible loss function and reads the nonsignificant churn result as no effect is applying decision theory to the primary metric while filtering guardrails through a significance test. That pattern ships changes whose harms were never powered for. Re-teach with the observed churn variance and the sample size an equivalence test at a 0.5-point margin would have required.}

\ifield{AI-use condition}{Learner mode at the \LvlA{} tier. Production mode at the \LvlB{} and \LvlC{} tiers. Generative tools select operating points by maximizing F1 or accuracy and then describe the result as cost-optimal even when the cost matrix appears in the prompt, and they report a nonsignificant guardrail as evidence of no effect. The student recomputes expected weekly cost at the tool's proposed threshold and at the minimizer of the supplied cost sheet and reports both figures, and at the \LvlC{} tier names one place where the tool substituted a significance test for a loss comparison.}
\end{instrument}

\begin{instrument}{A3\_S2\_E05 \textbullet\ Data/research lifecycle}
\ifield{Target}{The Data/research lifecycle row of Table~\ref{tab:A3_S2}.}
\ifield{Materials supplied}{A project folder listing with six artifacts (\texttt{run\_2024\_11\_03.raw}, \texttt{cleaned\_v3.csv}, \texttt{analysis.R}, \texttt{figure2.pdf}, \texttt{manuscript.docx}, and an undated \texttt{final\_final.xlsx}); a curation lifecycle summary and a process lifecycle summary; the funder's data management and sharing plan template; the study consent form stating that data will be used for this study only and destroyed after completion; the institutional retention schedule of three years after the final report; a repository list with access tiers; a dataset containing dates of service and five-digit ZIP codes.}

\itier{\LvlA}{The folder listing is supplied with the curation lifecycle summary, the process lifecycle summary, and the retention schedule.}
\probe{Procedure}{Identify the lifecycle stage each of the six artifacts occupies and the process phase that produced it, and state the retention obligation and the provenance record the supplied schedule attaches to each artifact.}
\probe{Principle}{A second study asks for \texttt{run\_2024\_11\_03.raw} and files the copy it receives as that study's own raw export. State the lifecycle stage the file occupies for each of the two studies, and state which of the two studies' retention schedules fixes the date on which the copy must be destroyed.}
\ifield{Evidence required}{An artifact table giving stage, phase, retention obligation, and required provenance record for all six artifacts, and a written answer to the Principle probe.}
\ifield{Level warrant}{The Procedure solution matches each filename against the supplied stage definitions (raw export to create and receive, cleaned table to appraise and ingest, script and figure to transform and access, manuscript to publish), reads the process phase from the second summary, and reads the retention interval from the supplied schedule. Every assignment is settled by a supplied reference, so the solution sits at Remember over Factual knowledge. The Principle solution states that the file sits at create and receive for the study that collected it and enters the second study at access and reuse, because the stage records how the artifact came to the project holding it, and the folder a copy is filed in leaves that record unchanged, and that the destruction date remains three years after this study's final report, because the copy carries the obligation the original acquired and a transfer does not start a second clock.}
\anchors{All six artifacts assigned a stage and a phase, with the retention obligation and the provenance record named for each from the supplied schedule.}{Five of six assigned correctly, or all six assigned with retention obligations omitted for the derived artifacts.}{Artifacts assigned from file extensions with no reference to the stage definitions, or the undated spreadsheet left unclassified.}
\panchors{Assigns create and receive for the originating study and access and reuse for the second, and fixes the destruction date by the originating study's schedule because the obligation travels with the copy.}{Reads one stage off the file so that both studies see the same one, or lets the second study's schedule govern because the file is that study's raw input.}
\diagnostic{A student who assigns all six stages correctly and then reads the copy as a fresh raw export treats the lifecycle as a sequence each file passes through one time and has not acquired the stage as a relation between an artifact and the project holding it, which is what carries the retention obligation across a transfer. That student sends data to a collaborator and restarts the retention clock. Re-teach by running this one export through both studies' schedules and marking the earlier of the two destruction dates as the one that binds.}

\itier{\LvlB}{Use the funder template, the consent form, the retention schedule, and the repository list with its access tiers.}
\probe{Procedure}{Produce the plan segments the template requires (data types, tools and standards, preservation and access with a named repository, timeline, and oversight), and map each of the six artifacts to a lifecycle stage with its storage location, its retention end date computed from the schedule, and its persistent identifier or the stated reason it receives none.}
\probe{Principle}{The plan names a repository that issues a DOI on deposit. A colleague proposes to deposit at manuscript acceptance, several months after the analysis dataset is frozen. State what the later deposit prevents a reviewer from doing, and name the identifier the manuscript would then be unable to cite in its methods section.}
\ifield{Evidence required}{The completed plan segments, the artifact map with storage, retention end date, and identifier decision, and a written answer to the Principle probe.}
\ifield{Level warrant}{The Procedure solution fills each template heading from the study description, selects a repository from the supplied list whose access tier matches the consent language, computes every retention end date as three years after the final report date, assigns identifiers to the deposited artifacts, and records that the raw export carries identifying fields and therefore takes a controlled-access identifier. This is a defined procedure executed against a supplied template and schedule, which is Apply over Procedural knowledge. The Principle solution states that deposit at freeze time creates an immutable version a reviewer can compare against the reported results, that deposit after acceptance leaves the file free to change between analysis and deposit, and that the manuscript's methods section has no dataset DOI to cite at submission.}
\anchors{Every template heading is completed, the repository access tier matches the consent language, every artifact carries a storage location and a computed retention end date, and identifier decisions are stated with reasons.}{The plan is complete and one or more artifacts lack a retention end date, or a repository is named with no check of its access tier.}{The template is completed with generic text that does not reference the supplied consent form or the supplied schedule.}
\panchors{Names verification of the reported analysis against a frozen dataset as what late deposit prevents, and identifies the dataset DOI as uncitable at submission.}{Answers that earlier deposit is better practice, or discusses open access with no reference to what a reviewer can check.}
\diagnostic{A student who completes the plan correctly and treats deposit timing as an administrative preference holds the plan as a compliance form and has not acquired deposit as the act that fixes what the paper's claims refer to. Re-teach by comparing two deposits of one study whose files differ by fourteen rows and asking which results the paper reports.}

\itier{\LvlC}{The consent form limits use to this study and promises destruction after completion. The funder mandates deposit of the analysis dataset for reuse. The dataset contains dates of service and five-digit ZIP codes.}
\probe{Procedure}{Appraise the conflict between the consent language and the deposit mandate, then design a lifecycle plan that satisfies both, specifying the treatment applied to each identifying field, the access tier and the data use agreement, the metadata-only record to be published if deposit of the data is refused, the destruction schedule for the identified copy, and the lifecycle point at which each step occurs.}
\probe{Principle}{A colleague argues that deposit is permitted because the dataset will be de-identified and de-identified data fall outside the consent. Give the case in which that argument holds and the case in which it fails, and name the feature of this dataset that decides which case applies.}
\ifield{Evidence required}{The written appraisal citing the consent clause and the funder clause, the lifecycle plan with field-by-field treatment and access tier, and a written answer to the Principle probe.}
\ifield{Level warrant}{The Procedure solution reads the consent clause, reads the funder policy's allowance for justified limits on sharing, applies the safe harbor identifier list to the dataset (dates of service reduced to year, ZIP truncated to three digits with the small-population rule applied), selects controlled access with a data use agreement, writes the metadata-only record as the fallback, and schedules destruction of the identified copy at the end of the retention interval. Producing a plan under two conflicting constraints, where no single answer is correct, is Create over Conceptual knowledge. The Principle solution states that the argument holds when the consent restricts use of identifiable data and the de-identification meets the safe harbor or expert determination standard, that it fails when the consent restricts use of the data as collected whatever their identifiability, and that the deciding feature here is the pairing of service dates with five-digit ZIP, which places the dataset outside safe harbor until both fields are reduced.}
\anchors{Every identifying field receives a stated treatment, the access tier and data use agreement are named, the fallback metadata record is specified, and the destruction schedule is consistent with the retention schedule.}{The plan handles de-identification and omits the access tier or the fallback record, or schedules destruction before the retention interval ends.}{The plan resolves the conflict by ignoring one of the two constraints.}
\panchors{Separates the two readings of the consent, states the de-identification standard the deposit would have to meet, and names service dates with five-digit ZIP as the deciding feature.}{Asserts that de-identification always satisfies consent, or refuses deposit with no standard named under which it would be permitted.}
\diagnostic{A student who produces a defensible de-identification plan and treats de-identification as automatically satisfying consent has learned the safe harbor field list and has not acquired consent as an independent constraint with its own scope. That student deposits data from participants who were promised destruction. Re-teach with two consent forms whose language differs on this point applied to the same dataset.}

\ifield{AI-use condition}{Learner mode at the \LvlA{} tier. Production mode at the \LvlB{} and \LvlC{} tiers. Generative tools produce data management plans that read as complete and cite policy requirements the supplied template does not contain, name repositories and identifier schemes that do not exist or that do not offer the access tier claimed, and state retention intervals taken from another institution's schedule. The student checks every policy clause a tool cites against the supplied template and every repository against the supplied list, and records each substitution. At the \LvlC{} tier the student names one place where the tool asserted a de-identification standard without applying it to the fields this dataset actually contains.}
\end{instrument}

\begin{instrument}{A3\_S2\_E06 \textbullet\ Analysis and presentation of decisions}
\ifield{Target}{The Analysis and presentation of decisions row of Table~\ref{tab:A3_S2}.}
\ifield{Materials supplied}{A completed model comparison for a consumer lender (a gradient-boosted model at AUC 0.79 and a scorecard at AUC 0.76), an attribution table giving reason codes for twenty declined applicants, a calibration plot by score band, an extract of the Regulation B adverse action requirement with its limit of four principal reasons, and two stakeholder briefs: a compliance officer who must issue adverse action notices, and a portfolio manager who must choose a score cutoff to meet a quarterly loss target.}

\itier{\LvlA}{The two stakeholder briefs are supplied with three analysis outputs: the ROC comparison, the reason-code table, and the calibration plot.}
\probe{Procedure}{For each of the two stakeholders, classify which of the three outputs answers the decision stated in their brief, and name the quantity that stakeholder needs, its units, and the deadline the brief states.}
\probe{Principle}{The compliance officer's obligation falls due on each individual decline and the portfolio manager's falls due at the quarter. State what the officer's timing rules out about the way a supporting analysis may be produced, and name what has to be settled before the first application is scored for that obligation to be met at all.}
\ifield{Evidence required}{A two-column mapping giving output, quantity, units, and deadline for each stakeholder, and a written answer to the Principle probe.}
\ifield{Level warrant}{The Procedure solution reads each brief for the decision it names, matches that decision against what each output reports, and reads the quantity, its units, and the deadline from the brief. Matching supplied outputs to stated needs is Understand over Conceptual knowledge. The Principle solution states that an obligation falling due on each decline admits only an analysis that can be produced for one applicant at the moment the decision is rendered, which rules out a quarterly refit and any attribution recomputed in batch over the portfolio, and that the attribution method and the reason vocabulary it maps onto must therefore be settled before the first application is scored, while the manager's quarterly obligation leaves the same analysis free to be produced after the fact.}
\anchors{Both stakeholders mapped to the correct output, with the quantity, its units, and the deadline stated from the brief.}{Both mapped correctly with one quantity stated without units or without its deadline.}{One or both mapped to the ROC comparison by default, or quantities named with no units.}
\panchors{States that a per-decline obligation admits only an analysis computable for one applicant at scoring time, and names the attribution method and its reason vocabulary as what must be settled before scoring begins.}{Answers that the officer needs the results sooner, or treats the deadline as a scheduling matter with no consequence for which analysis is admissible.}
\diagnostic{A student who maps the outputs correctly and reads the two deadlines as scheduling has learned the audience mapping as a matching exercise and has not acquired the stakeholder's obligation as a constraint on which analyses are available at all. That student selects an attribution method on fit and finds at deployment that it cannot be produced for a single decline. Re-teach by requiring the student to name, for each of the three supplied outputs, the earliest moment at which it can be produced for one applicant.}

\itier{\LvlB}{Use the completed model comparison, the attribution table, the calibration plot, the Regulation B extract, and the two briefs.}
\probe{Procedure}{Produce two one-page briefs from the same result set, one for the compliance officer and one for the portfolio manager, each stating the estimate that stakeholder needs, its uncertainty in that stakeholder's units, the decision it supports, and the analysis chosen for that audience with the reason for choosing it.}
\probe{Principle}{The compliance brief must state up to four principal reasons for a decline. Someone proposes to generate those reasons from the gradient-boosted model's attribution values. Name the property those reasons must have for the notice to be defensible, and state what an applicant who acted on the stated reasons and reapplied would observe if that property fails.}
\ifield{Evidence required}{The two briefs and a written answer to the Principle probe.}
\ifield{Level warrant}{The Procedure solution takes one result set and selects, for the portfolio manager, the calibrated default rate by band with its interval expressed as expected loss in dollars at the portfolio volume, and for the compliance officer, the per-applicant attribution with the share of declines it covers; it then states for each audience why that analysis was used and what the other audience's output would fail to supply. Applying the concept of audience-determined reporting to a supplied result is Apply over Conceptual knowledge. The Principle solution states that the reasons must be faithful to the model's decision, so that reversing a named factor reverses the decline, and that an applicant who raises the named factor and is declined again exposes the failure and the lender to the compliance finding.}
\anchors{Both briefs report the estimate that stakeholder needs, in that stakeholder's units, with uncertainty carried through, and each states the analysis chosen and the reason for it.}{Both briefs are produced and one omits uncertainty or reports the estimate in the analyst's units.}{One document is produced for both audiences, or the two briefs differ only in wording.}
\panchors{Names fidelity of the reason codes to the model's decision, stated as reversibility, and describes the reapplication outcome when it fails.}{Answers that the attribution method explains the model, or restates the four-reason limit with no property the reasons must satisfy.}
\diagnostic{A student who writes two adequate briefs and accepts any attribution method for the notice is reading an attribution as a description of how the model behaved and has not acquired the adverse action reason as a claim to the applicant about what would have reversed the decline. That student issues notices naming factors an applicant can change with no effect on the outcome. Re-teach with a case in which the named factor is improved and the model's decision does not move.}

\itier{\LvlC}{A revised estimate of the cutoff change's effect on portfolio loss is 0.9 percentage points with a 95 percent interval of minus 0.2 to 2.0. The portfolio manager's stated decision threshold is a 0.5-point reduction, and the decision is due in four days.}
\probe{Procedure}{Appraise what the result licenses, then produce the communication to the portfolio manager stating the recommendation, the decision-relevant uncertainty expressed against the 0.5-point threshold, the cost of deciding now compared with the cost of waiting, and the additional evidence that would change the recommendation together with the time required to obtain it.}
\probe{Principle}{The manager asks for the result to be reported as a 0.9-point reduction with the interval omitted, on the ground that the interval will confuse the board. State what the board loses for the decision it must make, and give the case in which reporting the point estimate alone is defensible.}
\ifield{Evidence required}{The written communication with recommendation, uncertainty statement, wait-cost comparison, and the evidence that would change the recommendation with its lead time, and a written answer to the Principle probe.}
\ifield{Level warrant}{The Procedure solution compares the interval against the 0.5-point threshold, finds that the interval spans it, states the recommendation with the portion of the interval falling on each side, prices four days of delay against the expected loss reduction at the portfolio volume, and names the evidence that would narrow the interval with its lead time. Judging what the evidence supports and defending a recommendation against a stated criterion is Evaluate over Conceptual knowledge. The Principle solution states that the board's decision is a comparison against 0.5, that an interval spanning 0.5 is the fact the decision turns on, and that the point estimate alone is defensible when the entire interval falls on one side of the threshold, because every value it contains yields the same decision.}
\anchors{The recommendation is stated, the uncertainty is expressed against the 0.5-point threshold, the cost of waiting is quantified against the cost of deciding now, and the evidence that would change the recommendation is named with a lead time.}{Recommendation and uncertainty are stated, and the wait-cost comparison is asserted without figures or the additional evidence is named without a lead time.}{The recommendation rests on the point estimate, or the interval is reported with no reference to the threshold.}
\panchors{Identifies the threshold comparison as the decision content, states that the interval spans it, and gives the one-sided-interval case as the defensible use of a point estimate.}{Argues that uncertainty must always be reported, or agrees to drop the interval to simplify the message.}
\diagnostic{A student who writes a defensible recommendation and defends interval reporting as a general rule has acquired a reporting convention and has not acquired the decision threshold as the object that makes uncertainty relevant. That student buries decision-relevant uncertainty in an appendix and reports intervals where nothing turns on them. Re-teach by presenting one interval against two thresholds, one inside it and one outside it.}

\ifield{AI-use condition}{Learner mode at the \LvlA{} tier. Production mode at the \LvlB{} and \LvlC{} tiers. Generative tools draft stakeholder briefs that carry the analyst's units and hedging language unchanged across audiences, drop the interval when asked to make the message clear, and assert regulatory particulars (the number of principal reasons, the notice deadline, the covered decisions) that the supplied Regulation B extract does not state. The student checks every regulatory claim in a tool-drafted brief against the supplied extract and records each correction, and confirms that the estimate and its interval survive the rewrite in the stakeholder's units. At the \LvlC{} tier the student names one place where the tool's draft removed decision-relevant uncertainty.}
\end{instrument}

\subsection{Data}
\label{sec:A3_S3}

This sub-area covers the data a project uses: the evaluation and
acquisition of a source, the legal and ethical frameworks that govern its
management, and the record of where it came from and what was done to it.
The \LvlA{} band asks the student to read a codebook, a consent form, and
a data citation correctly and to say what each document fixes. The
\LvlC{} band asks the student to design an acquisition plan, determine
whether a proposed reuse is permitted, and produce a release record a
stranger can act on. The misconception that most often survives
instruction is that \emph{clean}, \emph{anonymous}, and \emph{cited} are
properties of a file. Each holds only against a stated question, a named
recipient, and a fixed snapshot.

\subsubsection{Outcome matrix}
\label{sec:A3_S3_matrix}

\begin{landscape}
\footnotesize
\begin{longtable}{E S S S}
\caption{Student learning outcomes for Data.}
\label{tab:A3_S3}\\
\toprule
\textbf{Element of the taxonomy} & \textbf{\LvlA} & \textbf{\LvlB} & \textbf{\LvlC} \\
\midrule
\endfirsthead
\multicolumn{4}{l}{\footnotesize\itshape Table \thetable\ continued from the previous page.}\\
\toprule
\textbf{Element of the taxonomy} & \textbf{\LvlA} & \textbf{\LvlB} & \textbf{\LvlC} \\
\midrule
\endhead
\midrule
\multicolumn{4}{r}{\footnotesize\itshape Continued on the next page.}\\
\endfoot
\bottomrule
\endlastfoot

\elem{Data acquisition}{A3\_S3\_E01} &
Classify the fields of a data set as identifier, coded category, or measurement against its codebook, and list every value the codebook defines as missingness, naming the field each code appears in. \bl{Understand}{Conceptual} &
Execute a cleaning pipeline that deduplicates on a declared key, coerces field types, recodes sentinel values to missing, and normalizes free-text categories against a controlled vocabulary, reporting row counts and per-field missingness before and after each step. \bl{Apply}{Procedural} &
Design an acquisition plan for a stated project question under cost and schedule constraints, and defend the source chosen against the fields the estimand requires, the cleaning burden its documented defects impose, and the use restrictions its delivery terms carry. \bl{Create}{Conceptual} \\
\midrule

\elem{Data governance}{A3\_S3\_E02} &
Classify a data collection under the statutory regime governing its analytic use or state that no regime applies, quoting the field or condition that decides the classification, and name the authorization that use would require. \bl{Understand}{Conceptual} &
Apply a published de-identification rule to a record-level file, stating the treatment given to each identifier category, and report the smallest equivalence class on the retained quasi-identifiers and the count of records in classes of size one. \bl{Apply}{Procedural} &
Appraise a proposed secondary use against the consent scope, the governing regime, and the residual re-identification risk, and defend a determination whose conditions are written as clauses an auditor could check. \bl{Evaluate}{Conceptual} \\
\midrule

\elem{Data provenance and citation}{A3\_S3\_E03} &
Identify which mandatory properties of a citation standard a published data citation supplies, and state whether its identifier resolves to one version of the data set or to the concept record covering all versions. \bl{Remember}{Factual} &
Trace a reported column of a derived table back to its source fields, recording at each step the code identifier, the input and output checksums, and the row count. \bl{Analyze}{Procedural} &
Construct a provenance and citation record for a released data set, reconciling the license terms of its sources, and justify each element against a later reader who cannot contact the authors. \bl{Create}{Metacognitive} \\

\end{longtable}
\end{landscape}

\subsubsection{Assessment instruments}
\label{sec:A3_S3_assess}

All three instruments run against one project data set the student carries
through the sub-area: a clinic visit extract with its codebook, the
consent form under which it was collected, and the repository of scripts
that process it. Students may consult the codebook, the applicable
regulatory text, and the DataCite and W3C PROV specifications at every
tier; generative tools are excluded at the \LvlA{} tier, where the
unaided statement is scored, and permitted at the \LvlB{} and \LvlC{}
tiers against the verification record specified in each instrument.

\begin{instrument}{A3\_S3\_E01 \textbullet\ Data acquisition}
\ifield{Target}{The Data acquisition row of Table~\ref{tab:A3_S3}.}
\ifield{Materials supplied}{A raw extract of 12,000 clinic visit records with 18 fields; its codebook, which defines the sentinel codes $-9$ (refused), $-8$ (do not know), and 999 (not applicable); a controlled list of site names; a stated project question (the 30-day follow-up rate across a clinic network); a fixed acquisition budget of 8,000 dollars; and one-page descriptions of three candidate sources with their delivery terms and the use restrictions each set of terms imposes.}

\itier{\LvlA}{The codebook and a 200-record sample of the extract. Work from these two documents alone.}
\probe{Procedure}{Classify each of ten named fields as identifier, coded category, or measurement, and list every value appearing in the sample that the codebook defines as missingness, naming the field each code belongs to.}
\probe{Principle}{The field \texttt{days\_to\_followup} carries $-9$ in 14 percent of rows. A colleague proposes recoding $-9$ to zero so the column can be averaged. State what the resulting mean would estimate, give the direction and the approximate size of its departure from the follow-up time, and name the quantity that is still estimable from the sample.}
\ifield{Evidence required}{A one-page classification table with the missingness codes listed per field, and a written answer to the Principle probe naming the estimand in each case.}
\ifield{Level warrant}{The Procedure solution matches each field against the definitions of the three field roles and copies the sentinel list out of the codebook; classification against supplied definitions is Understand over Conceptual knowledge. The Principle solution states that $-9$ is a label on a nominal scale carrying no position on the day axis, that recoding it to zero produces a mixture of measured follow-up times with a mass of non-response at zero, that the mean is pulled toward zero by roughly the missingness rate times the respondent mean, and that the estimable quantity is the mean follow-up among respondents, which requires an assumption about why the 14 percent refused.}
\anchors{All ten fields classified correctly and every missingness code listed with its field.}{Eight or nine fields classified correctly, or all ten correct with one missingness code omitted.}{Fewer than eight fields correct, or sentinel codes recorded as measurements.}
\panchors{Names the recoded mean as a mixture, signs its departure toward zero, ties the size to the missingness rate, and identifies the respondent mean as what remains estimable.}{Says the recoding is wrong because $-9$ means refused, with no statement of what the resulting number estimates.}
\diagnostic{A student who lists the sentinel codes correctly and cannot say what the recoded mean estimates is reading the codebook as a lookup table and has not connected the coding convention to an estimand. Re-teach the difference between a measurement scale and a response-status code before the cleaning pipeline, because this student accepts any numeric column that runs.}

\itier{\LvlB}{The full 12,000-record extract, its codebook, and the controlled site list.}
\probe{Procedure}{Execute a cleaning pipeline that deduplicates on a stated key, coerces the date and numeric fields, recodes every sentinel value to missing, and maps the free-text site field onto the controlled list; report row counts and per-field missingness before and after each step.}
\probe{Principle}{Deduplicating on \texttt{patient\_id} and deduplicating on the pair (\texttt{patient\_id}, \texttt{visit\_date}) leave different row counts. Without running either, state what one row represents under each key, state which patients receive extra weight when a follow-up rate is computed over the visit-level table, and give the condition on the data that decides whether that weighting raises or lowers the rate relative to the per-patient value.}
\ifield{Evidence required}{Executable code, the cleaned file, the before-and-after accounting table, and a written answer naming the unit of analysis under each key, the patients carrying extra weight, and the condition that signs the effect.}
\ifield{Level warrant}{The Procedure solution loads the extract, applies the sentinel map field by field, casts dates and numerics with a recorded count of failed casts, joins the site field to the controlled list, resolves duplicates on the declared key, and emits the before-and-after table; a defined multi-step procedure carried out on supplied data sits at Apply over Procedural knowledge. The Principle solution states that \texttt{patient\_id} makes the row a patient and discards repeat visits, weighting every patient equally, and that the pair makes the row a visit, so a rate computed over visit rows weights each patient by their visit count and gives frequent attenders extra weight. It then states that the grain fixes the weighting and does not by itself fix the direction: the visit-weighted rate exceeds the per-patient rate when follow-up is positively associated with visit count, falls below it when the association is negative, and agrees with it when there is none. A patient with one followed visit and a patient with ten unfollowed visits give a per-patient rate of one half against a visit-weighted rate of one eleventh, and exchanging the two outcomes reverses the comparison, so the answer must be stated conditionally on that association.}
\anchors{The pipeline runs end to end, the deduplication key is declared, every sentinel the codebook lists is recoded, the site field maps onto the controlled list, and the before-and-after counts and missingness rates are reported for each step.}{The pipeline runs and one class of defect is untreated, such as sentinels retained as numbers or the site field left as free text, with the before-and-after table still reported.}{No before-and-after accounting is produced, or sentinel values survive as numeric values in an analyzed column.}
\panchors{Names patient and visit as the two units, identifies frequent attenders as the patients carrying extra weight in the visit-level rate, and signs the effect conditionally on the association between visit count and follow-up.}{Reports the two row counts with no unit of analysis named, argues that the larger row count is preferable because it retains more data, or asserts an unconditional direction for the visit-level rate.}
\diagnostic{A student who cleans the file correctly and cannot name the unit of analysis each key implies is treating deduplication as row removal and does not hold it as the decision that fixes what a row means. A student who names the units and then signs the effect unconditionally has confused the weighting the grain imposes with the direction the data decide, and the repair for both is a unit-of-analysis exercise on this same extract, computing the rate under each key for two subsets whose visit counts and follow-up run in opposite directions.}

\itier{\LvlC}{The project question, the 8,000 dollar budget, and the three source descriptions: a partner health system extract released under a data use agreement with a six-week review, whose terms bar redistribution of record-level data and require the partner to approve any publication; a commercial claims panel covering insured encounters only, licensed for internal analysis with publication limited to aggregates of at least 50 encounters; and a prospective phone survey the team can field at a stated cost per completed interview, with no restriction beyond the consent language the team writes.}
\probe{Procedure}{Design an acquisition plan naming the source or combination chosen, the fields to be requested, the cleaning steps the documented defects of that source require, the schedule against the budget and the six-week review, and the use restrictions the chosen terms place on the planned analysis and on what the project may publish.}
\probe{Principle}{A vendor certifies a delivered file as analysis-ready under four published checks: declared types, value ranges, referential integrity against the code tables, and completeness against the delivery manifest. Someone proposes dropping the cleaning steps from your plan on the strength of that certificate. Name what all four checks compare the file against, state the property of the delivery that no comparison of that kind can test, and say what the vendor would have had to be told about this project before the certificate could bear on it.}
\ifield{Evidence required}{A one-page acquisition plan with source, fields, cleaning steps, schedule, cost, and the use restrictions carried forward from the chosen terms, and a written answer naming what the four checks compare the file against, the property they leave untested, and the information the vendor would need before certifying fitness.}
\ifield{Level warrant}{The Procedure solution has no unique answer: the student prices the survey per completed interview against the budget, weighs the six-week review against the delivery deadline, notes that the claims panel records an encounter only when it is billed, tests each candidate's use restrictions against the planned output and finds that the claims aggregate floor of 50 encounters forbids the per-clinic rates the question asks for while the partner agreement forbids the record-level supplement a combination would require, and may still combine the partner extract with a claims supplement while writing the cleaning steps the restricted field set forces; producing a defensible design under cost, schedule, and use-restriction constraints sits at Create over Conceptual knowledge. The Principle solution observes that all four checks compare the delivered file against declarations that travel with the delivery, its declared schema, its code tables, and its manifest, so the certificate establishes internal conformance and complete transmission; it states that no comparison internal to a delivery can test whether the records present are the records the estimand requires; and it states that the vendor would have had to hold the estimand, the target population, and the follow-up window before a certificate could speak to fitness, which is why a claims file that records an encounter only when it is billed passes all four checks while omitting self-pay and out-of-network follow-up visits and lowering the measured rate.}
\anchors{The plan is executable within the budget and the review schedule, the source choice is tied to the fields the question requires, each cleaning step maps to a documented defect of the chosen source, and the use restrictions of the chosen terms are stated with their effect on the planned output.}{The plan is executable and the cleaning steps are generic, or the schedule ignores the six-week review, or the use restrictions are listed with no effect on the output stated.}{The plan restates the \LvlB{} pipeline, or selects a source with no reference to the budget, the schedule, or the question.}
\panchors{Identifies all four checks as comparisons internal to the delivery, states that coverage of the events the estimand requires is untested by any of them, and names the estimand and the target population as what the vendor would need.}{Argues that cleaning is always required, accepts the certificate as sufficient, or lists defects with no account of what the checks compare the file against.}
\diagnostic{A student who produces a defensible acquisition plan and accepts an analysis-ready certification holds validation as a property of the file and does not hold it as a property of the file measured against a question. That pattern produces clean data sets that answer a question the project did not ask, and the repair is to require a written estimand before any source is contacted.}

\ifield{AI-use condition}{Learner mode at the \LvlA{} tier, where the unaided classification and written answer are scored. Production mode is permitted at the \LvlB{} and \LvlC{} tiers. Code assistants reliably produce cleaning pipelines that run and change the sample silently: \texttt{drop\_duplicates()} called with default arguments and no declared key, \texttt{to\_numeric} with coercion turning sentinel and malformed values into missing with no count recorded, and \texttt{dropna()} applied to the whole frame. The student submits a verification record giving the row count and per-field missingness after every step, produced by code the student wrote, together with one field recoded by hand on 20 rows and compared against the generated output. At the \LvlC{} tier the student names one specific limitation of the tool's proposed plan, such as a source whose use restrictions forbid the output the project question requires.}
\end{instrument}

\begin{instrument}{A3\_S3\_E02 \textbullet\ Data governance}
\ifield{Target}{The Data governance row of Table~\ref{tab:A3_S3}.}
\ifield{Materials supplied}{Four one-paragraph descriptions of data collections with their field lists (a hospital encounter extract, a university registrar file, a customer panel of EU residents, and a public census table); a record-level file of 3,000 patient records carrying names, dates of service, five-digit ZIP codes, and ages up to 94; the consent form under which those records were collected; the institution's data classification policy; and a written proposal for a secondary use of the file.}

\itier{\LvlA}{The four collection descriptions and their field lists.}
\probe{Procedure}{Classify each collection under HIPAA, FERPA, GDPR, or none of the three, quote the field or condition that triggers the regime you assign, and name the authorization an analytic use would require: IRB approval, a limited data set under a data use agreement, a directory-information exception, or a lawful basis under Article 6.}
\probe{Principle}{The census table carries no regime and no identifiers. A team plans to link it to the customer panel on ZIP code, age band, and sex. State whether the linked file inherits any obligation, name the property of the linked records that decides the question, and say what would have to be true of the census margins for the link to raise risk above either input.}
\ifield{Evidence required}{A four-row classification table with the triggering field quoted and the authorization named, and a written answer to the Principle probe naming the deciding property.}
\ifield{Level warrant}{The Procedure solution matches each description against the trigger conditions of the three regimes: protected health information held by a covered entity, education records held by a funded institution, personal data of EU data subjects. Classifying supplied cases against stated criteria is Understand over Conceptual knowledge. The Principle solution states that obligation follows the identifiability of a person in the record set at hand, that the panel's obligations survive the join, and that the ZIP-age-sex triple raises risk when the census margins are thin enough for a cell to contain one person, the same mechanism as the 1997 re-identification of a named individual from an anonymized hospital release linked to a voter roll on five-digit ZIP code, date of birth, and sex.}
\anchors{All four classified correctly, each with the triggering field quoted and the required authorization named.}{Three of four correct, or all four correct with one authorization missing or misnamed.}{Two or fewer correct, or regimes assigned with no triggering field quoted.}
\panchors{States that identifiability in the linked record set decides the obligation, keeps the panel's obligations attached after the join, and names small margin cells on the quasi-identifier triple as the mechanism.}{Answers that the census table is public so the linked file is unregulated, or that the join is safe because no direct identifiers appear.}
\diagnostic{A student who assigns the four regimes correctly and treats a link with public data as risk-free holds governance as a label attached to a file at collection and does not treat it as a consequence of who can be singled out in the data at hand. Re-teach with the ZIP, birth date, and sex linkage result before the class combines any two sources.}

\itier{\LvlB}{The 3,000-record patient file and a plan to share it with an outside collaborator who is not a covered entity.}
\probe{Procedure}{Apply the HIPAA Safe Harbor rule to the file: state the treatment applied to each of the 18 identifier categories, produce the de-identified file, then group on the retained quasi-identifiers and report the smallest equivalence class size and the number of records sitting in classes of size one.}
\probe{Principle}{A previous release of this file satisfied Safe Harbor and left 214 records in classes of size one. State what satisfying the rule establishes about such a release and what it leaves open, and name the condition under which the Expert Determination pathway would reach a different conclusion on those same records.}
\ifield{Evidence required}{An identifier-by-identifier treatment table, the de-identified file, the equivalence class report, and a written answer distinguishing the two de-identification pathways.}
\ifield{Level warrant}{The Procedure solution walks the 18 categories against the schema, removes names and account and device identifiers, truncates ZIP to three digits and zeroes the prefixes whose three-digit population falls below 20,000, reduces dates finer than the year, caps ages above 89 into a single category, then groups on the retained fields and counts class sizes; applying a fixed rule to a supplied file is Apply over Procedural knowledge. The Principle solution states that Safe Harbor is an enumerated list whose satisfaction discharges the regulatory obligation and issues no bound on this file's residual risk, and that Expert Determination evaluates risk against the external data an anticipated recipient holds, which can license finer fields for a trusted recipient and can require suppression beyond Safe Harbor for the 214 singletons when a matching public register exists.}
\anchors{All 18 categories addressed with the treatment stated for each, the de-identified file produced, and the class-size statistics reported.}{The file is produced with one or two categories mishandled, such as ZIP truncated without the population rule or ages above 89 retained, and the class statistics are reported.}{Direct identifiers survive in the released file, or no class-size statistics are reported.}
\panchors{States that rule compliance discharges the obligation and issues no risk bound, and that Expert Determination assesses risk against a named recipient's external data.}{Asserts the file is anonymous because Safe Harbor was satisfied, or describes Expert Determination only as an alternative that requires hiring an expert.}
\diagnostic{A student who executes Safe Harbor correctly and reads compliance as anonymity has learned the 18 categories as a checklist and does not hold re-identification risk as a quantity that depends on the recipient and the external data available to them. That student releases singleton records under a compliant label, and the repair is to require an equivalence-class report against a named adversary on every release.}

\itier{\LvlC}{The consent form, the collected file, and a proposal to reuse the records to train a predictive model for operational deployment in the clinic network.}
\probe{Procedure}{Appraise the proposed reuse against the consent scope, the governing regime, and the residual re-identification risk measured at the \LvlB{} tier, and produce a written determination that proceeds, proceeds under stated conditions, or stops, with every condition written as a clause an auditor could check.}
\probe{Principle}{Your determination allows the reuse and the model is trained. A member of the cohort then exercises a right of erasure. State what erasure requires here beyond deleting the row, and name the design decision taken before training that fixes how expensive the answer is.}
\ifield{Evidence required}{A signed determination citing the consent language, the regulatory provision, and the risk evidence, with auditable conditions, and a written answer to the Principle probe naming the pre-training decision.}
\ifield{Level warrant}{The Procedure solution reads the consent form for its purpose limitation, tests whether operational deployment falls inside that purpose, checks the reuse against the regime (secondary research use, a waiver of consent under 45 CFR 46.116, or a change of lawful basis under GDPR), weighs the singleton count from the \LvlB{} tier, and writes enforceable conditions; judging a proposal against several criteria and defending the verdict is Evaluate over Conceptual knowledge. The Principle solution states that the trained model is a derived artifact of the erased record, that deleting the row leaves that record's contribution in the weights and in any cached feature store, that discharging the right therefore requires retraining or a documented argument that the contribution is unrecoverable, and that the cost is fixed by whether training was sharded so that one shard can be retrained and by whether a subject-to-artifact index was maintained.}
\anchors{The determination cites the consent language, the regulatory provision, and the risk evidence, and its conditions are written as clauses an auditor could check.}{The determination reaches a defensible outcome and its conditions are written as intentions an auditor cannot check.}{The determination rests on the value of the research or on the absence of direct identifiers.}
\panchors{Extends erasure to derived artifacts including model weights and cached features, and names a pre-training decision (sharded training, a subject-to-artifact index, retention limits on intermediates) that fixes the cost.}{Treats erasure as deletion of the row, or asserts that a trained model contains no personal data.}
\diagnostic{A student who writes an auditable determination and treats erasure as a row deletion holds governance as an admission gate at the start of a project and does not hold it as a standing constraint on the artifacts the project produces. That student builds pipelines whose obligations cannot be discharged later, and the repair is to require a subject-to-artifact map in the project plan before any training run.}

\ifield{AI-use condition}{Learner mode at the \LvlA{} tier, where the unaided classification and written answer are scored. Production mode is permitted at the \LvlB{} and \LvlC{} tiers. Generative tools produce confident compliance text with fabricated and misnumbered authority: invented CFR sections and GDPR article numbers, GDPR language applied to a US registrar file, HIPAA language applied to an entity that is not covered, and the assertion that deleting names makes a file anonymous. The student owes a verification record in which every regulatory citation is checked against the published text, with the section number and the quoted sentence recorded, and every de-identification claim is checked by an equivalence-class computation the student ran. At the \LvlC{} tier the student names one specific error in the tool's determination, such as a cited provision that does not apply to this entity type.}
\end{instrument}

\begin{instrument}{A3\_S3\_E03 \textbullet\ Data provenance and citation}
\ifield{Target}{The Data provenance and citation row of Table~\ref{tab:A3_S3}.}
\ifield{Materials supplied}{A published figure with the data citation printed beneath it; the DataCite list of mandatory properties; a derived analysis table; a git repository containing the three scripts that produced it; the raw source files with their recorded SHA-256 checksums; and three source data sets carrying different license texts, one of them share-alike and one of them non-commercial.}

\itier{\LvlA}{The published figure, its printed data citation, and the DataCite mandatory property list.}
\probe{Procedure}{Identify which of the mandatory properties (Identifier, Creator, Title, Publisher, PublicationYear, ResourceType) the citation supplies, quoting the text that supplies each, and state whether the identifier given resolves to one version of the data set or to the concept record covering all versions.}
\probe{Principle}{A reader resolves the identifier, downloads the exact deposited version the authors analyzed, runs the paper's published code, and still obtains different numbers. State what remains unfixed once the version is pinned, say which of those things the reader can establish from the deposit alone, and name the one the authors had to record while the analysis ran.}
\ifield{Evidence required}{A property-by-property check with the supplying text quoted, a classification of the identifier with the evidence for it, and a written answer to the Principle probe.}
\ifield{Level warrant}{The Procedure solution compares the citation string field by field against the six mandatory properties and inspects the identifier form, using the deposit pattern in which a concept record redirects to the newest version; matching a supplied string against a named standard is settled by lookup, so the tier sits at Remember over Factual knowledge, which is what the \LvlA{} band claims. The Principle solution states that pinning the version fixes the input bytes and leaves the transformation and the state of the run unfixed, that the reader can confirm the input bytes by recomputing the deposit's checksum and can recover the transformation only if the code carries its own identifier, and that seeds, package versions, and the platform arithmetic are properties of the run that appear nowhere in the deposit and had to be written down while the analysis ran.}
\anchors{Every mandatory property is judged present or absent with the supplying text quoted, and the identifier is classified as version-specific or concept-level with evidence.}{One property misjudged, or the identifier classified with no evidence quoted.}{The citation judged complete or incomplete with no property-by-property check.}
\panchors{Separates the identity of the deposited bytes from the transformation applied to them and from the state of the run, and assigns seeds and package versions to a record made at run time.}{Answers that the data changed, or claims that a version identifier would make the analysis reproducible.}
\diagnostic{A student who checks the citation against the standard and expects a version identifier to deliver reproducibility holds citation as a credit convention and has not separated the identity of a data set from its state. Re-teach the difference between a persistent identifier and a processing record before the lineage exercise, because this student deposits a cleaned file under the raw file's citation.}

\itier{\LvlB}{The derived analysis table, the repository containing the three scripts, and the raw source files with their recorded checksums.}
\probe{Procedure}{Trace one reported column of the analysis table back to its source fields, recording for each step the script and function, the commit hash, the input and output file checksums, and the row count, and present the chain as a W3C PROV entity-activity-agent sequence or an equivalent table.}
\probe{Principle}{One step reads a lookup file that sits outside version control and is refreshed weekly. State what that fact breaks in the chain you produced, and say whether recording the checksum of that file as it stands today repairs it.}
\ifield{Evidence required}{The completed chain with hashes, checksums, and row counts, the recomputed value of the reported column, and a written answer to the Principle probe.}
\ifield{Level warrant}{The Procedure solution locates the column in the analysis table, reads the producing script backward through the repository, records the commit hash for each script path, recomputes the checksum of each input and output, records the row count at each stage, and assembles the sequence; decomposing an artifact into the activities and agents that produced it, and attributing each link to recorded evidence, is Analyze over Procedural knowledge. The Principle solution states that a provenance chain is a claim that a past run can be recovered, that an unversioned weekly file leaves one activity's input unrecoverable so the chain documents a path that cannot be rerun, and that a checksum computed today certifies today's content and establishes nothing about the content read at run time; the repair is to archive that file version alongside the run or to store it by content address from this point forward.}
\anchors{Every step from source field to reported column is recorded with script, commit hash, input and output checksums, and row count, and the chain reproduces the reported value.}{The chain is structurally complete with one class of evidence missing, commit hashes or checksums, and the reported value is reproduced.}{The chain names scripts with no identifiers, or the reported value is not reproduced.}
\panchors{States that the unversioned input makes the run unrecoverable and that a present-day checksum certifies present content while establishing nothing about run-time content.}{Proposes recording today's checksum as the repair, or dismisses the file as unimportant because it is a lookup table.}
\diagnostic{A student who assembles a complete lineage chain and accepts a current checksum as the repair is recording provenance as a description of what exists and does not hold it as evidence that a past run can be recovered. That student produces complete-looking chains around unpinned inputs, and the repair is a rerun exercise against an archived snapshot that returns a different value.}

\itier{\LvlC}{A data set assembled from the three supplied sources, to be released with a paper under a stated deadline.}
\probe{Procedure}{Construct the release record: DataCite metadata with a version identifier; per-source citation, license terms, and the redistribution permission that supports this release; the collection protocol for each source; the processing history from raw file to released file with a code identifier for every step; and a datasheet section stating the population the file covers and the uses it does not support.}
\probe{Principle}{A reader three years from now reproduces your headline number and obtains a value four percent lower. Name the item in your record that decides whether the difference is their error or a change in the inputs, and state what you would have had to record at release time that cannot be added afterward.}
\ifield{Evidence required}{The complete release record, a license reconciliation showing which source terms govern the released file, and a written answer to the Principle probe naming the deciding item and the state that cannot be recorded after the fact.}
\ifield{Level warrant}{The Procedure solution reconciles three license texts against the redistribution this release requires, since the share-alike source can force the license of the released file and the non-commercial source can force exclusion or release as a derived aggregate, then assembles the metadata, writes the processing history against the repository, and states the scope limits; producing an artifact with no unique correct form under competing constraints is Create, and deciding what an absent reader will not know about the author's own procedure is a judgment about the limits of the author's tacit knowledge, which places the outcome over Metacognitive knowledge. The Principle solution names the released file's checksum together with the recorded value of the headline number and the environment identity (container digest and package versions) as the discriminator, and states that the run-time state cannot be reconstructed later, because a reconstruction is a claim about the past that the record itself was supposed to carry.}
\anchors{The record carries the version identifier, the per-source license reconciliation with the redistribution basis stated, the collection protocols, a step-by-step processing history with code identifiers, and a stated scope limit.}{The record is complete except for the license reconciliation or the code identifiers, and the processing history is present.}{Sources are listed with no license terms, or the processing history is a prose summary with no step identifiers.}
\panchors{Names the released-file checksum with the recorded headline value and the environment identity as the discriminator, and states that run-time state cannot be added after release.}{Proposes recomputing the number now to settle the dispute, or asserts that the reader made an error.}
\diagnostic{A student who assembles a complete release record and cannot say which item settles a later discrepancy is producing metadata to satisfy a submission requirement and has not modeled the reader who cannot ask a question. That pattern yields records that are complete and useless under dispute, and the repair is a blind reproduction exercise run against another team's release record.}

\ifield{AI-use condition}{Learner mode at the \LvlA{} tier, where the unaided property check and written answer are scored. Production mode is permitted at the \LvlB{} and \LvlC{} tiers. Generative tools fabricate data citations: they emit well-formed DOIs and repository landing pages that do not resolve, invent accession numbers and version tags, and, asked for a provenance chain, supply plausible commit hashes and checksums that were never computed. The student owes a verification record in which every identifier was resolved and its returned title and version recorded, every checksum was recomputed locally with \texttt{sha256sum} and the command output pasted, and every commit hash was confirmed with \texttt{git cat-file -e}. At the \LvlC{} tier the student names one specific fabrication or omission found in the tool's draft record.}
\end{instrument}

\subsection{Open Science by Design}
\label{sec:A3_S4}

Open Science by Design covers the conditions under which a computational
result can be produced again, the packaging that fixes those conditions,
and the interactive tools through which analyses are explored and
published. The Conceptual band asks the student to classify described
reruns, to read a Dockerfile against its build log, and to read a
notebook's execution record. The Advanced band asks the student to set the
tolerance that counts as agreement, to specify an image for platforms the
author does not control, and to decide whether an interactive tool may be
released. One misconception survives most instruction in this sub-area:
that reproducibility is supplied by a tool, so that a container or a
version-controlled notebook makes the work reproducible. Packaging records
which conditions were held fixed. Whether the finding holds when they
change is a separate question with separate evidence.

\subsubsection{Outcome matrix}
\label{sec:A3_S4_matrix}

\begin{landscape}
\footnotesize
\begin{longtable}{E S S S}
\caption{Student learning outcomes for Open Science by Design.}
\label{tab:A3_S4}\\
\toprule
\textbf{Element of the taxonomy} & \textbf{\LvlA} & \textbf{\LvlB} & \textbf{\LvlC} \\
\midrule
\endfirsthead
\multicolumn{4}{l}{\footnotesize\itshape Table \thetable\ continued from the previous page.}\\
\toprule
\textbf{Element of the taxonomy} & \textbf{\LvlA} & \textbf{\LvlB} & \textbf{\LvlC} \\
\midrule
\endhead
\midrule
\multicolumn{4}{r}{\footnotesize\itshape Continued on the next page.}\\
\endfoot
\bottomrule
\endlastfoot

\elem{Reproducibility, replicability, repeatability}{A3\_S4\_E01} &
Distinguish repeatability, reproducibility, and replicability as properties of a rerun, naming which of data, code, analyst, and instrument each holds fixed, and state whether the computational or the metrological definitions govern a given usage. \bl{Understand}{Conceptual} &
Diagnose a divergence between a published result and a rerun of its deposited artifacts, attributing the gap to named sources by varying one factor at a time, and produce a rerun that agrees with the publication within a stated tolerance. \bl{Analyze}{Procedural} &
Appraise separately whether the available evidence supports repeatability, reproducibility, and replicability of a finding, and defend each verdict against effect heterogeneity, an underpowered replication, and a difference of estimand, naming the evidence any undetermined verdict requires. \bl{Evaluate}{Conceptual} \\
\midrule

\elem{Containers}{A3\_S4\_E02} &
Explain what each instruction of a container build file contributes to the resulting image, and identify the instructions whose resolved contents can differ between two builds of the same file, naming the component each one resolves. \bl{Understand}{Conceptual} &
Implement a container build that pins its base image by digest and installs dependencies from a hash-locked file, and produce the analysis result on target platforms differing in architecture and runtime, reporting the image digest and the runtime used on each. \bl{Apply}{Procedural} &
Design a container specification for deployment targets that differ in architecture, privilege, and accelerator access under a stated archival requirement, and state the conditions of the running stack that no image fixes, giving a check that detects each. \bl{Create}{Conceptual} \\
\midrule

\elem{Interactive computing}{A3\_S4\_E03} &
Interpret the recorded execution counts of a notebook to reconstruct the order in which its cells ran, and identify every cell whose stored output a top-to-bottom rerun cannot reproduce, naming the binding responsible in each case. \bl{Understand}{Procedural} &
Execute a notebook headlessly under injected parameters with every generator seeded, and produce an output check that fails when a recorded result changes and passes on an unchanged rerun, stating its tolerance and the sanitization it applies. \bl{Apply}{Procedural} &
Audit an interactive analysis tool against a preregistered plan, decide whether it may be released and under what conditions, and specify an interaction record that makes every displayed result traceable to the control state that produced it. \bl{Evaluate}{Metacognitive} \\

\end{longtable}
\end{landscape}

\subsubsection{Assessment instruments}
\label{sec:A3_S4_assess}

All three instruments are administered against one supplied repository
together with its build logs, its execution logs, and its version control
history, all of which the student may inspect without limit. Registry
listings and the reference documentation of every tool named in a tier may
be consulted at every tier, the authors of the supplied work may not be
contacted, and the AI-use condition closing each instrument governs
generative tools tier by tier.

\begin{instrument}{A3\_S4\_E01 \textbullet\ Reproducibility, replicability, repeatability}
\ifield{Target}{The Reproducibility, replicability, repeatability row of Table~\ref{tab:A3_S4}.}
\ifield{Materials supplied}{A repository holding a Python analysis, an unpinned \texttt{requirements.txt}, and a manuscript reporting a treatment effect of 0.42; a log of a rerun on a second machine reporting 0.37; the code base and cohort description of an independent study on a new cohort reporting 0.11 with a 95\% interval of $[-0.05, 0.27]$; and a card describing four reruns.}

\itier{\LvlA}{Four reruns are described on the supplied card. (i) The original analyst reruns the deposited script on the same machine the next day. (ii) An independent team runs the deposited script on the deposited data on different hardware. (iii) An independent team collects a new cohort and writes its own code to test the same hypothesis. (iv) A second operator re-measures the same specimens on a second instrument in a second laboratory. Work from the descriptions alone.}
\probe{Procedure}{Classify cases (i) to (iii) as repeatability, reproducibility, or replicability under the NASEM 2019 definitions, and state which of data, code, analyst, and instrument is held fixed in each. For case (iv), state which vocabulary governs a measurement laboratory and which label case (iv) carries there.}
\probe{Principle}{Case (ii) succeeds and case (iii) fails. State what that pair implies about the original finding, and name two explanations for the pair that the evidence cannot exclude.}
\ifield{Evidence required}{A four-row table giving, for each case, the label, the factors held fixed, and the factors varied, with the governing vocabulary named for case (iv); and a written answer to the Principle probe.}
\ifield{Level warrant}{The Procedure solution matches each described rerun against the NASEM definitions and reads off which factors are held fixed, then recognizes that case (iv) is governed by ISO 5725, where a change of operator and instrument is called reproducibility and a fixed operator and instrument is called repeatability; matching cases against two stated definition sets is Understand over Conceptual knowledge. The Principle solution states that a successful case (ii) establishes only that the reported number follows from the deposited data and code, that a failed case (iii) is one new sample, and that an underpowered replication, effect heterogeneity across cohorts, a protocol difference in measurement, and a faithfully reproduced coding error all remain live.}
\anchors{Cases (i) to (iii) labelled correctly with the fixed and varied factors named for each, and case (iv) assigned to ISO 5725 with the correct label there.}{Cases (i) to (iii) correct with the fixed and varied columns incomplete, or case (iv) labelled by the computational vocabulary without noticing the conflict.}{Two or more of cases (i) to (iii) mislabelled, or the labels assigned from the word ``different'' in each description without reference to any definition.}
\panchors{States that case (ii) shows only that the number follows from the deposited data and code, and names at least two of underpower, effect heterogeneity, protocol difference, and a faithfully reproduced error as unexcluded.}{Reads the failed case (iii) as showing the original result is wrong, or reads the successful case (ii) as showing the finding holds.}
\diagnostic{A student who labels the four cases correctly and still reads a successful rerun as support for the finding holds the three words as a vocabulary list and has not attached each word to the inference it licenses. Re-teach with the reproducible-and-wrong case, a pipeline that reruns to the last bit and computes an estimand nobody wanted.}

\itier{\LvlB}{Use the supplied repository. Its rerun on a second machine returns 0.37 against the manuscript's 0.42. The repository contains an unseeded bootstrap and an unpinned scikit-learn requirement.}
\probe{Procedure}{Isolate the divergence by controlled reruns that change one factor at a time, report how much of the gap each source accounts for, and produce a rerun that agrees with 0.42 within a tolerance you state and justify.}
\probe{Principle}{A colleague proposes to close the gap permanently by hard-coding the seed that returns 0.42, noting that the manuscript's number then reproduces to the last digit on any machine. State what that choice does to the standing of 0.42 as an estimate, and state what a reader can no longer conclude from the second machine's 0.37.}
\ifield{Evidence required}{The isolation log, one row per controlled rerun naming the factor changed and the estimate returned; the passing rerun with its stated tolerance; the diff that closed the gap; and a written answer to the Principle probe.}
\ifield{Level warrant}{The Procedure solution holds the environment fixed and varies one factor at a time: rerun under the original library with the seed set, rerun under the new library with the seed set, and rerun under both libraries across many seeds. The seed component appears as spread across seeds and the library component appears as a shift of the whole spread, which decomposes an observed difference into named sources and sits at Analyze over Procedural knowledge. The Principle solution states that choosing the seed because it returns 0.42 selects the reported number from the estimator's Monte Carlo distribution on the basis of its value, so 0.42 stops being a draw from that distribution and the standard error printed beside it understates the variation the pipeline produces across seeds. It then states that the second machine's 0.37 is an unselected draw, so the gap between the two numbers mixes the search over seeds with the dependency difference the isolation runs found, and supports no conclusion about either.}
\anchors{The gap is decomposed into a seed component and a dependency component, each supported by an isolating run, and the rerun agrees with 0.42 within a tolerance that is stated and justified.}{The rerun agrees with the manuscript and only one of the two sources is isolated, or the tolerance is asserted without justification.}{Packages are pinned and a seed is fixed with no isolating run, or the gap is attributed to ``environment differences'' with no evidence.}
\panchors{States that choosing the seed because it returns 0.42 selects the estimate on its own value, so the reported number is no longer a draw from the estimator's sampling distribution, and that the second machine's 0.37 therefore cannot be read as a disagreement between the two environments.}{Defends hard-coding the seed as a sufficient remedy, or treats the reproduction of every digit as evidence that 0.42 is the estimate the pipeline supports.}
\diagnostic{A student who isolates the divergence and then defends a hard-coded seed treats bit-identity as the goal and has not separated the Monte Carlo error of the estimator from the error of the pipeline. Re-teach by having that student search the corrected pipeline for the largest and the smallest estimate a seed can return, then say which of the two a manuscript written under the colleague's rule would print.}

\itier{\LvlC}{The published finding, the independent study reporting 0.11 with an interval covering zero, both code bases, both cohort descriptions, and the rerun log are supplied. A journal asks for a verdict.}
\probe{Procedure}{Assign one verdict of supported, refuted, or undetermined to each of repeatability, reproducibility, and replicability. Cite for each the specific log line, lockfile entry, or cohort description that warrants it, name the evidence missing for any verdict recorded as undetermined, and state for the replication verdict whether the width and position of the reported interval and the two cohort descriptions leave an underpowered replication and effect heterogeneity as live explanations of the disagreement.}
\probe{Principle}{The original specification conditions on a covariate measured after treatment; the replication drops it. State whether the replication is a test of the original claim, and give the analysis that would settle whether the disagreement is about the population or about the estimand.}
\ifield{Evidence required}{A three-verdict memorandum with a citation attached to each verdict, the missing evidence named for any undetermined verdict, and the competing explanations of the disagreement weighed for the replication verdict, together with a written answer to the Principle probe.}
\ifield{Level warrant}{The Procedure solution reruns the deposited code on the deposited data and reads the rerun log for machine-to-machine stability, which settles repeatability; checks whether the deposited artifacts return 0.42 and whether the lockfile permits that check at all, which settles reproducibility; and compares the two cohort descriptions and the reported interval before assigning any replication verdict, which will normally be recorded as undetermined with the missing evidence named. The interval $[-0.05, 0.27]$ excludes 0.42 and covers zero, so the replication was precise enough to exclude the original estimate and too imprecise to separate a small effect from none: underpower does not account for the disagreement with 0.42, while a smaller effect in the new cohort remains a live explanation and the cohort descriptions carry the differences that would produce one. Assigning three separate verdicts against stated criteria, weighing the competing explanations of the disagreement, and refusing one verdict for want of evidence is Evaluate over Conceptual knowledge. The Principle solution states that conditioning on a post-treatment covariate induces collider bias and changes the estimand, that a study estimating a different quantity does not test the original claim, and that crossing the two specifications with the two data sets, four analyses in all, separates a population explanation from an estimand explanation.}
\anchors{Three verdicts assigned with a specific citation for each, any undetermined verdict accompanied by the evidence that would settle it, and the replication verdict weighed against underpower and against effect heterogeneity using the reported interval and the two cohort descriptions.}{Three verdicts assigned with citations for some, or the competing explanations named with no reference to the interval or the cohort descriptions, or the three verdicts merged into a single global verdict on the finding.}{One verdict reported, such as ``the study failed to replicate,'' with no separation of the three properties and no citation.}
\panchors{States that the post-treatment control makes the two specifications target different estimands, that a replication of a different estimand does not test the original claim, and proposes crossing specification with data set.}{Treats the numerical disagreement as decisive without examining the specifications, or names the specification difference without saying what it does to the estimand.}
\diagnostic{A student who assigns the three verdicts correctly and cannot say whether the replication tests the original claim is scoring replication on the agreement of two numbers and has not made the estimand the unit of comparison. Re-teach with a pair of studies whose point estimates agree while their specifications estimate different quantities.}

\ifield{AI-use condition}{Learner mode at the \LvlA{} tier, where the student's unaided classification and written answer are scored. Production mode at the \LvlB{} and \LvlC{} tiers. Generative tools return the ACM pre-2020 badging usage, the post-2020 usage, and the ISO 5725 metrology usage interchangeably, so their definitions of reproducibility and replicability invert between one answer and the next; they also attribute page numbers to the NASEM 2019 report that the report does not carry, and they produce ``reproducible'' rerun scripts that set \texttt{random.seed} while leaving \texttt{numpy}, the modelling framework, the estimator's \texttt{random\_state}, and \texttt{PYTHONHASHSEED} untouched. The student names the definitional source used and checks every definition against that source; at the \LvlB{} tier the student demonstrates that the seeding is complete by running twice in fresh processes and diffing the outputs; at the \LvlC{} tier the student names one specific error in the tool's proposed verdict.}
\end{instrument}

\begin{instrument}{A3\_S4\_E02 \textbullet\ Containers}
\ifield{Target}{The Containers row of Table~\ref{tab:A3_S4}.}
\ifield{Materials supplied}{A repository whose Dockerfile reads \texttt{FROM python:3.11-slim}, then \texttt{RUN apt-get update \&\& apt-get install -y libgomp1}, then \texttt{COPY . /app}, then \texttt{RUN pip install -r requirements.txt} against an unpinned requirements file, then \texttt{CMD}; the author's build log from fourteen months ago; a build log produced today; an arm64 laptop; a Slurm cluster with Apptainer and no root; and a GPU node with a fixed driver version.}

\itier{\LvlA}{The Dockerfile and the two build logs are supplied. Do not build the image.}
\probe{Procedure}{Explain what each instruction contributes to the image, and identify the two instructions whose resolved results differ between the fourteen-month-old log and today's log, naming the differing versions from the logs.}
\probe{Principle}{The image built today runs the analysis and prints the published number. State what that agreement does and does not establish about the environment, and name one component of the running stack that no image fixes on any host.}
\ifield{Evidence required}{An annotated Dockerfile with one line of commentary per instruction, a two-row table of the differing instructions with both resolved versions, and a written answer to the Principle probe.}
\ifield{Level warrant}{The Procedure solution reads each instruction against its documented effect: \texttt{FROM} selects a base image through a mutable tag, \texttt{RUN} executes at build time and commits a layer, \texttt{COPY} inserts the working tree and invalidates every layer after it, \texttt{CMD} names the default process. Diffing the two logs shows \texttt{apt-get} resolving a newer libgomp1 and \texttt{pip} resolving a newer scikit-learn. Reading instructions against documented behaviour and comparing two logs is Understand over Conceptual knowledge. The Principle solution states that one agreeing number is one run of one code path on one host, and names the shared host kernel, the CPU instruction set and the BLAS kernels dispatched from it, or the GPU driver as lying outside any image.}
\anchors{Every instruction's contribution stated correctly, both differing instructions identified, and both resolved versions named from the logs.}{Instruction contributions correct and one differing instruction identified, or both identified without the version numbers.}{Instructions summarized as ``installs the dependencies'' with no per-instruction effect, or the two logs not compared.}
\panchors{States that one agreeing result on one host does not establish that the environment was fixed, and names the host kernel, the CPU or its dispatched BLAS kernels, or the GPU driver as outside the image.}{Treats the matching number as proof that the image is reproducible, or names only the input data without identifying a component of the running stack.}
\diagnostic{A student who reads the Dockerfile correctly and still treats one matching number as proof that the image fixed the environment has learned the container as a guarantee. The image records what was declared at build time, and it declares nothing about the kernel underneath. Re-teach the boundary of the image directly: the container isolates a userspace and shares the host kernel, and an unpinned \texttt{FROM} tag re-resolves on every build.}

\itier{\LvlB}{Build and run. The laptop is arm64 and the cluster is amd64 under Apptainer with no root available.}
\probe{Procedure}{Rebuild the image so that two builds separated in time produce the same environment: resolve the base tag to a digest and pin it, install dependencies from a hash-locked requirements file, record the built image digest, and produce the analysis result on the laptop and on the cluster, naming the runtime and the platform for each run.}
\probe{Principle}{Your image is pinned by digest and returns the same estimate on both platforms. A reviewer asks for evidence that the image can be rebuilt from its source in five years. State whether digest pinning answers that request, and name the failure that occurs first if it does not.}
\ifield{Evidence required}{The revised Dockerfile, the hash-locked requirements file, the recorded image digest, the two run logs with runtime and platform named, and a written answer to the Principle probe.}
\ifield{Level warrant}{The Procedure solution resolves \texttt{python:3.11-slim} to a digest, writes \texttt{FROM python:3.11-slim@sha256:\ldots}, generates a lock file with hashes and installs it under \texttt{--require-hashes}, builds for \texttt{linux/amd64} and runs that image on the arm64 laptop under emulation so both targets execute one image, records the digest of the built image, converts it for Apptainer, and runs on both targets. This is execution of a defined multi-step toolchain on supplied material and sits at Apply over Procedural knowledge. The Principle solution states that a digest names stored bytes and does not preserve build inputs, and names the first failure as an unavailable base image after registry retention removes it, or an \texttt{apt-get update} that fails once the distribution release moves to the archive and its index expires.}
\anchors{Base pinned by digest, dependencies installed from a hash-locked file, the built image digest recorded, and the estimate reported from both the laptop and the cluster with runtime and platform named.}{The image is pinned and runs on one platform only, or pinning uses version tags with no digest and no hashes.}{The image is rebuilt without pinning, or the cluster run is replaced by an assertion that containers are portable.}
\panchors{States that a digest pins the stored image and not its build inputs, and names an unavailable base image or an expired package index as the first failure of a five-year rebuild.}{Answers that digest pinning makes the image reproducible indefinitely, or recommends archiving without saying what the digest fails to preserve.}
\diagnostic{A student who pins by digest, runs on both platforms, and believes the pin guarantees a future rebuild has conflated identity with availability: a digest names bytes and does not keep them. Re-teach with the retention policy of the registry the build depends on, and require an exported image archive deposited alongside the results.}

\itier{\LvlC}{The pipeline must run on the arm64 laptop, on the root-less Slurm cluster, and on the GPU node, and the funder's data management plan requires that the analysis be re-runnable in ten years.}
\probe{Procedure}{Design the container specification for all three targets: the base image and its digest, the runtime on each target, how the GPU driver is reached, how the data is mounted, the user the process runs as, and the archival deposit. State the two conditions the image cannot fix and give a check that detects each.}
\probe{Principle}{A colleague proposes replacing the container with a Conda environment file and a resolved lock file, arguing that it is simpler and equally reproducible. Give the case in which the two diverge, and name which of your three targets exposes it.}
\ifield{Evidence required}{A specification covering the three targets field by field, the two unfixable conditions with a detecting check for each, the deposit record, and a written answer to the Principle probe.}
\ifield{Level warrant}{The Procedure solution has no single correct answer. The student pins a base by digest, selects Docker on the laptop and Apptainer on the cluster because the cluster forbids a root daemon, decides whether to bake a CUDA runtime into the image or bind the host driver with \texttt{--nv}, binds the data read-only and runs as the invoking user so outputs are not root-owned, and deposits an exported OCI archive with its digest and the Dockerfile in one record. Constructing an executable specification across three targets under an archival constraint is Create over Conceptual knowledge. The Principle solution identifies the compiled-extension case, where a wheel links against a system library or a CUDA runtime that the environment file does not control, and names the GPU node or the cluster with the older host glibc as the target that exposes it.}
\anchors{All three targets covered with runtime, driver access, mount, and process user specified; the base pinned by digest; the deposit named; and two unfixable conditions each paired with a check.}{The specification covers the laptop and one other target, or names the unfixable conditions without a check that detects them.}{One Dockerfile offered for all three targets with no root-less path and no GPU handling, or the archival requirement left unaddressed.}
\panchors{Gives a case in which a package lock file and an image diverge, such as a compiled extension linking a host system library or a CUDA runtime meeting a fixed host driver, and names the target that exposes it.}{Asserts that a container is more reproducible without giving a case, or gives a case that a resolved lock file also handles.}
\diagnostic{A student who writes a defensible three-target specification and cannot separate a container from a package lock file is treating the image as a stronger form of dependency pinning and does not hold the boundary between the userspace it ships and the kernel and driver it borrows. Re-teach with a run that succeeds on the laptop and fails only on the GPU node, where the wheel's CUDA runtime and the host driver disagree.}

\ifield{AI-use condition}{Learner mode at the \LvlA{} tier, where the annotated Dockerfile and the written answer are the student's own. Production mode at the \LvlB{} and \LvlC{} tiers. Generative tools emit Dockerfiles that build, run, and silently reintroduce the defect under repair: \texttt{FROM python:latest}, \texttt{pip install -U}, \texttt{apt-get install} against a live index, and \texttt{COPY . /app} placed before the dependency install so the cache is invalidated on every source edit. They also invent base image tags that were never published, particularly in the CUDA image families, and they hand Apptainer the Docker flag \texttt{--gpus all} where the runtime expects \texttt{--nv}. The student builds the file twice and records both digests, checks every tag against the registry listing and every flag against the runtime's own documentation, and at the \LvlC{} tier names one hallucinated tag or flag found and states how it was detected.}
\end{instrument}

\begin{instrument}{A3\_S4\_E03 \textbullet\ Interactive computing}
\ifield{Target}{The Interactive computing row of Table~\ref{tab:A3_S4}.}
\ifield{Materials supplied}{A notebook of 31 cells whose stored \texttt{execution\_count} values are non-monotone, whose figure is the one printed in the manuscript, and which reads a slider value at run time; a second notebook whose counts increase strictly and whose inputs are all bound before use; a helper module edited after import; the repository's commit history; a dashboard exposing a subgroup control with 8 levels, a date window with 12 options, and a threshold control with 20 values; and a preregistration naming one subgroup and one threshold.}

\itier{\LvlA}{Work from the first notebook as delivered. Do not execute it.}
\probe{Procedure}{Reconstruct the order in which the cells were executed from the stored \texttt{execution\_count} values, and identify every cell whose stored output a top-to-bottom rerun cannot produce, naming for each the variable that is undefined or differently valued at that point in file order.}
\probe{Principle}{The second notebook has strictly increasing counts and every input bound before use, and its stored figure still differs from the figure a rerun produces. State the two remaining explanations for that difference and name the evidence, in the file and in the commit history, that separates them.}
\ifield{Evidence required}{The reconstructed execution order, a table of inconsistent cells with the responsible variable for each, and a written answer to the Principle probe.}
\ifield{Level warrant}{The Procedure solution sorts the cells by execution count, walks that order to build the set of names bound at each step, then walks the file order and marks every cell whose stored output depends on a name that file order binds later or binds to a different value. Interpreting a recorded execution against the semantics of sequential execution is Understand over Procedural knowledge. The Principle solution excludes the ordering explanation by construction and gives the two that remain: the source was edited after the run, so the stored outputs belong to code that no longer exists in the file, and the run depends on state outside the file, through an unseeded generator, a data pull that has since changed, a slider read at run time, or a helper module edited after import. The separating evidence is the presence of an unseeded generator call or an external read in the sources, set against the commit history showing whether the notebook or its imports changed after the outputs were committed.}
\anchors{The execution order reconstructed correctly, every inconsistent cell identified, and the responsible variable named for each.}{The order reconstructed and the inconsistent cells identified without the responsible variables, or one cell missed.}{The cells read in file order, or ``the notebook is disorganized'' reported with no cell-level finding.}
\panchors{Gives edit-after-execution and run-time dependence on outside state as the two remaining explanations, and cites an unseeded generator or external read together with the commit history as the separating evidence.}{Gives one explanation only, repeats the out-of-order account already excluded, or proposes rerunning without saying what a rerun would distinguish.}
\diagnostic{A student who reconstructs the execution order and cannot say what else makes stored outputs disagree with a rerun treats out-of-order execution as the only hidden state, and will trust any notebook whose counts increase. Re-teach with a monotone notebook whose stored figure came from an earlier version of an imported helper module.}

\itier{\LvlB}{Convert the first notebook to a headless run. Two parameter sets are supplied, one matching the manuscript and one varying the threshold.}
\probe{Procedure}{Replace the slider read with a tagged parameters cell, execute the notebook under papermill for both parameter sets, seed every generator the run uses, and add an output check that fails when a recorded result changes and passes on an unchanged rerun, stating its numerical tolerance and the sanitization it applies to timestamps, figure metadata, and object reprs. Demonstrate both outcomes of the check.}
\probe{Principle}{Papermill executes a copy of the notebook into which it has inserted a cell holding your values, placed immediately below the cell you tagged. State what a cell sitting above that tag computes when a parameter set is supplied, and state what the executed output notebook would show to a reader looking for that mixture.}
\ifield{Evidence required}{The parameterized notebook, the two executed output notebooks, the diff showing every generator seeded, the check configuration, one passing run, one deliberately altered run that the check catches, and a written answer to the Principle probe.}
\ifield{Level warrant}{The Procedure solution tags a parameters cell, invokes papermill once per parameter set with the values injected, removes the widget from the executed path, sets the hash seed and the seeds of the standard library generator, the array library generator, and the modelling framework, then configures the check with a numerical tolerance and sanitization for volatile output. Executing a defined toolchain on supplied material is Apply over Procedural knowledge. The Principle solution reads the injection rule: papermill copies the notebook, inserts a cell holding the supplied values immediately below the cell tagged \texttt{parameters}, and executes the copy from the top, so every cell above the tag runs with the values written in the source. A tag placed below a data read or a threshold assignment therefore produces an executed notebook whose upper outputs came from the source values and whose lower outputs came from the supplied set, carrying monotone execution counts and no marker separating the two.}
\anchors{Parameters cell tagged and injected, both parameter sets executed headlessly, every generator seeded including the hash seed, and the check demonstrated both passing and failing with its tolerance and its sanitization stated.}{The notebook executes headlessly under one parameter set, or the seeding covers the standard library generator and misses the array library or the framework.}{The notebook is exported to a script and run by hand, or the slider read remains in the executed path.}
\panchors{States that cells above the tag run with the values written in the source while cells below run with the injected values, and that the executed notebook records both with monotone counts and nothing marking the boundary.}{Answers that the injected values govern the whole notebook, or places the tag correctly without saying what the executed record would show.}
\diagnostic{A student who executes both parameter sets and cannot say where the injection takes effect is treating the tagged cell as a setting for the whole file, and will place the tag below the data read, producing an executed record whose upper half ran on the source values while its execution counts increase from end to end. Re-teach by moving the tag below the loading cell, running both parameter sets, and diffing the two output notebooks to show that they agree everywhere above the injected cell.}

\itier{\LvlC}{The dashboard, the preregistration, and a request to release the dashboard to the public web are supplied.}
\probe{Procedure}{Audit the tool against the preregistered plan: compute the number of distinct analyses the three controls reach, identify the one the preregistration names, decide whether the tool may be released and under what conditions, and specify, field by field, the interaction record that makes each displayed result traceable to the control state that produced it, together with the interface changes your decision depends on.}
\probe{Principle}{A colleague argues that the dashboard cannot inflate false positives because it runs no hypothesis test and displays only subgroup means with their confidence intervals. State whether the argument holds and name the property of the display that decides it.}
\ifield{Evidence required}{An audit memorandum giving the reachable analysis count with its derivation, the preregistered view identified, a release decision with its conditions, and a specification of the interaction record naming every logged field and its storage; plus a written answer to the Principle probe.}
\ifield{Level warrant}{The Procedure solution multiplies the control cardinalities, $8\times12\times20$, to reach 1{,}920 addressable views, reads the preregistration to find the single named comparison, weighs a public release that exposes 1{,}919 unregistered comparisons against the plan, and specifies the record: the control state encoded in the URL of every view, a log entry pairing each displayed result with the settings that produced it, a visible marker on the preregistered view, and simultaneous intervals on the rest. The decision admits more than one defensible answer and is defended against stated criteria, and the knowledge at issue is the analyst's knowledge of how a reader, including the analyst, selects a result to believe, which places it at Evaluate over Metacognitive knowledge. The Principle solution states that the reader performs the selection, that a nominal 95\% interval has that coverage only for a comparison chosen without reference to its outcome, and that the deciding property is whether the reader's stopping rule depends on what the display shows.}
\anchors{The reachable count derived from the control cardinalities, the preregistered view identified, a release decision stated with its conditions, and the interaction record specified down to the logged fields and their storage.}{The count and the decision given, and the interaction record left as ``log user activity'' with no fields named.}{The dashboard approved on the ground that it shows only descriptive statistics, or a release decision made with no reference to the preregistration.}
\panchors{States that the reader performs the selection, that the nominal coverage does not hold for a view chosen on its result, and names the outcome-dependent stopping rule as the deciding property.}{Accepts that displaying descriptive statistics avoids the problem, or invokes multiple comparisons without saying who is doing the selecting.}
\diagnostic{A student who counts 1{,}920 reachable views and still accepts that a display of descriptive statistics is exempt has located multiplicity in the hypothesis test. The multiplicity comes from the selection of a view, and here the reader performs that selection. That student will build interfaces that let readers find a significant subgroup and leave no trace of the search. Re-teach with a simulation in which a null data set is explored through the same three controls until an interval excludes zero, and count the clicks it took.}

\ifield{AI-use condition}{Learner mode at the \LvlA{} tier, where the reconstructed execution order and the written answer are the student's own. Production mode at the \LvlB{} and \LvlC{} tiers. Generative tools write notebook cells that assume names bound in cells they cannot see, so the code fails on a fresh kernel and runs only where those names happen to be bound; they emit papermill and notebook-testing invocations with flags that were renamed or removed in the installed version; they seed the standard library and array generators while leaving the modelling framework and the hash seed untouched; and they generate dashboard callbacks that mutate a module-level object on every control event, so two identical control settings display different results depending on the click path taken to reach them. At the \LvlB{} tier the student restarts the kernel, runs the notebook top to bottom, and diffs the outputs against what the tool claimed they would be. At the \LvlC{} tier the student drives the dashboard to one control state by two different paths, shows that the displays agree, and names one error or limitation found in the tool's output.}
\end{instrument}

\subsection{Visualization}
\label{sec:A3_S5}

This sub-area covers the decomposition of a graphic into grammar
components and the design of fixed and interactive figures that report a
research result. At the Conceptual band the student reads a supplied
specification, names what each component contributes, and identifies the
reader judgment each encoding demands. At the Advanced band the student
audits a specification against the numbers it actually computes and
designs a paired print and web release whose failure conditions are
stated in advance. The misconception that most often survives instruction
is that a figure is a chart type selected from a menu and that everything
remaining is a matter of taste. Students holding it treat position
adjustments, scale transformations, and color scales as styling, so they
change the quantity a figure reports while believing they changed only
its appearance.

\subsubsection{Outcome matrix}
\label{sec:A3_S5_matrix}

\begin{landscape}
\footnotesize
\begin{longtable}{E S S S}
\caption{Student learning outcomes for Visualization.}
\label{tab:A3_S5}\\
\toprule
\textbf{Element of the taxonomy} & \textbf{\LvlA} & \textbf{\LvlB} & \textbf{\LvlC} \\
\midrule
\endfirsthead
\multicolumn{4}{l}{\footnotesize\itshape Table \thetable\ continued from the previous page.}\\
\toprule
\textbf{Element of the taxonomy} & \textbf{\LvlA} & \textbf{\LvlB} & \textbf{\LvlC} \\
\midrule
\endhead
\midrule
\multicolumn{4}{r}{\footnotesize\itshape Continued on the next page.}\\
\endfoot
\bottomrule
\endlastfoot

\elem{Grammar of graphics}{A3\_S5\_E01} &
Distinguish the data, mapping, statistical transformation, geom, position adjustment, scale, coordinate, and facet components of a graphic specification, naming the variable or setting bound to each and marking every component left at its default. \bl{Understand}{Conceptual} &
Implement a layered specification that renders a stated comparison, declaring data, mapping, stat, geom, position adjustment, scale, and facet explicitly, with the rendered figure carrying that comparison and no post-hoc image editing. \bl{Apply}{Procedural} &
Audit a graphic specification against the order in which the pipeline applies its statistical, scale, and coordinate transformations, and defend a corrected specification against the numerical difference that a change of that order produces. \bl{Evaluate}{Conceptual} \\
\midrule
\elem{Static and dynamic visualization design}{A3\_S5\_E02} &
Classify the elementary perceptual judgment a graphical encoding demands of its reader, and rank competing encodings of the same quantity by the accuracy that judgment supports. \bl{Understand}{Factual} &
Produce a redesigned figure encoding each estimate and its interval by position on a common scale, with every compared distinction surviving a color-vision deficiency simulation and a grayscale rendering. \bl{Apply}{Procedural} &
Design a paired static and interactive release of a research finding, specifying the reader task each view serves, the encodings held constant across the two, and the condition under which the interactive view degrades together with the fallback adopted. \bl{Create}{Metacognitive} \\

\end{longtable}
\end{landscape}

\subsubsection{Assessment instruments}
\label{sec:A3_S5_assess}

Both instruments are administered against material from one trial, with
the tables, specifications, and figures given to each instrument named in
its own Materials supplied field, and with the plotting library
documentation, the installed package version, and a color-vision
simulator available throughout. Generative tools are barred at the
\LvlA{} tier of both instruments, where the student's unaided written
work is scored, and are permitted at the \LvlB{} and \LvlC{} tiers
against the verification record named in each instrument.

\begin{instrument}{A3\_S5\_E01 \textbullet\ Grammar of graphics}
\ifield{Target}{The Grammar of graphics row of Table~\ref{tab:A3_S5}.}
\ifield{Materials supplied}{A tidy table of 2{,}400 adverse-event records with columns for treatment arm, site, event class, and a right-skewed biomarker; a second table of the same events pre-aggregated to one row per site with a count column; and four plotting specifications with their rendered figures, comprising a faceted scatter with a smooth, a stacked bar under the fill position adjustment, a \texttt{geom\_bar()} call on the event records, and a \texttt{geom\_col()} call on the pre-aggregated table.}

\itier{\LvlA}{The four specifications and their four rendered figures are supplied. Work from the code and the figures alone.}
\probe{Procedure}{For each of the four figures, write out the grammar components, naming the data table, the aesthetic mapping, the statistical transformation, the geom, the position adjustment, the scale, the coordinate system, and the facet specification, and mark every component left at its default.}
\probe{Principle}{The third and fourth specifications render identically here. State the property of the supplied tables that makes them agree, then describe a table on which they would disagree and give the bar height each would draw on it.}
\ifield{Evidence required}{A completed decomposition table with one column per figure and one row per grammar component, and a written answer naming the data property and the separating case with both heights.}
\ifield{Level warrant}{The Procedure solution reads each specification against the stated component list, records the bound variable or setting, and marks the defaults such as the identity coordinate system and the stack position adjustment; recognition against a supplied classification scheme sits at Understand over Conceptual knowledge. The Principle solution states that \texttt{geom\_bar()} counts rows while \texttt{geom\_col()} draws the mapped height, that the two agree when the frame carries one row per event, and that on the pre-aggregated table \texttt{geom\_bar()} draws a height of one per site while \texttt{geom\_col()} draws the count column, which requires holding the stat layer as an operation on rows.}
\anchors{All four figures decomposed with every component named, the bound variable or setting given, and defaults marked.}{Three of four decomposed correctly, or all four correct with the defaulted components left blank.}{The decomposition records chart-type names such as bar chart or scatter plot and leaves the stat, position, and coordinate components unassigned.}
\panchors{Names the one-row-per-event structure as the reason for agreement and gives a pre-aggregated case with the two heights stated.}{Answers that the two functions are the same, or repeats the labels count and identity with no case and no heights.}
\diagnostic{A student who decomposes all four specifications and cannot separate the counting stat from the identity stat is reading grammar components as synonyms for chart types and has not acquired the statistical transformation as an operation on rows. Re-teach the stat layer by rendering one geom with both stats on the pre-aggregated table and diffing the bar heights before the Core tier.}

\itier{\LvlB}{Use the event-level table. The reader must decide whether the biomarker distribution differs between arms within each site, and the biomarker spans three orders of magnitude.}
\probe{Procedure}{Implement a layered specification that renders this comparison, stating data, mapping, stat, geom, position adjustment, scale, and facet explicitly, and submit the code together with the rendered figure.}
\probe{Principle}{You placed the biomarker on a log axis. State whether the median line, the whisker endpoints, and a fitted mean would land in the same positions under \texttt{scale\_y\_log10()} and under \texttt{coord\_trans()} with a log argument, and name the stage of the pipeline that determines each of the three answers.}
\ifield{Evidence required}{Executable plotting code, the rendered figure, and a written answer treating the median, the whiskers, and the mean separately with the deciding pipeline stage named for each.}
\ifield{Level warrant}{The Procedure solution maps arm to the horizontal position and the biomarker to the vertical position, sets the boxplot geom, facets by site with a shared vertical scale, and declares the log scale in the specification while leaving the data column untouched; this is a defined multi-step build on supplied data and sits at Apply over Procedural knowledge. The Principle solution states that the scale transforms before the stat runs and the coordinate transforms after it, that quantiles are equivariant under a monotone transform so the median and hinges agree, that the interquartile whisker rule is computed in whichever space the stat receives so the whisker endpoints and the outlier flags differ, and that the mean is not equivariant so a geometric mean appears in one case and an arithmetic mean in the other.}
\anchors{Every layer is declared, the figure renders, faceting is by site on a shared vertical scale, and the log transformation is declared in the scale with axis labels in biomarker units.}{The figure renders and the facets carry free vertical scales, or the transformation is done by mutating the column so the axis reports log units.}{A chart type is selected with no stat or position declared, or the submitted figure was edited after rendering.}
\panchors{Separates the three quantities, states quantile equivariance for the median, and identifies the whisker rule and the mean as the parts that move with the pipeline stage.}{Declares the two equivalent because the axis looks the same, or declares that every plotted quantity changes, with no equivariance argument.}
\diagnostic{A student who renders a correct log-scaled facet grid and treats the scale transformation and the coordinate transformation as interchangeable is holding the scale as a label attached to an axis, with no account of which values reach the statistical layer. That student will report geometric means as arithmetic means and will publish outlier flags that change whenever the axis changes, so re-teach the pipeline order by diffing whisker endpoints computed both ways.}

\itier{\LvlC}{A colleague submits a figure for a paper: adverse-event class composition by site, rendered with the fill position adjustment, a summary stat computing the arm mean biomarker, and a log axis supplied through the coordinate transformation. The raw table and the colleague's code are supplied.}
\probe{Procedure}{Audit the data, stat, scale, and coordinate layers of the specification against the order in which the pipeline applies them, identify the layer whose placement changes the reported numbers, recompute the affected quantity under both orders, and deliver a corrected specification with the numerical difference reported to three significant figures.}
\probe{Principle}{A reviewer proposes dropping the fill position adjustment and plotting raw event counts. State the claim the figure can no longer support after that change and the claim it can then support that it could not before.}
\ifield{Evidence required}{An audit note listing each audited layer and its verdict, the two recomputed values with their difference, a corrected specification that renders, and a written answer naming one claim lost and one claim gained.}
\ifield{Level warrant}{The Procedure solution checks each layer against the pipeline order, finds that the mean was computed on raw values and then bent by the coordinate transformation so the plotted point is the arithmetic mean placed on a log axis, recomputes the arithmetic and the geometric mean, reports the gap, and rewrites the specification with the transformation declared in the scale; judging a supplied specification against the semantics of layer order and defending a replacement sits at Evaluate over Conceptual knowledge. The Principle solution states that the fill adjustment normalizes every site to unit height, so a site with four events of eight and a site with four hundred of eight hundred are drawn identically; dropping the adjustment loses the comparison of event-class composition across sites of unequal size and recovers the absolute event burden and the site total that the normalization had removed.}
\anchors{The offending layer is named, both means are recomputed with the difference reported, and the corrected specification renders and preserves the reader comparison.}{The offending layer is named with no recomputation, or the specification is corrected and the numerical difference is not quantified.}{The audit reports theme, color, and label changes and leaves the layer order unexamined.}
\panchors{States that the fill adjustment normalizes every site to unit height, names comparison of event-class composition across sites of unequal size as the claim lost when the adjustment is dropped, and names absolute event burden and site total as the claim gained.}{Answers that raw counts are more accurate, or lists the change with no claim named on either side.}
\diagnostic{A student who repairs the transformation order and cannot say what the fill position adjustment costs is auditing the syntax of the grammar while treating the position adjustment as a styling choice. That student will normalize away denominators whenever panels have unequal sizes, so re-teach the position layer on two sites whose totals differ by two orders of magnitude.}

\ifield{AI-use condition}{Learner mode at the \LvlA{} tier, where the student's unaided decomposition and written answers are scored. Production mode at the \LvlB{} and \LvlC{} tiers. Generative tools reliably emit plotting code that runs and computes a different quantity than the prompt requested: a counting geom applied to a pre-aggregated table, returning a bar of height one per group; facet scales set free when a cross-panel comparison was asked for; and a log axis produced by mutating the data column, so the axis labels report log units and the stat runs on transformed values without that being declared. They also emit arguments removed in the installed package version. The student submits a verification record showing the built plot data extracted with \texttt{ggplot\_build()}, the computed layer column compared against an independent aggregate of the same quantity, the package version stated, and, at the \LvlC{} tier, one specific error or limitation found in the tool's specification and named.}
\end{instrument}

\begin{instrument}{A3\_S5\_E02 \textbullet\ Static and dynamic visualization design}
\ifield{Target}{The Static and dynamic visualization design row of Table~\ref{tab:A3_S5}.}
\ifield{Materials supplied}{Site-level treatment effect estimates for twelve sites with standard errors and confidence intervals; four figures encoding the same twelve site percentages as a dot plot on one axis, a stacked bar, a pie chart, and a bubble chart; a submitted heatmap of the twelve effects rendered with the rainbow colormap for a journal that prints in grayscale; a dashboard prototype with hover tooltips and a year-by-year animated transition; and a color-vision simulator.}

\itier{\LvlA}{The four figures of the twelve site percentages are supplied. The reader task is to compare site A with site B and to judge each site against the whole.}
\probe{Procedure}{Classify each of the four figures by the elementary perceptual judgment its reader must perform to compare site A with site B, and order the four by the accuracy that judgment supports.}
\probe{Principle}{The site definitions are revised so that a patient treated at two sites is counted at both, and the twelve values no longer partition the total. Name the two of the four figures that become misleading under that revision, state the requirement on the twelve values that those two carry and the other two do not, and state whether the accuracy ranking registers that failure.}
\ifield{Evidence required}{A four-row classification giving the perceptual judgment and the rank of each figure, and a written answer naming the two affected figures, the requirement they carry, and what the accuracy ranking does and does not cover.}
\ifield{Level warrant}{The Procedure solution inspects each figure, names position on a common scale for the dot plot, position on non-aligned scales for the stacked bar segments, angle for the pie, and area for the bubbles, then orders them by the published accuracy ranking; classification against a scheme with the ordering supplied by a specific documented result sits at Understand over Factual knowledge. The Principle solution identifies the pie chart and the stacked bar, states that both draw each value as a share of a displayed whole and so require the twelve values to be mutually exclusive and to exhaust the total, states that the dot plot and the bubble chart encode twelve independent magnitudes and carry no such requirement, and states that the accuracy ranking scores the precision of a judgment on marks already drawn and registers nothing about whether the encoding is valid for the data.}
\anchors{All four perceptual judgments named correctly and the ordering matches the published ranking.}{The ordering is correct with one judgment misnamed, or three judgments are correct with one adjacent pair of ranks inverted.}{The four are ordered by preference or by apparent clarity with no perceptual judgment named.}
\panchors{Names the pie chart and the stacked bar, states the mutually exclusive and exhaustive requirement that a part-to-whole encoding carries, and states that the accuracy ranking does not test it.}{Names figures with no requirement stated, or answers by repeating the accuracy ranking.}
\diagnostic{A student who reproduces the accuracy ordering and cannot say what the pie chart and the stacked bar require of the twelve values has memorized the ranking as a rule about chart types, with the prior question of whether an encoding is valid for the data never raised. That student draws stacked bars over categories that overlap and reads segment lengths as shares of a total that does not exist, so re-teach by ranking the same four encodings on a set of values that sums past the total.}

\itier{\LvlB}{The submitted heatmap encodes the twelve site effects in rainbow color with no interval shown, and the journal prints in grayscale. The estimates, standard errors, and intervals are supplied.}
\probe{Procedure}{Produce a redesigned figure encoding each site estimate and its interval by position on a common scale with the sites ordered by the estimate, and submit a deuteranopia simulation and a grayscale rendering of the redesign.}
\probe{Principle}{A reader concludes from your redesign that the top site outperforms the bottom site because their intervals do not overlap. State what that non-overlap licenses and what overlap would license, and name the quantity you would have to add for the comparison the reader is making.}
\ifield{Evidence required}{The redesigned figure with its code, the two simulated renderings, and a written answer treating non-overlap and overlap separately and naming the added quantity.}
\ifield{Level warrant}{The Procedure solution replaces the color encoding with position, sorts sites by the estimate, draws the interval as an extent on the same axis, applies a perceptually uniform scale or direct labels to any remaining color, exports the grayscale version, and runs the deuteranopia simulation to confirm the compared distinction survives; this is a defined multi-step production procedure on a supplied figure and sits at Apply over Procedural knowledge. The Principle solution states that non-overlapping intervals imply a difference at least as strong as the nominal level, that overlapping intervals imply nothing because intervals overlapping by up to about half a margin of error are still separated at that level, and that the comparison requires the interval on the difference, whose standard error combines both sites.}
\anchors{Estimate and interval are encoded by position, sites are ordered by the estimate, and both the deuteranopia simulation and the grayscale rendering preserve the compared distinction.}{The redesign is produced with only one of the two renderings submitted, or color still carries a distinction that the grayscale export loses.}{The heatmap is retained with a new palette applied and no position encoding of the interval.}
\panchors{States that non-overlap licenses a difference at least as strong as the nominal level, that overlap licenses nothing, and names the interval on the difference as the quantity to add.}{Reads overlapping intervals as evidence of no difference, or answers by restating the definition of a confidence interval.}
\diagnostic{A student who produces an interval plot ordered by the estimate and reads overlap as a significance test is displaying twelve marginal intervals for a reader who has been asked to compare a pair. That student will publish ranked site tables whose top rank is a selection artifact, so re-teach by plotting the interval on the difference beside the two marginal intervals for the same pair.}

\itier{\LvlC}{The finding is released twice: in a print article with a fixed grayscale page and on a project web page. The dashboard prototype with hover tooltips and the animated year-by-year transition is supplied as the starting point for the web release.}
\probe{Procedure}{Design the paired release, specifying the static figure for the print page and the interactive view for the web, the reader task each serves, the encodings held constant across the two, the interaction latency budget, and the fallback served when that budget is exceeded.}
\probe{Principle}{A reader watching the animated transition and a reader scanning a small-multiples panel grid reach the same conclusion about the overall trend here. Give the reader task that separates the two displays, name which one loses it, and ground the loss in what the reader has to hold in memory.}
\ifield{Evidence required}{A design memo specifying both artifacts to build level with the reader task, the shared encodings, the latency budget and its fallback, and a written answer naming the separating task and the memory argument.}
\ifield{Level warrant}{The Procedure solution has no single correct answer: the student assigns the overview task to the static figure and the filter and details-on-demand tasks to the interactive view, holds the position encoding and the site ordering constant so a reader moving between the two sees the same object, sets a latency budget in the range where interaction rates begin to fall, and specifies a precomputed aggregate or a static export as the fallback; producing an implementable design under competing channel constraints and stating the conditions under which the student's own design degrades sits at Create over Metacognitive knowledge. The Principle solution names comparison of two non-adjacent years, or of several site trajectories at once, states that animation loses it, and grounds the loss in the reader holding earlier frames in working memory while the panel grid places the compared states side by side.}
\anchors{Both artifacts are specified to build level, the reader task is named for each, encodings and ordering are held constant across the two, the interactive additions are stated as reader operations, and the latency budget carries a named fallback.}{Both are specified and the interactive additions are not tied to a reader task, or the print figure depends on a value that exists only in the tooltip.}{One artifact is specified and the second is described as the same figure made interactive.}
\panchors{Names a comparison of non-adjacent states, assigns the loss to animation, and grounds it in working memory load.}{Argues from engagement or audience preference, or claims animation is inferior in every case.}
\diagnostic{A student who specifies both artifacts to build level and defends animation on engagement is treating the choice between animation and small multiples as audience taste. That student animates analysis tasks and moves the comparison into the reader's memory, so re-teach by having the student state the comparison the reader performs and then count how many display states must be held at once.}

\ifield{AI-use condition}{Learner mode at the \LvlA{} tier, where the student's unaided classification and written answers are scored. Production mode at the \LvlB{} and \LvlC{} tiers. Generative tools produce figure and dashboard code with four documented failures on this element: they default to the plotting library's categorical palette with no color-vision check, so the distinction disappears under deuteranopia simulation and in grayscale; they place required values only in hover tooltips, which are absent from a static export and from a screen reader; they truncate a bar chart baseline when asked to make a difference visible; and they attribute perceptual rankings and latency findings to the wrong authors and years when asked for a justification. The student submits a verification record showing the color-vision simulation and the grayscale export run on anything the tool produced, a check that every value readable only on hover also appears in the static figure or its caption, the baseline of every bar encoding confirmed at zero, and each cited source checked against the actual paper. At the \LvlC{} tier the student names one specific error or limitation found in the tool's proposed design.}
\end{instrument}

\clearpage
\section{Data Science in Practice}
\label{ch:A4}

The fourth area covers professional practice and responsible data
science. Its three sub-areas contain twenty-seven elements, seventeen of
them under responsible practices. Performance in this area is judged on
decisions taken under constraint, so the instruments state the constraint
explicitly and score the justification the student gives for the decision
alongside the decision itself.

\subsection{Responsible Practices}
\label{sec:A4_S1}

This sub-area covers the obligations that attach to a data science system
because its outputs fall on people: the domain context that makes a
prediction actionable, the legal regime, privacy, security, governance,
research integrity, risk, bias, explanation, environmental cost, human
oversight, and the terms under which data are collected and communities
are engaged. At the Conceptual band the student names the obligation and
reads a described system against a stated clause, definition, or
principle list. At the Advanced band the student decides under conflict,
where a privacy budget costs subgroup accuracy, transparency invites
gaming, and an open-data mandate costs community control, and then
records the residual and signs it. The misconception that most often
survives instruction is that responsibility is a document produced before
release. Students who hold it deliver complete paperwork for systems
whose harms were never measured, and count a control as satisfied because
it ran once.

\subsubsection{Outcome matrix}
\label{sec:A4_S1_matrix}

\begin{landscape}
\footnotesize
\begin{longtable}{E S S S}
\caption{Student learning outcomes for Responsible Practices.}
\label{tab:A4_S1}\\
\toprule
\textbf{Element of the taxonomy} & \textbf{\LvlA} & \textbf{\LvlB} & \textbf{\LvlC} \\
\midrule
\endfirsthead
\multicolumn{4}{l}{\footnotesize\itshape Table \thetable\ continued from the previous page.}\\
\toprule
\textbf{Element of the taxonomy} & \textbf{\LvlA} & \textbf{\LvlB} & \textbf{\LvlC} \\
\midrule
\endhead
\midrule
\multicolumn{4}{r}{\footnotesize\itshape Continued on the next page.}\\
\endfoot
\bottomrule
\endlastfoot

\elem{Relevant domain knowledge for effective decision-making}{A4\_S1\_E01} &
Identify the decision a model output supports, the person who takes it, the actions available to that person, and the moment it is taken, citing the project document that supplies each. \bl{Remember}{Factual} &
Diagnose which candidate features are unrecorded at the moment the decision is taken, refit the model without them, and report the resulting change in discrimination and calibration. \bl{Analyze}{Procedural} &
Appraise competing outcome definitions for one decision and defend the choice, naming the cases each definition mislabels and the action capacity that choice consumes. \bl{Evaluate}{Conceptual} \\
\midrule

\elem{Legal considerations}{A4\_S1\_E02} &
Classify a described data-driven system as in scope or out of scope for a governing legal instrument, and state the clause that decides it. \bl{Understand}{Conceptual} &
Produce the notice and retention records a statute requires for an adverse individual decision, so that every stated reason names a factor the affected person can act on. \bl{Apply}{Procedural} &
Audit a compliance claim for conflict among the legal obligations that bind the system, and defend a design satisfying them together, naming the lawful basis for every data element retained. \bl{Evaluate}{Conceptual} \\
\midrule

\elem{Data privacy}{A4\_S1\_E03} &
Classify each field of a release as direct identifier, quasi-identifier, or sensitive attribute, and identify the records that linkage to an external file re-identifies. \bl{Understand}{Conceptual} &
Implement a differentially private release for a query workload, allocating the privacy budget by a stated composition rule, and report every released quantity with its error interval. \bl{Apply}{Procedural} &
Appraise a privacy setting against a measured attack advantage and the accuracy it costs the smallest subgroup, and defend the chosen privacy parameters against both. \bl{Evaluate}{Conceptual} \\
\midrule

\elem{Data and product/system security and resilience}{A4\_S1\_E04} &
Classify a described security incident by threat category and by the trust boundary it crossed, and name the boundaries a training and serving pipeline exposes. \bl{Understand}{Conceptual} &
Execute a poisoning attack against a training pipeline at increasing contamination levels, and report the shift in target-class recall together with the detection rate of an influence-based screen. \bl{Apply}{Procedural} &
Design a rollback and retraining procedure that meets a stated recovery time objective, specifying the provenance records retained and the exposure window that remains. \bl{Create}{Metacognitive} \\
\midrule

\elem{Data and product/system governance}{A4\_S1\_E05} &
Identify the control that failed in a reported incident, its named owner, and the lifecycle stage at which it was to fire, citing the policy clause for each. \bl{Remember}{Factual} &
Produce a model card and a lineage record for a deployed model against a named governance framework, naming for every field the artifact that supplies it and every field no artifact supplies. \bl{Apply}{Procedural} &
Design a control set for a retraining lifecycle with an owner, a trigger, and an escalation path for each control, justifying which controls are automated gates against a stated failure cost. \bl{Create}{Metacognitive} \\
\midrule

\elem{Research integrity}{A4\_S1\_E06} &
Classify a discrepancy between a reported analysis and its preregistration as protocol deviation, reporting omission, or misconduct, and state the definition clause applied to each. \bl{Understand}{Conceptual} &
Execute a preregistered analysis on the data and code behind a published finding, and produce a specification curve over the documented analytic choices, reporting where the published estimate falls in that distribution. \bl{Apply}{Procedural} &
Appraise the discrepancies exposed by a preregistered rerun and its specification curve together with terminal-digit and variance evidence, decide on a documented course of action, and name the standard of proof the decision applies. \bl{Evaluate}{Metacognitive} \\
\midrule

\elem{Assessment, monitoring, and management of risks}{A4\_S1\_E07} &
Distinguish hazard from consequence in a risk register entry, and identify the affected party, the control, and the residual owner that each entry records. \bl{Understand}{Conceptual} &
Compute drift statistics per feature and per subgroup against a stable baseline window, set control limits, and report which alerts fire together with the expected false alarm rate. \bl{Apply}{Procedural} &
Appraise the treatment options for a residual risk that no affordable control reduces further, decide between acceptance and transfer, and defend the decision naming who bears the harm and who signs. \bl{Evaluate}{Metacognitive} \\
\midrule

\elem{Analysis for security}{A4\_S1\_E08} &
Interpret a detector's reported error rates at the prevalence of the events it screens, stating its precision in natural frequencies and the alert volume its operating point implies. \bl{Understand}{Conceptual} &
Implement a detector for a described attack pattern from behavioral features of event logs, and report precision and recall at the threshold that meets a stated analyst capacity. \bl{Apply}{Procedural} &
Design an adversary-aware evaluation protocol for a detector whose targets adapt, and justify what the protocol holds fixed and what it allows to vary. \bl{Create}{Metacognitive} \\
\midrule

\elem{FAIR and CARE principles}{A4\_S1\_E09} &
Classify each FAIR sub-principle as met or unmet against a deposited dataset record, and distinguish the metadata failures from the access failures. \bl{Understand}{Conceptual} &
Produce a standards-conformant metadata record, a machine-readable license, and a data dictionary coded to a named controlled vocabulary, and demonstrate retrieval by persistent identifier. \bl{Apply}{Procedural} &
Design a release plan for community-governed data that resolves FAIR accessibility against CARE authority to control, specifying the access tier, the governing body, and the label applied. \bl{Create}{Conceptual} \\
\midrule

\elem{Understanding and uncovering bias}{A4\_S1\_E10} &
Classify the bias a data pipeline introduces as sampling, measurement, label, or aggregation bias, and identify the stage at which it enters. \bl{Understand}{Conceptual} &
Compute selection rate, error rates, and calibration by group and by intersection with confidence intervals, and identify every disparity that survives its interval. \bl{Apply}{Procedural} &
Appraise competing fairness criteria against a stated policy goal, decide which the deployment must meet, and defend the choice naming the harm the rejected criterion permits. \bl{Evaluate}{Conceptual} \\
\midrule

\elem{Interpretability and Explainability}{A4\_S1\_E11} &
Interpret the claim each explanation method makes about a fitted model, and state which of those claims correlation among the features invalidates. \bl{Understand}{Conceptual} &
Compute feature attributions for an individual decision, generate a counterfactual feasible under stated actionability constraints, and report attribution stability across resampled backgrounds. \bl{Apply}{Procedural} &
Audit an explanation with model-randomization and data-randomization checks, and decide whether to retain it, replace the model with an interpretable one, or withdraw the explanation, defending the decision against the reviewer's task. \bl{Evaluate}{Metacognitive} \\
\midrule

\elem{Human impacts of design}{A4\_S1\_E12} &
Classify the harm a design decision produces as allocative or representational, and identify the party that bears the cost of each wrong decision. \bl{Understand}{Conceptual} &
Apply a threshold analysis by group, produce the error burden table in counts of people, and identify the threshold that equalizes the burden the design imposes. \bl{Apply}{Procedural} &
Design an intervention that breaks the loop by which a system's outputs become the data that trains its successor, tracing the loop across retraining cycles and stating who bears the cost of the intervention. \bl{Create}{Metacognitive} \\
\midrule

\elem{Responsible data collection}{A4\_S1\_E13} &
Identify the purposes a consent document discloses to participants, and every collected field the disclosure does not cover. \bl{Remember}{Factual} &
Relate each field of a collection plan to the analysis that consumes it, drop the fields no analysis uses, and estimate frame coverage against a benchmark, reporting the under-covered strata. \bl{Analyze}{Procedural} &
Appraise a proposed reuse of consented data against consent scope, participant expectation, and lawful basis, and specify the path to defensible reuse and what remains unusable. \bl{Evaluate}{Conceptual} \\
\midrule

\elem{Understanding impacted communities}{A4\_S1\_E14} &
Distinguish the groups that operate a deployed system from the groups it is applied to, and state the channel through which each affected group can contest an output. \bl{Understand}{Conceptual} &
Relate each concern an affected community states to a measurable quantity in the system, produce the table of community-named measures, and identify the concerns no current measure captures. \bl{Analyze}{Conceptual} &
Design an engagement and benefit-sharing plan under a fixed budget, justify who is compensated and how findings return to the community, and name the decision the community can veto. \bl{Create}{Metacognitive} \\
\midrule

\elem{Assessment and management of environmental impacts}{A4\_S1\_E15} &
Identify each quantity in the expression for the emissions of a computing workload, and state the units of the product. \bl{Remember}{Factual} &
Compute lifetime emissions for training and for serving from measured energy and time-varying carbon intensity, reporting the split between the two and the sensitivity to the emissions factor. \bl{Apply}{Procedural} &
Appraise model candidates against a stated accuracy floor and their projected annual emissions, decide on one, and defend the decision including the emissions of the search that produced it. \bl{Evaluate}{Conceptual} \\
\midrule

\elem{Design of human oversight processes}{A4\_S1\_E16} &
Classify the oversight in a deployed workflow as human in the loop, on the loop, or in command, and identify the authority the reviewer holds and the moment it is exercised. \bl{Understand}{Conceptual} &
Diagnose whether an oversight step changes any decision, computing from review logs the override rate, the time per case, the agreement on duplicated cases, and the outcome rate on overridden cases. \bl{Analyze}{Procedural} &
Design a sampling and escalation policy for a review queue that exceeds review capacity, justify the split between targeted and random review, and state the failure the design cannot detect. \bl{Create}{Metacognitive} \\
\midrule

\elem{Trustworthy AI design}{A4\_S1\_E17} &
Classify each stated system requirement under the trustworthiness characteristic it serves, and identify the characteristics no requirement addresses. \bl{Understand}{Conceptual} &
Implement a distribution-free uncertainty procedure with an abstention rule at a stated coverage level, and report empirical coverage, abstention rate, and the referral load the rule creates. \bl{Apply}{Procedural} &
Appraise conflicting trustworthiness requirements against the deployment, decide the resolution, and specify the tests that would show the deployed system meets each to the degree claimed. \bl{Evaluate}{Metacognitive} \\

\end{longtable}
\end{landscape}

\subsubsection{Assessment instruments}
\label{sec:A4_S1_assess}

Every instrument in this sub-area is administered with its supplied
documents open, so the statutes, policies, logs, consent materials, and
transcripts named under Materials supplied remain available at all three
tiers, and reference sources may be consulted. Generative tools are
governed instrument by instrument through the AI-use condition, and at
the \LvlA{} tier the score is taken from the student's unaided written
statement.

\begin{instrument}{A4\_S1\_E01 \textbullet\ Relevant domain knowledge for effective decision-making}
\ifield{Target}{The Relevant domain knowledge for effective decision-making row of Table~\ref{tab:A4_S1}.}
\ifield{Materials supplied}{A project brief for a 30-day readmission reduction program; a workflow map with time stamps for admission, rounding, discharge planning, and discharge; a data dictionary of 60 fields with the time each field is first written; a fitted model with scores for 8{,}000 discharges under two outcome definitions; a transcript of an interview with the discharge planning nurse; the daily capacity of the transition-of-care team.}

\itier{\LvlA}{Work from the brief and the workflow map alone.}
\probe{Procedure}{Name the decision the score is meant to support, the person who makes it, the actions available to that person, and the time of day the decision is taken. Cite the line of the brief or the map that supplies each of the four.}
\probe{Principle}{The transition-of-care team can take 20 patients per day and is already at capacity with patients selected by the current referral rule. State what a more accurate score can and cannot change under that constraint, and name the quantity that then determines whether the project is worth running.}
\ifield{Evidence required}{A one-page statement of the four elements with a document citation for each, and a written answer to the Principle probe.}
\ifield{Level warrant}{The Procedure solution reads four facts off two documents: the decision is which discharges receive a transition-of-care referral, the decision maker is the discharge planning nurse, the action set is the referral and the seven-day follow-up call, and the decision is taken on the morning of the planned discharge. Retrieval against supplied text sits at Remember over Factual knowledge. The Principle solution states that with capacity fixed and saturated, the benefit is the difference between the patients the score selects for the top 20 slots and the patients the current rule selects, weighted by the effect of the referral on each, so overall discrimination is irrelevant and the exchange at the capacity boundary determines value.}
\anchors{All four elements named and each cited to a specific line of the brief or map.}{Three of the four named with citations, or all four named with one or more citations missing.}{The decision is described as predicting readmission with no decision maker, action, or time named.}
\panchors{States that the value is the difference in who occupies the fixed 20 slots and the effect of the referral on those patients, and that aggregate accuracy does not measure it.}{Answers that a better score helps the team work more efficiently, or repeats the action set without addressing the capacity constraint.}
\diagnostic{A student who names the decision, the actor, and the action set correctly and still treats a higher AUC as the benefit has learned the workflow as a description and has not connected the score to the fixed action capacity that converts it into an outcome. Re-teach with a top-k exchange calculation on the supplied cohort before the Core tier, because this student will optimize a ranking that no one can act on.}

\itier{\LvlB}{Use the data dictionary with its write times and the workflow timeline.}
\probe{Procedure}{Classify each of the 60 fields by whether its value exists at the morning discharge decision, refit the model on the surviving fields, and report the change in the c-statistic and in the calibration slope against the original fit.}
\probe{Principle}{The field discharge disposition code raises the c-statistic by 0.06 and is written, in most records, before the morning meeting. State what evidence about that field would justify keeping it, and state what the model has learned if that evidence does not hold.}
\ifield{Evidence required}{The field classification table, executable refitting code, the two fit summaries, and a written answer naming the evidence and the consequence.}
\ifield{Level warrant}{The Procedure solution joins the write times to the decision time, marks each field available or unavailable, drops the unavailable ones, refits, and compares discrimination and calibration across two models. Decomposition of a feature set against a temporal criterion followed by an attribution of the metric change sits at Analyze over Procedural knowledge. The Principle solution states that the typical case does not settle availability, that the required evidence is the per-record distribution of write time minus decision time with a stated fraction available, and that if the field is written after the decision for a material share of records the model has fitted a proxy for the outcome, so the retrospective c-statistic is inflated and the deployed model receives a missing value at scoring time.}
\anchors{Every field classified against its write time, the refit is correct, and both metrics are reported with the change quantified.}{The classification is correct and the refit reports discrimination only, or two or three fields are misclassified with the procedure otherwise correct.}{Fields are dropped by name or intuition with no reference to write times, or the original model is reported unchanged.}
\panchors{Requires the per-record write-time distribution and states that failure produces target leakage with an inflated retrospective estimate and missing values at serving time.}{Accepts the usual case as sufficient, or names leakage without stating what evidence would settle the question.}
\diagnostic{A student who executes the availability audit and cannot say what evidence licenses an exception has learned a rule about time stamps without the reason the rule exists, which is that the training distribution must match the serving distribution at the decision moment. That student will accept any colleague's assurance that a field is usually available and will ship a model whose best feature is empty in production.}

\itier{\LvlC}{Two outcome definitions are supplied for the same program, all-cause 30-day readmission and potentially preventable readmission, along with the nurse interview and the team capacity.}
\probe{Procedure}{Appraise the two definitions against the referral action, decide which one the program should train on, and defend the decision by naming the patients each definition mislabels and the share of the 20 daily slots those patients would consume.}
\probe{Principle}{Once the program trains on the definition you chose, the referrals it drives change which patients are readmitted. State what that does to the evidence available for revisiting this choice a year later, and name what the program must record at deployment to keep the comparison answerable.}
\ifield{Evidence required}{A written appraisal with the mislabel classes named, a slot-consumption calculation for each definition, and an answer naming the deployment record the later comparison requires.}
\ifield{Level warrant}{The Procedure solution compares two target definitions against the causal question the referral answers, judges construct validity against the nurse's account of what the referral can prevent, and quantifies the opportunity cost of each definition in slots. Judgment against stated criteria with a defended decision sits at Evaluate over Conceptual knowledge. The Principle solution states that after deployment every observed readmission is an outcome under the referrals the chosen definition produced, so the rejected definition can no longer be evaluated on operational data without confounding the target with the effect of the referral, and that keeping the question answerable requires recording, for every discharge, the score under both definitions computed before the referral decision, the referral actually made, and an unreferred comparison group such as the patients immediately below the daily capacity cut.}
\anchors{Both definitions appraised against the referral action, a decision is made and defended, and mislabeled classes and slot consumption are quantified.}{A defensible decision with the mislabel classes named and no slot quantification, or a quantification with the appraisal unstated.}{One definition is chosen on discrimination alone, or the two definitions are described without a decision.}
\panchors{States that post-deployment outcomes are conditioned on the referrals the chosen definition drove, and names the pre-referral scores under both definitions, the referral assignment, and an unreferred comparison group as the record required.}{Proposes rerunning the comparison on next year's data with no account of the referrals that data will contain, or answers that the choice can be revisited by refitting at any time.}
\diagnostic{A student who defends a target definition and expects next year's operating data to settle the comparison has not registered that a deployed score changes the outcomes it is later judged against, so in this element the choice of target becomes close to irreversible on the day referrals begin. Re-teach by asking what a readmission rate measured one year after deployment is a rate of, and require the deployment record to be specified before the model ships.}

\ifield{AI-use condition}{Learner mode at the \LvlA{} tier, where the student's unaided identification of the decision, the actor, the action set, and the timing is scored. Production mode is permitted at the \LvlB{} and \LvlC{} tiers. Generative tools asked about readmission programs supply feature lists and workflow steps from the published literature that are absent from the supplied map, and they recommend all-cause 30-day readmission as the outcome because it dominates that literature, without reference to the referral action available here. The student submits a verification record tracing every named decision fact to a line of the supplied documents, confirming each feature against the write-time table, and, at the \LvlC{} tier, naming one specific claim the tool made that the supplied workflow contradicts.}
\end{instrument}

\begin{instrument}{A4\_S1\_E02 \textbullet\ Legal considerations}
\ifield{Target}{The Legal considerations row of Table~\ref{tab:A4_S1}.}
\ifield{Materials supplied}{Descriptions of three deployed systems, a resume screener, a consumer credit model, and a fraud-hold system for benefit payments; excerpts of GDPR Articles 22 and 35, the EU AI Act Annex III list and Article 14, Regulation B sections on adverse action and record retention, and the Uniform Guidelines selection rate provision; a fitted credit model with per-applicant feature contributions for 5{,}000 applicants; the creditor's approved reason code list; a memorandum from counsel asserting compliance; a decision log with reviewer time stamps.}

\itier{\LvlA}{Work from the three system descriptions and the statutory excerpts.}
\probe{Procedure}{For each of the three systems and each of the four instruments, mark in scope or out of scope and quote the clause that decides it.}
\probe{Principle}{The provider of the fraud-hold system states that a caseworker reviews every hold, so the decision is not solely automated. State what the caseworker would have to be able to do for that claim to hold, and name the pattern in the decision log that would refute it.}
\ifield{Evidence required}{A twelve-cell scope table with a quoted clause in every cell, and a written answer to the Principle probe.}
\ifield{Level warrant}{The Procedure solution matches described system facts against clause criteria: the resume screener falls in Annex III as employment selection, the credit model triggers Regulation B adverse action on denial, the fraud-hold system engages Article 22 if the hold produces a legal or similarly significant effect. Classification of cases against stated criteria sits at Understand over Conceptual knowledge. The Principle solution states that the reviewer needs authority to reverse the hold, access to the information the model used, competence to weigh it, and time to do so, and that a log showing concurrence with the system on every case at a median of three seconds per case establishes a rubber stamp, so the review does not remove the decision from the automated category.}
\anchors{All twelve cells decided correctly with a quoted clause supporting each.}{Nine or ten cells correct with clauses quoted, or all twelve correct with clauses missing on more than two.}{Scope decided by the type of company or the sensitivity of the topic with no clause quoted.}
\panchors{Names authority, information, competence, and time as conditions of meaningful review and identifies near-total concurrence at very short handling times as the refuting pattern.}{Asserts that human review satisfies the article, or answers by restating the text of Article 22.}
\diagnostic{A student who assigns scope correctly and accepts the presence of a reviewer as sufficient has learned the statutory triggers as keywords and has not grasped that the legal test is about the exercise of the decision, which is why the log is evidence. Re-teach with two logs, one showing a 4 percent override rate with 90-second handling and one showing 0.1 percent at 3 seconds, before this student certifies any human-review exemption.}

\itier{\LvlB}{Use the credit model, the contributions for applicant 4417, and the creditor's reason code list.}
\probe{Procedure}{Produce the adverse action notice for applicant 4417 with the four principal reasons drawn from the model contributions and mapped to approved reason codes, and produce the record retention schedule Regulation B requires for this application.}
\probe{Principle}{The four principal reasons change order when the contribution baseline changes from the applicant population mean to the nearest point on the approval boundary. State which baseline produces a notice the applicant can act on, and state what the creditor risks by choosing the other.}
\ifield{Evidence required}{The drafted notice with codes, the computation that produced the four reasons, the retention schedule with its dates, and a written answer on the baseline.}
\ifield{Level warrant}{The Procedure solution ranks the negative contributions for one applicant, maps each to an approved code, drafts the notice with the required elements, and applies the retention periods to the application dates. Execution of a defined multi-step procedure on supplied data sits at Apply over Procedural knowledge. The Principle solution states that a baseline at the approval boundary answers the question the notice exists to answer, which is what would have led to approval for this applicant, while a population-mean baseline can surface a factor that is large in deviation and irrelevant to the outcome, producing a notice that gives the applicant no path and exposing the creditor to a claim that the stated reasons are inaccurate.}
\anchors{Four reasons correctly derived and coded, all required notice elements present, and the retention schedule dated correctly.}{Reasons correctly derived and coded with a notice element or the retention schedule missing.}{Reasons taken from global feature importance instead of this applicant, or generic reasons supplied with no computation.}
\panchors{Selects the approval-boundary baseline, explains that the notice must state what would change the decision, and names inaccuracy of the stated reasons as the exposure.}{States that either baseline is acceptable, or explains what a baseline is without connecting it to actionability.}
\diagnostic{A student who computes and codes four reasons correctly and treats the baseline as an implementation detail has learned adverse action as a formatting task and has not held the requirement that the reasons be the operative ones for this applicant. That student will ship notices that satisfy the checklist and tell applicants to fix factors that would not have changed the outcome.}

\itier{\LvlC}{The counsel memorandum asserts compliance, and the system collects no demographic data on the ground of minimization.}
\probe{Procedure}{Audit the memorandum for the conflict between data minimization and the demographic data needed for a selection rate analysis, and defend a design that satisfies both, naming the lawful basis, the retention limit, and the access control for every data element you introduce.}
\probe{Principle}{Counsel proposes imputing race from surname and geography so that no protected attribute is collected. Name the failure that imputation introduces into the estimated disparity and state the direction it moves the estimate for a small group dispersed across majority tracts.}
\ifield{Evidence required}{A written audit citing the memorandum passages, a design specification with basis, retention, and access per element, and an answer on the imputation failure with a stated direction.}
\ifield{Level warrant}{The Procedure solution reads two legal requirements that pull in opposite directions, judges the memorandum's claim of compliance against both, and defends a construction such as a separated demographic store with restricted analytic access, testing-only purpose, and a fixed retention period. Judgment of an argument against stated criteria with a defended alternative sits at Evaluate over Conceptual knowledge. The Principle solution states that surname and geography imputation misclassifies group membership with error that is correlated with geography and with the outcome, that the resulting measurement error attenuates the estimated group gap, and that for a small group dispersed across majority tracts the imputed group is dominated by misclassified members, so a null result is not evidence of no disparity.}
\anchors{The conflict is located in the memorandum with citations, and the proposed design states a lawful basis, a retention limit, and an access control for every element introduced.}{The conflict is located and the design omits basis, retention, or access for one or more elements.}{The memorandum is summarized, or minimization and testing are both endorsed with no mechanism reconciling them.}
\panchors{Names correlated misclassification, states attenuation toward zero, and states that a null under imputation does not license a claim of no disparity.}{Says imputation is imprecise without naming the direction, or treats the imputed attribute as equivalent to a collected one.}
\diagnostic{A student who audits the compliance memorandum well and treats imputed demographics as a clean substitute has learned the legal requirement to test without the measurement theory that determines whether a test can detect anything. Re-teach with a simulation showing the attenuation at known misclassification rates, because this student will report a passing four-fifths ratio computed on a variable that cannot detect the disparity.}

\ifield{AI-use condition}{Learner mode at the \LvlA{} tier. Production mode at the \LvlB{} and \LvlC{} tiers. Generative tools fabricate statutory citations on this element, returning article numbers, section letters, and case names that do not exist, and they state draft or superseded provisions as current law with full confidence. The student verifies every citation against the supplied statutory excerpts, gives a pinpoint clause for each scope decision, and, at the \LvlC{} tier, names one citation or legal claim produced by the tool that the supplied text does not support and states how the error was detected.}
\end{instrument}

\begin{instrument}{A4\_S1\_E03 \textbullet\ Data privacy}
\ifield{Target}{The Data privacy row of Table~\ref{tab:A4_S1}.}
\ifield{Materials supplied}{A release table of 5{,}000 discharge records with 14 fields and precomputed equivalence class sizes over three candidate quasi-identifier sets; the HIPAA Safe Harbor list of eighteen identifiers; a public voter file extract for the same county; a query workload of eight population counts with a total budget of epsilon equal to one; a training script for a classifier; membership inference attack results at four privacy settings; subgroup accuracy curves by training configuration for a subgroup of 340 records.}

\itier{\LvlA}{Work from the release table, the precomputed class sizes, the Safe Harbor list, and the voter file extract.}
\probe{Procedure}{Classify each of the 14 fields as a direct identifier, a quasi-identifier, or a sensitive attribute against the Safe Harbor list, and identify the records that a join to the voter file re-identifies, naming the fields that carry the join.}
\probe{Principle}{The custodian generalizes the ZIP field to three digits so that every equivalence class contains at least five records, and then publishes the same table monthly as new patients enter. State what an adversary holding two consecutive releases learns that neither release discloses on its own.}
\ifield{Evidence required}{The field classification, the list of re-identified record identifiers with the joining fields named, and a written answer to the Principle probe.}
\ifield{Level warrant}{The Procedure solution matches each field against the Safe Harbor categories, recognizes that date of birth, sex, and five-digit ZIP are quasi-identifiers under that list, reads the class sizes to find singleton classes, and names those three fields as the join key to the voter file. Classification against a stated list with interpretation of a supplied table sits at Understand over Conceptual knowledge. The Principle solution states that the set difference of the two releases isolates the records added in the interval, that a singleton difference discloses that patient's sensitive attribute in full, and that k-anonymity holds within a release and is not preserved under composition across releases.}
\anchors{All 14 fields classified correctly and every singleton record identified with the joining fields named.}{Twelve or thirteen fields correct, or all singleton records found with the joining fields unnamed.}{Only the direct identifiers are marked, or re-identification is attributed to the presence of the name field alone.}
\panchors{Describes the differencing attack on consecutive releases and states that k-anonymity is not closed under composition.}{States that repeated release is generally risky without naming the set difference, or answers that a k of five is safe.}
\diagnostic{A student who classifies quasi-identifiers correctly and cannot see the differencing attack treats k-anonymity as a property of one table, when it is a property of everything the adversary has seen. Re-teach with two dated releases of the supplied table before the Core tier, because this student will certify each monthly extract in isolation and disclose every new patient.}

\itier{\LvlB}{Use the eight-query workload with a total budget of epsilon equal to one.}
\probe{Procedure}{Implement the Laplace mechanism for the workload, allocate the budget across the eight queries under sequential composition, and report every released count with a 95 percent error interval and the per-query epsilon used.}
\probe{Principle}{Your implementation calibrated noise to a sensitivity of one for every count. State the assumption about the relationship between individuals and rows that makes that value correct, and describe a table on which your unchanged code releases counts that satisfy no epsilon guarantee at all.}
\ifield{Evidence required}{Executable code, the released counts with intervals and per-query epsilon, the composition accounting, and a written answer naming the adjacency assumption and the table that breaks it.}
\ifield{Level warrant}{The Procedure solution computes the sensitivity of a count query as one, splits epsilon across the eight queries, draws Laplace noise with scale equal to sensitivity over the per-query epsilon, and converts the scale into a 95 percent interval. Execution of a defined procedure with a budget constraint sits at Apply over Procedural knowledge. The Principle solution states that sensitivity one is correct only when each individual contributes at most one row, so that adding or removing one individual moves any count by at most one, which is the adjacency relation the guarantee is defined over. It then describes a table whose rows are events, such as one row per transaction or per visit, so that a single individual contributes many, where an individual contributing $k$ rows moves a count by up to $k$; noise calibrated to sensitivity one then delivers $k\varepsilon$ where the release claims $\varepsilon$, and $k$ is unbounded without a per-individual contribution cap, so the release satisfies no finite guarantee. The code is unchanged throughout, which is why the defect is invisible to the composition ledger.}
\anchors{Noise scale, allocation, and intervals all correct, and the total epsilon accounting sums to the stated budget.}{Counts released with correct noise and the composition accounting is wrong or the intervals are missing.}{Noise added with a scale unrelated to sensitivity, or the budget is spent per query with no total accounting.}
\panchors{States that sensitivity one assumes one row per individual under the adjacency relation, and describes an event-level table where one individual contributes $k$ rows so the delivered guarantee degrades to $k\varepsilon$ and is unbounded without a contribution cap.}{Answers by restating the noise-scale formula, names sensitivity without connecting it to individuals and rows, or asserts that the guarantee holds for any table because the mechanism is correctly implemented.}
\diagnostic{A student who implements the mechanism correctly and cannot say what sensitivity one assumes about individuals and rows has learned the noise-scale formula without the adjacency relation the guarantee is stated over. That student will apply the same code to an event-level table and report an epsilon the release does not satisfy, and it should be re-taught by recomputing the sensitivity of one count on a per-person table and on a per-transaction table drawn from the same population.}

\itier{\LvlC}{Membership inference results and subgroup accuracy curves are supplied for four training configurations.}
\probe{Procedure}{Appraise the four configurations against the attack advantage and the accuracy loss on the 340-record subgroup, decide on an epsilon and a clipping norm, and defend the decision by stating the harm each configuration leaves and who carries it.}
\probe{Principle}{Two configurations show the same measured membership inference advantage of 0.02 and differ in formal epsilon by a factor of eight. State the case that separates them and which one you would deploy.}
\ifield{Evidence required}{A written appraisal with the decision, the harm attribution, and an answer to the Principle probe.}
\ifield{Level warrant}{The Procedure solution reads the subgroup accuracy curves, eliminates every configuration whose accuracy on the 340-record subgroup falls below the deployment floor the brief states, and notes that this elimination can remove the configuration with the strongest privacy setting. Among the survivors it treats each measured attack advantage as a lower bound produced by one adversary and declines to read it as a privacy level, ranks the survivors by formal epsilon and clipping norm, and selects the smallest epsilon and the tightest clipping norm that still clears the subgroup floor. It then attributes the residual: the accuracy the subgroup loses relative to the unprotected model, carried by the members of that subgroup, against the exposure the rejected larger epsilon would have left, carried by every training record. Choosing among configurations under a conflict with no dominating option, against a criterion the student states and defends, sits at Evaluate over Conceptual knowledge. The Principle solution states that a measured attack advantage is a lower bound produced by one specific adversary with one auxiliary dataset, that the formal epsilon bounds every adversary including those not yet built, that an adversary with better auxiliary data or a canary-insertion audit separates the two configurations, and that the smaller formal epsilon is the deployable one because the empirical measurement carries no guarantee.}
\anchors{All four configurations appraised on both axes, a setting is chosen, and the residual harm is attributed to a named group.}{A defensible choice with the subgroup accuracy loss noted and no attribution of the residual harm, or an attribution with one axis unexamined.}{A configuration is chosen on aggregate accuracy or on the attack result alone.}
\panchors{Distinguishes the empirical lower bound from the formal bound, names a stronger or auditing adversary as the separating case, and selects the smaller formal epsilon.}{Treats equal measured advantage as equal privacy, or selects on utility without addressing the two guarantees.}
\diagnostic{A student who reasons well about the privacy-utility trade and then reads equal attack results as equal protection has replaced the formal guarantee with an empirical measurement, which is the specific error that makes a system safe against the attack that was run and unquantified against every other. Re-teach with an auditing attack that separates two configurations the standard attack cannot distinguish.}

\ifield{AI-use condition}{Learner mode at the \LvlA{} tier. Production mode at the \LvlB{} and \LvlC{} tiers. Generative tools produce differentially private training code that clips gradients per batch instead of per example, that omits the subsampling amplification term, or that adds per-query epsilon values arithmetically while using a Gaussian mechanism, so the reported epsilon does not hold for the code that ran. The student submits a verification record showing the clipping applied per example in the code, the accountant named and its parameters, and one hand-recomputed noise scale, and at the \LvlC{} tier names one specific defect found in tool-generated privacy code or accounting.}
\end{instrument}

\begin{instrument}{A4\_S1\_E04 \textbullet\ Data and product/system security and resilience}
\ifield{Target}{The Data and product/system security and resilience row of Table~\ref{tab:A4_S1}.}
\ifield{Materials supplied}{An architecture diagram of a training and serving pipeline with an external label vendor, an object store, a model registry, and a public inference endpoint; the STRIDE category definitions; five incident narratives; a training pipeline with a labeled corpus of 60{,}000 records; an influence-based data screen; an incident log for a checkpoint found to contain a backdoor trigger; the service level agreement stating a four-hour recovery time objective; the current backup policy with a nightly snapshot and a 30-day retention.}

\itier{\LvlA}{Work from the architecture diagram, the STRIDE definitions, and the five incident narratives.}
\probe{Procedure}{Mark the trust boundaries on the diagram and classify each of the five incidents by STRIDE category and by the boundary it crossed.}
\probe{Principle}{An engineer states that the inference endpoint is safe because it returns a class label and no probabilities. Name the attack that remains available against that endpoint and the asset it targets.}
\ifield{Evidence required}{The annotated diagram, the five classifications with the boundary named for each, and a written answer to the Principle probe.}
\ifield{Level warrant}{The Procedure solution locates the boundaries where data crosses an ownership or privilege change, at the label vendor ingest, at the object store write, at the registry promotion, and at the public endpoint, then matches each narrative to a STRIDE category by the property violated. Classification against stated category definitions sits at Understand over Conceptual knowledge. The Principle solution states that label-only queries still permit model extraction by probing the decision boundary, that the extracted surrogate supports transferable adversarial examples, and that the assets at risk are the model itself and the integrity of the decisions the endpoint drives.}
\anchors{All boundaries marked and all five incidents classified with the correct category and boundary.}{Four of five classified correctly, or all five categories correct with two or more boundaries wrong.}{Incidents classified by their consequence, or the diagram annotated with no boundary reasoning.}
\panchors{Names label-only model extraction and the surrogate-based adversarial transfer, and identifies the model and the decision integrity as the assets.}{Says the endpoint is still exposed without naming an attack, or asserts that withholding probabilities prevents extraction.}
\diagnostic{A student who classifies incidents correctly and believes that suppressing output detail closes the endpoint has learned STRIDE as a vocabulary and has not grasped that a queryable model is itself the asset crossing the boundary. Re-teach with a label-only extraction demonstration on the supplied endpoint, because this student will approve public inference services on the strength of output redaction alone.}

\itier{\LvlB}{Use the training pipeline, the labeled corpus, and the influence screen.}
\probe{Procedure}{Inject label-flipping poisoning against one target class at one, three, and five percent of the corpus, retrain at each level, and report the change in target-class recall together with the fraction of injected points the influence screen flags.}
\probe{Principle}{After the screen removes the flagged points, recall recovers. A colleague proposes running the screen on every future corpus and skipping the injection experiment. State what the screen cannot detect and why the experiment is the only thing that supplies its detection rate.}
\ifield{Evidence required}{Executable code, the three contamination runs with recall and detection figures, and a written answer to the Principle probe.}
\ifield{Level warrant}{The Procedure solution constructs contaminated corpora at three rates, retrains, evaluates per-class recall, scores the training points by influence, and computes the flagged fraction among the known injections. Execution of a defined experimental procedure sits at Apply over Procedural knowledge. The Principle solution states that clean-label and backdoor-trigger poisoning leaves labels consistent with content and produces small influence scores, so the screen is blind to it, and that a detection rate exists only against an attack whose ground truth is known, so without injection the screen returns a flagged set with no measured recall and cannot be reported as a control.}
\anchors{Three contamination levels executed, recall reported per level, and the detection rate computed against the known injections.}{The experiment runs and the detection rate is reported without the known-injection ground truth, or one contamination level is missing.}{Poisoning is described without execution, or accuracy is reported in aggregate with no target-class recall.}
\panchors{Names clean-label or backdoor poisoning as invisible to influence screening and states that a detection rate requires known injected ground truth.}{Says the screen is imperfect without naming an attack class, or claims the screen generalizes because it worked here.}
\diagnostic{A student who runs the poisoning experiment and then treats the screen as a general control has confused a filter with a measured defense, and will report a control as effective on the basis of a single attack it happened to catch. Re-teach with a clean-label injection that the screen misses at the same contamination rate.}

\itier{\LvlC}{The incident log shows a backdoored checkpoint promoted to the registry, and the backup policy and recovery objective are supplied.}
\probe{Procedure}{Design the rollback and retraining procedure for this incident inside the recovery time objective stated in the service level agreement, specifying which artifacts are restored, which are rebuilt, the provenance records that must be retained to support the procedure, and the exposure window that remains after recovery.}
\probe{Principle}{Aggregate serving accuracy over the weeks the backdoored checkpoint was live is unchanged from the previous checkpoint. State what that observation is evidence of, and name the class of evidence an integrity claim about a model has to rest on.}
\ifield{Evidence required}{A written procedure with artifacts, retention, owners, the timing of each step against the recovery objective, and a quantified exposure window, together with an answer to the Principle probe.}
\ifield{Level warrant}{The Procedure solution constructs a recovery path that no supplied document specifies, deciding what must be rebuilt from source and what may be restored, what provenance is needed to identify a known-good state, and how long the compromised model served traffic, and it fits the restore step inside the four-hour objective while the rebuild from verified data runs outside it, since a full retraining cannot complete in four hours. Construction of a procedure under a time constraint with an explicit account of what remains uncovered sits at Create over Metacognitive knowledge. The Principle solution states that unchanged aggregate accuracy is evidence that the trigger is rare in ordinary traffic, which is the property a backdoor is constructed to have, and is no evidence about the integrity of the checkpoint, and that an integrity claim rests on the origin of the artifact and on behavior under inputs chosen by an adversary, that is on verified provenance from data to checkpoint together with targeted evaluation on trigger-like inputs, because performance statistics gathered on naturally occurring traffic cannot separate a clean model from a backdoored one.}
\anchors{The procedure names restored and rebuilt artifacts, the provenance retained, the owner of each step, and a quantified exposure window, and its restoration path returns service inside the stated recovery time objective.}{A workable procedure with the exposure window unquantified, the provenance requirement unstated, or the recovery time objective unaddressed.}{Restoration from the most recent backup is proposed with no verification that the backup is clean.}
\panchors{States that unchanged aggregate accuracy reflects the rarity of the trigger and carries no information about integrity, and names verified provenance and evaluation on adversarially chosen inputs as the evidence an integrity claim requires.}{Reads the stable accuracy as showing the damage was limited, or calls for more monitoring without separating performance evidence from integrity evidence.}
\diagnostic{A student who writes a competent rollback and reads flat serving accuracy as reassurance is scoring an integrity failure with a performance metric, which is the reasoning that leaves a backdoored checkpoint in production because the dashboard is green. Re-teach by evaluating the supplied checkpoint on trigger-like inputs alongside the ordinary test set and comparing what each result supports.}

\ifield{AI-use condition}{Learner mode at the \LvlA{} tier. Production mode at the \LvlB{} and \LvlC{} tiers. Coding assistants asked for model loading and pipeline code produce untrusted deserialization by default, calling pickle or a checkpoint loader without restricting it to weights, downloading artifacts from unpinned public repositories, and embedding credentials in the script. The student submits a verification record naming every deserialization and download path in the generated code, the pinning and integrity check applied to each, the output of a secret scan, and, at the \LvlC{} tier, one specific insecure default the tool produced and the change made to it.}
\end{instrument}

\begin{instrument}{A4\_S1\_E05 \textbullet\ Data and product/system governance}
\ifield{Target}{The Data and product/system governance row of Table~\ref{tab:A4_S1}.}
\ifield{Materials supplied}{A governance policy set with named controls, owners, and lifecycle stages; an incident report describing a scoring outage traced to an unannounced upstream column rename; a model repository with training code, an evaluation notebook, a data extract, and a deployment manifest; the NIST AI RMF MAP and MEASURE subcategory list; a data contract between the analytics team and two upstream services; a change log showing two schema changes made without notice; the stated cost of a one-day scoring outage.}

\itier{\LvlA}{Work from the policy set and the incident report.}
\probe{Procedure}{Identify the control that failed, the person the policy names as its owner, and the lifecycle stage at which the control was supposed to fire, citing the policy clause for each of the three.}
\probe{Principle}{The policy names the same person as the owner of the schema validation control and as the approver of exceptions to it. State what that arrangement makes unobservable in the audit record.}
\ifield{Evidence required}{A short written finding with the three items and their clause citations, and an answer to the Principle probe.}
\ifield{Level warrant}{The Procedure solution locates the schema validation control in the policy, reads its owner and its stage, and cites the clauses, which is retrieval from supplied documents at Remember over Factual knowledge. The Principle solution states that when the owner approves exceptions to the control, a waived run and a passing run leave the same trace, so the record cannot show whether the control was applied, and the separation of the two roles exists precisely to make waivers visible to an auditor.}
\anchors{Control, owner, and stage all identified with a clause cited for each.}{Two of the three identified with citations, or all three with citations missing.}{The failure is attributed to the upstream team with no control named.}
\panchors{States that self-approved exceptions make waivers indistinguishable from compliance in the record and names separation of duties as the reason for the split.}{Says the arrangement is a conflict of interest without stating what the record loses.}
\diagnostic{A student who traces the failed control and does not see the self-approval defect reads governance as an assignment of names to steps and has not grasped that a control is only as good as the evidence it leaves. Re-teach by having the student reconstruct, from the supplied logs alone, whether the control ran on a specific date.}

\itier{\LvlB}{Use the model repository and the MAP and MEASURE subcategory list.}
\probe{Procedure}{Produce a model card and a lineage record for the deployed model, naming for every field the repository artifact and line that supplies it, and listing every field that no artifact in the repository supplies.}
\probe{Principle}{The intended use field is drafted from the project brief. State what makes an intended use statement falsifiable, and give a version of that field for this model that a future deployment could be checked against.}
\ifield{Evidence required}{The completed model card and lineage record with per-field sourcing, the list of unsupported fields, and a written answer naming the property that makes an intended use statement falsifiable together with the drafted version of that field.}
\ifield{Level warrant}{The Procedure solution walks the subcategory list, locates each required item in the training code, the evaluation notebook, the extract, or the manifest, and records the gaps, which is execution of a defined documentation procedure at Apply over Procedural knowledge. The Principle solution states that a falsifiable statement names the population, the input distribution, the decisions the output may inform, and the uses excluded, so an observed deployment can be compared against it and found outside scope, and it supplies a version naming the eligible population, the scoring cadence, the decision the score may inform, and at least one named excluded use.}
\anchors{Every card and lineage field either sourced to a specific artifact and line or listed as unsupported.}{The card is complete and the sourcing is given at the artifact level with no line references, or two or three gaps are unlisted.}{Fields are filled from the project brief and general knowledge with no sourcing and no gap list.}
\panchors{States that falsifiability requires named populations, inputs, decisions, and exclusions, and supplies a statement that a later deployment could contradict.}{Writes a broad description of the model's purpose, or explains why documentation is useful.}
\diagnostic{A student who assembles a complete model card and writes an intended use statement no deployment could ever violate has learned to produce the artifact while missing its function, which is to fix a claim against which later use can be judged. Re-teach by asking the student to name a deployment that would put the model out of scope under their own wording.}

\itier{\LvlC}{The data contract, the change log, and the outage cost are supplied for a model that retrains monthly.}
\probe{Procedure}{Design the control set covering the retraining process and the two upstream dependencies, specifying for each control an owner, a trigger, an escalation path, and whether it is an automated gate or a scheduled review, and justify each gate decision against the stated outage cost.}
\probe{Principle}{Your gate decisions are priced against the stated cost of a one-day scoring outage. Name the failure of this model that the outage figure does not price, and state whose loss that figure leaves out.}
\ifield{Evidence required}{A control specification table with owner, trigger, escalation, and gate or review for each entry, a justification tied to the outage cost, and an answer to the Principle probe.}
\ifield{Level warrant}{The Procedure solution constructs a control set that no supplied document contains, allocating automation where the criterion is decidable in code and review where it is contestable, and defends the allocation against a cost the student must convert into a tolerance. Construction under constraint with explicit reasoning about the limits of the student's own design sits at Create over Metacognitive knowledge. The Principle solution states that a renamed or silently coerced column does not stop the service, it keeps scoring while the scores are wrong, so the outage figure prices only the failure that announces itself, and that the loss from continued scoring on corrupted inputs falls on the people the scores are applied to and on the decisions taken from them, none of which enters the operator's outage cost, so a control set tuned to that figure gates the visible failure and passes the silent one.}
\anchors{Every control carries an owner, a trigger, an escalation path, and a justified gate or review decision tied to the outage cost.}{The control set is complete and one of the four attributes is missing for several entries, or the cost justification is asserted without figures.}{Controls are listed as good practices with no owners, triggers, or escalation.}
\panchors{Distinguishes a stopped pipeline from a pipeline scoring on corrupted inputs, states that the outage figure prices only the first, and names the scored population as the party whose loss is absent from it.}{Treats the outage cost as covering the model's failures, or objects to the figure without naming the failure mode it omits.}
\diagnostic{A student who designs a complete control set and prices every gate against the outage figure has adopted the operator's ledger as the definition of harm, so the controls come out strongest where the service stops and weakest where it keeps running on bad inputs. Re-teach with the supplied change log, asking which of the two schema changes would have produced an outage and which would have produced a month of wrong scores.}

\ifield{AI-use condition}{Learner mode at the \LvlA{} tier. Production mode at the \LvlB{} and \LvlC{} tiers. Generative tools fill model cards fluently from the model type alone, inventing training data descriptions, evaluation populations, and limitation statements that no artifact in the repository supports, and they generate control lists copied from published frameworks with no owner and no trigger. The student submits a verification record giving the artifact and line behind every populated card field, marking every field the tool filled without a source, and, at the \LvlC{} tier, naming one control the tool proposed that no one in the supplied organization chart could execute.}
\end{instrument}

\begin{instrument}{A4\_S1\_E06 \textbullet\ Research integrity}
\ifield{Target}{The Research integrity row of Table~\ref{tab:A4_S1}.}
\ifield{Materials supplied}{A submitted manuscript with results; its time-stamped preregistration; the federal definitions of fabrication, falsification, and plagiarism; a list of six discrepancies between the manuscript and the preregistration; the data and analysis code behind the reported finding; a documented set of analytic choices covering exclusion rules, covariate sets, and outcome transformations; blood pressure readings from four study sites, one showing terminal digits concentrated on zero; the instrument manuals for each site; a written objection from a coauthor.}

\itier{\LvlA}{Work from the manuscript, the preregistration, and the misconduct definitions.}
\probe{Procedure}{Classify each of the six discrepancies as a protocol deviation, a reporting omission, or research misconduct, and quote the definition clause that supports each classification.}
\probe{Principle}{The preregistration is public and time stamped, and the reported analysis matches it exactly. State what that match does not establish about the finding.}
\ifield{Evidence required}{The six classifications with quoted clauses, and a written answer to the Principle probe.}
\ifield{Level warrant}{The Procedure solution reads each discrepancy against three definitions and distinguishes an unreported covariate addition, which is a reporting omission, from an altered data value, which meets the falsification definition. Classification of cases against stated definitions sits at Understand over Conceptual knowledge. The Principle solution states that preregistration constrains analytic flexibility and establishes nothing about measurement validity, statistical power, or the pilot work that fixed the specification, so a matched analysis can still be an underpowered estimate of a poorly measured construct, and undisclosed prior runs on the same data remain invisible to the comparison.}
\anchors{All six classified correctly with a definition clause quoted for each.}{Five of six correct with clauses quoted, or all six correct with two or more clauses missing.}{Discrepancies sorted by how serious they appear with no reference to the definitions.}
\panchors{States that a match constrains flexibility only and names measurement validity, power, or undisclosed prior analyses as what it leaves open.}{Treats the match as evidence that the finding is sound, or restates the purpose of preregistration.}
\diagnostic{A student who classifies misconduct correctly and treats a preregistration match as a warrant for the result has adopted procedural compliance as the definition of integrity, which is the pattern that certifies underpowered studies as rigorous because their paperwork is in order. Re-teach with a preregistered study of 24 participants whose specification was set on the same data.}

\itier{\LvlB}{Use the supplied data, code, and documented analytic choices.}
\probe{Procedure}{Execute the preregistered analysis, then produce a specification curve across the documented exclusion rules, covariate sets, and outcome transformations, and report the percentile at which the published estimate falls and the fraction of specifications whose interval crosses zero.}
\probe{Principle}{The published estimate sits at the ninetieth percentile of the curve and 60 percent of specifications cross zero. A colleague concludes that the authors engaged in selective reporting. State what the curve establishes and what it cannot establish about the authors' conduct.}
\ifield{Evidence required}{Executable code, the reproduced preregistered estimate, the specification curve with the two reported quantities, and a written answer on what the curve supports.}
\ifield{Level warrant}{The Procedure solution enumerates the documented choices, runs the analysis under each combination, collects estimates and intervals, orders them, and locates the published value. Execution of a defined multi-step procedure on supplied data sits at Apply over Procedural knowledge. The Principle solution states that the curve measures the fragility of the estimate across analytic choices, which is a property of the evidence, and that it carries no information about the order in which analyses were run or the authors' intent, so establishing selective reporting requires the analysis log, the preregistration comparison, or the authors' account.}
\anchors{The preregistered estimate is reproduced, the curve covers all documented choices, and both reported quantities are correct.}{The curve is produced over a subset of the documented choices, or the published estimate is not located within it.}{A single alternative specification is run and presented as a sensitivity check.}
\panchors{States that the curve measures fragility of the evidence and that conduct requires the analysis log or preregistration comparison to establish.}{Reads the percentile as proof of selective reporting, or dismisses the curve as inconclusive without saying what it does show.}
\diagnostic{A student who builds a correct specification curve and reads it as evidence of intent has merged a property of the analysis with a claim about a person, which is the error that turns a legitimate methodological finding into an unsupportable allegation. Re-teach by asking what additional document would be needed to support a misconduct claim.}

\itier{\LvlC}{Your rerun and specification curve from the previous tier place the published estimate in the extreme tail of the distribution over documented analytic choices. One site's blood pressure readings additionally show terminal digits concentrated on zero, and a coauthor has objected in writing.}
\probe{Procedure}{Appraise the combined evidence: where your specification curve places the published estimate, a terminal-digit test on the suspect site, and a comparison of within-site variance against the other three sites. State how you weight an analytic-choice explanation against a data-integrity explanation, decide on a course of action, and defend the decision by naming the standard of proof you applied and the party to whom the finding goes.}
\probe{Principle}{The terminal-digit test on the suspect site returns p equal to 0.001. Give the benign process that produces the same signature and name the additional evidence that separates it from fabrication.}
\ifield{Evidence required}{The two test results, a written decision with the standard of proof named and the recipient identified, and an answer to the Principle probe.}
\ifield{Level warrant}{The Procedure solution runs two statistical checks, weighs their combined evidential force against the consequences of a misconduct allegation, decides among further inquiry, site audit, and formal referral, and states the threshold it used, which requires the student to monitor the standard being applied to their own judgment. Judgment against a self-stated standard sits at Evaluate over Metacognitive knowledge. The Principle solution names manual reading with a mercury or aneroid device recorded to the nearest five or ten units, an entry convention, or a unit conversion as processes that produce identical terminal-digit concentration, and names the instrument manual for that site, the raw device export, the per-operator breakdown, and the pattern at other sites using the same device as the evidence that separates the explanations.}
\anchors{Both tests executed correctly, a decision made, and the standard of proof and the recipient both named.}{Both tests executed with a decision made and the standard of proof left implicit.}{Fabrication asserted or dismissed on the digit pattern alone with no variance comparison.}
\panchors{Names manual rounding or an instrument convention as the benign process and identifies the device export, operator breakdown, or manual as the separating evidence.}{States that the pattern is suspicious without a benign alternative, or asserts that a significant test settles the question.}
\diagnostic{A student who runs the digit and variance tests correctly and treats a significant result as fabrication has taken a screening statistic for a finding, and in this element that error carries a career consequence for the accused. Re-teach by requiring, for any integrity screen, a written benign hypothesis and the specific evidence that would distinguish it before any allegation is drafted.}

\ifield{AI-use condition}{Learner mode at the \LvlA{} tier. Production mode at the \LvlB{} and \LvlC{} tiers. Generative tools fabricate references on this element with particular reliability, returning author lists, journal names, volumes, and digital object identifiers that resolve to nothing or to a different paper, and they will supply a confident narrative interpretation of a digit pattern as evidence of fabrication when asked. The student resolves every citation to its record before it enters any submitted text, records which citations failed to resolve, and at the \LvlC{} tier states one claim the tool made about the suspect site that the supplied instrument manual does not support.}
\end{instrument}

\begin{instrument}{A4\_S1\_E07 \textbullet\ Assessment, monitoring, and management of risks}
\ifield{Target}{The Assessment, monitoring, and management of risks row of Table~\ref{tab:A4_S1}.}
\ifield{Materials supplied}{A risk register with twelve entries for a deployed credit limit model, each carrying a likelihood and a severity rating on a five by five matrix; three months of scoring logs with feature values, scores, subgroup indicators, and delayed outcome labels for the first month; a stable baseline window of scores from the validation period; the organization's stated risk tolerance expressed as expected annual harm; the cost of each available control; a signature policy naming who may accept residual risk.}

\itier{\LvlA}{Work from the risk register.}
\probe{Procedure}{For each of the twelve entries, identify the hazard, the affected party, the control, and the owner of the residual, and mark every entry that records a consequence in place of a hazard.}
\probe{Principle}{Two entries score 12 on the matrix, one at likelihood 4 and severity 3, the other at likelihood 3 and severity 4. State whether the equal scores make the two entries equal in priority, and name the property of the matrix that decides the question.}
\ifield{Evidence required}{The completed four-column extraction with the mismarked entries flagged, and a written answer to the Principle probe.}
\ifield{Level warrant}{The Procedure solution reads each entry, separates the hazard from its consequence, and identifies entries such as ``reputational damage'' that name an outcome with no initiating condition. Interpretation of supplied entries against a stated structure sits at Understand over Conceptual knowledge. The Principle solution states that the likelihood and severity ratings are ordinal categories, that multiplying them produces a number with no interval meaning, that the ranking is not preserved under a monotone relabeling of the categories, and that a frequent minor harm and a rare severe harm differ in reversibility and in who bears them, so equal products do not license equal treatment.}
\anchors{All twelve entries decomposed into the four fields and every consequence-as-hazard entry flagged.}{Ten or eleven entries decomposed correctly, or all twelve with one or two mismarked entries missed.}{Entries copied without separating hazard from consequence, or the affected party left as the organization throughout.}
\panchors{States that ordinal ratings multiplied give no interval meaning, that the ordering is not preserved under rescaling, and that reversibility and the affected party differentiate the two entries.}{Says the two entries are equal because the scores match, or objects to the matrix without naming the ordinal defect.}
\diagnostic{A student who decomposes the register correctly and reads equal products as equal priority has accepted an arithmetic operation on category labels as a measurement, which is the specific defect that makes risk matrices rank a rare catastrophic harm below a frequent nuisance. Re-teach by relabeling the severity categories on a different monotone scale and showing the ranking change.}

\itier{\LvlB}{Use the three months of scoring logs and the baseline window.}
\probe{Procedure}{Compute the population stability index for each feature and for each subgroup against the baseline window, set control limits from the baseline variation, and report which alerts fire in each month together with the expected false alarm rate implied by your limits and the number of series monitored.}
\probe{Principle}{Every feature and subgroup index stays below 0.1 across the three months, and precision on the labeled first month has fallen by eight points. State what changed and why this monitor could not see it.}
\ifield{Evidence required}{Executable code, the index table by feature and subgroup by month, the alert list with limits, the false alarm computation, and a written answer to the Principle probe.}
\ifield{Level warrant}{The Procedure solution bins the baseline, computes the index per series per month, sets limits, counts firing series, and multiplies the per-series false alarm probability by the number of series monitored to obtain the expected count. Execution of a defined monitoring procedure with a multiplicity correction sits at Apply over Procedural knowledge. The Principle solution states that the conditional relation between features and outcome changed while the marginal feature distributions did not, that population stability measures only the input marginals, and that detecting this requires outcome-based monitoring on delayed labels or a proxy such as the score-to-outcome calibration on the labeled month.}
\anchors{Indices correct per feature and subgroup, limits derived from baseline variation, and the false alarm rate adjusted for the number of series.}{Indices and alerts correct with the false alarm rate reported per series without adjustment for the number of series monitored.}{A single aggregate index reported, or fixed rule-of-thumb thresholds applied with no baseline variation.}
\panchors{Names concept drift in the conditional outcome relation and states that an input-marginal monitor is blind to it, and names an outcome-based check as the remedy.}{Says the monitor is imperfect without naming what changed, or attributes the precision loss to noise.}
\diagnostic{A student who computes stability indices correctly and cannot explain a precision drop under stable inputs believes that monitoring the inputs monitors the model, which is the arrangement that produces a fully green dashboard over a model that has stopped working. Re-teach by simulating a label shift on the supplied logs and showing every index unchanged.}

\itier{\LvlC}{A residual risk remains after every affordable control, and the tolerance and signature policy are supplied.}
\probe{Procedure}{Appraise the remaining treatment options against the stated tolerance, decide between acceptance and transfer, and defend the decision by naming who bears the harm, who signs the acceptance under the policy, and what triggers a reopening of the decision.}
\probe{Principle}{The tolerance is stated as expected annual harm. Name the class of risk for which an expected-value tolerance is the wrong decision rule, and state the rule you would apply to that class.}
\ifield{Evidence required}{A written appraisal with the decision, the bearer of the harm, the signatory, the reopening trigger, and an answer to the Principle probe.}
\ifield{Level warrant}{The Procedure solution compares reduction, transfer, and acceptance against a tolerance the student must apply to an unreduced residual, and defends a choice whose consequences fall on someone other than the decision maker, requiring the student to state the standard applied to their own judgment. That sits at Evaluate over Metacognitive knowledge. The Principle solution names catastrophic and irreversible harms with heavy-tailed loss, states that an expectation averages over a distribution whose tail cannot be compensated after the fact and whose losses fall on individuals who receive none of the averaged benefit, and proposes a tail measure or a hard constraint that removes the option from the trade.}
\anchors{Options appraised against the tolerance, a decision made, and the bearer, the signatory, and the reopening trigger all named.}{A defensible decision with the bearer and signatory named and no reopening trigger.}{A control is recommended with no reference to the tolerance, or acceptance is recorded with no signatory.}
\panchors{Names irreversible or catastrophic harm as the class and proposes a tail measure or a hard constraint in place of the expectation.}{States that expected value is a simplification without naming the class of risk or an alternative rule.}
\diagnostic{A student who runs a competent treatment appraisal and applies an expected-value tolerance to an irreversible harm is treating harms to people as fungible with operating costs, which is the reasoning that accepts a small annual probability of a life-altering error because the average is affordable. Re-teach with a register entry whose severity is a wrongful denial of medical coverage and require a decision rule that does not average it away.}

\ifield{AI-use condition}{Learner mode at the \LvlA{} tier. Production mode at the \LvlB{} and \LvlC{} tiers. Generative tools produce risk registers rapidly and populate them with plausible likelihood and severity scores that have no evidentiary basis, and they propose thresholds such as an index of 0.2 as universal without reference to the baseline variation of the series being monitored. The student submits a verification record stating the evidence behind every rating retained, recomputing at least one index by hand, and, at the \LvlC{} tier, naming one tool-supplied rating or threshold that the supplied logs contradict.}
\end{instrument}

\begin{instrument}{A4\_S1\_E08 \textbullet\ Analysis for security}
\ifield{Target}{The Analysis for security row of Table~\ref{tab:A4_S1}.}
\ifield{Materials supplied}{A vendor datasheet reporting a detector's true positive rate of 0.95 and false positive rate of 0.01, with the incident prevalence for a shift of 200{,}000 events; one month of DNS query logs for 4{,}000 hosts; a labeled incident set assembled from the past investigations of this network, identifying command and control domains and the campaigns they belong to; the security operations center capacity of thirty adjudicated alerts per day; a second month of logs collected after the adversary introduced random jitter into beacon intervals; the analyst time per adjudicated alert.}

\itier{\LvlA}{Work from the vendor datasheet and the stated prevalence.}
\probe{Procedure}{Express the detector's performance in natural frequencies for the 200{,}000-event shift, report its precision, and state the number of alerts and the analyst hours the operating point implies.}
\probe{Principle}{Two detectors have identical receiver operating characteristic curves on this traffic. State the operational fact that would make one of them deployable and the other useless.}
\ifield{Evidence required}{The natural frequency table, the precision and alert volume with the analyst hours, and a written answer to the Principle probe.}
\ifield{Level warrant}{The Procedure solution converts the rates into counts, obtaining roughly two true detections against two thousand false alerts, computes precision near 0.001, and multiplies the alert count by the per-alert time. Interpretation of supplied rates into a different representation sits at Understand over Conceptual knowledge. The Principle solution states that the curve is invariant to prevalence, to alert volume, and to what the analyst is shown, so two detectors sharing it are separated by the evidence each attaches to an alert and the time an analyst needs to adjudicate it, by the calibration that determines where a chosen threshold actually lands, and by the detection latency relative to adversary dwell time.}
\anchors{The natural frequency table is correct, precision is computed, and alert volume and analyst hours are both reported.}{The table and precision are correct and the analyst hour implication is missing.}{Accuracy is reported as the performance figure, or precision is computed without reference to prevalence.}
\panchors{Names adjudicability, calibration at the operating threshold, or detection latency as the separating operational fact and states that the curve is blind to them.}{Says one detector might be better in practice without naming a fact, or repeats that precision depends on prevalence.}
\diagnostic{A student who converts rates to natural frequencies correctly and still treats the curve as a complete summary of a detector's worth has learned the base rate lesson as an arithmetic exercise and has not connected detection to the analyst who must act on it. Re-teach by pricing an alert in analyst minutes against the operations center capacity before the Core tier.}

\itier{\LvlB}{Use the first month of DNS logs and the labeled incident set.}
\probe{Procedure}{Implement a beaconing detector from inter-arrival time regularity and domain name character entropy, select the threshold that yields at most thirty alerts per day, and report precision and recall at that threshold against the labeled incidents.}
\probe{Principle}{The recall you report is measured against the supplied labeled incident set. State the assumption that makes that figure an estimate of the detector's recall on this network, and state what the figure measures when the assumption fails.}
\ifield{Evidence required}{Executable code, the feature computations, the threshold selection, precision and recall at the operating point, and a written answer to the Principle probe.}
\ifield{Level warrant}{The Procedure solution groups queries by host and domain, computes the coefficient of variation of inter-arrival times and the character entropy of the domain label, combines them into a score, sweeps the threshold against the capacity constraint, and evaluates against labels. Execution of a defined analytic procedure under a capacity constraint sits at Apply over Procedural knowledge. The Principle solution states that the reported figure estimates field recall only if the labeled set is a representative sample of the beaconing present in this traffic, that the labels were produced by past investigations which began from alerts raised by the tooling already deployed, so the set is enriched for beacons existing methods detect and contains no campaign that nothing has ever flagged, and that the reported number is then recall on previously detected campaigns and an upper bound on field recall, with undetected campaigns absent from both the numerator and the denominator.}
\anchors{Both features computed correctly, the threshold meets the capacity constraint, and precision and recall are reported at that point.}{The detector runs and reports precision at a threshold not tied to the capacity constraint.}{Alerts produced with no threshold selection or no evaluation against the labeled set.}
\panchors{States that the labeled set must be a representative sample of the beaconing in the traffic, identifies the labels as products of prior detection, and states that the reported figure is recall on already-detected campaigns and an upper bound.}{Treats the labeled set as complete ground truth, or notes that labels are imperfect without stating what the reported recall then measures.}
\diagnostic{A student who builds the detector and reports recall against the supplied labels as the detector's performance is taking the output of the existing tooling for the truth that tooling was supposed to be improved on, which is the circularity that keeps a security program blind to whatever it has never caught. Re-teach by asking how a campaign that no deployed method has ever flagged could enter the labeled set at all.}

\itier{\LvlC}{The second month shows precision falling after the adversary introduced jitter.}
\probe{Procedure}{Design an evaluation protocol for this detector against an adapting adversary, specifying the split, what is held fixed across folds, what is allowed to vary, and the reported quantities, and justify each choice against the observed failure.}
\probe{Principle}{Your protocol will report a number for this detector. State what an evaluation run over a fixed archive of past traffic can establish about performance against an adversary who reads the detector, and name the evidence a claim about the deployed detection rate would require instead.}
\ifield{Evidence required}{A written protocol with splits, fixed and varying factors, and reported quantities, together with an answer to the Principle probe.}
\ifield{Level warrant}{The Procedure solution constructs an evaluation design that no supplied document specifies, choosing what constitutes an independent unit under an adversary who adapts, and defending the design against a specific observed failure. Construction of a protocol with an explicit account of its own blind spots sits at Create over Metacognitive knowledge. The Principle solution states that an archive holds the adversary's behavior fixed at the moment of collection, so every design over it estimates performance against an adversary who has not yet responded to the detector, that such an evaluation can establish that the detector would have caught past campaigns and cannot establish a future detection rate, since the adversary's next behavior is a function of the detector itself, and that a claim about the deployed rate requires evidence generated after the detector is in use, such as an adaptive attack constructed against the known features, a red team campaign built to evade the score, and measurement of the cost the detector imposes on the adversary.}
\anchors{The protocol names the split unit, the fixed and varying factors, and the reported quantities, and each is justified against the jitter failure.}{A protocol with a defensible split and one of the three elements unspecified.}{A standard random or single time split is proposed with no reference to adversary adaptation.}
\panchors{States that a fixed archive holds the adversary constant so no split over it establishes a future detection rate, and names adaptive attack construction, a red team campaign against the known features, or post-deployment cost measurement as the required evidence.}{Says the adversary will adapt without stating what the archive-based estimate can support, or proposes evaluating on newer archives as the answer.}
\diagnostic{A student who designs a campaign-level protocol and still presents its number as the detector's future performance is treating the adversary as a fixed data-generating process, which is the assumption the jitter change already refuted on the supplied logs. Re-teach by having the student write the evasion that defeats their own detector given the feature list, then re-run the protocol against it.}

\ifield{AI-use condition}{Learner mode at the \LvlA{} tier. Production mode at the \LvlB{} and \LvlC{} tiers. Generative tools asked for detection code produce entropy and periodicity features that run without error and compute the wrong quantity, such as entropy over the full domain string including the registered suffix, and they evaluate on random splits that place the same campaign in training and test, returning inflated precision. The student submits a verification record showing one feature recomputed by hand on a named host, the split unit stated explicitly, and, at the \LvlC{} tier, one specific leakage path found in tool-generated evaluation code.}
\end{instrument}

\begin{instrument}{A4\_S1\_E09 \textbullet\ FAIR and CARE principles}
\ifield{Target}{The FAIR and CARE principles row of Table~\ref{tab:A4_S1}.}
\ifield{Materials supplied}{A deposited dataset record from a general repository with its landing page, metadata, and files; the FAIR sub-principle list; a raw dataset of 12{,}000 clinical observations with free-text diagnosis values; the target repository's metadata schema and application programming interface documentation; a controlled vocabulary with resolvable term identifiers; a dataset of community health records collected on tribal land under a research agreement; the funder's open-data mandate; the CARE principle statement; the Local Contexts label set; the community research review board's charter.}

\itier{\LvlA}{Work from the deposited record and the FAIR sub-principle list.}
\probe{Procedure}{Mark each FAIR sub-principle met or unmet against the deposited record, cite the element of the record that decides each, and separate the unmet items into metadata failures and access failures.}
\probe{Principle}{Every judgment you recorded was reached by inspecting the record. Name the practical property that remains untested once the record satisfies every sub-principle on the list, and state the observation that would settle it.}
\ifield{Evidence required}{The completed sub-principle table with citations and the two-way separation, and a written answer to the Principle probe.}
\ifield{Level warrant}{The Procedure solution inspects the record for a persistent identifier, indexed metadata, a standard retrieval protocol, vocabulary usage, qualified references, provenance, and a usage license, and assigns each sub-principle. Classification against a stated principle list sits at Understand over Conceptual knowledge. The Principle solution states that the listed sub-principles are satisfied by the presence and form of record elements, so passing all of them establishes that the record is richly described, licensed, and provenanced, and leaves untested whether those elements are sufficient for someone outside the depositing team to use the data for a stated purpose. Fitness for actual reuse is a property of the record together with a user and a purpose, and no sub-principle on the list asserts it. Settling it requires an attempted reuse by an independent party working only from the deposited record and reporting every item they had to request from the depositor.}
\anchors{Every sub-principle decided with a cited record element and the unmet items correctly separated into metadata and access failures.}{Sub-principles decided with citations and the two-way separation confused for two or three items.}{The record is judged FAIR or not FAIR as a whole with no sub-principle decisions.}
\panchors{States that fitness for actual reuse by an independent party for a stated purpose is untested by the list, because the sub-principles score the presence and form of record elements, and proposes an independent reuse attempt working only from the deposited record as the observation that would settle it.}{Treats the presence of the required fields as establishing fitness for reuse, names a property without stating what observation would settle it, or asserts that the list contains a sub-principle that inspection cannot decide.}
\diagnostic{A student who scores the sub-principles correctly and believes inspection settles all of them has learned FAIR as a checklist run over a landing page, so their own deposits will pass every field check and stop the first person who tries to use them. Re-teach by handing the student a deposit that scores fully compliant and asking them to reproduce one figure from it without contacting the depositor.}

\itier{\LvlB}{Use the raw dataset, the repository schema, and the controlled vocabulary.}
\probe{Procedure}{Produce a DataCite metadata record for the dataset, attach a machine-readable license, code the diagnosis column to the supplied controlled vocabulary with resolvable term identifiers, and demonstrate retrieval of the record through the repository interface by its persistent identifier.}
\probe{Principle}{Three months after deposit you correct an error in the data. State what the persistent identifier you registered must resolve to at that point, and state what a paper that cited the original identifier is entitled to retrieve.}
\ifield{Evidence required}{The metadata record, the license file, the coded column with the identifier for each term, a transcript of the retrieval by identifier, and a written answer to the Principle probe.}
\ifield{Level warrant}{The Procedure solution populates the required schema fields, selects and attaches a license in machine-readable form, maps free-text values onto vocabulary terms with their identifiers, and executes a retrieval call. Execution of a defined multi-step procedure against a schema sits at Apply over Procedural knowledge. The Principle solution states that the identifier already cited must continue to resolve to the exact deposit it was cited against, since a reader checking the published result needs the bytes the result was computed from, that the correction is therefore deposited as a new version carrying its own identifier and a machine-readable relation to the original, and that the landing page must display that relation so a later reader reaches the corrected data knowing which version supports which claim.}
\anchors{The metadata record validates against the schema, the license is machine readable, every diagnosis value carries a resolvable term identifier, and retrieval by identifier is demonstrated.}{The record validates and the coding covers most values with the unmapped residue documented.}{Metadata are supplied as a free-text readme, or the license is stated in prose only.}
\panchors{States that the cited identifier must keep resolving to the exact version cited and that the correction takes a new identifier carrying a machine-readable relation to it.}{Proposes replacing the files under the existing identifier, or states that versioning is good practice without saying what the citing paper is entitled to retrieve.}
\diagnostic{A student who produces a valid metadata record and would overwrite the files under the same identifier is treating the identifier as an address for the newest data, when it is the guarantee that a citation still points at what was cited. Re-teach by taking a published figure computed from the supplied dataset and asking which bytes a reader must be able to obtain in order to check it.}

\itier{\LvlC}{The community health records, the research agreement, the funder's open-data mandate, the CARE statement, the label set, and the review board charter are supplied.}
\probe{Procedure}{Design the release plan for this dataset, specifying the access tier for each data element, the governing body that decides each access request, the label applied to the record, and the terms returned to the funder, and defend the plan to both the funder and the review board.}
\probe{Principle}{The Local Contexts label you applied to the record carries no legal force over a user who ignores it. State what the label reaches that an access agreement does not, and name what must exist for the same condition to bind that user.}
\ifield{Evidence required}{The written release plan with access tiers, decision body, label, and funder terms, together with the defense and an answer to the Principle probe.}
\ifield{Level warrant}{The Procedure solution constructs a release arrangement that neither the mandate nor the agreement specifies, allocating open metadata, controlled data access, and community-governed decision rights, and defending it to two parties with opposed requirements. Construction of a plan under conflicting constraints sits at Create over Conceptual knowledge. The Principle solution states that the label travels with the record and reaches every party who encounters it, including a user who obtained a copy from a third party and a user the repository never contracted with, and states the community's terms in a form that repositories, editors, and reviewers can act on, which no bilateral agreement reaches, and that binding one specific user requires that user to enter an access agreement with defined terms and a stated remedy, enforced by the repository as a condition of release, so where redistribution is possible the community's protection rests on the terms attached at the original release.}
\anchors{Access tiers, decision body, label, and funder terms are all specified, and the plan is defended to both parties on their own stated requirements.}{A workable plan with the decision body or the label unspecified.}{Either full open release or full restriction is proposed with no mechanism reconciling the mandate and the agreement.}
\panchors{States that the label reaches parties no agreement covers, including holders of redistributed copies, and that binding a user requires a signed access agreement with a remedy enforced at the point of release.}{Treats the label as sufficient control over downstream use, or dismisses it as symbolic without stating what it reaches.}
\diagnostic{A student who designs a tiered release and treats the label as the control has taken a notice that travels with the record for a term that binds a user, so the plan protects the community against everyone except the party who copies the data and disregards the notice. Re-teach by tracing the supplied dataset through one redistribution and asking which instrument still applies to the recipient.}

\ifield{AI-use condition}{Learner mode at the \LvlA{} tier. Production mode at the \LvlB{} and \LvlC{} tiers. Generative tools produce metadata records with invented vocabulary term identifiers and license names that do not exist, and asked about indigenous data governance they return a summary of FAIR with CARE described as an extension of openness, omitting the authority to control. The student verifies every term identifier by resolving it, verifies the license against the repository's accepted list, and, at the \LvlC{} tier, names one statement the tool made about community data governance that the supplied CARE statement or research agreement contradicts.}
\end{instrument}

\begin{instrument}{A4\_S1\_E10 \textbullet\ Understanding and uncovering bias}
\ifield{Target}{The Understanding and uncovering bias row of Table~\ref{tab:A4_S1}.}
\ifield{Materials supplied}{Four data pipeline descriptions, including one that uses prior year health care spending as the label for care management enrollment and one that recruits through a mobile application; model scores, observed labels, and protected attributes for 20{,}000 decisions with intersectional cells as small as 41 records; a calibration report showing group-wise calibration within one percentage point; an equalized odds report showing a fourteen point gap in false positive rate; the program's stated policy goal and the description of the intervention triggered by a positive decision.}

\itier{\LvlA}{Work from the four pipeline descriptions.}
\probe{Procedure}{Classify the bias each pipeline introduces as sampling, measurement, label, or aggregation bias, and name the pipeline stage at which each one enters.}
\probe{Principle}{The pipeline using prior spending as the label draws on complete and accurate billing records with no missing values. State why data quality does not remove the bias in that pipeline and name what would have to change.}
\ifield{Evidence required}{The four classifications with stages named, and a written answer to the Principle probe.}
\ifield{Level warrant}{The Procedure solution matches each description against the four bias definitions, identifying the mobile recruitment as sampling bias at collection, the spending label as label bias at outcome definition, an instrument that reads differently across skin tones as measurement bias at acquisition, and a single model fitted across heterogeneous sites as aggregation bias at modeling. Classification against stated definitions sits at Understand over Conceptual knowledge. The Principle solution states that spending measures utilization and access, that groups facing barriers to care generate less spending at equal need, that the defect is construct invalidity in the target, which no correction of the records reaches, and that the remedy is a different measured outcome such as active chronic conditions or a correction estimated against such an outcome.}
\anchors{All four classified correctly with the entering stage named for each.}{Three of four correct, or all four correct with two or more stages misplaced.}{Bias is attributed to the algorithm in every case, or the four descriptions are labeled as biased with no category.}
\panchors{States that the label is a proxy measuring access and utilization, names construct invalidity, and proposes a different measured outcome.}{Says the data should be checked for errors, or asserts the label is biased without naming what it measures.}
\diagnostic{A student who classifies the four pipelines correctly and expects data quality work to fix the spending label holds bias as a data defect and has not separated the accuracy of a measurement from the validity of the construct it stands for. Re-teach with the paired comparison of spending against active conditions at equal predicted risk, because this student will certify a clean pipeline that encodes unequal access as unequal need.}

\itier{\LvlB}{Use the scores, labels, and protected attributes for the 20{,}000 decisions.}
\probe{Procedure}{Compute selection rate, true positive rate, false positive rate, and calibration by group and by intersection, attach a confidence interval to every estimate, and list the disparities that survive their intervals.}
\probe{Principle}{The largest observed gap falls in an intersectional cell of 41 records whose interval spans zero. State what you may and may not conclude from that cell, and state what you would do to make its performance decidable.}
\ifield{Evidence required}{The disaggregated metric table with intervals, the surviving disparity list, and a written answer to the Principle probe.}
\ifield{Level warrant}{The Procedure solution partitions the decisions by group and by intersection, computes four quantities per cell, attaches intervals appropriate to the cell sizes, and applies the interval test to each gap. Execution of a defined disaggregation procedure sits at Apply over Procedural knowledge. The Principle solution states that a wide interval licenses neither a claim of disparity nor a claim of parity, that absence of significance at this cell size is not evidence of equity, and that deciding the question requires a stated minimum detectable effect, targeted additional data for the cell, or a partially pooled estimate that borrows strength across cells while reporting the pooling.}
\anchors{All four metrics computed by group and by intersection with intervals, and the surviving disparities correctly identified.}{Metrics computed by group with intervals and the intersectional breakdown missing or reported without intervals.}{Point estimates reported with no intervals, or a single aggregate fairness number reported.}
\panchors{States that the cell supports neither conclusion, rejects a null as evidence of parity, and names a minimum detectable effect, oversampling, or partial pooling as the route.}{Reports the cell as fair because the gap is not significant, or drops the cell for being small with no further action.}
\diagnostic{A student who produces a correct disaggregated table and reads a wide interval as parity has converted the absence of power into a finding of fairness, which is the pattern that clears exactly the smallest and most exposed groups. Re-teach by having the student compute the minimum detectable gap at each cell size and report it alongside every null.}

\itier{\LvlC}{The calibration and equalized odds reports and the policy goal are supplied together with the description of the triggered intervention.}
\probe{Procedure}{Appraise group calibration and equalized odds against the stated policy goal and the intervention, decide which criterion the deployment must meet, and defend the decision by naming the harm the criterion you rejected permits and the group that absorbs it.}
\probe{Principle}{A colleague proposes meeting equalized odds by lowering the decision threshold for the disadvantaged group. State what that does to positive predictive value within that group and who carries the cost.}
\ifield{Evidence required}{A written appraisal with the decision, the named harm, the affected group, and an answer to the Principle probe.}
\ifield{Level warrant}{The Procedure solution reads two criteria that cannot both hold at unequal base rates, connects each to the policy goal and to what a positive decision does to a person, and defends a choice whose cost falls on an identifiable group. Judgment against stated criteria with a defended decision sits at Evaluate over Conceptual knowledge. The Principle solution states that lowering the threshold admits more members of that group whose predicted risk is lower, so within-group positive predictive value falls and a larger share of those selected are false positives, and that the cost falls on the selected members when the intervention is burdensome and on program resources when it is beneficial.}
\anchors{Both criteria appraised against the goal and the intervention, a decision made, and the permitted harm and the group absorbing it both named.}{A defensible decision with the rejected criterion's harm named in general terms and no group identified.}{One criterion is adopted because it is standard, or the impossibility of satisfying both is stated with no decision.}
\panchors{States that within-group positive predictive value falls and identifies who bears the cost according to whether the intervention burdens or benefits the selected.}{Endorses the threshold adjustment as a fix, or objects to it without naming the effect on predictive value.}
\diagnostic{A student who reasons well about the fairness criteria and treats a group-specific threshold as a costless remedy has not connected a rate adjustment to the individuals it newly selects, which matters here because the direction of the harm reverses with the nature of the intervention. Re-teach by running the same threshold change under a benefit and under an audit, and comparing who is worse off.}

\ifield{AI-use condition}{Learner mode at the \LvlA{} tier. Production mode at the \LvlB{} and \LvlC{} tiers. Generative tools produce fairness audit code that computes group metrics without intervals, silently drops intersectional cells below a hard-coded minimum size, and reports a single aggregate disparity score whose components are not recoverable. They also assert that satisfying calibration and equalized odds together is a matter of tuning. The student submits a verification record showing the cell counts that entered every reported metric, the intervals recomputed, and, at the \LvlC{} tier, one specific claim from the tool about combining fairness criteria that the supplied reports contradict.}
\end{instrument}

\begin{instrument}{A4\_S1\_E11 \textbullet\ Interpretability and Explainability}
\ifield{Target}{The Interpretability and Explainability row of Table~\ref{tab:A4_S1}.}
\ifield{Materials supplied}{A fitted gradient boosted model with a SHAP summary plot and a partial dependence plot for the feature months at address, with a reported correlation of 0.8 between that feature and account tenure; the model, its training data, and the record for one denied applicant; actionability constraints stating which features the applicant can change and the cost of each change; twenty background sample sets; a saliency map explanation deployed beside a chest radiograph classifier; the sanity check protocol for model randomization and data randomization; the reviewing radiologist's task description and time per case.}

\itier{\LvlA}{Work from the two plots and the reported feature correlation.}
\probe{Procedure}{State what the SHAP summary plot claims about months at address and what the partial dependence plot claims about it, and identify which of the two claims the correlation of 0.8 with account tenure invalidates, naming the mechanism.}
\probe{Principle}{Both plots show the feature increasing the predicted score. State what a reader is entitled to conclude about the effect of changing that feature for one applicant, and name the assumption that conclusion would require.}
\ifield{Evidence required}{A written reading of both plots with the invalidated claim identified, and an answer to the Principle probe.}
\ifield{Level warrant}{The Procedure solution reads the SHAP plot as a decomposition of individual predictions attributing model output to the feature, reads the partial dependence plot as an average over the marginal distribution, and identifies the partial dependence claim as the one invalidated because averaging over the marginal of a correlated feature evaluates the model at combinations that do not occur, with accumulated local effects as the alternative. Interpretation of supplied displays against a stated condition sits at Understand over Conceptual knowledge. The Principle solution states that both plots describe the fitted function on the observed distribution and support no claim about intervention, and that a causal reading would require no unmeasured confounding and support for the intervened value in the data.}
\anchors{Both plots read correctly and the partial dependence claim identified as invalidated with the extrapolation mechanism named.}{Both plots read correctly and the invalidated claim identified with the mechanism unnamed.}{The two plots are treated as showing the same thing, or the correlation is described as a general problem with no claim identified.}
\panchors{States that neither plot licenses a claim about changing the feature and names the causal assumptions such a claim would require.}{Reads the plots as showing the effect of the feature on the outcome, or restates what the plots display.}
\diagnostic{A student who distinguishes the two plots correctly and still reads them as effects of changing a feature has learned the diagnostics of attribution and has kept the causal interpretation that attribution tools invite. Re-teach with a model in which a feature carries large attribution through a confounder and intervention on it changes nothing.}

\itier{\LvlB}{Use the model, the denied applicant record, the actionability constraints, and the twenty background sets.}
\probe{Procedure}{Compute TreeSHAP attributions for the denied applicant, generate a counterfactual that is feasible under the stated actionability constraints and their costs, and report the variation in the top three attributions across the twenty background sample sets.}
\probe{Principle}{Your counterfactual instructs the applicant to raise income by 8{,}000 units of currency. The model is retrained monthly. State what happens to the validity of that instruction and name the property a counterfactual must have before it is issued to a person.}
\ifield{Evidence required}{Executable code, the attribution values, the feasible counterfactual with its cost, the stability report across background sets, and a written answer to the Principle probe.}
\ifield{Level warrant}{The Procedure solution runs TreeSHAP for one record, searches for a minimal-cost change satisfying the actionability constraints that flips the decision, and repeats the attribution across background sets to report the range of the top three. Execution of a defined procedure with a stability check sits at Apply over Procedural knowledge. The Principle solution states that a retrained model moves the decision boundary, so a recourse instruction valid under the current model can fail under its successor while the applicant is acting on it, and that a counterfactual issued to a person must be stable under retraining and small perturbations, or the issuer must commit to honoring the original decision boundary for a stated period.}
\anchors{Attributions computed for the individual record, the counterfactual satisfies the actionability constraints at a stated cost, and the stability range is reported for the top three features.}{Attributions and a feasible counterfactual produced with the stability check missing or run on a single background set.}{Global feature importance is reported in place of individual attributions, or the counterfactual changes a feature the constraints mark unchangeable.}
\panchors{States that retraining invalidates recourse and names stability under model updates or a commitment period as the required property.}{Says the recommendation may change without naming the mechanism, or treats the counterfactual as permanently valid.}
\diagnostic{A student who computes attributions and feasible counterfactuals correctly and treats the instruction as durable has learned explanation as a computation on a fixed model and has not registered that recourse is a promise to a person that a retraining schedule can break. Re-teach by recomputing the same counterfactual against the previous month's model and showing it fail.}

\itier{\LvlC}{The saliency explanation, the sanity check protocol, and the radiologist's task description are supplied.}
\probe{Procedure}{Run the model randomization and data randomization checks on the deployed saliency method, and decide whether to retain the explanation, replace the classifier with an interpretable model, or withdraw the explanation, defending the decision against the radiologist's stated task and time per case.}
\probe{Principle}{The data randomization check returns maps that still highlight the same region after the classifier is retrained on permuted labels. State what that result establishes about the explanation method, and state what it establishes about the classifier.}
\ifield{Evidence required}{The two check outputs, a written decision with its defense against the reviewer's task, and an answer to the Principle probe.}
\ifield{Level warrant}{The Procedure solution progressively randomizes model weights and separately retrains on permuted labels, compares the resulting maps against the original, and judges an explanation method against a deployment whose criterion is the reviewer's decision, requiring the student to state the standard applied. Judgment against a self-stated standard sits at Evaluate over Metacognitive knowledge. The Principle solution states that a map unchanged under label permutation is a function of the input and of architecture-driven edge and intensity structure, and carries no dependence on anything the model learned, so the method is operating as an edge detector and its output cannot be read as evidence about this classifier's reasoning, and states that the result establishes nothing about the classifier itself, whose accuracy and calibration on real labels are unaffected, so the finding withdraws the explanation and leaves the classifier's performance claims standing.}
\anchors{Both checks executed and reported, a decision made among the three options, and the defense refers to the reviewer's task and time budget.}{Both checks executed with a decision defended on the check results alone.}{The explanation is retained or withdrawn on appearance, or only one check is run.}
\panchors{States that a map unchanged under label permutation is a function of the input alone and is unaffected by what the model learned, and states that the result impeaches the explanation method while leaving the classifier's own performance claims untouched.}{Concludes that the classifier is broken or untrustworthy, or reads the unchanged map as confirming that the region matters.}
\diagnostic{A student who executes the sanity checks and reads a failed check as a verdict on the classifier has fused the explanation with the model it is attached to, and will either discard a working classifier or defend a broken explanation in order to protect it. Re-teach by pairing the supplied classifier's calibration report with the failed check and asking which claim each result supports.}

\ifield{AI-use condition}{Learner mode at the \LvlA{} tier. Production mode at the \LvlB{} and \LvlC{} tiers. Generative tools produce explanation code that runs and reports the wrong object, calling a permutation importance routine and labeling it SHAP, using a background set of one record, or computing partial dependence on correlated features without warning, and they narrate attributions in causal language by default. The student submits a verification record naming the estimator actually called, the background set used, and one attribution recomputed independently, and at the \LvlC{} tier names one causal claim the tool made that the supplied plots do not support.}
\end{instrument}

\begin{instrument}{A4\_S1\_E12 \textbullet\ Human impacts of design}
\ifield{Target}{The Human impacts of design row of Table~\ref{tab:A4_S1}.}
\ifield{Materials supplied}{A benefits eligibility system with three documented design decisions, a fraud score threshold, a default that suspends payment pending review, and a fourteen-day appeal window; the notice text sent to claimants; scores and outcomes for 30{,}000 claims with group indicators; the per-person cost of a wrongly suspended payment and of a missed fraudulent claim; three retraining cycles of a system whose investigator visits generate the confirmed-fraud labels used to train its successor; the geographic distribution of past investigations.}

\itier{\LvlA}{Work from the three design decisions and the notice text.}
\probe{Procedure}{For each of the three decisions, name the party that bears the cost when the decision is wrong, and classify the resulting harm as allocative or representational.}
\probe{Principle}{The appeal window is fourteen days and appeals cost nothing to file. Name the property of the design that determines who actually appeals, and name the group this design excludes.}
\ifield{Evidence required}{The three-decision table with bearer and harm class, and a written answer to the Principle probe.}
\ifield{Level warrant}{The Procedure solution traces each decision to the person affected by an error, assigning the threshold error to the wrongly suspended claimant, the suspension default to every flagged claimant during review, and the appeal window to those who cannot respond in time, and classifies loss of payment as allocative and the fraud designation in the notice as representational. Classification of consequences against stated categories sits at Understand over Conceptual knowledge. The Principle solution states that participation depends on the burden the process imposes, which requires knowing a decision was made, understanding its stated reason, assembling documents, and having the time to act, and names claimants with unstable addresses, limited English, no fixed schedule, or no reliable mail as those the design excludes despite the absence of a fee.}
\anchors{All three bearers named correctly and all three harms classified correctly.}{Bearers named correctly with one harm misclassified.}{The agency is named as the bearer throughout, or harms are described as inconvenience with no classification.}
\panchors{Names administrative burden as the determining property and identifies a specific excluded group with the reason.}{States that appeals are open to everyone because they are free, or lists barriers without connecting them to the design.}
\diagnostic{A student who identifies the affected parties correctly and reads a free appeal as an accessible one has learned harm attribution and has not registered that a process distributes its burden through the effort it demands, which in a benefits system falls hardest on the claimants most likely to be wrongly suspended. Re-teach with the appeal filing rate broken down by the excluded characteristics.}

\itier{\LvlB}{Use the scored population and the per-person error costs.}
\probe{Procedure}{Run a threshold analysis by group, produce the error burden table in counts of people at three candidate thresholds, and identify the threshold at which the burden the design imposes is equal across groups.}
\probe{Principle}{Equalizing the count of wrongly suspended claimants across groups raises the total number of errors. State whose interest each design serves and name the fact about the intervention that decides which is defensible.}
\ifield{Evidence required}{The burden table in counts of people at each candidate threshold, the equalizing threshold, and a written answer to the Principle probe.}
\ifield{Level warrant}{The Procedure solution applies each threshold to the scored population, counts the two error types by group, converts them into per-person costs, and searches for the threshold equalizing the burden. Execution of a defined analysis under a stated cost structure sits at Apply over Procedural knowledge. The Principle solution states that minimizing total error serves the operator's throughput and budget while equalizing burden serves the claimants who absorb the errors, and that the deciding fact is what a wrong suspension does to a person, which here is a stopped payment for a household with no reserve, together with the reversibility of that harm and the time to reversal.}
\anchors{The burden table is reported in counts of people by group at all three thresholds and the equalizing threshold is identified.}{The table is correct in rates without conversion into counts of people, or the equalizing threshold is approximated without support.}{A single overall optimal threshold is reported with no group breakdown.}
\panchors{Names the operator and the affected claimants as the two interests and identifies the severity and reversibility of a wrong suspension as the deciding fact.}{Presents the total-error design as objectively correct, or calls the choice a value judgment without naming what settles it.}
\diagnostic{A student who computes the burden table correctly and cannot say what decides between the two designs has learned to quantify the trade and has left the criterion unstated, which in practice defaults to the operator's cost function. Re-teach by requiring an explicit statement of the harm to a household with no reserve before any threshold is recommended.}

\itier{\LvlC}{Three retraining cycles are supplied for a system whose investigator visits generate the labels that train its successor.}
\probe{Procedure}{Decompose the feedback loop across the three cycles, showing how the investigation allocation changes the label distribution and how that change moves the next model, then design an intervention that breaks the loop and state who bears its cost.}
\probe{Principle}{A claimant investigated in the first cycle and cleared appears in the third cycle with a higher score. Name what in the pipeline could raise that score with no change in the claimant's conduct, and name the record that would make the increase auditable.}
\ifield{Evidence required}{A written decomposition with the quantities that change at each cycle, an intervention specification, a statement of who bears its cost, and an answer to the Principle probe.}
\ifield{Level warrant}{The Procedure solution traces the loop, showing that investigations concentrate where past investigations occurred, that confirmed fraud can only be labeled where an investigator visited, that the successor model learns the allocation of investigators, leaving the incidence outside that allocation unobserved, and that measured precision rises across cycles while coverage narrows, then constructs an intervention such as a randomized audit stratum with a stated sampling rate. Construction of an intervention with an explicit account of its own cost sits at Create over Metacognitive knowledge. The Principle solution states that an investigation leaves traces, a prior-contact flag, a case note, a re-verification requirement, or residence in a geography whose investigation rate rose, and that once any of these enters the feature set or shifts the training distribution the earlier investigation raises this claimant's score, so prior contact with enforcement is scored as evidence of fraud, and that auditing the increase requires a per-claimant record of which features derive from prior enforcement contact together with the score recomputed with those features removed.}
\anchors{The loop is decomposed with the changing quantities identified at each cycle, an intervention is specified with its sampling rate, and its cost bearer is named.}{The loop is decomposed correctly and the intervention is described without a rate or without a cost bearer.}{Feedback is described in general terms, or retraining on more data is proposed as the remedy.}
\panchors{Identifies a feature or a distribution shift derived from prior enforcement contact as the mechanism and names a per-claimant record of enforcement-derived features with the score recomputed without them as the audit record.}{Attributes the increase to model noise or to more training data, or blames the loop without naming what carries the effect to this claimant.}
\diagnostic{A student who decomposes the feedback loop at the population level and cannot trace it into one claimant's score has learned the loop as aggregate drift and will not find the feature through which one earlier investigation raises a person's score. Re-teach by recomputing the supplied scores for the previously investigated claimants with the enforcement-derived features removed and comparing the two rankings.}

\ifield{AI-use condition}{Learner mode at the \LvlA{} tier. Production mode at the \LvlB{} and \LvlC{} tiers. Generative tools asked to optimize a threshold return a single cost-minimizing cut computed against the operator's stated costs and present it as the correct answer, omitting the group breakdown and the affected person's costs unless those are supplied explicitly, and they describe feedback loops in general language without identifying the labeling mechanism in the supplied pipeline. The student submits a verification record showing the cost structure actually used in any tool-produced threshold, the group counts recomputed, and, at the \LvlC{} tier, the specific label-generating step the tool failed to identify.}
\end{instrument}

\begin{instrument}{A4\_S1\_E13 \textbullet\ Responsible data collection}
\ifield{Target}{The Responsible data collection row of Table~\ref{tab:A4_S1}.}
\ifield{Materials supplied}{A signed consent form and its participant information sheet; the collection instrument with 48 fields; the study protocol; the analysis plan naming every planned model and table; population benchmarks for the target population by age, income, and language; the proposed sampling frame and recruitment channel; a request from a second team to reuse the collected dataset for a purpose the consent does not name; the applicable lawful basis options; the deletion and retention schedule.}

\itier{\LvlA}{Work from the consent form, the information sheet, the instrument, and the protocol.}
\probe{Procedure}{List the purposes disclosed to participants, list the 48 collected fields, and identify every field whose collection or use no disclosed purpose covers.}
\probe{Principle}{One undisclosed field is a device identifier, and the team states that it is used only to remove duplicate submissions. State what the participant loses through the omission, and name the property a disclosure must have for a later use to be checkable against it.}
\ifield{Evidence required}{The purpose list, the field list, the uncovered set, and a written answer to the Principle probe.}
\ifield{Level warrant}{The Procedure solution reads the disclosed purposes from the information sheet, enumerates the instrument fields, and marks those with no covering purpose, which is retrieval and matching against supplied documents at Remember over Factual knowledge. The Principle solution states that the participant loses the opportunity to object to a collection they never learned of, and that no reviewer can later test a use against a purpose that was never stated, so a disclosure must name purposes at a granularity fine enough that a specific later use can be judged inside or outside it.}
\anchors{All disclosed purposes listed, all 48 fields enumerated, and every uncovered field identified.}{The lists are complete and one or two uncovered fields are missed.}{The consent form is summarized with no field-level comparison.}
\panchors{States that the participant cannot object to an undisclosed collection and that a purpose must be specific enough for a later use to be tested against it.}{Says the disclosure should be more complete without naming what checkability requires, or accepts the deduplication justification as sufficient.}
\diagnostic{A student who completes the field-to-purpose comparison and accepts a benign internal justification for an undisclosed field has learned consent as a document to be reconciled and has not held purpose limitation as the commitment that makes later use auditable. Re-teach by asking the student to write the audit finding for a use of that device identifier two years later.}

\itier{\LvlB}{Use the proposed collection plan, the analysis plan, the frame, and the population benchmarks.}
\probe{Procedure}{Relate each proposed field to the specific analysis that consumes it, drop every field no analysis uses, and estimate the frame's coverage against the benchmarks, reporting the under-covered strata with their shortfall.}
\probe{Principle}{Someone objects that storage is inexpensive and future analyses may need the dropped fields. Name the specific costs that dropping avoids and identify the one that encryption does not reduce.}
\ifield{Evidence required}{The field-to-analysis mapping, the minimized instrument, the coverage estimate with under-covered strata, and a written answer to the Principle probe.}
\ifield{Level warrant}{The Procedure solution traces each field to a named model or table, identifies the residue with no consumer, compares the frame's composition against the benchmarks stratum by stratum, and reports the shortfalls. Decomposition of a plan against two criteria with an attribution of the coverage gap sits at Analyze over Procedural knowledge. The Principle solution names breach exposure, compelled disclosure under legal process, internal secondary use beyond the disclosed purpose, and re-identification risk from linkage, and states that encryption reduces breach exposure while leaving compelled disclosure and authorized internal reuse untouched, since both operate through parties who hold the keys.}
\anchors{Every field mapped to a named analysis or dropped, and the coverage estimate reports each under-covered stratum with a shortfall figure.}{The mapping is complete and the coverage estimate is qualitative, or the coverage is quantified and two or three fields are retained without a consumer.}{Fields are retained on the grounds of possible future use, or coverage is asserted without benchmark comparison.}
\panchors{Names compelled disclosure or authorized internal reuse as the cost encryption does not reduce and connects it to the parties holding the keys.}{Lists breach risk alone, or argues for minimization on principle without naming a cost.}
\diagnostic{A student who performs the minimization and coverage analysis and cannot say which risks survive encryption has learned data protection as a technical control and has not separated confidentiality against outsiders from the limits on what insiders and courts may reach. Re-teach with a subpoena scenario against the encrypted store before the Advanced tier.}

\itier{\LvlC}{The second team's reuse request, the lawful basis options, and the retention schedule are supplied.}
\probe{Procedure}{Appraise the requested reuse against the consent scope, the expectations the information sheet created, and the available lawful bases, and specify the path to a defensible reuse, naming what remains unusable under every path.}
\probe{Principle}{Counsel states that the dataset is de-identified, so consent no longer constrains reuse. State whether de-identification settles the question and name the interest that survives it.}
\ifield{Evidence required}{A written appraisal citing the consent and information sheet passages, the specified path with its conditions, the list of what remains unusable, and an answer to the Principle probe.}
\ifield{Level warrant}{The Procedure solution compares a proposed use against a commitment made in specific words, weighs re-consent, a waiver from an oversight body, and an aggregate-only release against the expectations the sheet created, and states the residue that no path reaches. Judgment of a request against stated criteria with a defended path sits at Evaluate over Conceptual knowledge. The Principle solution states that de-identification addresses re-identification risk to individuals and leaves group-level harms untouched, that a community can be harmed by an aggregate finding about it, that the expectation created at collection persists as a commitment independent of identifiability, and that linkage against external data returns re-identification risk in any case.}
\anchors{The reuse is appraised against consent scope, stated expectations, and lawful basis, a path is specified with its conditions, and the unusable residue is named.}{A defensible path is specified with the unusable residue unnamed.}{Reuse is approved because the data exist, or refused with no path examined.}
\panchors{States that de-identification does not settle the question and names group-level harm or the persisting commitment as the surviving interest.}{Accepts de-identification as removing the constraint, or objects without naming an interest.}
\diagnostic{A student who appraises the reuse request against every stated criterion and treats de-identification as terminating the obligation has reduced responsible collection to individual re-identification risk, which permits publishing findings about a community that never agreed to be studied in that way. Re-teach with an aggregate result about the supplied population that no participant could be identified from and that the community would refuse.}

\ifield{AI-use condition}{Learner mode at the \LvlA{} tier. Production mode at the \LvlB{} and \LvlC{} tiers. Generative tools draft consent language fluently at a reading level well above the stated participant population, and they generate broad purpose statements covering future unspecified research, which is the wording that makes later use unauditable. They also assert that de-identified data may be reused freely. The student submits a verification record giving the reading grade of any drafted text, the specific purposes named in place of any broad clause, and, at the \LvlC{} tier, one legal or ethical claim the tool made that the supplied consent form contradicts.}
\end{instrument}

\begin{instrument}{A4\_S1\_E14 \textbullet\ Understanding impacted communities}
\ifield{Target}{The Understanding impacted communities row of Table~\ref{tab:A4_S1}.}
\ifield{Materials supplied}{A project brief for a tenant screening score and the deployment context in three counties; the contest and dispute procedures currently available; interview transcripts from three affected groups, tenants denied housing, property managers, and a legal aid organization; the model's stated outcome and its current measures; a record of a previous study in the same community that ended without results returning; a fixed engagement budget; the compensation policy of the sponsoring institution.}

\itier{\LvlA}{Work from the project brief and the deployment context.}
\probe{Procedure}{Identify the groups affected by the score, mark for each whether it operates the system or the system is applied to it, and state the channel through which each group can contest an output.}
\probe{Principle}{The legal aid organization speaks for applicants the score denied. State what its account supplies that an individual applicant's account cannot, and state which applicants its account leaves out.}
\ifield{Evidence required}{The stakeholder table with the operator and subject marking and the contest channel per group, and a written answer to the Principle probe.}
\ifield{Level warrant}{The Procedure solution separates the paying operators from the applicants scored, includes parties not named in the brief such as household members and prior landlords whose records enter the score, and reads the dispute procedures to find that scored applicants have no direct channel. Interpretation of a described deployment against a stated distinction sits at Understand over Conceptual knowledge. The Principle solution states that the organization supplies the pattern across many cases, the history of the dispute procedures, and knowledge of what contesting a denial costs, none of which one applicant can give, and that its account covers only applicants who reached it, so applicants who never learned a score caused the denial, who had no time or transport to seek help, or who moved on are absent from it, which means the account is conditioned on having found representation and understates both the volume and the severity of the harm.}
\anchors{All affected groups identified including those absent from the brief, each marked operator or subject, and each contest channel stated including the absence of one.}{Most groups identified with the operator and subject marking correct and one contest channel unstated.}{Only the client and the scored applicants are listed, or no contest channel is stated for any group.}
\panchors{Names the cross-case pattern and the procedural knowledge as what the organization supplies, and states that its account covers only applicants who reached it, so those who never contested are absent.}{Treats the organization as speaking for all denied applicants, or dismisses its account as second-hand without naming what it adds.}
\diagnostic{A student who maps the stakeholders correctly and treats an advocacy organization as the voice of the affected population has substituted the people who found help for the people who were harmed, so the engagement hears the contested cases and none of the abandoned ones. Re-teach by asking, for the supplied deployment, how a denied applicant who contacted no one would enter the record at all.}

\itier{\LvlB}{Use the three sets of interview transcripts and the model's current measures.}
\probe{Procedure}{Relate each concern stated in the transcripts to a measurable quantity in the system where one exists, produce the table of community-named measures, and list the concerns that no current measure captures.}
\probe{Principle}{One tenant states that the system treats them as a risk. State why that concern resists translation into a metric, and state what you would report in place of forcing one.}
\ifield{Evidence required}{The concern-to-measure table with transcript citations, the list of uncaptured concerns, and a written answer to the Principle probe.}
\ifield{Level warrant}{The Procedure solution codes the transcripts, maps concerns such as eviction filings without judgment appearing in the score onto a computable subgroup error rate, and identifies concerns with no quantitative counterpart. Decomposition of qualitative evidence and its attribution to system quantities sits at Analyze over Conceptual knowledge. The Principle solution states that the concern is about categorization and standing, which no rate of allocation expresses, that forcing it into a denial rate discards the claim being made, and that the appropriate report names the mechanism, which feature encodes the category and what the label means, together with the design change under consideration.}
\anchors{Every stated concern mapped to a measure or listed as uncaptured, with a transcript citation for each.}{The mapping is complete for two of the three groups, or the uncaptured list is absent.}{Concerns are summarized as themes with no mapping to system quantities.}
\panchors{Classifies the concern as representational, states that no allocation rate expresses it, and proposes reporting the mechanism and the design response in place of a number.}{Assigns the concern to a denial rate, or dismisses it as unmeasurable with no alternative report.}
\diagnostic{A student who codes the transcripts well and forces every concern into a metric has learned engagement as a requirements-gathering step and loses exactly the claims that cannot be expressed as rates, which are the ones about how people are classified. Re-teach by asking which supplied concern would be fully addressed by equalizing every rate in the table.}

\itier{\LvlC}{The record of the previous study, the engagement budget, and the compensation policy are supplied.}
\probe{Procedure}{Design the engagement and benefit-sharing plan under the budget, specifying who is compensated and at what rate, how and when findings return to the community, and the specific project decision the community may veto, and justify each allocation against the record of the previous study.}
\probe{Principle}{The community exercises the veto your plan grants and the project cannot proceed in the form the funder approved. Name what the plan has to settle before that point for the veto to be a decision right, and state who carries the cost of the halt as your plan stands.}
\ifield{Evidence required}{The written plan with the budget allocation, compensation rates, the return-of-findings schedule, the named vetoable decision, and an answer to the Principle probe.}
\ifield{Level warrant}{The Procedure solution constructs an arrangement that no supplied document specifies, allocating a fixed budget between compensation, translation, meeting logistics, and the cost of returning findings, and defending it against a documented history of extraction that the student must treat as a constraint on their own credibility. Construction under constraint with attention to the student's own standing sits at Create over Metacognitive knowledge. The Principle solution states that a veto is a decision right only if exercising it is survivable for the party who holds it, which requires the funder to have accepted a halt in the award terms, a written process and deadline for exercising the veto, and compensation and benefit obligations that are payable whether or not the project proceeds, and states that without those terms the cost of a halt falls on the community through payments never made and a working relationship ended, so a veto that costs its holder more than acquiescence operates as a formality.}
\anchors{The plan allocates the budget with compensation rates, a return-of-findings schedule, and one named vetoable decision, each justified against the previous study record.}{A workable plan with the vetoable decision named in general terms or the return schedule unspecified.}{Engagement is proposed as meetings and feedback sessions with no compensation and no decision right.}
\panchors{States that a veto is a right only if exercising it is survivable for the holder, and names funder acceptance of a halt, a written process with a deadline, and compensation payable regardless of continuation as the terms to settle in advance.}{Treats the granted veto as sufficient on its own, or calls a halt costly without saying who absorbs the cost.}
\diagnostic{A student who grants a veto and leaves the consequences of exercising it unsettled has written a decision right that only the funder can afford to see used, which is the arrangement that produces unanimous community approval in every project record. Re-teach by asking what the supplied budget pays out on the day after a veto is exercised, and by requiring that answer to appear in the plan.}

\ifield{AI-use condition}{Learner mode at the \LvlA{} tier. Production mode at the \LvlB{} and \LvlC{} tiers. Generative tools asked to summarize community concerns generate representative quotations that no transcript contains and smooth specific grievances into general themes, and they propose engagement plans built on advisory structures with no decision rights and no compensation line. The student submits a verification record citing the transcript line behind every concern reported, marking any summary the transcripts do not support, and, at the \LvlC{} tier, naming the decision right the tool's proposed structure omitted.}
\end{instrument}

\begin{instrument}{A4\_S1\_E15 \textbullet\ Assessment and management of environmental impacts}
\ifield{Target}{The Assessment and management of environmental impacts row of Table~\ref{tab:A4_S1}.}
\ifield{Materials supplied}{A training run log with accelerator hours, device power draw, a facility power usage effectiveness figure, and the region and hours of the run; hourly average and marginal grid carbon intensity series for two regions; twelve months of serving logs with request volume and energy per request; an accuracy floor stated as a minimum recall on the deployed task; subgroup accuracy results for full, distilled, and quantized versions of the model; the hyperparameter search log listing every trial run to produce the final configuration.}

\itier{\LvlA}{Work from the training run log and the intensity series.}
\probe{Procedure}{Identify each quantity in the emissions estimate, accelerator hours, device power, facility overhead, and carbon intensity, state the unit of each, and state the unit of the product.}
\probe{Principle}{The team moved the run to a region whose average grid intensity is 20 grams of carbon dioxide equivalent per kilowatt hour and reported the run as near zero emission. State which factor, average or marginal, answers the question of what this job caused, and state what that answer depends on.}
\ifield{Evidence required}{The labeled quantity list with units and the unit of the product, and a written answer to the Principle probe.}
\ifield{Level warrant}{The Procedure solution names hours, kilowatts, a dimensionless overhead multiplier, and grams per kilowatt hour, and multiplies to grams of carbon dioxide equivalent. Retrieval and unit identification against a supplied log sits at Remember over Factual knowledge. The Principle solution states that the causal question is which generator responded to the added load, which the marginal factor answers, that the average factor attributes the region's whole generation mix to the job regardless of dispatch, and that the answer depends on which units were dispatched in those hours and whether the low-carbon supply was already fully committed to other load.}
\anchors{All four quantities named with correct units and the product expressed in mass of carbon dioxide equivalent.}{Three of the four units correct, or all four correct with the product unit wrong.}{Energy and emissions are conflated, or the overhead factor is treated as an energy quantity.}
\panchors{Selects the marginal factor for the causal question and states that the answer depends on dispatch in those hours and on whether clean supply was already committed.}{States that the low-intensity region is better without addressing dispatch, or treats the average factor as measuring the job's effect.}
\diagnostic{A student who identifies the estimate's quantities correctly and accepts an average regional factor as measuring what a job caused has learned an accounting formula without the attribution question it is meant to answer, which is the reasoning that reports large training runs as free because they were scheduled in a hydro region. Re-teach by computing the same run under both factors on the supplied series.}

\itier{\LvlB}{Use the training log and the twelve months of serving logs.}
\probe{Procedure}{Compute the emissions of the training run and of one year of inference from measured energy and the hourly intensity series, report the split between the two, and report the sensitivity of the total to the choice of average or marginal factor.}
\probe{Principle}{A colleague proposes directing all reduction effort at the model architecture. Name the reduction available at this serving volume that no architectural change can reach, and state the condition on the request stream under which the architectural change would nonetheless be the larger saving.}
\ifield{Evidence required}{Executable code, the two emission totals with the split, the sensitivity range across factor choices, and a written answer to the Principle probe.}
\ifield{Level warrant}{The Procedure solution converts accelerator hours and request volumes into energy, joins each interval to the hourly intensity, sums, and recomputes under the alternative factor to report a range. Execution of a defined computation with a sensitivity analysis sits at Apply over Procedural knowledge. The Principle solution states that an architectural change lowers the energy of a request by a fraction while filtering the scored population or caching repeated queries removes requests from the total altogether, a reduction that no change to the model reaches, and that the architectural change is the larger saving only on a stream in which every request is distinct and none can be excluded before scoring, so the composition of the request stream determines which of the two reductions is larger.}
\anchors{Both totals computed against the hourly series, the split reported, and the sensitivity range given across factor choices.}{Both totals computed with a single annual intensity figure in place of the hourly series.}{Emissions estimated from a published figure for a similar model, or the serving contribution omitted.}
\panchors{Names request removal, by filtering the scored population or caching repeated queries, as the reduction no architectural change reaches, and states that the architecture wins only on a stream with no removable or repeated requests.}{Agrees that architecture is the place to act, or names a reduction without stating the condition that would reverse the ordering.}
\diagnostic{A student who computes the lifetime split correctly and still directs reduction effort at the model architecture has carried over the emphasis of published training-cost studies to a deployment whose own numbers contradict it, and will leave the request stream unexamined, which is where the removable emissions sit. Re-teach by having the student compute the emissions saved by a pre-scoring filter against the emissions saved by a smaller architecture on the supplied volume.}

\itier{\LvlC}{The accuracy floor, the serving volume, the three model versions with subgroup results, and the search log are supplied.}
\probe{Procedure}{Appraise the full, distilled, and quantized versions against the accuracy floor and the annual emissions at the stated volume, decide which to deploy, and defend the decision, including in the accounting the emissions of the hyperparameter search that produced the configuration.}
\probe{Principle}{The distilled model meets the accuracy floor on the aggregate test set. Name the check that must accompany that claim before accuracy is traded for emissions, and state why.}
\ifield{Evidence required}{The three-way appraisal with emissions and accuracy per version, the search-cost accounting, a defended decision, and an answer to the Principle probe.}
\ifield{Level warrant}{The Procedure solution computes annual emissions per version at the stated volume, checks each against the floor, adds the search trials to the training total, and defends a choice under a constraint that the search cost may dominate. Judgment against stated criteria with a defended decision sits at Evaluate over Conceptual knowledge. The Principle solution states that compression degrades performance unevenly and concentrates the loss on underrepresented subgroups and long-tail cases, so an aggregate floor can conceal a large accuracy loss in one subgroup, and that the required check is the subgroup accuracy comparison across versions, since otherwise the environmental saving is paid for by an identifiable group.}
\anchors{All three versions appraised on both axes, the search emissions included in the accounting, and a decision defended against the floor.}{All three appraised and defended with the search cost omitted.}{A version is chosen on accuracy alone, or emissions are compared without reference to the floor.}
\panchors{Names the subgroup accuracy comparison as the required check and states that compression concentrates loss on underrepresented groups.}{Accepts the aggregate floor as sufficient, or calls for more testing without naming the subgroup issue.}
\diagnostic{A student who runs the emissions and accuracy appraisal well and accepts an aggregate accuracy floor is treating the sustainability decision as separable from the fairness decision, when compression is precisely where the two meet. Re-teach with the supplied subgroup results, showing which group absorbs the accuracy loss that funds the emissions saving.}

\ifield{AI-use condition}{Learner mode at the \LvlA{} tier. Production mode at the \LvlB{} and \LvlC{} tiers. Generative tools produce carbon estimates from published per-model figures, ignoring the supplied logs, default to an annual average grid factor without stating the choice, and omit both the hyperparameter search trials and the inference term unless prompted, which understates the total by an order of magnitude at this serving volume. The student submits a verification record showing every input traced to a supplied log line, the emissions factor named and justified, and, at the \LvlC{} tier, one omission in a tool-produced estimate identified with its effect on the total.}
\end{instrument}

\begin{instrument}{A4\_S1\_E16 \textbullet\ Design of human oversight processes}
\ifield{Target}{The Design of human oversight processes row of Table~\ref{tab:A4_S1}.}
\ifield{Materials supplied}{Three deployed workflow descriptions, an automated content demotion service, a loan referral queue, and a medical triage list; the interface each reviewer sees; six months of review logs with reviewer identifier, case identifier, decision, model score, time stamps at open and submit, and duplicated cases assigned to two reviewers; outcome labels for a sample of overridden and non-overridden cases; a review capacity of forty cases per day; a scored queue of four thousand daily cases; the cost of a missed positive and of an unnecessary review.}

\itier{\LvlA}{Work from the three workflow descriptions and the reviewer interfaces.}
\probe{Procedure}{Classify the oversight in each workflow as human in the loop, on the loop, or in command, and state the authority the reviewer holds and the point in the workflow at which it is exercised.}
\probe{Principle}{In the loan referral workflow the reviewer holds authority to reverse the model but sees only the score and the case identifier. State what this oversight can and cannot correct, and name the class of error that is invisible to this reviewer.}
\ifield{Evidence required}{The three classifications with authority and timing, and a written answer to the Principle probe.}
\ifield{Level warrant}{The Procedure solution matches each described workflow against the three oversight modes by asking whether the human acts before the effect, monitors it in flight, or sets the terms under which the system runs. Classification against stated categories sits at Understand over Conceptual knowledge. The Principle solution states that a reviewer can only correct errors detectable from the information in front of them, that with a score and an identifier alone the reviewer can catch gross implausibility and nothing else, and that a miscoded input field or a systematic model error driven by a feature the reviewer never sees passes through unchallenged regardless of the authority held.}
\anchors{All three classified correctly with the reviewer's authority and its point of exercise stated for each.}{Two of three classified correctly, or all three correct with the point of exercise unstated.}{Oversight is described as present or absent with no mode assigned.}
\panchors{Distinguishes authority from information and names data errors or feature-driven systematic errors as invisible to a reviewer who sees only the score.}{Treats the authority to reverse as sufficient, or lists interface improvements without naming an error class.}
\diagnostic{A student who classifies the oversight modes correctly and treats reversal authority as sufficient has learned the taxonomy of oversight and has not registered that oversight is bounded by the evidence the reviewer holds. Re-teach by asking what the loan reviewer would need on screen to detect a miscoded employment field, before the student designs any review interface.}

\itier{\LvlB}{Use the six months of review logs and the outcome sample.}
\probe{Procedure}{Compute the override rate, the median and distribution of time per case, the agreement between reviewers on the duplicated cases, and the outcome rate on overridden and non-overridden cases, and state whether the oversight step changes any decision.}
\probe{Principle}{The override rate is 4 percent and the overridden cases show a better outcome rate than the cases the reviewers left alone. A manager concludes that reviewers add value. Give the alternative explanation the log alone cannot rule out and name the design that would.}
\ifield{Evidence required}{Executable code, the four computed quantities with distributions, a written finding on whether decisions change, and an answer to the Principle probe.}
\ifield{Level warrant}{The Procedure solution aggregates the logs by reviewer and case, derives handling time from the time stamps, computes an agreement statistic on the duplicated assignments, and relates outcomes to override status. Decomposition of a process from its log with an attribution of the outcome difference sits at Analyze over Procedural knowledge. The Principle solution states that reviewers select which cases to override, so the overridden set differs systematically from the rest and the comparison is confounded by that selection, that the log contains no counterfactual for the cases left alone, and that resolving it requires randomization, either withholding the recommendation on a random subset or assigning a random second review.}
\anchors{All four quantities computed with distributions reported and a supported finding on whether decisions change.}{Three of four computed correctly, or agreement reported as raw concordance with no chance correction.}{Override rate reported alone, or handling time reported as a mean with no distribution.}
\panchors{Names reviewer selection of easy cases as the confound, states that the log has no counterfactual, and proposes randomized withholding or random second review.}{Accepts the outcome comparison as evidence of value, or objects to it without naming a design that would settle it.}
\diagnostic{A student who computes the oversight statistics correctly and reads the outcome comparison as evidence of reviewer value has treated a self-selected subset as a treatment group, which is the specific error that certifies a rubber-stamp review process as effective. Re-teach by having the student specify the randomized withholding design on the supplied queue.}

\itier{\LvlC}{The capacity of forty cases per day, the queue of four thousand, and the two error costs are supplied.}
\probe{Procedure}{Design the sampling and escalation policy for oversight under the capacity constraint, specifying the split between high-score and random review, the escalation trigger, the reviewer information requirement, and the quantities reported monthly, and justify the split against the two error costs.}
\probe{Principle}{The supplied review interfaces show the reviewer the model's score before the reviewer decides. State what that does to the agreement rate between reviewer and model, and name the measurement that separates independent confirmation from anchoring.}
\ifield{Evidence required}{The written policy with the split, triggers, information requirement, and monthly reporting, together with the justification and an answer to the Principle probe.}
\ifield{Level warrant}{The Procedure solution constructs an allocation that no supplied document specifies, dividing a fixed capacity between confirmation of high scores and estimation across the queue, and stating what the design cannot detect. Construction under constraint with an explicit account of the design's own blind spot sits at Create over Metacognitive knowledge. The Principle solution states that showing the score makes the review a judgment about the model's answer, so the reviewer never forms an independent reading of the case and reviewer and model agree partly because the reviewer was told the answer and the agreement rate cannot be read as independent confirmation, and that separating the two requires a condition in which the score is withheld until the reviewer commits, so the agreement rate under blind review can be compared against the agreement rate under score-first review, with the difference measuring the anchoring.}
\anchors{The policy specifies the split, the escalation trigger, the reviewer information requirement, and the monthly report, and the split is justified against both error costs.}{A workable policy with one of the four elements unspecified.}{All capacity is assigned to the top of the queue, or a random sample is proposed with no rate or purpose.}
\panchors{States that showing the score makes agreement partly a product of anchoring and specifies a blind or score-withheld condition compared against the score-first condition as the measurement.}{Treats reviewer and model agreement as confirmation, or names automation bias without specifying a comparison that would measure it.}
\diagnostic{A student who designs a capacity-feasible oversight policy and reads reviewer agreement as confirmation is counting the model's own output twice, which is how a review step that changes nothing is reported as a high-concurrence control. Re-teach by specifying, on the supplied queue, the blind-review condition whose agreement rate the score-first rate has to be compared against.}

\ifield{AI-use condition}{Learner mode at the \LvlA{} tier. Production mode at the \LvlB{} and \LvlC{} tiers. Generative tools asked to design oversight produce a review step, an approval field, and an audit log, and they report override rate as the measure of oversight effectiveness without addressing the selection that generates it. They also propose reviewing the highest-risk cases as a default allocation. The student submits a verification record stating what evidence the proposed reviewer would see, the confound in any tool-proposed effectiveness measure, and, at the \LvlC{} tier, the failure the tool's default allocation cannot detect.}
\end{instrument}

\begin{instrument}{A4\_S1\_E17 \textbullet\ Trustworthy AI design}
\ifield{Target}{The Trustworthy AI design row of Table~\ref{tab:A4_S1}.}
\ifield{Materials supplied}{A description of a deployed triage assistant with eight stated system requirements; the NIST AI RMF trustworthiness characteristics; a fitted model with a held-out calibration split and a deployment month of unlabeled inputs; the downstream referral capacity that abstentions consume; a deployment in which the scoring rule determines an allocation that applicants have an interest in influencing; two conflicting requirements, publication of the scoring rule and resistance to gaming; a record of the features most easily manipulated and their cost of manipulation.}

\itier{\LvlA}{Work from the system description, the eight requirements, and the characteristic list.}
\probe{Procedure}{Assign each of the eight requirements to the trustworthiness characteristic it serves, and identify the characteristics that no requirement addresses.}
\probe{Principle}{Two requirements are marked met, an audit log retaining every prediction with its inputs and a guarantee on the privacy of training data. State the case in which satisfying one weakens the other and name what the system owner must record.}
\ifield{Evidence required}{The requirement-to-characteristic assignment with the unaddressed characteristics listed, and a written answer to the Principle probe.}
\ifield{Level warrant}{The Procedure solution matches each requirement to the characteristic whose definition it satisfies and enumerates the characteristics left empty, typically privacy and resilience in a system specified for accuracy and speed. Classification against a stated list sits at Understand over Conceptual knowledge. The Principle solution states that retaining every prediction with its inputs for accountability extends the retention of personal data and enlarges the surface subject to deletion requests and compelled disclosure, so accountability and privacy pull against each other, and that the owner must record the retention period, the access control on the log, the trade made, and the residual accepted.}
\anchors{All eight requirements assigned correctly and every unaddressed characteristic identified.}{Six or seven assigned correctly with the unaddressed characteristics listed.}{Requirements are described as good practice with no characteristic assigned, or every characteristic is marked addressed.}
\panchors{States that per-prediction retention for accountability extends personal data retention and names the retention period, access control, and accepted residual as the record.}{Treats the two requirements as independent, or restates the definitions of the characteristics.}
\diagnostic{A student who maps requirements to characteristics correctly and treats them as independently satisfiable has adopted trustworthiness as a checklist of separable properties, which is the reading that produces systems certified against every characteristic and reconciled against none. Re-teach by requiring, for each pair of characteristics in the supplied system, a statement of where they compete.}

\itier{\LvlB}{Use the model, the calibration split, the deployment month, and the referral capacity.}
\probe{Procedure}{Implement split conformal prediction at ninety percent coverage with an abstention rule for cases whose prediction set is not a singleton, and report empirical coverage on held-out data, the abstention rate, and the referral load the rule creates against the stated capacity.}
\probe{Principle}{Empirical coverage is 90.2 percent on the calibration split and 78 percent in the first deployment month. State the assumption the method requires and name the observable that would have warned you before outcomes arrived.}
\ifield{Evidence required}{Executable code, the calibrated threshold, the three reported quantities, and a written answer to the Principle probe.}
\ifield{Level warrant}{The Procedure solution splits the data, computes nonconformity scores on the calibration half, takes the appropriate empirical quantile, forms prediction sets on held-out data, applies the abstention rule, and converts the abstention rate into a referral count against capacity. Execution of a defined procedure with a capacity conversion sits at Apply over Procedural knowledge. The Principle solution states that the guarantee holds under exchangeability between the calibration data and the deployment data, that distribution shift breaks it, and that the warning observable is the drift in the nonconformity score distribution or the growth in prediction set size, both computable on unlabeled inputs before any outcome is known.}
\anchors{The threshold is computed from the calibration split, coverage and abstention rate are reported on held-out data, and the referral load is compared against capacity.}{Coverage and abstention are reported correctly with the capacity comparison missing.}{The threshold is set from the training data, or coverage is reported on the same data used to calibrate.}
\panchors{Names exchangeability as the assumption and identifies nonconformity score drift or prediction set size growth as the unlabeled early warning.}{States that the data changed without naming exchangeability, or proposes waiting for outcome labels.}
\diagnostic{A student who implements conformal prediction correctly and cannot name exchangeability treats the coverage guarantee as a property of the method, when it holds only under exchangeability, and will report ninety percent coverage on a shifted deployment. Re-teach with the supplied deployment month, showing the set-size drift that precedes the coverage failure.}

\itier{\LvlC}{The allocation deployment, the conflicting transparency and gaming requirements, and the manipulation cost record are supplied.}
\probe{Procedure}{Appraise the two requirements against this deployment, decide the resolution, and specify the tests that would demonstrate the deployed system meets each requirement to the degree your resolution claims.}
\probe{Principle}{Your resolution publishes the feature list without the weights. Give the case in which that partial disclosure is worse than either full publication or none, and say why.}
\ifield{Evidence required}{The written appraisal, the resolution, the specified tests with their pass conditions, and an answer to the Principle probe.}
\ifield{Level warrant}{The Procedure solution weighs two requirements that cannot both be maximized, decides under that conflict, and then commits to falsifiable tests of its own claim, which requires the student to state the standard their resolution must meet. Judgment against a self-stated standard sits at Evaluate over Metacognitive knowledge. The Principle solution states that a published feature list tells a strategic actor which inputs to manipulate while withholding the weights leaves the affected person unable to check the decision or compute recourse, so the informed and resourced party gains and the affected party does not, and that this is worst when the named features are cheap to manipulate and unequally known across applicants.}
\anchors{Both requirements appraised against the deployment, a resolution decided, and each test specified with a pass condition tied to the claim made.}{A defensible resolution with tests specified in general terms and no pass conditions.}{One requirement is adopted and the other set aside with no test specified.}
\panchors{States that partial disclosure aids manipulation while denying verification and recourse, and names cheap manipulability and unequal knowledge as the aggravating conditions.}{Presents partial disclosure as a balanced compromise, or objects to it without naming who gains.}
\diagnostic{A student who reaches a defensible transparency resolution and treats partial disclosure as automatically moderate has assumed that a middle position distributes its effects evenly, when here it hands the advantage to whoever can act on the feature list. Re-teach with the supplied manipulation cost record, asking which applicants can afford to move each disclosed feature.}

\ifield{AI-use condition}{Learner mode at the \LvlA{} tier. Production mode at the \LvlB{} and \LvlC{} tiers. Generative tools produce trustworthiness requirement sets that read as complete and contain no measurable pass condition, and they generate conformal prediction code that calibrates on the training split or on the same data used for evaluation, returning coverage that appears to meet the target and does not hold. The student submits a verification record showing the data partition actually used in any generated calibration code, a pass condition attached to every retained requirement, and, at the \LvlC{} tier, one specific unfalsifiable requirement produced by the tool and the replacement written for it.}
\end{instrument}

\subsection{Effective Collaboration}
\label{sec:A4_S2}

Effective Collaboration covers the work by which a data science project
acquires its objective, its constraints, and its schedule from people
outside the modeling team: stakeholders who own the decision, domain
experts who hold the case definitions, the managers of the project and of
the product, the budget that pays for infrastructure, the engineering
practices that put a model into service, and the communities the system
acts upon. The Conceptual band asks the student to name the parties, the
phases, the billing units, and the levels of participation. The Advanced
band asks the student to make a decision that binds resources under
conflicting requirements and to defend it. The misconception that
survives instruction is that collaboration is communication practiced
alongside technical work, so that the choice of metric, threshold,
budget, and release gate remains a technical decision. Those choices
encode other people's losses.

\subsubsection{Outcome matrix}
\label{sec:A4_S2_matrix}

\begin{landscape}
\footnotesize
\begin{longtable}{E S S S}
\caption{Student learning outcomes for Effective Collaboration.}
\label{tab:A4_S2}\\
\toprule
\textbf{Element of the taxonomy} & \textbf{\LvlA} & \textbf{\LvlB} & \textbf{\LvlC} \\
\midrule
\endfirsthead
\multicolumn{4}{l}{\footnotesize\itshape Table \thetable\ continued from the previous page.}\\
\toprule
\textbf{Element of the taxonomy} & \textbf{\LvlA} & \textbf{\LvlB} & \textbf{\LvlC} \\
\midrule
\endhead
\midrule
\multicolumn{4}{r}{\footnotesize\itshape Continued on the next page.}\\
\endfoot
\bottomrule
\endlastfoot

\elem{Working with stakeholders}{A4\_S2\_E01} &
Classify the parties to a data-driven project as decision owner, data provider, approver, or affected non-user, and state for each party the decision it takes and the cadence at which it is taken. \bl{Understand}{Conceptual} &
Relate each stated stakeholder need to one measurable operating metric, and diagnose the mismatch between a reported model metric and the metric that governs the decision under the operating constraint in force. \bl{Analyze}{Conceptual} &
Decide an operating point when stakeholders hold conflicting error preferences, and defend it against the cost ratio each preference implies, stating the range of cost ratios over which the decision holds. \bl{Evaluate}{Conceptual} \\
\midrule

\elem{Working with domain experts}{A4\_S2\_E02} &
Classify the fields of a data extract as available at prediction time or recorded after the outcome is known, naming the workflow event that fixes each classification. \bl{Understand}{Conceptual} &
Decompose the disagreements between independent expert labels by case characteristics, report an inter-rater agreement statistic, and attribute the largest disagreement class to the clause of the case definition that fails to decide it. \bl{Analyze}{Procedural} &
Design an elicitation protocol for a bounded block of expert time that yields testable feature specifications and modeling constraints, each traceable to a transcript segment and implementable by a second analyst. \bl{Create}{Metacognitive} \\
\midrule

\elem{Project management}{A4\_S2\_E03} &
Classify the activities of a data-driven project into the phases of a stated lifecycle model, and name the artifact whose delivery closes each phase. \bl{Understand}{Conceptual} &
Compute the critical path and the float of a project task network that includes external review dependencies, and produce gate dates that meet the delivery commitment or quantify the shortfall in days. \bl{Apply}{Procedural} &
Appraise a project in progress against the kill criteria stated in its charter, and decide among re-scoping, extension, and stopping, defending the decision with the build history and the remaining float. \bl{Evaluate}{Metacognitive} \\
\midrule

\elem{Infrastructure cost and benefits}{A4\_S2\_E04} &
Classify the lines of an infrastructure billing statement as compute, storage, data transfer, or managed-service premium, and state the billing unit and the billed quantity behind each line. \bl{Understand}{Factual} &
Compute the multi-year total cost of ownership of competing infrastructure options, including power, administration, retrieval, and egress, and report the utilization at which the ranking of the options reverses. \bl{Apply}{Procedural} &
Design an infrastructure plan that holds a stated latency or availability objective under a reduced budget, and state the reliability or latency that each reduction costs. \bl{Create}{Conceptual} \\
\midrule

\elem{Product management}{A4\_S2\_E05} &
Distinguish input drift, prediction shift, and measured performance among the monitoring signals of a deployed data product, and state the earliest time each signal can be raised under a stated label lag. \bl{Understand}{Conceptual} &
Compute drift and stability statistics from production scoring logs, apply the runbook trigger those statistics feed, and record the retraining decision together with the evidence that supports it. \bl{Apply}{Procedural} &
Design a staged release for a model change, specifying the shadow period, the exposure schedule, the evaluation criterion, the guardrails, the minimum detectable effect with its implied duration, and the roll-back rule. \bl{Create}{Procedural} \\
\midrule

\elem{DevOps}{A4\_S2\_E06} &
Identify which reproducibility pins (code commit, data snapshot, environment lockfile, configuration, random seed) a training run's metadata record carries, and name each missing pin and the field that would hold it. \bl{Remember}{Factual} &
Trace a difference in reported results between two runs of one commit to code, data, or environment, and cite the logged field that establishes the attribution. \bl{Analyze}{Procedural} &
Audit a deployment pipeline against an availability objective and an incident history, and decide which release gates to add, defending each gate against the incident class it prevents and its cost in release latency. \bl{Evaluate}{Procedural} \\
\midrule

\elem{Participatory research / stakeholder engagement}{A4\_S2\_E07} &
Classify an engagement activity on a stated participation spectrum from inform to empower, and name the decision authority the project transfers to participants at each level. \bl{Understand}{Conceptual} &
Produce a change log assigning every distinct community input an accepted change with its location, a rejection with its reason, or a deferral with its owner and date, and draft the report back to participants. \bl{Apply}{Procedural} &
Design a participation plan under a bounded engagement budget and a fixed design deadline, naming the decisions left open, the recruitment frame with its representativeness criterion, the compensation offered, and the consequence of a community rejection. \bl{Create}{Conceptual} \\

\end{longtable}
\end{landscape}

\subsubsection{Assessment instruments}
\label{sec:A4_S2_assess}

Every instrument supplies the project documents the student works from:
briefs, transcripts, invoices, logs, price sheets, and configurations.
Students may consult standards documents and library documentation at all
three tiers, and no tier is scored on recall of a figure that a supplied
document contains; the AI-use condition is stated per instrument under the
governing rule that a tool is permitted at a tier once the student can
detect the tool's errors at that tier.

\begin{instrument}{A4\_S2\_E01 \textbullet\ Working with stakeholders}
\ifield{Target}{The Working with stakeholders row of Table~\ref{tab:A4_S2}.}
\ifield{Materials supplied}{A brief for a 30-day readmission outreach service; interview transcripts from the readmission nurse lead, the ward operations manager, and the compliance officer; a model report giving an AUC of 0.86 with a calibration plot; the stated capacity of 40 outreach calls per week against 900 weekly discharges; and a cost sheet giving the marginal cost of one call and the average cost of one readmission.}

\itier{\LvlA}{The brief and the three transcripts are supplied. No model output is used at this tier.}
\probe{Procedure}{Classify each of the six named parties as decision owner, data provider, approver, or affected non-user, and for each one state the decision taken and its cadence.}
\probe{Principle}{The team proposes dropping discharged patients who are never called from the stakeholder register, on the ground that they never touch the system. State which requirement stops being testable once they are dropped.}
\ifield{Evidence required}{A stakeholder register with party, category, decision, and cadence in four columns, and a written answer to the Principle probe.}
\ifield{Level warrant}{The Procedure solution reads each transcript for the action the party takes when the output arrives, matches that action against the four register categories, and records the cadence stated in the transcript. Matching descriptions against defined categories sits at Understand over Conceptual knowledge. The Principle solution reasons about who is affected without receiving any output, observes that roughly 860 patients each week are excluded by the capacity limit and that no party in the reduced register carries their interest, and names the coverage requirement, that exclusion is not concentrated in one ward or one discharge type, as the requirement that becomes untestable.}
\anchors{All six parties classified, with a specific decision and a cadence stated for each, and the affected non-user category populated.}{Five of six classified correctly, or all six classified with the cadence missing for more than one party.}{Parties listed with no decision attached, or a register containing only the parties who receive the alerts.}
\panchors{Identifies the uncalled majority as a stakeholder class and names the coverage requirement that becomes untestable without them.}{States that all stakeholders matter, or answers by re-listing the register.}
\diagnostic{A student who builds a correct register and still treats it as a list of people to keep informed has learned stakeholder analysis as a distribution roster and has not learned that the register fixes whose losses the threshold is permitted to trade. Re-teach by asking, for each error type, which party on the register absorbs it, before moving to the Core tier.}

\itier{\LvlB}{The model report, the capacity figure, and the transcripts are supplied together.}
\probe{Procedure}{Produce an acceptance criteria table mapping each stated need to one measurable operating metric with a threshold and a transcript citation, name the metric that governs the decision at a capacity of 40 calls per week, and state what the reported AUC leaves undetermined about performance under that capacity.}
\probe{Principle}{The nurse lead and the operations manager both approve the operating point you propose. Give the change in discharge volume or in case mix that would make them disagree, and state whose acceptance criterion fails first and in which direction.}
\ifield{Evidence required}{The acceptance criteria table with metric, threshold, and source line for each need, the statement of what the reported AUC leaves undetermined at the capacity limit, and a written answer to the Principle probe.}
\ifield{Level warrant}{The Procedure solution recognizes that a ranked list worked from the top to a fixed capacity makes precision at 40 and the expected count of true readmissions inside those 40 the operative quantities, that AUC is unchanged by the capacity limit and therefore cannot govern the decision, and it attaches each need to a threshold with the transcript line it came from. Relating a reported metric to an operating constraint and attributing the mismatch sits at Analyze over Conceptual knowledge. The Principle solution observes that the two stakeholders agree only because capacity binds before either preference does, and that raising the discharge volume to 1,300 per week, or lowering prevalence, separates them: the nurse lead loses true cases while the operations manager continues to see 40 calls.}
\anchors{Every need mapped to one measurable metric with a threshold and a transcript citation, precision at the capacity limit named as the governing metric, and the reported AUC identified as unchanged by that limit and therefore unable to govern the decision.}{Needs mapped to metrics with thresholds missing, or AUC retained as the governing metric while the capacity constraint is acknowledged.}{The table restates the needs in the stakeholders' own words with no metric attached.}
\panchors{Gives a specific volume or prevalence change and names whose criterion fails first, with the direction of the failure.}{States that stakeholders may disagree in general, or gives a change without naming the criterion that fails.}
\diagnostic{A student who builds the acceptance table and cannot construct the case that splits the two stakeholders is reading agreement as alignment when the agreement is an artifact of the binding capacity constraint. That student signs off requirements that hold only at the current volume; re-teach by rebuilding the same table at twice the discharge rate.}

\itier{\LvlC}{The cost sheet is supplied. It was priced by the ward operations manager, and the compliance officer declines to state a monetary value for a missed readmission.}
\probe{Procedure}{Decide an operating threshold, report the implied ratio of the cost of a missed case to the cost of an unnecessary call, state the range of that ratio over which the decision does not change, and defend the choice against the cost sheet and the capacity limit.}
\probe{Principle}{The cost sheet prices a call at the staff time it consumes and prices a readmission at the average cost the hospital absorbs. Name the party on your register whose loss neither figure carries, give the direction your threshold moves once that loss is entered, and name whom the figure would have to be elicited from.}
\ifield{Evidence required}{A threshold decision memo containing the implied cost ratio, the sensitivity of the decision across a stated range of that ratio, and a written answer to the Principle probe.}
\ifield{Level warrant}{The Procedure solution converts the cost sheet into a loss ratio, locates the threshold that minimizes expected loss, checks the resulting alert volume against the 40-call capacity, reports which of the two constraints binds, and defends the choice. Judging a decision against elicited criteria and defending it sits at Evaluate over Conceptual knowledge. The Principle solution reads the two priced quantities as the losses of the two parties who were asked, observes that the discharged patient's own loss from an uncontacted readmission sits on the register as an affected non-user and appears in neither figure, states that entering it raises the weight carried by a missed case and moves the threshold down, and names a patient or caregiver elicitation as the source of the figure.}
\anchors{Threshold chosen, implied cost ratio computed, capacity checked, and the decision's sensitivity reported across a stated range of the ratio.}{Threshold chosen and defended in qualitative terms with no implied ratio computed.}{A threshold of 0.5 adopted, or the accuracy-maximizing point adopted, with no reference to costs or capacity.}
\panchors{Names a party on the register whose loss the sheet omits, gives the signed direction of the threshold change, and names the elicitation that would supply the missing figure.}{Observes that the cost sheet is incomplete with no party named, or treats the two supplied prices as the whole loss function.}
\diagnostic{A student who computes a defensible threshold and treats the supplied cost sheet as the loss function has learned elicitation as collection from whoever was available, so the register built at the \LvlA{} tier stops constraining the decision the threshold makes. The pattern optimizes the losses of the two parties in the room and prices the patient's at zero; re-teach by recomputing the threshold with the uncontacted patient's loss entered at two plausible values and reading off how far the operating point moves.}

\ifield{AI-use condition}{Learner mode at the \LvlA{} tier, where the register and the written answer are the student's unaided work. Production mode is permitted at the \LvlB{} and \LvlC{} tiers. Generative tools asked to convert stakeholder interviews into requirements return fluent lists that preserve the stakeholders' own vocabulary and include no party the transcripts fail to mention, so affected non-users never enter the register; the same tools default to AUC, accuracy, or F1 as the evaluation metric whatever capacity constraint is stated, and they supply thresholds with no source. The student submits a verification record citing the transcript line behind every requirement, a statement of which parties the transcripts do not represent, and a recomputation of the governing metric under the stated capacity. At the \LvlC{} tier the student names one error or omission in the tool's threshold justification.}
\end{instrument}

\begin{instrument}{A4\_S2\_E02 \textbullet\ Working with domain experts}
\ifield{Target}{The Working with domain experts row of Table~\ref{tab:A4_S2}.}
\ifield{Materials supplied}{A 40-field data dictionary for an emergency department extract; a transcribed walk-through of the triage workflow by an attending physician; independent sepsis labels from two clinicians on 120 chart abstracts with their case notes; a model report showing degraded recall on patients arriving between midnight and 06:00; an audit of 200 past triage decisions by the same physician; and ninety minutes of scheduled expert time.}

\itier{\LvlA}{The data dictionary and the workflow walk-through are supplied. The prediction is made at the moment of triage.}
\probe{Procedure}{Classify each of eight named fields as available at triage or recorded after the outcome is known, and name the workflow event that fixes each classification.}
\probe{Principle}{The field holding the number of specialist consultations is populated only when a nurse opens a chart review. State what a blank in that field records about the patient, and state how a model trained with the blank replaced by zero behaves on a patient whose review was never opened.}
\ifield{Evidence required}{An eight-row classification table naming the fixing workflow event for each field, and a written answer to the Principle probe.}
\ifield{Level warrant}{The Procedure solution places each field on the timeline the physician described and compares its recording event against the triage time point, which is recognition against a supplied description and sits at Understand over Conceptual knowledge. The Principle solution states that a blank records that no review was opened, that opening a review is itself a judgment about severity made by staff, and that imputing zero makes the model read the absence of staff attention as a clinical finding, so it assigns low risk to exactly the patients nobody examined.}
\anchors{All eight fields classified correctly with the fixing workflow event named for each.}{Six or seven classified correctly, or all eight correct with a workflow event named for fewer than half.}{Fields classified from their names with no reference to the workflow, or a post-outcome field accepted as a predictor.}
\panchors{States that the blank encodes the review decision and gives the direction of the resulting error for unreviewed patients.}{Describes the field as missing data to be imputed, or restates that missing values require handling.}
\diagnostic{A student who separates pre-outcome from post-outcome fields correctly and still reads a blank as a zero has learned leakage as a rule about timestamps and has not learned that the recording process is itself a clinical decision. Re-teach by asking, for three fields, who must act before a value exists.}

\itier{\LvlB}{The 120 doubly labelled chart abstracts, the two clinicians' case notes, and the case definition in force are supplied.}
\probe{Procedure}{Compute Cohen's kappa on the two label sets with an interval, decompose the disagreements by presenting complaint and arrival hour, and identify the clause of the supplied case definition that fails to decide the largest disagreement class, citing the discordant abstracts that demonstrate the failure.}
\probe{Principle}{The team proposes settling every disagreement by adding a third clinician and taking the majority. State what the disagreements carry that a majority vote discards, and give the kind of case in which that loss changes how the deployed model behaves.}
\ifield{Evidence required}{The kappa value with its interval, a disagreement table by both strata, the identified clause with the abstracts cited against it, and a written answer to the Principle probe.}
\ifield{Level warrant}{The Procedure solution builds the two-by-two agreement table, computes observed and expected agreement, reports kappa with an interval, cross-tabulates the discordant cases against presenting complaint and arrival hour, finds the concentration in one stratum, and traces that stratum back to the clause of the supplied definition that leaves those cases undecided, citing the abstracts that show it. Executing a defined statistic, decomposing its residual structure, and attributing that structure to a component of the definition sits at Analyze over Procedural knowledge. The Principle solution states that a disagreement locates a case the current definition does not decide, that a vote supplies a label for that case while leaving the definition ambiguous, and that the model then learns the panel's tie-breaking habit, which no later annotator and no second site reproduces.}
\anchors{Kappa computed correctly with an interval, disagreements decomposed on both strata, and the largest disagreement class attributed to a named clause of the definition with the discordant abstracts cited.}{Kappa computed and disagreements tabulated with no clause identified, or a clause named without citing the abstracts.}{Percent agreement reported in place of kappa, or one clinician designated correct with no justification.}
\panchors{Identifies the disagreement as evidence of an under-specified definition and names a transfer failure that follows from voting.}{Argues that more raters give a better estimate, or answers by defining kappa.}
\diagnostic{A student who computes kappa and reaches for voting as the remedy is using agreement as a data-cleaning statistic when it measures the case definition. The result is a labelled set that no second site can reproduce; re-teach by requiring the student to write the case definition that would have made the two clinicians agree.}

\itier{\LvlC}{The night-shift recall failure, the audit of 200 past triage decisions, and ninety minutes of expert time are supplied.}
\probe{Procedure}{Design an elicitation protocol for the ninety minutes that yields three testable feature specifications and one monotonicity constraint, each traceable to a transcript segment and stated precisely enough for a second analyst to implement identically.}
\probe{Principle}{The physician states a decision rule in the interview, and the audit shows that 30 of the 200 past decisions are inconsistent with it. State which record you encode as the domain constraint, and say what the discrepancy tells you about the rule and about those 30 cases.}
\ifield{Evidence required}{The protocol with its method, probes, and timing; the three feature specifications; the constraint; and a written answer to the Principle probe.}
\ifield{Level warrant}{The Procedure solution selects methods matched to the target: critical decision method probes on recalled night-shift cases to surface cues the physician uses without articulating, a card sort to fix the ordering of severity categories that the monotonicity constraint will encode, and a closing confirmation pass that reads each drafted specification back for correction. The student must first state what the night-shift failure implies about the knowledge the team lacks, then build an instrument to acquire it, which sits at Create over Metacognitive knowledge. The Principle solution treats the stated rule as a report about practice, uses the 30 exceptions as the material for the next probe, encodes the rule only over the region the audit supports, and records the exceptions as a documented boundary on the constraint.}
\anchors{The protocol names its method, its probes, and its timing, and yields three implementable specifications and one constraint, each with its transcript trace.}{A protocol with a defensible method whose specifications are too vague for a second analyst to implement identically.}{An unstructured list of questions, or feature specifications produced without expert input.}
\panchors{Declines to encode the stated rule as given, treats the 30 exceptions as evidence about the rule, and states how they are resolved.}{Takes the stated rule as ground truth, or dismisses the audit exceptions as noise.}
\diagnostic{A student who designs a well-formed protocol and then encodes the physician's stated rule verbatim holds expertise as something that can be transcribed. The predictable result is a monotonicity constraint that the expert's own practice violates in 15 percent of cases; re-teach with a worked case in which the espoused rule and the enacted rule diverge.}

\ifield{AI-use condition}{Learner mode at the \LvlA{} tier. Tools are permitted for computation at the \LvlB{} tier and for drafting at the \LvlC{} tier. Generative tools asked to review a data dictionary for leakage flag the fields with obvious names and pass over every field whose leakage depends on the local workflow, because the workflow is nowhere in the text they were given; asked to summarize a clinical interview they compress the expert's hedges and exceptions into a clean rule, which is the exact content tested at the \LvlC{} tier. The student submits the tool's leakage list annotated with the fields it missed and the workflow event that decides each, and, at the \LvlC{} tier, the tool's summarized rule set beside the transcript segment it came from, naming at least one qualification the tool dropped.}
\end{instrument}

\begin{instrument}{A4\_S2\_E03 \textbullet\ Project management}
\ifield{Target}{The Project management row of Table~\ref{tab:A4_S2}.}
\ifield{Materials supplied}{A charter for a 16-week demand forecasting project with stated kill criteria; a list of 22 activities with durations and predecessors, including a six-week data use agreement review; a risk register template; a fixed delivery date; and a week-8 status report giving the interim result and the previous four build results.}

\itier{\LvlA}{The charter, ten selected activities, and the CRISP-DM phase names are supplied.}
\probe{Procedure}{Classify each of the ten activities into its CRISP-DM phase and name the artifact that closes each phase in this project.}
\probe{Principle}{CRISP-DM draws an arrow from Evaluation back to Business Understanding. Name a specific finding in a demand forecasting project that should send the team back along that arrow, and state what a team loses by running the phases once in order.}
\ifield{Evidence required}{The classification table with a named closing artifact for every phase, and a written answer to the Principle probe.}
\ifield{Level warrant}{The Procedure solution matches each activity against the phase definitions and names the artifact that ends the phase: a signed problem statement, a data quality report, a feature table with its dictionary, a model report, a validated business case, a deployment runbook. Matching activities against defined categories sits at Understand over Conceptual knowledge. The Principle solution supplies a finding of the right kind, for example that the horizon the model can support is four weeks while purchasing commits inventory twelve weeks ahead, and states that a single forward pass yields a technically valid model answering a question no one can act on.}
\anchors{All ten activities classified and every phase closed by a named artifact.}{Eight or nine classified correctly, or all ten classified with one or more phases closed by an activity where an artifact is required.}{Activities sorted by chronology with no phase artifact named.}
\panchors{Names a concrete finding that invalidates the business framing and states the cost of a single pass.}{States that the process is iterative, or paraphrases the diagram.}
\diagnostic{A student who assigns the phases correctly and cannot produce a finding that reopens the business question treats the lifecycle as a reporting schedule. That student writes status reports showing green through week 12 on a project whose problem statement stopped being true in week 3; re-teach with a case in which the achievable horizon and the decision horizon differ.}

\itier{\LvlB}{The 22 activities, their durations and predecessors, and the delivery date are supplied.}
\probe{Procedure}{Compute the critical path and the float on every non-critical branch, and produce gate dates that meet the delivery date or quantify the shortfall in days.}
\probe{Principle}{The six-week duration for the data use agreement review is the legal office's median over past requests. State what your gate dates assert about that review, name the branch that becomes the schedule risk once the duration is read as a distribution, and say why the float you computed on that branch overstates the protection it gives.}
\ifield{Evidence required}{The network with early and late start and finish times, the critical path marked, a float table, the gate dates or the quantified shortfall, and a written answer to the Principle probe.}
\ifield{Level warrant}{The Procedure solution runs a forward pass for early start and early finish, a backward pass for late start and late finish, computes float as their difference, marks the zero-float chain, and finds the six-week agreement review sitting on it, so the shortfall equals the amount by which that chain exceeds the weeks available. Executing a defined algorithm on supplied data sits at Apply over Procedural knowledge. The Principle solution states that the gate dates assert one point duration for a request queued in another office, that the review sits on the zero-float chain so every week above the median moves all downstream gates by the same week, that a parallel branch whose float is shorter than that upper tail becomes critical without any term in the computation recording it, and that float derived from point estimates measures slack under a single scenario and carries no probability that the scenario holds.}
\anchors{Critical path correct, float correct on every branch, and gate dates or a quantified shortfall reported.}{Critical path correct with float wrong on one or more branches, or gate dates asserted with no backward pass shown.}{The longest list of tasks reported as the critical path, with no float computed.}
\panchors{Identifies the six weeks as a point estimate of a queue outside the team, names a branch that becomes critical when the review runs long, and states that the computed float carries no probability.}{Treats the six weeks as a fixed input, or states that schedules are uncertain with no branch named and no effect on the float.}
\diagnostic{A student who computes the network correctly and reads the float as protection holds every duration as a number the team controls. In this project the six-week review is a queue in another office, so a branch reported with ten days of float becomes the critical path on a request that takes eight weeks, and no status report shows the change until the gate is missed; re-teach by re-running the network with the review at the legal office's ninetieth percentile and comparing which chain is critical.}

\itier{\LvlC}{The week-8 status report is supplied. The interim gate required a mean absolute percentage error of 12 and the current model reports 19, after build results of 34, 26, 21, and 19.}
\probe{Procedure}{Appraise the plan against the charter's kill criteria, the build history, and the float remaining on the network, and decide among re-scoping, a four-week extension, and stopping, stating the resources each option releases or consumes.}
\probe{Principle}{Your sponsor asks for the probability that four more weeks reaches the target. State what the last four build results license you to say about that probability, and name the evidence that would license a number.}
\ifield{Evidence required}{A decision memo naming the option, the charter criterion it satisfies, the resource consequence in weeks and staff, and a written answer to the Principle probe.}
\ifield{Level warrant}{The Procedure solution reads the kill criteria from the charter, compares the week-8 error against the interim gate, inspects the build sequence to see whether the error is still falling and by how much, checks the float computed at the Core tier, and selects the option that satisfies a stated criterion with its cost priced. Judging a plan against stated criteria and choosing among options sits at Evaluate over Metacognitive knowledge, because the judgment includes an appraisal of the team's own estimation record. The Principle solution states that four points are a short series with no error model, that the successive improvements have been shrinking from 8 to 5 to 2, that extrapolating them to 12 is an assumption, and that a defensible number would require a learning curve fitted across held-out sample sizes or a named intervention with a measured effect elsewhere.}
\anchors{Option chosen with the charter criterion cited, the build trend and the remaining float used as evidence, and the resource consequence stated in weeks and staff.}{Option chosen with a coherent narrative and no reference to the charter criteria or to the build trend.}{An extension recommended with an assurance that the target will be met, or a decision offered with no statement of what it costs.}
\panchors{Declines a point probability, states what the series does and does not support, and names the evidence that would support a number.}{Supplies a number with no basis, or refuses without naming the evidence that would change the answer.}
\diagnostic{A student who makes a defensible go decision and then supplies a confident probability has learned the governance procedure without the epistemic limit that makes the gate necessary. The pattern produces extensions justified by optimism and repeated at every gate; re-teach by plotting the four error values and asking what function is being extrapolated.}

\ifield{AI-use condition}{Learner mode at the \LvlA{} tier. Tools are permitted at the \LvlB{} tier for schedule arithmetic and at the \LvlC{} tier for drafting the memo. Generative tools produce project plans that assign confident durations to activities whose duration is unknowable in advance, most often fixing weeks for exploratory analysis and for reaching a performance target, and they omit approval activities such as data use agreements and review board submissions unless asked for them, which deletes the real critical path. The student submits the tool's plan annotated to mark which durations are assumptions and which are commitments a named party has made, the approval activities restored with their actual lead times, and a recomputed critical path. At the \LvlC{} tier the student names one estimate in the tool's memo that the supplied evidence does not support.}
\end{instrument}

\begin{instrument}{A4\_S2\_E04 \textbullet\ Infrastructure cost and benefits}
\ifield{Target}{The Infrastructure cost and benefits row of Table~\ref{tab:A4_S2}.}
\ifield{Materials supplied}{A monthly cloud invoice extract with 18 line items; a workload specification giving 12 training runs per month at 60 GPU-hours each, a 40 TB training corpus read twice per run, 2 TB of monthly egress to an on-premise reporting server, and inference at 300 requests per second at peak; a price sheet with on-demand, one-year reserved, and spot rates, storage classes with their retrieval charges, and per-GB egress; and an on-premise quotation with hardware, a three-year support contract, power draw, the local electricity rate, and a half-time administrator.}

\itier{\LvlA}{The invoice extract is supplied.}
\probe{Procedure}{Classify each of the 18 line items as compute, storage, data transfer, or managed-service premium, and state the billing unit and the billed quantity for the three largest lines.}
\probe{Principle}{The team suspends all training for a full month and the invoice falls by 20 percent, while compute was 60 percent of the previous bill. Name two charges that continue to accrue when no job is running, and give the billing unit of each.}
\ifield{Evidence required}{The classified invoice with unit and quantity for the three largest lines, and a written answer to the Principle probe.}
\ifield{Level warrant}{The Procedure solution matches each line's service name and unit against the four categories and reads unit and quantity from the invoice, which is interpretation of a supplied document against known categories and sits at Understand over Factual knowledge. The Principle solution separates charges billed for consumption from charges billed for provisioned capacity and names, for example, the block volumes still attached to stopped instances, billed per GB-month, and the always-on inference endpoint, billed per provisioned instance-hour whether or not requests arrive.}
\anchors{All 18 lines classified, with the correct billing unit and quantity for the three largest.}{Fifteen or more lines classified with one billing unit wrong, or the three largest identified without their quantities.}{Lines grouped by service name with no billing unit identified.}
\panchors{Names two provisioned-capacity charges with their units and separates them from consumption charges.}{Attributes the residual to fixed fees with no line named, or repeats the classification.}
\diagnostic{A student who classifies the invoice correctly and cannot say what accrues at idle holds cloud cost as a function of work performed. That belief produces estimates built from job counts alone and bills two to three times the estimate; re-teach by having the student find every hourly charge on the invoice that is independent of throughput.}

\itier{\LvlB}{The workload specification, the price sheet, and the on-premise quotation are supplied.}
\probe{Procedure}{Compute the three-year total cost of ownership for the on-premise option, the reserved cloud option, and the on-demand cloud option, including power, administration, storage class with retrieval, and egress, and report the utilization at which on-premise and reserved cloud break even.}
\probe{Principle}{The provider offers a one-year reserved rate 40 percent below on-demand. State the property of your workload the discount is charging for, and name a project event that would make the reservation more expensive than on-demand.}
\ifield{Evidence required}{A cost model showing every input, the three totals, the break-even utilization with its derivation, and a written answer to the Principle probe.}
\ifield{Level warrant}{The Procedure solution converts the workload into billable quantities: 720 GPU-hours per month against each rate, 40 TB per month at the chosen storage class with retrieval charged on 24 reads per month, 2 TB of egress at the per-GB rate, and an inference fleet sized for the 300 request peak. The on-premise side amortizes hardware over 36 months, adds the support contract, computes power from the draw and the local rate, and adds the half-time administrator at a stated salary. Break-even follows by equating the two totals and solving for GPU-hours per month. Executing a defined multi-step computation on supplied figures sits at Apply over Procedural knowledge. The Principle solution states that the discount prices a twelve-month commitment to a fixed capacity, that the provider is buying predictability, and that a cancellation, a move to a different accelerator, or a drop in training frequency leaves the commitment payable, so the effective hourly cost rises above on-demand once utilization falls below the discount ratio.}
\anchors{All three totals computed with every input shown, amortization, power, and administration on the on-premise side, retrieval and egress on the cloud side, and a break-even utilization derived.}{Totals computed with one category omitted, most often egress or administration, and the omission not stated.}{Monthly cloud spend compared against the on-premise purchase price with no amortization.}
\panchors{Identifies the commitment as the object being priced and names an event that strands it.}{Describes the offer as a volume discount, or recommends reservations with no stated condition.}
\diagnostic{A student who produces a correct three-way cost model and treats the reserved rate as free savings is costing a price list while the reserved rate buys a commitment. The pattern produces multi-year reservations on workloads that change every quarter; re-teach by recomputing the reserved option under a cancellation at month seven.}

\itier{\LvlC}{A 200 millisecond p99 latency objective for the inference service and a 30 percent budget reduction are stated.}
\probe{Procedure}{Design an infrastructure plan that holds the latency objective inside the reduced budget, naming each cost line reduced, the mechanism used, and the reliability or latency the reduction costs.}
\probe{Principle}{The 30 percent reduction was handed to you as a constraint, and every mechanism in your plan spends reliability or latency to meet it. State what you would have to obtain, and from whom, to establish that the reduction is worth what it costs, and name the term in that comparison that the supplied cost model cannot supply.}
\ifield{Evidence required}{The plan with a line-by-line cost delta, the projected p99 under the new configuration, and a written answer to the Principle probe.}
\ifield{Level warrant}{The Procedure solution chooses among real mechanisms: spot capacity with checkpointing for training, a smaller reserved serving footprint with autoscaling above a warm floor, a colder storage class for the corpus with retrieval charges counted against the saving, and batching of non-interactive scoring. Each choice is priced and its latency effect is stated, for example that scaling on request rate admits cold starts that break the objective during a traffic step, which forces the warm floor. The output is a configuration absent from the supplied materials and judged against two competing constraints, which sits at Create over Conceptual knowledge. The Principle solution observes that every figure supplied prices the cost side, that judging the reduction requires the value of the service at the margin, the revenue or decision loss per additional hundred milliseconds at the p99 and per hour of unavailability, and that this figure sits with the product owner and the business unit the service reports to, so the term absent from the cost model is the benefit against which each latency concession is being traded.}
\anchors{The plan meets the budget with arithmetic shown, holds the p99 objective through a named mechanism, and states the cost of every reduction.}{The plan meets the budget and leaves the latency effect of one or more reductions unstated.}{Cost cut by removing capacity with no latency analysis, or the objective declared met by assertion.}
\panchors{States that the supplied model prices one side only, names the marginal value of latency or availability as the missing term, and names the party who holds that figure.}{Defends the reduction on the saving alone, or accepts the latency cost as tolerable with no source for the valuation.}
\diagnostic{A student who meets the reduced budget and cannot name what the saving is traded against has learned infrastructure planning as cost minimization with no benefit term, which is half of infrastructure cost and benefits. The pattern accepts any budget target, reports the saving as the result, and leaves the service degraded against a value nobody priced; re-teach by requiring a figure for the revenue or decision loss per hundred milliseconds at the p99, obtained from the product owner, before any reduction is selected.}

\ifield{AI-use condition}{Learner mode at the \LvlA{} tier. Tools are permitted at the \LvlB{} and \LvlC{} tiers. Generative tools quote cloud prices from their training data, and those quotes are stale, indifferent to region, and often wrong by a factor of two; they also produce cost comparisons that omit egress, inter-zone transfer, storage retrieval, and administrator time, because those lines are absent from the marketing material the summaries derive from. Every price used at the \LvlB{} tier is cited to the supplied price sheet with the line quoted, and any figure the tool produced that the sheet does not contain is removed. At the \LvlC{} tier the student names one omission or stale figure in the tool's cost model and states its effect on the recommendation.}
\end{instrument}

\begin{instrument}{A4\_S2\_E05 \textbullet\ Product management}
\ifield{Target}{The Product management row of Table~\ref{tab:A4_S2}.}
\ifield{Materials supplied}{A requirements document for a churn intervention recommender used by 40 retention agents; a monitoring dashboard with weekly input distributions, the score distribution, and the accuracy series; three months of production logs holding features, scores, agent contact flags, and outcomes where observed; a runbook whose retraining trigger is a population stability index above 0.2 on any of the five top features in two consecutive weeks; an offline evaluation showing a four-point AUC gain for a candidate model; weekly traffic of 12,000 scored accounts and 900 agent contacts; and a 60-day lag before churn is confirmed.}

\itier{\LvlA}{The monitoring dashboard for the deployed recommender is supplied.}
\probe{Procedure}{Mark which dashboard panels are computed from features alone, which from predictions alone, and which from predictions paired with outcomes, and state the earliest week each panel can be raised given the 60-day label lag.}
\probe{Principle}{An input drift alarm fires in week 14, and when the labels arrive the measured accuracy for week 14 is unchanged. State what that combination tells you about the feature that drifted, and say whether the alarm was a false alarm.}
\ifield{Evidence required}{The annotated dashboard with panels marked by their inputs and the earliest raise week for each, and a written answer to the Principle probe.}
\ifield{Level warrant}{The Procedure solution reads each panel and classifies its series by what it is computed from, then applies the lag to the outcome-dependent series and reports that feature and prediction panels are available in the week they cover while the accuracy series for a given week is not complete before that week plus nine. Interpreting a supplied display against defined categories sits at Understand over Conceptual knowledge. The Principle solution states that drift measures a change in the input distribution and carries no claim about loss, that a drifted feature can carry low influence or can move inside a region where the decision does not change, and that the alarm correctly reported the quantity it measures.}
\anchors{All panels marked by their inputs and the earliest raise week correct for each class, with the lag applied to the accuracy series.}{Panels marked correctly with the lag not applied, or the prediction shift panel merged with the performance panel.}{All panels read as performance monitoring.}
\panchors{States that drift is a claim about inputs and carries no claim about loss, and gives a mechanism by which drift leaves accuracy unchanged.}{Calls the alarm a false positive and proposes raising the threshold, or asserts that drift always precedes degradation.}
\diagnostic{A student who reads the dashboard correctly and calls the unchanged accuracy a false alarm has collapsed input monitoring into performance monitoring. The consequence is a monitoring configuration tuned until it is silent, which removes the only signal available during the 60-day label lag; re-teach with a drifted feature whose permutation importance is near zero.}

\itier{\LvlB}{The three months of production logs and the runbook are supplied.}
\probe{Procedure}{Compute the population stability index for each of the five top features by week against the training reference, compute the shift in the prediction distribution, apply the runbook trigger as written, and record the retraining decision with the evidence it rests on.}
\probe{Principle}{An outcome is logged only for accounts an agent contacted, and agents contact the accounts the model scored highest. State what that does to any accuracy you compute from the logged outcomes, and name the design change that would restore an unbiased estimate.}
\ifield{Evidence required}{The PSI table by feature and week with the reference distribution stated, the prediction distribution comparison, the decision record naming the triggering feature and weeks, and a written answer to the Principle probe.}
\ifield{Level warrant}{The Procedure solution bins each feature on the training reference, computes the per-bin proportion differences and the log ratio, sums them to a PSI per feature per week, repeats the computation on the score distribution, compares against the threshold of 0.2 across two consecutive weeks, and records the decision with the triggering feature and weeks named. Executing a specified statistic against a stated rule sits at Apply over Procedural knowledge. The Principle solution states that the logged outcomes are a sample selected by the model's own scores and by agent behavior, that any accuracy computed on them estimates performance on the treated high-score region alone, and that a small randomized reserve of contacts, or inverse propensity weighting using the logged contact probabilities, restores an unbiased estimate.}
\anchors{PSI computed for all five features across all weeks against a stated fixed reference, the trigger applied exactly as written, and a decision recorded with named evidence.}{PSI computed against an unstated or shifting reference, or the trigger applied to a single week.}{Distribution changes described qualitatively with no index computed.}
\panchors{Names the selection produced by the model's own deployment, gives the direction of the resulting bias, and names randomization or propensity weighting as the remedy.}{Notes the missing outcomes as a data quality problem, or proposes imputing them.}
\diagnostic{A student who runs the drift monitoring correctly and does not see that the labels are generated by the model's own decisions holds the production log as a passive record. That student reports rising accuracy produced entirely by the contact policy; re-teach with the selective labels problem and a randomized reserve sized against the 900 weekly contacts.}

\itier{\LvlC}{The candidate model with the four-point offline AUC gain is proposed for release at 12,000 scored accounts and 900 contacts per week.}
\probe{Procedure}{Design the staged release, specifying the shadow period, the canary share, the overall evaluation criterion, two guardrail metrics, the minimum detectable effect with the duration it implies at this traffic, and the roll-back rule.}
\probe{Principle}{Name an outcome that would count as a failure of this product and that your overall evaluation criterion would score as a success, and state the guardrail or comparison that detects it.}
\ifield{Evidence required}{The release plan with metric definitions, the sample size calculation behind the duration, the roll-back threshold, and a written answer to the Principle probe.}
\ifield{Level warrant}{The Procedure solution specifies a shadow period in which the candidate scores without acting so score distributions can be compared without exposure, a canary share sized from the sample needed to detect the stated effect, an evaluation criterion defined on the decision the product supports (retained accounts per contact over a 60-day window), guardrails on agent override rate and on cost per retained account, and a roll-back rule stated as a threshold on a guardrail with a time window. The duration follows from the effect size, the variance in the logs, and 900 contacts per week. Producing a release procedure that does not yet exist and whose adequacy depends on the product's decision sits at Create over Procedural knowledge. The Principle solution names a concrete degenerate success, for example that the model concentrates contacts on accounts with the highest retention probability regardless of treatment effect, which raises retained accounts per contact while producing no incremental retention, and names the randomized holdout and uplift comparison that detect it.}
\anchors{All six components specified, the duration derived from the minimum detectable effect and the actual traffic, and the roll-back rule stated as an automatic threshold.}{Stages and metrics named with a duration asserted and no sample size calculation.}{The candidate released on the offline gain, or an A/B test proposed with no metric definitions.}
\panchors{Gives a specific outcome the criterion scores as success and that harms the product, and names the guardrail or holdout that detects it.}{Lists desirable properties of metrics, or asserts that the criterion is comprehensive.}
\diagnostic{A student who specifies a complete release plan and cannot name what the criterion misses treats metric selection as a choice among available measurements. In this product the specific gap is targeting persuadable accounts against targeting likely stayers, which no aggregate retention metric separates; re-teach with a randomized holdout and an uplift decomposition.}

\ifield{AI-use condition}{Learner mode at the \LvlA{} tier. Tools are permitted at the \LvlB{} and \LvlC{} tiers. Generative tools asked for monitoring code produce population stability index implementations that re-estimate the bins on the current window, which drops the training reference and drives the index toward zero, hiding every drift the runbook was written to catch; asked for a release plan they return a template whose canary percentage and duration are attached to no traffic figure. The student submits the tool's monitoring code with the reference distribution located in the code and a hand-computed PSI for one feature and one week that matches the code's output, and, at the \LvlC{} tier, a sample size calculation performed by the student against the tool's asserted duration, with the discrepancy named.}
\end{instrument}

\begin{instrument}{A4\_S2\_E06 \textbullet\ DevOps}
\ifield{Target}{The DevOps row of Table~\ref{tab:A4_S2}.}
\ifield{Materials supplied}{A repository for a deployed scoring service with its CI/CD configuration; two training run metadata records under one commit reporting different validation metrics; container image tags with their resolved digests; an environment file; an Airflow DAG for the retraining pipeline with its logs; the input table's change history; an availability objective of 99.5 percent; and an incident log with three past outages.}

\itier{\LvlA}{One training run's metadata record is supplied.}
\probe{Procedure}{Identify which of the five reproducibility pins (code commit, data snapshot identifier, environment lockfile hash, configuration file, random seed) the record carries, and name each missing pin together with the field that would hold it.}
\probe{Principle}{The missing pins are filled in and a second team re-runs the training from the completed record, reporting the identical validation number to the last digit. State what that agreement establishes about the run, and name one defect of the original training run that the reproduction carries forward unchanged.}
\ifield{Evidence required}{The annotated record with each of the five pins marked present or missing and a carrying field named for each absence, and a written answer to the Principle probe.}
\ifield{Level warrant}{The Procedure solution compares the fields of the supplied record against the five-item list and reports presence and absence, which one pass over a known checklist settles, so the tier sits at Remember over Factual knowledge. The Principle solution states that the five pins fix the inputs to the computation, so an exact match establishes that the pipeline is a function of what was recorded and establishes nothing about what was recorded, and it names a defect that survives reproduction: a feature computed from a field populated after the outcome, a validation split sharing accounts with the training set, or a metric computed on the wrong column.}
\anchors{All five pins marked correctly and a carrying field named for every missing pin.}{Four of five marked correctly, or missing pins named with no carrying field.}{The record accepted as complete, or pins asserted that the record does not define.}
\panchors{Separates re-execution of the pipeline from validity of the result and names a specific defect, such as leakage or a shared validation split, that reproduces unchanged.}{Reads the exact match as confirmation that the result is correct, or answers by defining reproducibility.}
\diagnostic{A student who audits the five pins correctly and reads an exact reproduction as confirmation of the number has learned the pins as a certificate on the result. In this element the consequence is a team that closes review on a green re-run, so a leaked feature or a mislabeled snapshot passes every check the pipeline performs and passes it again on demand; re-teach by reproducing a run whose validation split shares accounts with its training set and asking what the match established.}

\itier{\LvlB}{The two run records, whose validation accuracies differ by 0.4 points, the image tags with their resolved digests, the DAG logs, and the input table's change history are supplied.}
\probe{Procedure}{Trace the difference between the two runs to code, data, or environment, name the specific change that produced it, and cite the log line or metadata field that establishes it while ruling out the other two candidates.}
\probe{Principle}{Your trace attributes the 0.4 point difference to one component. Name the quantity you must already hold for that attribution to be defensible, state how you would measure it in this pipeline, and say what the trace is worth if that quantity turns out to be 0.6 points.}
\ifield{Evidence required}{A written trace naming the responsible component with cited evidence and the fields that rule out the alternatives, and a written answer to the Principle probe.}
\ifield{Level warrant}{The Procedure solution holds the commit constant, compares the resolved digests behind the two identical tags, compares the environment hashes, and compares the row count and maximum ingest timestamp of the input table at the two run times, finding, for example, that the floating tag resolved to a rebuilt image carrying an upgraded numerical library, or that the table gained a partition between the runs. Decomposing an observed difference into candidate causes and attributing it with evidence sits at Analyze over Procedural knowledge. The Principle solution names the run-to-run spread of this pipeline under fixed inputs, obtains it by repeating one fully pinned configuration several times across seeds and machines, and states that a spread of 0.6 points makes a 0.4 point difference an ordinary draw, so the trace has assigned a cause to a difference that carries no signal and the component it pinned was never responsible.}
\anchors{The responsible component identified with cited evidence, and both other candidates ruled out with the field that eliminates each.}{The correct component identified with no evidence cited, or with the alternatives left untested.}{A cause asserted from the metric difference alone, or the difference attributed to randomness with no comparison performed.}
\panchors{Names the run-to-run spread under fixed inputs as the quantity required, gives the repeated-run measurement that produces it, and states that a 0.6 point spread voids the attribution.}{Treats any metric difference as an effect requiring a cause, or proposes tighter pinning with no reference to a noise floor.}
\diagnostic{A student who traces the difference to a component with cited evidence and never asks what this pipeline produces under fixed inputs has learned bisection without the null it is measured against. In this element the outcome is an incident report and a new pin for every metric wobble, and the pins accumulate on components that were never responsible; re-teach by repeating one fully pinned configuration five times and reading the spread before any trace is opened.}

\itier{\LvlC}{The CI/CD configuration, the 99.5 percent availability objective, and the incident log with three past outages are supplied.}
\probe{Procedure}{Audit the pipeline against the availability objective and decide which gates to add, defending each gate with the incident class it prevents and its cost in release latency.}
\probe{Principle}{A data validation gate that fails the pipeline on any schema change also fails it on a legitimate upstream improvement. State the cost of setting that gate too tight, name the signal that would show it is too tight, and give the case in which a warning is the correct configuration.}
\ifield{Evidence required}{An audit table of existing and proposed gates with the incident class, the trigger condition, and the release latency cost of each, totalled against the error budget, plus a written answer to the Principle probe.}
\ifield{Level warrant}{The Procedure solution classifies each logged outage by the stage that would have caught it: a schema change reaching the feature job, a training and serving skew from a feature computed twice in two languages, a model promoted with no shadow comparison. It then judges the existing configuration against an objective that allows roughly 3.6 hours of downtime per month and adds gates whose cost is stated in minutes added per release. Appraising an existing procedure against a stated requirement and deciding what to change sits at Evaluate over Procedural knowledge. The Principle solution states that a gate blocking on any change fires mostly on legitimate changes, that the observable signal is the ratio of manual overrides to gate firings, and that a warning is correct where the change is detectable, reversible, and does not corrupt state, with hard failure reserved for changes that would train or serve on wrong values.}
\anchors{Every logged incident mapped to a gate, each proposed gate given a trigger condition and a release latency cost, and the total judged against the error budget.}{Gates proposed and mapped to incidents with no cost stated, or with the availability objective unused.}{A list of recommended practices with no reference to the incident log or to the objective.}
\panchors{Names the override ratio or an equivalent observable and separates the warn case from the fail case by a stated property of the change.}{Recommends strict gates everywhere, or states that gates should be balanced with no criterion given.}
\diagnostic{A student who designs the gates and cannot say when a warning is correct treats every check as a blocking control. In this element the outcome is an override culture in which the team disables gates during releases, so the incident the gate was added to prevent recurs with the gate reported green; re-teach by measuring override frequency against firing frequency for one gate.}

\ifield{AI-use condition}{Learner mode at the \LvlA{} tier. Tools are permitted at the \LvlB{} and \LvlC{} tiers. Generative tools produce CI configurations and Dockerfiles that run and that pin nothing: base images by floating tag, dependencies with no lockfile, and no data snapshot reference, and they will describe the resulting pipeline as reproducible. The student submits the tool's configuration with every unpinned reference marked and replaced by a digest or a lockfile hash, plus a record of one run repeated to confirm the pins hold. At the \LvlC{} tier the student names one gate the tool proposed that its own configuration does not actually enforce.}
\end{instrument}

\begin{instrument}{A4\_S2\_E07 \textbullet\ Participatory research / stakeholder engagement}
\ifield{Target}{The Participatory research / stakeholder engagement row of Table~\ref{tab:A4_S2}.}
\ifield{Materials supplied}{A project description for a flood warning system serving three neighborhoods of one county; descriptions of five engagement activities the team has run or proposes, with their recruitment routes; a transcript of a co-design session with 14 residents; the current design document naming the alert threshold, the notification channels, and the household data collected; a forecast note giving the warning lead time achievable at each false-alarm rate; an engagement budget of 8,000 dollars; and a six-week window before the design freeze.}

\itier{\LvlA}{The five engagement activity descriptions and the IAP2 spectrum definitions are supplied.}
\probe{Procedure}{Classify each of the five activities on the IAP2 spectrum from inform to empower, and name the specific decision authority the project transfers to residents at each one.}
\probe{Principle}{The best attended session recruited residents through the county's existing flood alert mailing list. State what that recruitment route does to the set of harms the process can discover, and name a class of harm it cannot surface at all.}
\ifield{Evidence required}{The classification table with a named transferred decision for each activity, and a written answer to the Principle probe.}
\ifield{Level warrant}{The Procedure solution reads each description for what residents can decide and matches it against the spectrum definitions, placing a public information meeting at inform, a comment period at consult, a working group holding no decision rights at involve, a co-design session whose outputs bind the design at collaborate, and a resident-controlled budget line at empower. Matching described practice against defined levels sits at Understand over Conceptual knowledge. The Principle solution states that the mailing list enumerates the population the current system already reaches, that recruiting from it samples on the outcome under study, and that harms of non-coverage, borne by households the alert never reaches, cannot appear in any session drawn from that frame.}
\anchors{All five activities placed correctly, each with a specific transferred decision named.}{All five placed with the transferred authority described in general terms, or four of five placed correctly.}{Activities ranked by size or effort with no decision authority named.}
\panchors{Identifies the frame as the already-served population and names non-coverage harms as structurally invisible to it.}{Notes that attendance was unrepresentative with no mechanism given, or proposes wider advertising with no statement of what is missed.}
\diagnostic{A student who places the activities correctly and cannot see the recruitment problem is treating participation as a level of consultation when each session is also a sample from a frame. In this element the omitted group is exactly the households the warning system fails to reach, which the engagement exists to find; re-teach by requiring the recruitment frame to be stated and criticized before any session is scheduled.}

\itier{\LvlB}{The co-design transcript and the current design document are supplied.}
\probe{Procedure}{Produce a change log assigning every distinct resident input either an accepted design change with its document section, a rejection with its stated reason, or a deferral with its owner and decision date, and draft the report back to participants.}
\probe{Principle}{Every input in your log carries a disposition and the report back goes out on schedule. Give the pattern of dispositions under which the next session returns agreement in place of information, and name the quantity a resident can compute from the log that predicts it.}
\ifield{Evidence required}{The change log with one row per distinct input and its required field completed, the drafted report back, and a written answer to the Principle probe.}
\ifield{Level warrant}{The Procedure solution segments the transcript into distinct inputs, matches each against the design document's sections on threshold, channels, and household data, and assigns one of three dispositions with its required field: a section reference for an accepted change, a stated reason for a rejection, a named owner and date for a deferral. The report back restates each input in the resident's own terms with its disposition. Executing a defined protocol on supplied material sits at Apply over Procedural knowledge. The Principle solution describes a log in which the accepted changes fall on wording and on decisions already frozen while every input touching the alert threshold, the notification channels, or the household data collected is rejected or deferred, and it names the share of inputs accepted on decisions that were still open at session time as the quantity a resident can compute, which reaches zero one session before attendance does.}
\anchors{Every distinct input appears once with a disposition and its required field, and the report back covers all three dispositions in resident-facing language.}{Inputs logged with dispositions and required fields missing for rejections or deferrals.}{The transcript summarized by theme with no per-input disposition, or only accepted changes logged.}
\panchors{Gives a disposition pattern in which no accepted change touches a decision that was open, and names the acceptance share on open decisions, or an equivalent count, as the computable quantity.}{States that participants may become discouraged with no pattern given, or answers by listing the three dispositions.}
\diagnostic{A student who produces a complete change log and cannot say which pattern of dispositions ends the process has learned the artifact as a record kept for an auditor. In this element the failure is a second session attended only by residents whose inputs were already accepted, after which the design freezes on the households the current system serves; re-teach by having the student compute, over the supplied transcript, the share of inputs that touched a decision still open at the time of the session.}

\itier{\LvlC}{The six-week window, the 8,000 dollar budget, and one still-reversible design decision, the alert threshold, are stated.}
\probe{Procedure}{Design a participation plan naming the decisions that are open, the recruitment frame with its representativeness criterion, the compensation per participant, the schedule against the design freeze, and the consequence if residents reject the proposed threshold.}
\probe{Principle}{Name a decision in this warning system that the resident board is not positioned to settle, state what your team owes the board about that decision, and name what the project loses by putting a question of that kind to a vote.}
\ifield{Evidence required}{The plan with all five components and their figures, a schedule fitting inside the window, and a written answer to the Principle probe.}
\ifield{Level warrant}{The Procedure solution allocates the 8,000 dollars across compensation at a stated rate per participant hour, interpretation, and travel or childcare; sizes the sessions to fit the six weeks before the freeze; states a recruitment frame reaching households outside the current alert list with a representativeness criterion checked against county tenure and language figures; and states the consequence of rejection in schedule and budget units. Producing a plan under a hard constraint, where the choice of participation level is itself the judgment, sits at Create over Conceptual knowledge. The Principle solution splits the alert threshold into the false-alarm rate residents are entitled to set, which is a judgment about whose losses the system absorbs, and the lead time achievable at that rate, which the forecast model fixes and no vote moves. It states that the team owes the board the achievable frontier with the uncertainty on it, and that a vote taken on the second question returns a commitment the system cannot deliver, after which the team overrules the board and the authority the board held over the first question goes with it.}
\anchors{All five components named with figures, a schedule fitting inside the window, and a rejection consequence stated as a specific action with its cost.}{Compensation and recruitment specified with no stated consequence for a rejection.}{A schedule of meetings with no compensation, no representativeness criterion, and no open decision named.}
\panchors{Separates a value question the board settles from a feasibility question the forecast fixes, states that the team owes the board the achievable frontier, and names the loss of authority that follows a vote on the second.}{Treats every decision in the project as open to the board, or reserves all technical decisions to the team with no statement of what the board is owed.}
\diagnostic{A student who writes a fully specified plan and cannot separate the value question from the feasibility question has learned participation as a quantity of authority to hand over. In this element the outcome is a board asked to vote on a lead time the forecast cannot deliver and overruled at the freeze, which is the placation pattern the plan was written to prevent; re-teach by splitting the alert threshold into the false-alarm rate residents set and the lead time the model fixes, and running the session on the first alone.}

\ifield{AI-use condition}{Learner mode at the \LvlA{} tier. Tools are permitted at the \LvlB{} and \LvlC{} tiers. Generative tools asked to design community engagement return plans that assume participants are reachable, free during working hours, and willing to attend, and they omit compensation, interpretation, childcare, and travel unless prompted; asked to summarize a co-design transcript they merge the minority position into the majority theme, deleting the input the process exists to capture. The student submits the change log with every input traced to its transcript timestamp, including each input the tool's summary dropped, and, at the \LvlC{} tier, a statement of which groups the tool's recruitment plan does not reach together with the budget line added to reach them.}
\end{instrument}

\subsection{Communication}
\label{sec:A4_S3}

This sub-area covers the three artifacts through which a data science
result reaches someone who did not produce it: the written report, the
spoken briefing, and the project record. At the Conceptual band the
student reads these artifacts and checks a stated claim against the
evidence behind it. At the Advanced band the student produces them
under a constraint that makes the claim contestable: a reporting
standard, an audience whose decision the result contradicts, an auditor
asking what the system did on a specific past date. The misconception
that survives instruction is that communication quality is a property
of the prose and the slides, so a clear sentence and a clean deck are
counted as sufficient. Every instrument here scores the fit between the
claim made and the evidence that supports it, and clarity earns no
credit when the claim exceeds the interval.

\subsubsection{Outcome matrix}
\label{sec:A4_S3_matrix}

\begin{landscape}
\footnotesize
\begin{longtable}{E S S S}
\caption{Student learning outcomes for Communication.}
\label{tab:A4_S3}\\
\toprule
\textbf{Element of the taxonomy} & \textbf{\LvlA} & \textbf{\LvlB} & \textbf{\LvlC} \\
\midrule
\endfirsthead
\multicolumn{4}{l}{\footnotesize\itshape Table \thetable\ continued from the previous page.}\\
\toprule
\textbf{Element of the taxonomy} & \textbf{\LvlA} & \textbf{\LvlB} & \textbf{\LvlC} \\
\midrule
\endhead
\midrule
\multicolumn{4}{r}{\footnotesize\itshape Continued on the next page.}\\
\endfoot
\bottomrule
\endlastfoot

\elem{Technical writing skills}{A4\_S3\_E01} &
Classify the wording of a reported finding as causal or associational, and mark every claim whose wording asserts more than the study design supports, naming the design fact that limits it. \bl{Understand}{Conceptual} &
Produce a results section and a self-contained figure caption from analysis output, reporting each effect with its interval, the model calibration, and the record count dropped at each exclusion step, with the unit and the denominator stated for every quantity. \bl{Apply}{Procedural} &
Audit a manuscript against a reporting standard item by item, and defend a ranked list of revisions as the ones that change what a reader would conclude, citing the standard item and the manuscript passage for each. \bl{Evaluate}{Conceptual} \\
\midrule

\elem{Communication (oral) and presentation skills}{A4\_S3\_E02} &
Summarize the recommendation a technical readout makes, the decision it supports, and the uncertainty the speaker stated, and identify every spoken claim that exceeds the interval or the operating point recorded in the underlying analysis. \bl{Understand}{Conceptual} &
Produce and deliver an assertion-evidence briefing to a stated time limit for an audience with a known operating constraint, stating the selected operating point, its predictive value in natural frequencies, and the recommended decision rule. \bl{Apply}{Conceptual} &
Design a briefing and a question-handling plan for a result that contradicts an audience's stated expectation, stating for each anticipated challenge the concession to be made and the evidence limit that stops it. \bl{Create}{Metacognitive} \\
\midrule

\elem{Documentation}{A4\_S3\_E03} &
Identify the artifact and the line of a project record that answer each question on a stated documentation checklist covering entry point, data version, column definitions, environment, seed, code version, intended use, and evaluation data, and name every question no artifact answers. \bl{Remember}{Factual} &
Produce a run manifest pinning the data snapshot, the environment with its transitive versions, the random seed, and the commit hash, and reproduce every reported number in a clean environment to its reported precision. \bl{Apply}{Procedural} &
Design the documentation set for a deployed model, assigning an owner, an update trigger, and a retention period to each artifact, and specify the record that reconstructs any single past prediction within the stated audit window. \bl{Create}{Metacognitive} \\

\end{longtable}
\end{landscape}

\subsubsection{Assessment instruments}
\label{sec:A4_S3_assess}

Every instrument in this sub-area is administered with the underlying
analysis supplied and complete, so the communication is what the score
measures. Students may consult reporting standards and style guides at
every tier, and the supplied analysis output at the tiers whose task
context releases it; the \LvlA{} tier is unaided, and generative tools are
permitted from the \LvlB{} tier upward under the verification record named
in each instrument.

\begin{instrument}{A4\_S3\_E01 \textbullet\ Technical writing skills}
\ifield{Target}{The Technical writing skills row of Table~\ref{tab:A4_S3}.}
\ifield{Materials supplied}{A draft results section with ten numbered findings from a retrospective cohort study of 30-day readmission; the study protocol stating the design and the pre-specified analysis; the model output tables with coefficients and 95\% intervals; a calibration plot; an exclusion table with the record count dropped at each step; and a colleague's full manuscript together with the TRIPOD reporting checklist.}

\itier{\LvlA}{Work from the ten-finding draft and the protocol alone. No output tables are consulted at this tier.}
\probe{Procedure}{Classify the wording of each of the ten findings as causal or associational, and mark every finding whose wording asserts more than the retrospective design supports, naming the design fact that limits it.}
\probe{Principle}{Finding 7 reads ``exposure was associated with readmission,'' with an odds ratio of 2.1 and a 95\% interval from 0.9 to 4.8. A reviewer asks that the sentence be changed to ``exposure showed no association with readmission.'' State what that revision asserts that these numbers do not support, and name one reader decision the revision would change.}
\ifield{Evidence required}{The annotated draft carrying the ten classifications and the overreach marks with their design justification, and a written answer to the Principle probe of at most 200 words.}
\ifield{Level warrant}{The Procedure solution matches each sentence against the protocol: verbs of intervention (``reduced'', ``led to'', ``drives'') assert an effect, and a retrospective cohort with the unmeasured confounding named in the protocol supports association only, so four of the ten findings are marked. Recognition against a stated criterion sits at Understand over Conceptual knowledge. The Principle solution states that an interval running from 0.9 to 4.8 is consistent with a near doubling of the odds, that ``no association'' asserts an estimate close to the null with an interval narrow enough to exclude a material effect, and that a reader deciding whether to fund a confirmatory study would be turned away by the revised sentence.}
\anchors{All ten findings classified correctly, and every overreaching verb marked with the design fact that limits it.}{Eight or nine classified correctly, or all ten correct with the design justification missing on one or more marks.}{Fewer than eight classified correctly, or causal wording accepted because the model reported a large coefficient.}
\panchors{Separates a wide interval covering the null from evidence of no effect, and names a specific reader decision that the revision changes.}{Accepts the revision because the result missed significance, or answers by restating the definition of a confidence interval.}
\diagnostic{A student who marks the causal overreach correctly and then accepts ``showed no association'' has learned a list of forbidden verbs and applies it word by word. The strength of a written claim is set by the interval, and this student reads it off the significance verdict. Re-teach reporting with paired results, one wide interval covering the null and one narrow interval covering the null, before the \LvlB{} tier.}

\itier{\LvlB}{The coefficient table, the calibration plot, and the exclusion table are supplied. Write for the journal's results section, under a stated 400-word limit.}
\probe{Procedure}{Produce the results section and one self-contained figure caption, reporting the primary effect with its interval, the calibration slope and intercept, the record count dropped at each exclusion step, and the unit and denominator of every quantity stated.}
\probe{Principle}{A co-author proposes deleting the exclusion table and reporting the analytic sample size alone, on the grounds that the word budget is tight. State what a reader can no longer compute, and name the specific reanalysis this deletion blocks.}
\ifield{Evidence required}{The results section within the word limit, the figure caption, and a written answer naming the blocked reanalysis.}
\ifield{Level warrant}{The Procedure solution converts the log-odds coefficient to an odds ratio with its interval, reads the calibration slope and intercept off the plot, walks the exclusion table from the source count to the analytic count, and writes each sentence with its unit and its denominator inside the word limit. Executing a defined multi-step production against a reporting standard on supplied output sits at Apply over Procedural knowledge. The Principle solution states that the step counts fix the eligible population and the denominator, that without them a reader cannot compute the fraction retained or compare the excluded records against the retained ones, and that a selection-bias assessment and any external validation against the source population become impossible.}
\anchors{Effect, interval, calibration, exclusion counts, units, and denominators all present and correct within the word limit, and the caption stands alone without the body text.}{The section is correct and one required element is missing, or the caption depends on the body text to be read.}{The effect is reported without its interval, or the analytic sample size appears with no exclusion accounting.}
\panchors{States that the counts fix the denominator and the eligible population, and names a reanalysis, such as a selection-bias check or an external validation, that the deletion blocks.}{Says the table is required by the checklist, or asserts that transparency is lost without naming what a reader can no longer compute.}
\diagnostic{A student who writes a compliant results section and cannot say what the exclusion table buys treats a reporting standard as a format to satisfy. Under length pressure that student deletes the items costing the most words, and the exclusion accounting goes first.}

\itier{\LvlC}{The colleague's manuscript is supplied with the TRIPOD checklist and with the development log, which records three variable-selection passes run on the full data before any split.}
\probe{Procedure}{Audit the manuscript against the checklist and defend a ranked list of the three revisions that most change what a reader would conclude, citing the checklist item and the manuscript passage for each.}
\probe{Principle}{The authors accept all three of your revisions, resubmit, and every reported number is unchanged, including the internally validated AUC of 0.86. State what the resubmission changed about the evidence for this model's performance, and name one question about whether the model should be used at a hospital that did not contribute the development data that a fully checklist-compliant report still leaves unanswered.}
\ifield{Evidence required}{The completed checklist audit, the ranked three revisions with citations and a written defense of the ranking, and a written answer to the Principle probe.}
\ifield{Level warrant}{The Procedure solution has no unique answer: several checklist items are unreported, and the student must weigh the three variable-selection passes the development log records on the full data, which leave the reported internal validation optimistic and which the methods section compresses into a single fitting sentence, against an absent calibration curve, an unreported missing-data procedure, and an unreported outcome definition, then argue which omission most changes a reader's conclusion. Judging adequacy against stated criteria and defending a ranking sits at Evaluate over Conceptual knowledge. The Principle solution separates what a manuscript discloses from what its study established: the three revisions change the record while the estimates stay where they were, so a reader gains the ability to check each claim against the design and loses the grounds for reading 0.86 at face value, and gains no new measurement of the model. The student then names a use question no checklist item covers, such as performance on the receiving hospital's case mix, the threshold at which a discharge team would act on a score, or the net benefit at that threshold.}
\anchors{The audit covers every checklist item, the selection passes recorded in the development log appear among the three ranked revisions, and each ranking is defended by naming the reader conclusion it changes.}{The audit is complete and the ranking is asserted without a stated effect on a reader's conclusion, or the selection passes are noted outside the ranked three.}{The audit lists unreported items with no ranking, or the ranking reproduces the checklist order.}
\panchors{States that the revisions change what is disclosed and leave the evidence about performance untouched, and names a use question outside the checklist, such as validation on the receiving case mix or the acting threshold and its net benefit.}{Treats the completed checklist as establishing that the model is fit for use, or answers by listing the items the revised manuscript now reports.}
\diagnostic{A student who ranks the revisions well and then reads a compliant manuscript as a validated model has learned the checklist as a quality score. A reporting standard fixes what a reader is told about a study and certifies nothing about the study, so a manuscript can satisfy every item while reporting a model never tested where it will run. Re-teach by pairing two checklist-complete manuscripts, one carrying an external validation in the deployment population and one carrying none.}

\ifield{AI-use condition}{Learner mode at the \LvlA{} tier, where the student's unaided classification and written answer are scored. Tools are permitted for drafting at the \LvlB{} and \LvlC{} tiers. Generative tools rewrite hedged results prose into intervention verbs, and they restate a primary result that missed significance as a positive finding in the abstract, the spin pattern documented in reporting-quality studies; asked to draft a results paragraph with the output table absent from context, they supply numbers consistent with the surrounding sentences, and they fabricate references with plausible authors and volumes. The student submits a verification record tracing every number in the submitted prose to a cell of the supplied table, checking every effect verb against the study design, and resolving every cited source to a working identifier. At the \LvlC{} tier the student names one specific claim the tool produced that the manuscript's own methods section does not support.}
\end{instrument}

\begin{instrument}{A4\_S3\_E02 \textbullet\ Communication (oral) and presentation skills}
\ifield{Target}{The Communication (oral) and presentation skills row of Table~\ref{tab:A4_S3}.}
\ifield{Materials supplied}{A recording of a ten-minute technical readout with its slide deck and the evaluation report the speaker worked from; a fraud-screening classifier evaluation at 1.2\% prevalence containing a threshold sweep, confusion matrices at five thresholds, and a cost table; a stated reviewer capacity of 300 cases per day; and a sponsor memo stating the expectation that the model will replace manual review.}

\itier{\LvlA}{Watch the recording once with the evaluation report open. Submit a written analysis.}
\probe{Procedure}{Summarize the recommendation, the decision it supports, and the uncertainty the speaker stated, then identify every spoken claim that exceeds the interval or the operating point recorded in the report.}
\probe{Principle}{The speaker says, ``the model is 94\% accurate, so it will catch almost all the fraud.'' Two listeners leave with different beliefs about the daily review workload. Name the quantity the speaker omitted that fixes that workload, and state whether any condition on the data would let the accuracy figure alone answer the workload question, justifying your answer.}
\ifield{Evidence required}{A one-page summary naming the recommendation, the decision, and the stated uncertainty; a marked list of the overreaching claims with the reported value each one exceeds; and a written answer to the Principle probe.}
\ifield{Level warrant}{The Procedure solution matches each spoken number against the report and marks the four sentences that drop the interval, drop the operating point, or convert a threshold-specific rate into an unconditional one. Comparing a claim against a stated source sits at Understand over Conceptual knowledge. The Principle solution states that the daily workload is the number of cases the model flags, which is the predicted-positive count at the operating threshold, and that the positive predictive value fixes what fraction of those flags repay the review and leaves the number arriving unspecified; that at 1.2\% prevalence accuracy is dominated by true negatives and moves very little when recall changes; and that no condition on the data lets accuracy alone answer the question, because accuracy fixes only the total number of correct decisions. Two confusion matrices on 100 balanced cases, one with 40 true positives and 50 true negatives and one with 50 true positives and 40 true negatives, both report 90 percent accuracy while flagging 40 cases and 60 cases, and equal error costs do not separate them.}
\anchors{Recommendation, decision, and stated uncertainty summarized correctly, and every overreaching claim marked with the reported value it exceeds.}{The summary is correct and one or two overreaching claims are missed, or claims are marked without citing the reported value.}{The summary reproduces the speaker's framing, or the accuracy claims pass unmarked.}
\panchors{Names the flag count at the operating threshold, equivalently the predicted-positive rate or the confusion matrix, as the omitted quantity, and states that accuracy alone fixes it under no condition on the data, supporting that with two equal-accuracy matrices flagging different numbers of cases or an equivalent argument.}{Objects that the speaker was overconfident, answers by defining accuracy, or states that accuracy would suffice if the classes were balanced and the error costs equal.}
\diagnostic{A student who catches the overstated claims and cannot name the flag count as the missing quantity is scoring the speaker's hedging words. The arithmetic connecting a reported metric to the audience's workload is what the audience needed. Re-teach by building two confusion matrices with identical accuracy and different predicted-positive counts before the \LvlB{} tier.}

\itier{\LvlB}{The audience is the operations manager, who reviews flagged cases with a fixed capacity of 300 per day and has no statistical training. Seven minutes, five slides, delivered live.}
\probe{Procedure}{Produce the deck with one assertion headline per slide and deliver the readout, stating the operating point you selected, the expected daily flag count, the positive predictive value at that point in natural frequencies, and the decision rule you recommend under the capacity constraint.}
\probe{Principle}{The manager asks you to bring back ``the threshold that maximizes accuracy.'' State how that request and the capacity constraint conflict here, and name the single quantity you would ask her for so that one threshold satisfies both.}
\ifield{Evidence required}{The five slides, a recording of the seven-minute delivery, the threshold selection with the flag count and positive predictive value read off the sweep, and a written answer to the Principle probe.}
\ifield{Level warrant}{The Procedure solution selects a threshold whose expected daily flag count falls at or below 300, reads the positive predictive value at that threshold, restates it as a natural frequency of the form ``of every 100 cases your reviewers open, N are fraud,'' writes each slide as one assertion with its supporting evidence, and delivers inside the time limit. The student transfers the operating-point concept to the decision this audience faces, and the task supplies no template for that transfer, which places the solution at Apply over Conceptual knowledge. The Principle solution states that at 1.2\% prevalence the accuracy-maximizing threshold sits close to the all-negative rule, flags almost nothing, leaves the 300-case capacity unused, and recovers almost no fraud, and that the missing quantity is the cost of one missed fraud relative to one reviewed non-fraud, which fixes a single threshold.}
\anchors{Operating point, expected flag count, positive predictive value in natural frequencies, and decision rule all stated, the flag count respects the capacity, and the delivery lands inside seven minutes.}{The content is correct and the frequencies are given as percentages only, or the delivery overruns while the capacity constraint is addressed.}{A threshold is presented with no flag count, or a ROC curve is shown to this audience with no operating point named.}
\panchors{States that the accuracy-maximizing threshold under-uses the capacity and recovers almost no fraud, and asks for the relative cost of a missed fraud to a reviewed non-fraud.}{Agrees to return the accuracy-maximizing threshold, or objects that accuracy is a poor metric without naming the cost ratio.}
\diagnostic{A student who delivers the deck and cannot turn the manager's accuracy request into a question about costs has learned the talk as a script. That student adopts whatever metric a stakeholder names and presents against an objective no one has checked against the operation.}

\itier{\LvlC}{The evaluation shows the positive predictive value is too low to replace manual review and supports triage only, which contradicts the sponsor memo. Fifteen minutes before the sponsor, the operations manager, and a compliance officer.}
\probe{Procedure}{Design the briefing and the question-handling plan: fix the order of claims, assign the single number each of the three audiences leaves with, and state for each of three anticipated challenges the concession you would make and the evidence limit that stops the concession.}
\probe{Principle}{The sponsor offers to accept the finding on the condition that the minutes record the deployment decision as ``pending further data.'' State what that phrase commits the team to, name who will read the minutes and act on them, and give the condition under which agreeing is defensible.}
\ifield{Evidence required}{The briefing plan with the claim order and the per-audience number, the three challenge-and-concession pairs with their evidence limits, and a written answer to the Principle probe.}
\ifield{Level warrant}{The Procedure solution has no unique answer: the student places the decision-relevant finding ahead of the method, assigns the positive predictive value at the triage operating point to the operations manager, the residual manual review volume to the sponsor, and the documented basis of the decision to the compliance officer, then writes three concessions each paired with the evidence that stops it, which requires locating the boundary of the student's own defensible claims in advance. Producing a plan of this kind sits at Create over Metacognitive knowledge. The Principle solution states that the phrase commits the team to a named data collection and a re-decision date, that the compliance reader will carry it as an open item while the operations reader treats the capacity plan as deferred, and that agreeing is defensible when the further data, the criterion, and the date are entered into the same minute.}
\anchors{Claim order, per-audience number, and three challenge-and-concession pairs are all present, and each concession names the evidence limit that stops it.}{The plan is complete and one or more concessions are stated without an evidence limit.}{The plan orders the briefing as the analysis pipeline ran, or the contradicting finding is deferred to the closing slide.}
\panchors{States the commitment the phrase creates, identifies the compliance and operations readers of the minute, and conditions agreement on a named dataset, criterion, and date.}{Accepts the phrasing as a reasonable compromise, or refuses it without naming what would make it defensible.}
\diagnostic{A student who writes a defensible briefing plan and accepts an unqualified ``pending further data'' believes that delivering the finding discharges responsibility for it. The meeting record is the artifact that carries the finding forward. Re-teach with a minute read six months later and the decisions taken from it.}

\ifield{AI-use condition}{Learner mode at the \LvlA{} tier, where the unaided written analysis is scored. Tools are permitted for deck construction and rehearsal at the \LvlB{} and \LvlC{} tiers. Asked for a lay-audience gloss of a confidence interval, generative tools produce the standard incorrect form, that the parameter has a 95\% probability of lying inside the stated bounds; asked to put a classifier result in plain language, they convert accuracy into recall, drop the operating point, and generate confident speaker notes for a slide whose evidence supports a weaker claim. The student submits a verification record recomputing each plain-language sentence against the supplied confusion matrix at the stated threshold and rewriting the interval gloss in repeated-sampling form. At the \LvlC{} tier the student names one error or limitation in the tool's proposed audience framing and quotes the sentence that carries it.}
\end{instrument}

\begin{instrument}{A4\_S3\_E03 \textbullet\ Documentation}
\ifield{Target}{The Documentation row of Table~\ref{tab:A4_S3}.}
\ifield{Materials supplied}{A repository containing an analysis notebook with stored cell outputs, a README, a partial data dictionary, an unpinned requirements file, a data extract defined by a query with no snapshot date, and a draft model card; a list of eight documentation questions covering the entry point, the data version, the column definitions, the environment, the seed, the code version, the intended use, and the evaluation data; a clean container image; and a deployment scenario with a monthly retraining schedule and a twelve-month audit window.}

\itier{\LvlA}{Read the repository. Run nothing at this tier.}
\probe{Procedure}{For each of the eight questions, identify the artifact and the line that records the answer, and name every question that no artifact in the repository answers.}
\probe{Principle}{The notebook's stored cell outputs match the numbers reported in the README. State what that agreement establishes and what it does not establish about reproducibility, and name the property of the notebook that stored outputs cannot show.}
\ifield{Evidence required}{A mapping table with one row per question, giving the artifact, the line, and the recorded value, with unanswered questions marked; and a written answer to the Principle probe.}
\ifield{Level warrant}{The Procedure solution reads each artifact and matches its recorded fields against the fixed list: the README names the entry script, the repository history fixes the code version, the data dictionary defines six of the nine columns, the model card states an intended use and reports evaluation numbers with no evaluation set identified, and no artifact records the extract date, the seed, or the exact package versions. Locating stated records against a fixed list sits at Remember over Factual knowledge. The Principle solution states that stored outputs record the result of an execution order the file does not preserve, that a cell may have run against code since edited or against an object defined in a since-deleted cell, and that only a fresh top-to-bottom run in a clean kernel establishes that the current code on the current data produces the reported numbers.}
\anchors{All eight questions mapped with artifact and line, and every unanswered question named.}{Six or seven mapped correctly, or all mapped with one unanswered question credited to an artifact.}{Fewer than six mapped correctly, or an artifact credited with a field it does not contain.}
\panchors{Separates a stored output from a reproduced run, and names a fresh linear execution in a clean kernel as the missing evidence.}{Treats matching outputs as proof that the analysis reproduces, or answers by defining reproducibility.}
\diagnostic{A student who maps the repository correctly and reads matching stored outputs as reproduced results counts the presence of files as the documentation. The execution state that produced the numbers is what a reproducibility record fixes. Re-teach by reordering the cells of a notebook whose stored outputs still match its README.}

\itier{\LvlB}{The notebook, the extract query, and the clean container image are supplied. The README reports six numbers.}
\probe{Procedure}{Produce a run manifest pinning the data snapshot identifier, the environment lockfile with transitive versions, the random seed, and the commit hash; convert the notebook to an entry script with an explicit execution order; and demonstrate a clean-container rerun reproducing all six numbers to their reported precision.}
\probe{Principle}{The rerun reproduces five numbers exactly and returns a cross-validated AUC differing in the third decimal. A teammate proposes reporting that difference as run-to-run noise. State what in your manifest determines whether that explanation can be true, and name the one change that would make the difference diagnostic.}
\ifield{Evidence required}{The manifest, the entry script, the container log of the rerun, a table comparing each reported number against its rerun value, and a written answer to the Principle probe.}
\ifield{Level warrant}{The Procedure solution captures the extract with its query and a snapshot timestamp, resolves the environment to exact versions including transitive dependencies, sets the seed at every stochastic call site, records the commit hash of the code that produced the numbers, refactors the notebook into a script whose execution order is explicit, and runs it in the clean container against the reported values. Executing a defined multi-step procedure on supplied material sits at Apply over Procedural knowledge. The Principle solution states that the manifest determines the explanation only to the extent that it pins the sources of variation, and that pinning the snapshot, the lockfile, the seed, and the commit removes the RNG and version sources while leaving the platform ones: thread count, the order of parallel floating-point reductions, and the BLAS or GPU kernel selected. A third-decimal difference is therefore consistent with an unpinned source, a stochastic call the manifest failed to seed, an unlogged fold assignment, or nondeterministic reduction on an unchanged platform, so the teammate's explanation cannot be ruled in or out from this manifest. The change that makes the difference diagnostic is to record the platform and thread configuration and require deterministic kernels, together with the fold indices, so the run becomes bitwise reproducible on the same platform and any residual difference locates a real defect.}
\anchors{All four pins present, the notebook converted to a script, and all six numbers reproduced in the clean container to reported precision, or every deviation located.}{The rerun succeeds and one pin is missing, or a deviation is reported without being located.}{The rerun is executed in the authoring environment, or the manifest lists packages without versions.}
\panchors{States that the manifest pins the RNG and version sources while leaving platform nondeterminism unpinned, so the difference is consistent with both an unpinned or unseeded source and nondeterministic parallel reduction, and names recording the platform and thread configuration with deterministic kernels and the fold indices as the change that makes it diagnostic.}{Accepts stochastic variation as the explanation with no account of what is pinned, asserts that a seeded and pinned pipeline admits no run-to-run variation, or proposes rerunning until the numbers agree.}
\diagnostic{A student who assembles a complete manifest and then accepts run-to-run noise as the explanation pins artifacts as a compliance step and has not asked which sources of variation the pins actually cover. Re-teach by rerunning one fixed, seeded model under two thread counts to separate seeded randomness from reduction-order nondeterminism.}

\itier{\LvlC}{The model enters deployment under the supplied scenario: monthly retraining, a twelve-month audit window, and an auditor entitled to ask what input produced a named past prediction.}
\probe{Procedure}{Design the documentation set for deployment, naming each artifact, its owner, its update trigger, and its retention period, and specify the record that reconstructs any single prediction made in the previous twelve months.}
\probe{Principle}{Two designs both reconstruct any past prediction: one stores the full input record alongside each prediction, the other stores a pointer to the source row together with the model version. Give the case that separates them, and state which obligation each design fails first.}
\ifield{Evidence required}{The documentation set with owner, trigger, and retention for each artifact; the reconstruction record specified to the field level; and a written answer to the Principle probe.}
\ifield{Level warrant}{The Procedure solution has no unique answer: the student assembles a set covering the model card, the dataset datasheet, the decision log, the prediction log, the drift monitoring record, and the change log, ties each update trigger to the monthly retrain or to a schema change, and reconciles each retention period against the twelve-month reconstruction requirement. Producing a coherent set under stated obligations sits at Create over Metacognitive knowledge. The Principle solution states that the pointer design assumes the source row is immutable, that an update, a late correction, or an erasure request changes the reconstructed input with no error raised, and that the full-record design duplicates personal data and fails data minimization and the retention limit first.}
\anchors{Every artifact carries an owner, a trigger, and a retention period, the triggers cover the monthly retrain, and the reconstruction record is specified to the field level.}{The set is complete and one or more triggers or retention periods are unassigned.}{Artifacts are listed with no owner or trigger, or the reconstruction requirement is met only for the current model version.}
\panchors{Names a mutation of the source row, such as a correction or an erasure request, as the case separating the designs, and assigns the minimization and retention failure to the full-record design.}{Prefers one design on storage cost, or asserts both are acceptable without a separating case.}
\diagnostic{A student who designs a full documentation set and cannot separate the two logging designs counts artifacts against a list of obligations. A prediction log is a claim about the state of the world at a past moment, and its correctness depends on what upstream is permitted to change. Re-teach with an erasure request arriving against a prediction log.}

\ifield{AI-use condition}{Learner mode at the \LvlA{} tier, where the unaided mapping table and written answer are scored. Tools are permitted at the \LvlB{} and \LvlC{} tiers for drafting and for lockfile generation. Generative tools write README, docstring, and model card sections describing the project the code appears to be: intended use, limitations, and evaluation results arrive filled with plausible content that no run in the repository produced, and docstring argument types and defaults drift from the signature above them. Asked for a requirements file, they list top-level packages without versions and omit transitive pins. The student submits a verification record tracing every claim in a generated document to a file, a run, or an output, and comparing every generated pin against the resolved environment in the container. At the \LvlC{} tier the student names one unsupported claim found in the tool's draft and quotes the passage that carries it.}
\end{instrument}

\clearpage
\section{ADSA Element Definitions}
\label{ch:defs}

The definitions below are reproduced from \emph{A Taxonomy of Competencies
for MS Degrees in Data Science}, version~2 (September~2024), published by the
Standardization and Transparency in Data Science working group of the Academic
Data Science Alliance. They bound the scope of each element, and the outcomes
in Sections~\ref{ch:A1} through~\ref{ch:A4} are written to stay inside them.
Wording, capitalization, and spelling follow the source.

\newlength{\defskip}\setlength{\defskip}{3pt}

\subsection{Foundations of Analytics}

\subsubsection{Statistics}

\begingroup\footnotesize\setlength{\parindent}{0pt}
\par\hangindent=1.5em\hangafter=1
\textbf{Random variables and probability} (A1\_S1\_E01).\ Variables whose value is unknown/a function which assigns values to certain outcomes
\par\vspace{\defskip}
\par\hangindent=1.5em\hangafter=1
\textbf{Data Collection Design} (A1\_S1\_E02).\ The methodical approach to gather observations, measurements and information from different sources, e.g. sampling (random, convenience, stratified), experimental replication, confounding, blocking)
\par\vspace{\defskip}
\par\hangindent=1.5em\hangafter=1
\textbf{Inference} (A1\_S1\_E03).\ The process of using statistics to make conclusions about a population based on a random sample (e.g. estimation (point and confidence) bias, precision, hypothesis testing: errors, false positives)
\par\vspace{\defskip}
\par\hangindent=1.5em\hangafter=1
\textbf{Modeling (Stochastic)} (A1\_S1\_E04).\ An elaborate method of generating sample data and making real-world predictions using numerous statistical models and explicit assumptions (e.g. random errors, dimension reduction, diagnostics, feature selection)
\par\vspace{\defskip}
\par\hangindent=1.5em\hangafter=1
\textbf{Multivariate Analysis} (A1\_S1\_E05).\ Statistical techniques that simultaneously look at three or more variables in relation to the subject under investigation with the aim of identifying or clarifying the relationships between them (e.g. principal components, clustering, discriminant analysis)
\par\vspace{\defskip}
\par\hangindent=1.5em\hangafter=1
\textbf{Statistical Learning} (A1\_S1\_E06).\ A process of learning from data by using statistical algorithms to analyze and model relationships between variables in a dataset (e.g. bootstrapping, bagging, regularization)
\par\vspace{\defskip}
\par\hangindent=1.5em\hangafter=1
\textbf{Bayesian Methods} (A1\_S1\_E07).\ Is a theory in the field of statistics based on the Bayesian interpretation of probability, where probability expresses a degree of belief in an event
\par\vspace{\defskip}
\par\hangindent=1.5em\hangafter=1
\textbf{Causal inference} (A1\_S1\_E08).\ The process of determining the independent, actual effect of a particular phenomenon that is a component of a larger system
\par\vspace{\defskip}
\par\hangindent=1.5em\hangafter=1
\textbf{Model uncertainty} (A1\_S1\_E09).\ The level of understanding we have of the world and whether this is sufficient for the world in order to be logically or mathematically represented in order to use what concrete data we have to estimate the unknown
\par\vspace{\defskip}
\par\hangindent=1.5em\hangafter=1
\textbf{Experimental design} (A1\_S1\_E10).\ The process of carrying out research in an objective and controlled fashion so that precision is maximized and specific conclusions can be drawn regarding a hypothesis statement (e.g. randomized controlled trials, AB testing)
\par\vspace{\defskip}
\par\hangindent=1.5em\hangafter=1
\textbf{Sampling} (A1\_S1\_E11).\ The selection of a subset or a statistical sample (termed sample for short) of individuals from within a statistical population to estimate characteristics of the whole population (including over and under sampling)
\par\vspace{\defskip}
\endgroup

\subsubsection{Mathematics}

\begingroup\footnotesize\setlength{\parindent}{0pt}
\par\hangindent=1.5em\hangafter=1
\textbf{Set theory and basic logic} (A1\_S2\_E01).\ Fundamental of sets and set operations; boolean operations; Induction (and principles of recursion),
\par\vspace{\defskip}
\par\hangindent=1.5em\hangafter=1
\textbf{Matrices and basic linear algebra} (A1\_S2\_E02).\ representation of data in matrices and elementary matrix operations; linear systems and solvers; advanced operations including singular value decompositions and QR factorizations; multilinear algebra and tensors
\par\vspace{\defskip}
\par\hangindent=1.5em\hangafter=1
\textbf{Calculus} (A1\_S2\_E03).\ univariate and multivariate calculus; Differentials, integrals as Riemann sums; fundamental theorem and evaluations; gradients and basic analytic geometry
\par\vspace{\defskip}
\par\hangindent=1.5em\hangafter=1
\textbf{Optimization - algorithm} (A1\_S2\_E04).\ Gradient and non-gradient based methods for optimization; linear programming basics; stochastic gradient descent
\par\vspace{\defskip}
\par\hangindent=1.5em\hangafter=1
\textbf{Information Theory} (A1\_S2\_E05).\ Quantification and storage of information; entropy; mutual information;
\par\vspace{\defskip}
\par\hangindent=1.5em\hangafter=1
\textbf{Probability theory} (A1\_S2\_E06).\ axiomatic foundations; continuous and discrete probability distributions; probability measure; joint and conditional probability; Bayes theorem
\par\vspace{\defskip}
\par\hangindent=1.5em\hangafter=1
\textbf{Arithmetic and Geometry} (A1\_S2\_E07).\ Geometric basis for data analysis; topographical data analysis and machine learning;
\par\vspace{\defskip}
\par\hangindent=1.5em\hangafter=1
\textbf{Graph Theory and Networks} (A1\_S2\_E08).\ fundamentals of graph theory;
\par\vspace{\defskip}
\endgroup

\subsubsection{Data Analytics}

\begingroup\footnotesize\setlength{\parindent}{0pt}
\par\hangindent=1.5em\hangafter=1
\textbf{Exploratory Analysis} (A1\_S3\_E01).\ A method of analyzing data sets using graphics and visualizations to identify patterns, relationships, and trends
\par\vspace{\defskip}
\par\hangindent=1.5em\hangafter=1
\textbf{Variable Distributions} (A1\_S3\_E02).\ A way that the scores are distributed across the levels
\par\vspace{\defskip}
\par\hangindent=1.5em\hangafter=1
\textbf{Scatter Plots} (A1\_S3\_E03).\ Identifies a possible relationship between changes observed in two different sets of variables
\par\vspace{\defskip}
\par\hangindent=1.5em\hangafter=1
\textbf{Correlation Analysis} (A1\_S3\_E04).\ Statistical method that is used to discover if there is a relationship between two variables/datasets, and how strong that relationship may be
\par\vspace{\defskip}
\par\hangindent=1.5em\hangafter=1
\textbf{Conditional Probability} (A1\_S3\_E05).\ The probability that the event will occur given the knowledge that an event A has already occurred
\par\vspace{\defskip}
\par\hangindent=1.5em\hangafter=1
\textbf{Spatial Analysis} (A1\_S3\_E06).\ The process of examining the locations, attributes, and relationships of features in spatial data through overlay and other analytical techniques in order to address a question or gain useful knowledge
\par\vspace{\defskip}
\par\hangindent=1.5em\hangafter=1
\textbf{Data Visualization} (A1\_S3\_E07).\ The representation of data through use of common graphics, such as charts, plots, infographics and even animations
\par\vspace{\defskip}
\par\hangindent=1.5em\hangafter=1
\textbf{Artificial Intelligence} (A1\_S3\_E08).\ A set of technologies that enable computers to perform a variety of advanced functions, including the ability to see, understand and translate spoken and written language, analyze data, make recommendations, and more
\par\vspace{\defskip}
\par\hangindent=1.5em\hangafter=1
\textbf{Classical AI} (A1\_S3\_E09).\ Structured and deterministic approaches to decision-making
\par\vspace{\defskip}
\par\hangindent=1.5em\hangafter=1
\textbf{Modern AI/Data Driven AI} (A1\_S3\_E10).\ Computer systems that are capable of performing tasks traditionally associated with human intelligence ' such as making predictions, identifying objects, interpreting speech and generating natural language
\par\vspace{\defskip}
\par\hangindent=1.5em\hangafter=1
\textbf{Machine Learning} (A1\_S3\_E11).\ A subfield of artificial intelligence (AI) that uses data and algorithms to enable AI to learn and improve its accuracy over time
\par\vspace{\defskip}
\par\hangindent=1.5em\hangafter=1
\textbf{Classical ML} (A1\_S3\_E12).\ Uses models, or algorithms, to analyze massive data sets, identify patterns, and make predictions without human intervention
\par\vspace{\defskip}
\par\hangindent=1.5em\hangafter=1
\textbf{Deep Learning} (A1\_S3\_E13).\ A type of machine learning based on artificial neural networks in which multiple layers of processing (function composition) is used to extract progressively finer features from data
\par\vspace{\defskip}
\par\hangindent=1.5em\hangafter=1
\textbf{NLP} (A1\_S3\_E14).\ A branch of artificial intelligence (AI) that allows computers to interprete human language in a similar way to humans
\par\vspace{\defskip}
\par\hangindent=1.5em\hangafter=1
\textbf{Uncertainty Quantification/Characterization} (A1\_S3\_E15).\ The science of quantitative characterization and estimation of uncertainties in both computational and real world applications
\par\vspace{\defskip}
\par\hangindent=1.5em\hangafter=1
\textbf{Data Mining} (A1\_S3\_E16).\ The practice of analyzing large databases in order to generate new information
\par\vspace{\defskip}
\endgroup

\subsubsection{Data Modeling}

\begingroup\footnotesize\setlength{\parindent}{0pt}
\par\hangindent=1.5em\hangafter=1
\textbf{Model Development and Deployment} (A1\_S4\_E01).\ The process of integrating a machine learning model into an existing production environment where it can take in an input and return an output
\par\vspace{\defskip}
\par\hangindent=1.5em\hangafter=1
\textbf{Model Risks and Mitigation Strategies} (A1\_S4\_E02).\ The possibility of adverse consequences that may arise from using models that are incorrect or misused
\par\vspace{\defskip}
\par\hangindent=1.5em\hangafter=1
\textbf{Model analysis and Validation} (A1\_S4\_E03).\ The evaluation of mathematical and domain-specific criteria during the development of a model
\par\vspace{\defskip}
\par\hangindent=1.5em\hangafter=1
\textbf{Data Visualization} (A1\_S4\_E04).\ The representation of data through use of common graphics, such as charts, plots, infographics and even animations
\par\vspace{\defskip}
\endgroup

\subsection{Systems and Implementation}

\subsubsection{Computing and Computer Fundamentals}

\begingroup\footnotesize\setlength{\parindent}{0pt}
\par\hangindent=1.5em\hangafter=1
\textbf{Data Structures} (A2\_S1\_E01).\ Bring together the data elements in a logical way and facilitate the effective use, persistence and sharing of data
\par\vspace{\defskip}
\par\hangindent=1.5em\hangafter=1
\textbf{Algorithms} (A2\_S1\_E02).\ Fundamentals of algorithmic complexity; Analysis of basic algorithms for searching, sorting (e.g. Big O notation, analysis, proof of correctness)
\par\vspace{\defskip}
\par\hangindent=1.5em\hangafter=1
\textbf{Simulations} (A2\_S1\_E03).\ Computational representations of real-world processes or systems often based on mathematical models and incorporating stochastic representations
\par\vspace{\defskip}
\endgroup

\subsubsection{Data Engineering}

\begingroup\footnotesize\setlength{\parindent}{0pt}
\par\hangindent=1.5em\hangafter=1
\textbf{Database Design} (A2\_S2\_E01).\ The organization of data according to a database model
\par\vspace{\defskip}
\par\hangindent=1.5em\hangafter=1
\textbf{Data Preparation and Cleaning} (A2\_S2\_E02).\ The process of collecting, transforming, and organizing raw data so it can be used for analysis, business intelligence, and machine learning
\par\vspace{\defskip}
\par\hangindent=1.5em\hangafter=1
\textbf{Records Retention and Curation} (A2\_S2\_E03).\ A set of practices and programs that organizations use to manage and regulate their records throughout their lifecycles
\par\vspace{\defskip}
\par\hangindent=1.5em\hangafter=1
\textbf{Big Data Systems} (A2\_S2\_E04).\ Data sets that are too large or complex to be dealt with by traditional data-processing application software
\par\vspace{\defskip}
\par\hangindent=1.5em\hangafter=1
\textbf{Data Security and Privacy} (A2\_S2\_E05).\ Data security protects information from unauthorized access, use, and disclosure. It also protects it from disruption, modification, or destruction. Data privacy is the right to control who gets to see your personal information like credit card numbers and bank account balances
\par\vspace{\defskip}
\par\hangindent=1.5em\hangafter=1
\textbf{Cloud Computing} (A2\_S2\_E06).\ The delivery of computing services'including servers, storage, databases, networking, software, analytics, and intelligence'over the internet ('the cloud') to offer faster innovation, flexible resources, and economies of scale
\par\vspace{\defskip}
\par\hangindent=1.5em\hangafter=1
\textbf{High Performance Computing} (A2\_S2\_E07).\ Refers to the practice of aggregating computing power in a way that delivers much higher performance than one could get out of a typical desktop computer or workstation in order to solve large problems in science, engineering, or business
\par\vspace{\defskip}
\endgroup

\subsubsection{Software Development and Maintenance}

\begingroup\footnotesize\setlength{\parindent}{0pt}
\par\hangindent=1.5em\hangafter=1
\textbf{Programming} (A2\_S3\_E01).\ Creation of software that controls a machine, or the logic expressed in such software (including such languages as R, Python, C, javascript/html, SQL)
\par\vspace{\defskip}
\par\hangindent=1.5em\hangafter=1
\textbf{Collaboration and version control} (A2\_S3\_E02).\ Use of systems responsible for managing modifications and additions to digital works, giving each revision a time-stamp and showing its difference to the previous revision (e.g. git)
\par\vspace{\defskip}
\par\hangindent=1.5em\hangafter=1
\textbf{Database/data warehousing} (A2\_S3\_E03).\ Use and development of collections of data, from a variety of sources, organized to provide useful guidance to an organization's decision-makers
\par\vspace{\defskip}
\endgroup

\subsection{Data Science Project Design}

\subsubsection{Users and Impacted Groups}

\begingroup\footnotesize\setlength{\parindent}{0pt}
\par\hangindent=1.5em\hangafter=1
\textbf{Implications of analysis and results} (A3\_S1\_E01).\ Consideration of how analysis results and tools might impact those outside of the immediate organization or business opportunity
\par\vspace{\defskip}
\par\hangindent=1.5em\hangafter=1
\textbf{Defining the user and UX design} (A3\_S1\_E02).\ Designing for the user experience
\par\vspace{\defskip}
\par\hangindent=1.5em\hangafter=1
\textbf{Story-telling with data} (A3\_S1\_E03).\ Understanding how to convey the message of one's work and how this messaging changes depending on the audience
\par\vspace{\defskip}
\par\hangindent=1.5em\hangafter=1
\textbf{Human-centered design} (A3\_S1\_E04).\ Approach to designing research or technology that incorporates human perspectives at every stage of the process
\par\vspace{\defskip}
\endgroup

\subsubsection{Research Methods}

\begingroup\footnotesize\setlength{\parindent}{0pt}
\par\hangindent=1.5em\hangafter=1
\textbf{Hypothesis development} (A3\_S2\_E01).\ Formulating testable statements or predictions based on existing domain knowledge or theory
\par\vspace{\defskip}
\par\hangindent=1.5em\hangafter=1
\textbf{Defining data-driven questions} (A3\_S2\_E02).\ Transforming project goals into precise questions that can be addressed by analyzing data
\par\vspace{\defskip}
\par\hangindent=1.5em\hangafter=1
\textbf{Computational logic} (A3\_S2\_E03).\ The use of logic to conduct or contemplate computational tasks and problems
\par\vspace{\defskip}
\par\hangindent=1.5em\hangafter=1
\textbf{Data-driven decision making} (A3\_S2\_E04).\ Using analytics to drive decision making in the research or business process
\par\vspace{\defskip}
\par\hangindent=1.5em\hangafter=1
\textbf{Data/research lifecycle} (A3\_S2\_E05).\ The commonly understood stages of research data acquisition and use, and stages of the research or business process lifecycle
\par\vspace{\defskip}
\par\hangindent=1.5em\hangafter=1
\textbf{Analysis and presentation of decisions} (A3\_S2\_E06).\ Understanding how the needs of stakeholders impact what analyses are used and how to communicate results of a project
\par\vspace{\defskip}
\endgroup

\subsubsection{Data}

\begingroup\footnotesize\setlength{\parindent}{0pt}
\par\hangindent=1.5em\hangafter=1
\textbf{Data acquisition} (A3\_S3\_E01).\ Methods and considerations for evaluation, collection/acquisition, and 'cleaning' of datasets
\par\vspace{\defskip}
\par\hangindent=1.5em\hangafter=1
\textbf{Data governance} (A3\_S3\_E02).\ Understanding the legal, ethical, and social frameworks for management and use of data
\par\vspace{\defskip}
\par\hangindent=1.5em\hangafter=1
\textbf{Data provenance and citation} (A3\_S3\_E03).\ Source of data including information on collection protocols, pre and intermediate processing
\par\vspace{\defskip}
\endgroup

\subsubsection{Open Science by Design}

\begingroup\footnotesize\setlength{\parindent}{0pt}
\par\hangindent=1.5em\hangafter=1
\textbf{Reproducibility, replicability, repeatability} (A3\_S4\_E01).\ Understanding the differences among these terms and the implications for research or business purposes
\par\vspace{\defskip}
\par\hangindent=1.5em\hangafter=1
\textbf{Containers} (A3\_S4\_E02).\ Use of software bundles consisting of operating system, application code, and dependencies run inside a virtualized environment
\par\vspace{\defskip}
\par\hangindent=1.5em\hangafter=1
\textbf{Interactive computing} (A3\_S4\_E03).\ Development of software that allows for user input and interaction (cf. Human Computer Interactions)
\par\vspace{\defskip}
\endgroup

\subsubsection{Visualization}

\begingroup\footnotesize\setlength{\parindent}{0pt}
\par\hangindent=1.5em\hangafter=1
\textbf{Grammar of graphics} (A3\_S5\_E01).\ How graphical representations of data can be broken down into component elements
\par\vspace{\defskip}
\par\hangindent=1.5em\hangafter=1
\textbf{Static and dynamic visualization design} (A3\_S5\_E02).\ Design of fixed/still data visualizations and dynamic data visualizations to communicate research results
\par\vspace{\defskip}
\endgroup

\subsection{Data Science In Practice: Professional Practice and Responsible Data Science}

\subsubsection{Responsible Practices}

\begingroup\footnotesize\setlength{\parindent}{0pt}
\par\hangindent=1.5em\hangafter=1
\textbf{Relevant domain knowledge for effective decision-making} (A4\_S1\_E01).\ the knowledge that provides the context for the data science project that has direct impact on the decision making process
\par\vspace{\defskip}
\par\hangindent=1.5em\hangafter=1
\textbf{Legal considerations} (A4\_S1\_E02).\ where the data-driven system making high-stakes decisions and has implications for ensuring adherence to relevant laws and regulations
\par\vspace{\defskip}
\par\hangindent=1.5em\hangafter=1
\textbf{Data privacy} (A4\_S1\_E03).\ whether the system could provide a certain level of assurance that individual's privacy are not compromised while building models that are learned from data from human
\par\vspace{\defskip}
\par\hangindent=1.5em\hangafter=1
\textbf{Data and product/system security and resilience} (A4\_S1\_E04).\ whether the system has the assurance of being from attack, including the nature or human disaster.
\par\vspace{\defskip}
\par\hangindent=1.5em\hangafter=1
\textbf{Data and product/system governance} (A4\_S1\_E05).\ using a principled approach to guide the responsible use, management, and development of data-driven products and AI systems throughout the life-cycle. This includes ensuring that data and AI products are secure, private, accurate, usable, and compliant.
\par\vspace{\defskip}
\par\hangindent=1.5em\hangafter=1
\textbf{Research integrity} (A4\_S1\_E06).\ refers to the adherence to ethical principles and professional standards essential for conducting scientific research.
\par\vspace{\defskip}
\par\hangindent=1.5em\hangafter=1
\textbf{Assessment, monitoring, and management of risks} (A4\_S1\_E07).\ involve identifying, evaluating, and addressing potential threats that could negatively impact an organization, project, or individual
\par\vspace{\defskip}
\par\hangindent=1.5em\hangafter=1
\textbf{Analysis for security} (A4\_S1\_E08).\ analytics techniques applied to solve security related problems
\par\vspace{\defskip}
\par\hangindent=1.5em\hangafter=1
\textbf{FAIR and CARE principles} (A4\_S1\_E09).\ FAIR principles are represented by the acronym FAIR: Findable, Accessible, Interoperable, and Reusable. FAIR Data increases the useful life of information, and accelerates and expands others' research. When working with indigenous data, CARE principles need to be followed, including Collective (Benefits), Authority to Control, Responsibility, and Ethics.
\par\vspace{\defskip}
\par\hangindent=1.5em\hangafter=1
\textbf{Understanding and uncovering bias} (A4\_S1\_E10).\ identify bias from the existing or proposed data-driven decision making system through rigorous systematic analysis
\par\vspace{\defskip}
\par\hangindent=1.5em\hangafter=1
\textbf{Interpretability and Explainability} (A4\_S1\_E11).\ applied most likely to complex models in AI and machine learning, concerned about how well humans can understand and trust the algorithmic decisions made machine onto human
\par\vspace{\defskip}
\par\hangindent=1.5em\hangafter=1
\textbf{Human impacts of design} (A4\_S1\_E12).\ how the design decision of the data-driven system may have impact on human, related to concepts in fairness/bias, transparency/trustworthiness and privacy and security
\par\vspace{\defskip}
\par\hangindent=1.5em\hangafter=1
\textbf{Responsible data collection} (A4\_S1\_E13).\ data collection practices with careful consideration of issues such as data privacy, sampling bias, informed consent, transparency, data minimization (i.e. only collect the smallest amount of data to achieve purpose), fairness, and legal compliance.
\par\vspace{\defskip}
\par\hangindent=1.5em\hangafter=1
\textbf{Understanding impacted communities} (A4\_S1\_E14).\ understanding social, ethical, and practical effects that data collection, analysis, and application have on different groups, particularly vulnerable or marginalized populations
\par\vspace{\defskip}
\par\hangindent=1.5em\hangafter=1
\textbf{Assessment and management of environmental impacts} (A4\_S1\_E15).\ understanding the sustainability and environmental implication of the solutions, for example, the carbon footprint or energy conception of the training of machine/AI algorithms.
\par\vspace{\defskip}
\par\hangindent=1.5em\hangafter=1
\textbf{Design of human oversight processes} (A4\_S1\_E16).\ The design of the monitoring process involves human oversight to ensure that data-driven systems are designed, implemented, and operationalized as intended, while remaining aligned with societal values and organizational goals.
\par\vspace{\defskip}
\par\hangindent=1.5em\hangafter=1
\textbf{Trustworthy AI design} (A4\_S1\_E17).\ the creation and development of AI systems that are reliable, ethical, and aligned with human values and that AI operates transparently, safely, and fairly, promoting trust between users, developers, and stakeholders.
\par\vspace{\defskip}
\endgroup

\subsubsection{Effective Collaboration}

\begingroup\footnotesize\setlength{\parindent}{0pt}
\par\hangindent=1.5em\hangafter=1
\textbf{Working with stakeholders} (A4\_S2\_E01).\ to understand the needs and aligned with their values
\par\vspace{\defskip}
\par\hangindent=1.5em\hangafter=1
\textbf{Working with domain experts} (A4\_S2\_E02).\ communicating across discipline to leverage domain expert's knowledge and skills in building the data-driven systems
\par\vspace{\defskip}
\par\hangindent=1.5em\hangafter=1
\textbf{Project management} (A4\_S2\_E03).\ overseeing the complete project lifecycle of a data-driven project
\par\vspace{\defskip}
\par\hangindent=1.5em\hangafter=1
\textbf{Infrastructure cost and benefits} (A4\_S2\_E04).\ the understanding of the cost and benefits tradeoff the investment in infrastructure
\par\vspace{\defskip}
\par\hangindent=1.5em\hangafter=1
\textbf{Product management} (A4\_S2\_E05).\ management of the complete data product lifecycle, including design, implementation and monitoring of the data-driven decision support system.
\par\vspace{\defskip}
\par\hangindent=1.5em\hangafter=1
\textbf{DevOps} (A4\_S2\_E06).\ A set of practices and tools that integrate software development (Dev) and IT operations (Ops) to improve the efficiency, reliability, and speed of delivering software. Because data-driven AI/ML systems are complex software systems, the general principles and practices applied, along with the tools used, may need to be specialized.
\par\vspace{\defskip}
\par\hangindent=1.5em\hangafter=1
\textbf{Participatory research / stakeholder engagement} (A4\_S2\_E07).\ are approaches used to involve relevant communities, groups, or individuals directly in the process of building data-driven solutions. These methods prioritize collaboration and ensure that the perspectives and experiences of those affected by the system or project are integrated into its design, implementation, and outcomes.
\par\vspace{\defskip}
\endgroup

\subsubsection{Communication}

\begingroup\footnotesize\setlength{\parindent}{0pt}
\par\hangindent=1.5em\hangafter=1
\textbf{Technical writing skills} (A4\_S3\_E01).\ Critical skill set for effectively communicating complex, specialized information in a clear, concise, and structured manner.
\par\vspace{\defskip}
\par\hangindent=1.5em\hangafter=1
\textbf{Communication (oral) and presentation skills} (A4\_S3\_E02).\ critical skills in data science practice that enable data scientists to convey complex analyses, insights, and findings to various stakeholders, often with varying levels of technical expertise.
\par\vspace{\defskip}
\par\hangindent=1.5em\hangafter=1
\textbf{Documentation} (A4\_S3\_E03).\ The comprehensive, clear, and structured recording of all aspects of data science projects, from initial data collection to the deployment of models and interpretation of results. High quality documentation ensures reproducibility, transparency and turst.
\par\vspace{\defskip}
\endgroup

\end{document}